\documentclass[
	a4paper,
	11pt,
	extrafontsizes,	
	oneside,
	onecolumn,
	openany,
	final,
]{memoir}

\usepackage[italian, english]{babel}

\addto\captionsenglish{%
}

\usepackage[%
	protrusion=true,
	expansion=true,
	kerning=false,
	tracking=false,
	babel,
]{microtype}

\DeclareRobustCommand{\spacedlowsmallcaps}[1]{\textls[80]{\scshape\MakeTextLowercase{#1}}}

\usepackage[dvipsnames]{xcolor}
	\definecolor{halfgray}{gray}{0.5}

\usepackage[sc, osf]{mathpazo}

\usepackage{beramono}

\usepackage{calc}

\setlxvchars

\newlength{\mylength}
\settrims{0pt}{0pt}

\settypeblocksize{*}{\mylength}{1.4142}

\setlrmarginsandblock{*}{3.5cm}{1}
\setulmarginsandblock{*}{3.5cm}{1}

\setheadfoot{2\baselineskip}{2\baselineskip}
\setheaderspaces{*}{2\baselineskip}{*}

\checkandfixthelayout[lines]

\usepackage[pdftex]{graphicx}

\usepackage{bm}

\makechapterstyle{gianluca}{%
	\chapterstyle{default}%
	\setlength{\beforechapskip}{45pt}
	\setlength{\midchapskip}{20pt}
	\setlength{\afterchapskip}{35pt}
	
	\renewcommand*{\chapnamefont}{\fontfamily{pplx}\normalfont\HUGE\bfseries\sffamily\raggedleft}%
	\renewcommand*{\chapnumfont}{\chapnamefont}%
	\settowidth{\chapindent}{\chapnumfont \resizebox{!}{4ex}{10}}%
	\newlength{\myskip}%
	\setlength{\myskip}{\midchapskip}%
	\addtolength{\myskip}{1.5\baselineskip}%
	\addtolength{\myskip}{-1.5pt}

}

\chapterstyle{gianluca}

\setsecheadstyle{\Large\scshape\sffamily\raggedright\spacedlowsmallcaps}
\setsubsecheadstyle{\large\bfseries\sffamily\raggedright}

\setsubsechook{\setsecnumformat{\oldstylenums{\csname the##1\endcsname\quad}}}

\setsecnumdepth{subsection}

\makeevenhead {Ruled}{\sffamily\spacedlowsmallcaps\leftmark}{}{\thepage}
\makeoddhead  {Ruled}{\sffamily\spacedlowsmallcaps\leftmark}{}{\thepage}
\makeevenfoot {Ruled}{}{}{}
\makeoddfoot  {Ruled}{}{}{}

\createmark{chapter}{left}{shownumber}{}{\space}

\setpnumwidth{3em}
\setrmarg{4em}

\newlength{\tocnumwidth}


\captiondelim{~|~}
\captiontitlefont{\small}
\indentcaption{\parindent}
\postcaption{\vspace{-0.5\baselineskip}}

\makeatletter
\renewcommand{\fnum@figure}{\small\bfseries\sffamily\figurename~\textsc{\thefigure}}
\renewcommand{\fnum@table}{\small\bfseries\sffamily\tablename~\textsc{\thetable}}
\makeatother

\epigraphtextposition{flushright}

\usepackage{lipsum}

\usepackage{mathtools}
\usepackage{booktabs}
\usepackage{array}
\usepackage{tabularx}
\usepackage{listings}
\usepackage{placeins}

\usepackage{amsthm,amssymb}

\usepackage[Euler]{upgreek}

\usepackage{textcomp}				

\usepackage{braket}	

\usepackage{comment}

\usepackage[utf8]{inputenc}

\usepackage[%
	backend=biber,
	language=auto,%
	style=numeric-comp,
	sorting=none,
	maxbibnames=6,
	natbib=true,
	isbn=false,%
	url=false,%
	doi=false,%
]{biblatex}

\usepackage[a-1b,grkxmp,mathxmp]{pdfx}

\usepackage[autostyle, italian=guillemets]{csquotes}

\usepackage[%
]{hyperref}

\hypersetup{%
	colorlinks=true, linktocpage=true, pdfstartpage=1, pdfstartview=FitH, pdfborder={0 0 0},%
	breaklinks=true, pdfpagemode=UseNone, pageanchor=true, pdfpagemode=UseOutlines,%
	plainpages=false, bookmarksnumbered, bookmarksopen=true, bookmarksopenlevel=1,%
	hypertexnames=true, pdfhighlight=/O,
	urlcolor=RoyalBlue, linkcolor=RoyalBlue, citecolor=OliveGreen!90!Black, 
}

\usepackage[noabbrev]{cleveref}
\makeindex

\newsubfloat{figure}
\newsubfloat{table}

\usepackage{bookmark}

\usepackage{tikz}
\usepackage{quantikz}
\usetikzlibrary{arrows.meta,positioning,calc,fit,decorations.pathreplacing,patterns,shapes.geometric,backgrounds}
\tikzset{
	>=Stealth,
	every picture/.style={line cap=round,line join=round},
	qbox/.style={draw, rounded corners=2pt, fill=gray!6, align=center, inner xsep=4pt, inner ysep=3pt, minimum height=8mm, font=\small},
	qsmallbox/.style={draw, rounded corners=2pt, fill=gray!3, align=center, inner xsep=3pt, inner ysep=2pt, minimum height=6mm, font=\footnotesize},
	qtensor/.style={circle, draw, fill=white, minimum size=7mm, inner sep=0.6pt, font=\small},
	qwire/.style={line width=0.65pt},
	qarr/.style={-Stealth, line width=0.75pt},
	qguide/.style={dash pattern=on 2pt off 2pt, line width=0.5pt},
	qlabel/.style={font=\footnotesize, align=center},
	qpaneltitle/.style={font=\small\bfseries, align=center},
	qdot/.style={circle, fill=black, inner sep=1pt}
}

\lstdefinestyle{coursecode}{
  basicstyle=\ttfamily\footnotesize,
  columns=fullflexible,
  keepspaces=true,
  showstringspaces=false,
  frame=single,
  framerule=0.3pt,
  breaklines=true,
  aboveskip=0.8\baselineskip,
  belowskip=0.8\baselineskip,
  xleftmargin=0.5em,
  xrightmargin=0.5em
}
\lstdefinelanguage{Julia}{
  morekeywords={using,import,let,end,for,in,if,else,elseif,while,return,function,struct,mutable,true,false,nothing,where,do,begin,break,continue},
  sensitive=true,
  morecomment=[l]{\#},
  morestring=[b]",
  morestring=[b]'
}
\nobibintoc

\theoremstyle{definition}
\newtheorem{definition}{Definition}[chapter]
\newtheorem{example}[definition]{Example}
\newtheorem{remark}[definition]{Remark}
\newtheorem{proposition}[definition]{Proposition}
\newtheorem{corollary}[definition]{Corollary}

\newtheorem{theorem}[definition]{Theorem}

\newenvironment{guidedproof}{\begin{proof}[Guided proof]}{\end{proof}}

\DeclareMathOperator{\Tr}{Tr}
\DeclareMathOperator{\rank}{rank}
\DeclareMathOperator{\Span}{span}

\DeclareMathOperator{\diag}{diag}

\newcommand{\id}{\mathbb{I}}
\newcommand{\C}{\mathbb{C}}
\newcommand{\R}{\mathbb{R}}
\newcommand{\Ftwo}{\mathbb{F}_2}
\providecommand{\proj}[1]{\ket{#1}\!\bra{#1}}
\newcommand{\ketbra}[2]{\ket{#1}\!\bra{#2}}
\newcommand{\norm}[1]{\left\lVert #1 \right\rVert}
\newcommand{\abs}[1]{\left| #1 \right|}
\newcommand{\Diss}[1]{\mathcal D\!\left[#1\right]}
\newcommand{\Heff}{H_{\mathrm{eff}}}
\newcommand{\idchan}{\mathrm{id}}
\newcommand{\Liouv}{\mathcal L}
\newcommand{\Echan}{\mathcal E}
\newcommand{\Fchan}{\mathcal F}

\newcommand{\avg}[1]{\left\langle #1 \right\rangle}

\newcommand{\Pauli}{\mathcal P}
\newcommand{\Cliff}{\mathcal C}

\newcommand{\STAB}{\mathrm{STAB}}

\newcommand{\dd}{\mathrm{d}}
\newcommand{\e}{\mathrm{e}}
\newcommand{\ii}{\mathrm{i}}

\graphicspath{{Immagini/}}

\newcommand{\chapterguide}[3]{%
\section*{Key points and self-check}
\subsection*{Key points}
\begin{itemize}
#1
\end{itemize}
\subsection*{Questions for self-check}
\begin{enumerate}
#2
\end{enumerate}
\subsection*{Mini-exercises}
\begin{enumerate}
#3
\end{enumerate}}

\feetatbottom						

\newbibmacro{string+doiurlisbn}[1]{%
	\iffieldundef{doi}{%
		\iffieldundef{url}{%
			\iffieldundef{isbn}{%
				\iffieldundef{issn}{%
					#1%
				}{%
					\href{https://books.google.com/books?vid=ISSN\thefield{issn}}{#1}%
				}%
			}{%
				\href{https://books.google.com/books?vid=ISBN\thefield{isbn}}{#1}%
			}%
		}{%
			\href{\thefield{url}}{#1}%
		}%
	}{%
		\href{https://doi.org/\thefield{doi}}{#1}%
	}%
}

\DeclareFieldFormat{title}{\usebibmacro{string+doiurlisbn}{\mkbibemph{#1}}}
\DeclareFieldFormat[article,incollection,inproceedings]{title}%
{\usebibmacro{string+doiurlisbn}{\mkbibquote{#1}}}

\providecommand*{\diff}{\mathop{}\!\mathrm{d}}
\renewcommand{\Re}{\mathop{\mathrm{Re}}}

\preto\fullcite{\AtNextCite{\defcounter{maxnames}{99}}}

\usepackage{orcidlink}
\begin{document}
\setSingleSpace{1.05}\SingleSpacing
\setPagenoteSpacing{1}\setFloatSpacing{1}

\frontmatter
\pagenumbering{Roman}
\phantomsection
\pdfbookmark[1]{Title page}{Frontespizio}
\begin{titlingpage*}
  \calccentering{\unitlength}
  \begin{adjustwidth*}{\unitlength}{-\unitlength}
    \centering
    \vspace*{0.20\textheight}
    {\Huge\bfseries\sffamily Physical Principles\\of Quantum Information\par}
    \vspace{1.2cm}
    {\Large\sffamily Lecture Notes\par}
    \vfill
    {\LARGE\sffamily Gianluca Passarelli\,\orcidlink{0000-0002-3292-0034}\par}
    \vspace{0.5cm}
    {\large Dipartimento di Fisica, Universit\`a di Napoli ``Federico II,''\\ I-80126 Napoli, Italy\par}
    \vfill
    {\large December 2026\par}
    \vspace{0.6cm}
    {\small\copyright\ 2026 Gianluca Passarelli. Licensed under\par
    \href{https://creativecommons.org/licenses/by/4.0/}{Creative Commons Attribution 4.0 International}.\par}
    \vspace*{0.10\textheight}
  \end{adjustwidth*}
\end{titlingpage*}

\chapter*{Abstract}
\phantomsection
\addcontentsline{toc}{chapter}{Abstract}
These lecture notes develop a physics-centered account of quantum information science, bringing together quantum information theory, open quantum systems, quantum control, and computational many-body physics within a unified framework. The central theme is the relationship between the physical mechanisms governing quantum states and their dynamics, the resources underlying quantum information processing, and the conditions enabling efficient classical simulation. Starting from the operational foundations of quantum states, measurements, and entanglement, we develop the description of unconditional and monitored quantum dynamics through quantum channels, master equations, and stochastic trajectories. Adiabatic and counterdiabatic driving, together with reservoir engineering, provide complementary perspectives on quantum-state preparation and its physical limitations. Particular emphasis is placed on the distinct roles of entanglement and nonstabilizerness in quantum computational complexity, and on the connections between monitored many-body dynamics, measurement-induced phase transitions, and classical simulability. These connections motivate the development of stabilizer methods and tensor-network representations, including the variational and dynamical algorithms DMRG, TEBD, and TDVP. Analytical derivations, physical examples, and exercises are complemented by seven interactive computational tutorials. The volume is designed to serve as a textbook for a one-semester course at the master's level and as an introduction for early-career researchers entering the field of quantum information science.

\cleardoublepage
\phantomsection
\microtypesetup{protrusion=false}
\addcontentsline{toc}{chapter}{\contentsname}
\tableofcontents*
\cleardoublepage
\phantomsection
\addcontentsline{toc}{chapter}{\listfigurename}
\listoffigures*
\microtypesetup{protrusion=true}
\cleardoublepage

\chapter{Introduction}
\label{chap:introduction}
These lecture notes develop the physical principles of quantum information. The material follows the syllabus of \emph{Physical Principles of Quantum Information}, a course in the master's degree program in Quantum Science and Engineering at the University of Naples Federico II. The volume brings together quantum information theory, open quantum systems, quantum control, and computational many-body physics. It is intended as a textbook for a one-semester course at the master's level and as an introduction for researchers approaching the field. The central physical questions are what quantum states can be prepared, how they can be transformed, what information can be extracted from measurement records, how useful quantum resources behave in realistic environments, and which structural properties determine whether a quantum many-body problem can be represented or simulated efficiently.

The material is organized into five modules.

\begin{description}
\item[{\hyperref[part:review]{Module~I}}] establishes the common language used throughout the volume. Chapter~\ref{chap:quantum-states} recasts familiar quantum mechanics in the language of states, preparations, density operators, and information. Chapter~\ref{chap:composite-systems} then develops tensor products, reduced states, Schmidt decomposition, purification, and the first structural characterization of entanglement. Chapter~\ref{chap:quantum-measurements} treats projective and generalized measurements, POVMs and instruments, state discrimination, and information-theoretic limits on measurement. The module closes with Chapter~\ref{chap:entanglement-as-a-resource}, where entanglement is promoted from a property of bipartite states to a resource through LOCC, teleportation, dense coding, witnesses, and Bell nonlocality. These chapters provide the vocabulary and conceptual baseline assumed by all subsequent modules.

\item[{\hyperref[part:open]{Module~II}}] replaces ideal isolation by effective, dissipative, and monitored dynamics. Chapter~\ref{chap:quantum-channels} introduces quantum channels, Kraus representations, dilations, complete positivity, and standard noise processes. Chapter~\ref{chap:lindblad} passes to continuous-time Markovian evolution and develops the GKSL form, Liouvillian spectra, stationary states, and relaxation. Chapter~\ref{chap:quantum-trajectories} restores the measurement record discarded by the unconditional master equation and shows how the same Lindblad dynamics can admit different stochastic unravelings under different monitoring schemes. The final two chapters of the module return to entanglement in this realistic setting: Chapter~\ref{chap:mixed-state-entanglement} develops criteria and measures of mixed-state entanglement, including concurrence, negativity, partial transpose, and witnesses, while Chapter~\ref{chap:noisy-entanglement} studies how entanglement evolves under representative local noise channels, including finite-time disentanglement. The module is therefore organized around the relation between unconditional open-system dynamics, conditioned monitored dynamics, and the fate of quantum correlations.

\item[{\hyperref[part:prep]{Module~III}}] turns from description to controlled state preparation and compares three complementary physical strategies. Chapter~\ref{chap:adiabatic} introduces adiabatic state preparation, emphasizing the role of spectral gaps, finite-time errors, and the practical cost of slow driving. Chapter~\ref{chap:shortcuts} develops counterdiabatic driving and shortcuts to adiabaticity, showing how additional control terms can suppress diabatic transitions and reproduce adiabatic following on shorter timescales. Chapter~\ref{chap:dissipative-state-preparation} then reverses the usual view of the environment as a nuisance and explains how engineered dissipation, dark states, and Liouvillian relaxation can be used to prepare and stabilize target states. Taken together, the three chapters expose different tradeoffs between time, control complexity, robustness, and environmental coupling.

\item[{\hyperref[part:resources]{Module~IV}}] asks which kinds of quantum structure are responsible for computational power and which can still admit efficient classical descriptions. Chapter~\ref{chap:stabilizer} develops Pauli groups, stabilizer states, Clifford dynamics, tableau methods, and the Gottesman--Knill theorem, demonstrating that highly nonclassical and even strongly entangled processes need not be classically hard. Chapter~\ref{chap:magic} introduces magic states and nonstabilizerness as resources that take computation beyond the Clifford sector. Chapter~\ref{chap:manybody-monitored} broadens the discussion to many-body entanglement: area and volume laws, entanglement growth, scrambling, and measurement-induced entanglement transitions are used to connect dynamical complexity with the feasibility of compressed classical descriptions. The module thus separates different notions of quantum complexity rather than identifying them all with entanglement alone.

\item[{\hyperref[part:tn]{Module~V}}] develops efficient classical representations based on entanglement structure. Chapter~\ref{chap:mps-mpo} develops matrix product states and matrix product operators from the Schmidt decomposition and singular-value decomposition, explains canonical forms and truncation, and identifies bond dimension as the central measure of representational cost. Chapter~\ref{chap:tn-algorithms} then introduces the algorithms that operate directly within this compressed representation: DMRG for variational ground-state search, TEBD for local-gate time evolution, and TDVP for projected variational dynamics. The cost of these algorithms grows with the bond dimension required to represent the entanglement accurately.\end{description}

\paragraph[Prerequisites.]{Prerequisites.}
The notes assume standard undergraduate quantum mechanics and linear algebra: complex vector spaces, bras and kets, eigenvalues and spectral decompositions, unitary time evolution, and basic operator algebra. Familiarity with tensor products and density operators is useful but not required as prior quantum-information knowledge, because Module~\ref{part:review} deliberately revisits these notions in the language used in the subsequent chapters.

\paragraph{Conventions.}
We work with finite-dimensional Hilbert spaces unless explicitly stated otherwise. We use \(\log\) for base-2 logarithms and \(\ln\) for natural logarithms; entropies are therefore measured in bits; for bipartite pure-state entanglement we use the unit ebit, defined in Chapter~\ref{chap:entanglement-as-a-resource}. We set \(\hbar=1\). The identity operator is denoted by \(\id\). Density operators are denoted by \(\rho\), channels by \(\Echan\) or \(\Phi\), and time-local generators by \(\Liouv\). For a bipartite state, \(\rho_A=\Tr_B\rho_{AB}\) denotes the reduced state.

A computational companion to these lecture notes is available online~\cite{ppqi-companion}. It consists of seven interactive notebooks illustrating selected theoretical concepts through numerical experiments and providing exercises for independent exploration.

\mainmatter
\part{Review of Quantum Mechanics for Quantum Information}\label{part:review}
\chapter*{Module I Overview}\addcontentsline{toc}{chapter}{Module I Overview}
The first module reorganizes familiar quantum mechanics around the tasks that will recur throughout these notes. A state is first treated as a physical description of preparation and prediction; tensor products then enlarge the state space so that subsystems can be both independently prepared and genuinely entangled. Measurement theory separates probabilities from state updates and describes the role of measurement records. The module closes by elevating entanglement from a structural property to a resource, preparing the language needed later for noisy and monitored systems.

\chapter[Quantum States]{Quantum States}
\label{chap:quantum-states}

\section{Introduction}
\index{QST|see{Quantum state tomography}}%
This chapter fixes the language that will be used throughout these notes. We assume familiarity with the standard postulates of quantum mechanics, but the aim here is to reorganize that material around the questions that are most useful in quantum information: what can be prepared, how can it be transformed, and what can be learned from a measurement?

The central object is the quantum state. For an isolated system in a pure preparation it is represented by a ray in a Hilbert space; for a general preparation it is represented by a density operator. These descriptions are not competing formalisms. The density operator contains the pure-state description as a special case and becomes indispensable as soon as the preparation is noisy, randomized, or only partially accessible.

We focus on finite-dimensional systems and use the qubit as the main example. The same two-dimensional abstract state space can describe very different physical systems: a photon traveling in two optical paths, a spin-$1/2$ degree of freedom, or an atom whose dynamics is restricted to two energy levels. This separation between the \emph{physical carrier} and the \emph{abstract qubit} is one of the basic ideas of quantum information.

The chapter proceeds from pure states and linear transformations to observables and the Born rule, then to density operators, purity, entropy, and the Bloch-ball description of a qubit. The post-measurement state update and generalized measurements are intentionally postponed to Chapter~\ref{chap:quantum-measurements}; here we focus on the state space and on the statistics predicted from it. For background on these foundations, see Refs.~\cite{schumacher-westmoreland,nielsen:quantum-computation}.

\section{Information is physical: preparation, transformation, measurement}
\index{Quantum information!physical interpretation}%
Information is never stored in an abstract symbol alone. A bit must be encoded in a physical system with two distinguishable states; a qubit must likewise be encoded in a physical system whose quantum dynamics supports a two-dimensional state space. It is useful to organize an experiment into three conceptual stages:
\begin{enumerate}
    \item \emph{preparation}: a procedure produces a state;
    \item \emph{transformation}: controlled dynamics changes that state;
    \item \emph{measurement}: an apparatus produces a classical outcome with probabilities determined by the state.
\end{enumerate}
A quantum state predicts the statistics of subsequent measurements, including those performed after a transformation. Two preparation procedures that give identical predictions for every subsequent experiment represent the same quantum state.

The nonclassical character of a qubit is already visible at the preparation stage. A classical random bit that equals $0$ or $1$ with probability $1/2$ is not the same object as the coherent state
\begin{equation}
    \ket{+}=\frac{\ket0+\ket1}{\sqrt2}.
\end{equation}
Both give equal probabilities in a measurement that distinguishes $\ket0$ from $\ket1$, but they behave differently in other measurement bases. The missing ingredient in the classical random bit is the relative phase between probability amplitudes.

\section{Pure states and Hilbert space}
\index{Hilbert space}\index{Pure state}%
\subsection{Vectors, inner products, and bases}
\index{Inner product}\index{Hilbert space!orthonormal basis}%
To a finite-dimensional quantum system we associate a complex Hilbert space $\mathcal H$. In finite dimension, this is a complex vector space equipped with an inner product. In Dirac notation the vectors are kets $\ket\psi$, and the inner product between $\ket\phi$ and $\ket\psi$ is written $\braket{\phi|\psi}$.

The inner product satisfies, for all $\ket\phi,\ket\psi,\ket\chi\in\mathcal H$ and $a,b\in\C$,
\begin{align}
    \braket{\phi|\psi}&=\braket{\psi|\phi}^{*},\\
    \bra\phi(a\ket\psi+b\ket\chi)&=a\braket{\phi|\psi}+b\braket{\phi|\chi},\\
    \braket{\psi|\psi}&\ge0,
\end{align}
with equality in the last line only for the zero vector. The norm is
\begin{equation}
    \norm{\psi}=\sqrt{\braket{\psi|\psi}}.
\end{equation}
Physical state vectors are normalized, $\braket{\psi|\psi}=1$.

An orthonormal basis $\{\ket i\}_{i=1}^{d}$ satisfies
\begin{equation}
    \braket{i|j}=\delta_{ij},
    \qquad
    \sum_{i=1}^{d}\proj i=\id,
    \label{eq:resolution-identity-ch1}
\end{equation}
where $d=\dim\mathcal H$. The second identity is the completeness relation. Inserting it into a ket gives
\begin{equation}
    \ket\psi=\sum_i\ket i\braket{i|\psi}
    =\sum_i c_i\ket i,
    \qquad
    c_i=\braket{i|\psi}.
    \label{eq:state-components-ch1}
\end{equation}
Normalization becomes $\sum_i|c_i|^2=1$.

\begin{definition}[Pure quantum state]
A pure state is a ray in $\mathcal H$: normalized vectors $\ket\psi$ and $\e^{\ii\gamma}\ket\psi$ represent the same physical state for every real $\gamma$.
\end{definition}
The global phase is therefore redundant. Relative phases between basis amplitudes are not. This distinction will become explicit when we compare measurements in different bases.

\subsection{The qubit}
\index{Qubit}\index{Computational basis}%
The simplest nontrivial Hilbert space has dimension two. Choosing an orthonormal basis $\{\ket0,\ket1\}$, a normalized pure qubit state is
\begin{equation}
    \ket\psi=\alpha\ket0+\beta\ket1,
    \qquad
    |\alpha|^2+|\beta|^2=1.
    \label{eq:qubit-general-ch1}
\end{equation}
A pair of complex amplitudes contains four real parameters. Normalization removes one and the irrelevant global phase removes another, leaving two physical real parameters. A convenient parametrization is
\begin{equation}
    \ket\psi
    =\cos\frac{\theta}{2}\ket0
    +\e^{\ii\phi}\sin\frac{\theta}{2}\ket1,
    \qquad
    0\le\theta\le\uppi,
    \quad
    0\le\phi<2\uppi.
    \label{eq:blochparam-ch1}
\end{equation}
These two angles will later become the polar and azimuthal angles of the Bloch sphere (cf. Sec.~\ref{sec:bloch-sphere-ch1}).

\section{Three physical realizations of a qubit}
The notation $\ket0,\ket1$ is deliberately abstract. It labels an orthonormal basis, not a unique piece of hardware. Several physically different systems can realize the same two-dimensional quantum structure.

\subsection{A photon in two optical paths}
\index{Qubit!photonic realization}%
Consider a single photon constrained to propagate in one of two distinguishable optical modes, for example the upper and lower arms of an interferometer. We may define
\begin{equation}
    \ket0=\text{photon in the upper path},
    \qquad
    \ket1=\text{photon in the lower path}.
\end{equation}
A general state $\alpha\ket0+\beta\ket1$ assigns complex probability amplitudes to the two paths. A phase shifter can change a relative phase without changing the path probabilities, while a beam splitter mixes the two path amplitudes. Interference after recombination reveals that the relative phase is physically observable.

This is a particularly transparent realization because the components of the ket can literally be interpreted as amplitudes associated with two spatial modes. The same algebra, however, does not depend on this picture.

\subsection{A spin-$1/2$ degree of freedom}
\index{Qubit!spin realization}%
For a spin-$1/2$ particle, measurement of any spin component yields two outcomes. Choosing the $z$ axis as a reference, we identify
\begin{equation}
    \ket0=\ket{z+},
    \qquad
    \ket1=\ket{z-}.
\end{equation}
A Stern--Gerlach apparatus oriented along $z$ separates these two alternatives. The two spin outcomes are $\pm 1/2$. Rotating the measurement axis gives another basis. For example,
\begin{equation}
    \ket{+}=\frac{\ket0+\ket1}{\sqrt2},
    \qquad
    \ket{-}=\frac{\ket0-\ket1}{\sqrt2}
\end{equation}
are the states with definite spin along the $x$ direction, in the conventions used here. The labels ``up'' and ``down'' depend on the basis; the same state can be sharp for one component and uncertain for another.

\subsection{A two-level atom}
\index{Qubit!atomic realization}%
A real atom generally has many energy levels, but an experiment may be engineered so that only two of them are appreciably populated and coupled on the relevant time scale. If $\ket{E_0}$ and $\ket{E_1}$ denote the selected levels, we may write
\begin{equation}
    \ket0=\ket{E_0},
    \qquad
    \ket1=\ket{E_1}.
\end{equation}
The state need not occupy one energy level or the other in a classical sense. Quantum mechanics also permits coherent superpositions
\begin{equation}
    \ket\psi=\alpha\ket{E_0}+\beta\ket{E_1}.
\end{equation}
An energy measurement distinguishes the basis states, while coherent driving can rotate the state within their two-dimensional subspace.

These three examples have different Hamiltonians, controls, and readout mechanisms, but they share the same abstract state space $\C^2$. Quantum-information notation intentionally factors out the device-specific details when they are not relevant.

\section{Linear operators and closed-system transformations}
\index{Linear operator}\index{Unitary evolution}%
A linear operator $A:\mathcal H\to\mathcal H$ is defined by
\begin{equation}
    A(a\ket\psi+b\ket\phi)=aA\ket\psi+bA\ket\phi.
\end{equation}
In an orthonormal basis, its matrix elements are
\begin{equation}
    A_{ij}=\bra i A\ket j,
\end{equation}
and completeness gives the operator expansion
\begin{equation}
    A=\sum_{ij} A_{ij}\ketbra{i}{j}.
    \label{eq:operator-expansion-ch1}
\end{equation}
Thus the rank-one operators $\ketbra{i}{j}$ form a basis for the vector space of linear operators on $\mathcal H$.

The adjoint $A^\dagger$ is defined by
\begin{equation}
    \bra{\phi}A\ket{\psi}
    =\left(\bra{\psi}A^\dagger\ket{\phi}\right)^*
\end{equation}
for all vectors. In matrix form, $A^\dagger$ is the complex-conjugate transpose. Three classes of operators occur repeatedly:
\begin{itemize}
    \item $A$ is \emph{Hermitian} if $A^\dagger=A$;
    \item $U$ is \emph{unitary} if $U^\dagger U=UU^\dagger=\id$;
    \item $P$ is an orthogonal \emph{projector} if $P^\dagger=P$ and $P^2=P$.
\end{itemize}

For a closed quantum system, deterministic transformations are represented by unitary operators,
\begin{equation}
    \ket\psi\longmapsto U\ket\psi.
    \label{eq:unitary-transform-ch1}
\end{equation}
Unitarity guarantees that inner products, and therefore normalization and distinguishability, are preserved:
\begin{equation}
    \braket{U\phi|U\psi}
    =\bra\phi U^\dagger U\ket\psi
    =\braket{\phi|\psi}.
\end{equation}
Conversely, an inner-product-preserving linear map from $\mathcal H$ to itself satisfies $U^\dagger U=\id$ and is unitary in finite dimension. A map into a larger Hilbert space with the same inner-product property is an isometry.

Continuous closed-system dynamics is generated by a Hermitian Hamiltonian. For a time-independent Hamiltonian,
\begin{equation}
    U(t)=\e^{-\ii Ht},
\end{equation}
which is unitary because
\begin{equation}
    U^\dagger(t)U(t)=\e^{\ii Ht}\e^{-\ii Ht}=\id.
\end{equation}
Later chapters return to time-dependent Hamiltonians and controlled state preparation; for now the important structural point is that isolated dynamics acts linearly and norm-preservingly on state vectors.

\section{Observables and projective measurement statistics}
\index{Observable}\index{Born rule}%
An observable is represented by a Hermitian operator $A$. The finite-dimensional spectral theorem supplies the bridge between the operator and its possible measurement outcomes.

\index{Spectral theorem}%
\begin{theorem}[Spectral theorem for Hermitian operators]
Let $A$ be a Hermitian operator on a finite-dimensional complex Hilbert space. Then all eigenvalues of $A$ are real and there exists an orthonormal basis of eigenvectors. Equivalently,
\begin{equation}
    A=\sum_a a P_a,
    \label{eq:spectral-decomp-ch1}
\end{equation}
where $a$ are the distinct real eigenvalues and the orthogonal projectors $P_a$ satisfy
\begin{equation}
    P_aP_b=\delta_{ab}P_a,
    \qquad
    \sum_a P_a=\id.
\end{equation}
\end{theorem}

\begin{proof}

Let $A=A^\dagger$ act on a finite-dimensional complex Hilbert space. The characteristic polynomial of $A$ has at least one complex root $\lambda$, so there is a nonzero vector $\ket v$ with
\begin{equation}
    A\ket v=\lambda\ket v.
\end{equation}
Taking the expectation value in the normalized vector $\ket v$ gives
\begin{equation}
    \lambda=\bra v A\ket v.
\end{equation}
Since $A$ is Hermitian,
\begin{equation}
    \left(\bra v A\ket v\right)^*
    =\bra v A^\dagger\ket v
    =\bra v A\ket v,
\end{equation}
so $\lambda$ is real.

Now consider the subspace orthogonal to $\ket v$. If $\braket{v|w}=0$, then
\begin{equation}
    \bra v A\ket w
    =\braket{Av|w}
    =\lambda\braket{v|w}=0.
\end{equation}
Therefore $A\ket w$ is also orthogonal to $\ket v$: the orthogonal complement of $\ket v$ is invariant under $A$. Restrict $A$ to that $(d-1)$-dimensional subspace and repeat the argument. By induction, one obtains an orthonormal basis of eigenvectors of $A$, all with real eigenvalues. Grouping equal eigenvalues produces the projector form in Eq.~\eqref{eq:spectral-decomp-ch1}.
\end{proof}

If the system is in the pure state $\ket\psi$, the Born rule assigns probability
\begin{equation}
    p(a)=\bra\psi P_a\ket\psi
    \label{eq:born-pure-ch1}
\end{equation}
to outcome $a$. These probabilities are nonnegative because $P_a$ is positive, and they sum to one:
\begin{equation}
    \sum_a p(a)
    =\bra\psi\left(\sum_aP_a\right)\ket\psi
    =\braket{\psi|\psi}=1.
\end{equation}
The expectation value is
\begin{equation}
    \avg A_\psi
    =\sum_a a\,p(a)
    =\bra\psi A\ket\psi.
    \label{eq:expectation-pure-ch1}
\end{equation}
At this stage we use projective measurement only to obtain outcome statistics. The conditional state after an observed outcome, nonselective measurements, and generalized measurements will be developed systematically in Chapter~\ref{chap:quantum-measurements}.

\section{The Pauli operators and qubit measurements}
\index{Pauli operators}\index{Qubit!measurements}%
For a qubit, the identity and the three Pauli operators are
\begin{equation}
    \id=\begin{pmatrix}1&0\\0&1\end{pmatrix},
    \quad
    X=\begin{pmatrix}0&1\\1&0\end{pmatrix},
    \quad
    Y=\begin{pmatrix}0&-\ii\\\ii&0\end{pmatrix},
    \quad
    Z=\begin{pmatrix}1&0\\0&-1\end{pmatrix}.
    \label{eq:paulis-ch1}
\end{equation}
We will also write $\bm\sigma=(X,Y,Z)$. For the spin-$1/2$ realization, the physical spin components are $S_x=X/2$, $S_y=Y/2$, and $S_z=Z/2$. The Pauli matrices are Hermitian and unitary, with eigenvalues $\pm1$. Their eigenbases are
\begin{equation}
    \begin{aligned}
    Z:&\quad \ket0,\ket1,\\
    X:&\quad \ket{+}=\frac{\ket0+\ket1}{\sqrt2},
             \quad
             \ket{-}=\frac{\ket0-\ket1}{\sqrt2},\\
    Y:&\quad \ket{+_y}=\frac{\ket0+\ii\ket1}{\sqrt2},
             \quad
             \ket{-_y}=\frac{\ket0-\ii\ket1}{\sqrt2}.
    \end{aligned}
    \label{eq:pauli-eigenbases-ch1}
\end{equation}
A measurement of $Z$, for example, is the projective measurement with projectors $\proj0$ and $\proj1$. More generally, for any unit vector $\bm n\in\R^3$, the observable
\begin{equation}
    \bm n\cdot\bm\sigma
\end{equation}
has eigenvalues $\pm1$ and projectors
\begin{equation}
    P_\pm=\frac12\left(\id\pm\bm n\cdot\bm\sigma\right).
    \label{eq:direction-projectors-ch1}
\end{equation}
This is the abstract qubit form of measuring a spin component along the direction $\bm n$.

\begin{example}[The same $Z$ statistics do not imply the same state]
For both $\ket+$ and $\ket-$,
\begin{equation}
    p_Z(0)=p_Z(1)=\frac12.
\end{equation}
Nevertheless, an $X$ measurement distinguishes them perfectly:
\begin{equation}
    p_X(+|\ket+)=1,
    \qquad
    p_X(+|\ket-)=0.
\end{equation}
The relative sign between $\ket0$ and $\ket1$ is therefore physical even though it is invisible in the $Z$-basis probabilities.
\end{example}

A quantum state should therefore not be pictured as a classical list of predetermined answers to all possible measurements. The bases associated with $X$, $Y$, and $Z$ are different, and a state that is certain for one of them can be probabilistic for another. This incompatibility is part of the physical content of the theory, not merely a change of notation.

More generally, for
\begin{equation}
    \ket{\psi_\phi}=\frac{\ket0+\e^{\ii\phi}\ket1}{\sqrt2},
\end{equation}
one finds directly
\begin{equation}
    \avg X_{\psi_\phi}=\cos\phi,
    \qquad
    \avg Y_{\psi_\phi}=\sin\phi,
    \qquad
    \avg Z_{\psi_\phi}=0.
    \label{eq:relative-phase-pauli-ch1}
\end{equation}
A global phase cancels from every expression of the form $\bra\psi A\ket\psi$, whereas a relative phase changes measurable expectation values.

\index{Hilbert--Schmidt inner product}The Pauli operators are also an orthogonal basis of the operator space with respect to the Hilbert--Schmidt inner product
\begin{equation}
    (A,B)_{\mathrm{HS}}=\Tr(A^\dagger B).
    \label{eq:hs-inner-ch1}
\end{equation}
Indeed,
\begin{equation}
    \Tr(\sigma_i\sigma_j)=2\delta_{ij},
    \qquad
    \Tr(\sigma_i)=0.
    \label{eq:pauli-hs-ch1}
\end{equation}
Therefore every Hermitian qubit operator has the unique form
\begin{equation}
    A=a_0\id+\bm a\cdot\bm\sigma,
    \qquad
    a_0=\frac12\Tr A,
    \qquad
    a_i=\frac12\Tr(A\sigma_i),
    \label{eq:qubit-operator-expansion-ch1}
\end{equation}
with real coefficients.

\section{Density operators: when a ket is not enough}
\index{Density operator}\index{Mixed state}%
A ket describes a pure preparation. Suppose instead that a preparation device outputs $\ket{\psi_i}$ with classical probability $p_i$, where $p_i\ge0$ and $\sum_i p_i=1$. The statistics of any later measurement are then captured by the density operator
\begin{equation}
    \rho=\sum_i p_i\proj{\psi_i}.
    \label{eq:rho-ensemble-ch1}
\end{equation}
The operator $\rho$ is Hermitian, positive semidefinite, and has unit trace. Positivity follows from
\begin{equation}
    \bra\phi\rho\ket\phi
    =\sum_i p_i|\braket{\phi|\psi_i}|^2\ge0,
\end{equation}
and normalization from
\begin{equation}
    \Tr\rho
    =\sum_i p_i\Tr\proj{\psi_i}
    =\sum_i p_i=1.
\end{equation}
Conversely, every positive operator of unit trace is a legitimate density operator. By the spectral theorem it can be written
\begin{equation}
    \rho=\sum_k\lambda_k\proj{k},
    \qquad
    \lambda_k\ge0,
    \qquad
    \sum_k\lambda_k=1,
    \label{eq:rho-spectral-ch1}
\end{equation}
which is already an ensemble representation.

For a projective measurement $\{P_a\}$, averaging the pure-state Born rule over the preparation ensemble gives
\begin{align}
    p(a)
    &=\sum_i p_i\bra{\psi_i}P_a\ket{\psi_i}\\
    &=\Tr(\rho P_a).
    \label{eq:born-density-ch1}
\end{align}
Likewise,
\begin{equation}
    \avg A_\rho=\Tr(\rho A).
    \label{eq:expectation-density-ch1}
\end{equation}
Thus all projective measurement statistics depend on the preparation only through $\rho$.

A unitary transformation of every member of the ensemble produces
\begin{align}
    \rho'
    &=\sum_i p_i U\proj{\psi_i}U^\dagger\\
    &=U\rho U^\dagger.
    \label{eq:unitary-density-ch1}
\end{align}
This is the density-operator form of closed-system dynamics.

\begin{proposition}[Operational completeness of the density operator]
If two preparation procedures produce the same density operator $\rho$, then every projective measurement gives the same outcome probabilities for the two procedures, and every observable has the same expectation value.
\end{proposition}
\begin{proof}
Both statements follow directly from Eqs.~\eqref{eq:born-density-ch1} and~\eqref{eq:expectation-density-ch1}, which depend on the preparation procedure only through $\rho$.
\end{proof}

\subsection{Example: preparation noise produces a mixed state}
A density operator is useful even when every individual run produces a pure state. Suppose the intended preparation is $\ket+$ but a small random rotation produces
\begin{equation}
    \ket{\psi(\delta)}
    =\cos\left(\frac\uppi4+\delta\right)\ket0
    +\sin\left(\frac\uppi4+\delta\right)\ket1,
    \label{eq:noisy-prep-state-ch1}
\end{equation}
where $\delta$ is drawn independently in each run from a zero-mean Gaussian distribution with variance $\epsilon^2$,
\begin{equation}
    p(\delta)=\frac{\e^{-\delta^2/(2\epsilon^2)}}{\sqrt{2\uppi\epsilon^2}}.
\end{equation}
If the value of $\delta$ is not retained, the state is
\begin{equation}
    \rho_\epsilon
    =\int_{-\infty}^{\infty}\diff\delta\,p(\delta)\proj{\psi(\delta)}.
\end{equation}
For a real state of the form in Eq.~\eqref{eq:noisy-prep-state-ch1}, the Bloch components are $r_x=\cos(2\delta)$, $r_y=0$, and $r_z=-\sin(2\delta)$. Symmetry gives $\langle\sin(2\delta)\rangle=0$, while the Gaussian characteristic function gives $\langle\cos(2\delta)\rangle=\e^{-2\epsilon^2}$. Therefore
\begin{equation}
    \rho_\epsilon
    =\frac12\left(\id+\e^{-2\epsilon^2}X\right).
    \label{eq:noisy-prep-rho-ch1}
\end{equation}
As $\epsilon$ grows, the state moves from the pure point $\ket+$ toward the center of the Bloch ball. Classical uncertainty in the preparation has become quantum mixedness in the state assigned when the classical preparation record is unavailable.

\section{Pure states, mixed states, purity, and entropy}
\index{Purity}\index{Entropy!von Neumann}%
A pure state $\ket\psi$ is represented as a density operator by the rank-one projector
\begin{equation}
    \rho=\proj\psi.
\end{equation}
It obeys
\begin{equation}
    \rho^2=\rho,
    \qquad
    \Tr(\rho^2)=1.
\end{equation}
Conversely, let $\rho=\sum_k\lambda_k\proj{k}$ be a density operator. Then
\begin{equation}
    \Tr(\rho^2)=\sum_k\lambda_k^2.
\end{equation}
Since $\lambda_k\ge0$ and $\sum_k\lambda_k=1$, the equality $\sum_k\lambda_k^2=1$ is possible only if one eigenvalue is one and all others vanish. Hence the following conditions are equivalent:
\begin{equation}
    \rho\text{ is pure}
    \quad\Longleftrightarrow\quad
    \rank\rho=1
    \quad\Longleftrightarrow\quad
    \rho^2=\rho
    \quad\Longleftrightarrow\quad
    \Tr(\rho^2)=1.
    \label{eq:pure-equivalences-ch1}
\end{equation}
A density operator that is not pure is called mixed. Purity should not be confused with certainty for every measurement. A pure state $\ket\psi$ gives a certain outcome for a measurement containing the projector $\proj\psi$, but other measurements can still be intrinsically probabilistic. Conversely, a full-rank mixed state has no rank-one projector with probability one.

The quantity
\begin{equation}
    \operatorname{Pur}(\rho)=\Tr(\rho^2)
\end{equation}
is the purity. In dimension $d$,
\begin{equation}
    \frac1d\le\Tr(\rho^2)\le1.
    \label{eq:purity-bounds-ch1}
\end{equation}
The upper bound follows from the previous discussion. For the lower bound, Cauchy--Schwarz gives
\begin{equation}
    1=\left(\sum_k\lambda_k\right)^2
    \le d\sum_k\lambda_k^2,
\end{equation}
with equality if and only if all $\lambda_k=1/d$. The unique state of minimum purity is therefore the maximally mixed state
\begin{equation}
    \rho_{\mathrm{mm}}=\frac{\id}{d}.
\end{equation}

A second measure of mixedness is the von Neumann entropy
\begin{equation}
    S(\rho)=-\Tr(\rho\log\rho)
    =-\sum_k\lambda_k\log\lambda_k,
    \label{eq:vn-entropy-ch1}
\end{equation}
with the convention $0\log 0=0$. A pure state has $S(\rho)=0$, while $\rho_{\mathrm{mm}}=\id/d$ has
\begin{equation}
    S(\rho_{\mathrm{mm}})=\log d.
\end{equation}
This is the largest possible value. Indeed, using the concavity of the logarithm with weights $\lambda_k$ on the nonzero eigenvalues,
\begin{equation}
    S(\rho)
    =\sum_k\lambda_k\log\frac1{\lambda_k}
    \le\log\left(\sum_k\lambda_k\frac1{\lambda_k}\right)
    =\log r
    \le\log d,
\end{equation}
where $r=\rank\rho$. Equality with $\log d$ requires full rank and equal eigenvalues, so the maximally mixed state is the unique entropy maximizer.

The set of density operators is convex. If $\rho_1$ and $\rho_2$ are states and $0\le q\le1$, then
\begin{equation}
    \rho=q\rho_1+(1-q)\rho_2
\end{equation}
is again positive and has unit trace. This is the state obtained by tossing a classical coin and using one preparation or the other. Pure states are the extreme points of this convex set: they cannot be written as nontrivial convex combinations of distinct density operators.

\section{The Bloch sphere and Bloch ball}
\label{sec:bloch-sphere-ch1}
\index{Bloch sphere}\index{Bloch ball}%
The qubit is special because its full state space admits a simple three-dimensional representation. From the Pauli operator basis, every qubit density operator can be written uniquely as
\begin{equation}
    \rho=\frac12\left(\id+\bm r\cdot\bm\sigma\right),
    \qquad
    \bm r=(r_x,r_y,r_z)\in\R^3.
    \label{eq:bloch-rho-ch1}
\end{equation}
The trace condition fixes the coefficient of $\id$. The Pauli orthogonality relations give
\begin{equation}
    r_i=\Tr(\rho\sigma_i)=\avg{\sigma_i}_\rho.
    \label{eq:bloch-components-ch1}
\end{equation}
The components of the Bloch vector can be measured as expectation values of $X$, $Y$, and $Z$.

Using
\begin{equation}
    (\bm r\cdot\bm\sigma)^2=|\bm r|^2\id,
\end{equation}
the eigenvalues of $\rho$ are
\begin{equation}
    \lambda_\pm=\frac{1\pm|\bm r|}{2}.
    \label{eq:bloch-eigenvalues-ch1}
\end{equation}
Positivity is therefore equivalent to
\begin{equation}
    |\bm r|\le1.
\end{equation}
The purity becomes
\begin{equation}
    \Tr(\rho^2)=\frac12\left(1+|\bm r|^2\right).
    \label{eq:bloch-purity-ch1}
\end{equation}
Consequently, pure states have $|\bm r|=1$ and lie on the surface of the Bloch sphere; mixed states have $|\bm r|<1$ and fill its interior; the maximally mixed state has $\bm r=0$ and sits at the center.

\begin{figure}[tb]
\centering
\begin{tikzpicture}[x=1cm,y=1cm]
\begin{scope}[xshift=-3.55cm]
\node[qpaneltitle] at (0,2.45) {Bloch sphere};
\draw (0,0) circle (1.25);
\draw[dashed] (-1.25,0) arc[start angle=180,end angle=360,x radius=1.25,y radius=0.38];
\draw (-1.25,0) arc[start angle=180,end angle=0,x radius=1.25,y radius=0.38];
\draw[qarr] (-1.72,0) -- (1.82,0) node[right] {$y$};
\draw[qarr] (0,-1.72) -- (0,1.84) node[above] {$z$};
\draw[qarr] (0.51,0.4) -- (-1.18,-0.98) node[below left] {$x$};
\draw[qarr] (0,0) -- (0.62,0.74);
\fill (0.62,0.74) circle (1pt);
\node[qlabel, above right=2pt and 2pt] at (0.10,0.6) {$\bm r$};
\node[anchor=west] at (0.2,1.5) {$\ket0$};
\node[anchor=west] at (0.2,-1.5) {$\ket1$};
\node[qlabel] at (0,-2.10) {pure states on the surface};
\end{scope}
\begin{scope}[xshift=3.55cm]
\node[qpaneltitle] at (0,2.45) {Bloch ball};
\fill[gray!12] (0,0) circle (1.25);
\draw (0,0) circle (1.25);
\draw[dashed] (-1.25,0) arc[start angle=180,end angle=360,x radius=1.25,y radius=0.38];
\draw (-1.25,0) arc[start angle=180,end angle=0,x radius=1.25,y radius=0.38];
\fill (0,0) circle (1pt);
\fill (0.50,0.28) circle (1pt);
\fill (0.78,0.96) circle (1pt);
\node[anchor=east] at (-0.1,-0.1) {$\id/2$};
\node[anchor=west] at (0.5,0.05) {$\rho$};
\node[anchor=west] at (0.65,1.35) {pure state};
\node[qlabel] at (0,-2.10) {mixed states in the interior};
\end{scope}
\end{tikzpicture}
\caption{Geometric representation of qubit states. Pure states form the surface of the Bloch sphere, while all density operators fill the Bloch ball. The center represents the maximally mixed state $\id/2$.}
\label{fig:bloch-ball-ch1}
\end{figure}
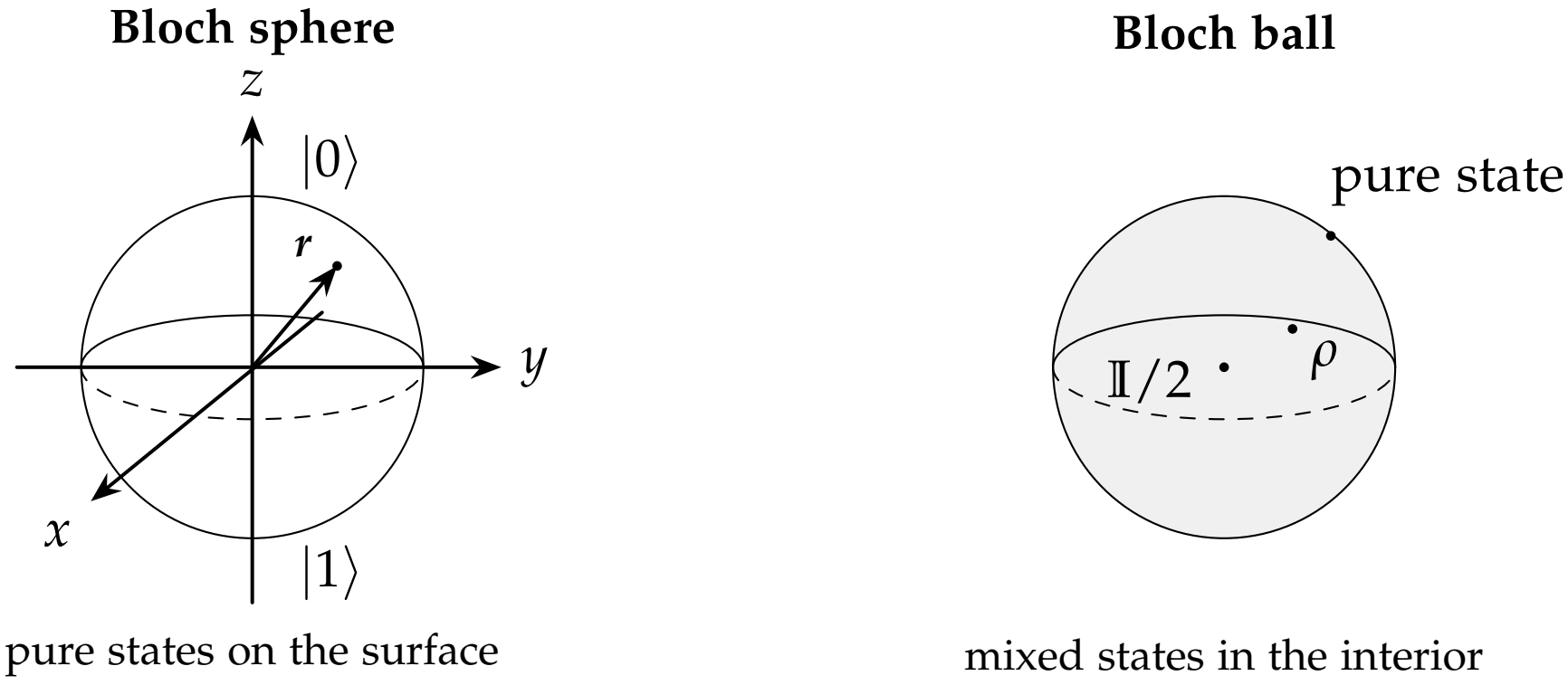

For the pure-state parametrization in Eq.~\eqref{eq:blochparam-ch1}, direct substitution gives
\begin{equation}
    \bm r=(\sin\theta\cos\phi,\sin\theta\sin\phi,\cos\theta).
    \label{eq:pure-bloch-vector-ch1}
\end{equation}
This is why the two parameters of a pure qubit state are naturally interpreted as spherical angles (Fig.~\ref{fig:bloch-ball-ch1}).

\begin{example}[Coherence versus incoherent mixing]
Compare
\begin{equation}
    \rho_+=\proj+ =\frac12
    \begin{pmatrix}1&1\\1&1\end{pmatrix}
\end{equation}
with
\begin{equation}
    \rho_{\mathrm{mix}}
    =\frac12\proj0+\frac12\proj1
    =\frac{\id}{2}
    =\frac12
    \begin{pmatrix}1&0\\0&1\end{pmatrix}.
\end{equation}
Both give $p_Z(0)=p_Z(1)=1/2$, but
\begin{equation}
    \Tr(\rho_+X)=1,
    \qquad
    \Tr(\rho_{\mathrm{mix}}X)=0.
\end{equation}
The off-diagonal terms of $\rho_+$ encode coherence between $\ket0$ and $\ket1$; those coherences are absent from the incoherent mixture.
\end{example}

\section{Tomography and ensemble ambiguity}
\index{Quantum state tomography}\index{Density operator!ensemble ambiguity}%
Equation~\eqref{eq:bloch-components-ch1} provides the simplest example of quantum state tomography. Measuring the expectation values of $X$, $Y$, and $Z$ determines $r_x,r_y,r_z$ and therefore reconstructs any qubit density operator:
\begin{equation}
    \rho=\frac12\left(\id+\avg X X+\avg Y Y+\avg Z Z\right).
    \label{eq:qubit-tomography-ch1}
\end{equation}
The reconstruction assumes expectation values for identically prepared copies of the state. With finitely many copies, statistical fluctuations can give an estimated Bloch vector of length greater than one; a physical density-matrix estimate must satisfy positivity.

A second fundamental point is that the decomposition in Eq.~\eqref{eq:rho-ensemble-ch1} is generally not unique. For the maximally mixed qubit,
\begin{equation}
    \frac{\id}{2}
    =\frac12\proj0+\frac12\proj1
    =\frac12\proj++\frac12\proj-
    =\frac12\proj{+_y}+\frac12\proj{-_y}.
    \label{eq:ensemble-ambiguity-ch1}
\end{equation}
These are different preparation procedures if a classical label specifying the chosen member of the ensemble is retained. If that label is discarded, however, every measurement on the qubit alone has exactly the same statistics because the density operator is the same.

This is why a density matrix should not be interpreted as ignorance about a unique but hidden pure state. A given $\rho$ admits many ensemble representations, none of which is singled out by measurements on the system alone. The spectral decomposition in Eq.~\eqref{eq:rho-spectral-ch1} is mathematically convenient because it uses orthogonal states, but it is not a privileged physical preparation history. The complete classification of pure-state ensembles for a given density operator is given in Ref.~\cite{hjw1993}.

The ability to distinguish different density operators can also be seen geometrically for qubits. If
\begin{equation}
    \rho_1=\frac12(\id+\bm r_1\cdot\bm\sigma),
    \qquad
    \rho_2=\frac12(\id+\bm r_2\cdot\bm\sigma)
\end{equation}
have different Bloch vectors, then measuring spin along the unit vector parallel to $\bm r_1-\bm r_2$ gives different expectation values. Distinct density operators therefore imply distinguishable statistics for at least one observable.

\section[The size of a dense quantum-state representation]{The size of a dense quantum-state representation}
\index{Hilbert space!dimension and storage}%
The abstract formalism already hints at a practical difficulty that will return in the final module. A pure state in a $d$-dimensional Hilbert space is represented by $d$ complex amplitudes, while a generic density matrix has $d^2$ complex entries before Hermiticity and trace constraints are exploited. A straightforward dense representation therefore scales as
\begin{equation}
    O(d)\quad\text{for a state vector},
    \qquad
    O(d^2)\quad\text{for a density matrix}.
\end{equation}
Anticipating the tensor-product rule of Eq.~\eqref{eq:tensor-product-dimension-ch2}, an $N$-qubit register has $d=2^N$. The corresponding dense storage costs scale as $2^N$ and $4^N$. With double-precision complex numbers (16 bytes per entry), a 10-qubit state vector requires about $16$~KiB while its dense density matrix requires about $16$~MiB; a 30-qubit state vector already requires about $16$~GiB. These estimates describe the cost of a dense classical representation. Later chapters will return repeatedly to structured representations that avoid storing every amplitude or matrix element whenever the physics allows it.

\section{Conclusions}
This chapter establishes the single-system language on which the rest of these notes is built. A finite-dimensional quantum system is described by a complex Hilbert space; pure states are rays, closed-system transformations are unitary, and observables are Hermitian operators whose spectral projectors determine Born probabilities. The qubit is the simplest nontrivial example, but it is an abstract two-dimensional structure rather than a specific physical device: optical paths, spin-$1/2$, and two-level atoms can all realize it.

Density operators extend the state description from pure preparations to arbitrary statistical preparations. Positivity and unit trace characterize physical states, purity and entropy quantify mixedness, and the Bloch ball provides a complete geometric description for a single qubit. Tomography shows how the density operator is reconstructed from measurement statistics, while ensemble ambiguity shows why a mixed state has no unique underlying decomposition into pure states.

The next chapter asks what changes when more than one quantum system is present. Composite systems require tensor-product state spaces, in which a globally pure state can have mixed local descriptions.

\chapterguide{
\item Know the roles of preparation, transformation, and measurement, and the mathematical objects associated with each.
\item Be able to move between ket components, matrix representations, and the Bloch-vector description of a qubit.
\item Distinguish a coherent superposition from a classical mixture, and a pure-state ray from an ensemble decomposition.
\item Know the defining properties of density operators and the pure-state criteria based on rank, idempotency, and purity.
}{
\item \par Two preparations give $(\ket0+\e^{\ii\phi}\ket1)/\sqrt2$ and $(\ket0+\e^{\ii(\phi+\uppi)}\ket1)/\sqrt2$. Which Pauli measurements can distinguish their statistics, and why is this different from multiplying a ket by an overall phase?
\item Why does $\Tr(\rho^2)=1$ imply that a density operator is pure?
\item Why do different ensemble decompositions of the same $\rho$ give identical statistics when the preparation label is unavailable?
}{
\item For $\rho=\begin{pmatrix}3/4&1/4\\1/4&1/4\end{pmatrix}$, compute the Bloch vector, eigenvalues, purity, and von Neumann entropy. Verify explicitly that $|\bm r|\le1$.
\item Let $H=(X+Z)/\sqrt2$. Verify that $H$ is Hermitian and unitary, and compute $H\ket0$ and $H\ket1$. What measurement basis is obtained by applying $H$ before a standard $Z$ measurement?
\item \par In the preparation model of Eq.~\eqref{eq:noisy-prep-state-ch1}, suppose the Gaussian angle noise has mean $\delta_0$ and variance $\epsilon^2$. Find the average Bloch vector and purity. Which measurement statistics can distinguish a systematic rotation from zero-mean noise?
}

\chapter[Composite Systems]{Composite Systems}
\label{chap:composite-systems}

\section{Introduction}
The previous chapter developed the quantum description of a single physical system. We now ask how the theory describes two systems at once. The answer is not obtained by merely listing two independent state spaces. Quantum mechanics must reproduce the factorized statistics of independently prepared systems in distant laboratories, while still allowing coherent superpositions of different joint alternatives. The tensor product is the construction that does both.

This chapter develops that structure from a physical viewpoint. We introduce tensor products of states and operators, distinguish local dynamics from interactions that can create non-product states, and use Bell states as the canonical two-qubit example. We then analyze bipartite pure states through the coefficient-matrix rank, the partial trace, and the Schmidt decomposition, before ending with purification. Throughout this chapter, \emph{entangled} means a bipartite pure state that is not a product state; mixed-state entanglement and its resource interpretation are postponed. The standard mathematical background is developed in Ref.~\cite{nielsen:quantum-computation}.

\section{Why composite systems require a tensor product}
\index{Tensor product}\index{Composite system}%
Consider two friends, Alice and Bob, in distant laboratories, who prepare independent quantum states. Let $\ket{\psi}_A\in\mathcal H_A$ and $\ket{\phi}_B\in\mathcal H_B$. Suppose Alice measures in an orthonormal basis $\{\ket a_A\}$ and Bob in an orthonormal basis $\{\ket b_B\}$. Their separate Born probabilities are
\begin{equation}
    p_A(a)=\abs{\braket{a|\psi}}^2,
    \qquad
    p_B(b)=\abs{\braket{b|\phi}}^2.
\end{equation}
If the preparations are independent, the joint probability should satisfy $p(a,b)=p_A(a)p_B(b)$. This happens naturally if we associate with the pair the product vector
\begin{equation}
    \ket{\psi}_A\otimes\ket{\phi}_B
    \in \mathcal H_A\otimes\mathcal H_B
\end{equation}
and require the inner product of product vectors to factorize:
\begin{equation}
    \bigl(\bra a_A\otimes\bra b_B\bigr)
    \bigl(\ket\psi_A\otimes\ket\phi_B\bigr)
    =\braket{a|\psi}\,\braket{b|\phi}.
    \label{eq:tensor-inner-product}
\end{equation}
Taking the squared modulus immediately gives
\begin{equation}
    \abs{\braket{a|\psi}}^2\abs{\braket{b|\phi}}^2
    =p_A(a)p_B(b).
\end{equation}
Thus the tensor-product rule contains the expected description of two independent laboratories.

There is an equally important reason why the joint space is not a direct sum. A direct sum describes alternatives: the system is in sector $A$ \emph{or} sector $B$. A composite experiment contains both systems simultaneously. If $A$ has $d_A$ perfectly distinguishable basis states and $B$ has $d_B$, then the pair has $d_A d_B$ distinguishable basis labels $(i,\mu)$, not $d_A+d_B$. The tensor product has precisely this dimension.

\begin{definition}[Tensor-product state space]
    If systems $A$ and $B$ are described by Hilbert spaces $\mathcal H_A$ and $\mathcal H_B$, then the composite system $AB$ is described by
    \begin{equation}
        \mathcal H_{AB}=\mathcal H_A\otimes\mathcal H_B.
    \end{equation}
    For every $\ket\psi_A\in\mathcal H_A$ and $\ket\phi_B\in\mathcal H_B$, the joint space contains the product vector $\ket\psi_A\otimes\ket\phi_B$, and the tensor product is linear in each factor.
\end{definition}

For later use, let us collect the elementary rules explicitly. For vectors $\ket\psi,\ket\varphi\in\mathcal H_A$, $\ket\chi,\ket\eta\in\mathcal H_B$, and scalars $\alpha,\beta\in\C$,
\begin{align}
    (\alpha\ket\psi+\beta\ket\varphi)\otimes\ket\chi
    &=\alpha\ket\psi\otimes\ket\chi
      +\beta\ket\varphi\otimes\ket\chi,\\
    \ket\psi\otimes(\alpha\ket\chi+\beta\ket\eta)
    &=\alpha\ket\psi\otimes\ket\chi
      +\beta\ket\psi\otimes\ket\eta,\\
    (\alpha\ket\psi)\otimes\ket\chi
    &=\ket\psi\otimes(\alpha\ket\chi)
      =\alpha(\ket\psi\otimes\ket\chi),\\
    \bigl(\bra\psi\otimes\bra\chi\bigr)
    \bigl(\ket\varphi\otimes\ket\eta\bigr)
    &=\braket{\psi|\varphi}\braket{\chi|\eta}.
    \label{eq:tensor-product-properties}
\end{align}
The last identity implies that norms multiply:
\begin{equation}
    \norm{\ket\psi\otimes\ket\chi}
    =\norm{\ket\psi}\,\norm{\ket\chi}.
\end{equation}
In particular, the product of normalized states is normalized.

If $\{\ket i_A\}_{i=1}^{d_A}$ and $\{\ket\mu_B\}_{\mu=1}^{d_B}$ are orthonormal bases, then
\begin{equation}
    \left\{\ket i_A\otimes\ket\mu_B\right\}_{i,\mu}
    \label{eq:product-basis}
\end{equation}
is an orthonormal basis of $\mathcal H_A\otimes\mathcal H_B$. Orthonormality follows directly from Eq.~\eqref{eq:tensor-inner-product}, and there are $d_A d_B$ such vectors. Hence
\begin{equation}
    \dim(\mathcal H_A\otimes\mathcal H_B)=d_A d_B.
    \label{eq:tensor-product-dimension-ch2}
\end{equation}
Every bipartite pure state may therefore be expanded as
\begin{equation}
    \ket\Psi_{AB}=\sum_{i=1}^{d_A}\sum_{\mu=1}^{d_B}
    C_{i\mu}\ket i_A\ket\mu_B,
    \qquad
    \sum_{i,\mu}\abs{C_{i\mu}}^2=1.
    \label{eq:generic-bipartite-state}
\end{equation}
The notation $\ket i_A\ket\mu_B$ will usually replace the explicit tensor-product symbol when no ambiguity is possible.

A crucial distinction is now visible. A \emph{product state} has the special form
\begin{equation}
    \ket\Psi_{AB}=\ket\psi_A\otimes\ket\phi_B.
    \label{eq:product-state-def}
\end{equation}
The linear space $\mathcal H_A\otimes\mathcal H_B$, however, contains arbitrary superpositions of product-basis vectors. Most of them cannot be written in the form~\eqref{eq:product-state-def}. This follows from the tensor-product composition rule and the superposition principle.

For two qubits, the product basis is
\begin{equation}
    \ket{00},\quad \ket{01},\quad \ket{10},\quad \ket{11},
\end{equation}
and the joint Hilbert space has dimension four.

\section{Tensor products of operators}
\index{Tensor product!operators}%
The tensor product applies to operators as well as to states. If $A$ acts on $\mathcal H_A$ and $B$ acts on $\mathcal H_B$, their tensor product is defined by its action on product vectors,
\begin{equation}
    (A\otimes B)(\ket\psi_A\otimes\ket\phi_B)
    =(A\ket\psi_A)\otimes(B\ket\phi_B),
    \label{eq:tensor-product-operators}
\end{equation}
and extended to arbitrary vectors by linearity. Since product vectors span the whole joint Hilbert space, Eq.~\eqref{eq:tensor-product-operators} determines the operator completely.

Several identities follow immediately and will be used repeatedly:
\begin{align}
    (A\otimes B)(C\otimes D)&=(AC)\otimes(BD),\label{eq:tensor-op-multiplication}\\
    (A\otimes B)^\dagger&=A^\dagger\otimes B^\dagger,\\
    \Tr(A\otimes B)&=\Tr(A)\Tr(B).
    \label{eq:tensor-op-trace}
\end{align}
For example, the first identity follows by acting on an arbitrary product vector:
\begin{align}
    (A\otimes B)(C\otimes D)\ket\psi\ket\phi
    &=(A\otimes B)(C\ket\psi\otimes D\ket\phi)\\
    &=AC\ket\psi\otimes BD\ket\phi.
\end{align}

A local operator on subsystem $A$ is represented on the full Hilbert space as
\begin{equation}
    A_A\equiv A\otimes\id_B,
\end{equation}
while an operator acting only on $B$ is
\begin{equation}
    B_B\equiv\id_A\otimes B.
\end{equation}
They commute:
\begin{equation}
    [A\otimes\id_B,\id_A\otimes B]=0,
    \label{eq:local-operators-commute}
\end{equation}
which is the algebraic expression of the fact that the two actions concern different tensor factors.

For a product state, the expectation value of a product observable factorizes,
\begin{align}
    \bra{\psi\phi}(A\otimes B)\ket{\psi\phi}
    &=\bra\psi A\ket\psi\,\bra\phi B\ket\phi.
    \label{eq:product-expectation-factorization}
\end{align}
A failure of this factorization for any pair of local observables rules out a product state.

\section{Local dynamics and the production of entanglement}
\index{Entanglement!generation by interactions}\index{Local unitary}%
The tensor-product structure has an immediate dynamical consequence. Suppose two systems evolve without interacting. Their Hamiltonian has the additive form
\begin{equation}
    H_{\mathrm{loc}}=H_A\otimes\id_B+\id_A\otimes H_B.
    \label{eq:local-hamiltonian}
\end{equation}
The two terms commute by Eq.~\eqref{eq:local-operators-commute}. Therefore
\begin{align}
    U_{\mathrm{loc}}(t)
    &=\e^{-\ii tH_{\mathrm{loc}}}\\
    &=\e^{-\ii t(H_A\otimes\id_B)}\e^{-\ii t(\id_A\otimes H_B)}\\
    &=\bigl(\e^{-\ii tH_A}\otimes\id_B\bigr)
      \bigl(\id_A\otimes \e^{-\ii tH_B}\bigr)\\
    &=U_A(t)\otimes U_B(t).
    \label{eq:local-unitary-factorization}
\end{align}
Consequently, an initially product state remains a product state:
\begin{equation}
    \ket\psi_A\ket\phi_B
    \longmapsto
    \bigl(U_A\ket\psi_A\bigr)\otimes
    \bigl(U_B\ket\phi_B\bigr).
    \label{eq:local-unitaries-preserve-product}
\end{equation}
Purely local closed-system dynamics can rotate the two factors, but it cannot create entanglement between them.

To generate entanglement from a product input one therefore needs a genuine coupling term,
\begin{equation}
    H=H_A\otimes\id_B+\id_A\otimes H_B+H_{\mathrm{int}},
\end{equation}
where $H_{\mathrm{int}}$ is not reducible to a sum of operators acting on only one subsystem. This statement has an important qualification: the presence of an interaction makes entanglement generation \emph{possible}, not inevitable. A product eigenstate of the full Hamiltonian, for example, only acquires a phase and remains a product state.

\subsection{Producing non-product two-qubit states}
Consider two qubits with interaction Hamiltonian
\begin{equation}
    H_{\mathrm{int}}=\epsilon\,X\otimes Y,
    \qquad \epsilon>0.
    \label{eq:XY-entangler-hamiltonian}
\end{equation}
This operator is Hermitian, and because $X^2=Y^2=\id$,
\begin{equation}
    (X\otimes Y)^2=\id\otimes\id.
\end{equation}
Its exponential can therefore be evaluated exactly by separating even and odd powers in the power series:
\begin{equation}
    U(t)=\e^{-\ii\epsilon t X\otimes Y}
    =\cos(\epsilon t)\,\id\otimes\id
    -\ii\sin(\epsilon t)\,X\otimes Y.
    \label{eq:XY-entangler-unitary}
\end{equation}
Starting from the product state $\ket{00}$ and using
\begin{equation}
    (X\otimes Y)\ket{00}
    =\ket1\otimes \ii\ket1
    =\ii\ket{11},
\end{equation}
we obtain
\begin{equation}
    U(t)\ket{00}
    =\cos(\epsilon t)\ket{00}
    +\sin(\epsilon t)\ket{11}.
    \label{eq:entangling-evolution}
\end{equation}
At the time
\begin{equation}
    t_\star=\frac{\uppi}{4\epsilon},
\end{equation}
this becomes exactly
\begin{equation}
    U(t_\star)\ket{00}
    =\frac{\ket{00}+\ket{11}}{\sqrt2}
    \equiv\ket{\Phi^+}.
    \label{eq:generate-Phi-plus}
\end{equation}
The coupling in Eq.~\eqref{eq:XY-entangler-hamiltonian} produces the conventional Bell state with a real positive relative phase.

At $t=t_\star$, the unitary in Eq.~\eqref{eq:XY-entangler-unitary} transforms a product input into an entangled state and therefore cannot factorize as in Eq.~\eqref{eq:local-unitary-factorization}. At $\epsilon t=\uppi/2$, it instead reduces to $-\ii X\otimes Y$, a product unitary up to a global phase.

\subsection{Why $\ket{\Phi^+}$ is not a product state}
Before introducing a general criterion, it is useful to prove this directly. Suppose, for contradiction, that
\begin{equation}
    \ket{\Phi^+}
    =(a\ket0+b\ket1)\otimes(c\ket0+d\ket1).
\end{equation}
Expanding the right-hand side gives
\begin{equation}
    ac\ket{00}+ad\ket{01}+bc\ket{10}+bd\ket{11}.
\end{equation}
Comparison with $\ket{\Phi^+}=(\ket{00}+\ket{11})/\sqrt2$ requires
\begin{equation}
    ac=\frac1{\sqrt2},\qquad
    bd=\frac1{\sqrt2},\qquad
    ad=0,\qquad
    bc=0.
    \label{eq:bell-factorization-contradiction}
\end{equation}
The first two equations imply that $a,b,c,d$ are all nonzero, while the last two require at least one factor in each product to vanish. This is impossible. Hence $\ket{\Phi^+}$ is not a product state.

\section{Bell states}
\index{Bell states}%
The four states
\begin{align}
    \ket{\Phi^{\pm}}&=\frac{\ket{00}\pm\ket{11}}{\sqrt2},\\
    \ket{\Psi^{\pm}}&=\frac{\ket{01}\pm\ket{10}}{\sqrt2}
    \label{eq:bell-states}
\end{align}
are called the Bell states. They form an orthonormal basis of the two-qubit Hilbert space. Normalization is immediate. Orthogonality follows because states with support on $\{\ket{00},\ket{11}\}$ are orthogonal to states with support on $\{\ket{01},\ket{10}\}$, while the relative plus and minus combinations within each pair satisfy, for example,
\begin{equation}
    \braket{\Phi^+|\Phi^-}
    =\frac12(1-1)=0.
\end{equation}
Since there are four orthonormal vectors in a four-dimensional Hilbert space, they form a basis.

All four Bell states are non-product states. One can repeat the contradiction in Eq.~\eqref{eq:bell-factorization-contradiction}, but the coefficient-matrix criterion of Sec.~\ref{sec:coefficient-rank-ch2} will prove this for all four at once.

The Bell basis also has a simple operator characterization. The commuting observables $X\otimes X$ and $Z\otimes Z$ have the Bell states as simultaneous eigenvectors:
\begin{center}
\begin{tabular}{c|cc}
 & $X\otimes X$ & $Z\otimes Z$ \\
\hline
$\ket{\Phi^+}$ & $+1$ & $+1$ \\
$\ket{\Phi^-}$ & $-1$ & $+1$ \\
$\ket{\Psi^+}$ & $+1$ & $-1$ \\
$\ket{\Psi^-}$ & $-1$ & $-1$
\end{tabular}
\end{center}
For instance,
\begin{equation}
    (X\otimes X)\ket{\Phi^+}=\ket{\Phi^+},
    \qquad
    (Z\otimes Z)\ket{\Phi^+}=\ket{\Phi^+}.
\end{equation}
The individual qubits do not possess corresponding sharp $X$ or $Z$ values; what is sharp is the joint parity encoded by the two-qubit operators. This distinction between local information and joint information will become quantitative once the reduced states are introduced.

The four Bell states are also related by one-qubit Pauli operations; for example $(\id\otimes Z)\ket{\Phi^+}=\ket{\Phi^-}$ and $(\id\otimes X)\ket{\Phi^+}=\ket{\Psi^+}$. Thus their differences include local basis and phase conventions, while their non-product structure is the same.

\section{The coefficient matrix and the rank criterion}
\index{Coefficient matrix}\index{Schmidt rank!rank criterion}%
    \label{sec:coefficient-rank-ch2}
Equation~\eqref{eq:generic-bipartite-state} associates a rectangular matrix $C$ with every bipartite pure state. This converts the question ``is the state a product?'' into an elementary linear-algebra question.

\begin{proposition}[Rank criterion for bipartite pure states]
    Let
    \begin{equation}
        \ket\Psi_{AB}=\sum_{i,\mu}C_{i\mu}\ket i_A\ket\mu_B.
    \end{equation}
    Then $\ket\Psi_{AB}$ is a product state if and only if $\rank C=1$.
\end{proposition}

\begin{proof}
    Suppose first that $\ket\Psi_{AB}=\ket\psi_A\otimes\ket\phi_B$, with
    \begin{equation}
        \ket\psi_A=\sum_i a_i\ket i_A,
        \qquad
        \ket\phi_B=\sum_\mu b_\mu\ket\mu_B.
    \end{equation}
    Then
    \begin{equation}
        C_{i\mu}=a_i b_\mu,
    \end{equation}
    so
    \begin{equation}
        C=\bm a\,\bm b^{\mathsf T}
    \end{equation}
    is an outer product of two nonzero vectors and therefore has rank one.

    Conversely, if $\rank C=1$, then all columns of $C$ are proportional to one nonzero column. Equivalently, there exist vectors $\bm a$ and $\bm b$ such that $C_{i\mu}=a_i b_\mu$. Substituting into the state expansion gives
    \begin{align}
        \ket\Psi_{AB}
        &=\sum_{i,\mu}a_i b_\mu\ket i_A\ket\mu_B\\
        &=\left(\sum_i a_i\ket i_A\right)
          \otimes
          \left(\sum_\mu b_\mu\ket\mu_B\right),
    \end{align}
    which is a product state.
\end{proof}

For two qubits,
\begin{equation}
    \ket\Psi=a\ket{00}+b\ket{01}+c\ket{10}+d\ket{11}
\end{equation}
corresponds to
\begin{equation}
    C=\begin{pmatrix}
        a&b\\
        c&d
    \end{pmatrix}.
    \label{eq:two-qubit-coeff-matrix}
\end{equation}
A nonzero $2\times2$ matrix has rank one exactly when its determinant vanishes. Hence
\begin{equation}
    \ket\Psi\text{ is a product state}
    \quad\Longleftrightarrow\quad
    ad-bc=0.
    \label{eq:determinant-product-criterion}
\end{equation}
This is often the fastest hand calculation for a two-qubit pure state.

\begin{example}[Bell state versus $\ket{++}$]
    For $\ket{\Phi^+}$,
    \begin{equation}
        C_{\Phi^+}=\frac1{\sqrt2}
        \begin{pmatrix}
            1&0\\
            0&1
        \end{pmatrix},
        \qquad
        \det C_{\Phi^+}=\frac12\neq0.
    \end{equation}
    Therefore $\rank C_{\Phi^+}=2$ and the state is entangled.

    By contrast,
    \begin{equation}
        \ket{++}=\frac12(\ket{00}+\ket{01}+\ket{10}+\ket{11})
    \end{equation}
    has
    \begin{equation}
        C_{++}=\frac12
        \begin{pmatrix}
            1&1\\
            1&1
        \end{pmatrix},
        \qquad
        \det C_{++}=0.
    \end{equation}
    Its four nonzero computational-basis amplitudes do not signal entanglement: the matrix has rank one because the amplitudes factorize as those of $\ket+\otimes\ket+$.
\end{example}

The rank criterion is basis independent under local changes of basis. Indeed, a change of basis on $A$ and $B$ multiplies $C$ on the left and right by invertible matrices, and such multiplications do not change its rank.

\section{Reduced states and the partial trace}
\index{Reduced state}\index{Partial trace}%
A bipartite state contains information about the whole system. What state should be assigned to subsystem $A$ if only measurements on $A$ are available? The answer must reproduce the expectation value of every local observable $A\otimes\id_B$.

For a pure state written as in Eq.~\eqref{eq:generic-bipartite-state},
\begin{align}
    \langle A\rangle
    &=\bra\Psi(A\otimes\id_B)\ket\Psi\\
    &=\sum_{i,j,\mu,\nu}
      C_{i\mu}C^*_{j\nu}
      \bra j A\ket i\braket{\nu|\mu}\\
    &=\sum_{i,j}\left(\sum_\mu C_{i\mu}C^*_{j\mu}\right)
      \bra j A\ket i.
    \label{eq:local-expectation-from-coefficients}
\end{align}
This has exactly the form $\Tr(A\rho_A)$ if we define
\begin{equation}
    \rho_A=\sum_{i,j}\left(\sum_\mu C_{i\mu}C^*_{j\mu}\right)\ketbra{i}{j}.
    \label{eq:reduced-state-coefficients}
\end{equation}
For a general, possibly mixed, joint state this construction is expressed by the partial trace.

\begin{definition}[Partial trace]
    Let $X_{AB}$ be an operator on $\mathcal H_A\otimes\mathcal H_B$, and let $\{\ket\mu_B\}$ be an orthonormal basis of $\mathcal H_B$. The partial trace over $B$ is
    \begin{equation}
        \Tr_B X_{AB}
        =\sum_\mu
        (\id_A\otimes\bra\mu_B)
        X_{AB}
        (\id_A\otimes\ket\mu_B).
        \label{eq:partial-trace-definition}
    \end{equation}
    For a density operator $\rho_{AB}$, the reduced state of $A$ is $\rho_A=\Tr_B\rho_{AB}$. Similarly, $\rho_B=\Tr_A\rho_{AB}$.
\end{definition}

For elementary outer products, the partial trace gives
\begin{equation}
    \Tr_B\!\left(
    \ketbra{i}{j}_A\otimes\ketbra{\mu}{\nu}_B
    \right)
    =\braket{\nu|\mu}\,\ketbra{i}{j}_A.
    \label{eq:partial-trace-dyads}
\end{equation}
Thus the $B$ indices must match in order for a term to survive. In matrix elements, if
\begin{equation}
    \rho_{AB}
    =\sum_{i,j,\mu,\nu}
    \rho_{i\mu,j\nu}
    \ketbra{i}{j}\otimes\ketbra{\mu}{\nu},
\end{equation}
then
\begin{equation}
    (\rho_A)_{ij}=\sum_\mu \rho_{i\mu,j\mu}.
    \label{eq:partial-trace-index-rule}
\end{equation}
This ``sum over the repeated subsystem index'' is often the most convenient computational rule. For a pure state with coefficient matrix $C$, the reduced matrices are $\rho_A=CC^\dagger$ and $\rho_B=(C^\dagger C)^T$.

\subsection{Physical meaning and basic properties}
The defining physical property of the reduced state is
\begin{equation}
    \Tr_A(A\rho_A)
    =\Tr_{AB}\!\left[(A\otimes\id_B)\rho_{AB}\right]
    \label{eq:partial-trace-operational}
\end{equation}
for every operator $A$ on $\mathcal H_A$. Equation~\eqref{eq:partial-trace-operational} says that $\rho_A$ contains exactly the information needed to predict every experiment performed only on subsystem $A$.

It also shows why the partial trace does not depend on the basis used in Eq.~\eqref{eq:partial-trace-definition}. The right-hand side of Eq.~\eqref{eq:partial-trace-operational} is basis independent, and there is a unique operator $\rho_A$ whose expectation values agree with it for all $A$.

The partial trace is linear and satisfies
\begin{align}
    \Tr_B(\alpha X+\beta Y)
    &=\alpha\Tr_B X+\beta\Tr_B Y,\\
    \Tr\!\left(\Tr_B X\right)&=\Tr X,\\
    \Tr_B\!\left[(M_A\otimes\id_B)X(N_A\otimes\id_B)\right]
    &=M_A(\Tr_B X)N_A.
    \label{eq:partial-trace-properties}
\end{align}
For a density operator, positivity is also preserved. Indeed, for any $\ket\phi_A$,
\begin{align}
    \bra\phi\rho_A\ket\phi
    &=\sum_\mu
      \bra{\phi,\mu}\rho_{AB}\ket{\phi,\mu}\ge0.
\end{align}
Moreover, $\Tr\rho_A=\Tr\rho_{AB}=1$. Hence the reduced operator is itself a valid density operator.

\subsection{Examples}
\begin{example}[Product states remain pure locally]
    Let
    \begin{equation}
        \rho_{AB}=\proj\psi_A\otimes\proj\phi_B.
    \end{equation}
    Then
    \begin{align}
        \rho_A
        &=\Tr_B(\proj\psi_A\otimes\proj\phi_B)\\
        &=\proj\psi_A\,\Tr(\proj\phi_B)\\
        &=\proj\psi_A.
    \end{align}
    Thus a pure product state has pure marginal states. More generally,
    \begin{equation}
        \Tr_B(\rho_A\otimes\rho_B)=\rho_A\Tr\rho_B=\rho_A.
    \end{equation}
\end{example}

\begin{example}[Bell state: pure globally, maximally mixed locally]
    For $\ket{\Phi^+}$,
    \begin{equation}
        \proj{\Phi^+}
        =\frac12\left(
        \ketbra{00}{00}
        +\ketbra{00}{11}
        +\ketbra{11}{00}
        +\ketbra{11}{11}
        \right).
    \end{equation}
    Using Eq.~\eqref{eq:partial-trace-dyads}, the cross terms vanish under $\Tr_B$ because $\braket{1|0}=\braket{0|1}=0$, while the diagonal terms survive. Therefore
    \begin{equation}
        \rho_A=\Tr_B\proj{\Phi^+}
        =\frac12\proj0+\frac12\proj1
        =\frac{\id_A}{2}.
        \label{eq:bell-maximally-mixed-marginal}
    \end{equation}
    The same calculation gives $\rho_B=\id_B/2$.
\end{example}

This result sharpens the earlier Bell-state discussion. Every one-qubit Pauli expectation vanishes,
\begin{equation}
    \langle X_A\rangle
    =\langle Y_A\rangle
    =\langle Z_A\rangle=0,
\end{equation}
and similarly for $B$, because the local state is maximally mixed. Nevertheless, joint observables can be perfectly sharp; for instance,
\begin{equation}
    \bra{\Phi^+}X\otimes X\ket{\Phi^+}=1.
\end{equation}
The information has not disappeared from the global state. It resides in correlations that are invisible to either subsystem by itself.

\begin{example}[A partially entangled pure state]
    Consider
    \begin{equation}
        \ket\psi=\frac{\sqrt3}{2}\ket{00}+\frac12\ket{11}.
        \label{eq:partially-entangled-example}
    \end{equation}
    Direct partial tracing gives
    \begin{equation}
        \rho_A=\rho_B=\frac34\proj0+\frac14\proj1.
        \label{eq:partially-entangled-marginal}
    \end{equation}
    The marginals are mixed, but not maximally mixed.
\end{example}

The examples suggest a general theorem: for a globally pure bipartite state, the local states are pure exactly in the product case. We will prove this after deriving the Schmidt decomposition.

\section{Schmidt decomposition}
\index{Schmidt decomposition}%
The coefficient matrix, partial trace, and entanglement of a bipartite pure state are unified by one linear-algebra result: the singular-value decomposition.

\begin{theorem}[Singular-value decomposition]
    Let $C\in\C^{m\times n}$ be an arbitrary complex matrix of rank $r$. Then there exist unitary matrices $U\in\C^{m\times m}$ and $V\in\C^{n\times n}$ and an $m\times n$ diagonal rectangular matrix $\Sigma$ such that
    \begin{equation}
        C=U\Sigma V^\dagger.
        \label{eq:SVD}
    \end{equation}
    The nonzero diagonal entries of $\Sigma$ can be chosen as real numbers
    \begin{equation}
        \sigma_1\ge\sigma_2\ge\cdots\ge\sigma_r>0,
    \end{equation}
    called the singular values of $C$. Their squares are the nonzero eigenvalues of both $CC^\dagger$ and $C^\dagger C$. In particular, the number of nonzero singular values equals $\rank C$.
\end{theorem}

The singular values are uniquely determined by $C$, although the corresponding singular vectors are not unique inside degenerate singular-value subspaces. A proof is given in Sec.~\ref{sec:svd-proof-ch2}. For the physics of the present chapter, the main point is that any coefficient matrix can be diagonalized by independent unitary changes of basis on its row and column spaces.

\subsection[Proof of the singular-value decomposition]{Proof of the singular-value decomposition}
\index{Singular-value decomposition (SVD)!proof}%
    \label{sec:svd-proof-ch2}
Let $C\in\C^{m\times n}$. The matrix $C^\dagger C$ is Hermitian and positive semidefinite because
\begin{equation}
    \bm x^\dagger C^\dagger C\bm x=\norm{C\bm x}^2\ge0.
\end{equation}
The spectral theorem therefore provides an orthonormal basis $\{\bm v_k\}$ satisfying
\begin{equation}
    C^\dagger C\bm v_k=\sigma_k^2\bm v_k,
    \qquad \sigma_k\ge0.
\end{equation}
For every $\sigma_k>0$, define $\bm u_k=C\bm v_k/\sigma_k$. Then
\begin{equation}
    \bm u_j^\dagger\bm u_k
    =\frac{\bm v_j^\dagger C^\dagger C\bm v_k}{\sigma_j\sigma_k}
    =\delta_{jk},
\end{equation}
so the $\bm u_k$ are orthonormal. Complete them to an orthonormal basis of $\C^m$, form unitary matrices $U$ and $V$ from the vectors $\bm u_k$ and $\bm v_k$, and place the $\sigma_k$ on the diagonal of a rectangular matrix $\Sigma$. The relations $C\bm v_k=\sigma_k\bm u_k$ then give
\begin{equation}
    CV=U\Sigma,
    \qquad
    C=U\Sigma V^\dagger.
\end{equation}
The number of positive $\sigma_k^2$ is $\rank(C^\dagger C)=\rank C$, completing the proof.

\subsection[Schmidt decomposition of a bipartite state]{Schmidt decomposition of a bipartite state}
\index{Schmidt decomposition!construction}%

\begin{theorem}[Schmidt decomposition]
    Let $\ket\Psi_{AB}$ be a normalized pure state in the finite-dimensional Hilbert space $\mathcal H_A\otimes\mathcal H_B$. Then there exist orthonormal sets $\{\ket{u_k}_A\}_{k=1}^r$ and $\{\ket{v_k}_B\}_{k=1}^r$ and positive numbers $\lambda_k$ such that
    \begin{equation}
        \ket\Psi_{AB}
        =\sum_{k=1}^r\sqrt{\lambda_k}\,
        \ket{u_k}_A\ket{v_k}_B,
        \qquad
        \lambda_k>0,
        \qquad
        \sum_{k=1}^r\lambda_k=1.
        \label{eq:schmidt-decomposition}
    \end{equation}
    The integer $r$ is the Schmidt rank. The numbers $\sqrt{\lambda_k}$ are the Schmidt coefficients, while the probabilities $\lambda_k$ are the nonzero eigenvalues of the reduced density operators.
\end{theorem}

\begin{proof}
    Expand the state in arbitrary product bases,
    \begin{equation}
        \ket\Psi=\sum_{i,\mu}C_{i\mu}\ket i_A\ket\mu_B.
    \end{equation}
    Apply the SVD $C=U\Sigma V^\dagger$. If the nonzero singular values are $\sigma_k$, then
    \begin{equation}
        C_{i\mu}=\sum_{k=1}^r U_{ik}\sigma_k V^*_{\mu k}.
    \end{equation}
    Define
    \begin{equation}
        \ket{u_k}_A=\sum_i U_{ik}\ket i_A,
        \qquad
        \ket{v_k}_B=\sum_\mu V^*_{\mu k}\ket\mu_B.
    \end{equation}
    Unitarity of $U$ and $V$ makes both sets orthonormal, and substitution gives
    \begin{equation}
        \ket\Psi=\sum_{k=1}^r\sigma_k\ket{u_k}_A\ket{v_k}_B.
    \end{equation}
    Normalization implies $\sum_k\sigma_k^2=1$. Setting $\lambda_k=\sigma_k^2$ yields Eq.~\eqref{eq:schmidt-decomposition}.
\end{proof}

The Schmidt decomposition is the SVD of the coefficient matrix expressed in local orthonormal bases. Since transposition preserves eigenvalues, the squared singular values of $C$ are the nonzero eigenvalues of both $\rho_A$ and $\rho_B$.

The Schmidt decomposition is much more than a convenient change of basis. A generic state initially contains a double sum over product-basis labels; in the Schmidt bases only paired labels remain. The remaining list of Schmidt probabilities $\{\lambda_k\}$ characterizes the bipartite pure state up to local unitaries.

The coefficient-matrix criterion then gives
\begin{equation}
    r=\rank C.
    \label{eq:schmidt-rank-matrix-rank}
\end{equation}
Hence a pure state is a product state if and only if its Schmidt rank is one.

\subsection{Reduced states and the entanglement spectrum}
\index{Entanglement spectrum}\index{Schmidt coefficients}%
Starting from Eq.~\eqref{eq:schmidt-decomposition},
\begin{align}
    \rho_{AB}
    &=\proj\Psi\\
    &=\sum_{k,\ell}\sqrt{\lambda_k\lambda_\ell}
      \ketbra{u_k}{u_\ell}_A\otimes
      \ketbra{v_k}{v_\ell}_B.
\end{align}
Tracing over $B$ gives
\begin{align}
    \rho_A
    &=\sum_{k,\ell}\sqrt{\lambda_k\lambda_\ell}
      \ketbra{u_k}{u_\ell}
      \braket{v_\ell|v_k}\\
    &=\sum_k\lambda_k\proj{u_k}.
    \label{eq:schmidt-rhoA}
\end{align}
Similarly,
\begin{equation}
    \rho_B=\sum_k\lambda_k\proj{v_k}.
    \label{eq:schmidt-rhoB}
\end{equation}
Therefore $\rho_A$ and $\rho_B$ have the same nonzero eigenvalues, including multiplicities. Their ranks are both equal to the Schmidt rank.

The set of nonzero numbers $\{\lambda_k\}$ is commonly called the \emph{entanglement spectrum} of the pure state across the bipartition $A|B$. In some many-body literature the phrase instead refers to the associated ``entanglement energies''
\begin{equation}
    \xi_k=-\log\lambda_k.
    \label{eq:entanglement-energies-ch2}
\end{equation}
Both conventions contain exactly the same information; in these notes the eigenvalues $\lambda_k$ will be the primary object unless stated otherwise.

Several important statements now follow with almost no additional work.

\begin{corollary}[Pure marginals and product states]
    For a bipartite pure state $\ket\Psi_{AB}$, the following are equivalent:
    \begin{enumerate}
        \item $\ket\Psi_{AB}$ is a product state;
        \item the Schmidt rank is one;
        \item $\rho_A$ is pure;
        \item $\rho_B$ is pure.
    \end{enumerate}
\end{corollary}

\begin{proof}
    A product state has Schmidt rank one. Conversely, Schmidt rank one makes Eq.~\eqref{eq:schmidt-decomposition} a single product term. From Eqs.~\eqref{eq:schmidt-rhoA} and~\eqref{eq:schmidt-rhoB}, a reduced state is pure exactly when its spectrum contains one eigenvalue equal to one and no other nonzero eigenvalue, which is again the condition $r=1$.
\end{proof}

The corresponding purities are
\begin{equation}
    \Tr(\rho_A^2)=\Tr(\rho_B^2)=\sum_k\lambda_k^2.
    \label{eq:reduced-purity-schmidt}
\end{equation}
For a product state this equals one. If at least two Schmidt values are nonzero, the sum is strictly smaller than one, so both marginals are mixed.

A maximally entangled pure state of two equally large $d$-dimensional subsystems has a flat Schmidt spectrum,
\begin{equation}
    \lambda_k=\frac1d,
    \qquad k=1,\ldots,d,
\end{equation}
and therefore
\begin{equation}
    \rho_A=\frac{\id_A}{d},
    \qquad
    \rho_B=\frac{\id_B}{d}.
\end{equation}
For two qubits, every Bell state has $\lambda_1=\lambda_2=1/2$, so Eq.~\eqref{eq:bell-maximally-mixed-marginal} is not a special accident of $\ket{\Phi^+}$ but a property of the entire Bell basis.

\subsection{Entanglement entropy for pure states}
\index{Entanglement entropy!pure states}%
The von Neumann entropy introduced in Eq.~\eqref{eq:vn-entropy-ch1} provides a natural scalar summary of the Schmidt spectrum. For a bipartite pure state we define
\begin{equation}
    E(\ket\Psi_{AB})
    \equiv S(\rho_A)=S(\rho_B)
    =-\sum_k\lambda_k\log\lambda_k.
    \label{eq:pure-entanglement-entropy}
\end{equation}
The equality $S(\rho_A)=S(\rho_B)$ follows because the two reduced states have the same nonzero spectrum.

For a product state, the spectrum is $\{1\}$ and therefore
\begin{equation}
    E=0.
\end{equation}
For a Bell state,
\begin{equation}
    \{\lambda_1,\lambda_2\}=\left\{\frac12,\frac12\right\},
    \qquad
    E=1.
\end{equation}
For the partially entangled state in Eq.~\eqref{eq:partially-entangled-example},
\begin{equation}
    \{\lambda_1,\lambda_2\}=\left\{\frac34,\frac14\right\},
\end{equation}
so
\begin{equation}
    E=-\frac34\log\frac34-\frac14\log\frac14
    \simeq0.811.
\end{equation}
A product state has a pure marginal and zero entropy, a Bell state has a maximally mixed marginal and one bit of entropy, and an intermediate Schmidt spectrum gives an intermediate value.

At this stage, Eq.~\eqref{eq:pure-entanglement-entropy} should be understood as a property of bipartite \emph{pure} states. Extending entanglement quantification to mixed global states requires additional ideas and is developed in Chapter~\ref{chap:mixed-state-entanglement}.

\section{Purification}
\index{Purification}%
The partial trace starts from a larger state and produces a reduced one. Purification asks the inverse question: given a mixed state $\rho_A$, can it arise as the reduced state of a pure state on a larger Hilbert space? In finite dimension the answer is always yes.

\begin{theorem}[Purification]
    Let $\rho_A$ be a density operator with spectral decomposition
    \begin{equation}
        \rho_A=\sum_{k=1}^r\lambda_k\proj{u_k}_A,
        \qquad
        \lambda_k>0,
        \qquad
        \sum_{k=1}^r\lambda_k=1,
        \label{eq:rho-spectral-purification}
    \end{equation}
    where $r=\rank\rho_A$. Introduce an auxiliary reference system $R$ containing an orthonormal set $\{\ket{k}_R\}_{k=1}^r$. Then
    \begin{equation}
        \ket\Psi_{AR}
        =\sum_{k=1}^r\sqrt{\lambda_k}\,
        \ket{u_k}_A\ket{k}_R
        \label{eq:canonical-purification}
    \end{equation}
    is a pure state satisfying
    \begin{equation}
        \Tr_R\proj\Psi_{AR}=\rho_A.
    \end{equation}
\end{theorem}

\begin{proof}
    Expanding the projector gives
    \begin{equation}
        \proj\Psi_{AR}
        =\sum_{k,\ell}\sqrt{\lambda_k\lambda_\ell}
        \ketbra{u_k}{u_\ell}_A\otimes\ketbra{k}{\ell}_R.
    \end{equation}
    Taking the partial trace over $R$ removes the off-diagonal terms:
    \begin{align}
        \Tr_R\proj\Psi_{AR}
        &=\sum_{k,\ell}\sqrt{\lambda_k\lambda_\ell}
        \ketbra{u_k}{u_\ell}\braket{\ell|k}\\
        &=\sum_k\lambda_k\proj{u_k}=\rho_A.
    \end{align}
\end{proof}

The construction is essentially the Schmidt decomposition read backwards. The eigenvectors of $\rho_A$ become Schmidt vectors on $A$, the square roots of its eigenvalues become Schmidt coefficients, and an orthonormal set of reference states is introduced to carry the matching labels.

The smallest possible dimension of the purifying system is $r=\rank\rho_A$. The construction of Eq.~\eqref{eq:canonical-purification} shows that $r$ dimensions are sufficient. They are also necessary: any purification has Schmidt rank equal to the rank of its reduced state, and the Schmidt rank cannot exceed the dimension of $R$.

\begin{example}[Purifying the maximally mixed qubit]
    For
    \begin{equation}
        \rho_A=\frac{\id_A}{2}
        =\frac12\proj0+\frac12\proj1,
    \end{equation}
    a purification is
    \begin{equation}
        \ket\Psi_{AR}
        =\frac{\ket{00}+\ket{11}}{\sqrt2}
        =\ket{\Phi^+}_{AR}.
    \end{equation}
    Thus the maximally mixed state of a single qubit may be the local shadow of a perfectly pure two-qubit state.
\end{example}

A pure state $\rho_A=\proj\psi$ needs no genuinely larger quantum structure: its rank is one, and a purification is simply $\ket\psi_A\otimes\ket r_R$ for any normalized reference state $\ket r_R$. By contrast, if $\rho_A$ is mixed, every purification has Schmidt rank larger than one and is therefore entangled across $A|R$.

\subsection{Purification is not unique}
\index{Purification!unitary freedom}%
The reference system introduced in Eq.~\eqref{eq:canonical-purification} is not part of the specification of $\rho_A$, so one should not expect its state to be unique. For example, if $U_R$ is unitary, then
\begin{equation}
    \ket{\Psi'_{AR}}
    =(\id_A\otimes U_R)\ket{\Psi_{AR}}
    \label{eq:purification-unitary-freedom-simple}
\end{equation}
is another purification of the same state, because
\begin{equation}
    \Tr_R\!\left[(\id\otimes U_R)\proj\Psi(\id\otimes U_R^\dagger)\right]
    =\Tr_R\proj\Psi.
    \label{eq:partial-trace-unitary-invariance}
\end{equation}
In fact, for purifications on the same sufficiently large reference space, this is the only freedom.

\begin{proposition}[Unitary freedom of purification]
    Let $\ket\Psi_{AR}$ and $\ket\Phi_{AR}$ be two purifications of the same density operator $\rho_A$ on the same reference Hilbert space $\mathcal H_R$. Then there exists a unitary $U_R$ such that
    \begin{equation}
        \ket\Psi_{AR}
        =(\id_A\otimes U_R)\ket\Phi_{AR}.
        \label{eq:purification-unitary-freedom}
    \end{equation}
\end{proposition}

\begin{proof}
    Let
    \begin{equation}
        \rho_A=\sum_{k=1}^r\lambda_k\proj{u_k}
    \end{equation}
    on its support. For the first purification define
    \begin{equation}
        \ket{w_k}_R
        =\frac{1}{\sqrt{\lambda_k}}
        (\bra{u_k}_A\otimes\id_R)\ket\Psi_{AR}.
    \end{equation}
    Since tracing over $R$ gives $\rho_A$,
    \begin{align}
        \braket{w_\ell|w_k}
        &=\frac{\bra{u_k}\rho_A\ket{u_\ell}}
        {\sqrt{\lambda_k\lambda_\ell}}
        =\delta_{k\ell}.
    \end{align}
    Hence
    \begin{equation}
        \ket\Psi_{AR}
        =\sum_k\sqrt{\lambda_k}\ket{u_k}_A\ket{w_k}_R.
    \end{equation}
    Repeating the construction for $\ket\Phi_{AR}$ gives another orthonormal set $\{\ket{z_k}_R\}$ with
    \begin{equation}
        \ket\Phi_{AR}
        =\sum_k\sqrt{\lambda_k}\ket{u_k}_A\ket{z_k}_R.
    \end{equation}
    Any two orthonormal sets of the same size can be extended to orthonormal bases of $\mathcal H_R$. There is therefore a unitary $U_R$ satisfying $U_R\ket{z_k}=\ket{w_k}$ for every $k$, which gives Eq.~\eqref{eq:purification-unitary-freedom}.
\end{proof}

If two purifications use reference spaces of different dimensions, the same statement holds with an isometry between the relevant support subspaces; after adding unused reference dimensions, it may again be expressed as a unitary freedom. A mixed state fixes the local predictions on $A$, but it does not identify a unique larger pure state or a unique inaccessible reference system.

\section{Conclusions}
Independent preparations in distant laboratories are represented by product states, and the tensor-product inner product reproduces the expected factorization of their probabilities. The same tensor-product space also contains coherent superpositions that cannot be factorized. Local Hamiltonians generate unitaries of the form $U_A\otimes U_B$ and preserve product structure, whereas genuine interactions can create entanglement; the two-qubit example in this chapter produces $\ket{\Phi^+}$ exactly from $\ket{00}$.

For bipartite pure states, several viewpoints are equivalent: product structure means coefficient-matrix rank one, Schmidt rank one, and pure reduced states. Bell states instead have rank two, maximally mixed one-qubit marginals, and a flat Schmidt spectrum. The partial trace supplies the correct local state, the Schmidt decomposition organizes the correlations, and the reduced-state entropy summarizes them. Purification reverses the reduction procedure: every mixed state is the marginal of a larger pure state, with a unitary freedom on the reference system. The next chapter will use these tools to describe measurements, ancillary systems, and state updates.

\chapterguide{
\item Understand why the tensor product describes both independent preparations and non-product superpositions.
\item Be able to manipulate tensor products of vectors and operators, and distinguish local Hamiltonians from interaction terms.
\item Know the equivalent pure-state criteria based on coefficient-matrix rank, Schmidt rank, and purity of the marginals.
\item Be able to compute partial traces, Schmidt spectra, pure-state entanglement entropies, and purifications.
}{
\item Why can $H_A\otimes\id+\id\otimes H_B$ never entangle an initially product pure state?
\item Why do $\rho_A$ and $\rho_B$ have the same nonzero spectrum for a globally pure state?
\item \par If a density operator has rank $r$, why must a purifying reference have dimension at least $r$? What freedom remains when two purifications use the same reference space?
}{
\item \par For $H=\epsilon X\otimes Y$ with $\epsilon\ne0$, compare evolution from $\ket{00}$ with evolution from $\ket{+}\otimes\ket0$. Determine the Schmidt ranks as functions of time and explain why an interaction need not entangle every product input.
\item \par Decide whether $\ket\chi=(\ket{00}+\ket{01}+\ket{10})/\sqrt3$ is a product state using $\det C$. Compute the reduced density matrix, its eigenvalues, and the entanglement entropy.
\item \par Construct a minimal purification of $\rho=\tfrac34\proj0+\tfrac14\proj1$. Apply a Hadamard transformation to the purifying qubit and verify that the marginal is unchanged. Compare the ensembles obtained by measuring that qubit in the computational basis before and after the transformation.
}

\chapter[Quantum Measurements]{Quantum Measurements}
\label{chap:quantum-measurements}

\section{Introduction}
\index{POVMs|see{POVM}}%
The preceding chapters describe quantum states and the correlations of composite systems. We now ask how a measurement converts predictions into an experimental record and changes the measured state. Keeping the outcome, forgetting it, and never performing the measurement are different physical situations.

We shall separate outcome statistics from state updates, realize generalized measurements with an ancillary apparatus, and investigate why distinct preparations need not be perfectly distinguishable. Minimum-error discrimination, unambiguous identification, and accessible information will express different aspects of this limitation.

\section{Projective measurements and the measurement record}
\index{Projective measurement}\index{Measurement record}%
\subsection{Selective measurements}
\index{Selective measurement}%
Let $A=\sum_m a_mP_m$ be the spectral decomposition of an observable, with orthogonal projectors $P_mP_n=\delta_{mn}P_m$ and $\sum_mP_m=\id$. The Born rule already gives
\begin{equation}
 p(m)=\Tr(P_m\rho).
 \label{eq:projectiveprob}
\end{equation}
An \emph{ideal projective measurement}, with outcome $m$ retained, has the conditional state
\begin{equation}
 \rho_m=\frac{P_m\rho P_m}{p(m)}.
 \label{eq:luders}
\end{equation}
This is the L\"uders rule~\cite{luders2006}. The denominator follows because $\Tr(P_m\rho P_m)=\Tr(P_m\rho)$; conditioning is defined only for outcomes with nonzero probability. For a pure input the rule reduces to $\ket{\psi_m}=P_m\ket\psi/\sqrt{p(m)}$.

A \emph{selective} measurement describes the subensemble associated with a particular outcome, which occurs with probability $p(m)$. Preparing many identical systems and retaining only the runs with a specified result is \emph{postselection}; its success probability is part of the description of the procedure.

The ideal measurement is repeatable. With no intervening evolution, the probability of outcome $n$ in a second measurement is
\begin{equation}
 \Tr(P_n\rho_m)=\frac{\Tr(P_nP_m\rho P_m)}{p(m)}=\delta_{nm}.
\end{equation}
A degenerate outcome determines a subspace, not a unique state: coherences within that subspace survive. Measuring a finer basis and then forgetting which basis vector was found need not implement the same state change.

The state update depends on the physical implementation of the measurement. For example, a photon detector may identify an occupied mode by absorbing the photon; a second detection then finds vacuum.

\subsection{Nonselective measurements: forgetting is not undoing}
\index{Nonselective measurement}%
If the measurement is performed but the result is unavailable, predictions must be averaged over its possible values:
\begin{equation}
 \rho'=\sum_m p(m)\rho_m=\sum_mP_m\rho P_m.
 \label{eq:nonselectiveprojective}
\end{equation}
No further normalization is needed: $\Tr\rho'=\sum_mp(m)=1$. In the decomposition $\rho=\sum_{mn}P_m\rho P_n$, the terms with $m\ne n$ disappear. These are the coherences between different outcome subspaces.

For example, a computational-basis measurement on $\ket\psi=\cos\theta\ket0+\sin\theta\ket1$ gives
\begin{equation}
 \rho=\begin{pmatrix}\cos^2\theta&\sin\theta\cos\theta\\
 \sin\theta\cos\theta&\sin^2\theta\end{pmatrix}
 \quad\longmapsto\quad
 \rho'=\begin{pmatrix}\cos^2\theta&0\\0&\sin^2\theta\end{pmatrix}.
\end{equation}
The original and final states give the same $Z$ statistics, but different $X$ statistics: $\langle X\rangle$ changes from $\sin2\theta$ to zero. Discarding the result therefore does not restore the input state. For $\theta=\uppi/4$, an initially pure $\ket+$ becomes $\id/2$.

The subsystem description of Eq.~\eqref{eq:partial-trace-definition} explains this loss of coherence. An ideal apparatus can correlate orthogonal pointer states with the outcomes through
\begin{equation}
 \ket\psi\ket0_A\longmapsto\sum_m P_m\ket\psi\ket m_A.
 \label{eq:projective-pointer}
\end{equation}
The map preserves inner products because $\sum_mP_m=\id$, and can be extended to a unitary on system and apparatus. Tracing out the pointer gives Eq.~\eqref{eq:nonselectiveprojective}; conditioning on a pointer reading gives Eq.~\eqref{eq:luders}. Thus the two descriptions correspond to different access to the same record. This model accounts for the correlations and the state updates using the Born rule for the pointer; it does not derive the occurrence of an individual outcome from unitary evolution alone.

\section{Generalized measurements and POVMs}
\index{POVM}\index{Quantum measurement!generalized}%
\subsection{Probabilities and backaction are different data}
\index{Quantum instrument}\index{Measurement backaction}%
A more general apparatus is described, in the simplest resolved-outcome case, by measurement operators $M_m$ satisfying
\begin{equation}
 \sum_m M_m^\dagger M_m=\id.
 \label{eq:measurementoperators}
\end{equation}
Its probabilities and conditional states are
\begin{align}
 p(m)&=\Tr(M_m\rho M_m^\dagger),\label{eq:generalprob}\\
 \rho_m&=\frac{M_m\rho M_m^\dagger}{p(m)}.\label{eq:generalupdate}
\end{align}
Positivity of the numerator follows from positivity of $\rho$, and its trace is $p(m)$. The normalized conditional state is defined for $p(m)>0$. Equation~\eqref{eq:measurementoperators} guarantees that the probabilities sum to one for every input state. Forgetting the outcome gives $\rho'=\sum_mM_m\rho M_m^\dagger$.

Define the \emph{effects}
\begin{equation}
 E_m=M_m^\dagger M_m,\qquad E_m\geq0,\qquad \sum_mE_m=\id.
\end{equation}
A collection with these properties is a positive-operator-valued measure, or \emph{POVM}. In our discrete setting, it is simply a list of positive operators resolving the identity. Cyclicity of the trace gives
\begin{equation}
 p(m)=\Tr(E_m\rho).
 \label{eq:povmprob}
\end{equation}
Each effect satisfies $0\leq E_m\leq\id$, since $\id-E_m$ is a sum of positive effects. Unlike projectors, effects need not be idempotent or mutually orthogonal. A qubit POVM may have three or more nonzero outcomes.

A POVM specifies what we learn from the outcome statistics, but not what happens to the measured system. For instance, consider
\begin{equation}
 M_0=\ket0\bra0,\quad M_1=\ket1\bra1,
 \qquad
 N_0=\ket1\bra0,\quad N_1=\ket0\bra1.
\end{equation}
Both implementations have $E_0=\ket0\bra0$ and $E_1=\ket1\bra1$. The first leaves the detected basis state unchanged; the second flips it. Thus the same probabilities can accompany different subsequent predictions. More generally, $M_m=\sqrt{E_m}$ is one possible implementation, while $M_m=U_m\sqrt{E_m}$ with outcome-dependent unitaries gives the same effects.

Sometimes the apparatus records only $m$ while additional alternatives $\alpha$ remain unresolved. Then the appropriate update is
\begin{equation}
 \mathcal I_m(\rho)=\sum_\alpha M_{m\alpha}\rho M_{m\alpha}^\dagger,
 \qquad E_m=\sum_\alpha M_{m\alpha}^\dagger M_{m\alpha}.
 \label{eq:instrument}
\end{equation}
Here $p(m)=\Tr\mathcal I_m(\rho)$ and $\rho_m=\mathcal I_m(\rho)/p(m)$ for $p(m)>0$. The sum $\sum_m\mathcal I_m$ preserves the trace when $\sum_m E_m=\id$. The collection of maps $\mathcal I_m$ is called a \emph{measurement instrument}. The maps $\mathcal I_m(\rho)=P_m\rho P_m$ for the ideal projective measurement of Eq.~\eqref{eq:luders} define the L\"uders instrument. When information remains unobserved, the conditional state can be mixed even for a pure input. The single-operator formulas apply when that additional uncertainty is absent.

\subsection{A tunable qubit measurement}
\index{POVM!qubit example}%
Consider the two effects
\begin{equation}
 E_\pm=\frac12(\id\pm\eta Z),\qquad 0\leq\eta\leq1.
 \label{eq:unsharp-effects}
\end{equation}
Their eigenvalues are $(1\pm\eta)/2$, so they form a valid POVM. For a state with Bloch component $r_z$, $p(\pm)=(1\pm\eta r_z)/2$. In particular, the state used above gives $p(\pm)=(1\pm\eta\cos2\theta)/2$.

At $\eta=1$ the outcome identifies the $Z$ eigenstate perfectly; at $\eta=0$ it is a fair random bit independent of the input. Between these limits, the outcome is a noisy indication of $Z$. With $a=\sqrt{(1+\eta)/2}$ and $b=\sqrt{(1-\eta)/2}$, the square-root implementation is
\begin{equation}
 M_+=\begin{pmatrix}a&0\\0&b\end{pmatrix},\qquad
 M_-=\begin{pmatrix}b&0\\0&a\end{pmatrix}.
\end{equation}
It multiplies the two input amplitudes by different factors; normalization then favors the component compatible with the result. For example, outcome $+$ on $\ket+$ produces the normalized state $a\ket0+b\ket1$ with probability $1/2$.

If the result is forgotten, direct multiplication gives
\begin{equation}
 \begin{pmatrix}\rho_{00}&\rho_{01}\\\rho_{10}&\rho_{11}\end{pmatrix}
 \longmapsto
 \begin{pmatrix}\rho_{00}&\sqrt{1-\eta^2}\,\rho_{01}\\
 \sqrt{1-\eta^2}\,\rho_{10}&\rho_{11}\end{pmatrix}.
 \label{eq:unsharp-dephasing}
\end{equation}
For this implementation, increasing the information in the record increases the suppression of coherence. This relation is not fixed by the POVM alone. Measuring $Z$ projectively and then randomly flipping the reported sign with probability $(1-\eta)/2$ gives the same effects, but removes all $Z$ coherence even at $\eta=0$. A noisy record can hide a strongly disturbing measurement.

\section{An apparatus realization: Naimark's theorem}
\index{Naimark dilation}%
A POVM is more general than a projective measurement on the original system, yet it requires no new measurement postulate on an enlarged system. \emph{Naimark's theorem} states that every POVM can be realized as a projective measurement after embedding the system into a larger Hilbert space~\cite{neumark1943,nielsen:quantum-computation}. For finite-dimensional systems and finite outcome sets, an apparatus can be constructed as follows.

Prepare an ancillary system in a fixed state $\ket0_A$, apply a joint unitary $U$, and measure the ancilla in an orthonormal basis $\{\ket m_A\}$. Define a system operator by taking the corresponding matrix element of $U$:
\begin{equation}
 M_m={}_A\!\bra m U\ket0_A.
 \label{eq:ancilla-measurement-operator}
\end{equation}
For a pure input, the joint state is $\sum_m(M_m\ket\psi)\ket m_A$. The probability of pointer result $m$ is $\|M_m\ket\psi\|^2$, and the remaining system state is proportional to $M_m\ket\psi$. The mixed-state formulas follow by linearity. Moreover,
\begin{equation}
 \sum_m M_m^\dagger M_m
 ={}_A\!\bra0 U^\dagger
 \left(\id\otimes\sum_m\ket m\bra m\right)U\ket0_A=\id.
\end{equation}
Thus every such apparatus generates a POVM.

\begin{figure}[tb]
\centering
\begin{tikzpicture}[>=stealth,thick,font=\small]
\draw[->] (0,1.1)--(2.2,1.1); \node[left] at (0,1.1) {$\rho$};
\draw[->] (0,-.2)--(2.2,-.2); \node[left] at (0,-.2) {$\ket0_A$};
\draw[rounded corners,fill=blue!7] (2.2,-.65) rectangle (3.4,1.55);
\node at (2.8,.45) {$U$};
\draw[->] (3.4,1.1)--(7.4,1.1); \node[right] at (7.4,1.1) {$\rho_m$};
\draw[->] (3.4,-.2)--(4.5,-.2);
\draw[rounded corners,fill=orange!10] (4.5,-.65) rectangle (6.6,.25);
\node[align=center] at (5.55,-.2) {pointer\\readout};
\draw[->] (6.6,-.2)--(7.4,-.2); \node[right] at (7.4,-.2) {$m$};
\node at (4.8,-1.1) {$p(m)=\Tr(E_m\rho)$};
\end{tikzpicture}
\caption{A generalized measurement as a physical interaction followed by a projective pointer measurement. The record $m$ determines the conditional system state; forgetting it gives the average state. The effects describe the record probabilities, while the interaction determines the backaction.}
\label{fig:naimark}
\end{figure}
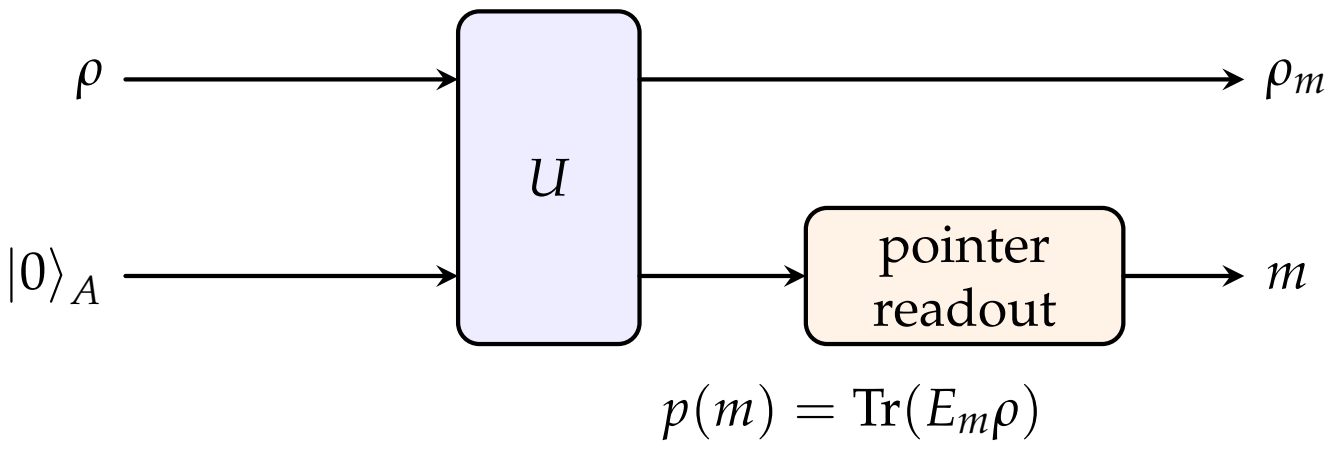

Conversely, given arbitrary effects $E_m$, choose $M_m=\sqrt{E_m}$ and define
\begin{equation}
 V\ket\psi=\sum_m\sqrt{E_m}\ket\psi\otimes\ket m_A.
 \label{eq:naimark-isometry}
\end{equation}
For any two system vectors,
\begin{equation}
 \langle V\phi|V\psi\rangle
 =\sum_m\bra\phi E_m\ket\psi=\langle\phi|\psi\rangle.
\end{equation}
Hence $V$ is an \emph{isometry}: it preserves inner products. Choose an orthonormal basis of the input subspace $\mathcal H_S\otimes\ket0_A$; its images under $V$ are also orthonormal. Completing both sets to bases of the full system--ancilla space defines a unitary $U$ with $U(\ket\psi\ket0_A)=V\ket\psi$. The projectors $Q_m=\id\otimes\ket m\bra m$ then obey
\begin{equation}
 V^\dagger Q_mV=E_m,
 \qquad
 \Tr(Q_mV\rho V^\dagger)=\Tr(E_m\rho).
 \label{eq:naimark}
\end{equation}
The system--ancilla interaction and the subsequent pointer measurement are illustrated in Fig.~\ref{fig:naimark}. Replacing $\sqrt{E_m}$ by any $M_m$ satisfying completeness also realizes that particular state update, not only its probabilities.

For the tunable measurement, the construction needs just a qubit ancilla:
\begin{align}
 \ket0\ket0_A&\longmapsto\ket0(a\ket0_A+b\ket1_A),\\
 \ket1\ket0_A&\longmapsto\ket1(b\ket0_A+a\ket1_A).
 \label{eq:unsharp-pointer}
\end{align}
The two pointer states have overlap $2ab=\sqrt{1-\eta^2}$. At $\eta=0$ they are identical, so the pointer carries no information about the basis state. At $\eta=1$ they are orthogonal and perfectly readable. Tracing out the pointer multiplies the system off-diagonal element by precisely this overlap, reproducing Eq.~\eqref{eq:unsharp-dephasing}. Information acquisition and coherence loss are two aspects of the same correlation with the apparatus.

Naimark's theorem allows more outcomes than the system dimension because those outcomes are orthogonal in the larger apparatus space. It does not make nonorthogonal input states orthogonal: the isometry preserves their overlap. The information limits derived next therefore apply equally to measurements using ancillas.

\section{Perfect distinguishability and no-cloning}
\index{No-cloning theorem}\index{State discrimination!perfect}%
    \label{sec:perfect-distinguishability-ch3}
Suppose a source chooses one state from a known list and supplies a single system. The aim is to identify the preparation label from a measurement on that system. For two pure states, perfect identification requires effects $E_1,E_2=\id-E_1$ such that
\begin{equation}
 \bra{\psi_1}E_1\ket{\psi_1}=1,\qquad
 \bra{\psi_2}E_1\ket{\psi_2}=0.
\end{equation}
For a positive operator $B$, $\bra\phi B\ket\phi=\|\sqrt B\ket\phi\|^2=0$ implies $B\ket\phi=0$. Applying this to $E_1$ and $\id-E_1$ gives
\begin{equation}
 E_1\ket{\psi_2}=0,\qquad E_1\ket{\psi_1}=\ket{\psi_1},
 \qquad
 \langle\psi_2|\psi_1\rangle=\bra{\psi_2}E_1\ket{\psi_1}=0.
\end{equation}
Conversely, orthogonal states are distinguished by projection onto them, with an additional projector on the unused subspace if necessary. The argument applies pairwise to a larger list. Pure states are perfectly distinguishable in a single shot exactly when they are mutually orthogonal.

For mixed states, the corresponding condition is orthogonality of their \emph{supports}, the spans of eigenvectors with nonzero eigenvalues. Indeed, writing $\rho_i$ in its spectral basis turns each zero-error condition into a sum of nonnegative terms. Every vector in the support of $\rho_1$ must therefore have $E_1=\id$, and every vector in the support of $\rho_2$ must have $E_1=0$. These subspaces are orthogonal. Conversely, their support projectors distinguish them. Being different density matrices is sufficient for different statistics in some experiment, but not for perfect identification from one system.

\subsection{Why making extra copies cannot solve the problem}
A universal perfect copier would take an unknown input and a fixed blank to two copies. Even allowing an internal apparatus, its unitary description would have to satisfy
\begin{equation}
 U\ket{\psi_i}\ket b\ket{a_0}
 =\ket{\psi_i}\ket{\psi_i}\ket{a_i},\qquad i=1,2.
\end{equation}
The apparatus may finish in different states. Since the desired copies are pure, they cannot remain entangled with that apparatus; a mixed initial apparatus can be purified and included in it. Preservation of inner products gives, with $c=|\langle\psi_1|\psi_2\rangle|$,
\begin{equation}
 c=c^2|\langle a_1|a_2\rangle|\leq c^2.
\end{equation}
This is impossible for $0<c<1$. No deterministic device can perfectly clone two distinct nonorthogonal pure states, and hence no universal perfect cloner exists~\cite{wootters1982}.

Orthogonal states can be copied: a controlled-NOT copies the computational-basis label into a blank qubit. Applied to a superposition it produces an entangled state, rather than two copies of that superposition. Preparing a state from its known classical specification is also allowed. The restriction concerns copying an unknown member of a nonorthogonal set using the supplied system alone. Repeated measurements on that same system do not create independent copies, because the first measurement changes the input for the next one.

\section{Minimum-error discrimination and the Helstrom bound}
\index{Helstrom bound}\index{State discrimination!minimum error}\index{Trace distance}%
\subsection{From an experiment to an optimization}
Let $\rho_1$ and $\rho_2$ occur with known prior probabilities $p_1,p_2$, where $p_1+p_2=1$. We must answer either ``1'' or ``2'' on every run and wish to maximize the average probability of a correct answer. Any measurement followed by a decision rule reduces to a binary POVM: add together all effects whose outcomes lead to the same answer. Even randomized decisions give an effect $E_1$ with $0\leq E_1\leq\id$, and $E_2=\id-E_1$.

The success probability is therefore
\begin{align}
 P_{\mathrm{succ}}
 &=p_1\Tr(\rho_1E_1)+p_2\Tr(\rho_2E_2)\notag\\
 &=p_2+\Tr(\Delta E_1),\qquad
 \Delta=p_1\rho_1-p_2\rho_2.
 \label{eq:helstrom-objective}
\end{align}
The Hermitian operator $\Delta$ compares the two hypotheses with their prior weights included. For commuting states, its diagonal entries are just the differences between their weighted classical probabilities: choose the hypothesis that makes the observed event more likely. The quantum problem is to find the measurement that exposes the useful differences.

\subsection{Spectral proof and optimal measurement}
\index{Helstrom measurement}%
Diagonalize $\Delta=\sum_k\lambda_k\ket k\bra k$. For an arbitrary allowed effect,
\begin{equation}
 \Tr(\Delta E_1)=\sum_k\lambda_k e_k,
 \qquad e_k=\bra k E_1\ket k,\qquad 0\leq e_k\leq1.
\end{equation}
Each positive eigenvalue contributes at most $\lambda_k$; each negative eigenvalue contributes at most zero. Consequently,
\begin{equation}
 \Tr(\Delta E_1)\leq\sum_{\lambda_k>0}\lambda_k.
 \label{eq:helstrom-spectral-bound}
\end{equation}
The bound is attained by choosing
\begin{equation}
 E_1=\Pi_+=\sum_{\lambda_k>0}\ket k\bra k,
 \qquad E_2=\id-\Pi_+.
 \label{eq:helstrom-measurement}
\end{equation}
These are valid orthogonal projectors and realize exactly the maximizing values of $e_k$. Zero eigenvalues can be assigned either answer without changing the success probability. More generally, any effect between zero and the identity on the kernel of $\Delta$ gives the same optimum. Although we optimized over all POVMs, a projective measurement suffices for this binary minimum-error task.

To express the answer without listing the eigenvalues, introduce the trace norm
\begin{equation}
 \|B\|_1=\Tr\sqrt{B^\dagger B}.
    \label{eq:trace-norm-ch3}
\end{equation}
For Hermitian $\Delta$, its singular values are $|\lambda_k|$, so
\begin{align}
 \|\Delta\|_1&=\sum_{\lambda_k>0}\lambda_k-\sum_{\lambda_k<0}\lambda_k,\\
 \Tr\Delta&=\sum_{\lambda_k>0}\lambda_k+\sum_{\lambda_k<0}\lambda_k
 =p_1-p_2.
\end{align}
Adding these identities gives $\sum_{\lambda_k>0}\lambda_k=(\|\Delta\|_1+p_1-p_2)/2$. Substitution in Eq.~\eqref{eq:helstrom-objective} proves the \emph{Helstrom bound}~\cite{helstrom1976}, including its attainability:
\begin{equation}
 \boxed{P_{\mathrm{succ}}^{\mathrm{opt}}
 =\frac12\left(1+\|p_1\rho_1-p_2\rho_2\|_1\right),\qquad
 P_{\mathrm{err}}^{\mathrm{opt}}=1-P_{\mathrm{succ}}^{\mathrm{opt}}.}
 \label{eq:helstrom}
\end{equation}
To find the optimal measurement, diagonalize the weighted difference and assign its positive and negative eigenspaces to the two guesses.

The priors matter physically. If $\rho_1=\rho_2$, the norm is $|p_1-p_2|$ and the optimum is $\max(p_1,p_2)$: always choose the more frequent preparation. More generally, if $\Delta\geq0$, always answering ``1'' is optimal even when the states differ. Information from the system is then insufficient to overturn the prior odds. For orthogonal supports the norm is $p_1+p_2=1$ and the error vanishes.

For equal priors it is useful to write
\begin{equation}
 D(\rho_1,\rho_2)=\frac12\|\rho_1-\rho_2\|_1,
 \qquad P_{\mathrm{succ}}^{\mathrm{opt}}=\frac{1+D(\rho_1,\rho_2)}2.
 \label{eq:trace-distance-operational}
\end{equation}
The trace distance quantifies how well the states can be distinguished experimentally. The same spectral argument gives
\begin{equation}
 D(\rho_1,\rho_2)=\max_{0\leq E\leq\id}
 \big|\Tr[E(\rho_1-\rho_2)]\big|.
    \label{eq:trace-distance-effects-ch3}
\end{equation}
It is the largest difference in probability that the two preparations can assign to any measurement event.

\subsection{Two pure states and a worked qubit example}
\index{Fidelity!pure states}\index{Trace distance!pure states}%
    \label{sec:helstrom-pure-ch3}
Choose phases and a basis in the span of the two states so that
\begin{equation}
 \ket{\psi_1}=\ket0,\qquad
 \ket{\psi_2}=c\ket0+s\ket1,\qquad
 c=|\langle\psi_1|\psi_2\rangle|,\quad s=\sqrt{1-c^2}.
\end{equation}
For equal priors,
\begin{equation}
 \Delta=\frac12\begin{pmatrix}s^2&-cs\\-cs&-s^2\end{pmatrix}.
\end{equation}
Its trace is zero and its determinant is $-s^2/4$, so its eigenvalues are $\pm s/2$. It follows that
\begin{equation}
 P_{\mathrm{succ}}^{\mathrm{opt}}=\frac{1+\sqrt{1-c^2}}2,
 \qquad
 P_{\mathrm{err}}^{\mathrm{opt}}=\frac{1-\sqrt{1-c^2}}2.
 \label{eq:helstrompure}
\end{equation}
Orthogonal states give zero error, while identical states give error $1/2$. Comparing Eqs.~\eqref{eq:trace-distance-operational} and~\eqref{eq:helstrompure}, we obtain $D(\proj{\psi_1},\proj{\psi_2})=\sqrt{1-F}$, where $F=|\braket{\psi_1|\psi_2}|^2$ is the squared-overlap convention for pure-state fidelity used throughout these notes. For $c=\cos\theta$ with $0\leq\theta\leq\uppi/2$, the error is $(1-\sin\theta)/2$.

Take, in particular, $\ket{\psi_1}=\ket0$ and $\ket{\psi_2}=\ket+=(\ket0+\ket1)/\sqrt2$. Then
\begin{equation}
 \Delta=\frac14(Z-X),\qquad
 E_1=\frac12\left(\id+\frac{Z-X}{\sqrt2}\right),
 \qquad E_2=\id-E_1.
 \label{eq:helstrom-qubit-effects}
\end{equation}
The measurement axis is the direction of the difference of the two Bloch vectors. The positive eigenstate is $\cos(\uppi/8)\ket0-\sin(\uppi/8)\ket1$. Both preparations are correctly identified with probability
\begin{equation}
 P_{\mathrm{succ}}^{\mathrm{opt}}=\frac12\left(1+\frac1{\sqrt2}\right)
 \simeq0.8536.
    \label{eq:helstrom-qubit-success-ch3}
\end{equation}
Measuring $Z$ instead gives success $(1+1/2)/2=3/4$: it recognizes $\ket0$ well, but is less effective for the pair as a whole. The optimum balances the two possible errors.

This geometry also covers mixed qubit states. For equal priors and Bloch vectors $\boldsymbol r_1,\boldsymbol r_2$, let $\boldsymbol v=\boldsymbol r_1-\boldsymbol r_2$. Then $\Delta=\boldsymbol v\cdot\boldsymbol\sigma/4$. Since $(\boldsymbol v\cdot\boldsymbol\sigma)^2=|\boldsymbol v|^2\id$, the eigenvalues are $\pm|\boldsymbol v|/4$, giving
\begin{equation}
 D(\rho_1,\rho_2)=\frac{|\boldsymbol r_1-\boldsymbol r_2|}{2},\qquad
 P_{\mathrm{succ}}^{\mathrm{opt}}=\frac12+\frac{|\boldsymbol r_1-\boldsymbol r_2|}{4}.
\end{equation}
For example, $\rho_1=(\id+r Z)/2$ and $\rho_2=(\id-r Z)/2$ with $0\leq r\leq1$ are best distinguished by $Z$, with success $(1+r)/2$. As $r$ decreases, the preparations become less distinguishable even though the optimal measurement basis stays the same.

\section{Unambiguous discrimination: certainty at a price}
\index{State discrimination!unambiguous}%
Minimum-error discrimination requires an answer on every run. A different task permits three answers: ``1'', ``2'', and ``inconclusive'', denoted by $?$; a conclusive answer must never be wrong. The effects satisfy
\begin{equation}
 E_1+E_2+E_?=\id,\qquad
 \Tr(E_1\rho_2)=\Tr(E_2\rho_1)=0.
 \label{eq:usd-conditions}
\end{equation}
We now minimize the failure probability
\begin{equation}
 Q=p_1\Tr(E_?\rho_1)+p_2\Tr(E_?\rho_2).
\end{equation}
``Inconclusive'' is a valid recorded outcome, not an apparatus malfunction. The goal has changed, so there is no conflict with the Helstrom bound. Conditioning on conclusive runs can give certainty, but discards a fraction $Q$ of the ensemble.

\subsection{Constructing the optimal equal-prior pure-state POVM}
Use the states $\ket{\psi_1}=\ket0$ and $\ket{\psi_2}=c\ket0+s\ket1$ with $0\leq c<1$. A click identifying state 1 must be impossible for state 2, so its effect must act in the direction
$\ket{\psi_2^\perp}=s\ket0-c\ket1$. Similarly, the effect identifying state 2 acts along $\ket1$. Consider
\begin{equation}
 E_1=\frac{\ket{\psi_2^\perp}\bra{\psi_2^\perp}}{1+c},\qquad
 E_2=\frac{\ket1\bra1}{1+c},\qquad
 E_?=\id-E_1-E_2.
 \label{eq:usd-optimal-effects}
\end{equation}
These expressions are restricted to the two-dimensional span; on any unused subspace one may set $E_?=\id$ and the other effects to zero. The wrong-state probabilities vanish by orthogonality. To check positivity of $E_?$, note that the sum of the two projectors in the numerators has trace 2 and determinant $1-c^2$, hence eigenvalues $1\pm c$. Thus $E_1+E_2$ has eigenvalues $1$ and $(1-c)/(1+c)$, both at most one.

For either preparation, the conclusive probability is
\begin{equation}
 p(i|i)=\frac{s^2}{1+c}=1-c,
 \qquad p(?|i)=c.
\end{equation}
The POVM therefore achieves $Q=c$. To see that no measurement does better for equal priors, let $q_i=\bra{\psi_i}E_?\ket{\psi_i}$. The zero-error conditions imply $E_1\ket{\psi_2}=E_2\ket{\psi_1}=0$, so completeness gives
\begin{equation}
 \langle\psi_1|\psi_2\rangle=\bra{\psi_1}E_?\ket{\psi_2}.
\end{equation}
Cauchy--Schwarz applied to $\sqrt{E_?}\ket{\psi_i}$ yields
\begin{equation}
 c\leq\sqrt{q_1q_2}\leq\frac{q_1+q_2}{2}=Q.
\end{equation}
Combining the lower bound and the construction proves
\begin{equation}
 \boxed{Q_{\mathrm{opt}}=|\langle\psi_1|\psi_2\rangle|,
 \qquad P_{\mathrm{conclusive}}^{\mathrm{opt}}=1-|\langle\psi_1|\psi_2\rangle|}
 \label{eq:usd-optimal}
\end{equation}
for two equally likely pure states. This is the Ivanovic--Dieks--Peres bound~\cite{ivanovic1987,dieks1988,peres1988}. Identical states permit no conclusive identification; orthogonal states need no inconclusive outcome. Unequal priors change the optimum and need not favor equal conditional failure probabilities.

For $\ket0$ and $\ket+$ the effects are $E_1=\ket-\bra-/(1+1/\sqrt2)$ and $E_2=\ket1\bra1/(1+1/\sqrt2)$. A $\ket-$ click rules out $\ket+$; a $\ket1$ click rules out $\ket0$. Only $1-1/\sqrt2\simeq29.29\%$ of runs are conclusive, compared with $85.36\%$ correct answers when errors are allowed. These percentages refer to different tasks. Guessing randomly after the inconclusive result would give success $1-c/2\simeq64.64\%$, below the Helstrom optimum.

\subsection{What the failure outcome means physically}
In a unitary implementation, the two pure inputs must keep their original overlap. The conclusive branches have orthogonal record labels and cannot contribute to that overlap; it must remain in the inconclusive branch. More explicitly, let $\ket{f_i}$ denote the normalized total states in that branch, including any unobserved apparatus degrees of freedom. Then
\begin{equation}
 \langle\psi_1|\psi_2\rangle
 =\sqrt{q_1q_2}\,\langle f_1|f_2\rangle.
\end{equation}
For the equal-prior optimum, $q_1=q_2=c$, so $|\langle f_1|f_2\rangle|=1$ when $c>0$. The failure branch leaves the same physical state for both preparations. It contains no remaining information with which to rescue that run. Also, its probability is the same for both inputs, so the failure flag does not change the prior odds. For a nonoptimal or asymmetric scheme, an inconclusive outcome can still change the relative likelihoods of the two preparations.

Mixedness can make error-free conclusions impossible. If $\rho_2$ has full rank, then $\Tr(E_1\rho_2)=0$ forces $E_1=0$, so no outcome can unambiguously certify state 1. If both states have full rank, every run must be inconclusive. Unambiguous discrimination needs directions absent from the competing state's support. A noise component that makes both signal states full rank therefore eliminates all conclusive outcomes in unambiguous discrimination, although approximate discrimination can remain useful.

\section{Accessible information and the Holevo bound}
\index{Accessible information}\index{Holevo bound}%
\subsection{From a classical message to a quantum state}
The discrimination problems above ask whether Bob can identify which state was prepared. There is a closely related but more general question: \emph{how much classical information about the preparation can a measurement extract?} This is the question answered by the Holevo bound.

Suppose Alice has a classical random variable $X$. On a given run she obtains the value $x$ with probability $p_x$ and encodes it into a quantum state,
\begin{equation}
 x\longmapsto \rho_x.
\end{equation}
Bob receives the quantum system and performs a POVM $\{E_y\}$. His detector produces a classical outcome $Y=y$, with
\begin{equation}
 p(y|x)=\Tr(E_y\rho_x),\qquad
 p(x,y)=p_xp(y|x).
\end{equation}
The situation is therefore a classical--quantum--classical chain,
\begin{equation}
 X\quad\longrightarrow\quad \rho_x\quad\longrightarrow\quad Y.
\end{equation}
The first arrow is Alice's encoding; the second is Bob's measurement.

Before the measurement, Bob's uncertainty about Alice's label is the Shannon entropy
\begin{equation}
 H(X)=-\sum_xp_x\log p_x.
\end{equation}
After he observes $Y$, some uncertainty generally remains. Averaging that remaining uncertainty over the possible outcomes gives $H(X|Y)$. The reduction of uncertainty produced by the complete measurement record is the \emph{mutual information}
\begin{equation}
 \boxed{I(X:Y)=H(X)-H(X|Y).}
 \label{eq:measurement-mutual-information}
\end{equation}
Thus $I(X:Y)=0$ when the measurement record is statistically independent of the preparation label, while $I(X:Y)=H(X)$ when the record identifies it perfectly. In particular, if Alice chooses an equiprobable bit, then $H(X)=1$ bit, so no measurement can reveal more than one bit about that particular label.

Different POVMs generally produce different mutual informations. The \emph{accessible information} of the ensemble $\{p_x,\rho_x\}$ is the best value Bob can obtain by optimizing over all measurements,
\begin{equation}
 I_{\mathrm{acc}}(\{p_x,\rho_x\})=\sup_{\{E_y\}} I(X:Y).
\end{equation}
This is not the same optimization encountered in the Helstrom problem. There we maximized the probability of making the correct guess; here we maximize the average reduction of uncertainty about the classical label. A success probability is not a number of bits.

\subsection{What the Holevo quantity means}
If Bob does not know which label Alice chose, the state available to him before measurement is the ensemble average
\begin{equation}
 \bar\rho=\sum_xp_x\rho_x.
\end{equation}
The \emph{Holevo quantity} is
\begin{equation}
 \boxed{\chi(\{p_x,\rho_x\})
 =S(\bar\rho)-\sum_xp_xS(\rho_x).}
 \label{eq:holevo-quantity}
\end{equation}
Its two terms have a useful physical interpretation.

The entropy $S(\bar\rho)$ describes the uncertainty of the received quantum system when the preparation label is unknown. By contrast, $S(\rho_x)$ is the uncertainty that remains even when one is told which state $\rho_x$ was prepared. Averaging over $x$ therefore gives the uncertainty intrinsic to the signal states themselves. Schematically,
\begin{equation}
 \boxed{\begin{aligned}
 \text{Holevo information}
 &=\text{uncertainty without the label}\\
 &\quad-\text{uncertainty remaining with the label}.
 \end{aligned}}
\end{equation}
The difference is the part associated with the classical preparation record. It quantifies how strongly the classical choice $x$ has left a distinguishable imprint on the quantum system. It is a property of the ensemble and does not depend on which measurement Bob eventually chooses.

The \emph{Holevo bound}~\cite{holevo1973} states that every measurement satisfies
\begin{equation}
 \boxed{I(X:Y)\leq I_{\mathrm{acc}}\leq\chi.}
 \label{eq:holevo-bound}
\end{equation}
The Holevo information $\chi$ sets an upper bound on the classical information accessible through measurements on the encoding. In general $I_{\mathrm{acc}}$ can be strictly smaller than $\chi$. The proof is given in Sec.~\ref{sec:measurement-optional}.

\subsection[Why the Holevo bound holds]{Why the Holevo bound holds}
\label{sec:measurement-optional}

The single non-elementary ingredient is the data-processing inequality for quantum relative entropy; we state that theorem without proof.

\subsubsection{Relative entropy and data processing}
\index{Relative entropy}\index{Data-processing inequality}%
For two classical probability distributions $p$ and $q$, the relative entropy is
\begin{equation}
 D_{\mathrm{cl}}(p\|q)=\sum_jp_j\log\frac{p_j}{q_j}.
\end{equation}
Its quantum analog is
\begin{equation}
 D_{\mathrm q}(\rho\|\sigma)
 =\Tr[\rho(\log\rho-\log\sigma)],
\end{equation}
when the support of $\rho$ is contained in that of $\sigma$, and $+\infty$ otherwise. Terms from zero eigenvalues of $\rho$ are evaluated by continuity.

For a measurement described by a POVM, let $\Phi$ map each input state to the classical distribution of its outcomes, represented as a diagonal density operator. The data-processing theorem~\cite{lindblad1975} implies that
\begin{equation}
 D_{\mathrm q}(\Phi(\rho)\|\Phi(\sigma))
 \leq D_{\mathrm q}(\rho\|\sigma).
 \label{eq:relative-entropy-data-processing}
\end{equation}
Explicitly, for a POVM with effects $E_y$,
\begin{equation}
 \Phi(\tau)=\sum_y\Tr(E_y\tau)\ket y\bra y,
\end{equation}
so Eq.~\eqref{eq:relative-entropy-data-processing} becomes
\begin{equation}
 D_{\mathrm{cl}}\bigl(p_\rho(y)\|p_\sigma(y)\bigr)
 \leq D_{\mathrm q}(\rho\|\sigma),
 \qquad p_\tau(y)=\Tr(E_y\tau).
 \label{eq:measurement-relative-entropy}
\end{equation}
This inequality expresses mathematically the statement that converting a quantum system into a classical measurement record cannot make two alternatives more distinguishable.

\subsubsection{A compact derivation}
For the ensemble average $\bar\rho=\sum_xp_x\rho_x$, the support of $\rho_x$ is contained in that of $\bar\rho$ whenever $p_x>0$; labels with $p_x=0$ may be omitted. Direct substitution gives
\begin{align}
 \sum_xp_xD_{\mathrm q}(\rho_x\|\bar\rho)
 &=\sum_xp_x\Tr(\rho_x\log\rho_x)
   -\Tr(\bar\rho\log\bar\rho)\notag\\
 &=S(\bar\rho)-\sum_xp_xS(\rho_x)=\chi.
 \label{eq:holevo-relative-entropy}
\end{align}
For a POVM $\{E_y\}$, let $p(y|x)=\Tr(E_y\rho_x)$ and $p(y)=\Tr(E_y\bar\rho)$. Applying Eq.~\eqref{eq:measurement-relative-entropy} to each pair $(\rho_x,\bar\rho)$ and averaging with weights $p_x$ yields
\begin{equation}
 \sum_xp_xD_{\mathrm{cl}}\bigl(p(y|x)\|p(y)\bigr)
 \leq\chi.
\end{equation}
But the left-hand side is precisely
\begin{equation}
 \sum_{xy}p_xp(y|x)\log\frac{p(y|x)}{p(y)}=I(X:Y).
\end{equation}
Hence
\begin{equation}
 I(X:Y)\leq\chi
\end{equation}
for every POVM, and maximizing over measurements gives $I_{\mathrm{acc}}\leq\chi$.

\subsubsection{An equivalent correlation interpretation}
\index{Mutual information!classical-quantum}%
One can store Alice's classical label in an auxiliary register with orthonormal states $\ket x_X$ and write the classical--quantum state
\begin{equation}
 \Omega_{XS}=\sum_xp_x\ket x\bra x\otimes\rho_x.
\end{equation}
Its entropy is
\begin{equation}
 S(\Omega_{XS})=H(X)+\sum_xp_xS(\rho_x),
\end{equation}
while $S(\Omega_X)=H(X)$ and $S(\Omega_S)=S(\bar\rho)$. Therefore the quantum mutual information between the classical label and the quantum system is
\begin{equation}
 S(\Omega_X)+S(\Omega_S)-S(\Omega_{XS})=\chi.
\end{equation}
After Bob measures the system, the correlations retained between the classical variables $X$ and $Y$ are quantified by $I(X:Y)$. In this language, the Holevo bound says that measurement cannot increase the correlations already present between the preparation record and the quantum system.

\subsection{Three single-qubit examples}
The meaning of the bound is clearest in simple encodings of a classical bit.

\paragraph{Orthogonal encoding: one full bit is readable.}
Let Alice choose $X=0$ or $1$ with equal probability and prepare
\begin{equation}
 0\longmapsto\ket0,\qquad 1\longmapsto\ket1.
\end{equation}
The average state is
\begin{equation}
 \bar\rho=\frac12\ket0\bra0+\frac12\ket1\bra1=\frac{\id}{2}.
\end{equation}
The signal states are pure, so their entropies vanish, whereas $S(\bar\rho)=1$. Hence
\begin{equation}
 \chi=1\ \text{bit}.
\end{equation}
A computational-basis measurement identifies the label perfectly, so here $I_{\mathrm{acc}}=\chi=H(X)=1$ bit. The upper bound is saturated because the two possible signals are orthogonal.

\paragraph{Nonorthogonal encoding: one classical bit was chosen, but less than one bit is readable.}
Now keep the same equiprobable classical bit but encode it as
\begin{equation}
 0\longmapsto\ket0,\qquad 1\longmapsto\ket+,
 \qquad \ket+=\frac{\ket0+\ket1}{\sqrt2}.
\end{equation}
Alice's classical variable still has $H(X)=1$ bit. The quantum signals, however, are nonorthogonal: $|\langle0|+\rangle|^2=1/2$. As established in Sec.~\ref{sec:perfect-distinguishability-ch3}, no measurement can distinguish them perfectly from a single copy.

Both signals are pure, so the second term in Eq.~\eqref{eq:holevo-quantity} vanishes and $\chi=S(\bar\rho)$. In the computational basis,
\begin{equation}
 \bar\rho
 =\frac12\ket0\bra0+\frac12\ket+\bra+
 =\begin{pmatrix}
  3/4 & 1/4\\
  1/4 & 1/4
 \end{pmatrix},
\end{equation}
whose eigenvalues are
\begin{equation}
 \lambda_\pm=\frac12\left(1\pm\frac1{\sqrt2}\right).
\end{equation}
Therefore
\begin{equation}
 \boxed{\chi=S(\bar\rho)\simeq0.6009\ \text{bits}.}
 \label{eq:binary-pure-holevo}
\end{equation}
No matter which POVM Bob chooses,
\begin{equation}
 I(X:Y)\leq0.6009\ \text{bits}.
\end{equation}
This is the central physical content of the Holevo bound: Alice used a full classical bit to choose the preparation, but nonorthogonality prevents Bob from recovering that full bit from the single quantum system he receives. Notice also that the Helstrom value of Eq.~\eqref{eq:helstrom-qubit-success-ch3} $P_{\mathrm{succ}}^{\mathrm{opt}}\simeq0.8536$ is a probability, not $0.8536$ bits of information; the two optimizations answer different questions.

\paragraph{No imprint of the label: zero information is readable.}
Finally suppose both labels prepare exactly the same state, for example
\begin{equation}
 0\longmapsto\frac{\id}{2},\qquad
 1\longmapsto\frac{\id}{2}.
\end{equation}
Then $\bar\rho=\id/2$ and
\begin{equation}
 \chi=S(\id/2)-S(\id/2)=0.
\end{equation}
Every POVM has the same outcome statistics for the two labels, so Bob learns nothing about $X$. This example also shows why $S(\bar\rho)$ alone cannot quantify encoded classical information: the orthogonal ensemble above and this completely uninformative ensemble have the same average state $\id/2$, but very different values of $\chi$.

These examples summarize the relevant limiting cases. If every label produces the same state, then $\chi=0$. If different labels are encoded in mutually orthogonal pure states, the label can be read perfectly and $\chi=H(X)$. Nonorthogonal signals lie between these limits. More generally, when all $\rho_x$ commute, they share an eigenbasis and a measurement in that basis attains the Holevo quantity; in that case the encoded alternatives are effectively classical.

\subsection{Why a continuum of qubit states does not carry infinitely many classical bits}
A pure qubit may be written as
\begin{equation}
 \ket\psi=\cos\frac\theta2\ket0+\e^{\ii\phi}\sin\frac\theta2\ket1.
\end{equation}
The two angles are continuous. It is therefore tempting to imagine encoding an arbitrarily long classical number into $\theta$ or $\phi$ and reading it back from a single qubit. The mistake is to confuse the amount of classical information required to \emph{specify} a state with the amount of classical information that can be \emph{extracted from one realization} of that state. Determining an unknown point on the Bloch sphere with high precision requires statistics from many independently prepared copies; a single copy provides only one measurement record.

The Holevo bound limits the information available from the encoding. For states on a $d$-dimensional Hilbert space,
\begin{equation}
 \chi=S(\bar\rho)-\sum_xp_xS(\rho_x)
 \leq S(\bar\rho)\leq\log d.
\end{equation}
Hence an isolated qubit, $d=2$, carries at most one bit of accessible classical information about its preparation label,
\begin{equation}
 I_{\mathrm{acc}}\leq1\ \text{bit},
\end{equation}
while a register of $n$ qubits has $d=2^n$ and therefore
\begin{equation}
 I_{\mathrm{acc}}\leq n\ \text{bits}.
\end{equation}
This statement concerns the supplied quantum system by itself, with no additional system already correlated with the message. The distinction between the exponentially many amplitudes used to describe an $n$-qubit state and the classical information readable from one specimen will recur throughout quantum information theory.

The same idea underlies more advanced communication questions: when classical data are encoded into quantum states and sent through a quantum channel, the Holevo quantity provides the basic limit on how much classical information the receiver can ultimately obtain. 

\section{Conclusions}
Measurement theory separates the statistics of a classical record from the backaction on the quantum system. Ancilla realizations connect these descriptions, while discrimination and information bounds determine what the record can reveal.

In the next chapter, we will see how local measurements can condition a distant entangled state and how joint measurements can reveal information unavailable locally. Retaining or discarding a measurement record will also be central to the later description of quantum dynamics and monitored open systems.

\chapterguide{
\item A POVM fixes probabilities; an instrument also fixes the state update.
\item Forgetting a result averages conditional states; it does not undo the interaction.
\item Naimark realizes any POVM on a larger space while preserving input overlaps.
\item Binary minimum-error discrimination is solved by the positive and negative eigenspaces of $p_1\rho_1-p_2\rho_2$.
\item Unambiguous discrimination trades errors for inconclusive outcomes.
\item The Holevo bound $I_{\mathrm{acc}}\leq\chi$ limits the classical information readable from a quantum encoding; for a $d$-dimensional system, $\chi\leq\log d$.
}{
\item Why is a nonselective measurement different from not measuring? Give an observable whose statistics reveal the difference.
\item \par Can a detector have projective effects without satisfying the L\"uders rule? Construct an instrument with this property and compare its conditional outputs with those of a L\"uders instrument.
\item How does the ancilla construction realize three nonzero POVM outcomes on a qubit without enabling perfect discrimination of three arbitrary states?
\item Why does the Helstrom proof optimize over all measurement strategies even though its answer is projective?
\item What is paid for the certainty of an unambiguous outcome? Why can the optimal symmetric failure branch not be rescued by another measurement?
\item \par Why can two encodings with the same average state have different Holevo quantities? Give an example and explain the role of the conditional-state entropies.
}{
\item \par \textbf{Unsharp readout.} Use the measurement operators associated with Eq.~\eqref{eq:unsharp-effects} to compute the outcome probabilities and conditional states for $\ket{+_y}=(\ket0+\ii\ket1)/\sqrt2$. What happens to the off-diagonal matrix elements after two successive nonselective measurements of equal strength $\eta$?
\item \textbf{Build the missing unitary columns.} Complete Eq.~\eqref{eq:unsharp-pointer} to a unitary on two qubits. Hint: complete each displayed pointer vector to an orthonormal pair.
\item \textbf{Prior odds.} Let $\rho_1=\operatorname{diag}(0.8,0.2)$ and $\rho_2=\operatorname{diag}(0.3,0.7)$. Find the Helstrom success probability for equal priors. Then find the values of $p_1$ for which always guessing state 1 is optimal. Checks: $P_{\mathrm{succ}}^{\mathrm{opt}}=0.75$ for equal priors; the threshold is $p_1=7/9$.
\item \par \textbf{Unequal priors for pure states.} Alice sends $\ket0$ with probability $0.9$ and $\ket+$ otherwise. Find the Helstrom measurement and success probability. Compare with always guessing $\ket0$; is a nontrivial measurement still advantageous?
\item \textbf{Unambiguous identification.} For $\ket0$ and $(\ket0+\sqrt3\ket1)/2$ with equal priors, construct all three effects in Eq.~\eqref{eq:usd-optimal-effects}. Verify positivity, zero wrong-state probabilities, and $Q=1/2$. Compare with the Helstrom error.
\item \par \textbf{Mixed-state encoding.} An equiprobable bit is encoded into two states diagonal in the computational basis, with populations $(3/4,1/4)$ and $(1/4,3/4)$, respectively. Compute the Holevo quantity and the mutual information of a computational-basis measurement. Is the Holevo bound attained?
}

\chapter[Entanglement as a Resource]{Entanglement as a Resource}
\label{chap:entanglement-as-a-resource}

\section{Introduction}
\index{Bell inequality|see{CHSH inequality}}%
Entanglement was introduced in Chapter~\ref{chap:composite-systems} as a structural property of composite quantum systems. We learned how to recognize a non-product pure state, how the Schmidt decomposition organizes bipartite correlations, and why a globally pure state can have mixed local marginals. We now ask:
\begin{quote}
What can entanglement do, how can it be quantified as a resource, and how can its presence be certified experimentally?
\end{quote}

This change of viewpoint is important. A Schmidt decomposition tells us \emph{that} a pure state is entangled and how its correlations are distributed across a bipartition. A resource theory asks which transformations are considered free, which states are costly, and which tasks become possible only when the resource is supplied. Teleportation and dense coding give two canonical answers. Entanglement witnesses show how one can certify entanglement without reconstructing an entire density operator. Bell inequalities then address a still stronger question: whether the observed correlations admit a local hidden-variable explanation.

\section{Pure bipartite entanglement and the Schmidt spectrum}
\index{Schmidt spectrum}\index{Entanglement!pure states}%
Let $A$ and $B$ be finite-dimensional subsystems. For a pure bipartite state, the Schmidt form of Eq.~\eqref{eq:schmidt-decomposition} is
\begin{equation}
    \ket\psi_{AB}=\sum_{k=1}^{r}\sqrt{\lambda_k}\,
    \ket{u_k}_A\ket{v_k}_B,
    \qquad
    \lambda_k>0,
    \qquad
    \sum_k\lambda_k=1.
    \label{eq:ch4-schmidt-recall}
\end{equation}
The Schmidt rank $r$ is one exactly for product states. The reduced states are
\begin{equation}
    \rho_A=\sum_k\lambda_k\proj{u_k},
    \qquad
    \rho_B=\sum_k\lambda_k\proj{v_k},
    \label{eq:ch4-reduced-schmidt}
\end{equation}
so they have the same nonzero spectrum. For a pure state, all bipartite entanglement information that is invariant under local changes of basis is therefore contained in the probability vector
\begin{equation}
    \bm\lambda=(\lambda_1,\lambda_2,\ldots).
\end{equation}

We will also use the Bell states
\begin{align}
    \ket{\Phi^\pm}&=\frac{\ket{00}\pm\ket{11}}{\sqrt2},\\
    \ket{\Psi^\pm}&=\frac{\ket{01}\pm\ket{10}}{\sqrt2}.
\end{align}
Each has Schmidt spectrum $(1/2,1/2)$ and maximally mixed one-qubit marginals.

\section{Pure-state entanglement measures}
\subsection{The von Neumann entropy as entanglement entropy}
\index{Entanglement entropy}%
For a bipartite pure state, the entropy of entanglement is
\begin{equation}
    E(\psi)
    =S(\rho_A)
    =S(\rho_B)
    =-\sum_k\lambda_k\log\lambda_k.
    \label{eq:ch4-entanglement-entropy}
\end{equation}
The equality between the two sides follows directly from Eq.~\eqref{eq:ch4-reduced-schmidt}. As an entanglement measure, it has the following properties.

\paragraph{It vanishes exactly on product states.}
If $\ket\psi$ is a product state, the Schmidt spectrum is $(1,0,\ldots)$ and $E(\psi)=0$. Conversely, a probability distribution has zero Shannon entropy only when one outcome has probability one, so $E(\psi)=0$ implies Schmidt rank one.

\paragraph{It is invariant under local unitaries.}
A transformation $U_A\otimes U_B$ rotates the Schmidt vectors but leaves the coefficients $\lambda_k$ unchanged. Hence
\begin{equation}
    E\bigl((U_A\otimes U_B)\ket\psi\bigr)=E(\ket\psi).
\end{equation}
A reversible change performed independently in the two laboratories cannot create or destroy a nonlocal resource.

\paragraph{It is bounded.}
If $d=\min(d_A,d_B)$, there are at most $d$ nonzero Schmidt probabilities. Therefore
\begin{equation}
    0\le E(\psi)\le\log d.
    \label{eq:ch4-entropy-bounds}
\end{equation}
The upper bound is attained exactly for a flat Schmidt spectrum, $\lambda_k=1/d$. For every Bell state, $E=1$. The entanglement of one Bell pair defines the \emph{ebit}, our unit of bipartite pure-state entanglement.

\paragraph{It is additive on independent pure states.}
For two independent bipartite pure states, the reduced state is a tensor product. Since the eigenvalues of $\rho\otimes\sigma$ are all products $r_i s_j$,
\begin{align}
    S(\rho\otimes\sigma)
    &=-\sum_{ij}r_is_j\log(r_is_j)\\
    &=S(\rho)+S(\sigma).
\end{align}
Thus $n$ Bell pairs carry $n$ ebits.

The von Neumann entropy also obeys concavity,
\begin{equation}
    S\!\left(\sum_j p_j\rho_j\right)
    \geq \sum_jp_jS(\rho_j),
    \label{eq:ch4-entropy-concavity}
\end{equation}
which expresses the fact that forgetting a classical preparation label cannot reduce the average uncertainty. Its general proof is more technical than needed here. For pure-state entanglement, the especially important additional fact is monotonicity under local operations and classical communication, discussed in Sec.~\ref{sec:entanglement-resource-ch4}.

\subsection{R\'enyi entropies}
\index{Entropy!Renyi@R\'enyi}%
The von Neumann entropy is not the only scalar function of the Schmidt spectrum. For $\alpha>0$, $\alpha\neq1$, the R\'enyi entropy is
\begin{equation}
    S_\alpha(\rho)
    =\frac{1}{1-\alpha}\log\Tr(\rho^\alpha).
    \label{eq:ch4-renyi-definition}
\end{equation}
For a pure bipartite state we can therefore define
\begin{equation}
    E_\alpha(\psi)
    =S_\alpha(\rho_A)
    =S_\alpha(\rho_B)
    =\frac{1}{1-\alpha}\log\sum_k\lambda_k^\alpha.
    \label{eq:ch4-renyi-entanglement}
\end{equation}
The equality between $A$ and $B$ again follows from the common Schmidt spectrum.

Several special cases are
\begin{align}
    \lim_{\alpha\to1}S_\alpha(\rho)&=S(\rho),\\
    S_2(\rho)&=-\log\Tr(\rho^2),\\
    S_0(\rho)&=\log\rank\rho,\\
    S_\infty(\rho)&=-\log\lambda_{\max}(\rho).
\end{align}
Here $S_0$ and $S_\infty$ are understood as limits. Thus the R\'enyi family interpolates between different ways of probing the same entanglement spectrum: $S_0$ only counts how many Schmidt coefficients are nonzero, $S_2$ is determined by the purity, while $S_\infty$ is controlled entirely by the largest Schmidt weight.

For every $\alpha>0$, the R\'enyi entropies are invariant under unitaries, additive on tensor products, vanish on rank-one states, and satisfy
\begin{equation}
    0\le S_\alpha(\rho)\le\log d.
\end{equation}
They are also nonincreasing as a function of $\alpha$ for a fixed spectrum. All R\'enyi entropies coincide for a flat spectrum. Hence every Bell state has
\begin{equation}
    E_\alpha(\Phi^\pm)=E_\alpha(\Psi^\pm)=1
\end{equation}
for all $\alpha>0$.

The R\'enyi entropies are useful because different values of $\alpha$ emphasize different parts of the spectrum. The von Neumann entropy has a distinguished role: in the asymptotic theory of bipartite pure states it gives the reversible rate at which partially entangled states can be converted to and from Bell pairs by local operations and classical communication, as discussed below.

\section{Mixed states: separability is an existential property}
\index{Separable state}\index{Entanglement!mixed states}%
For pure states, ``unentangled'' and ``product'' are equivalent. For mixed states the correct notion is broader.

\begin{definition}[Separable state]
A bipartite density operator is separable if it can be written as
\begin{equation}
    \rho_{AB}=\sum_k p_k\,
    \rho_A^{(k)}\otimes\rho_B^{(k)},
    \qquad
    p_k\ge0,
    \qquad
    \sum_kp_k=1.
    \label{eq:ch4-separable-state}
\end{equation}
A state that admits no such decomposition is entangled.
\end{definition}

The decomposition in Eq.~\eqref{eq:ch4-separable-state} describes a preparation procedure: Alice and Bob may sample the classical label $k$ using shared randomness, communicate it if necessary, and locally prepare $\rho_A^{(k)}$ and $\rho_B^{(k)}$. No quantum system needs to travel between the laboratories. Separable states can therefore contain correlations, but those correlations can be generated by local preparation plus classical coordination.

The subtlety is the word \emph{exists}. A mixed state has many ensemble decompositions, so finding one decomposition containing entangled vectors proves nothing. For example,
\begin{equation}
    \frac{\id_{AB}}{4}
    =\frac14\sum_{i,j=0}^{1}\proj{ij}
    =\frac14\left(
    \proj{\Phi^+}+\proj{\Phi^-}+\proj{\Psi^+}+\proj{\Psi^-}
    \right).
    \label{eq:ch4-maxmix-two-decompositions}
\end{equation}
The first decomposition is explicitly separable, while the second is a mixture of four maximally entangled pure states. Separability asks whether \emph{at least one} product-state decomposition exists.

This explains why the mixed-state problem is much harder than the pure-state one. Diagonalizing $\rho_{AB}$ is not enough: the eigenvectors need not reveal a separable decomposition. In general dimensions there is no single elementary test that decides separability for every state. This difficulty motivates practical separability criteria and quantitative measures: the defining product-state decomposition is not, in general, revealed by diagonalizing the density operator.

\subsection{Convexity of the separable set}
\index{Separable state!convex set}%
Convexity follows immediately from the definition. Let $\rho$ and $\sigma$ be separable and let $0\le q\le1$. Write
\begin{equation}
    \rho=\sum_kp_k\rho_A^{(k)}\otimes\rho_B^{(k)},
    \qquad
    \sigma=\sum_\ell r_\ell\sigma_A^{(\ell)}\otimes\sigma_B^{(\ell)}.
\end{equation}
Then
\begin{equation}
    q\rho+(1-q)\sigma
    =\sum_k qp_k\rho_A^{(k)}\otimes\rho_B^{(k)}
    +\sum_\ell(1-q)r_\ell\sigma_A^{(\ell)}\otimes\sigma_B^{(\ell)},
\end{equation}
which is again a convex mixture of product states. Hence the set of separable states is convex.

\begin{figure}[tb]
    \centering
    \begin{tikzpicture}[x=1cm,y=1cm]
        \filldraw[fill=blue!5, draw=black, line width=0.8pt]
            (0,0) ellipse [x radius=4.15, y radius=2.45];
        \node[anchor=north west, font=\small] at (-2.55,1.95)
            {$\mathcal D(AB)$: all states};

        \filldraw[fill=blue!15, draw=black, line width=0.8pt]
            (-0.85,-0.20) ellipse [x radius=2.25, y radius=1.35];
        \node[font=\small, align=center] at (-0.85,-0.82)
            {separable states $\mathsf S_{\mathrm{sep}}$};

        \fill (-2.05,-0.20) circle (1.7pt)
            node[below left=1pt, font=\scriptsize] {$\sigma_1$};
        \fill (0.25,0.55) circle (1.7pt)
            node[below =3pt, font=\scriptsize] {$\sigma_2$};
        \draw[line width=0.8pt] (-2.05,-0.20) -- (0.25,0.55);
        \fill (-0.78,0.21) circle (1.5pt)
            node[above left=-3pt and -1pt, font=\scriptsize]
            {$q\sigma_1+(1-q)\sigma_2$};

        \draw[line width=1.0pt,dashed]
            (1.0,-2.55) -- (2.50,2.50)
            node[pos=0.88, above right=4pt and 6 pt, font=\scriptsize, align=left]
            {$\Tr(W\rho)=0$\\witness hyperplane};

        \fill (2.,0.05) circle (2.0pt)
            node[right=2pt, font=\scriptsize, align=left]
            {$\rho_{\mathrm{ent}}$\\$\Tr(W\rho_{\mathrm{ent}})<0$};

        \fill (-3.6,0.85) circle (1.7pt)
            node[above left=1pt, font=\scriptsize, align=right]
            {entangled,\\not detected by $W$};
    \end{tikzpicture}
    \caption{Convex geometry of separability and entanglement witnesses. The set of separable states is convex: every mixture $q\sigma_1+(1-q)\sigma_2$ remains separable. A witness $W$ defines a hyperplane $\Tr(W\rho)=0$ that leaves all separable states on the nonnegative side but can place a target entangled state on the negative side. Different witnesses can detect different regions of the entangled-state set.}
    \label{fig:ch4-separable-witness-geometry}
\end{figure}
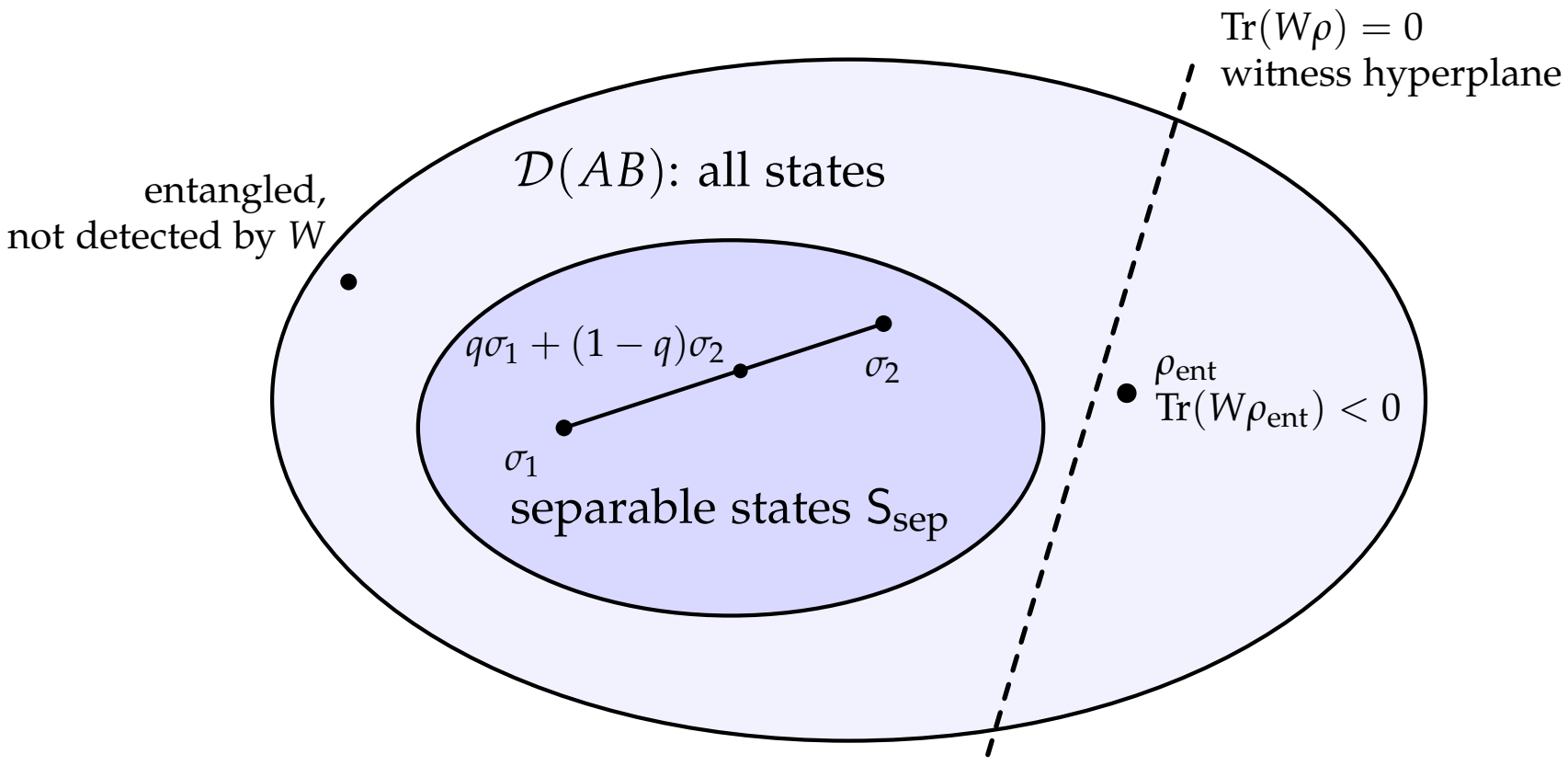

If two preparation procedures require no entanglement resource, then randomly choosing between them also requires no entanglement resource. Convexity allows entangled states to be detected using separating hyperplanes. Figure~\ref{fig:ch4-separable-witness-geometry} summarizes both ideas: line segments between separable states remain inside the separable set, while a suitable hyperplane can separate an entangled state from that entire convex region.

\section{Quantum resource theories}
\index{Resource theory}%
    \label{sec:resource-theories-ch4}
A resource theory begins by declaring which operations are easy or free and then asks which states cannot be generated using only those operations. The term \emph{quantum operation} refers here to the transformations and measurements introduced so far; \Cref{chap:quantum-channels} develops the general completely positive map formalism.

\begin{definition}[Free operations, free states, and monotones]
Let $\mathsf F$ be a class of free quantum operations and $\mathsf S$ a set of free states. They are chosen so that
\begin{equation}
    \rho\in\mathsf S,
    \quad
    \Phi\in\mathsf F
    \quad\Longrightarrow\quad
    \Phi(\rho)\in\mathsf S.
    \label{eq:ch4-free-preservation}
\end{equation}
A resource monotone is a nonnegative function $M(\rho)$ satisfying
\begin{equation}
    M(\Phi(\rho))\le M(\rho)
    \qquad\text{for every }\Phi\in\mathsf F.
    \label{eq:ch4-resource-monotone}
\end{equation}
It is customary to normalize the monotone so that
\begin{equation}
    \rho\in\mathsf S \quad\Longrightarrow\quad M(\rho)=0.
\end{equation}
This condition alone does not exclude the possibility that $M$ also vanishes on some resource states. A monotone is called \emph{faithful} when its zero set coincides exactly with the free set,
\begin{equation}
    M(\rho)=0
    \quad\Longleftrightarrow\quad
    \rho\in\mathsf S.
    \label{eq:ch4-faithful-monotone}
\end{equation}
Equivalently, a faithful monotone is strictly positive on every resource state $\rho\notin\mathsf S$. For a selective free protocol producing states $\rho_m$ with probabilities $p_m$, strong monotonicity additionally requires $\sum_m p_m M(\rho_m)\le M(\rho)$.
\end{definition}

The idea is the same as in thermodynamics: once a class of operations is declared free, a resource is something those operations cannot manufacture arbitrarily.

\subsection{Entanglement as a resource theory}
\index{LOCC}\index{Entanglement monotone}\index{Majorization}%
    \label{sec:entanglement-resource-ch4}
For spatially separated Alice and Bob, the natural free operations are \emph{local operations and classical communication} (LOCC). Each party may perform arbitrary local quantum operations and measurements. Measurement outcomes may be communicated classically, and later operations may depend on the complete classical record. What is forbidden as a free step is the transmission of a quantum system or the use of a pre-existing entangled state.

The free states are exactly the separable states of Eq.~\eqref{eq:ch4-separable-state}. Indeed, LOCC cannot create entanglement from a separable input. Conversely, any separable decomposition can be prepared from shared classical randomness and local state preparation.

This viewpoint immediately explains two properties that any sensible entanglement monotone must satisfy:
\begin{enumerate}
    \item it vanishes on separable states;
    \item it cannot increase under LOCC.
\end{enumerate}
Local unitaries are reversible LOCC operations. Therefore every entanglement monotone must actually be invariant under them: monotonicity applied to $U_A\otimes U_B$ gives one inequality, while monotonicity applied to its inverse gives the opposite one. For a local measurement on Alice's part of a pure state, Bob's reduced state equals the average of his conditional reduced states. Resolve the measurement into individual measurement operators so that the conditional joint states are pure. Entropy concavity, Eq.~\eqref{eq:ch4-entropy-concavity}, therefore implies strong monotonicity of the pure-state entropy; the same reasoning applies to measurements by Bob and to successive LOCC steps.

Nielsen's majorization criterion~\cite{nielsen1999} gives a complete condition for deterministic LOCC conversion between bipartite pure states. For probability vectors $\bm\lambda$ and $\bm\mu$, padded with zeros to the same length and ordered nonincreasingly, $\bm\lambda$ is majorized by $\bm\mu$ if $\sum_{k=1}^j\lambda_k\leq\sum_{k=1}^j\mu_k$ for every $j$ (with equality for the full sum). The conversion $\ket\psi\to\ket\phi$ is possible exactly when the Schmidt probability vector of $\psi$ is majorized by that of $\phi$. The R\'enyi entropies are Schur-concave, meaning that $S_\alpha(\bm\lambda)\geq S_\alpha(\bm\mu)$ under this ordering. Consequently $E_\alpha$ cannot increase under deterministic pure-state LOCC. For $0<\alpha\leq1$, concavity also gives strong monotonicity by the same reasoning as for $E$; for $\alpha>1$ strong monotonicity fails in general.

For bipartite pure states, the entanglement entropy gives the asymptotically reversible LOCC conversion rate between the state and Bell pairs.

\subsection{Entanglement concentration and dilution}
\index{Entanglement concentration}\index{Entanglement dilution}\index{Ebit}%
\label{subsec:concentration-dilution}

The concentration and dilution protocols of Bennett et al.~\cite{bennett1996concentration} establish this asymptotic conversion rate.

For bipartite pure states, these two processes are the pure-state versions of
\emph{entanglement distillation} and \emph{entanglement cost}, respectively.
Concentration extracts maximally entangled Bell pairs from many copies of a
partially entangled state, while dilution uses Bell pairs to prepare many copies
of the target state. These notions will acquire a nontrivial distinction for
mixed states, where the two asymptotic rates need not coincide.

Consider a bipartite pure state in Schmidt form,
\begin{equation}
	\ket{\psi}_{AB}
	=
	\sum_{k=1}^{r}\sqrt{\lambda_k}\,
	\ket{u_k}_A\ket{v_k}_B,
	\qquad
	\sum_k\lambda_k=1,
\end{equation}
with entanglement entropy
\begin{equation}
	E(\psi)
	=
	-\sum_k\lambda_k\log\lambda_k.
\end{equation}

Suppose now that Alice and Bob share many identical copies of $\ket{\psi}$,
\begin{equation}
	\ket{\psi}_{AB}^{\otimes n}.
\end{equation}
Although each individual pair may be only partially entangled, Alice and Bob can use LOCC to reorganize the entanglement contained in the full collection.

\paragraph{Entanglement concentration.}
In an entanglement-concentration protocol, many copies of a partially entangled state are converted into a smaller number of nearly perfect Bell pairs:
\begin{equation}
	\ket{\psi}^{\otimes n}
	\xrightarrow{\mathrm{LOCC}}
	\ket{\Phi^+}^{\otimes m}.
	\label{eq:entanglement-concentration}
\end{equation}
The word ``concentration'' reflects the fact that entanglement initially distributed among many partially entangled pairs is collected into fewer pairs, each carrying one full ebit.

For two copies, consider
\begin{equation}
	\ket{\psi}
	=
	\sqrt{\lambda}\ket{00}
	+
	\sqrt{1-\lambda}\ket{11},
	\qquad
	0<\lambda<1.
	\label{eq:concentration-qubit-state}
\end{equation}
For two copies, grouping Alice's two qubits and Bob's two qubits separately gives
\begin{align}
	\ket{\psi}^{\otimes2}
	={}&
	\lambda\ket{00}_A\ket{00}_B
	+(1-\lambda)\ket{11}_A\ket{11}_B
	\nonumber\\
	&+
	\sqrt{\lambda(1-\lambda)}
	\left(
	\ket{01}_A\ket{01}_B
	+
	\ket{10}_A\ket{10}_B
	\right).
	\label{eq:two-copy-concentration}
\end{align}

Alice now performs a local measurement of the total number of excitations in her two qubits. The three measurement projectors are
\begin{align}
	P_0&=\proj{00},\\
	P_1&=\proj{01}+\proj{10},\\
	P_2&=\proj{11}.
\end{align}
Importantly, the outcome $1$ determines only that there is one excitation; it does not distinguish $\ket{01}$ from $\ket{10}$ and therefore preserves their coherent superposition.

Conditioned on obtaining this outcome, which occurs with probability
\begin{equation}
	p_1=2\lambda(1-\lambda),
	\label{eq:two-copy-success-probability}
\end{equation}
the normalized joint state becomes
\begin{equation}
	\ket{\Psi_1}
	=
	\frac{
		\ket{01}_A\ket{01}_B
		+
		\ket{10}_A\ket{10}_B
	}{\sqrt2}.
	\label{eq:two-copy-concentrated-state}
\end{equation}
This state already contains exactly one ebit. We can see this explicitly.

Let Alice and Bob each apply, locally to their own pair of qubits,
\begin{equation}
	U=(\id\otimes X)\,\mathrm{CNOT}_{1\rightarrow2}.
	\label{eq:concentration-local-unitary}
\end{equation}
Its action on the two relevant basis states is
\begin{equation}
	U\ket{01}=\ket{00},
	\qquad
	U\ket{10}=\ket{10}.
\end{equation}
Therefore
\begin{align}
	(U_A\otimes U_B)\ket{\Psi_1}
	&=
	\frac{
		\ket{00}_A\ket{00}_B
		+
		\ket{10}_A\ket{10}_B
	}{\sqrt2}
	\nonumber\\
	&=
	\ket{\Phi^+}_{A_1B_1}
	\otimes
	\ket0_{A_2}\ket0_{B_2}.
	\label{eq:two-copy-bell-extraction}
\end{align}
Thus the successful branch of the protocol has literally produced one Bell pair by a local measurement, communication of the outcome, and local unitary transformations.

The other two outcomes leave product states and therefore yield no Bell pair. The two-copy protocol consequently produces one Bell pair with probability $2\lambda(1-\lambda)$ and none otherwise. Its average yield is therefore
\begin{equation}
	\lambda(1-\lambda)
\end{equation}
Bell pairs per input copy. This simple protocol demonstrates the idea of concentration, but it is \emph{not} asymptotically optimal. In particular, its yield is not the entanglement entropy
\begin{equation}
	E(\psi)
	=
	h_2(\lambda)
	=
	-\lambda\log\lambda
	-(1-\lambda)\log(1-\lambda).
    \label{eq:binary-entropy-ch4}
\end{equation}
Here $h_2$ denotes the binary entropy. To understand where the entropy appears, we must consider many copies collectively.

\paragraph{The many-copy concentration protocol.}
For the state in Eq.~\eqref{eq:concentration-qubit-state}, $n$ copies can be written as
\begin{equation}
	\ket{\psi}^{\otimes n}
	=
	\sum_{\bm x\in\{0,1\}^n}
	\lambda^{(n-|\bm x|)/2}
	(1-\lambda)^{|\bm x|/2}
	\ket{\bm x}_A\ket{\bm x}_B,
	\label{eq:n-copy-schmidt-expansion}
\end{equation}
where $\bm x=x_1x_2\cdots x_n$ is a binary string and $|\bm x|$ denotes its number of ones.

Alice now measures only the total number of excitations,
\begin{equation}
	k=|\bm x|,
\end{equation}
without learning which particular string $\bm x$ occurred. Because every string with the same value of $k$ has exactly the same Schmidt amplitude in Eq.~\eqref{eq:n-copy-schmidt-expansion}, conditioning on the outcome $k$ produces
\begin{equation}
	\ket{\Psi_k}
	=
	\frac{1}{\sqrt{\binom nk}}
	\sum_{|\bm x|=k}
	\ket{\bm x}_A\ket{\bm x}_B.
	\label{eq:schmidt-projection-state}
\end{equation}

This is already a maximally entangled state. Indeed, its Schmidt decomposition contains
\begin{equation}
	D_k=\binom nk
	\label{eq:type-class-dimension}
\end{equation}
equal Schmidt probabilities, each equal to $1/D_k$.

Alice and Bob may independently relabel the strings of weight $k$ as
\begin{equation}
	\bm x_0,\bm x_1,\ldots,\bm x_{D_k-1}
	\quad\longleftrightarrow\quad
	0,1,\ldots,D_k-1.
\end{equation}
These are merely local changes of basis, after which
\begin{equation}
	\ket{\Psi_k}
	\simeq
	\frac{1}{\sqrt{D_k}}
	\sum_{j=0}^{D_k-1}
	\ket{j}_A\ket{j}_B
	\equiv
	\ket{\Phi_{D_k}}.
	\label{eq:max-entangled-Dk}
\end{equation}

If $D_k=2^{m_k}$, writing the label $j$ in binary immediately gives
\begin{align}
	\ket{\Phi_{D_k}}
	&=
	\frac{1}{\sqrt{2^{m_k}}}
	\sum_{j=0}^{2^{m_k}-1}
	\ket{j}_A\ket{j}_B
	\nonumber\\
	&=
	\ket{\Phi^+}^{\otimes m_k}.
	\label{eq:max-entangled-to-bell-pairs}
\end{align}
Thus a maximally entangled state of Schmidt rank $2^{m_k}$ is exactly $m_k$ Bell pairs, up to local basis relabeling.

When $D_k$ is not exactly a power of two, an additional LOCC step can extract
\begin{equation}
	m_k=
	\left\lfloor
	\log D_k
	\right\rfloor
	\label{eq:number-extracted-ebits}
\end{equation}
Bell pairs. The difference between $\log D_k$ and $m_k$ is smaller than one ebit, and therefore becomes negligible compared with $n$ in the many-copy limit. This conversion can be deterministic: the uniform probability vector of length $D_k$ is majorized by the uniform vector of length $2^{m_k}$ padded with zeros, so Nielsen's criterion applies.

The probability of obtaining the outcome $k$ is
\begin{equation}
	p_k
	=
	\binom nk
	\lambda^{n-k}(1-\lambda)^k.
	\label{eq:binomial-type-probability}
\end{equation}
This is an ordinary binomial distribution. For large $n$, the overwhelming majority of its probability is concentrated around
\begin{equation}
	\frac{k}{n}\simeq1-\lambda.
	\label{eq:typical-weight}
\end{equation}
For these typical outcomes, Stirling's approximation gives
\begin{equation}
	\log\binom nk
	=
	n\,h_2\!\left(\frac{k}{n}\right)
	+O(\log n),
	\label{eq:binomial-asymptotics}
\end{equation}
where
\begin{equation}
	h_2(p)
	=
	-p\log p-(1-p)\log(1-p)
\end{equation}
is the binary entropy.

Using Eq.~\eqref{eq:typical-weight},
\begin{equation}
	\frac{m_k}{n}
	\simeq
	h_2(1-\lambda)
	=
	h_2(\lambda)
	=
	E(\psi).
\end{equation}
For any fixed $\delta>0$ with $E(\psi)>\delta$, the probability that $m_k\ge\lfloor n(E(\psi)-\delta)\rfloor$ approaches one by the law of large numbers. Surplus pairs may be discarded, giving a fixed-output protocol with vanishing failure probability. A sequence of tolerances tending sufficiently slowly to zero yields, with probability approaching one as $n\rightarrow\infty$,
\begin{equation}
	\ket{\psi}^{\otimes n}
	\xrightarrow{\mathrm{LOCC}}
	\ket{\Phi^+}^{\otimes m},
	\qquad
	m=nE(\psi)+o(n),
	\label{eq:asymptotic-concentration}
\end{equation}
where $o(n)$ denotes corrections that grow more slowly than $n$. Equivalently,
\begin{equation}
	\lim_{n\rightarrow\infty}\frac{m}{n}
	=
	E(\psi).
	\label{eq:concentration-rate}
\end{equation}

Optimality follows from strong monotonicity: a protocol producing $m$ exact Bell pairs with probability $p_{\mathrm{succ}}$ satisfies $p_{\mathrm{succ}}m\le nE(\psi)$. As $p_{\mathrm{succ}}\to1$, the rate cannot exceed $E(\psi)$. The origin of the entropy is therefore concrete. The local measurement projects the many-copy state onto a subspace containing $\binom nk$ equally weighted Schmidt terms, and the logarithm of this number is precisely what approaches $nE(\psi)$.

For a general Schmidt spectrum $\{\lambda_k\}$, the same argument applies with the occupation number of each Schmidt label replacing the single excitation number. Binomial coefficients are then replaced by multinomial coefficients, and the asymptotic logarithm of the number of typical Schmidt sequences becomes
\begin{equation}
	n\left(-\sum_k\lambda_k\log\lambda_k\right)
	=
	nE(\psi).
\end{equation}

\paragraph{Entanglement dilution.}
The reverse task is called \emph{entanglement dilution}. Alice and Bob start from a supply of Bell pairs and use LOCC to prepare many copies of a desired partially entangled state:
\begin{equation}
	\ket{\Phi^+}^{\otimes m}
	\xrightarrow{\mathrm{LOCC}}
	\ket{\psi}^{\otimes n}.
	\label{eq:entanglement-dilution}
\end{equation}

A naive strategy would consume one Bell pair for every copy of $\ket{\psi}$. Alice could prepare one copy of $\ket{\psi}$ entirely in her laboratory and transfer Bob's qubit using quantum teleportation, the LOCC protocol developed in Section~\ref{sec:ch4-teleportation}. It transfers one qubit state (including its correlations with another system) using one shared Bell pair and two classical bits. Repeating the procedure $n$ times would consume $n$ Bell pairs, irrespective of how weakly entangled $\ket{\psi}$ is.

For $0<\lambda<1$, the law of large numbers applied to the independent Schmidt labels gives a set of typical sequences with total squared amplitude tending to one. For any fixed $\delta>0$, the probability of each typical sequence lies between $2^{-n(E(\psi)+\delta)}$ and $2^{-n(E(\psi)-\delta)}$; hence their number is at most $2^{n(E(\psi)+\delta)}$. In the limit of vanishing tolerance, to leading exponential order,
\begin{equation}
	D_{\mathrm{typ}}
	\simeq
	2^{\,nE(\psi)}.
	\label{eq:typical-schmidt-dimension}
\end{equation}
Projecting $\ket{\psi}^{\otimes n}$ onto these sequences and normalizing gives a state whose squared overlap with the target equals their total probability, which tends to one. By the pure-state relation between trace distance and squared overlap in Sec.~\ref{sec:helstrom-pure-ch3}, the approximation error therefore tends to zero.

Alice may first prepare this approximate joint state locally, keeping both subsystems in her laboratory. She then has to transfer only the subsystem that will eventually belong to Bob. Since its relevant Hilbert space has dimension approximately
\begin{equation}
	2^{\,nE(\psi)},
\end{equation}
it can be represented by approximately $nE(\psi)$ qubits. Teleporting those qubits requires approximately $nE(\psi)$ shared Bell pairs. Thus, for any fixed $\delta>0$ and sufficiently large $n$, the compressed register can be teleported using at most $\lceil n(E(\psi)+\delta)\rceil$ Bell pairs, whose leading bound is
\begin{equation}
	n\bigl(E(\psi)+\delta\bigr)
\end{equation}
Bell pairs, with an error that tends to zero as $n$ increases.

Taking the asymptotic limit and then $\delta\rightarrow0$ gives
\begin{equation}
	\lim_{n\rightarrow\infty}\frac{m}{n}
	=
	E(\psi).
	\label{eq:dilution-rate}
\end{equation}

This rate cannot be improved below $E(\psi)$. The initial $m$ Bell pairs contain $m$ ebits, while the target state $\ket{\psi}^{\otimes n}$ has entanglement entropy
\begin{equation}
	E(\psi^{\otimes n})
	=
	nE(\psi)
\end{equation}
by additivity. Let $\rho_n$ be the possibly mixed output of an LOCC protocol, with trace distance from $\proj{\psi^{\otimes n}}$ tending to zero. The entanglement of formation $E_F$ is the infimum of the average pure-state entanglement $\sum_i p_i E(\psi_i)$ over all pure-state ensembles of a density matrix. It equals $E$ on pure states and is an LOCC monotone, as discussed in Sec.~\ref{sec:mixed-convex-roof}. Its asymptotic continuity~\cite{nielsen2000continuity} implies $E_F(\rho_n)=nE(\psi)+o(n)$, since the logarithm of the local Hilbert-space dimension grows linearly with $n$. Thus $m\ge E_F(\rho_n)=nE(\psi)+o(n)$, giving the converse even for mixed outputs. The same continuity argument bounds approximate fixed-output concentration: $nE(\psi)\ge m-o(m)$ for outputs approaching $m$ Bell pairs in trace distance. The product-state case has zero conversion rate.

\paragraph{Asymptotic reversibility.}
We have therefore obtained the same rate in the two directions:
\begin{equation}
	\ket{\psi}^{\otimes n}
	\xrightarrow{\mathrm{concentration}}
	\ket{\Phi^+}^{\otimes nE(\psi)}
\end{equation}
and
\begin{equation}
	\ket{\Phi^+}^{\otimes nE(\psi)}
	\xrightarrow{\mathrm{dilution}}
	\ket{\psi}^{\otimes n},
\end{equation}
where both expressions are understood asymptotically, with sublinear corrections and conversion errors that vanish as $n\rightarrow\infty$.

This is what is meant by saying that bipartite pure-state entanglement is \emph{asymptotically reversible} under LOCC:
\begin{equation}
	\ket{\psi}^{\otimes n}
	\;\underset{\mathrm{dilution}}{\overset{\mathrm{concentration}}{\rightleftarrows}}\;
	\ket{\Phi^+}^{\otimes nE(\psi)}
	\qquad
	(n\rightarrow\infty).
	\label{eq:pure-entanglement-reversibility}
\end{equation}

The entanglement entropy therefore gives the reversible conversion rate:
\begin{equation}
	\boxed{
		E(\psi)
		=
		\text{asymptotic number of ebits per copy}
	}
\end{equation}
both as the amount of maximally entangled resource that can be extracted from a bipartite pure state and as the amount required to create it. In the notation used for general mixed states, this result may be summarized as
\begin{equation}
	E_D(\psi)=E_C(\psi)=E(\psi)
\end{equation}
for every bipartite pure state. The equality is special to pure states: for mixed
states, distillation and formation are generally irreversible processes.

\section{Teleportation: consuming an ebit to transmit a qubit state}
\index{Quantum teleportation}%
\label{sec:ch4-teleportation}
Suppose Alice possesses an unknown qubit
\begin{equation}
    \ket\psi_S=\alpha\ket0+\beta\ket1,
    \qquad |\alpha|^2+|\beta|^2=1,
\end{equation}
and Alice and Bob share one Bell pair $\ket{\Phi^+}_{AB}$. Alice holds $S$ and $A$, while Bob holds $B$. The teleportation protocol was introduced in Ref.~\cite{bennett1993teleport}.

The key identity is obtained by rewriting the joint state in the Bell basis of Alice's two qubits:
\begin{align}
    \ket\psi_S\ket{\Phi^+}_{AB}
    =\frac12\bigl[&
    \ket{\Phi^+}_{SA}\ket\psi_B
    +\ket{\Phi^-}_{SA}Z\ket\psi_B\nonumber\\
    &+\ket{\Psi^+}_{SA}X\ket\psi_B
    +\ket{\Psi^-}_{SA}XZ\ket\psi_B
    \bigr].
    \label{eq:ch4-teleportation-identity}
\end{align}
The formula can be checked directly by expanding the four Bell states in the computational basis.

Alice now performs a Bell-basis measurement on $SA$. Each of the four outcomes occurs with probability $1/4$, independently of $\alpha$ and $\beta$. Bob's qubit is left in one of four states related to $\ket\psi$ by a known Pauli operation:
\begin{center}
\begin{tabular}{ccc}
\toprule
Alice's outcome & Bob's state & Bob applies \\
\midrule
$\Phi^+$ & $\ket\psi$ & $\id$ \\
$\Phi^-$ & $Z\ket\psi$ & $Z$ \\
$\Psi^+$ & $X\ket\psi$ & $X$ \\
$\Psi^-$ & $XZ\ket\psi$ & $ZX$ up to phase \\
\bottomrule
\end{tabular}
\end{center}
Alice communicates the two-bit result, Bob performs the correction, and his qubit becomes exactly $\ket\psi$.

The resource accounting is therefore
\begin{equation}
    1\ \text{ebit}+2\ \text{classical bits}
    \longrightarrow
    1\ \text{transmitted qubit state}.
    \label{eq:ch4-teleportation-resource}
\end{equation}
The Bell pair is consumed. Alice never learns the amplitudes $\alpha$ and $\beta$, and her Bell outcome contains no information about them. The protocol does not clone the state: after Alice's measurement, the original input no longer exists as an independent copy. It also does not permit faster-than-light signaling, because Bob cannot know which correction to apply before the classical message arrives.

Teleportation shows precisely in what sense entanglement is a resource. LOCC alone cannot transmit an unknown quantum state, but LOCC plus a pre-shared ebit can.

\section{Superdense coding: one transmitted qubit, two classical bits}
\index{Superdense coding}%
Dense coding reverses the logic. Alice and Bob again start with $\ket{\Phi^+}_{AB}$. Alice wants to communicate one of four classical messages. The dense-coding protocol~\cite{bennett1992dense} proceeds as follows. She applies one of four local operations to her qubit:
\begin{center}
\begin{tabular}{cc}
\toprule
Alice applies & Joint state \\
\midrule
$\id$ & $\ket{\Phi^+}$ \\
$Z$ & $\ket{\Phi^-}$ \\
$X$ & $\ket{\Psi^+}$ \\
$XZ$ & $\ket{\Psi^-}$ up to a global phase \\
\bottomrule
\end{tabular}
\end{center}
She then physically sends her qubit to Bob. Bob now holds both qubits and performs a Bell-basis measurement. Because the four Bell states are mutually orthogonal, he identifies the message perfectly and therefore recovers two classical bits.

The resource relation is
\begin{equation}
    1\ \text{ebit}+1\ \text{transmitted qubit}
    \longrightarrow
    2\ \text{classical bits}.
    \label{eq:ch4-dense-resource}
\end{equation}
This does not contradict the Holevo bound for an unassisted qubit. Without correlated side information, a single two-dimensional carrier cannot yield more than one bit of accessible classical information. Dense coding starts from a different physical situation: Bob already holds one half of an entangled pair. After Alice sends her qubit, the information is encoded in four orthogonal states of the \emph{four-dimensional joint Hilbert space}. The extra capacity is not hidden inside Alice's isolated qubit; it is enabled by the pre-shared entanglement.

\section{Entanglement witnesses}
\index{Entanglement witness}%
    \label{sec:entanglement-witnesses-ch4}
The geometry in Fig.~\ref{fig:ch4-separable-witness-geometry} suggests a direct experimental strategy. The convexity of the separable set allows a hyperplane to separate some entangled states from all separable states. In quantum mechanics a linear functional of the state has the form $\rho\mapsto\Tr(W\rho)$ for a Hermitian operator $W$.

\begin{definition}[Entanglement witness]
A Hermitian operator $W$ is an entanglement witness if
\begin{equation}
    \Tr(W\sigma)\ge0
    \qquad\text{for every separable state }\sigma,
    \label{eq:ch4-witness-separable}
\end{equation}
and if there exists at least one entangled state $\rho$ for which
\begin{equation}
    \Tr(W\rho)<0.
    \label{eq:ch4-witness-detect}
\end{equation}
\end{definition}

A negative expectation value therefore certifies entanglement. For further mixed-state criteria and measures, see Chapter~\ref{chap:mixed-state-entanglement} and Ref.~\cite{RevModPhys.81.865}. A nonnegative value does \emph{not} certify separability, because a given witness detects only part of the entangled region.

\subsection{A witness tailored to $\ket{\Phi^+}$}
Consider
\begin{equation}
    W_{\Phi^+}=\frac12\id_{AB}-\proj{\Phi^+}.
    \label{eq:ch4-witness-phi}
\end{equation}
For a normalized product state $\ket a\ket b$,
\begin{equation}
    \abs{\braket{ab|\Phi^+}}^2\le\frac12.
    \label{eq:ch4-product-overlap-bound}
\end{equation}
To verify this directly, write $\ket a=a_0\ket0+a_1\ket1$ and $\ket b=b_0\ket0+b_1\ket1$. Then
\begin{equation}
    \abs{\braket{ab|\Phi^+}}^2
    =\frac12\abs{a_0^*b_0^*+a_1^*b_1^*}^2
    \le\frac12
\end{equation}
by Cauchy--Schwarz. Hence
\begin{equation}
    \bra{ab}W_{\Phi^+}\ket{ab}\ge0.
\end{equation}
A separable mixed state is a convex combination of product states, so linearity extends the same inequality to every separable $\sigma$.

On the target Bell state,
\begin{equation}
    \bra{\Phi^+}W_{\Phi^+}\ket{\Phi^+}
    =-\frac12,
\end{equation}
so the witness detects it.

The specificity of the witness is equally important. Since the other three Bell states are orthogonal to $\ket{\Phi^+}$,
\begin{equation}
    \bra{\Phi^-}W_{\Phi^+}\ket{\Phi^-}
    =\bra{\Psi^+}W_{\Phi^+}\ket{\Psi^+}
    =\bra{\Psi^-}W_{\Phi^+}\ket{\Psi^-}
    =\frac12.
\end{equation}
They are maximally entangled, but this particular witness does not detect them. For product states it never gives a false negative expectation value; for instance
\begin{equation}
    \bra{00}W_{\Phi^+}\ket{00}=0,
    \qquad
    \bra{01}W_{\Phi^+}\ket{01}=\frac12.
\end{equation}
Thus a witness is a targeted detector, not a universal entanglement meter.

Using the Pauli decomposition
\begin{equation}
    \proj{\Phi^+}
    =\frac14\left(
    \id\otimes\id+X\otimes X-Y\otimes Y+Z\otimes Z
    \right),
\end{equation}
we obtain
\begin{equation}
    W_{\Phi^+}
    =\frac14\left(
    \id\otimes\id-X\otimes X+Y\otimes Y-Z\otimes Z
    \right).
    \label{eq:ch4-witness-pauli}
\end{equation}
Its expectation value can therefore be estimated from three local correlators, $\langle X\otimes X\rangle$, $\langle Y\otimes Y\rangle$, and $\langle Z\otimes Z\rangle$. By contrast, an arbitrary two-qubit density matrix contains fifteen independent real parameters and full state tomography must determine enough independent observables to reconstruct all of them. A witness can therefore be dramatically more economical when the experimental question is only whether a particular kind of entanglement is present. The price is that it is one-sided and state-specific.

\section{Bell nonlocality and hidden variables}
\index{Bell nonlocality}\index{Local hidden-variable model}%
Entanglement and Bell nonlocality answer different questions. Entanglement is a property of the quantum state: it asks whether the state can be prepared from local states and classical coordination. Bell nonlocality is a statement about observable probabilities: it asks whether the statistics produced in a distant-laboratory experiment can be reproduced by a local hidden-variable model.

\subsection{The Bell experiment as a statistical test}
Consider a source that repeatedly sends one subsystem to Alice and one to Bob. On every run Alice chooses one of two measurement settings, $x\in\{0,1\}$, and obtains an outcome $a\in\{+1,-1\}$. Bob independently chooses $y\in\{0,1\}$ and obtains $b\in\{+1,-1\}$. After many runs, the experiment determines four conditional distributions
\begin{equation}
    p(a,b|x,y),
\end{equation}
one for each pair of settings $(x,y)$. The corresponding correlator is
\begin{equation}
    E_{xy}
    =\sum_{a,b=\pm1}ab\,p(a,b|x,y)
    =\langle A_xB_y\rangle.
    \label{eq:ch4-bell-correlator}
\end{equation}
The crucial point is that $A_0$ and $A_1$ are alternative measurements: they are not jointly performed on the same copy, and the same is true for $B_0$ and $B_1$. A Bell inequality asks whether all four experimentally accessible distributions can nevertheless be understood as different views of one common local classical model.

\subsection{Local hidden-variable models}
A local hidden-variable model assumes that every emitted pair is associated with some shared variable $\lambda$, distributed according to $q(\lambda)$. The variable may encode an arbitrarily complicated classical description of the preparation. The model is local when the outcome statistics factorize as
\begin{equation}
    p(a,b|x,y)
    =\int\diff\lambda\,q(\lambda)
    p_A(a|x,\lambda)
    p_B(b|y,\lambda).
    \label{eq:ch4-lhv-model}
\end{equation}
Thus Alice's response may depend on her setting $x$ and on the shared variable $\lambda$, but not on Bob's choice $y$; symmetrically, Bob's response does not depend on $x$. One also assumes \emph{measurement-setting independence}: the distribution $q(\lambda)$ describing the source is independent of which settings are subsequently chosen.

Define the conditional mean outcomes
\begin{equation}
    a_x(\lambda)=\sum_{a=\pm1}a\,p_A(a|x,\lambda),
    \qquad b_y(\lambda)=\sum_{b=\pm1}b\,p_B(b|y,\lambda).
    \label{eq:ch4-deterministic-responses}
\end{equation}
Both lie in $[-1,1]$. Equation~\eqref{eq:ch4-lhv-model} gives $E_{xy}=\int\diff\lambda\,q(\lambda)a_x(\lambda)b_y(\lambda)$.

\subsection{Deriving the Clauser–Horne–Shimony–Holt inequality}
\index{CHSH inequality}%
The Clauser–Horne–Shimony–Holt (CHSH) combination~\cite{chsh1969} is
\begin{equation}
    \mathcal S
    =E_{00}+E_{01}+E_{10}-E_{11}
    =\langle A_0B_0\rangle
    +\langle A_0B_1\rangle
    +\langle A_1B_0\rangle
    -\langle A_1B_1\rangle.
    \label{eq:ch4-chsh-expression}
\end{equation}
For one fixed value of the hidden variable, the corresponding quantity is
\begin{align}
    s(\lambda)
    &=a_0b_0+a_0b_1+a_1b_0-a_1b_1\\
    &=a_0(b_0+b_1)+a_1(b_0-b_1).
    \label{eq:ch4-chsh-single-lambda}
\end{align}
Using $|a_0|,|a_1|\leq1$ and the identity $|b_0+b_1|+|b_0-b_1|=2\max(|b_0|,|b_1|)$, we obtain
\begin{equation}
    |s(\lambda)|\leq |b_0+b_1|+|b_0-b_1|\leq2.
\end{equation}
Averaging over $\lambda$ cannot increase the absolute value, and one obtains
\begin{equation}
    \boxed{\abs{\mathcal S}\le2.}
    \label{eq:ch4-chsh-classical-bound}
\end{equation}
This bound follows from the local hidden-variable structure in Eq.~\eqref{eq:ch4-lhv-model}. An experiment that finds $\abs{\mathcal S}>2$ therefore rules out that entire class of models, provided the assumptions entering the Bell test are satisfied.

\subsection{Quantum prediction for the singlet}
\index{Bell states!singlet correlations}%
Quantum mechanics replaces the four response functions by four observables. Consider the singlet
\begin{equation}
    \ket{\Psi^-}=\frac{\ket{01}-\ket{10}}{\sqrt2}.
\end{equation}
It has perfect anticorrelation along every common spin direction. More precisely,
\begin{equation}
    \langle\Psi^-|\sigma_i\otimes\sigma_j|\Psi^-\rangle=-\delta_{ij},
\end{equation}
and therefore, for arbitrary unit vectors $\bm a$ and $\bm b$,
\begin{equation}
    \left\langle
    (\bm a\cdot\bm\sigma)\otimes
    (\bm b\cdot\bm\sigma)
    \right\rangle_{\Psi^-}
    =-\bm a\cdot\bm b.
    \label{eq:ch4-singlet-correlator}
\end{equation}
The correlation depends only on the relative angle between the two measurement directions. Choose four coplanar settings,
\begin{equation}
    A_0=Z,
    \qquad
    A_1=X,
    \qquad
    B_0=\frac{Z+X}{\sqrt2},
    \qquad
    B_1=\frac{Z-X}{\sqrt2}.
    \label{eq:ch4-chsh-settings}
\end{equation}
Alice's axes are separated by $90^\circ$, while Bob's lie halfway between them. Using Eq.~\eqref{eq:ch4-singlet-correlator},
\begin{center}
\begin{tabular}{c|c}
\toprule
correlator & value on $\ket{\Psi^-}$\\
\midrule
$\langle A_0B_0\rangle$ & $-1/\sqrt2$\\
$\langle A_0B_1\rangle$ & $-1/\sqrt2$\\
$\langle A_1B_0\rangle$ & $-1/\sqrt2$\\
$\langle A_1B_1\rangle$ & $+1/\sqrt2$\\
\bottomrule
\end{tabular}
\end{center}
Consequently,
\begin{equation}
    \mathcal S=-2\sqrt2,
    \qquad
    \boxed{\abs{\mathcal S}=2\sqrt2>2.}
    \label{eq:ch4-chsh-violation}
\end{equation}
The local-hidden-variable ceiling is $2$, whereas quantum mechanics predicts $2\sqrt2$ for this state and these settings. The four measured correlations suffice to test the inequality.

\subsection[The Tsirelson bound]{The Tsirelson bound}
\index{Tsirelson bound}%

For dichotomic quantum observables with $A_x^2=B_y^2=\id$, define
\begin{equation}
    \mathcal B
    =A_0\otimes(B_0+B_1)
    +A_1\otimes(B_0-B_1).
\end{equation}
A direct multiplication gives
\begin{equation}
    \mathcal B^2
    =4\id-[A_0,A_1]\otimes[B_0,B_1].
\end{equation}
Since $\norm{A_x}=\norm{B_y}=1$,
\begin{equation}
    \norm{[A_0,A_1]}\le2,
    \qquad
    \norm{[B_0,B_1]}\le2.
\end{equation}
Therefore $\norm{\mathcal B^2}\le8$ and
\begin{equation}
    \abs{\langle\mathcal B\rangle}
    \le\norm{\mathcal B}
    \le2\sqrt2.
\end{equation}
This is the Tsirelson bound~\cite{tsirelson1980}. The settings used above attain this quantum maximum on the singlet. Quantum correlations therefore exceed the local-hidden-variable bound but still obey a strict bound.

\subsection{What the violation means physically}
The physical content is stronger than ``the two particles are highly correlated.'' Shared classical randomness can generate perfect correlations or anticorrelations for a fixed choice of measurements. What it cannot do is reproduce the entire pattern of correlations required by the four incompatible setting pairs while retaining the local structure of Eq.~\eqref{eq:ch4-lhv-model}.

It is also useful to separate three statements that are sometimes conflated:
\begin{enumerate}
    \item \textbf{Bell's theorem does not rule out hidden variables in general.} It rules out hidden-variable descriptions satisfying the local factorization and setting-independence assumptions above. A hidden-variable theory that is explicitly nonlocal is not excluded by the CHSH argument.
    \item \textbf{Bell violation does not enable faster-than-light signaling.} Quantum theory still predicts that Alice's marginal distribution $p(a|x)$ is independent of Bob's setting $y$, and conversely. The nonclassicality resides in the joint distribution, not in a controllable signal.
    \item \textbf{Entanglement and Bell nonlocality are not synonymous.} Bell violation certifies entanglement, but an entangled mixed state need not violate CHSH for a given measurement scenario. Bell nonlocality is therefore a stronger requirement than entanglement itself.
\end{enumerate}

In many informal presentations the assumptions behind Eq.~\eqref{eq:ch4-lhv-model} are summarized by the phrase \emph{local realism}. That shorthand can obscure what is actually used in the derivation. The observed probabilities are incompatible with any model built from a common cause $\lambda$, local response functions, and measurement-setting independence. This is the sense in which Bell tests constrain the possible underlying, or ontological, descriptions of quantum correlations.

\section{Conclusions}
The structure of bipartite entanglement determines its usefulness as a resource. For pure states, the Schmidt spectrum determines the entanglement, while von Neumann and R\'enyi entropies provide complementary scalar summaries of that spectrum. The von Neumann entropy is especially important because it behaves as the asymptotic currency of bipartite pure-state entanglement.

For mixed states, separability is a convex-decomposition property rather than a statement about one preferred ensemble. Declaring LOCC to be free turns separable states into the free sector of an entanglement resource theory and motivates entanglement monotones. Teleportation and dense coding demonstrate that an ebit enables quantum communication protocols, while witnesses show that entanglement can often be certified with far less information than full state tomography. CHSH violation goes beyond entanglement detection: it rules out local hidden-variable explanations of the observed correlations.

The next module asks what happens when quantum systems are not perfectly isolated. Later chapters will address the detection and quantification of entanglement in mixed states arising from noise and dissipation.

\chapterguide{
\item Distinguish the structural diagnosis of entanglement from its use as a resource.
\item Know the von Neumann and R\'enyi entanglement entropies for pure states and the main properties that follow from the Schmidt spectrum.
\item Explain why mixed-state separability is an existential convex-decomposition property and why the separable set is convex.
\item Define free operations, free states, and resource monotones, and specialize them to LOCC and entanglement.
\item Account explicitly for the resources consumed and produced in teleportation and dense coding.
\item Distinguish an entanglement witness from a Bell-nonlocality test.
}{
\item Why does the Schmidt spectrum contain all local-unitary-invariant information about a bipartite pure state?
\item Why can a separable density matrix admit a decomposition into entangled pure states without contradiction?
\item Why must every entanglement monotone be invariant under local unitaries?
\item Why does superdense coding not contradict the Holevo bound for an unassisted single qubit?
\item What assumptions are encoded in the local hidden-variable factorization, and what exactly does a CHSH violation rule out?
}{
\item For $\ket\psi=\sqrt{3/4}\ket{00}+\sqrt{1/4}\ket{11}$, compute $E$, $E_2$, $E_\infty$, and the Schmidt rank. Order the three entropies numerically.
\item \par In the teleportation protocol of Eq.~\eqref{eq:ch4-teleportation-identity}, suppose Bob receives no classical message. Compute his unconditioned state for an arbitrary pure input and explain why the shared Bell pair alone cannot transmit the input state.
\item Evaluate $W_{\Phi^+}$ on $\ket{++}$ and on $\ket{\Phi^-}$. Explain why both nonnegative answers have different physical meanings.
\item \par For a singlet, set $\bm a=\hat{\bm z}$, $\bm a' =\hat{\bm x}$ and $\bm b=\cos\theta\,\hat{\bm z}+\sin\theta\,\hat{\bm x}$, $\bm b' =\cos\theta\,\hat{\bm z}-\sin\theta\,\hat{\bm x}$, with $0\leq\theta\leq\uppi/2$. Find $|\mathcal S|$ using Eq.~\eqref{eq:ch4-chsh-expression}. For which angles is the classical bound violated, and where is the violation maximal?
}

\part{Open Systems, Monitoring, and Entanglement Dynamics}\label{part:open}
\chapter*{Module II Overview}\addcontentsline{toc}{chapter}{Module II Overview}
The second module replaces ideal isolation by effective and monitored dynamics. Quantum channels describe finite input--output transformations, while Lindblad generators organize continuous Markovian evolution and its stationary states and relaxation modes. Quantum trajectories restore the measurement record that the master equation discards, showing how one unconditional evolution can admit inequivalent monitored ensembles. The final two chapters ask how entanglement is recognized in mixed states and how it decays, or can disappear at finite time, under representative local noise processes.

\chapter[Quantum Channels and the Kraus Representation]{Quantum Channels and the Kraus Representation}
\label{chap:quantum-channels}

\section{Introduction}
The first examples of nonunitary quantum evolution have already appeared in elementary form. A state may be prepared by randomly choosing between different laboratory procedures, in which case a pure input description can become a mixed density operator once the classical preparation label is ignored. Measurements provide a second example: if an outcome is selected, the corresponding state update is generally nonunitary and occurs only with a certain probability. Finally, a system that interacts with degrees of freedom that are not subsequently observed need not evolve unitarily even though the larger closed system does.

These examples point to the same question: what is the most general physically admissible transformation of a quantum state? The answer is the formalism of \emph{quantum operations}. It includes unitary evolution, probabilistic state changes, measurements, and effective open-system dynamics within a single language.

The operator-sum, or Kraus, representation follows from system--environment dynamics and gives a compact description of general quantum operations. The Choi matrix provides an equivalent representation in which complete positivity, trace preservation, and the action of a map on the identity operator are expressed as matrix properties. Dual channels, composition, and Kraus nonuniqueness complete the description.

\section{From probabilistic preparations to quantum operations}
\index{Quantum channel}%
Let $\mathcal H_{\mathrm{in}}$ and $\mathcal H_{\mathrm{out}}$ be finite-dimensional Hilbert spaces. We denote by $\mathcal B(\mathcal H)$ the vector space of linear operators on $\mathcal H$. A quantum operation acts linearly on operators,
\begin{equation}
    \Echan:\mathcal B(\mathcal H_{\mathrm{in}})
    \longrightarrow
    \mathcal B(\mathcal H_{\mathrm{out}}).
    \label{eq:operation-map}
\end{equation}
We take $\Echan$ to be a linear map on the full operator space. Its action on density operators then fixes its action on arbitrary operators by linear extension.

To see why, suppose a source prepares $\rho_j$ with classical probability $p_j$, but the label $j$ is not retained. The physical input state is
\begin{equation}
    \rho=\sum_j p_j\rho_j.
\end{equation}
If the same physical process is applied after the preparation, ignoring the label cannot change the output statistics. Therefore
\begin{equation}
    \Echan\!\left(\sum_jp_j\rho_j\right)
    =\sum_jp_j\Echan(\rho_j).
    \label{eq:operation-convex-linearity}
\end{equation}
This convex linearity extends uniquely to an ordinary linear map on $\mathcal B(\mathcal H_{\mathrm{in}})$.

A unitary evolution is the simplest example,
\begin{equation}
    \rho\longmapsto U\rho U^\dagger.
\end{equation}
Randomly applying $U_j$ with probability $p_j$ gives
\begin{equation}
    \rho\longmapsto\sum_jp_jU_j\rho U_j^\dagger,
    \label{eq:random-unitary-intro}
\end{equation}
which can decrease the purity of a state. Discarding the classical information identifying which transformation occurred produces the mixed output.

A measurement outcome gives a different type of example. If an outcome $m$ is associated with a measurement operator $M_m$, the unnormalized conditional output is
\begin{equation}
    \Echan_m(\rho)=M_m\rho M_m^\dagger.
    \label{eq:measurement-operation}
\end{equation}
Its trace is
\begin{equation}
    p(m)=\Tr\Echan_m(\rho),
\end{equation}
and the normalized state conditioned on observing $m$ is
\begin{equation}
    \rho_m=\frac{\Echan_m(\rho)}{\Tr\Echan_m(\rho)}.
    \label{eq:normalized-conditional-operation}
\end{equation}
The unnormalized map $\Echan_m$ is linear. The normalized conditional update is generally nonlinear because its normalization factor depends on the input state.

\section{System--environment dynamics and the operator-sum representation}
\index{Kraus representation}\index{Stinespring dilation}%
An unobserved environment provides a standard source of nonunitary evolution. Let $S$ denote the system of interest and $E$ an environment initially prepared in a pure state $\ket0_E$. The environmental preparation is fixed independently of the input $\rho_S$. The composite system is closed during the interaction and therefore evolves unitarily:
\begin{equation}
    \rho_S\otimes\proj0_E
    \longmapsto
    U\bigl(\rho_S\otimes\proj0_E\bigr)U^\dagger.
\end{equation}
If the environment is not observed, the final system state is obtained by tracing it out,
\begin{equation}
    \Echan(\rho_S)
    =\Tr_E\!\left[
    U\bigl(\rho_S\otimes\proj0_E\bigr)U^\dagger
    \right].
    \label{eq:environment-channel}
\end{equation}
Choose an orthonormal basis $\{\ket\mu_E\}$ for the environment. Using the definition of the partial trace in Eq.~\eqref{eq:partial-trace-definition},
\begin{align}
    \Echan(\rho_S)
    &=\sum_\mu
    {}_E\!\bra\mu U\ket0_E\,
    \rho_S\,
    {}_E\!\bra0U^\dagger\ket\mu_E\\
    &=\sum_\mu K_\mu\rho_SK_\mu^\dagger,
    \label{eq:kraus-from-environment}
\end{align}
where
\begin{equation}
    K_\mu\equiv{}_E\!\bra\mu U\ket0_E
    :\mathcal H_S\longrightarrow\mathcal H_S.
    \label{eq:kraus-from-U}
\end{equation}
The operators $K_\mu$ are the \emph{Kraus operators}, and Eq.~\eqref{eq:kraus-from-environment} is the \emph{operator-sum representation}. See Refs.~\cite{kraus1983,stinespring1955} for the general representation and dilation results.

The normalization follows directly from unitarity. Since the output of Eq.~\eqref{eq:environment-channel} has unit trace for every normalized input,
\begin{align}
    1
    &=\Tr\Echan(\rho)
    =\sum_\mu\Tr(K_\mu\rho K_\mu^\dagger)\\
    &=\Tr\!\left[
    \rho\sum_\mu K_\mu^\dagger K_\mu
    \right].
\end{align}
Because this equality holds for every state $\rho$,
\begin{equation}
    \boxed{
    \sum_\mu K_\mu^\dagger K_\mu=\id_{\mathrm{in}}.
    }
    \label{eq:kraus-completeness}
\end{equation}
Conversely, Eq.~\eqref{eq:kraus-completeness} immediately guarantees trace preservation of the operator-sum map.

Suppose the environment is measured in the basis $\{\ket\mu_E\}$ after the interaction. Outcome $\mu$ occurs with probability
\begin{equation}
    p_\mu
    =\Tr(K_\mu\rho K_\mu^\dagger),
    \label{eq:kraus-outcome-probability}
\end{equation}
and leaves the system in the conditional state
\begin{equation}
    \rho_\mu
    =\frac{K_\mu\rho K_\mu^\dagger}{p_\mu}.
    \label{eq:kraus-conditional-state}
\end{equation}
If the environment outcome is ignored, the system state is the average
\begin{equation}
    \Echan(\rho)=\sum_\mu p_\mu\rho_\mu.
\end{equation}
The Kraus index can therefore be viewed as an unobserved classical record of different possible branches of the larger dynamics.

If the environment initially occupies a mixed state, it may be purified by introducing an additional reference system. The same construction therefore covers a general finite-dimensional initial environment.

\subsection{Trace-decreasing operations and physical probabilities}
\index{Quantum operation!trace decreasing}%
A single physical branch need not preserve trace. More generally, an operator-sum map
\begin{equation}
    \Echan(\rho)=\sum_\mu K_\mu\rho K_\mu^\dagger
    \label{eq:kraus-general-operation}
\end{equation}
is trace nonincreasing when
\begin{equation}
    \sum_\mu K_\mu^\dagger K_\mu\leq\id.
    \label{eq:kraus-tni}
\end{equation}
Indeed,
\begin{equation}
    \Tr\Echan(\rho)
    =\Tr\!\left[
    \rho\sum_\mu K_\mu^\dagger K_\mu
    \right]
    \leq\Tr\rho.
\end{equation}
For a normalized input, the number
\begin{equation}
    p(\Echan|\rho)=\Tr\Echan(\rho)
    \label{eq:operation-probability}
\end{equation}
is interpreted as the probability that this branch of the process occurs. Conditioned on its occurrence, the physical output state is $\Echan(\rho)/p(\Echan|\rho)$.

Selective measurements have the same structure. Several trace-decreasing operations $\{\Echan_m\}$ may describe mutually exclusive outcomes of a single experiment. Their sum
\begin{equation}
    \Echan_{\mathrm{tot}}=\sum_m\Echan_m
\end{equation}
is trace preserving when the list of outcomes is complete. The missing trace equals the total probability of the branches that have not been retained.

\begin{definition}[Quantum operation and quantum channel]
A finite-dimensional \emph{quantum operation} is a completely positive, trace-nonincreasing linear map. A \emph{quantum channel} is a trace-preserving quantum operation, hence a completely positive trace-preserving (CPTP) map.
\end{definition}

The data-processing inequality for quantum relative entropy used for measurements in Eq.~\eqref{eq:relative-entropy-data-processing} holds for every quantum channel~\cite{lindblad1975}.

\begin{definition}[Unital channel]
	For equal input and output dimensions, $d_{\mathrm{in}}=d_{\mathrm{out}}=d$, a quantum channel is \emph{unital} when it maps the identity operator to itself,
	\begin{equation}
		\Echan(\id)=\id.
		\label{eq:unital-definition}
	\end{equation}
	More generally, writing $\Echan(\id_{\mathrm{in}})=\id_{\mathrm{out}}$ together with trace preservation already forces $d_{\mathrm{in}}=d_{\mathrm{out}}$, since the traces of the two identities are the corresponding dimensions. In equal dimensions, unitality is equivalent to leaving the maximally mixed state invariant,
	\begin{equation}
		\Echan\!\left(\frac{\id}{d}\right)=\frac{\id}{d}.
		\label{eq:max-mixed-fixed}
	\end{equation}
\end{definition}

\section{Positivity, complete positivity, and physical consistency}
\index{Complete positivity}\index{Positive map}%
A physical map must send positive operators to positive operators. This condition is called positivity:
\begin{equation}
    X\geq0
    \quad\Longrightarrow\quad
    \Echan(X)\geq0.
\end{equation}
Positivity alone, however, is not sufficient. The system on which $\Echan$ acts may be correlated with an untouched reference $R$. A physical local transformation must therefore remain positive even when extended trivially to an arbitrary reference.

\begin{definition}[Complete positivity]
A linear map $\Echan:\mathcal B(\mathcal H_{\mathrm{in}})\to\mathcal B(\mathcal H_{\mathrm{out}})$ is \emph{completely positive} if
\begin{equation}
    \Echan\otimes{\idchan}_R
\end{equation}
is positive for every finite-dimensional reference system $R$. Here $\idchan_R$ is the identity map on operators of $R$, while $\id_R$ denotes the identity operator.
\end{definition}

Every Kraus map is completely positive. If $X\geq0$ is an operator on the joint input--reference space, then
\begin{equation}
    (\Echan\otimes{\idchan}_R)(X)
    =\sum_\mu
    (K_\mu\otimes\id_R)X(K_\mu^\dagger\otimes\id_R),
    \label{eq:kraus-implies-cp}
\end{equation}
and every term in the sum is positive.

\subsection{The transpose: positive but not completely positive}
\index{Transpose map}%
    \label{sec:transpose-positive-ch5}
The canonical counterexample is matrix transposition in a fixed basis,
\begin{equation}
    T(X)=X^{\mathsf T}.
\end{equation}
Transposition is positive. If $X\geq0$, write $X=A^\dagger A$; then
\begin{equation}
    X^{\mathsf T}=A^{\mathsf T}A^*,
\end{equation}
which is again positive.

Now let the input qubit be one half of the Bell state
\begin{equation}
    \ket{\Phi^+}
    =\frac{\ket{00}+\ket{11}}{\sqrt2}.
\end{equation}
Applying transposition only to the first qubit gives
\begin{align}
    (T\otimes{\idchan})(\proj{\Phi^+})
    =\frac12\bigl(&\ketbra{00}{00}
    +\ketbra{10}{01}
    +\ketbra{01}{10}
    +\ketbra{11}{11}\bigr).
    \label{eq:transpose-bell}
\end{align}
In the computational basis this operator is
\begin{equation}
    \frac12
    \begin{pmatrix}
        1&0&0&0\\
        0&0&1&0\\
        0&1&0&0\\
        0&0&0&1
    \end{pmatrix},
\end{equation}
with eigenvalues
\begin{equation}
    \left\{
    \frac12,\frac12,\frac12,-\frac12
    \right\}.
\end{equation}
The negative eigenvalue shows that the extended map is not positive. Transposition is therefore positive but not completely positive.

The transpose map therefore fails when it is applied locally to a subsystem that may be correlated with an untouched reference. Complete positivity excludes this failure by requiring $\Echan\otimes{\idchan}_R$ to remain positive for every reference system $R$.

\section{The Choi matrix}
\index{Choi matrix}%
\label{sec:choi-channel}
Complete positivity is defined through an arbitrary reference system, which can initially make it seem difficult to verify. The Choi construction converts this extension problem into the positivity of one finite matrix~\cite{choi1975}.

Let
\begin{equation}
    d\equiv\dim\mathcal H_{\mathrm{in}},
\end{equation}
and introduce a reference space $R\simeq\mathcal H_{\mathrm{in}}$ with the same chosen basis $\{\ket j\}$. Define the unnormalized maximally entangled vector
\begin{equation}
    \ket\Omega
    =\sum_{j=1}^{d}\ket j_{\mathrm{in}}\ket j_R,
    \qquad
    \braket{\Omega|\Omega}=d.
    \label{eq:choi-omega}
\end{equation}

\begin{definition}[Choi matrix]
The Choi matrix of a linear map $\Echan$ is
\begin{equation}
    J_\Echan
    \equiv
    (\Echan\otimes{\idchan}_R)(\proj\Omega).
    \label{eq:choi-definition-revised}
\end{equation}
With the output system written first and the reference second,
\begin{equation}
    J_\Echan
    =\sum_{i,j=1}^{d}
    \Echan(\ketbra{i}{j})\otimes\ketbra{i}{j}_R.
    \label{eq:choi-expansion}
\end{equation}
\end{definition}

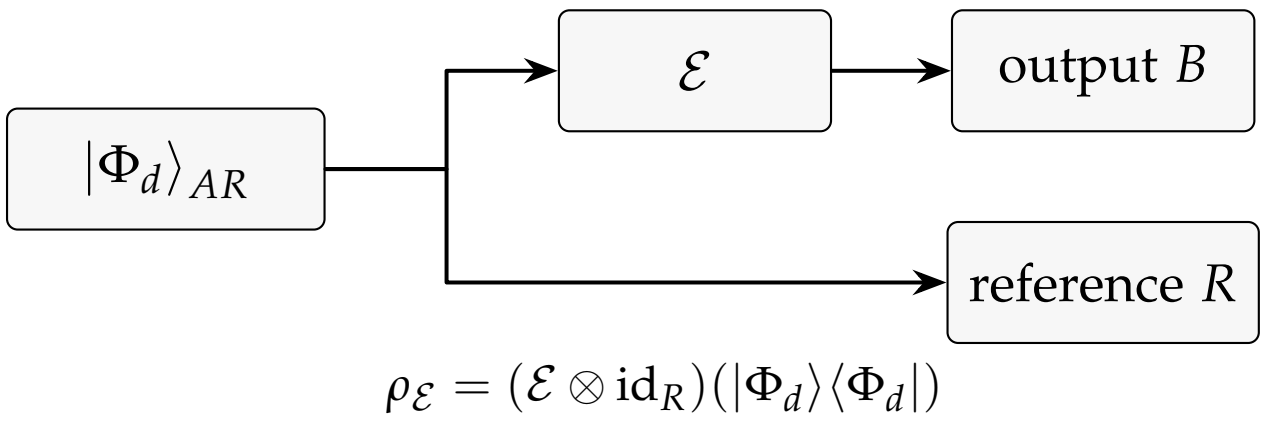
\begin{figure}[tb]
\centering
\begin{tikzpicture}[x=1cm,y=1cm]
  \node[qbox, minimum width=2.1cm] (phi) at (0,0) {$\ket{\Phi_d}_{AR}$};
  \node[qbox, minimum width=1.8cm] (chan) at (3.5,0.65) {$\Echan$};
  \node[qbox, minimum width=2.0cm] (out) at (6.2,0.65) {output $B$};
  \node[qbox, minimum width=2.0cm] (ref) at (6.2,-0.75) {reference $R$};
  \draw[qarr] (phi.east) -- ++(0.8,0) |- (chan.west);
  \draw[qarr] (chan.east) -- (out.west);
  \draw[qarr] (phi.east) -- ++(0.8,0) |- (ref.west);
  \node[qlabel, align=center] at (3.3,-1.45) {$\rho_\Echan=(\Echan\otimes{\idchan}_R)(\proj{\Phi_d})$};
\end{tikzpicture}
\caption{Construction of the normalized Choi state. One half of a maximally entangled pair is sent through the channel while the reference is left untouched. The joint output $\rho_\Echan$ determines the action of $\Echan$.}
\label{fig:choi-state-construction}
\end{figure}

We use the unnormalized vector in Eq.~\eqref{eq:choi-definition-revised} because the resulting trace and reconstruction formulas take a compact form. The normalized maximally entangled state is
\begin{equation}
    \ket{\Phi_d}=\frac{\ket\Omega}{\sqrt d},
\end{equation}
and the corresponding normalized Choi operator is
\begin{equation}
    \rho_\Echan
    \equiv\frac{J_\Echan}{d}
    =(\Echan\otimes{\idchan}_R)(\proj{\Phi_d}).
    \label{eq:normalized-choi-state}
\end{equation}
For a quantum channel, $\rho_\Echan$ is a density operator. It is prepared by starting from a maximally entangled input--reference pair and applying the channel to the input half (Fig.~\ref{fig:choi-state-construction}). Tomography of the joint output determines $\rho_\Echan$, from which the action of the channel can be reconstructed.

\subsection{Why the Choi matrix contains the whole channel}
The maximally entangled projector expands as
\begin{equation}
    \proj\Omega
    =\sum_{i,j}\ketbra{i}{j}\otimes\ketbra{i}{j}.
\end{equation}
Equation~\eqref{eq:choi-expansion} contains the images of all matrix units $\ketbra{i}{j}$. These operators form a basis of $\mathcal B(\mathcal H_{\mathrm{in}})$, so linearity fixes the action of $\Echan$ on every input operator.

Indeed, for any input operator $X$,
\begin{equation}
    \boxed{
    \Echan(X)
    =\Tr_R\!\left[
    J_\Echan
    (\id_{\mathrm{out}}\otimes X^{\mathsf T})
    \right],
    }
    \label{eq:choi-reconstruction-revised}
\end{equation}
where the transpose is taken in the basis used to define $\ket\Omega$.

To verify this formula, write $X=\sum_{m,n}X_{mn}\ketbra{m}{n}$. Then
\begin{align}
&\Tr_R\!\left[
J_\Echan(\id\otimes X^{\mathsf T})
\right]\nonumber\\
&=\sum_{i,j,m,n}X_{mn}
\Echan(\ketbra{i}{j})
\Tr\!\left(\ketbra{i}{j}\ketbra{n}{m}\right)\\
&=\sum_{i,j}X_{ij}\Echan(\ketbra{i}{j})
=\Echan(X).
\end{align}
The reconstruction formula shows that $J_\Echan$ determines the channel uniquely.

\subsection{Complete positivity becomes matrix positivity}
\index{Choi matrix!positivity}%
Complete positivity is characterized by the following theorem.

\begin{theorem}[Choi theorem]
A linear map $\Echan:\mathcal B(\mathcal H_{\mathrm{in}})\to\mathcal B(\mathcal H_{\mathrm{out}})$ is completely positive if and only if
\begin{equation}
    J_\Echan\geq0.
    \label{eq:choi-cp-criterion}
\end{equation}
\end{theorem}

\begin{guidedproof}
If $\Echan$ is completely positive, then $\Echan\otimes{\idchan}_R$ maps every positive operator to a positive operator. Since $\proj\Omega\geq0$, Eq.~\eqref{eq:choi-definition-revised} immediately gives $J_\Echan\geq0$.

For the converse, suppose $J_\Echan\geq0$ and take a spectral decomposition
\begin{equation}
    J_\Echan=\sum_\mu\ket{v_\mu}\!\bra{v_\mu},
    \label{eq:choi-spectral}
\end{equation}
where eigenvalue square roots have been absorbed into the vectors $\ket{v_\mu}$. Every vector $\ket{v_\mu}\in\mathcal H_{\mathrm{out}}\otimes\mathcal H_{\mathrm{in}}$ can be reshaped into an operator $K_\mu:\mathcal H_{\mathrm{in}}\to\mathcal H_{\mathrm{out}}$ according to
\begin{equation}
    \ket{v_\mu}
    =\sum_j K_\mu\ket j\otimes\ket j.
    \label{eq:choi-vectorization}
\end{equation}
Substituting Eq.~\eqref{eq:choi-spectral} into the reconstruction formula gives
\begin{equation}
    \Echan(X)=\sum_\mu K_\mu X K_\mu^\dagger.
    \label{eq:choi-to-kraus}
\end{equation}
Equation~\eqref{eq:kraus-implies-cp} then proves that $\Echan$ is completely positive.
\end{guidedproof}

In finite dimension it is sufficient to use a reference system of dimension $d_{\mathrm{in}}$ when testing complete positivity. The converse part of the proof also constructs a Kraus representation for every finite-dimensional completely positive map.

\subsection{Trace preservation, unitality, and partial traces of the Choi matrix}
\index{Trace preservation}\index{Unital channel}\index{Choi matrix!partial traces}%
The Choi matrix also packages the normalization properties of the map. Taking the trace over the output system in Eq.~\eqref{eq:choi-expansion} gives
\begin{equation}
    \Tr_{\mathrm{out}}J_\Echan
    =\sum_{i,j}\Tr\!\left[\Echan(\ketbra{i}{j})\right]
    \ketbra{i}{j}.
\end{equation}
Therefore
\begin{equation}
    \boxed{
    \Echan\ \text{is trace preserving}
    \quad\Longleftrightarrow\quad
    \Tr_{\mathrm{out}}J_\Echan=\id_R.
    }
    \label{eq:choi-tp-condition}
\end{equation}
For the normalized Choi state this becomes
\begin{equation}
    \Tr_{\mathrm{out}}\rho_\Echan=\frac{\id_R}{d}.
\end{equation}
For a trace-preserving map, the reduced state of the untouched reference remains $\id_R/d$ in the normalized Choi state. This is a special case of the invariance of the untouched marginal under a local trace-preserving operation: for any reference observable $B$, cyclicity of the trace and $\sum_\mu K_\mu^\dagger K_\mu=\id$ leave the expectation of $\id\otimes B$ unchanged. The defining property of the reduced state, Eq.~\eqref{eq:partial-trace-operational}, then gives the invariance.

Tracing instead over the reference gives
\begin{equation}
    \Tr_R J_\Echan
    =\sum_i\Echan(\proj i)
    =\Echan(\id_{\mathrm{in}}).
    \label{eq:choi-unital-partial-trace}
\end{equation}
Hence, when input and output dimensions coincide,
\begin{equation}
    \boxed{
    \Echan\ \text{is unital}
    \quad\Longleftrightarrow\quad
    \Tr_RJ_\Echan=\id_{\mathrm{out}}.
    }
    \label{eq:choi-unital-condition}
\end{equation}
For equal input and output dimensions, a channel is simultaneously trace preserving and unital exactly when both marginals of its normalized Choi state are maximally mixed. For unequal dimensions, a maximally mixed output marginal means $\Echan(\id_{\mathrm{in}}/d_{\mathrm{in}})=\id_{\mathrm{out}}/d_{\mathrm{out}}$.

Finally, the spectral decomposition in Eq.~\eqref{eq:choi-spectral} shows that
\begin{equation}
    \rank J_\Echan
\end{equation}
is the minimum number of Kraus operators required to represent the map. Every Kraus operator contributes at most one rank-one term to the Choi matrix, so a shorter representation is impossible. A Kraus representation with this minimum number of operators is called minimal.

\begin{example}[Choi matrix of a probabilistic phase flip]
Consider
\begin{equation}
    \Echan_p(\rho)=(1-p)\rho+pZ\rho Z.
    \label{eq:phase-flip-example-choi}
\end{equation}
For a qubit, applying the map to one half of $\ket{\Phi^+}$ gives
\begin{equation}
    \rho_{\Echan_p}
    =(1-p)\proj{\Phi^+}+p\proj{\Phi^-}.
    \label{eq:phase-flip-choi-state}
\end{equation}
The normalized Choi matrix is manifestly positive and has eigenvalues $1-p$, $p$, $0$, $0$. Thus the channel is completely positive and, for $0<p<1$, has Choi rank two, matching the two Kraus operators $\sqrt{1-p}\,\id$ and $\sqrt p\,Z$.
\end{example}

\section{Dual channels and unitality}
\index{Dual channel}\index{Trace distance!contractivity}%
    \label{sec:dual-channels-ch5}
So far channels have been written in the Schr\"odinger picture, where states evolve and observables are held fixed. In the Heisenberg picture the map acts on observables while the state is kept fixed.

\begin{definition}[Dual map]
The dual, or adjoint, of a Hermiticity-preserving linear map $\Echan$ is the map $\Echan^\dagger$ defined by
\begin{equation}
    \Tr\!\left[A\,\Echan(B)\right]
    =\Tr\!\left[\Echan^\dagger(A)\,B\right]
    \label{eq:dual-definition}
\end{equation}
for all operators $A$ and $B$ of compatible dimensions.
\end{definition}

If
\begin{equation}
    \Echan(B)=\sum_\mu K_\mu B K_\mu^\dagger,
\end{equation}
then cyclicity of the trace gives
\begin{equation}
    \boxed{
    \Echan^\dagger(A)
    =\sum_\mu K_\mu^\dagger A K_\mu.
    }
    \label{eq:dual-kraus}
\end{equation}
Thus the same Kraus operators appear, but in the opposite order.

For a state $\rho$ and observable $O$,
\begin{equation}
    \Tr[O\Echan(\rho)]
    =\Tr[\Echan^\dagger(O)\rho].
\end{equation}
The same expectation value can therefore be computed either by evolving the state with $\Echan$ or by evolving the observable with $\Echan^\dagger$.

Setting $A=\id$ in Eq.~\eqref{eq:dual-definition} gives
\begin{equation}
    \Tr\Echan(B)
    =\Tr[\Echan^\dagger(\id)B].
\end{equation}
Therefore
\begin{equation}
    \boxed{
    \Echan\ \text{is trace preserving}
    \quad\Longleftrightarrow\quad
    \Echan^\dagger(\id)=\id.
    }
    \label{eq:tp-dual-unital}
\end{equation}
Equation~\eqref{eq:tp-dual-unital} states that the dual of a trace-preserving map is unital. Applying the same relation to $\Echan^\dagger$ gives the complementary statement
\begin{equation}
    \Echan\ \text{is unital}
    \quad\Longleftrightarrow\quad
    \Echan^\dagger\ \text{is trace preserving}.
    \label{eq:unital-dual-tp}
\end{equation}
The dual map also explains the contraction of trace distance under a quantum channel. If $0\leq A\leq\id$ is a measurement effect on the output, positivity and unitality of $\Echan^\dagger$ give $0\leq\Echan^\dagger(A)\leq\id$ on the input. The maximum over output effects in Eq.~\eqref{eq:trace-distance-effects-ch3} is therefore bounded by the maximum over all input effects: $D(\Echan(\rho),\Echan(\sigma))\leq D(\rho,\sigma)$.

For equal input and output dimensions, random-unitary channels and dephasing are unital, whereas relaxation toward a specific ground state is nonunital.

\subsection{Unitality and purity}
\index{Purity!unital channels}%
For a density operator, the purity is $\Tr\rho^2$. Purity is nonincreasing under deterministic unital channels.

\begin{proposition}[Purity under unital channels]
Let $\Echan$ be a CPTP map with equal input and output dimensions. If $\Echan$ is unital, then
\begin{equation}
    \Tr\!\left[\Echan(\rho)^2\right]
    \leq
    \Tr(\rho^2)
    \label{eq:unital-purity-contract}
\end{equation}
for every state $\rho$.
\end{proposition}

We use the Kadison--Schwarz inequality for unital completely positive maps,
\begin{equation}
    \Echan(X^\dagger X)
    \geq
    \Echan(X^\dagger)\Echan(X).
    \label{eq:kadison-schwarz}
\end{equation}
Taking $X=\rho=\rho^\dagger$ gives
\begin{equation}
    \Echan(\rho^2)\geq\Echan(\rho)^2.
\end{equation}
Taking the trace and using trace preservation,
\begin{equation}
    \Tr\rho^2
    =\Tr\Echan(\rho^2)
    \geq\Tr\!\left[\Echan(\rho)^2\right],
\end{equation}
which proves Eq.~\eqref{eq:unital-purity-contract}.

\begin{proof}
The Kadison--Schwarz inequality can be proved directly from complete positivity. For any operator $X$, the block operator
\begin{equation}
    \begin{pmatrix}
        X^\dagger X & X^\dagger\\
        X & \id
    \end{pmatrix}
    =
    \begin{pmatrix}X^\dagger\\ \id\end{pmatrix}
    \begin{pmatrix}X & \id\end{pmatrix}
\end{equation}
is positive. Indeed, writing the block matrix as $C^\dagger C$, with $C=(X\ \mathbb I)$, its positivity follows from $\langle\Psi|C^\dagger C|\Psi\rangle=\|C|\Psi\rangle\|^2\ge0$ for every $\ket{\Psi} \in \mathcal{H}\oplus \mathcal{H}$. Complete positivity implies positivity after applying $\Echan$ to each block. Since $\Echan$ is unital,
\begin{equation}
    M=
    \begin{pmatrix}
        \Echan(X^\dagger X) & \Echan(X^\dagger)\\
        \Echan(X) & \id
    \end{pmatrix}
    \geq0.
\end{equation}
For an arbitrary vector $\ket\phi$, evaluate the quadratic form of $M$ on
\begin{equation}
    \begin{pmatrix}
        \ket\phi\\
        -\Echan(X)\ket\phi
    \end{pmatrix}.
\end{equation}
Positivity of $M$ gives
\begin{equation}
    \bra\phi
    \left[
        \Echan(X^\dagger X)
        -\Echan(X^\dagger)\Echan(X)
    \right]
    \ket\phi
    \geq0.
\end{equation}
Since this holds for every $\ket\phi$, Eq.~\eqref{eq:kadison-schwarz} follows.
\end{proof}

A nonunital channel gives the complementary case.

\begin{proposition}[Every nonunital channel purifies at least one state]
If a channel $\Echan$ on a $d$-dimensional system is not unital, then there exists at least one input state whose purity increases under $\Echan$.
\end{proposition}

\begin{proof}
Use the maximally mixed state $\rho_*=\id/d$, whose purity is the minimum possible value,
\begin{equation}
    \Tr(\rho_*^2)=\frac1d.
\end{equation}
If $\Echan$ is nonunital, then
\begin{equation}
    \Echan(\rho_*)\neq\rho_*.
\end{equation}
Every $d$-dimensional density operator satisfies $\Tr\sigma^2\geq1/d$, with equality only for $\sigma=\id/d$. Hence
\begin{equation}
    \Tr\!\left[\Echan(\rho_*)^2\right]
    >\frac1d
    =\Tr(\rho_*^2).
\end{equation}
Thus the maximally mixed state itself is purified by every nonunital channel.
\end{proof}

A unital channel can preserve or reduce purity. A nonunital channel necessarily increases the purity of at least one input state, although other input states may become less pure.

\section{Composition of quantum channels}
\index{Quantum channel!composition}%
Physical processes are often applied sequentially. Let
\begin{equation}
    \Echan(\rho)=\sum_\mu K_\mu\rho K_\mu^\dagger,
    \qquad
    \Fchan(\sigma)=\sum_\nu L_\nu\sigma L_\nu^\dagger.
\end{equation}
Then
\begin{align}
    (\Fchan\circ\Echan)(\rho)
    &=\sum_{\nu,\mu}
    L_\nu K_\mu\rho K_\mu^\dagger L_\nu^\dagger.
    \label{eq:channel-composition-kraus}
\end{align}
Thus the products
\begin{equation}
    M_{\nu\mu}=L_\nu K_\mu
\end{equation}
form a Kraus family for the composed channel.

Trace preservation follows from
\begin{align}
    \sum_{\nu,\mu}M_{\nu\mu}^\dagger M_{\nu\mu}
    &=\sum_\mu K_\mu^\dagger
    \left(\sum_\nu L_\nu^\dagger L_\nu\right)
    K_\mu\\
    &=\sum_\mu K_\mu^\dagger K_\mu
    =\id.
\end{align}
Therefore quantum channels are closed under sequential composition. The displayed Kraus family need not be minimal; redundant operators can appear naturally after composition.

 \section{Nonuniqueness of the Kraus representation}
A given channel admits many Kraus representations. Suppose $\{K_\mu\}_{\mu=1}^{r}$ is a Kraus family and $u$ is an $r\times r$ unitary matrix. Define
\begin{equation}
    L_\nu=\sum_{\mu=1}^{r}u_{\nu\mu}K_\mu.
    \label{eq:kraus-unitary-mixing}
\end{equation}
Then
\begin{align}
    \sum_\nu L_\nu\rho L_\nu^\dagger
    &=\sum_{\nu,\mu,\kappa}
    u_{\nu\mu}u_{\nu\kappa}^*
    K_\mu\rho K_\kappa^\dagger\\
    &=\sum_{\mu,\kappa}
    \delta_{\mu\kappa}K_\mu\rho K_\kappa^\dagger\\
    &=\sum_\mu K_\mu\rho K_\mu^\dagger.
\end{align}
Hence unitary mixing of Kraus operators does not change the channel.

This freedom follows from the basis choice for the final environment in the system--environment construction. The Kraus operators depend on the basis chosen to describe the final environment. Changing that basis by a unitary transformation mixes the $K_\mu$ exactly as in Eq.~\eqref{eq:kraus-unitary-mixing}, while leaving the reduced system dynamics unchanged.

Two Kraus families represent the same channel if and only if, after padding the shorter list with zero operators, they are related by a unitary matrix. Equivalently, every Kraus family can be obtained from a minimal one by isometric mixing. As seen from the Choi construction, every minimal family contains exactly
\begin{equation}
    \rank J_\Echan
\end{equation}
operators, and any two minimal families are related by a unitary matrix.

An individual Kraus operator acquires the interpretation of a particular event only after a monitoring or environmental measurement scheme has been specified.

\section{Two elementary qubit channels}
Two elementary qubit channels illustrate the preceding properties. Dephasing removes phase coherence without selecting a preferred population state and is unital. Amplitude damping describes relaxation toward a preferred ground state and is nonunital.

\subsection{Dephasing and probabilistic phase flips}
\index{Dephasing channel}\index{Phase flip}%
Consider the phase-flip channel
\begin{equation}
    \Echan_p(\rho)
    =(1-p)\rho+pZ\rho Z,
    \qquad
    0\leq p\leq1.
    \label{eq:phase-flip-channel}
\end{equation}
A Kraus representation is
\begin{equation}
    K_0=\sqrt{1-p}\,\id,
    \qquad
    K_1=\sqrt p\,Z,
\end{equation}
and
\begin{equation}
    K_0^\dagger K_0+K_1^\dagger K_1=\id.
\end{equation}
The channel is also unital because
\begin{equation}
    K_0K_0^\dagger+K_1K_1^\dagger=\id.
\end{equation}

For
\begin{equation}
    \rho=
    \begin{pmatrix}
        \rho_{00}&\rho_{01}\\
        \rho_{10}&\rho_{11}
    \end{pmatrix},
\end{equation}
one finds
\begin{equation}
    \Echan_p(\rho)
    =
    \begin{pmatrix}
        \rho_{00}&(1-2p)\rho_{01}\\
        (1-2p)\rho_{10}&\rho_{11}
    \end{pmatrix}.
    \label{eq:phase-flip-density-matrix}
\end{equation}
The populations are unchanged, while the coherences are multiplied by $1-2p$. At $p=1/2$ the off-diagonal matrix elements vanish completely. The Kraus operators then become
\begin{equation}
    K_0=\frac{\id}{\sqrt2},
    \qquad
    K_1=\frac{Z}{\sqrt2}.
    \label{eq:complete-dephasing-phase-kraus}
\end{equation}
An equivalent Kraus family is obtained by the unitary mixing
\begin{equation}
    \begin{pmatrix}
        L_0\\[2pt]
        L_1
    \end{pmatrix}
    =
    \frac{1}{\sqrt2}
    \begin{pmatrix}
        1&1\\
        1&-1
    \end{pmatrix}
    \begin{pmatrix}
        K_0\\[2pt]
        K_1
    \end{pmatrix}.
    \label{eq:complete-dephasing-kraus-mixing}
\end{equation}
Using $\id + Z=2\proj{0}$ and $\id - Z=2\proj{1}$ gives
\begin{equation}
    L_0=\proj0,
    \qquad
    L_1=\proj1.
    \label{eq:complete-dephasing-projector-kraus}
\end{equation}
Hence the same channel can be written as
\begin{align}
    \Echan_{1/2}(\rho)
    &=\frac12\rho+\frac12 Z\rho Z\\
    &=\proj0\rho\proj0+\proj1\rho\proj1
    =
    \begin{pmatrix}
        \rho_{00}&0\\
        0&\rho_{11}
    \end{pmatrix}.
    \label{eq:complete-dephasing-nonselective-measurement}
\end{align}
This is the state transformation produced by a projective measurement in the computational basis when the measurement outcome is discarded. The two Kraus families in Eqs.~\eqref{eq:complete-dephasing-phase-kraus} and~\eqref{eq:complete-dephasing-projector-kraus} are related exactly by the unitary freedom of Eq.~\eqref{eq:kraus-unitary-mixing}.

At $p=1$ the channel is instead the unitary transformation $\rho\mapsto Z\rho Z$. Thus $p$ is the probability of applying the phase flip, while the suppression of coherence is controlled by $\abs{1-2p}$.

In Bloch-vector language,
\begin{equation}
    (r_x,r_y,r_z)
    \longmapsto
    ((1-2p)r_x,(1-2p)r_y,r_z).
\end{equation}
The Bloch ball is contracted in the transverse directions but never translated, consistently with unitality.

\subsection{Amplitude damping}
\index{Amplitude damping!channel}%
Amplitude damping models irreversible relaxation from an excited state $\ket1$ toward a ground state $\ket0$. Let $\eta\in[0,1]$ be the excited-state survival probability, so $1-\eta$ is the decay probability. A standard Kraus representation is
\begin{equation}
    K_0
    =\ketbra{0}{0}+\sqrt{\eta}\ketbra{1}{1},
    \qquad
    K_1
    =\sqrt{1-\eta}\ketbra{0}{1}.
    \label{eq:amplitude-damping-kraus-revised}
\end{equation}
The normalization is
\begin{align}
    K_0^\dagger K_0+K_1^\dagger K_1
    &=\proj0+\eta\proj1+(1-\eta)\proj1\\
    &=\id,
\end{align}
so the map is trace preserving.

Acting on a generic qubit state gives
\begin{equation}
    \Echan_\eta(\rho)
    =
    \begin{pmatrix}
        \rho_{00}+(1-\eta)\rho_{11}
        &\sqrt{\eta}\,\rho_{01}\\
        \sqrt{\eta}\,\rho_{10}
        &\eta\rho_{11}
    \end{pmatrix}.
    \label{eq:amplitude-damping-matrix}
\end{equation}
Population is transferred from $\ket1$ to $\ket0$, while coherences are suppressed by the factor $\sqrt\eta$.

If
\begin{equation}
    \rho=\frac12(\id+r_xX+r_yY+r_zZ),
\end{equation}
then
\begin{equation}
    (r_x,r_y,r_z)
    \longmapsto
    \left(
    \sqrt\eta\,r_x,
    \sqrt\eta\,r_y,
    \eta r_z+(1-\eta)
    \right).
    \label{eq:amplitude-damping-bloch}
\end{equation}
Unlike dephasing, amplitude damping translates the center of the Bloch ball toward $\ket0$.

The channel is nonunital:
\begin{equation}
    \Echan_\eta(\id)
    =K_0K_0^\dagger+K_1K_1^\dagger
    =\id+(1-\eta)Z
    \neq\id
    \qquad(\eta<1).
    \label{eq:amplitude-damping-nonunital}
\end{equation}
For the maximally mixed input,
\begin{equation}
    \Echan_\eta\!\left(\frac{\id}{2}\right)
    =\frac12[\id+(1-\eta)Z],
\end{equation}
whose purity is
\begin{equation}
    \Tr\!\left[
    \Echan_\eta\!\left(\frac{\id}{2}\right)^2
    \right]
    =\frac{1+(1-\eta)^2}{2}
    >\frac12
\end{equation}
for every $\eta<1$. The increase in purity follows from the drift toward the pure ground state $\ket0$. In the continuous-time spontaneous-emission solution in Eq.~\eqref{eq:spont-solutions-ch6}, the same survival probability is $\eta(t)=\e^{-\gamma_1 t}$, where $\gamma_1$ is the population-decay rate.

\begin{example}[Composition of amplitude-damping channels]
Applying first $\Echan_{\eta_1}$ and then $\Echan_{\eta_2}$ gives another amplitude-damping channel. Since the excited-state survival probabilities multiply,
\begin{equation}
    \eta_{\mathrm{eff}}
    =\eta_1\eta_2.
\end{equation}
The same result follows directly by multiplying the Kraus operators according to Eq.~\eqref{eq:channel-composition-kraus} and simplifying the resulting nonminimal family.
\end{example}

\section{Conclusions}
Quantum operations extend unitary dynamics to probabilistic and open-system transformations. Their linear, completely positive, trace-nonincreasing structure ensures that probabilities are meaningful and that the transformation remains physical even when the system is embedded in a larger quantum state. Trace-preserving operations are quantum channels.

In the Kraus representation, $\sum_\mu K_\mu^\dagger K_\mu=\id$ expresses trace preservation, while the corresponding inequality describes a probabilistic branch. The Choi matrix packages the complete action of a map into one bipartite operator. Its positivity is equivalent to complete positivity, its partial traces encode trace preservation and unitality, and its rank gives the minimum number of Kraus operators.

The dual channel gives the Heisenberg-picture description. Trace preservation of a channel is equivalent to unitality of its dual. For equal dimensions, a unital channel fixes the maximally mixed state and cannot increase purity. Every nonunital channel increases the purity of the maximally mixed input. Dephasing and amplitude damping provide examples of the two cases.

The present chapter treats a channel as a finite input--output transformation. The next step is to describe evolution continuously in time. This will require families of channels, generators, and additional assumptions about memory and temporal composition, leading naturally to quantum master equations.

\chapterguide{
\item Distinguish a trace-preserving channel from a trace-decreasing branch of a probabilistic quantum operation.
\item Derive the Kraus completeness condition and relate the Kraus index to an environment measurement basis.
\item Explain why positivity is insufficient and why complete positivity is a consistency requirement for systems that may be correlated with a reference.
\item Construct and interpret the Choi matrix, and use its positivity and partial traces to test complete positivity, trace preservation, and unitality.
\item Define the dual map and relate trace preservation, unitality, and purity.
\item Compose channels and recognize that Kraus representations are not unique.
\item Compare dephasing as a unital loss of coherence with amplitude damping as nonunital relaxation toward a preferred state.
}{
\item Why is the normalized conditional state $\Echan(\rho)/\Tr\Echan(\rho)$ generally not a linear function of $\rho$, even though the underlying quantum operation is linear?
\item What fails when the transpose map acts on one half of a Bell state, and why does complete positivity exclude this failure?
\item How can the normalized Choi operator be prepared, and why does it determine the action of the channel?
\item Why does trace preservation of $\Echan$ imply unitality of $\Echan^\dagger$?
\item \par For a trace-preserving channel on a fixed-dimensional system, why must every nonunital channel increase the purity of at least one state? Can it also decrease the purity of other states?
\item Why should an individual Kraus operator not automatically be identified with a unique microscopic physical event?
}{
\item \par For the phase-flip channel of Eq.~\eqref{eq:phase-flip-channel}, construct its unnormalized Choi matrix, find its nonzero eigenvalues as functions of $p$, and verify both marginal conditions. How many Kraus operators are necessary at $p=0$, $p=1/2$, and $p=1$?
\item Compose two phase-flip channels with probabilities $p_1$ and $p_2$. Find the effective phase-flip probability and identify when the composition is complete dephasing.
\item \par Apply amplitude damping with survival probability $\eta\in(0,1)$ to $\rho=(\id+r_z Z)/2$. Determine the interval of $r_z\in[-1,1]$ for which the output purity increases. Explain the behavior at the two pure endpoints.
}

\chapter[Lindblad Dynamics and Quantum Master Equations]{Lindblad Dynamics and Quantum Master Equations}
\label{chap:lindblad}

\newcommand{\opket}[1]{|#1\rangle\!\rangle}
\newcommand{\opbra}[1]{\langle\!\langle#1|}

\section{Introduction}
For an isolated system with time-independent Hamiltonian $H$, the density operator evolves according to
\begin{equation}
    \rho(t)=U_t\rho(0)U_t^\dagger,
    \qquad
    U_t=\e^{-\ii Ht},
\end{equation}
and therefore obeys the Liouville--von Neumann equation
\begin{equation}
    \dot\rho(t)=-\ii[H,\rho(t)].
    \label{eq:lvn-ch6}
\end{equation}
The evolution is unitary, reversible, and preserves the spectrum of $\rho$.

A subsystem coupled to uncontrolled degrees of freedom has a different reduced dynamics. If the total system consists of the system of interest $S$ and an environment $B$, the Hamiltonian acts on the product space $\mathcal H_S\otimes\mathcal H_B$ and can be written as
\begin{equation}
    H_{SB}
    =H_S\otimes\id_B
    +\id_S\otimes H_B
    +H_I.
    \label{eq:total-hamiltonian-open}
\end{equation}
The identity factors identify the subsystem on which each free Hamiltonian acts. From now on they will usually be suppressed, so that the same Hamiltonian is written more compactly as $H_{SB}=H_S+H_B+H_I$.

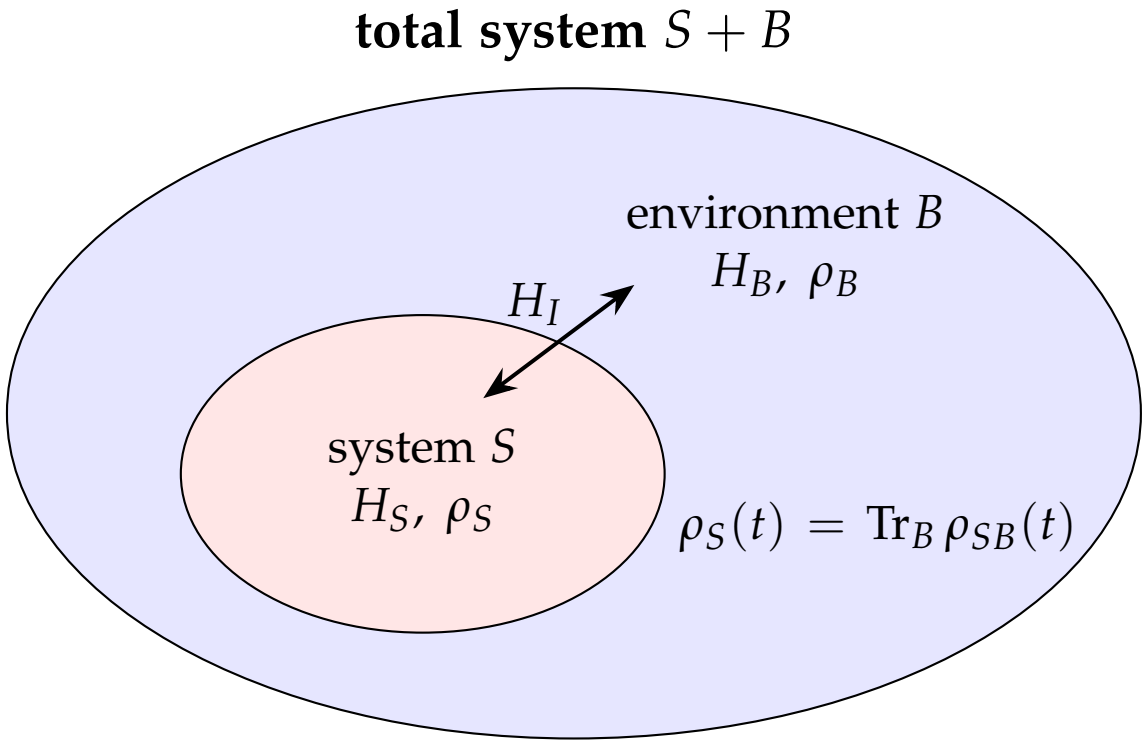
\begin{figure}[tb]
\centering
\begin{tikzpicture}[x=1cm,y=1cm]
  \node[ellipse, draw, fill=blue!10, minimum width=7.5cm, minimum height=4.3cm] (bath) at (0.0,-0.25) {};
  \node[ellipse, draw, fill=red!10, minimum width=3.2cm, minimum height=2.1cm] (sys) at (-1,-0.65) {};
  \node[qpaneltitle] at (0,2.25) {total system $S+B$};
  \node[qlabel] at (1.4,0.85) {environment $B$\\$H_B,\ \rho_B$};
  \node[qlabel] at (-1,-0.70) {system $S$\\$H_S,\ \rho_S$};
  \draw[qarr,<->] (-0.6,-0.15) -- (0.4,0.6) node[midway,above left= -1 pt and -5 pt,qlabel] {$H_I$};
  \node[qlabel, text width=3.2cm] at (2,-1) {$\rho_S(t)=\Tr_B\rho_{SB}(t)$};
\end{tikzpicture}
\caption{A system $S$ coupled to an environment $B$. The total state evolves unitarily under $H_{SB}=H_S\otimes\id_B+\id_S\otimes H_B+H_I$, while the reduced state is obtained by tracing out the environmental degrees of freedom. Identity factors are suppressed in the subsequent notation.}
\label{fig:system-bath-lindblad}
\end{figure}

The state of $S+B$ evolves unitarily, but the reduced state of $S$ need not. Correlations established by $H_I$ are partly stored in degrees of freedom that are discarded when the bath is traced out. For an initially factorized state,
\begin{equation}
    \rho_{SB}(0)=\rho_S(0)\otimes\rho_B,
\end{equation}
one obtains
\begin{equation}
    \rho_S(t)
    =\Tr_B\!\left[
        U_t\bigl(\rho_S(0)\otimes\rho_B\bigr)U_t^\dagger
      \right]
    \equiv \Phi_t[\rho_S(0)].
    \label{eq:reduced-map-open}
\end{equation}
For each fixed $t$, $\Phi_t$ is a quantum channel (Fig.~\ref{fig:system-bath-lindblad}). A continuous-time description seeks a differential equation whose solution generates the entire family $\{\Phi_t\}_{t\geq0}$.

When environmental correlations decay on a time scale much shorter than the evolution of the system, the reduced dynamics can often be described by a time-homogeneous Markovian master equation. Its generator is constrained by complete positivity and trace preservation and takes the Gorini--Kossakowski--Sudarshan--Lindblad form.

\section{Quantum dynamical semigroups}
\index{Quantum dynamical semigroup}\index{Markovian dynamics}%
Let $\Phi_t$ denote the reduced dynamical map from the initial time to time $t$,
\begin{equation}
    \rho(t)=\Phi_t[\rho(0)].
\end{equation}
For a generic open system, the map describing a later time interval can depend on the earlier history of the system and environment. A Markovian approximation removes this dependence at the level of the reduced description: the map associated with an interval depends only on the length of that interval. For a time-homogeneous process this leads to a semigroup.

\begin{definition}[Quantum dynamical semigroup]
A norm-continuous quantum dynamical semigroup is a family of CPTP maps $\{\Phi_t\}_{t\geq0}$ satisfying
\begin{equation}
    \Phi_0=\idchan,
    \qquad
    \Phi_{t+s}=\Phi_t\circ\Phi_s,
    \qquad t,s\geq0.
    \label{eq:semigroup-law-ch6}
\end{equation}
The qualifier \emph{norm-continuous} means that the channel varies continuously with time in a norm on the finite-dimensional space of superoperators,
\begin{equation}
    \lim_{s\to t}\norm{\Phi_s-\Phi_t}=0.
    \label{eq:norm-continuity-ch6}
\end{equation}
In finite dimension all norms on this space are equivalent, so no particular choice is needed here.
\end{definition}

The continuity condition rules out an abrupt finite change of the channel in an infinitesimal time interval. The semigroup law then says that evolution from $0$ to $t+s$ can be divided at any intermediate time $t$ without changing the rule used for the second interval. Once $\rho(t)$ is specified, the effective description does not require an additional record of the earlier reduced dynamics in order to propagate the state further.

For a norm-continuous semigroup the infinitesimal change of the channel is described by a bounded generator,
\begin{equation}
    \Liouv
    =\lim_{\delta t\to0^+}
    \frac{\Phi_{\delta t}-\idchan}{\delta t}.
    \label{eq:generator-def-ch6}
\end{equation}
For a time-independent generator,
\begin{equation}
    \Phi_t=\e^{t\Liouv}
    =\sum_{n=0}^{\infty}\frac{t^n}{n!}\Liouv^n,
    \label{eq:semigroup-exp-ch6}
\end{equation}
and the reduced state obeys
\begin{equation}
    \frac{\diff\rho}{\diff t}=\Liouv(\rho).
    \label{eq:master-general-ch6}
\end{equation}
Equation~\eqref{eq:semigroup-exp-ch6} directly gives $\Phi_{t+s}=\Phi_t\Phi_s$ because the same superoperator $\Liouv$ generates every time interval.

\begin{remark}[What is assumed in the semigroup description]
The semigroup approximation resolves the dynamics on time scales long compared with the environmental correlation time. It is therefore appropriate when correlations created in the environment decay before they can feed back appreciably into the system. Strong coupling, structured reservoirs, long-lived environmental correlations, or relevant initial system--environment correlations can invalidate this description. A time-local equation may still exist in those cases, but its generator need not be time independent and need not define a dynamical semigroup.
\end{remark}

\section{From infinitesimal channels to the Lindblad equation}
\index{Lindblad equation}\index{GKSL generator}%
The channel description of Eq.~\eqref{eq:kraus-from-environment} can be applied to an infinitesimal time step. Write the Kraus representation of $\Phi_{\delta t}$ as
\begin{equation}
    \Phi_{\delta t}(\rho)
    =\sum_{\mu\geq0}K_\mu(\delta t)\rho K_\mu^\dagger(\delta t),
    \qquad
    \sum_{\mu\geq0}K_\mu^\dagger K_\mu=\id.
    \label{eq:inf-kraus-map-ch6}
\end{equation}
At $\delta t=0$ the map is the identity. It is therefore natural to choose one Kraus operator that remains close to $\id$. All other Kraus operators vanish in this limit. Their leading scaling cannot be proportional to $\delta t$: a term $K_\mu\rho K_\mu^\dagger$ would then contribute only at order $\delta t^2$. The nontrivial scaling is instead $\sqrt{\delta t}$, which produces a probability of order $\delta t$ during an infinitesimal interval. Thus
\begin{equation}
    K_0=\id+\delta t\,G+O(\delta t^2),
    \qquad
    K_\mu=\sqrt{\delta t}\,L_\mu+O(\delta t^{3/2}),
    \quad \mu\geq1.
    \label{eq:small-kraus-general-ch6}
\end{equation}
The factor $\sqrt{\delta t}$ ensures that $K_\mu\rho K_\mu^\dagger$ is of order $\delta t$ and contributes to the differential equation.

Trace preservation gives
\begin{align}
    \sum_\mu K_\mu^\dagger K_\mu
    &=(\id+\delta t\,G^\dagger)(\id+\delta t\,G)
      +\delta t\sum_{\mu\geq1}L_\mu^\dagger L_\mu
      +O(\delta t^2)
      \nonumber\\
    &=\id+\delta t\left(
       G+G^\dagger+\sum_{\mu\geq1}L_\mu^\dagger L_\mu
       \right)+O(\delta t^2).
\end{align}
Hence
\begin{equation}
    G+G^\dagger=-\sum_{\mu\geq1}L_\mu^\dagger L_\mu.
    \label{eq:G-condition-ch6}
\end{equation}
The anti-Hermitian part of $G$ can always be written as $-\ii H$ with $H=H^\dagger$, so
\begin{equation}
    G=-\ii H-\frac12\sum_{\mu\geq1}L_\mu^\dagger L_\mu.
    \label{eq:G-decomposition-ch6}
\end{equation}
Substituting in Eq.~\eqref{eq:inf-kraus-map-ch6},
\begin{align}
    \Phi_{\delta t}(\rho)
    ={}&\rho-\ii\delta t[H,\rho]
    +\delta t\sum_{\mu\geq1}L_\mu\rho L_\mu^\dagger
    \nonumber\\
    &-\frac{\delta t}{2}\sum_{\mu\geq1}
       \left(L_\mu^\dagger L_\mu\rho
       +\rho L_\mu^\dagger L_\mu\right)
    +O(\delta t^2).
\end{align}
Using
\begin{equation}
    \Phi_{\delta t}(\rho)=\rho+\delta t\,\Liouv(\rho)+O(\delta t^2),
\end{equation}
one obtains
\begin{equation}
    \boxed{
    \Liouv(\rho)
    =-\ii[H,\rho]
    +\sum_\mu
    \left(
      L_\mu\rho L_\mu^\dagger
      -\frac12\{L_\mu^\dagger L_\mu,\rho\}
    \right).
    }
    \label{eq:gksl-ch6}
\end{equation}
The operators $L_\mu$ are called \emph{Lindblad operators} or \emph{jump operators}.

\begin{theorem}[GKSL theorem, finite-dimensional form]
Every norm-continuous CPTP semigroup on a finite-dimensional system has a generator of the form in Eq.~\eqref{eq:gksl-ch6}. Conversely, every generator of that form generates a CPTP semigroup $\e^{t\Liouv}$.
\end{theorem}

To establish sufficiency, set $Q=\sum_\mu L_\mu^\dagger L_\mu$. For sufficiently small $\delta t\geq0$, the Kraus operators $K_0=\e^{-\ii H\delta t}\sqrt{\id-\delta t Q}$ and $K_\mu=\sqrt{\delta t}\,L_\mu$ satisfy completeness exactly and yield a CPTP map $\Psi_{\delta t}=\idchan+\delta t\Liouv+O(\delta t^2)$. In finite dimension, the product limit $\lim_{n\to\infty}(\Psi_{t/n})^n=\e^{t\Liouv}$ is CPTP. The converse is the structural result established by Gorini, Kossakowski, and Sudarshan and by Lindblad~\cite{gks1976,lindblad1976}.

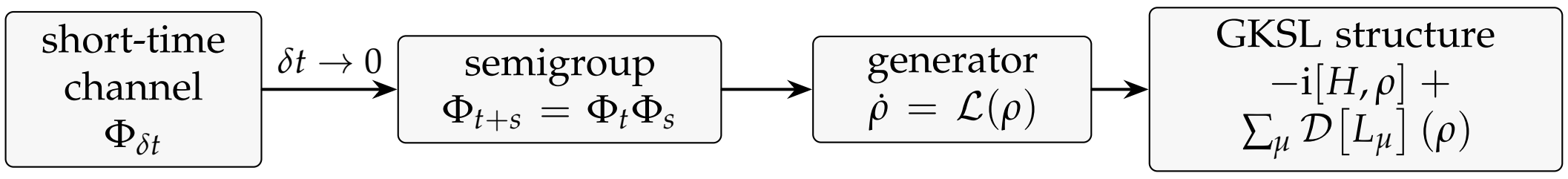
\begin{figure}[tb]
\centering
\begin{tikzpicture}[x=1cm,y=1cm]
  \node[qbox, text width=2.cm] (finite) at (0,0) {short-time channel\\$\Phi_{\delta t}$};
  \node[qbox, text width=2.6cm] (semi) at (3.8,0) {semigroup\\$\Phi_{t+s}=\Phi_t\Phi_s$};
  \node[qbox, text width=2.2cm] (gen) at (7.3,0) {generator\\$\dot\rho=\Liouv(\rho)$};
  \node[qbox, text width=3.4cm] (gksl) at (10.9,0) {GKSL structure\\$-\ii[H,\rho]+\sum_\mu\Diss{L_\mu}(\rho)$};
  \draw[qarr] (finite) -- node[above,qlabel] {$\delta t\to0$} (semi);
  \draw[qarr] (semi) -- (gen);
  \draw[qarr] (gen) -- (gksl);
\end{tikzpicture}
\caption{From a family of infinitesimal quantum channels to a time-homogeneous Markovian generator.}
\label{fig:channel-to-lindblad}
\end{figure}

\paragraph[Necessity of the GKSL structure.]{Necessity of the GKSL structure.}
A standard proof sketch of necessity starts from an orthonormal operator basis
$F_0=\id/\sqrt d$, $F_1,\ldots,F_{d^2-1}$ with $\Tr F_j=0$ for $j\geq1$. The dissipative part of a general trace-preserving and Hermiticity-preserving generator can be written as
\begin{equation}
    \sum_{j,k=1}^{d^2-1}c_{jk}
    \left(
       F_j\rho F_k^\dagger
       -\frac12\{F_k^\dagger F_j,\rho\}
    \right).
\end{equation}
To see why $C=(c_{jk})$ is positive semidefinite, project the Choi matrix of $\Phi_{\delta t}$ onto the subspace orthogonal to $\ket\Omega$ of Eq.~\eqref{eq:choi-omega}. The vectors $(F_j\otimes\id_R)\ket\Omega$ for $j\geq1$ form an orthonormal basis of this subspace. The identity-channel term vanishes there; the first-order block in this basis is $\delta t C$. Positivity for arbitrarily small positive $\delta t$ implies $C\geq0$. Diagonalizing $C$ and absorbing its nonnegative eigenvalues into linear combinations of the $F_j$ gives the jump operators appearing in Eq.~\eqref{eq:gksl-ch6}. The remaining anti-Hermitian contribution is a commutator with a Hermitian Hamiltonian (Fig.~\ref{fig:channel-to-lindblad}).

\section{The dissipator and trace preservation}
\index{Dissipator}\index{Trace preservation!Lindblad dynamics}%
It is convenient to define
\begin{equation}
    \Diss{L}(\rho)
    =L\rho L^\dagger
    -\frac12\{L^\dagger L,\rho\}.
    \label{eq:dissipator-ch6}
\end{equation}
Then
\begin{equation}
    \Liouv(\rho)=-\ii[H,\rho]+\sum_\mu\Diss{L_\mu}(\rho).
\end{equation}
The commutator generates coherent evolution. The dissipators change populations and coherences and may drive the system toward stationary states.

Trace preservation follows term by term. By cyclicity of the trace,
\begin{align}
    \Tr\Diss{L}(\rho)
    &=\Tr(L\rho L^\dagger)
      -\frac12\Tr(L^\dagger L\rho)
      -\frac12\Tr(\rho L^\dagger L)
      \nonumber\\
    &=\Tr(L^\dagger L\rho)-\Tr(L^\dagger L\rho)=0.
    \label{eq:dissipator-trace-ch6}
\end{align}
The Hamiltonian contribution also has zero trace, since $\Tr[H,\rho]=0$.

A second useful form is obtained by introducing the non-Hermitian operator
\begin{equation}
    H_{\mathrm{eff}}
    =H-\frac{\ii}{2}\sum_\mu L_\mu^\dagger L_\mu.
    \label{eq:heff-ch6}
\end{equation}
The master equation can then be rearranged as
\begin{equation}
    \dot\rho
    =-\ii\left(H_{\mathrm{eff}}\rho-\rho H_{\mathrm{eff}}^\dagger\right)
    +\sum_\mu L_\mu\rho L_\mu^\dagger.
    \label{eq:heff-jump-ch6}
\end{equation}
This decomposition separates two contributions that will be useful when individual environmental events are resolved. Define the generally unnormalized operator $\rho_{\mathrm{eff}}(t)$ by
\begin{equation}
    \frac{\diff\rho_{\mathrm{eff}}}{\diff t}
    =-\ii\left(
       H_{\mathrm{eff}}\rho_{\mathrm{eff}}
       -\rho_{\mathrm{eff}}H_{\mathrm{eff}}^\dagger
    \right),
    \qquad
    \rho_{\mathrm{eff}}(0)=\rho(0).
    \label{eq:rhoeff-ch6}
\end{equation}
Its trace is not conserved. Using Eq.~\eqref{eq:heff-ch6},
\begin{equation}
    \frac{\diff}{\diff t}\Tr\rho_{\mathrm{eff}}(t)
    =-\sum_\mu
      \Tr\!\left(
        L_\mu^\dagger L_\mu\rho_{\mathrm{eff}}(t)
      \right)
    \leq0.
    \label{eq:rhoeff-trace-ch6}
\end{equation}
The second term in Eq.~\eqref{eq:heff-jump-ch6} compensates this loss when all alternatives are summed, so that the density operator $\rho(t)$ evolving under the full master equation retains unit trace. Once a particular monitoring of the environment has been specified, $\rho_{\mathrm{eff}}$ can acquire the interpretation of an unnormalized state conditioned on the absence of the monitored events. Before such a monitoring scheme is chosen, Eq.~\eqref{eq:heff-jump-ch6} should be regarded simply as a decomposition of the generator.

\subsection{Freedom in the choice of Lindblad operators}
\index{Lindblad operator!gauge freedom}%
The Lindblad representation of a fixed generator is not unique. The simplest freedom is a unitary change of basis among the jump operators,
\begin{equation}
    L'_a=\sum_\mu u_{a\mu}L_\mu,
    \qquad
    U^\dagger U=\id.
    \label{eq:lindblad-unitary-mixing-ch6}
\end{equation}
Indeed,
\begin{equation}
    \sum_a L'_a\rho L_a^{\prime\dagger}
    =\sum_\mu L_\mu\rho L_\mu^\dagger,
    \qquad
    \sum_a L_a^{\prime\dagger}L'_a
    =\sum_\mu L_\mu^\dagger L_\mu,
\end{equation}
so the dissipator is unchanged.

There is a second freedom that will be especially relevant when different monitoring schemes are considered. Each jump operator may be shifted by a multiple of the identity,
\begin{equation}
    L'_\mu=L_\mu+c_\mu\id,
    \qquad c_\mu\in\C,
    \label{eq:lindblad-shift-ch6}
\end{equation}
provided the Hamiltonian is changed at the same time according to
\begin{equation}
    H'
    =H+\frac{1}{2\ii}\sum_\mu
       \left(
          c_\mu^*L_\mu-c_\mu L_\mu^\dagger
       \right).
    \label{eq:lindblad-H-gauge-ch6}
\end{equation}
The operator added to $H$ is Hermitian. To verify the invariance, it is enough to expand one dissipator:
\begin{align}
    \Diss{L+c\id}(\rho)
    ={}&\Diss{L}(\rho)
    +\frac12\left(
       c^*[L,\rho]-c[L^\dagger,\rho]
    \right)
    \nonumber\\
    ={}&\Diss{L}(\rho)
    +\ii[\Delta H,\rho],
    \label{eq:gauge-dissipator-shift-ch6}
\end{align}
where
\begin{equation}
    \Delta H=\frac{1}{2\ii}
    \left(c^*L-cL^\dagger\right).
\end{equation}
The extra commutator from the dissipator is canceled by replacing $H$ with $H+\Delta H$. Applying this to every $L_\mu$ proves that Eqs.~\eqref{eq:lindblad-shift-ch6}--\eqref{eq:lindblad-H-gauge-ch6} leave $\Liouv$ unchanged. A further addition of a real multiple of the identity to $H$ is also irrelevant because it drops out of the commutator.

Thus the unconditional master equation does not determine a unique collection of jumps or a unique $H_{\mathrm{eff}}$. Unitary mixing and identity shifts change the decomposition into individual terms while leaving $\rho(t)$ unchanged. In a trajectory description, different decompositions can correspond to different ways of monitoring or processing the environmental output; the measurement arrangement selects which decomposition is attached to individual observed events.

\section{Operator space and the matrix representation of the Liouvillian}
\index{Liouvillian!matrix representation}\index{Vectorization}\index{Hilbert--Schmidt inner product}%
The master equation is linear, so the spectral methods used for ordinary linear differential equations can also be used here. Here the propagated object is an operator rather than a state vector. A $d\times d$ matrix has $d^2$ independent components, and these components can be organized as the coordinates of a vector in a $d^2$-dimensional operator space. The Liouvillian then becomes an ordinary $d^2\times d^2$ matrix once an operator basis has been chosen.

We use the Hilbert--Schmidt inner product introduced in Eq.~\eqref{eq:hs-inner-ch1}.

Let $\mathcal H$ have dimension $d$. The vector space $\mathcal B(\mathcal H)$ of linear operators on $\mathcal H$ has dimension $d^2$. Equip it with the Hilbert--Schmidt inner product
\begin{equation}
    (A,B)_{\mathrm{HS}}
    =\Tr(A^\dagger B).
    \label{eq:hs-inner-ch6}
\end{equation}
Choose an orthonormal operator basis $\{F_\mu\}_{\mu=0}^{d^2-1}$ satisfying
\begin{equation}
    \Tr(F_\mu^\dagger F_\nu)=\delta_{\mu\nu}.
\end{equation}
Every operator can then be expanded as
\begin{equation}
    A=\sum_\nu a_\nu F_\nu,
    \qquad
    a_\nu=\Tr(F_\nu^\dagger A).
    \label{eq:operator-expansion-ch6}
\end{equation}
The coefficients $a_\nu$ form an ordinary $d^2$-component vector. We denote the corresponding vector in operator space by $\opket{A}$.

A superoperator such as $\Liouv$ acts linearly on this space. Its matrix elements in the basis $\{F_\mu\}$ are
\begin{equation}
    \mathbb L_{\mu\nu}
    =\Tr\!\left[
      F_\mu^\dagger\Liouv(F_\nu)
    \right].
    \label{eq:liouvillian-matrix-elements-ch6}
\end{equation}
Indeed,
\begin{align}
    \Liouv(A)
    &=\sum_\nu a_\nu\Liouv(F_\nu)
      =\sum_{\mu,\nu}\mathbb L_{\mu\nu}a_\nu F_\mu.
\end{align}
Thus the master equation becomes
\begin{equation}
    \frac{\diff}{\diff t}\opket{\rho(t)}
    =\mathbb L\opket{\rho(t)},
    \qquad
    \opket{\rho(t)}=\e^{t\mathbb L}\opket{\rho(0)}.
    \label{eq:matrix-master-ch6}
\end{equation}
For a qubit, $\mathbb L$ is a $4\times4$ matrix.

\paragraph[Column stacking.]{Column stacking.}
If operators are vectorized by stacking their columns, $\operatorname{vec}(X)=\sum_j\ket j\otimes X\ket j$. The input index labels the first factor and the output index labels the second. The vector in Eq.~\eqref{eq:choi-vectorization} uses the reverse order of factors. With column stacking, the identity
\begin{equation}
    \operatorname{vec}(AXB)
    =(B^{\mathsf T}\otimes A)\operatorname{vec}(X)
    \label{eq:vec-identity-ch6}
\end{equation}
provides a direct matrix formula for the generator. A short component proof is useful. If $X_{k\ell}$ are the matrix elements of $X$, then
\begin{equation}
    (AXB)_{ij}
    =\sum_{k,\ell}A_{ik}X_{k\ell}B_{\ell j}.
\end{equation}
Under column stacking, the pair of indices $(i,j)$ labels one component of $\operatorname{vec}(AXB)$. The corresponding component of the right-hand side of Eq.~\eqref{eq:vec-identity-ch6} is
\begin{equation}
    \sum_{k,\ell}
    (B^{\mathsf T})_{j\ell}A_{ik}X_{k\ell}
    =\sum_{k,\ell}A_{ik}X_{k\ell}B_{\ell j},
\end{equation}
which is the same expression. Applying Eq.~\eqref{eq:vec-identity-ch6} to each term in Eq.~\eqref{eq:gksl-ch6} gives
\begin{align}
    \mathbb L
    ={}&-\ii\left(\id\otimes H-H^{\mathsf T}\otimes\id\right)
    \nonumber\\
    &+\sum_\mu\left[
      L_\mu^*\otimes L_\mu
      -\frac12\id\otimes L_\mu^\dagger L_\mu
      -\frac12(L_\mu^\dagger L_\mu)^{\mathsf T}\otimes\id
    \right].
    \label{eq:vec-liouvillian-ch6}
\end{align}
Equation~\eqref{eq:liouvillian-matrix-elements-ch6} applies in any orthonormal operator basis; Eq.~\eqref{eq:vec-liouvillian-ch6} is one convenient computational realization.

\subsection{Right and left eigenoperators}
\index{Liouvillian!eigenoperators}%
Unlike a Hamiltonian, the Liouvillian is generally not Hermitian with respect to the Hilbert--Schmidt inner product. Its right and left eigenoperators must therefore be distinguished.

A right eigenoperator $R_k$ satisfies
\begin{equation}
    \Liouv(R_k)=\lambda_k R_k.
    \label{eq:right-eigen-liouv-ch6}
\end{equation}
Define the adjoint superoperator through
\begin{equation}
    (A,\Liouv(B))_{\mathrm{HS}}
    =(\Liouv^\dagger(A),B)_{\mathrm{HS}}.
    \label{eq:adjoint-liouv-ch6}
\end{equation}
A left eigenoperator $S_k$ is equivalently an eigenoperator of $\Liouv^\dagger$,
\begin{equation}
    \Liouv^\dagger(S_k)=\lambda_k^*S_k.
    \label{eq:left-eigen-liouv-ch6}
\end{equation}
When $\Liouv$ is diagonalizable, the two sets can be normalized biorthogonally,
\begin{equation}
    \Tr(S_j^\dagger R_k)=\delta_{jk}.
    \label{eq:biorthogonal-ch6}
\end{equation}
The solution then has the spectral expansion
\begin{equation}
    \rho(t)
    =\sum_k
      \e^{\lambda_k t}
      R_k\,
      \Tr\!\left(S_k^\dagger\rho(0)\right).
    \label{eq:spectral-solution-liouv-ch6}
\end{equation}

Trace preservation fixes one left zero mode. Since
\begin{equation}
    0=\Tr\Liouv(\rho)
     =\Tr\!\left[\Liouv^\dagger(\id)\rho\right]
\end{equation}
for every $\rho$,
\begin{equation}
    \Liouv^\dagger(\id)=0.
    \label{eq:left-zero-mode-ch6}
\end{equation}
The identity is therefore a left eigenoperator with eigenvalue zero. A stationary density operator is a right zero mode,
\begin{equation}
    \Liouv(\rho_{\mathrm{ss}})=0.
    \label{eq:ss-right-zero-ch6}
\end{equation}
When the stationary state is unique, one may choose $R_0=\rho_{\mathrm{ss}}$ and $S_0=\id$, since $\Tr\rho_{\mathrm{ss}}=1$.

For a CPTP semigroup all Liouvillian eigenvalues lie in the closed left half-plane,
\begin{equation}
    \operatorname{Re}\lambda_k\leq0.
    \label{eq:liouv-real-nonpositive-ch6}
\end{equation}
A simple boundedness argument explains this restriction. If $R_k$ is a right eigenoperator, then
\begin{equation}
    \Phi_t(R_k)=\e^{t\Liouv}(R_k)=\e^{\lambda_k t}R_k.
    \label{eq:eigenoperator-propagation-ch6}
\end{equation}
A quantum channel cannot amplify an operator without bound as $t$ increases. A quick way to see this uses the trace norm $\norm{X}_1=\Tr\sqrt{X^\dagger X}$. Write an arbitrary operator as $R=A+\ii B$ with $A$ and $B$ Hermitian. Positivity and trace preservation imply trace-norm contraction on Hermitian operators: writing $A=A_+-A_-$ with $A_\pm\geq0$,
\begin{align}
    \norm{\Phi_t(A)}_1
    &\leq \Tr\Phi_t(A_+)+\Tr\Phi_t(A_-)
    =\Tr A_++\Tr A_-
    =\norm{A}_1.
\end{align}
The same holds for $B$, so $\norm{\Phi_t(R)}_1$ is bounded by a constant independent of $t$. If an eigenvalue had $\operatorname{Re}\lambda_k>0$, Eq.~\eqref{eq:eigenoperator-propagation-ch6} would instead give
\begin{equation}
    \norm{\Phi_t(R_k)}_1
    =\e^{t\operatorname{Re}\lambda_k}\norm{R_k}_1,
\end{equation}
which diverges exponentially. Hence Eq.~\eqref{eq:liouv-real-nonpositive-ch6} follows.

Writing
\begin{equation}
    \lambda_k=-\Gamma_k+\ii\Omega_k,
    \qquad \Gamma_k\geq0,
\end{equation}
one obtains
\begin{equation}
    \e^{\lambda_k t}=\e^{-\Gamma_k t}\e^{\ii\Omega_k t}.
\end{equation}
Thus $-\operatorname{Re}\lambda_k=\Gamma_k$ sets the exponential decay rate and $\operatorname{Im}\lambda_k=\Omega_k$ sets the oscillation frequency. Hermiticity preservation implies that non-real eigenvalues occur in complex-conjugate pairs, with eigenoperators related by Hermitian conjugation.

\subsection[Generalized eigenoperators and Jordan blocks]{Generalized eigenoperators and Jordan blocks}
\index{Jordan block}\index{Liouvillian!Jordan structure}%

The spectral expansion in Eq.~\eqref{eq:spectral-solution-liouv-ch6} assumes that $\Liouv$ is diagonalizable. A non-Hermitian matrix need not possess $d^2$ linearly independent eigenoperators. In that case one introduces \emph{generalized eigenoperators}. For a Jordan chain associated with an eigenvalue $\lambda$,
\begin{align}
    (\Liouv-\lambda)R^{(0)}&=0,\\
    (\Liouv-\lambda)R^{(1)}&=R^{(0)},\\
    (\Liouv-\lambda)R^{(2)}&=R^{(1)},
\end{align}
and similarly for longer chains. In a basis adapted to such a chain, the corresponding block of the Liouvillian has the form
\begin{equation}
    J_\lambda=\lambda\id+N,
    \qquad N^m=0
\end{equation}
for a block of size $m$. Since $\lambda\id$ commutes with $N$,
\begin{equation}
    \e^{tJ_\lambda}
    =\e^{\lambda t}
      \left(
        \id+tN+\frac{t^2}{2!}N^2+\cdots
        +\frac{t^{m-1}}{(m-1)!}N^{m-1}
      \right).
    \label{eq:jordan-exponential-ch6}
\end{equation}
For example,
\begin{equation}
    \e^{t\Liouv}R^{(1)}
    =\e^{\lambda t}\left(R^{(1)}+tR^{(0)}\right).
\end{equation}
The time dependence is therefore not a pure exponential: polynomial factors multiply the exponential associated with the eigenvalue. If $\operatorname{Re}\lambda<0$, these factors can modify intermediate-time relaxation but the mode still vanishes asymptotically because the exponential eventually dominates every finite power of $t$.

A Jordan block on the imaginary axis would instead generate polynomial growth. Such growth is incompatible with the bounded evolution generated by a finite-dimensional CPTP semigroup. In particular, the zero eigenvalue of the generator of a finite-dimensional CPTP semigroup cannot carry a nontrivial Jordan block. Degenerate stationary states may occur, but the stationary subspace is spanned by ordinary zero modes rather than by generalized zero modes that grow in time. The consequences of these polynomial factors for preparation times are discussed in Sec.~\ref{sec:dsp-gap-ch12}.

\subsection{Stationary states and the Liouvillian gap}
\begin{figure}[tb]
\centering
\begin{tikzpicture}[x=1.15cm,y=1.0cm]
  \draw[->,line width=0.8pt] (-4.3,0) -- (1.15,0) node[right,qlabel] {$\operatorname{Re}\lambda$};
  \draw[->,line width=0.8pt] (0,-2.45) -- (0,2.45) node[above,qlabel] {$\operatorname{Im}\lambda$};
  \draw[qguide] (-1.45,-2.1) -- (-1.45,2.1);
  \fill [red] (0,0) circle (2.2pt) node[above right,qlabel,black] {$\lambda_0=0$};
  \fill [blue] (-1.45,0) circle (2.1pt);
  \fill [blue] (-2.35,1.15) circle (2.1pt);
  \fill [blue] (-2.35,-1.15) circle (2.1pt);
  \fill [blue] (-3.65,0.55) circle (2.1pt);
  \fill [blue] (-3.65,-0.55) circle (2.1pt);
  \draw[<->,line width=0.7pt] (-1.45,-1.85) -- (0,-1.85)
    node[midway,below,qlabel] {$\Delta_{\Liouv}$};
  \node[qlabel, text width=3.0cm] at (-3.3,2.0) {decaying \mbox{oscillatory} modes};
  \node[qlabel, above right = -10pt and 0 pt, text width = 1 cm] at (-1.45,0.3) {slowest decay};
\end{tikzpicture}
\caption{Typical spectrum of a relaxing finite-dimensional Liouvillian. Complete positivity and trace preservation place the spectrum in the closed left half-plane. For a unique stationary state with no additional imaginary-axis modes, the Liouvillian gap is the distance in real part between zero and the slowest decaying mode.}
\label{fig:liouvillian-spectrum-ch6}
\end{figure}
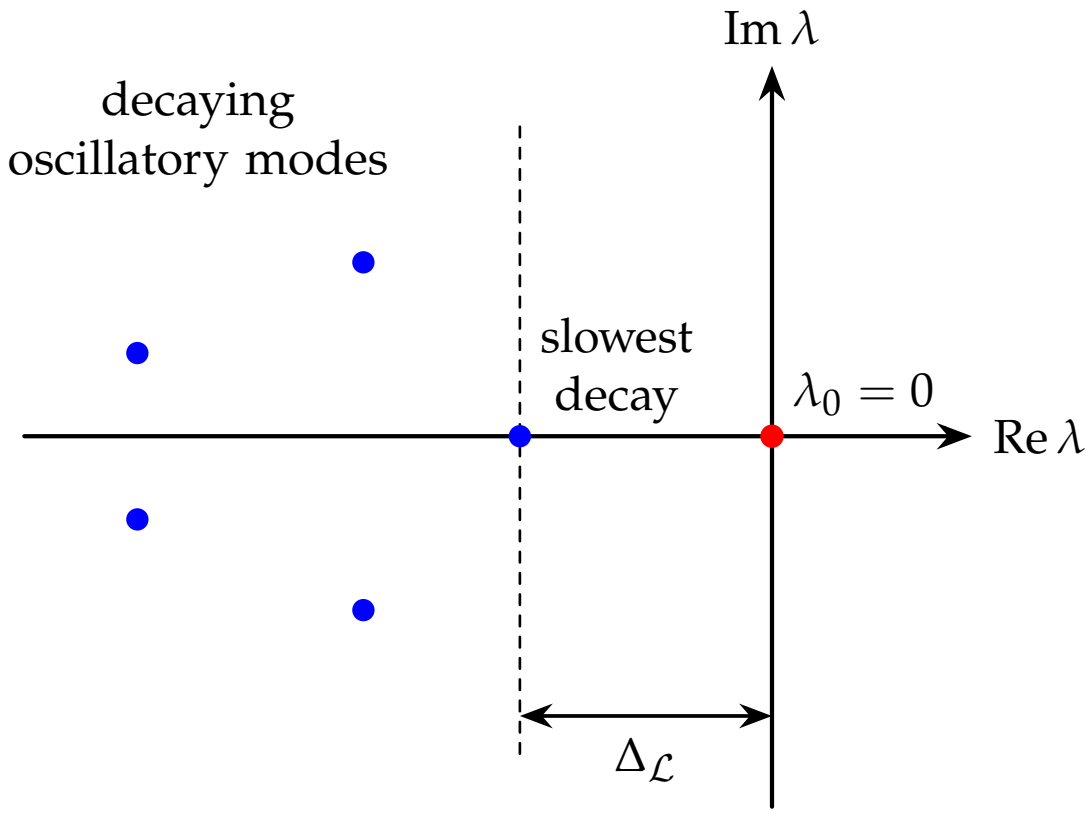

\index{Stationary state}\index{Liouvillian gap}%
Suppose the stationary state is unique and all other eigenvalues have strictly negative real part. Define
\begin{equation}
    \Delta_{\Liouv}
    =\min_{k\neq0}\bigl[-\operatorname{Re}\lambda_k\bigr]
    =-\max_{k\neq0}\operatorname{Re}\lambda_k>0.
    \label{eq:liouvillian-gap-ch6}
\end{equation}
The slowest decaying mode has a characteristic time
\begin{equation}
    \tau_{\mathrm{rel}}\sim\frac{1}{\Delta_{\Liouv}}.
    \label{eq:relaxation-gap-ch6}
\end{equation}
An observable may relax faster if it has zero overlap with the slowest mode, but the gap gives the longest generic exponential relaxation scale (Fig.~\ref{fig:liouvillian-spectrum-ch6}). Mode amplitudes also affect finite-time relaxation.

If zero is degenerate, the dynamics has more than one linearly independent stationary operator. Physical stationary density matrices then form a set rather than a single attractor, and the long-time state can retain information about the initial condition through its projection onto that stationary subspace. If a nonzero eigenvalue lies on the imaginary axis, $\operatorname{Re}\lambda_k=0$, the corresponding contribution has constant amplitude and can generate persistent oscillations. In either case the long-time dynamics cannot be summarized by relaxation toward one stationary density operator with a single characteristic time.

\section{Qubit example: pure dephasing}
\index{Dephasing!Lindblad dynamics}%
Consider a qubit with $H=0$ and one Lindblad operator
\begin{equation}
    L_\phi=\sqrt{\frac{\gamma_\phi}{2}}\,Z.
    \label{eq:Lphi-ch6}
\end{equation}
Since $Z^2=\id$,
\begin{equation}
    \dot\rho
    =\frac{\gamma_\phi}{2}\left(Z\rho Z-\rho\right).
    \label{eq:dephasing-master-ch6}
\end{equation}
Writing
\begin{equation}
    \rho=
    \begin{pmatrix}
      \rho_{00} & \rho_{01}\\
      \rho_{10} & \rho_{11}
    \end{pmatrix},
\end{equation}
one finds
\begin{equation}
    Z\rho Z
    =\begin{pmatrix}
      \rho_{00} & -\rho_{01}\\
      -\rho_{10} & \rho_{11}
    \end{pmatrix}.
\end{equation}
Therefore
\begin{equation}
    \dot\rho_{00}=0,
    \qquad
    \dot\rho_{11}=0,
    \qquad
    \dot\rho_{01}=-\gamma_\phi\rho_{01},
    \qquad
    \dot\rho_{10}=-\gamma_\phi\rho_{10}.
    \label{eq:dephasing-components-ch6}
\end{equation}
The solution is
\begin{equation}
    \rho(t)=
    \begin{pmatrix}
      \rho_{00}(0) & \e^{-\gamma_\phi t}\rho_{01}(0)\\
      \e^{-\gamma_\phi t}\rho_{10}(0) & \rho_{11}(0)
    \end{pmatrix}.
    \label{eq:dephasing-solution-ch6}
\end{equation}
Populations are conserved and coherences decay exponentially. This is the phase-flip channel of Eq.~\eqref{eq:phase-flip-density-matrix} with $p(t)=(1-\e^{-\gamma_\phi t})/2$. With
\begin{equation}
    \rho=\frac12(\id+r_xX+r_yY+r_zZ),
\end{equation}
the Bloch components obey
\begin{equation}
    r_x(t)=\e^{-\gamma_\phi t}r_x(0),
    \qquad
    r_y(t)=\e^{-\gamma_\phi t}r_y(0),
    \qquad
    r_z(t)=r_z(0).
\end{equation}
The pure-dephasing time in this convention is
\begin{equation}
    T_\phi=\frac{1}{\gamma_\phi}.
\end{equation}

The operator basis
\begin{equation}
    F_0=\frac{\id}{\sqrt2},\quad
    F_1=\frac{X}{\sqrt2},\quad
    F_2=\frac{Y}{\sqrt2},\quad
    F_3=\frac{Z}{\sqrt2}
\end{equation}
is orthonormal in the Hilbert--Schmidt inner product. In this basis,
\begin{equation}
    \mathbb L_\phi
    =\begin{pmatrix}
      0&0&0&0\\
      0&-\gamma_\phi&0&0\\
      0&0&-\gamma_\phi&0\\
      0&0&0&0
    \end{pmatrix}.
    \label{eq:dephasing-liouv-matrix-ch6}
\end{equation}
Thus $\id$ and $Z$ are zero modes, whereas $X$ and $Y$ decay with eigenvalue $-\gamma_\phi$. The distinction has a direct interpretation in the density matrix. The coefficients of $\id$ and $Z$ determine the populations, while the coefficients of $X$ and $Y$ determine the real and imaginary parts of the off-diagonal element,
\begin{equation}
    \rho_{01}=\frac12(r_x-\ii r_y).
\end{equation}
Pure dephasing removes the latter components but leaves $r_z$, and therefore the initial populations, unchanged.

Every state diagonal in the computational basis is consequently stationary,
\begin{equation}
    \rho_{\mathrm{ss}}(p)
    =p\proj0+(1-p)\proj1,
    \qquad 0\leq p\leq1.
\end{equation}
There is no unique attracting steady state: different initial populations lead to different asymptotic density matrices. Geometrically, the Bloch vector loses its transverse components and approaches the $z$ axis at the value of $r_z$ fixed by the initial state. The bath erases phase coherence without inducing population relaxation.

\section{Qubit example: spontaneous emission}
\index{Spontaneous emission}\index{Amplitude damping!master equation}%
Consider a two-level system with ground state $\ket0$, excited state $\ket1$, and $H=0$. Spontaneous emission is described by
\begin{equation}
    L_1=\sqrt{\gamma_1}\,\sigma_-,
    \qquad
    \sigma_-=\ketbra{0}{1}.
    \label{eq:spont-jump-ch6}
\end{equation} Here $\sigma_+=\sigma_-^\dagger$. In the computational basis of Eq.~\eqref{eq:qubit-general-ch1}, $\sigma_-=(X+\ii Y)/2$: the subscript refers to lowering the energy from $\ket1$ to $\ket0$.
The master equation is
\begin{equation}
    \dot\rho
    =\gamma_1\left(
       \sigma_-\rho\sigma_+
       -\frac12\{\sigma_+\sigma_-,\rho\}
    \right).
    \label{eq:spont-master-ch6}
\end{equation}
Since $\sigma_+\sigma_-=\proj1$,
\begin{align}
    \sigma_-\rho\sigma_+
      &=\rho_{11}\proj0,\\
    \frac12\{\proj1,\rho\}
      &=\frac12
      \begin{pmatrix}
        0&\rho_{01}\\
        \rho_{10}&2\rho_{11}
      \end{pmatrix}.
\end{align}
Hence
\begin{equation}
    \dot\rho
    =\gamma_1
    \begin{pmatrix}
      \rho_{11} & -\rho_{01}/2\\
      -\rho_{10}/2 & -\rho_{11}
    \end{pmatrix}.
    \label{eq:spont-component-matrix-ch6}
\end{equation}
The matrix elements obey
\begin{equation}
    \dot\rho_{11}=-\gamma_1\rho_{11},
    \qquad
    \dot\rho_{00}=\gamma_1\rho_{11},
    \qquad
    \dot\rho_{01}=-\frac{\gamma_1}{2}\rho_{01}.
    \label{eq:spont-components-ch6}
\end{equation}
For a normalized initial state,
\begin{align}
    \rho_{11}(t)&=\e^{-\gamma_1t}\rho_{11}(0),\\
    \rho_{00}(t)&=1-\e^{-\gamma_1t}\rho_{11}(0),\\
    \rho_{01}(t)&=\e^{-\gamma_1t/2}\rho_{01}(0).
    \label{eq:spont-solutions-ch6}
\end{align}
The population relaxation time is
\begin{equation}
    T_1=\frac1{\gamma_1}.
\end{equation}
Spontaneous emission also destroys coherence, but at half the population-decay rate. With no additional dephasing,
\begin{equation}
    T_2=\frac{2}{\gamma_1}=2T_1.
    \label{eq:T2-spont-ch6}
\end{equation}

The two time scales follow from the Liouvillian spectrum. In the basis $\{\id,Z,X,Y\}/\sqrt2$,
\begin{equation}
    \mathbb L_1
    =\begin{pmatrix}
      0&0&0&0\\
      \gamma_1&-\gamma_1&0&0\\
      0&0&-\gamma_1/2&0\\
      0&0&0&-\gamma_1/2
    \end{pmatrix}.
    \label{eq:spont-liouv-matrix-ch6}
\end{equation}
Its eigenvalues are
\begin{equation}
    0,
    \qquad
    -\gamma_1,
    \qquad
    -\frac{\gamma_1}{2},
    \qquad
    -\frac{\gamma_1}{2}.
    \label{eq:spont-spectrum-ch6}
\end{equation}
The right zero mode is proportional to
\begin{equation}
    \id+Z=2\proj0,
\end{equation}
so the unique stationary state is $\rho_{\mathrm{ss}}=\proj0$. The mode $Z$ decays with rate $\gamma_1$, while $X$ and $Y$ decay with rate $\gamma_1/2$. The Liouvillian gap is therefore
\begin{equation}
    \Delta_{\Liouv}=\frac{\gamma_1}{2}.
\end{equation}
The eigenoperators $X$ and $Y$ encode the off-diagonal part of the density matrix and therefore describe the decay of quantum coherence. Their eigenvalue $-\gamma_1/2$ is closer to zero than the population-relaxation eigenvalue $-\gamma_1$. Consequently the longest exponential time scale of this Liouvillian is the coherence-decay time $2/\gamma_1$, even though the dissipative mechanism is spontaneous loss of excitation.

\subsection{Spontaneous emission together with pure dephasing}
\index{Relaxation!longitudinal and transverse}%
Independent dissipative mechanisms contribute additively to the generator. With the two operators in Eqs.~\eqref{eq:Lphi-ch6} and \eqref{eq:spont-jump-ch6},
\begin{equation}
    \dot\rho
    =\gamma_1\Diss{\sigma_-}(\rho)
    +\frac{\gamma_\phi}{2}(Z\rho Z-\rho).
    \label{eq:combined-relax-dephase-ch6}
\end{equation}
The excited population still satisfies
\begin{equation}
    \rho_{11}(t)=\e^{-\gamma_1t}\rho_{11}(0),
\end{equation}
whereas
\begin{equation}
    \rho_{01}(t)
    =\rho_{01}(0)
      \exp\!\left[-\left(\frac{\gamma_1}{2}+\gamma_\phi\right)t\right].
\end{equation}
Thus
\begin{equation}
    \boxed{
    \frac1{T_2}=\frac1{2T_1}+\frac1{T_\phi}
    }
    \label{eq:T1T2-ch6}
\end{equation}
and consequently $T_2\leq2T_1$. The equality holds only when there is no additional pure dephasing.

\section[Microscopic origin of the Lindblad equation]{Microscopic origin of the Lindblad equation}
\index{Lindblad equation!microscopic derivation}\index{Born--Markov approximation}\index{Secular approximation}%
\label{sec:microscopic-lindblad-ch6}
A microscopic derivation starts from the Hamiltonian dynamics of system and bath and eliminates the environmental degrees of freedom perturbatively. The weak-coupling route below retains the steps needed to identify the Born, Markov, and secular approximations while leaving bath-specific integrals unevaluated.\space{}See Ref.~\cite[Secs.~3.2--3.3]{wiseman-milburn} and Ref.~\cite{manzano2020}.

Using the convention introduced at the beginning of the chapter, identity factors in the free Hamiltonians are suppressed and we write
\begin{equation}
    H_{SB}=H_S+H_B+gV,
    \qquad
    V=\sum_\alpha A_\alpha\otimes B_\alpha,
    \label{eq:micro-total-H-ch6}
\end{equation}
with weak dimensionless coupling $g$. Choose Hermitian $A_\alpha$ and $B_\alpha$, and assume a factorized initial state $\rho_{SB}(0)=\rho_S(0)\otimes\rho_B$ with $[H_B,\rho_B]=0$. Any bath average $\Tr_B(B_\alpha\rho_B)$ can be absorbed into a redefinition of $H_S$, so we take
\begin{equation}
    \Tr_B(B_\alpha\rho_B)=0.
\end{equation}
In the interaction picture generated by $H_S+H_B$,
\begin{equation}
    \frac{\diff\widetilde\rho_{SB}}{\diff t}
    =-\ii g[\widetilde V(t),\widetilde\rho_{SB}(t)].
    \label{eq:micro-interaction-vn-ch6}
\end{equation}
Integrating once and substituting the result back into the differential equation gives
\begin{align}
    \frac{\diff\widetilde\rho_{SB}}{\diff t}
    ={}&-\ii g[\widetilde V(t),\widetilde\rho_{SB}(0)]
    \nonumber\\
    &-g^2\int_0^t \diff s\,
    [\widetilde V(t),[\widetilde V(s),\widetilde\rho_{SB}(s)]].
    \label{eq:micro-second-order-ch6}
\end{align}
For the factorized initial state, tracing the first-order commutator over the environment gives $\sum_\alpha[\widetilde A_\alpha(t),\rho_S(0)]\Tr_B[\widetilde B_\alpha(t)\rho_B]=0$ by stationarity and the zero-mean condition.

\paragraph{Born approximation.}
Weak coupling is used to replace the total state inside the second-order integral by
\begin{equation}
    \widetilde\rho_{SB}(s)
    \simeq
    \widetilde\rho_S(s)\otimes\rho_B,
    \label{eq:born-approx-ch6}
\end{equation}
where $\rho_B$ is taken to be stationary under its free Hamiltonian $H_B$. Explicitly,
\begin{equation}
    \e^{-\ii H_Bt}\rho_B \e^{\ii H_Bt}=\rho_B
    \quad\text{for all }t,
    \qquad\text{equivalently}\qquad
    [H_B,\rho_B]=0.
    \label{eq:bath-stationary-ch6}
\end{equation}
A thermal Gibbs state is the standard example. This condition implies that bath correlation functions are invariant under a common shift of both time arguments and can therefore be written as functions of a time difference. System--bath correlations are generated by the interaction, but their feedback on the reservoir state is neglected to the perturbative order being retained. The reduced equation becomes
\begin{equation}
    \frac{\diff\widetilde\rho_S}{\diff t}
    =-g^2\int_0^t \diff s\,
    \Tr_B\!\left[
      \widetilde V(t),
      [\widetilde V(s),\widetilde\rho_S(s)\otimes\rho_B]
    \right].
    \label{eq:born-equation-ch6}
\end{equation}

\paragraph{Markov approximation.}
Let $\tau_B$ be the decay time of bath correlations and $\tau_R$ the time over which the interaction-picture state $\widetilde\rho_S$ changes appreciably. If
\begin{equation}
    \tau_B\ll\tau_R,
    \label{eq:markov-timescales-ch6}
\end{equation}
then only values $s\simeq t$ contribute appreciably to the integral. One replaces $\widetilde\rho_S(s)$ by $\widetilde\rho_S(t)$, writes $\tau=t-s$, and, for times $t\gg\tau_B$, extends the upper limit to infinity:
\begin{equation}
    \frac{\diff\widetilde\rho_S}{\diff t}
    =-g^2\int_0^\infty\diff\tau\,
    \Tr_B\!\left[
      \widetilde V(t),
      [\widetilde V(t-\tau),\widetilde\rho_S(t)\otimes\rho_B]
    \right].
    \label{eq:born-markov-ch6}
\end{equation}
The equation is now local in time. The bath enters only through correlation functions such as
\begin{equation}
    C_{\alpha\beta}(\tau)
    =\Tr_B\!\left[
      \widetilde B_\alpha(\tau)B_\beta\rho_B
    \right].
    \label{eq:bath-corr-ch6}
\end{equation}
No specific reservoir spectrum is needed at this stage.

\paragraph{System frequencies and the secular approximation.}
Let
\begin{equation}
    H_S=\sum_\epsilon\epsilon\,\Pi_\epsilon.
\end{equation}
Each system coupling operator can be decomposed according to Bohr frequencies,
\begin{equation}
    A_\alpha(\omega)
    =\sum_{\epsilon'-\epsilon=\omega}
      \Pi_\epsilon A_\alpha\Pi_{\epsilon'},
    \qquad
    \widetilde A_\alpha(t)
    =\sum_\omega \e^{-\ii\omega t}A_\alpha(\omega).
    \label{eq:bohr-decomp-ch6}
\end{equation}
Substitution in Eq.~\eqref{eq:born-markov-ch6} produces terms proportional to
\begin{equation}
    \e^{\ii(\omega'-\omega)t}.
\end{equation}
If distinct Bohr frequencies are separated on a scale large compared with the inverse relaxation time, terms with $\omega\neq\omega'$ average to nearly zero on the coarse-grained time scale. Discarding them is the secular, or rotating-wave, approximation at the level of the master equation. Terms within the same Bohr-frequency block are retained, including transitions with degenerate frequencies.

For each surviving frequency, define the one-sided bath integral
\begin{equation}
    \Gamma_{\alpha\beta}(\omega)
    =\int_0^\infty\diff\tau\,
      \e^{\ii\omega\tau}C_{\alpha\beta}(\tau).
    \label{eq:gamma-one-sided-ch6}
\end{equation}
Its Hermitian and anti-Hermitian parts are written
\begin{equation}
    \Gamma_{\alpha\beta}(\omega)
    =\frac12\gamma_{\alpha\beta}(\omega)
    +\ii S_{\alpha\beta}(\omega).
\end{equation}
The anti-Hermitian part produces the Lamb-shift Hamiltonian
\begin{equation}
    H_{\mathrm{LS}}
    =g^2\sum_{\omega}\sum_{\alpha,\beta}
      S_{\alpha\beta}(\omega)
      A_\alpha^\dagger(\omega)A_\beta(\omega).
    \label{eq:lamb-shift-ch6}
\end{equation}
The Hermitian matrices $\gamma(\omega)$ are positive semidefinite and give the dissipative rates. Explicitly, $\gamma=\Gamma+\Gamma^\dagger$ and $S=(\Gamma-\Gamma^\dagger)/(2\ii)$ as matrices in the coupling indices. For a stationary bath and Hermitian coupling operators, $\gamma_{\alpha\beta}(\omega)=\int_{-\infty}^{\infty}\diff\tau\,\e^{\ii\omega\tau}C_{\alpha\beta}(\tau)$ is a positive spectral matrix; the overall factor $g^2$ is kept outside it~\cite{breuer:open-quantum}. The reduced Schr\"odinger-picture equation is
\begin{align}
    \dot\rho_S
    ={}&-\ii[H_S+H_{\mathrm{LS}},\rho_S]
    \nonumber\\
    &+g^2\sum_{\omega}\sum_{\alpha,\beta}
      \gamma_{\alpha\beta}(\omega)
      \left[
        A_\beta(\omega)\rho_S A_\alpha^\dagger(\omega)
        -\frac12\left\{
          A_\alpha^\dagger(\omega)A_\beta(\omega),\rho_S
        \right\}
      \right].
    \label{eq:micro-gksl-ch6}
\end{align}
Diagonalizing each positive matrix $\gamma(\omega)$ converts Eq.~\eqref{eq:micro-gksl-ch6} into the Lindblad form of Eq.~\eqref{eq:gksl-ch6}.

The three approximations have distinct roles. The Born approximation uses weak coupling to close the equation for $\rho_S$. The Markov approximation removes the dependence on earlier reduced states when bath correlations decay rapidly. The secular approximation removes interference between well-separated transition frequencies and yields the positive rate matrices entering the GKSL generator. If the relevant time scales are not well separated, this weak-coupling secular construction can fail; a different time-local approximation or a description with memory may be needed.

\section{Conclusions}
For time-homogeneous Markovian dynamics, the reduced evolution forms a CPTP semigroup $\Phi_t=\e^{t\Liouv}$. Its infinitesimal generator has the GKSL form: a Hamiltonian commutator accounts for coherent motion, while the dissipators account for irreversible changes produced by the coupling to unobserved degrees of freedom. The Lindblad operators used to represent a given generator are not unique; unitary mixing and shifts by the identity can change the individual jump terms without changing the unconditional evolution.

Because $\Liouv$ is a linear map on the $d^2$-dimensional space of operators, its spectrum organizes the dynamics into relaxation and oscillation modes. Right eigenoperators specify the operator structures that evolve with definite exponential factors, while left eigenoperators determine how strongly the initial state excites those structures. Stationary states are right zero modes, trace preservation supplies the identity as a left zero mode, and the Liouvillian gap sets the longest generic exponential relaxation scale when the stationary state is unique and the remaining modes have strictly negative real parts.

The qubit examples separate two common mechanisms. Pure dephasing removes the transverse Bloch components while retaining the initial populations, so an entire family of diagonal states is stationary. Spontaneous emission transfers population to the ground state and has a unique stationary density operator. With both processes present, population relaxation and additional phase noise combine according to $1/T_2=1/(2T_1)+1/T_\phi$.

The effective-Hamiltonian decomposition and the freedom in the jump representation will reappear when the environment is monitored and the same master equation is resolved into conditioned stochastic evolutions. The microscopic weak-coupling construction gives a complementary viewpoint: Born, Markov, and secular approximations specify the regime in which such a time-homogeneous Lindblad description can be derived from a Hamiltonian model of system and bath.

\chapterguide{
\item Relate a continuous-time family of quantum channels to a semigroup and its generator.
\item Derive the GKSL structure from the short-time Kraus expansion and identify the roles of the Hamiltonian and dissipative terms.
\item Construct the matrix representation of a Liouvillian in an orthonormal operator basis and distinguish right from left eigenoperators.
\item Read steady states, decay rates, oscillation frequencies, and the Liouvillian gap from the spectrum.
\item Solve pure dephasing and spontaneous emission explicitly and identify $T_1$, $T_2$, and $T_\phi$.
}{
\item Why must the nontrivial infinitesimal Kraus operators scale as $\sqrt{\delta t}$ rather than as $\delta t$?
\item Why is the identity a left zero mode of every trace-preserving Liouvillian?
\item Why does pure dephasing have no unique stationary state, whereas spontaneous emission does?
\item Under which assumptions can $1/\Delta_{\Liouv}$ be interpreted as the longest relaxation time?
}{
\item \par Using the orthonormal basis $\{\id,X,Y,Z\}/\sqrt2$, construct the Liouvillian matrix for simultaneous pure dephasing and spontaneous emission, with both rates positive. Identify its eigenvalues, stationary state, and the modes setting $T_1$ and $T_2$.
\item \par Add a Hamiltonian $H=\omega Z/2$ to the combined generator of the preceding exercise. Find the complex eigenvalues of the coherence modes and explain how their oscillations and decay appear in the time dependence of $\avg{X}$.
}

\chapter[Quantum Trajectories and Continuous Monitoring]{Quantum Trajectories and Continuous Monitoring}
\label{chap:quantum-trajectories}

\section{Introduction}
The Lindblad equation describes the evolution of a system when the environment is not observed. Yet the environment often carries information about what the system has done. Light emitted by an atom, for example, can be collected by a photodetector. If the detector registers a photon, we learn that an emission has occurred; if it remains silent, that absence of a signal can also change what we know about the atom.

The state assigned using the observed record is called the \emph{conditional state}. Following that state as new results arrive gives a \emph{quantum trajectory}. Photon counting leads to sudden jumps, while other ways of measuring the same outgoing light give continuous, noisy trajectories. In all cases, averaging over the possible records recovers the Lindblad evolution. The distinction is the same one encountered for generalized measurements: retaining an outcome and forgetting it lead to different descriptions of the system.

\section{From a master equation to a measurement record}
\index{Quantum trajectory}\index{Unraveling}%
\label{sec:qt-conditioning}
Consider a system that can emit photons into its surroundings. The outgoing light is collected by a photodetector. Absorbing a photon changes the detector's internal state and produces a signal that can be read out, such as an electrical pulse. We shall call such a signal a \emph{click}. The detector reads the light emitted by the system; it need not interact directly with the system itself. We assume the usual Markovian regime, in which emitted light does not return to interact with the system.

The outgoing field and the system become correlated during the emission process. Measuring the field then provides information about the system. For example, after a click we know that an emission has taken place, even if the system was initially in a superposition of states with different probabilities of emitting. The appropriate state to use for subsequent predictions must take the observed result into account.

For simplicity, consider one emission channel, vacuum input, ideal detection, and no feedback from the detector to the system. Denote the collapse operator of this emission channel by $L$. When the detector record is ignored, the system obeys
\begin{equation}
 \dot\rho=\Liouv(\rho)=-\ii[H,\rho]+\Diss{L}(\rho).
 \label{eq:qt-lindblad}
\end{equation}
To first order in the short interval $\diff t$, the channel is represented by the same infinitesimal Kraus construction as in Eq.~\eqref{eq:small-kraus-general-ch6},
\begin{equation}
 K_0=\id-\left(\ii H+\tfrac12L^\dagger L\right)\diff t,
 \qquad K_1=\sqrt{\diff t}\,L.
 \label{eq:qt-kraus}
\end{equation}
We now give these two operators a physical meaning: $K_0$ corresponds to no detected photon, and $K_1$ to a click. More than one click in such a short interval has probability $O(\diff t^2)$, provided the emission rate is finite.

One can represent the detector and outgoing field by two distinguishable record states, $\ket0_D$ and $\ket1_D$. After the field has interacted with the detector, originally in a $\ket{\text{ready}}_D$ state, the correlations with an initially pure system state can be represented, to the order considered here, as
\begin{equation}
 \ket\psi\ket{\mathrm{ready}}_D\longmapsto
 K_0\ket\psi\ket0_D+K_1\ket\psi\ket1_D.
 \label{eq:qt-output}
\end{equation}
The record states stand for the effective outcomes \emph{no click} and \emph{click}; they need not be literal photon-number states of the detector. The two terms describe different possible readings of the apparatus. The completeness relation $K_0^\dagger K_0+K_1^\dagger K_1=\id+O(\diff t^2)$ ensures that their probabilities add to one to first order.

\begin{figure}[!tb]
	\centering
	\begin{tikzpicture}[x=1cm,y=1cm,
		qtno/.style={-Stealth,draw=MidnightBlue,line width=0.9pt},
		qtclick/.style={-Stealth,draw=BrickRed,line width=0.9pt,densely dashed},
		qtstate/.style={circle,fill=black,inner sep=1.35pt}]
		\foreach \x/\tick in {0/0,2/{\diff t},4/{2\diff t},6/{3\diff t}} {
			\draw[gray!42,densely dashed] (\x,-3.20)--(\x,3.20);
			\node[below = 8 pt,font=\scriptsize] at (\x,-3.20) {$\tick$};
			\draw (\x,-3.38) -- (\x,-3.5);
		}
		\draw[-Stealth,black,line width=0.55pt] (-0.30,-3.44)--(6.80,-3.44) node[right,font=\small] {$t$};
		\coordinate (r)   at (0,0);
		\coordinate (a)   at (2,1.45);
		\coordinate (b)   at (2,-1.45);
		\coordinate (aa)  at (4,2.38);
		\coordinate (ab)  at (4,0.52);
		\coordinate (ba)  at (4,-0.52);
		\coordinate (bb)  at (4,-2.38);
		\coordinate (aaa) at (6,2.84);
		\coordinate (aab) at (6,1.92);
		\coordinate (aba) at (6,0.98);
		\coordinate (abb) at (6,0.32);
		\coordinate (baa) at (6,-0.32);
		\coordinate (bab) at (6,-0.98);
		\coordinate (bba) at (6,-1.92);
		\coordinate (bbb) at (6,-2.84);
		\draw[qtno,shorten >= 2pt]    (r)--(a);
		\draw[qtclick,shorten >= 2pt] (r)--(b);
		\draw[qtno,shorten >= 2pt]    (a)--(aa);
		\draw[qtclick,shorten >= 2pt] (a)--(ab);
		\draw[qtno,shorten >= 2pt]    (b)--(ba);
		\draw[qtclick,shorten >= 2pt] (b)--(bb);
		\draw[qtno,shorten >= 2pt]    (aa)--(aaa);
		\draw[qtclick,shorten >= 2pt] (aa)--(aab);
		\draw[qtno,shorten >= 2pt]    (ab)--(aba);
		\draw[qtclick,shorten >= 2pt] (ab)--(abb);
		\draw[qtno,shorten >= 2pt]    (ba)--(baa);
		\draw[qtclick,shorten >= 2pt] (ba)--(bab);
		\draw[qtno,shorten >= 2pt]    (bb)--(bba);
		\draw[qtclick,shorten >= 2pt] (bb)--(bbb);
		\foreach \v in {r,a,b,aa,ab,ba,bb,aaa,aab,aba,abb,baa,bab,bba,bbb}
		\node[qtstate] at (\v) {};
		\node[above left=2pt,font=\small] at (r) {$\rho(0)$};
		\node[above left=1pt,font=\scriptsize,text=MidnightBlue] at (a) {$m_1=0$};
		\node[below left=1pt,font=\scriptsize,text=BrickRed] at (b) {$m_1=1$};
		\draw[qtno] (7.00,1.20)--(7.80,1.20);
		\node[anchor=west,font=\scriptsize] at (7.94,1.20) {no click ($m=0$)};
		\draw[qtclick] (7.00,0.57)--(7.80,0.57);
		\node[anchor=west,font=\scriptsize] at (7.94,0.57) {click ($m=1$)};
		\node[font=\footnotesize] at (6.52,0.00) {$\cdots$};
	\end{tikzpicture}
	\caption{Possible quantum trajectories associated with successive photon-counting results. Each node represents a state conditioned on the record along the path leading to it. In a short interval, a click has probability $p(1\mid\mathcal R_t)=\Tr(L^\dagger L\rho_{\mathcal R_t}(t))\diff t$, whereas no click has probability $1-p(1\mid\mathcal R_t)$, to first order. The vertical positions are schematic.}
	\label{fig:qt-record-tree}
\end{figure}
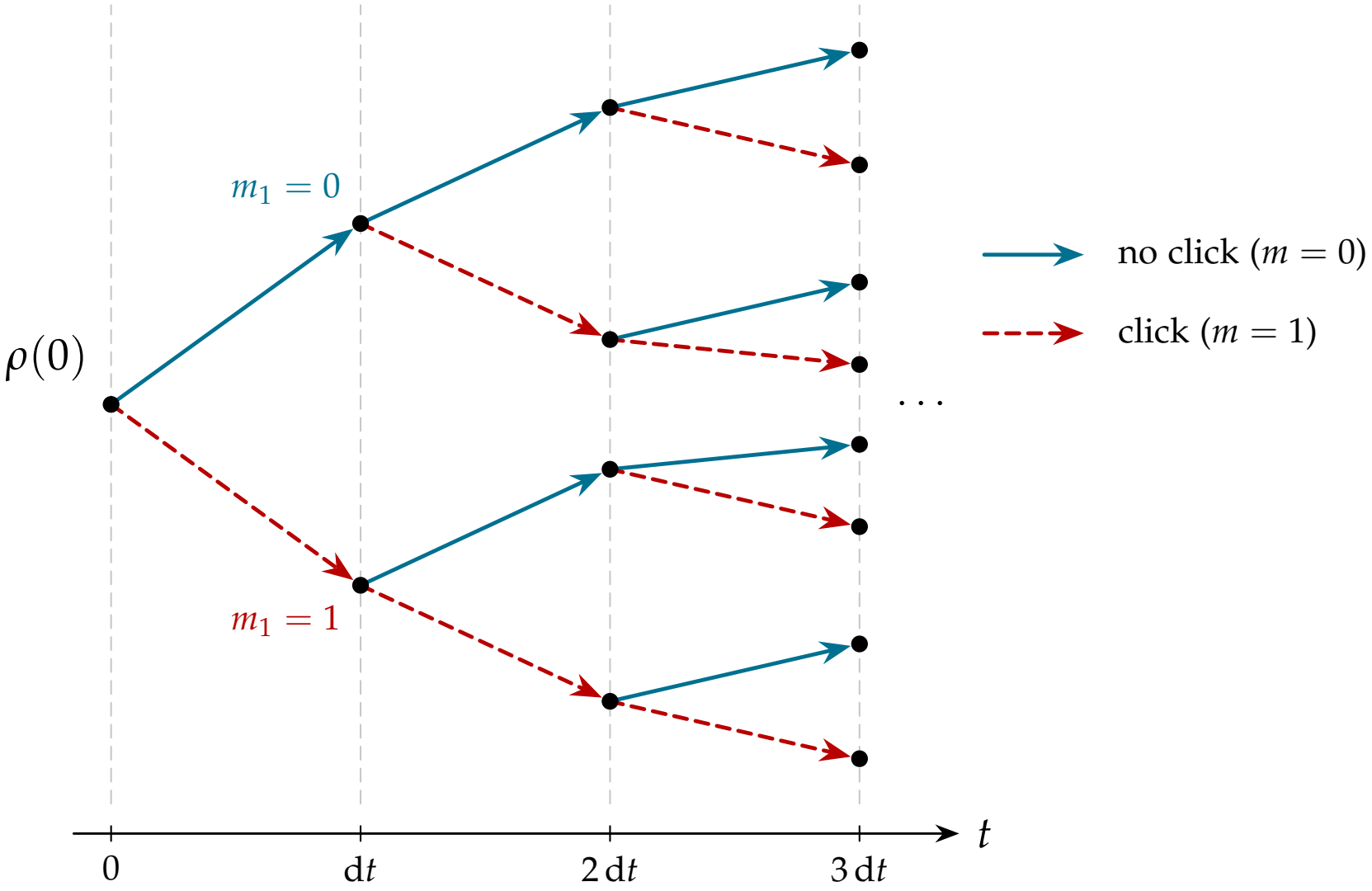

Let $\mathcal R_t=(m_1,m_2,\ldots,m_n)$, with $m_k\in\{0,1\}$ and $t=n\diff t$, denote the sequence of detector outcomes recorded up to time $t$. The state conditioned on this particular record is $\rho_{\mathcal R_t}(t)$, which we shall also write as $\rho_c(t)$ when the record is understood. If the next outcome is $m$, the record becomes $(\mathcal R_t,m)$ and the generalized-measurement rule gives
\begin{equation}
 \begin{aligned}
 p(m\mid\mathcal R_t)
   &=\Tr\!\left(K_m\rho_{\mathcal R_t}(t)K_m^\dagger\right),\\
 \rho_{\mathcal R_t,m}(t+\diff t)
   &=\frac{K_m\rho_{\mathcal R_t}(t)K_m^\dagger}
           {p(m\mid\mathcal R_t)}.
 \end{aligned}
 \label{eq:qt-instrument}
\end{equation}
Thus the current state determines the probabilities of the next readings, and the observed result determines the next state. Following one sequence of results gives a quantum trajectory, as illustrated in Fig.~\ref{fig:qt-record-tree}. For a fixed preceding record, we abbreviate $p_m=p(m\mid\mathcal R_t)$ and $\rho_{c,m}'=\rho_{\mathcal R_t,m}(t+\diff t)$; the prime denotes the state after the next measurement.

Suppose first that the record up to time $t$ is known, so that $\rho_c(t)$ is fixed. If we do not read the \emph{next} outcome, we must combine the two possible updated states with their respective probabilities. In Eq.~\eqref{eq:qt-instrument}, $\rho_{c,0}'$ and $\rho_{c,1}'$ are normalized conditional states (pure or mixed, depending on the initial state); neither is itself an average. Multiplying by $p_m$ removes the normalization denominator. Explicitly,
\begin{align*}
 p_0\rho_{c,0}'
 &=K_0\rho_c K_0^\dagger
 =\rho_c-\ii[H,\rho_c]\diff t
    -\tfrac12\{L^\dagger L,\rho_c\}\diff t+O(\diff t^2),\\
 p_1\rho_{c,1}'
 &=K_1\rho_c K_1^\dagger
 =L\rho_c L^\dagger\diff t.
\end{align*}
Adding these contributions gives
\begin{equation}
 \sum_m p_m\rho_{c,m}'=\sum_m K_m\rho_c K_m^\dagger
 =\rho_c+\Liouv(\rho_c)\diff t+O(\diff t^2).
 \label{eq:qt-forget}
\end{equation}
This is an average over the \emph{next} detector result, still conditioned on the earlier record $\mathcal R_t$. We denote it by $\mathbb E_m[\rho_c(t+\diff t)\mid\mathcal R_t]$, where the subscript $m$ emphasizes that only the new outcome is averaged over.

To discard the entire measurement record, we must average also over all possible earlier results. Write $P(\mathcal R_t)$ for the probability of a record. The unconditional density matrix is
\begin{equation}
 \rho(t)=\mathbb E[\rho_c(t)]
 =\sum_{\mathcal R_t}P(\mathcal R_t)\,\rho_{\mathcal R_t}(t),
 \label{eq:qt-averages}
\end{equation}
where the sum represents all possible records (or the corresponding average when the records are continuous). Below, $\mathbb E$ without a subscript denotes the full ensemble average, while $\mathbb E_{\mathcal R_t}$ averages over the preceding records up to time $t$. Equation~\eqref{eq:qt-forget} then gives, step by step,
\begin{align*}
 \rho(t+\diff t)
 &=\mathbb E_{\mathcal R_t}\!\left[
       \sum_m p_m\rho_{c,m}'\right]\\
 &=\mathbb E_{\mathcal R_t}[\rho_c(t)]
   +\mathbb E_{\mathcal R_t}[\Liouv(\rho_c(t))]\diff t
   +O(\diff t^2)\\
 &=\rho(t)+\Liouv(\rho(t))\diff t+O(\diff t^2).
\end{align*}
In the last line we used the \emph{linearity} of the Lindblad generator, which allows it to be taken outside the average. The limit $\diff t\to0$ thus recovers $\dot\rho=\Liouv(\rho)$. Different measurements of the outgoing field can give different trajectories while leaving this average unchanged. Such a representation of the master equation by monitored trajectories is called an \emph{unraveling}. For the measurement-based formulation, see Refs.~\cite{wiseman-milburn,carmichael1993}.

For ideal, fully resolved detection, a pure initial state remains pure along a trajectory because each outcome applies a single Kraus operator to a state vector. If some outcomes are missed or lumped together, the conditional state may instead be mixed. Conditioning describes the information available from the record; it does not require selecting only certain experimental runs.

The same averaging argument applies to expectation values. For a time-independent observable $O$, define $\avg{O}_c(t)=\Tr(O\rho_c(t))$. This conditional expectation depends on the measurement record. Its ensemble average is
\begin{align*}
 \mathbb E[\avg{O}_c(t)]
 &=\sum_{\mathcal R_t}P(\mathcal R_t)\,
       \Tr\!\left(O\rho_{\mathcal R_t}(t)\right)\\
 &=\Tr\!\left(O\sum_{\mathcal R_t}P(\mathcal R_t)\,
       \rho_{\mathcal R_t}(t)\right)
 =\Tr(O\rho(t)).
\end{align*}
Using Eq.~\eqref{eq:qt-lindblad}, we can also write its equation of motion explicitly:
\begin{align*}
 \frac{\diff}{\diff t}\mathbb E[\avg{O}_c(t)]
 &=\Tr\!\left(O\Liouv(\rho(t))\right)\\
 &=\Tr\!\left[\left(\ii[H,O]+L^\dagger O L
          -\tfrac12\{L^\dagger L,O\}\right)\rho(t)\right].
\end{align*}
Thus the ensemble-averaged expectation value follows the same evolution as the expectation value calculated directly from the Lindblad equation. Different unravelings produce different conditional trajectories, but not different ensemble averages of $\avg{O}_c$, provided they describe the same unconditional dynamics. For a finite sample of trajectories the equality holds up to statistical error.

\section{Direct photodetection and quantum jumps}
\index{Photon counting}\index{Quantum jump}%
\label{sec:qt-counting}
The two detector outcomes now give two different updates. Their probabilities depend on the state immediately before the measurement, so the earlier record affects the probability of the next click.

\subsection{Click and no-click updates}
\index{Quantum jump!conditional update}\index{Effective non-Hermitian Hamiltonian}%
From $K_1$ in Eq.~\eqref{eq:qt-kraus}, the probability of a click during $\diff t$ is $p_1=r_c\diff t$, where
\begin{equation}
 r_c=\Tr(L^\dagger L\rho_c)=\avg{L^\dagger L}_c.
 \label{eq:qt-rate}
\end{equation}
The quantity $r_c$ is the \emph{conditional emission rate}. A click changes the state according to
\begin{equation}
 \rho_c\longmapsto\frac{L\rho_cL^\dagger}{r_c}.
 \label{eq:qt-jump}
\end{equation}
For example, spontaneous emission from an excited two-level system leaves the atom in its ground state after the photon is detected.

The other outcome is no click, with probability $p_0=1-r_c\diff t$. Using $K_0$ and normalizing gives, to first order,
\begin{equation}
 \rho_c\longmapsto\rho_c+
 \left(-\ii[H,\rho_c]-\tfrac12\{L^\dagger L,\rho_c\}
                 +r_c\rho_c\right)\diff t.
 \label{eq:qt-no-click}
\end{equation}
The last term comes from dividing by $p_0$. In general this update is not the identity: if no photon has appeared, states with a large emission probability become less likely relative to states that rarely emit. The absence of a click is itself a measurement result.

For a pure state it is convenient to describe a succession of no-click results by an \emph{unnormalized} state obeying
\begin{equation}
 \frac{\diff}{\diff t}\ket{\widetilde\psi_0}= -\ii\Heff\ket{\widetilde\psi_0},
 \qquad \Heff=H-\frac{\ii}{2}L^\dagger L.
 \label{eq:qt-heff}
\end{equation}
The non-Hermitian term reduces its norm. In fact, the squared norm
$S(t)=\norm{\ket{\widetilde\psi_0(t)}}^2$ is precisely the probability that no photon has been detected up to time $t$. Differentiating gives
\begin{equation}
 \dot S(t)=-\bra{\widetilde\psi_0}L^\dagger L
                   \ket{\widetilde\psi_0}
          =-r_0(t)S(t),\qquad
 w(t)=-\dot S(t),
 \label{eq:qt-survival}
\end{equation}
where $r_0(t)$ is the rate in the normalized no-click state. Thus $w(t)\diff t$ is the probability that the \emph{first} click occurs between $t$ and $t+\diff t$. The non-Hermitian Hamiltonian describes only the no-click branch; including the jumps restores the trace-preserving evolution.

\subsection{A stochastic equation and its average}
\index{Stochastic master equation!counting}\index{Innovation}%
A trajectory may now be built by alternating no-click evolution with jumps at the observed detection times. It is useful to combine the two rules into one equation. Let $N(t)$ be the total number of detected photons and $\diff N$ the number detected during the next short interval. We have $\diff N=0$ or $1$ and
\begin{equation}
 (\diff N)^2=\diff N,\qquad
 \mathbb E[\diff N\mid\mathcal R_t]=r_c\diff t,
 \label{eq:qt-poisson}
\end{equation}
where $\mathcal R_t$ is the record collected up to time $t$. The rate depends on that record through $\rho_c$; the complete counting process need not have a constant rate.

The state change in the next interval can be written by taking the no-click change and adding the extra change when $\diff N=1$:
\[
\begin{aligned}
 \diff\rho_c={}&\left(-\ii[H,\rho_c]-\tfrac12\{L^\dagger L,\rho_c\}+r_c\rho_c\right)\diff t\\
 &+\left(\frac{L\rho_cL^\dagger}{r_c}-\rho_c\right)\diff N.
\end{aligned}
\]
Rearranging the terms to isolate the Lindblad generator gives the \emph{stochastic master equation} (SME),
\begin{equation}
 \boxed{\displaystyle
 \diff\rho_c=\Liouv(\rho_c)\diff t+
 \left(\frac{L\rho_cL^\dagger}{r_c}-\rho_c\right)
                 (\diff N-r_c\diff t).}
 \label{eq:qt-count-sme}
\end{equation}
The first term is the same evolution that appears without monitoring. The second accounts for the difference between what the detector actually observed and the number of photons predicted from the current state. This difference,
$\diff N-r_c\diff t$, is called the \emph{innovation}.

Its mean, conditioned on the preceding record, is zero. Because $\rho_c$ and $r_c$ are determined by $\mathcal R_t$,
\[
 \begin{aligned}
 &\mathbb E\!\left[\left(\frac{L\rho_cL^\dagger}{r_c}-\rho_c\right)
       (\diff N-r_c\diff t)\mid\mathcal R_t\right]\\
 &\quad=\left(\frac{L\rho_cL^\dagger}{r_c}-\rho_c\right)
       \underbrace{\mathbb E[\diff N-r_c\diff t\mid\mathcal R_t]}_{=0}=0.
 \end{aligned}
\]
Averaging this relation also over earlier records and using the linearity of $\Liouv$ gives $\mathbb E[\diff\rho_c]=\Liouv(\mathbb E[\rho_c])\diff t$: the averaged counting trajectories satisfy the Lindblad equation. If $r_c=0$, a click is impossible and the stochastic term is taken to be zero.

For counting trajectories, the innovation has zero conditional mean, even though the state depends on the preceding record:
\begin{equation}
 \mathbb E\!\left[F(\rho_c)(\diff N-r_c\diff t)\right]
 =\mathbb E\!\left[F(\rho_c)
       \mathbb E[\diff N-r_c\diff t\mid\mathcal R_t]\right]=0.
 \label{eq:qt-innovation-mean}
\end{equation}
Here $F(\rho_c)$ is any quantity determined by the state before the new count.

For several distinguishable emission channels, each detector has its own rate and count increment, and their innovation terms are added to the equation. The effective no-click Hamiltonian contains the sum $\sum_\mu L_\mu^\dagger L_\mu$.

\section{A decaying qubit under photon counting}
\index{Spontaneous emission!quantum trajectory}%
\label{sec:qt-qubit-count}
Use the same amplitude-damping model as in Eq.~\eqref{eq:spont-jump-ch6}:
\begin{equation}
 H=0,\qquad L=\sqrt{\gamma_1}\,\sigma_-,\qquad
 \sigma_-=\ketbra{0}{1},\qquad
 \ket{\psi(0)}=\alpha\ket0+\beta\ket1.
 \label{eq:qt-qubit-model}
\end{equation}
Here $\abs\alpha^2+\abs\beta^2=1$, $\ket0$ is the ground state, and
$\Heff=-\ii\gamma_1\proj1/2$. Consequently
\begin{align}
 \ket{\widetilde\psi_0(t)}&=\alpha\ket0+\beta \e^{-\gamma_1t/2}\ket1,
 \qquad S(t)=\abs\alpha^2+\abs\beta^2\e^{-\gamma_1t},
 \label{eq:qt-qubit-survival}\\
 \ket{\psi_0(t)}&=\frac{\alpha\ket0+\beta \e^{-\gamma_1t/2}\ket1}{\sqrt{S(t)}},
 \qquad w(t)=\gamma_1\abs\beta^2\e^{-\gamma_1t}.
 \label{eq:qt-qubit-conditioned}
\end{align}
A click maps any state with a nonzero excited component to $\ket0$, which then remains dark. There is at most one photon, and its total detection probability is
$\int_0^\infty w(t)\diff t=\abs\beta^2$. For an initially excited qubit, the first-click waiting time is exponential, but the full counting process is not a Poisson process of constant rate: the rate becomes zero after the emission.

For a genuine superposition, the absence of a click gradually increases the ground-state weight. For the special initial state $\ket1$, however, the normalized no-click state remains exactly $\ket1$ until a click occurs. Its declining \emph{survival probability} must not be confused with a declining conditional excitation probability.

The ensemble at time $t$ consists of the no-click branch and all branches that have already clicked. Therefore
\begin{align}
 \rho(t)&=S(t)\proj{\psi_0(t)}+[1-S(t)]\proj0 \nonumber\\
 &=\begin{pmatrix}
 1-\abs\beta^2\e^{-\gamma_1t}&\alpha\beta^*\e^{-\gamma_1t/2}\\
 \alpha^*\beta \e^{-\gamma_1t/2}&\abs\beta^2\e^{-\gamma_1t}
 \end{pmatrix}.
 \label{eq:qt-qubit-average}
\end{align}
This recovers the amplitude-damping solution without solving the master equation again. The different descriptions answer different questions: $\rho(t)$ predicts an experiment without the record, whereas $\ket{\psi_0(t)}$ predicts an experiment conditioned on no click.

\section{Homodyne detection: from counts to diffusion}
\index{Homodyne detection}%
\label{sec:qt-homodyne}
Direct photodetection tells us when a photon is emitted. Its rate, $r_c=\avg{L^\dagger L}_c$, depends on the output intensity but does not reveal the phase of the emitted field. To obtain phase information, the outgoing light can be made to interfere with a strong reference field, called the \emph{local oscillator}, whose phase is known.

\subsection{Balanced homodyne detection}
\begin{figure}[tb]
\centering
\begin{tikzpicture}[>=Latex,thick,node distance=1.05cm]
  \node[draw,rounded corners,minimum width=2.15cm,minimum height=0.85cm,align=center] (sys) {system};
  \node[right=1.35cm of sys,draw,diamond,aspect=1.25,inner sep=1.5pt] (bs) {BS};
  \node[below=1.05cm of bs,draw,rounded corners,minimum width=2.0cm,minimum height=0.72cm,align=center] (lo) {local oscillator\\$b \e^{\ii\phi}$};
  \node[right=1.45cm of bs,yshift=0.60cm,draw,rounded corners,minimum width=1.35cm,minimum height=0.65cm] (dplus) {$D_+$};
  \node[right=1.45cm of bs,yshift=-0.60cm,draw,rounded corners,minimum width=1.35cm,minimum height=0.65cm] (dminus) {$D_-$};
  \node[right=1.1cm of dplus,yshift=-0.60cm,align=center] (diff) {$\diff N_+-\diff N_-$};
  \draw[->] (sys) -- node[above,font=\small] {output} (bs);
  \draw[->] (lo) -- (bs);
  \draw[->] (bs) -- (dplus);
  \draw[->] (bs) -- (dminus);
  \draw[->] (dplus) -- (diff);
  \draw[->] (dminus) -- (diff);
\end{tikzpicture}
\caption{Balanced homodyne detection. The system output interferes with a coherent local oscillator on a 50:50 beam splitter. The large local-oscillator intensity appears almost equally in the two detector signals and cancels in their difference, whereas the interference term changes sign and reveals the selected quadrature.}
\label{fig:qt-homodyne-scheme}
\end{figure}
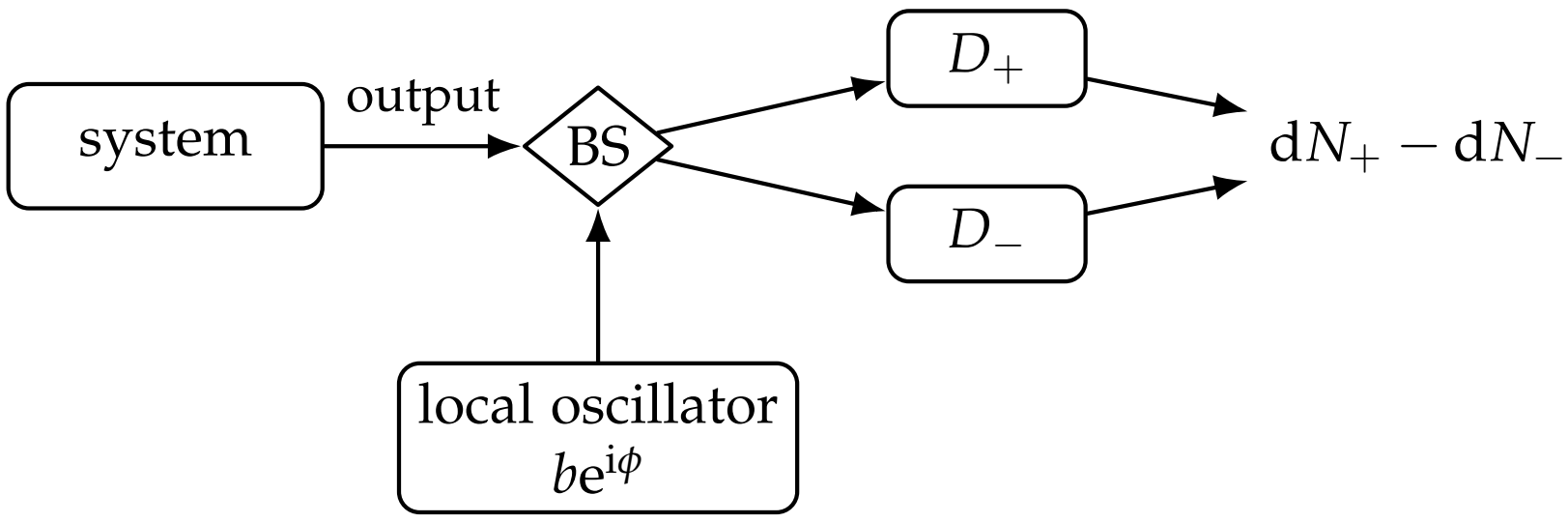

\index{Homodyne detection!balanced scheme}%
In homodyne detection the local oscillator has the same carrier frequency as the signal and amplitude $b\e^{\ii\phi}$, with $b\gg1$. Both fields meet at a 50:50 beam splitter, and a detector counts photons in each outgoing port (Fig.~\ref{fig:qt-homodyne-scheme}). The difference between the counts retains the interference term and removes most of the much larger local-oscillator background.

For the two detectors, the effective counting operators are
\begin{equation}
 L_\pm=\frac{L\pm b\e^{\ii\phi}\id}{\sqrt2}.
 \label{eq:qt-hom-counting-operators}
\end{equation}
Define the quadrature selected by the reference phase,
\begin{equation}
 A_\phi=\e^{-\ii\phi}L,\qquad
 X_\phi=A_\phi+A_\phi^\dagger,\qquad
 m_\phi=\avg{X_\phi}_c.
 \label{eq:qt-quadrature}
\end{equation}
Expanding the two photon-counting rates gives
\begin{equation}
 r_\pm=\avg{L_\pm^\dagger L_\pm}_c
 =\tfrac12\left(b^2+r_c\pm b m_\phi\right).
 \label{eq:qt-balanced-rates-expanded}
\end{equation}
The terms common to both detectors cancel upon subtraction, leaving $r_+-r_-=b m_\phi$. Changing $\phi$ selects a different quadrature. Importantly, the local oscillator is mixed with the light \emph{after} it has left the system, so this measurement does not change the unconditional Lindblad evolution.

The unconditional generator can be checked directly from Eq.~\eqref{eq:qt-hom-counting-operators}.
Expanding the dissipators shows that their terms linear in $b$ cancel and their terms proportional to $b^2\Diss{\id}$ vanish:
\begin{equation}
 \Diss{L_+}(\rho)+\Diss{L_-}(\rho)
 =\Diss{L}(\rho).
 \label{eq:qt-balanced-drift}
\end{equation}
Thus the two-detector experiment has exactly the same unconditional generator.

Let $\diff N_\pm$ be the two increments of the count record. Here $\mathcal R_t$ denotes the history of the two detector records up to $t$; in the diffusive limit it equivalently denotes the accumulated quadrature signal, rather than the binary sequence used for direct photodetection. The normalized difference,
\begin{equation}
 \diff Y_\phi=\frac{\diff N_+-\diff N_-}{b},
 \label{eq:qt-balanced-current}
\end{equation}
has a mean and a variance that follow from the counting statistics. To first order in $\diff t$, the two detectors have independent count increments, with $\operatorname{Var}(\diff N_\pm\mid\mathcal R_t)=r_\pm\diff t$. Consequently,
\begin{align*}
 \mathbb E[\diff Y_\phi\mid\mathcal R_t]
 &=\frac{r_+-r_-}{b}\diff t=m_\phi\diff t,\\
 \operatorname{Var}(\diff Y_\phi\mid\mathcal R_t)
 &=\frac{r_++r_-}{b^2}\diff t
   =\left(1+\frac{r_c}{b^2}\right)\diff t.
\end{align*}
In the strong-reference limit one can choose a coarse-graining interval satisfying $b^{-2}\ll\Delta t\ll\tau_{\mathrm{sys}}$, where $\tau_{\mathrm{sys}}$ is a characteristic time of the system dynamics. There are many counts over this interval, while the system state changes little. Their counting fluctuations have size $b\sqrt{\diff t}$, and the normalization by $b$ leaves a finite fluctuation of order $\sqrt{\diff t}$. In this limit the centered difference approaches Gaussian noise. The record becomes
\begin{equation}
 \boxed{\diff Y_\phi=m_\phi\diff t+\diff W,}\qquad
 \mathbb E[\diff W\mid\mathcal R_t]=0,\quad (\diff W)^2=\diff t.
 \label{eq:qt-hom-record}
\end{equation}
Here $\diff W$ is a Wiener increment: its typical size is $\sqrt{\diff t}$ and its variance is $\diff t$. Thus the detector yields the chosen quadrature plus shot noise. Sec.~\ref{sec:qt-ito-details} derives the It\^o rule from the statistics of Wiener increments.

\subsection[The It\^o rules]{The It\^o rules}
\index{Ito calculus@It\^o calculus}\index{Wiener increment}%
\label{sec:qt-ito-details}

A Wiener increment over a finite short step is $\Delta W=\sqrt{\Delta t}\,\xi$, with independent $\xi$ drawn from a standard normal distribution. It is of order $\sqrt{\Delta t}$, so its square cannot be discarded alongside $(\Delta t)^2$. The It\^o rule $(\diff W)^2=\diff t$ expresses the quadratic variation of the Wiener process. On a partition of an interval of duration $T$,
\begin{equation}
 \mathbb E\!\left[\sum_j(\Delta W_j)^2\right]=T,
 \qquad
 \operatorname{Var}\!\left[\sum_j(\Delta W_j)^2\right]=2T\Delta t\longrightarrow0.
 \label{eq:qt-quadratic-variation}
\end{equation}
The variance uses the Gaussian fourth moment $\mathbb E[\xi^4]=3$. This proves the quadratic-variation rule used here. Products $\diff t\,\diff W$ and $(\diff t)^2$ vanish in the same limit.

All stochastic coefficients in this chapter are evaluated \emph{before} the new increment is drawn. This is the It\^o convention. In particular, $\mathbb E[F(\rho_c)\diff W]=0$ by conditional expectation. Expanding a product also gives
$\diff(UV)=U\,\diff V+(\diff U)V+(\diff U)(\diff V)$; the last term survives when both factors contain $\diff W$. We will need precisely this term to preserve purity.

\subsection{Conditional evolution}\label{sec:qt-hom-details}
\index{Stochastic master equation!diffusive}%
The same detector record also determines how the state changes. To see why the measurement is weak, factor the counting operators:
\[
 L_\pm=\frac{\pm b\e^{\ii\phi}}{\sqrt2}
 \left(\id\pm\frac{A_\phi}{b}\right).
\]
The scalar prefactor cancels when the state after a click is normalized. Each individual click therefore acts through an operator close to the identity. Indeed, for any small real $\epsilon$,
\begin{equation}
 \frac{(\id+\epsilon A)\rho_c(\id+\epsilon A^\dagger)}
 {\Tr[(\id+\epsilon A)\rho_c(\id+\epsilon A^\dagger)]}
 =\rho_c+\epsilon\mathcal H[A](\rho_c)+O(\epsilon^2),
 \label{eq:qt-weak-update}
\end{equation}
where
\begin{equation}
 \mathcal H[A](\rho)=A\rho+\rho A^\dagger
                   -\Tr[(A+A^\dagger)\rho]\rho.
 \label{eq:qt-H-superoperator}
\end{equation}
For the two counting channels, write
$\diff M_\pm=\diff N_\pm-r_\pm \diff t$. Applying Eq.~\eqref{eq:qt-count-sme} to each channel and using Eq.~\eqref{eq:qt-balanced-drift} gives
\begin{equation}
 \diff\rho_c=\Liouv(\rho_c)\diff t+
 \sum_{s=\pm}\left(\frac{L_s\rho_cL_s^\dagger}{r_s}-\rho_c\right)\diff M_s.
 \label{eq:qt-two-counter}
\end{equation}
To expand the normalized jump, cancel its common factor $b^2/2$:
\begin{equation}
 \frac{L_\pm\rho_cL_\pm^\dagger}{r_\pm}
 =\frac{\rho_c\pm(A_\phi\rho_c+\rho_c A_\phi^\dagger)/b
                 +L\rho_cL^\dagger/b^2}
        {1\pm m_\phi/b+r_c/b^2}
 =\rho_c\pm\frac{\mathcal H[A_\phi](\rho_c)}{b}+O(b^{-2}).
 \label{eq:qt-large-lo}
\end{equation}
The leading random term in Eq.~\eqref{eq:qt-two-counter} is consequently
$\mathcal H[A_\phi](\rho_c)(\diff M_+-\diff M_-)/b$. Its limit is
$\mathcal H[A_\phi](\rho_c)\diff W$. The fluctuations from the next terms vanish: an $O(b^{-2})$ coefficient multiplying centered counts of variance $O(b^2\diff t)$ contributes variance $O(b^{-2}\diff t)$. The deterministic term is already the original $\Liouv(\rho_c)\diff t$ before taking the limit; it is preserved because the innovations have zero conditional mean and Eq.~\eqref{eq:qt-balanced-drift} holds exactly. Together these terms give the homodyne SME,

\begin{equation}
 \boxed{\diff\rho_c=\Liouv(\rho_c)\diff t+
                 \mathcal H[\e^{-\ii\phi}L](\rho_c)\diff W.}
 \label{eq:qt-hom-sme}
\end{equation}
In an experiment, $\diff W$ is obtained by subtracting the predicted quadrature signal from the observed record. With additional unobserved channels, their dissipators remain in $\Liouv$; only the observed channels contribute innovations. In a simulation, the same sampled increment must be used both to generate the record and to update the state. Unlike photon counting, the state changes continuously because each detection supplies very little information. Since the diffusive innovation has zero conditional mean, averaging the SME gives the unconditional Lindblad equation.

\subsection{The pure-state equation and its normalization}
\index{Stochastic Schrodinger equation@Stochastic Schr\"odinger equation}%
\label{sec:qt-pure-details}

For ideal detection and a pure initial state, the same evolution can be simulated with a normalized vector. With $A=A_\phi$ and $m=m_\phi$, it obeys
\begin{align}
 \diff\ket{\psi_c}&=B\ket{\psi_c}\diff t+C\ket{\psi_c}\diff W,\nonumber\\
 B&=-\ii H-\tfrac12L^\dagger L+\tfrac m2 A-\tfrac{m^2}{8}\id,
 \qquad C=A-\tfrac m2\id.
 \label{eq:qt-hom-sse}
\end{align}
This is a stochastic Schr\"odinger equation (SSE). To verify it, set
$P=\proj{\psi_c}$ and use the It\^o product rule:
\begin{equation}
 \diff P=(BP+PB^\dagger+CPC^\dagger)\diff t+(CP+PC^\dagger)\diff W.
 \label{eq:qt-projector-ito}
\end{equation}
The noise coefficient equals $\mathcal H[A](P)$. In the drift,
\begin{equation*}
 CPC^\dagger=L PL^\dagger
  -\tfrac m2(AP+PA^\dagger)+\tfrac{m^2}{4}P,
\end{equation*}
so the terms proportional to $m$ and $m^2$ cancel those in $BP+PB^\dagger$, leaving $\Liouv(P)$. Also $B+B^\dagger+C^\dagger C=0$ and
$\avg{C+C^\dagger}_c=0$, which prove normalization. The quadratic noise term is essential; omitting it would give the wrong drift and destroy these identities.

\section{Heterodyne detection and two quadratures}
\index{Heterodyne detection}%
\label{sec:qt-heterodyne}
Homodyne detection measures one quadrature at a time, chosen through the local-oscillator phase. Information about both quadratures can be obtained by splitting the outgoing field between two homodyne detectors, using phases $0$ and $\uppi/2$. Each detector then receives only half the signal, together with additional vacuum fluctuations entering the unused beam-splitter port.

The two measured records can be written as
\begin{equation}
 \begin{aligned}
 \diff Y_x&=\frac{\avg{L+L^\dagger}_c}{\sqrt2}\diff t+\diff W_x,\\
 \diff Y_y&=\frac{\avg{-\ii L+\ii L^\dagger}_c}{\sqrt2}\diff t+\diff W_y,
 \end{aligned}
 \label{eq:qt-het-record}
\end{equation}
with independent noise increments $\diff W_x$ and $\diff W_y$, each having variance $\diff t$. The corresponding conditional state obeys
\begin{equation}
 \diff\rho_c=\Liouv(\rho_c)\diff t
 +\frac{\mathcal H[L](\rho_c)}{\sqrt2}\diff W_x
 +\frac{\mathcal H[-\ii L](\rho_c)}{\sqrt2}\diff W_y.
 \label{eq:qt-het-sme}
\end{equation}
The factors $1/\sqrt2$ arise because the field is divided equally between the two arms: the effective monitored operators are $L/\sqrt2$ and $L/\sqrt2$. Applying the homodyne record and update formulas to these two outputs, with phases $0$ and $\uppi/2$, gives precisely the two equations above. Each arm has its own vacuum noise, so $\mathbb E[\diff W_x\diff W_y\mid\mathcal R_t]=0$. The deterministic dissipator is still the original one, since
\[
 \Diss{L/\sqrt2}(\rho)+\Diss{L/\sqrt2}(\rho)=\Diss{L}(\rho).
\]
Thus accessing two quadratures introduces two independent innovations, without doubling the dissipation of the system.

This arrangement is also called \emph{double homodyne detection}. Conventional heterodyne detection uses a slightly detuned local oscillator and separates the two quadratures by demodulating the resulting beat signal. In the ideal broadband limit, with demodulation fast compared with the system dynamics, the two methods give the same effective stochastic description. The demodulation calculation is included in Section~\ref{sec:qt-het-details}.

Heterodyne detection thus gives a pair of noisy field-quadrature signals rather than one. It does not amount to simultaneous sharp measurements of two noncommuting system observables. With ideal monitoring, the combined record can still preserve the purity of a pure conditional state.

\subsection{Heterodyne detection by demodulation}
\index{Heterodyne detection!demodulation}%
\label{sec:qt-het-details}

The same limiting measurement is obtained in conventional \emph{heterodyne detection} by detuning the local oscillator and demodulating the resulting beat signal. To see the origin of the two noises, let the homodyne phase rotate as $\phi(s)=\Delta s$ and choose
$\abs\Delta^{-1}\ll\Delta t\ll\tau_{\mathrm{sys}}$. On such an interval the state is approximately constant and
\begin{equation}
 \Delta W_x=\sqrt2\int_t^{t+\Delta t}\cos(\Delta s)\,\diff W(s),\qquad
 \Delta W_y=\sqrt2\int_t^{t+\Delta t}\sin(\Delta s)\,\diff W(s).
 \label{eq:qt-demodulation}
\end{equation}
Their variances are $2\int\cos^2(\Delta s)\diff s$ and $2\int\sin^2(\Delta s)\diff s$, both tending to $\Delta t$; their covariance $2\int\sin(\Delta s)\cos(\Delta s)\diff s$ tends to zero. These follow by summing independent Wiener increments. Since the integrals are jointly Gaussian, zero covariance makes them independent in the limit. Finally,
$\mathcal H[\e^{-\ii\phi}L]=\cos\phi\,\mathcal H[L]+\sin\phi\,\mathcal H[-\ii L]$,
which reproduces Eq.~\eqref{eq:qt-het-sme}.

\section{The same qubit under diffusive monitoring}
\label{sec:qt-qubit-diffusive}
Return to the decaying qubit of Eq.~\eqref{eq:qt-qubit-model}. Write its conditional density matrix in terms of the Bloch vector,
$\rho_c=(\id+r_x\sigma_x+r_y\sigma_y+r_z\sigma_z)/2$. With the conventions $\sigma_z=\proj0-\proj1$ and $L=\sqrt{\gamma_1}\,\sigma_-$, the measured quadrature and conditional excited-state population are
\begin{equation}
 X_\phi=\sqrt{\gamma_1}(\cos\phi\,\sigma_x+\sin\phi\,\sigma_y),
 \qquad p_{e,c}=\frac{1-r_z}{2}.
 \label{eq:qt-qubit-quadrature}
\end{equation}
A homodyne measurement with $\phi=0$ therefore probes the $x$ component of the Bloch vector, while $\phi=\uppi/2$ probes the $y$ component. The state evolution can be obtained directly from Eq.~\eqref{eq:qt-hom-sme}.

\subsection{Bloch equations for homodyne monitoring}
\index{Bloch equations!conditioned}%
\label{sec:qt-bloch-equations}
For the phase $\phi=0$, $A_0=L=\sqrt{\gamma_1}\,\sigma_-$ and $m_0=\sqrt{\gamma_1}r_x$. Using $\rho_c=(\id+\bm r\cdot\bm\sigma)/2$ gives
\begin{equation}
 L\rho_c+\rho_cL^\dagger
 =\sqrt{\gamma_1}
 \begin{pmatrix}r_x&(1-r_z)/2\\(1-r_z)/2&0\end{pmatrix},
 \qquad m_0=\sqrt{\gamma_1}r_x.
 \label{eq:qt-qubit-matrix}
\end{equation}
Subtracting $m_0\rho_c$ gives the stochastic term $\mathcal H[L](\rho_c)$. Taking its traces with $\sigma_x$, $\sigma_y$, and $\sigma_z$, and adding the amplitude-damping drift, we find
\begin{align}
 \diff r_x&=-\tfrac{\gamma_1}{2}r_x\diff t
       +\sqrt{\gamma_1}(1-r_z-r_x^2)\diff W,\nonumber\\
 \diff r_y&=-\tfrac{\gamma_1}{2}r_y\diff t
       -\sqrt{\gamma_1}r_xr_y\diff W,\nonumber\\
 \diff r_z&=\gamma_1(1-r_z)\diff t
       +\sqrt{\gamma_1}r_x(1-r_z)\diff W,
 \label{eq:qt-bloch-hom}
\end{align}
with measured record $\diff Y_0=\sqrt{\gamma_1}r_x\diff t+\diff W$.
The deterministic terms are the usual amplitude-damping Bloch equations. The terms in $\diff W$ express the information gained from the quadrature measurement. In particular, if $r_y=0$ initially, its stochastic and deterministic increments vanish: for a phase-zero homodyne record the state stays on that meridian of the Bloch sphere.

Suppose the qubit starts in the excited state $\ket1$. With direct photon counting, its normalized conditional state remains $\ket1$ until a click, when it jumps to $\ket0$. Homodyne detection behaves differently. At the initial point $(r_x,r_y,r_z)=(0,0,-1)$, Eq.~\eqref{eq:qt-bloch-hom} gives $\diff r_x=2\sqrt{\gamma_1}\diff W$ for $\phi=0$. The monitored state immediately develops a random coherence, even though its mean remains zero. For $\phi=\uppi/2$ it is instead $r_y$ that fluctuates. Heterodyne monitoring collects information about both components.

\begin{figure}[!b]
\centering
\begin{tikzpicture}[x=1cm,y=1cm,scale=0.94,transform shape]
\begin{scope}[shift={(0.0,0)},x=1.07cm,y=2.3cm]
\node[font=\small\bfseries,anchor=south] at (1.75,1.12) {Photon counting};
\draw[->] (0,0) -- (3.68,0);
\node[anchor=north,font=\footnotesize] at (1.75,-0.20) {$\gamma_1t$};
\draw[->] (0,0) -- (0,1.09);
\foreach \x in {0,1,2,3}{\draw (\x,0) -- (\x,-0.025) node[below,font=\footnotesize] {\x};}
\foreach \y in {0,0.5,1}{\draw (0,\y) -- (-0.055,\y) node[left,font=\footnotesize] {\y};}
\node[font=\footnotesize,anchor=south east] at (0,1.10) {$p_{e,c}$};
\draw[RoyalBlue,line width=0.48pt,opacity=0.72] plot coordinates {(0,1) (3.28891,1) (3.28891,0) (3.5,0)};
\draw[BrickRed,line width=0.48pt,opacity=0.72] plot coordinates {(0,1) (0.49360,1) (0.49360,0) (3.5,0)};
\draw[OliveGreen,line width=0.48pt,opacity=0.72] plot coordinates {(0,1) (0.94096,1) (0.94096,0) (3.5,0)};
\draw[black,dashed,line width=0.9pt,domain=0:3.5,samples=70] plot (\x,{exp(-\x)});
\end{scope}
\begin{scope}[shift={(4.55,0)},x=1.07cm,y=2.3cm]
\node[font=\small\bfseries,anchor=south] at (1.75,1.12) {Homodyne};
\draw[->] (0,0) -- (3.68,0);
\node[anchor=north,font=\footnotesize] at (1.75,-0.20) {$\gamma_1t$};
\draw[->] (0,0) -- (0,1.09);
\foreach \x in {0,1,2,3}{\draw (\x,0) -- (\x,-0.025) node[below,font=\footnotesize] {\x};}
\foreach \y in {0,0.5,1}{\draw (0,\y) -- (-0.055,\y) node[left,font=\footnotesize] {\y};}
\draw[RoyalBlue,line width=0.48pt,opacity=0.72] plot coordinates {
(0.000,1.00000) (0.010,0.99381) (0.020,0.98320) (0.030,0.99934) (0.040,0.99798) (0.050,0.99269) (0.060,0.96175) (0.070,0.97200)
(0.080,0.95185) (0.090,0.94590) (0.100,0.91163) (0.110,0.84836) (0.120,0.86018) (0.130,0.87624) (0.140,0.79921) (0.150,0.83579)
(0.160,0.78461) (0.170,0.84278) (0.180,0.86698) (0.190,0.80689) (0.200,0.83767) (0.210,0.83363) (0.220,0.79341) (0.230,0.77432)
(0.240,0.79444) (0.250,0.85347) (0.260,0.91233) (0.270,0.96760) (0.280,0.96467) (0.290,0.98642) (0.300,0.99411) (0.310,0.97713)
(0.320,0.96486) (0.330,0.96336) (0.340,0.99700) (0.350,0.95245) (0.360,0.99199) (0.370,0.98818) (0.380,0.99988) (0.390,0.97875)
(0.400,0.98929) (0.410,0.97228) (0.420,0.94007) (0.430,0.88673) (0.440,0.92050) (0.450,0.99282) (0.460,0.98679) (0.470,0.99700)
(0.480,0.99979) (0.490,0.99697) (0.500,0.99832) (0.510,0.99818) (0.520,0.98804) (0.530,0.99439) (0.540,0.97574) (0.550,0.96170)
(0.560,0.99372) (0.570,0.99161) (0.580,0.98582) (0.590,0.99949) (0.600,0.99859) (0.610,0.99998) (0.620,0.99813) (0.630,0.98096)
(0.640,0.99865) (0.650,0.99560) (0.660,0.99982) (0.670,0.99334) (0.680,0.96865) (0.690,0.88958) (0.700,0.85064) (0.710,0.93515)
(0.720,0.94592) (0.730,0.94158) (0.740,0.92818) (0.750,0.97203) (0.760,0.91675) (0.770,0.93936) (0.780,0.96269) (0.790,0.99827)
(0.800,0.97153) (0.810,0.97731) (0.820,0.93600) (0.830,0.81427) (0.840,0.82256) (0.850,0.82790) (0.860,0.75162) (0.870,0.71380)
(0.880,0.69323) (0.890,0.69437) (0.900,0.80543) (0.910,0.82079) (0.920,0.90386) (0.930,0.97861) (0.940,0.99985) (0.950,0.98497)
(0.960,0.98067) (0.970,0.94708) (0.980,0.87130) (0.990,0.94028) (1.000,0.88772) (1.010,0.91439) (1.020,0.78588) (1.030,0.76452)
(1.040,0.79252) (1.050,0.69816) (1.060,0.72295) (1.070,0.73031) (1.080,0.77469) (1.090,0.74502) (1.100,0.60503) (1.110,0.63967)
(1.120,0.65568) (1.130,0.62237) (1.140,0.53696) (1.150,0.46904) (1.160,0.47811) (1.170,0.41647) (1.180,0.39731) (1.190,0.30932)
(1.200,0.32550) (1.210,0.30431) (1.220,0.29735) (1.230,0.32409) (1.240,0.30794) (1.250,0.28796) (1.260,0.25138) (1.270,0.25004)
(1.280,0.23944) (1.290,0.24504) (1.300,0.24720) (1.310,0.23717) (1.320,0.25534) (1.330,0.24228) (1.340,0.23921) (1.350,0.21576)
(1.360,0.23123) (1.370,0.20453) (1.380,0.20379) (1.390,0.21583) (1.400,0.20481) (1.410,0.19689) (1.420,0.19036) (1.430,0.18618)
(1.440,0.16636) (1.450,0.16298) (1.460,0.16270) (1.470,0.15633) (1.480,0.15444) (1.490,0.16935) (1.500,0.15198) (1.510,0.13998)
(1.520,0.13455) (1.530,0.11857) (1.540,0.11795) (1.550,0.10893) (1.560,0.11215) (1.570,0.11010) (1.580,0.10313) (1.590,0.11380)
(1.600,0.10622) (1.610,0.11272) (1.620,0.09900) (1.630,0.09757) (1.640,0.09591) (1.650,0.09691) (1.660,0.09149) (1.670,0.08835)
(1.680,0.08527) (1.690,0.08716) (1.700,0.08957) (1.710,0.09135) (1.720,0.09226) (1.730,0.08237) (1.740,0.08110) (1.750,0.08409)
(1.760,0.08443) (1.770,0.07615) (1.780,0.07707) (1.790,0.06982) (1.800,0.06974) (1.810,0.07259) (1.820,0.07444) (1.830,0.08195)
(1.840,0.07631) (1.850,0.07362) (1.860,0.07548) (1.870,0.07368) (1.880,0.07814) (1.890,0.08011) (1.900,0.08370) (1.910,0.08002)
(1.920,0.07694) (1.930,0.07271) (1.940,0.07153) (1.950,0.06922) (1.960,0.07021) (1.970,0.07811) (1.980,0.08741) (1.990,0.08835)
(2.000,0.08961) (2.010,0.08932) (2.020,0.09412) (2.030,0.09884) (2.040,0.10400) (2.050,0.10087) (2.060,0.09894) (2.070,0.09812)
(2.080,0.09076) (2.090,0.08336) (2.100,0.07661) (2.110,0.07675) (2.120,0.07451) (2.130,0.07778) (2.140,0.07826) (2.150,0.08258)
(2.160,0.08609) (2.170,0.08530) (2.180,0.08019) (2.190,0.07935) (2.200,0.08273) (2.210,0.08280) (2.220,0.08155) (2.230,0.08292)
(2.240,0.09431) (2.250,0.08865) (2.260,0.08402) (2.270,0.08108) (2.280,0.08814) (2.290,0.09062) (2.300,0.09762) (2.310,0.10715)
(2.320,0.09759) (2.330,0.10170) (2.340,0.09830) (2.350,0.10252) (2.360,0.10622) (2.370,0.10330) (2.380,0.10193) (2.390,0.10382)
(2.400,0.10145) (2.410,0.09912) (2.420,0.10181) (2.430,0.09197) (2.440,0.09050) (2.450,0.09257) (2.460,0.08097) (2.470,0.07440)
(2.480,0.07915) (2.490,0.07580) (2.500,0.07518) (2.510,0.07421) (2.520,0.07874) (2.530,0.07939) (2.540,0.08016) (2.550,0.07467)
(2.560,0.07442) (2.570,0.07322) (2.580,0.07078) (2.590,0.07251) (2.600,0.07968) (2.610,0.07625) (2.620,0.08291) (2.630,0.07964)
(2.640,0.07976) (2.650,0.07852) (2.660,0.07904) (2.670,0.07757) (2.680,0.07484) (2.690,0.07448) (2.700,0.06811) (2.710,0.06030)
(2.720,0.06000) (2.730,0.05853) (2.740,0.05878) (2.750,0.06119) (2.760,0.06284) (2.770,0.06012) (2.780,0.06171) (2.790,0.06250)
(2.800,0.06238) (2.810,0.06286) (2.820,0.06021) (2.830,0.05695) (2.840,0.05146) (2.850,0.05291) (2.860,0.05076) (2.870,0.05215)
(2.880,0.05175) (2.890,0.05092) (2.900,0.04857) (2.910,0.04896) (2.920,0.05061) (2.930,0.04968) (2.940,0.04684) (2.950,0.04563)
(2.960,0.04649) (2.970,0.04469) (2.980,0.04429) (2.990,0.04622) (3.000,0.04418) (3.010,0.04221) (3.020,0.03739) (3.030,0.03868)
(3.040,0.03844) (3.050,0.03766) (3.060,0.03740) (3.070,0.03883) (3.080,0.04005) (3.090,0.03960) (3.100,0.03983) (3.110,0.03833)
(3.120,0.03642) (3.130,0.03425) (3.140,0.03427) (3.150,0.03149) (3.160,0.03335) (3.170,0.03283) (3.180,0.03229) (3.190,0.03179)
(3.200,0.03172) (3.210,0.03149) (3.220,0.03210) (3.230,0.03164) (3.240,0.03127) (3.250,0.03201) (3.260,0.03109) (3.270,0.03094)
(3.280,0.03238) (3.290,0.03173) (3.300,0.03241) (3.310,0.03222) (3.320,0.03369) (3.330,0.03140) (3.340,0.03214) (3.350,0.03322)
(3.360,0.03199) (3.370,0.03004) (3.380,0.02967) (3.390,0.02816) (3.400,0.02853) (3.410,0.02834) (3.420,0.02808) (3.430,0.02817)
(3.440,0.02841) (3.450,0.02834) (3.460,0.02671) (3.470,0.02632) (3.480,0.02561) (3.490,0.02631) (3.500,0.02589)
};
\draw[BrickRed,line width=0.48pt,opacity=0.72] plot coordinates {
(0.000,1.00000) (0.010,0.99129) (0.020,0.98651) (0.030,0.99529) (0.040,0.99486) (0.050,0.99997) (0.060,0.99995) (0.070,0.99014)
(0.080,0.99020) (0.090,0.98925) (0.100,1.00000) (0.110,0.99821) (0.120,0.99712) (0.130,0.99726) (0.140,0.99989) (0.150,0.98429)
(0.160,0.95313) (0.170,0.94395) (0.180,0.97720) (0.190,0.99124) (0.200,0.94165) (0.210,0.89262) (0.220,0.88331) (0.230,0.89629)
(0.240,0.99599) (0.250,0.99449) (0.260,0.98130) (0.270,0.95052) (0.280,0.93015) (0.290,0.86989) (0.300,0.90423) (0.310,0.83050)
(0.320,0.83561) (0.330,0.95525) (0.340,0.86986) (0.350,0.85589) (0.360,0.80105) (0.370,0.86251) (0.380,0.85488) (0.390,0.82640)
(0.400,0.67376) (0.410,0.67185) (0.420,0.72249) (0.430,0.70364) (0.440,0.67350) (0.450,0.67535) (0.460,0.59631) (0.470,0.65687)
(0.480,0.51677) (0.490,0.50891) (0.500,0.56138) (0.510,0.50060) (0.520,0.59278) (0.530,0.64713) (0.540,0.53084) (0.550,0.41025)
(0.560,0.42443) (0.570,0.36850) (0.580,0.32517) (0.590,0.30938) (0.600,0.34005) (0.610,0.38320) (0.620,0.42232) (0.630,0.40669)
(0.640,0.40610) (0.650,0.45734) (0.660,0.38030) (0.670,0.31392) (0.680,0.32089) (0.690,0.33487) (0.700,0.34827) (0.710,0.32452)
(0.720,0.29180) (0.730,0.23475) (0.740,0.21933) (0.750,0.19785) (0.760,0.20998) (0.770,0.21388) (0.780,0.22907) (0.790,0.22201)
(0.800,0.20185) (0.810,0.18791) (0.820,0.18098) (0.830,0.19392) (0.840,0.22133) (0.850,0.25500) (0.860,0.28987) (0.870,0.27763)
(0.880,0.27059) (0.890,0.28187) (0.900,0.27651) (0.910,0.28312) (0.920,0.33574) (0.930,0.31938) (0.940,0.35323) (0.950,0.35031)
(0.960,0.34653) (0.970,0.32161) (0.980,0.34839) (0.990,0.35325) (1.000,0.36202) (1.010,0.33794) (1.020,0.39421) (1.030,0.38891)
(1.040,0.31977) (1.050,0.30226) (1.060,0.32044) (1.070,0.28129) (1.080,0.26952) (1.090,0.24473) (1.100,0.21253) (1.110,0.21525)
(1.120,0.21979) (1.130,0.21062) (1.140,0.22065) (1.150,0.22412) (1.160,0.20566) (1.170,0.19314) (1.180,0.17026) (1.190,0.18650)
(1.200,0.18380) (1.210,0.18183) (1.220,0.17508) (1.230,0.19497) (1.240,0.18049) (1.250,0.17856) (1.260,0.17877) (1.270,0.17924)
(1.280,0.18279) (1.290,0.17207) (1.300,0.17282) (1.310,0.16589) (1.320,0.15925) (1.330,0.15061) (1.340,0.14372) (1.350,0.15060)
(1.360,0.16271) (1.370,0.17378) (1.380,0.17820) (1.390,0.16660) (1.400,0.14354) (1.410,0.15347) (1.420,0.14648) (1.430,0.14771)
(1.440,0.13101) (1.450,0.12591) (1.460,0.12131) (1.470,0.12912) (1.480,0.12712) (1.490,0.11658) (1.500,0.10544) (1.510,0.09908)
(1.520,0.09831) (1.530,0.10211) (1.540,0.10405) (1.550,0.09629) (1.560,0.09187) (1.570,0.09376) (1.580,0.09460) (1.590,0.10073)
(1.600,0.11317) (1.610,0.10590) (1.620,0.10008) (1.630,0.11146) (1.640,0.12182) (1.650,0.11342) (1.660,0.11397) (1.670,0.13017)
(1.680,0.13011) (1.690,0.11517) (1.700,0.10760) (1.710,0.10873) (1.720,0.10781) (1.730,0.09564) (1.740,0.09140) (1.750,0.08616)
(1.760,0.09141) (1.770,0.08900) (1.780,0.07695) (1.790,0.07808) (1.800,0.07893) (1.810,0.08086) (1.820,0.08538) (1.830,0.08943)
(1.840,0.09016) (1.850,0.09173) (1.860,0.08980) (1.870,0.09215) (1.880,0.08321) (1.890,0.08612) (1.900,0.08414) (1.910,0.08555)
(1.920,0.08307) (1.930,0.09014) (1.940,0.09180) (1.950,0.09690) (1.960,0.09549) (1.970,0.09981) (1.980,0.09747) (1.990,0.10547)
(2.000,0.11301) (2.010,0.11616) (2.020,0.11884) (2.030,0.12578) (2.040,0.13224) (2.050,0.13762) (2.060,0.16625) (2.070,0.17105)
(2.080,0.17767) (2.090,0.18108) (2.100,0.22204) (2.110,0.18587) (2.120,0.17125) (2.130,0.16636) (2.140,0.16150) (2.150,0.16355)
(2.160,0.17585) (2.170,0.16889) (2.180,0.17579) (2.190,0.18670) (2.200,0.19318) (2.210,0.19600) (2.220,0.21530) (2.230,0.21170)
(2.240,0.18053) (2.250,0.16467) (2.260,0.17757) (2.270,0.16832) (2.280,0.16398) (2.290,0.16790) (2.300,0.16002) (2.310,0.14764)
(2.320,0.14371) (2.330,0.12915) (2.340,0.12972) (2.350,0.12397) (2.360,0.11679) (2.370,0.11893) (2.380,0.12473) (2.390,0.12259)
(2.400,0.11434) (2.410,0.11795) (2.420,0.11995) (2.430,0.13052) (2.440,0.11594) (2.450,0.11867) (2.460,0.11907) (2.470,0.10790)
(2.480,0.10157) (2.490,0.09441) (2.500,0.10167) (2.510,0.09497) (2.520,0.09776) (2.530,0.09230) (2.540,0.09383) (2.550,0.09830)
(2.560,0.10552) (2.570,0.11342) (2.580,0.13431) (2.590,0.13167) (2.600,0.12494) (2.610,0.11387) (2.620,0.10169) (2.630,0.10188)
(2.640,0.09109) (2.650,0.08806) (2.660,0.09013) (2.670,0.08884) (2.680,0.08188) (2.690,0.07927) (2.700,0.07221) (2.710,0.07676)
(2.720,0.07761) (2.730,0.07021) (2.740,0.06770) (2.750,0.06776) (2.760,0.06522) (2.770,0.06575) (2.780,0.06344) (2.790,0.06159)
(2.800,0.06234) (2.810,0.05966) (2.820,0.06004) (2.830,0.05470) (2.840,0.05110) (2.850,0.04962) (2.860,0.05006) (2.870,0.05230)
(2.880,0.05134) (2.890,0.04775) (2.900,0.04896) (2.910,0.04770) (2.920,0.04682) (2.930,0.04549) (2.940,0.04300) (2.950,0.04088)
(2.960,0.03969) (2.970,0.03961) (2.980,0.03718) (2.990,0.03812) (3.000,0.03724) (3.010,0.03995) (3.020,0.04137) (3.030,0.04004)
(3.040,0.03816) (3.050,0.03912) (3.060,0.03962) (3.070,0.03756) (3.080,0.04056) (3.090,0.04030) (3.100,0.03879) (3.110,0.03891)
(3.120,0.04134) (3.130,0.04086) (3.140,0.04236) (3.150,0.04322) (3.160,0.03974) (3.170,0.03650) (3.180,0.03485) (3.190,0.03574)
(3.200,0.03625) (3.210,0.03952) (3.220,0.03939) (3.230,0.03858) (3.240,0.03943) (3.250,0.03951) (3.260,0.03789) (3.270,0.03747)
(3.280,0.03738) (3.290,0.03467) (3.300,0.03495) (3.310,0.03281) (3.320,0.03385) (3.330,0.03342) (3.340,0.03221) (3.350,0.03379)
(3.360,0.03200) (3.370,0.03177) (3.380,0.03211) (3.390,0.03300) (3.400,0.03275) (3.410,0.03308) (3.420,0.03360) (3.430,0.03377)
(3.440,0.03653) (3.450,0.03586) (3.460,0.03540) (3.470,0.03545) (3.480,0.03545) (3.490,0.03574) (3.500,0.03588)
};
\draw[OliveGreen,line width=0.48pt,opacity=0.72] plot coordinates {
(0.000,1.00000) (0.010,0.99145) (0.020,0.99963) (0.030,0.99234) (0.040,0.98637) (0.050,0.91024) (0.060,0.95610) (0.070,0.91115)
(0.080,0.87192) (0.090,0.83486) (0.100,0.79740) (0.110,0.85298) (0.120,0.87766) (0.130,0.83760) (0.140,0.72713) (0.150,0.73380)
(0.160,0.59020) (0.170,0.63525) (0.180,0.51624) (0.190,0.51384) (0.200,0.61852) (0.210,0.63166) (0.220,0.58034) (0.230,0.50268)
(0.240,0.42804) (0.250,0.34174) (0.260,0.32557) (0.270,0.29682) (0.280,0.26405) (0.290,0.23306) (0.300,0.21496) (0.310,0.21909)
(0.320,0.20667) (0.330,0.23082) (0.340,0.24441) (0.350,0.25621) (0.360,0.23287) (0.370,0.26630) (0.380,0.23351) (0.390,0.25208)
(0.400,0.26492) (0.410,0.24155) (0.420,0.22481) (0.430,0.20925) (0.440,0.22449) (0.450,0.25883) (0.460,0.25383) (0.470,0.22522)
(0.480,0.21360) (0.490,0.23688) (0.500,0.24546) (0.510,0.20445) (0.520,0.19583) (0.530,0.17697) (0.540,0.19238) (0.550,0.17063)
(0.560,0.17131) (0.570,0.19180) (0.580,0.20232) (0.590,0.18723) (0.600,0.17734) (0.610,0.17887) (0.620,0.16691) (0.630,0.16167)
(0.640,0.14309) (0.650,0.14102) (0.660,0.14370) (0.670,0.15244) (0.680,0.13919) (0.690,0.13245) (0.700,0.14350) (0.710,0.14900)
(0.720,0.15199) (0.730,0.14385) (0.740,0.14709) (0.750,0.15457) (0.760,0.15797) (0.770,0.16945) (0.780,0.16395) (0.790,0.16943)
(0.800,0.17398) (0.810,0.16434) (0.820,0.17348) (0.830,0.17341) (0.840,0.18415) (0.850,0.20479) (0.860,0.20763) (0.870,0.17952)
(0.880,0.18339) (0.890,0.15546) (0.900,0.16606) (0.910,0.17369) (0.920,0.15511) (0.930,0.15050) (0.940,0.13746) (0.950,0.12778)
(0.960,0.13597) (0.970,0.15960) (0.980,0.13330) (0.990,0.12910) (1.000,0.14231) (1.010,0.13388) (1.020,0.13101) (1.030,0.12542)
(1.040,0.11977) (1.050,0.10786) (1.060,0.10972) (1.070,0.11819) (1.080,0.11319) (1.090,0.12654) (1.100,0.12915) (1.110,0.13995)
(1.120,0.12466) (1.130,0.12996) (1.140,0.11953) (1.150,0.11150) (1.160,0.11568) (1.170,0.12427) (1.180,0.11186) (1.190,0.10670)
(1.200,0.11697) (1.210,0.11630) (1.220,0.10817) (1.230,0.11674) (1.240,0.12538) (1.250,0.12383) (1.260,0.12458) (1.270,0.12931)
(1.280,0.12688) (1.290,0.11883) (1.300,0.12029) (1.310,0.12029) (1.320,0.11306) (1.330,0.11713) (1.340,0.10494) (1.350,0.10776)
(1.360,0.10172) (1.370,0.09822) (1.380,0.10117) (1.390,0.10381) (1.400,0.12032) (1.410,0.11760) (1.420,0.10660) (1.430,0.10079)
(1.440,0.09840) (1.450,0.11035) (1.460,0.11006) (1.470,0.11247) (1.480,0.11122) (1.490,0.11425) (1.500,0.10567) (1.510,0.11480)
(1.520,0.11411) (1.530,0.10852) (1.540,0.11437) (1.550,0.11617) (1.560,0.11894) (1.570,0.12631) (1.580,0.13538) (1.590,0.12670)
(1.600,0.13282) (1.610,0.12597) (1.620,0.12403) (1.630,0.11380) (1.640,0.10817) (1.650,0.12093) (1.660,0.12496) (1.670,0.13361)
(1.680,0.13446) (1.690,0.12888) (1.700,0.13713) (1.710,0.13884) (1.720,0.12890) (1.730,0.11968) (1.740,0.11856) (1.750,0.12405)
(1.760,0.11087) (1.770,0.11830) (1.780,0.11475) (1.790,0.10978) (1.800,0.10802) (1.810,0.10555) (1.820,0.10120) (1.830,0.10445)
(1.840,0.10302) (1.850,0.11090) (1.860,0.11784) (1.870,0.12558) (1.880,0.13093) (1.890,0.12330) (1.900,0.13971) (1.910,0.14016)
(1.920,0.14317) (1.930,0.15866) (1.940,0.17281) (1.950,0.17345) (1.960,0.17510) (1.970,0.15837) (1.980,0.13672) (1.990,0.14735)
(2.000,0.14024) (2.010,0.14574) (2.020,0.14494) (2.030,0.15605) (2.040,0.15131) (2.050,0.15042) (2.060,0.15531) (2.070,0.15455)
(2.080,0.14743) (2.090,0.14571) (2.100,0.14291) (2.110,0.14700) (2.120,0.14151) (2.130,0.15237) (2.140,0.15199) (2.150,0.18285)
(2.160,0.18042) (2.170,0.18080) (2.180,0.18209) (2.190,0.19794) (2.200,0.19767) (2.210,0.18545) (2.220,0.18247) (2.230,0.16697)
(2.240,0.17109) (2.250,0.16045) (2.260,0.15503) (2.270,0.13755) (2.280,0.12729) (2.290,0.11805) (2.300,0.12033) (2.310,0.11921)
(2.320,0.12932) (2.330,0.12269) (2.340,0.12099) (2.350,0.12195) (2.360,0.12160) (2.370,0.12002) (2.380,0.12083) (2.390,0.12808)
(2.400,0.13008) (2.410,0.11087) (2.420,0.11500) (2.430,0.11745) (2.440,0.11602) (2.450,0.10546) (2.460,0.10827) (2.470,0.10625)
(2.480,0.10511) (2.490,0.10985) (2.500,0.10076) (2.510,0.09350) (2.520,0.10144) (2.530,0.10222) (2.540,0.10498) (2.550,0.10318)
(2.560,0.11327) (2.570,0.11047) (2.580,0.11379) (2.590,0.11899) (2.600,0.12169) (2.610,0.09719) (2.620,0.10693) (2.630,0.09796)
(2.640,0.10087) (2.650,0.09708) (2.660,0.08433) (2.670,0.09090) (2.680,0.08611) (2.690,0.08759) (2.700,0.08492) (2.710,0.08387)
(2.720,0.08216) (2.730,0.07470) (2.740,0.06773) (2.750,0.06423) (2.760,0.07068) (2.770,0.06825) (2.780,0.06420) (2.790,0.06728)
(2.800,0.06293) (2.810,0.05909) (2.820,0.05567) (2.830,0.05620) (2.840,0.05608) (2.850,0.05751) (2.860,0.05458) (2.870,0.04765)
(2.880,0.04559) (2.890,0.04237) (2.900,0.04128) (2.910,0.04192) (2.920,0.04045) (2.930,0.03626) (2.940,0.03702) (2.950,0.03541)
(2.960,0.03547) (2.970,0.03594) (2.980,0.03629) (2.990,0.03529) (3.000,0.03476) (3.010,0.03692) (3.020,0.03801) (3.030,0.03881)
(3.040,0.03595) (3.050,0.03659) (3.060,0.03746) (3.070,0.03772) (3.080,0.03633) (3.090,0.03703) (3.100,0.03669) (3.110,0.03508)
(3.120,0.03618) (3.130,0.03563) (3.140,0.03555) (3.150,0.03377) (3.160,0.03187) (3.170,0.03180) (3.180,0.03133) (3.190,0.03053)
(3.200,0.03100) (3.210,0.03072) (3.220,0.03201) (3.230,0.03305) (3.240,0.03012) (3.250,0.02870) (3.260,0.02893) (3.270,0.03039)
(3.280,0.02981) (3.290,0.02891) (3.300,0.03133) (3.310,0.02983) (3.320,0.02987) (3.330,0.02858) (3.340,0.02881) (3.350,0.02755)
(3.360,0.02655) (3.370,0.02659) (3.380,0.02706) (3.390,0.02602) (3.400,0.02498) (3.410,0.02393) (3.420,0.02499) (3.430,0.02370)
(3.440,0.02282) (3.450,0.02187) (3.460,0.02323) (3.470,0.02277) (3.480,0.02340) (3.490,0.02287) (3.500,0.02273)
};
\draw[black,dashed,line width=0.9pt,domain=0:3.5,samples=70] plot (\x,{exp(-\x)});
\end{scope}
\begin{scope}[shift={(9.1,0)},x=1.07cm,y=2.3cm]
\node[font=\small\bfseries,anchor=south] at (1.75,1.12) {Heterodyne};
\draw[->] (0,0) -- (3.68,0);
\node[anchor=north,font=\footnotesize] at (1.75,-0.20) {$\gamma_1t$};
\draw[->] (0,0) -- (0,1.09);
\foreach \x in {0,1,2,3}{\draw (\x,0) -- (\x,-0.025) node[below,font=\footnotesize] {\x};}
\foreach \y in {0,0.5,1}{\draw (0,\y) -- (-0.055,\y) node[left,font=\footnotesize] {\y};}
\draw[RoyalBlue,line width=0.48pt,opacity=0.72] plot coordinates {
(0.000,1.00000) (0.010,0.99934) (0.020,0.94024) (0.030,0.94111) (0.040,0.97617) (0.050,0.94641) (0.060,0.94617) (0.070,0.97566)
(0.080,0.95407) (0.090,0.93677) (0.100,0.97767) (0.110,0.95501) (0.120,0.96048) (0.130,0.98849) (0.140,0.97581) (0.150,0.92781)
(0.160,0.92825) (0.170,0.91491) (0.180,0.90786) (0.190,0.95755) (0.200,0.96624) (0.210,0.94073) (0.220,0.91978) (0.230,0.96734)
(0.240,0.97554) (0.250,0.95533) (0.260,0.92166) (0.270,0.94074) (0.280,0.96109) (0.290,0.94752) (0.300,0.92466) (0.310,0.92265)
(0.320,0.92494) (0.330,0.98750) (0.340,0.96679) (0.350,0.98824) (0.360,0.95110) (0.370,0.92869) (0.380,0.79938) (0.390,0.74095)
(0.400,0.82529) (0.410,0.85167) (0.420,0.82981) (0.430,0.84219) (0.440,0.86579) (0.450,0.87628) (0.460,0.86879) (0.470,0.78974)
(0.480,0.81390) (0.490,0.75805) (0.500,0.76813) (0.510,0.74465) (0.520,0.71593) (0.530,0.69578) (0.540,0.68837) (0.550,0.64175)
(0.560,0.60815) (0.570,0.54486) (0.580,0.53731) (0.590,0.55051) (0.600,0.54289) (0.610,0.58625) (0.620,0.54026) (0.630,0.55314)
(0.640,0.52336) (0.650,0.56295) (0.660,0.46472) (0.670,0.50079) (0.680,0.47765) (0.690,0.52513) (0.700,0.44907) (0.710,0.42715)
(0.720,0.43563) (0.730,0.43588) (0.740,0.46100) (0.750,0.45409) (0.760,0.49527) (0.770,0.52760) (0.780,0.54401) (0.790,0.52262)
(0.800,0.52692) (0.810,0.52118) (0.820,0.55086) (0.830,0.54825) (0.840,0.53025) (0.850,0.54217) (0.860,0.58272) (0.870,0.58403)
(0.880,0.58213) (0.890,0.55879) (0.900,0.50137) (0.910,0.49127) (0.920,0.46034) (0.930,0.54233) (0.940,0.54132) (0.950,0.51220)
(0.960,0.52527) (0.970,0.58536) (0.980,0.56301) (0.990,0.51066) (1.000,0.44509) (1.010,0.47376) (1.020,0.54292) (1.030,0.48351)
(1.040,0.42486) (1.050,0.40651) (1.060,0.40975) (1.070,0.40916) (1.080,0.43041) (1.090,0.44532) (1.100,0.45885) (1.110,0.50799)
(1.120,0.47875) (1.130,0.48599) (1.140,0.44609) (1.150,0.41500) (1.160,0.38916) (1.170,0.41567) (1.180,0.36415) (1.190,0.35129)
(1.200,0.38862) (1.210,0.38015) (1.220,0.33543) (1.230,0.35479) (1.240,0.39555) (1.250,0.43285) (1.260,0.47532) (1.270,0.48199)
(1.280,0.45733) (1.290,0.44361) (1.300,0.41094) (1.310,0.42019) (1.320,0.36907) (1.330,0.35377) (1.340,0.34951) (1.350,0.34182)
(1.360,0.33787) (1.370,0.35337) (1.380,0.33105) (1.390,0.32754) (1.400,0.33133) (1.410,0.32004) (1.420,0.31908) (1.430,0.32750)
(1.440,0.32755) (1.450,0.34015) (1.460,0.33244) (1.470,0.31130) (1.480,0.32049) (1.490,0.33963) (1.500,0.34256) (1.510,0.40670)
(1.520,0.39092) (1.530,0.39653) (1.540,0.40314) (1.550,0.42565) (1.560,0.40630) (1.570,0.36927) (1.580,0.36777) (1.590,0.36798)
(1.600,0.34196) (1.610,0.35915) (1.620,0.35681) (1.630,0.35511) (1.640,0.37056) (1.650,0.35597) (1.660,0.37377) (1.670,0.39788)
(1.680,0.37681) (1.690,0.39099) (1.700,0.34518) (1.710,0.31299) (1.720,0.30109) (1.730,0.29432) (1.740,0.29209) (1.750,0.26686)
(1.760,0.24506) (1.770,0.25726) (1.780,0.23585) (1.790,0.22044) (1.800,0.21701) (1.810,0.21344) (1.820,0.22068) (1.830,0.22062)
(1.840,0.22032) (1.850,0.22442) (1.860,0.23151) (1.870,0.22398) (1.880,0.23463) (1.890,0.22198) (1.900,0.20319) (1.910,0.21070)
(1.920,0.20150) (1.930,0.19994) (1.940,0.19258) (1.950,0.18215) (1.960,0.19062) (1.970,0.19422) (1.980,0.18363) (1.990,0.16363)
(2.000,0.15601) (2.010,0.15494) (2.020,0.15251) (2.030,0.15049) (2.040,0.15298) (2.050,0.14735) (2.060,0.14469) (2.070,0.14333)
(2.080,0.14859) (2.090,0.13757) (2.100,0.13142) (2.110,0.13551) (2.120,0.13334) (2.130,0.13962) (2.140,0.13678) (2.150,0.12672)
(2.160,0.13597) (2.170,0.13427) (2.180,0.13644) (2.190,0.12859) (2.200,0.12479) (2.210,0.12100) (2.220,0.12074) (2.230,0.11278)
(2.240,0.11225) (2.250,0.10894) (2.260,0.10374) (2.270,0.10027) (2.280,0.09991) (2.290,0.09584) (2.300,0.09767) (2.310,0.09017)
(2.320,0.08817) (2.330,0.08692) (2.340,0.08765) (2.350,0.07875) (2.360,0.07968) (2.370,0.07489) (2.380,0.07443) (2.390,0.07352)
(2.400,0.07363) (2.410,0.07054) (2.420,0.06761) (2.430,0.07106) (2.440,0.06531) (2.450,0.06208) (2.460,0.05961) (2.470,0.05963)
(2.480,0.05800) (2.490,0.05709) (2.500,0.05661) (2.510,0.05629) (2.520,0.05652) (2.530,0.05992) (2.540,0.05901) (2.550,0.05599)
(2.560,0.05122) (2.570,0.05057) (2.580,0.05222) (2.590,0.05183) (2.600,0.05153) (2.610,0.04969) (2.620,0.04752) (2.630,0.04716)
(2.640,0.04615) (2.650,0.04635) (2.660,0.04696) (2.670,0.04555) (2.680,0.04386) (2.690,0.04402) (2.700,0.04510) (2.710,0.04339)
(2.720,0.04082) (2.730,0.04056) (2.740,0.03914) (2.750,0.03727) (2.760,0.03644) (2.770,0.03665) (2.780,0.03602) (2.790,0.03637)
(2.800,0.03662) (2.810,0.03697) (2.820,0.03675) (2.830,0.03745) (2.840,0.03845) (2.850,0.03871) (2.860,0.03812) (2.870,0.03909)
(2.880,0.03871) (2.890,0.03700) (2.900,0.03711) (2.910,0.03536) (2.920,0.03613) (2.930,0.03780) (2.940,0.03668) (2.950,0.03548)
(2.960,0.03542) (2.970,0.03381) (2.980,0.03211) (2.990,0.03419) (3.000,0.03362) (3.010,0.03334) (3.020,0.03281) (3.030,0.03151)
(3.040,0.03076) (3.050,0.02972) (3.060,0.03070) (3.070,0.02995) (3.080,0.02917) (3.090,0.02947) (3.100,0.02943) (3.110,0.02984)
(3.120,0.02948) (3.130,0.03077) (3.140,0.03043) (3.150,0.03178) (3.160,0.03130) (3.170,0.03104) (3.180,0.03023) (3.190,0.02926)
(3.200,0.02877) (3.210,0.02894) (3.220,0.02885) (3.230,0.02836) (3.240,0.02811) (3.250,0.02759) (3.260,0.02742) (3.270,0.02658)
(3.280,0.02615) (3.290,0.02615) (3.300,0.02578) (3.310,0.02600) (3.320,0.02635) (3.330,0.02560) (3.340,0.02553) (3.350,0.02435)
(3.360,0.02399) (3.370,0.02407) (3.380,0.02333) (3.390,0.02320) (3.400,0.02292) (3.410,0.02255) (3.420,0.02253) (3.430,0.02307)
(3.440,0.02228) (3.450,0.02173) (3.460,0.02120) (3.470,0.02094) (3.480,0.02119) (3.490,0.02165) (3.500,0.02150)
};
\draw[BrickRed,line width=0.48pt,opacity=0.72] plot coordinates {
(0.000,1.00000) (0.010,0.99761) (0.020,0.98537) (0.030,0.99834) (0.040,0.99496) (0.050,0.91672) (0.060,0.88562) (0.070,0.89181)
(0.080,0.92079) (0.090,0.86232) (0.100,0.83896) (0.110,0.80478) (0.120,0.75270) (0.130,0.78551) (0.140,0.82021) (0.150,0.85875)
(0.160,0.87144) (0.170,0.89138) (0.180,0.93630) (0.190,0.93089) (0.200,0.90855) (0.210,0.89754) (0.220,0.89945) (0.230,0.93338)
(0.240,0.94700) (0.250,0.85497) (0.260,0.81432) (0.270,0.74592) (0.280,0.76768) (0.290,0.74487) (0.300,0.78491) (0.310,0.82358)
(0.320,0.77136) (0.330,0.78349) (0.340,0.77916) (0.350,0.84172) (0.360,0.79213) (0.370,0.81310) (0.380,0.83567) (0.390,0.88497)
(0.400,0.87517) (0.410,0.84642) (0.420,0.86760) (0.430,0.94048) (0.440,0.93650) (0.450,0.93162) (0.460,0.93721) (0.470,0.92615)
(0.480,0.90430) (0.490,0.92432) (0.500,0.83703) (0.510,0.76858) (0.520,0.77430) (0.530,0.74061) (0.540,0.71547) (0.550,0.67648)
(0.560,0.66756) (0.570,0.65688) (0.580,0.68967) (0.590,0.70364) (0.600,0.65175) (0.610,0.64267) (0.620,0.65627) (0.630,0.57641)
(0.640,0.56150) (0.650,0.60307) (0.660,0.63777) (0.670,0.67504) (0.680,0.67332) (0.690,0.64408) (0.700,0.55942) (0.710,0.53538)
(0.720,0.53699) (0.730,0.56037) (0.740,0.53749) (0.750,0.57211) (0.760,0.53738) (0.770,0.52015) (0.780,0.51165) (0.790,0.49574)
(0.800,0.42126) (0.810,0.38686) (0.820,0.43706) (0.830,0.44523) (0.840,0.44840) (0.850,0.44537) (0.860,0.46659) (0.870,0.42727)
(0.880,0.44013) (0.890,0.41479) (0.900,0.41320) (0.910,0.48852) (0.920,0.50261) (0.930,0.50356) (0.940,0.49705) (0.950,0.53414)
(0.960,0.55470) (0.970,0.54128) (0.980,0.46957) (0.990,0.53599) (1.000,0.51916) (1.010,0.54964) (1.020,0.53875) (1.030,0.52338)
(1.040,0.55198) (1.050,0.56814) (1.060,0.53862) (1.070,0.50572) (1.080,0.52053) (1.090,0.57110) (1.100,0.56271) (1.110,0.56472)
(1.120,0.53953) (1.130,0.55016) (1.140,0.58184) (1.150,0.58447) (1.160,0.58063) (1.170,0.59966) (1.180,0.65712) (1.190,0.66942)
(1.200,0.65051) (1.210,0.56894) (1.220,0.52061) (1.230,0.52463) (1.240,0.51499) (1.250,0.49525) (1.260,0.55044) (1.270,0.60747)
(1.280,0.58447) (1.290,0.59142) (1.300,0.57926) (1.310,0.56425) (1.320,0.58094) (1.330,0.56717) (1.340,0.59062) (1.350,0.56761)
(1.360,0.58349) (1.370,0.57069) (1.380,0.54135) (1.390,0.59331) (1.400,0.57090) (1.410,0.47317) (1.420,0.47587) (1.430,0.48573)
(1.440,0.46874) (1.450,0.45675) (1.460,0.44161) (1.470,0.44046) (1.480,0.42979) (1.490,0.40713) (1.500,0.39133) (1.510,0.43538)
(1.520,0.49732) (1.530,0.47396) (1.540,0.48772) (1.550,0.44503) (1.560,0.48406) (1.570,0.45179) (1.580,0.40978) (1.590,0.37523)
(1.600,0.40247) (1.610,0.36815) (1.620,0.35684) (1.630,0.33316) (1.640,0.34249) (1.650,0.35042) (1.660,0.29141) (1.670,0.28718)
(1.680,0.28163) (1.690,0.26959) (1.700,0.23990) (1.710,0.26631) (1.720,0.26740) (1.730,0.24444) (1.740,0.25475) (1.750,0.28905)
(1.760,0.27690) (1.770,0.27282) (1.780,0.28078) (1.790,0.33249) (1.800,0.32825) (1.810,0.30827) (1.820,0.29317) (1.830,0.29900)
(1.840,0.28147) (1.850,0.29086) (1.860,0.27176) (1.870,0.23506) (1.880,0.25038) (1.890,0.24918) (1.900,0.26132) (1.910,0.24721)
(1.920,0.23955) (1.930,0.24772) (1.940,0.28076) (1.950,0.28966) (1.960,0.33425) (1.970,0.35457) (1.980,0.31096) (1.990,0.29468)
(2.000,0.31096) (2.010,0.31895) (2.020,0.34696) (2.030,0.33473) (2.040,0.33537) (2.050,0.31485) (2.060,0.30461) (2.070,0.31910)
(2.080,0.28871) (2.090,0.27983) (2.100,0.28315) (2.110,0.27466) (2.120,0.29763) (2.130,0.26898) (2.140,0.29265) (2.150,0.28702)
(2.160,0.28297) (2.170,0.29351) (2.180,0.32678) (2.190,0.34278) (2.200,0.31602) (2.210,0.32608) (2.220,0.35922) (2.230,0.35649)
(2.240,0.35592) (2.250,0.35039) (2.260,0.36489) (2.270,0.37755) (2.280,0.37943) (2.290,0.34566) (2.300,0.36086) (2.310,0.36781)
(2.320,0.37838) (2.330,0.36051) (2.340,0.30627) (2.350,0.31753) (2.360,0.31400) (2.370,0.29879) (2.380,0.29401) (2.390,0.26963)
(2.400,0.24559) (2.410,0.23356) (2.420,0.23043) (2.430,0.22579) (2.440,0.21060) (2.450,0.19672) (2.460,0.20683) (2.470,0.19697)
(2.480,0.20013) (2.490,0.19215) (2.500,0.18607) (2.510,0.17474) (2.520,0.15533) (2.530,0.15191) (2.540,0.15989) (2.550,0.15722)
(2.560,0.15938) (2.570,0.16206) (2.580,0.16104) (2.590,0.15241) (2.600,0.14474) (2.610,0.15302) (2.620,0.15414) (2.630,0.15405)
(2.640,0.14464) (2.650,0.15687) (2.660,0.16954) (2.670,0.16084) (2.680,0.17304) (2.690,0.16705) (2.700,0.16535) (2.710,0.15248)
(2.720,0.13884) (2.730,0.14282) (2.740,0.13941) (2.750,0.13368) (2.760,0.13248) (2.770,0.13047) (2.780,0.12854) (2.790,0.12748)
(2.800,0.13694) (2.810,0.13718) (2.820,0.14076) (2.830,0.13431) (2.840,0.12580) (2.850,0.13129) (2.860,0.12800) (2.870,0.12840)
(2.880,0.13257) (2.890,0.13472) (2.900,0.13913) (2.910,0.13989) (2.920,0.13989) (2.930,0.13971) (2.940,0.14223) (2.950,0.14045)
(2.960,0.13194) (2.970,0.13344) (2.980,0.13958) (2.990,0.13197) (3.000,0.12953) (3.010,0.13982) (3.020,0.14203) (3.030,0.13899)
(3.040,0.13538) (3.050,0.13304) (3.060,0.13547) (3.070,0.14776) (3.080,0.14230) (3.090,0.14628) (3.100,0.15630) (3.110,0.14570)
(3.120,0.13764) (3.130,0.13952) (3.140,0.14043) (3.150,0.14790) (3.160,0.13354) (3.170,0.12417) (3.180,0.12168) (3.190,0.12391)
(3.200,0.13239) (3.210,0.13372) (3.220,0.12923) (3.230,0.13533) (3.240,0.13637) (3.250,0.13883) (3.260,0.12284) (3.270,0.11347)
(3.280,0.11916) (3.290,0.12784) (3.300,0.12221) (3.310,0.11773) (3.320,0.12039) (3.330,0.12007) (3.340,0.11755) (3.350,0.11696)
(3.360,0.10247) (3.370,0.09904) (3.380,0.09944) (3.390,0.10689) (3.400,0.10148) (3.410,0.09679) (3.420,0.09748) (3.430,0.09349)
(3.440,0.09103) (3.450,0.08951) (3.460,0.08910) (3.470,0.09665) (3.480,0.08698) (3.490,0.08497) (3.500,0.08060)
};
\draw[OliveGreen,line width=0.48pt,opacity=0.72] plot coordinates {
(0.000,1.00000) (0.010,0.98793) (0.020,0.98805) (0.030,0.98257) (0.040,0.98088) (0.050,0.98497) (0.060,0.99797) (0.070,0.99733)
(0.080,0.99704) (0.090,0.93855) (0.100,0.95325) (0.110,0.96324) (0.120,0.98235) (0.130,0.94575) (0.140,0.94809) (0.150,0.95592)
(0.160,0.96837) (0.170,0.95431) (0.180,0.93794) (0.190,0.94574) (0.200,0.97951) (0.210,0.99949) (0.220,0.99015) (0.230,0.99643)
(0.240,0.98693) (0.250,0.98427) (0.260,0.99690) (0.270,0.99840) (0.280,0.99299) (0.290,0.99968) (0.300,0.99163) (0.310,0.96342)
(0.320,0.98012) (0.330,0.96531) (0.340,0.96492) (0.350,0.96433) (0.360,0.94600) (0.370,0.93376) (0.380,0.94822) (0.390,0.95691)
(0.400,0.95435) (0.410,0.96475) (0.420,0.93133) (0.430,0.93834) (0.440,0.92164) (0.450,0.90323) (0.460,0.84776) (0.470,0.85751)
(0.480,0.83528) (0.490,0.90448) (0.500,0.92300) (0.510,0.94323) (0.520,0.93478) (0.530,0.94420) (0.540,0.91035) (0.550,0.92442)
(0.560,0.83646) (0.570,0.77489) (0.580,0.74888) (0.590,0.66455) (0.600,0.74838) (0.610,0.76197) (0.620,0.69506) (0.630,0.69319)
(0.640,0.75778) (0.650,0.71535) (0.660,0.70488) (0.670,0.74097) (0.680,0.67221) (0.690,0.65763) (0.700,0.63403) (0.710,0.63351)
(0.720,0.56809) (0.730,0.58255) (0.740,0.62115) (0.750,0.67880) (0.760,0.69826) (0.770,0.71971) (0.780,0.62000) (0.790,0.54643)
(0.800,0.52801) (0.810,0.48849) (0.820,0.47355) (0.830,0.44316) (0.840,0.42499) (0.850,0.40973) (0.860,0.36866) (0.870,0.36436)
(0.880,0.34944) (0.890,0.35406) (0.900,0.38186) (0.910,0.38975) (0.920,0.44473) (0.930,0.44587) (0.940,0.43870) (0.950,0.43916)
(0.960,0.43445) (0.970,0.42246) (0.980,0.39886) (0.990,0.39808) (1.000,0.44036) (1.010,0.45439) (1.020,0.42777) (1.030,0.43255)
(1.040,0.40760) (1.050,0.44480) (1.060,0.39740) (1.070,0.44217) (1.080,0.40866) (1.090,0.37259) (1.100,0.34301) (1.110,0.33772)
(1.120,0.29033) (1.130,0.35722) (1.140,0.40076) (1.150,0.41915) (1.160,0.40096) (1.170,0.38880) (1.180,0.37537) (1.190,0.36360)
(1.200,0.43966) (1.210,0.48677) (1.220,0.44629) (1.230,0.46770) (1.240,0.45606) (1.250,0.47556) (1.260,0.45437) (1.270,0.48440)
(1.280,0.47862) (1.290,0.49668) (1.300,0.49238) (1.310,0.46012) (1.320,0.48607) (1.330,0.48723) (1.340,0.44694) (1.350,0.40689)
(1.360,0.39714) (1.370,0.37013) (1.380,0.37498) (1.390,0.34476) (1.400,0.36187) (1.410,0.33194) (1.420,0.31399) (1.430,0.29651)
(1.440,0.27286) (1.450,0.25895) (1.460,0.22545) (1.470,0.23124) (1.480,0.21688) (1.490,0.20533) (1.500,0.20348) (1.510,0.20271)
(1.520,0.19888) (1.530,0.21203) (1.540,0.20984) (1.550,0.20857) (1.560,0.22547) (1.570,0.24403) (1.580,0.27155) (1.590,0.26918)
(1.600,0.27809) (1.610,0.25091) (1.620,0.26862) (1.630,0.26506) (1.640,0.25750) (1.650,0.24341) (1.660,0.24302) (1.670,0.21952)
(1.680,0.20655) (1.690,0.22875) (1.700,0.22473) (1.710,0.21508) (1.720,0.20678) (1.730,0.20030) (1.740,0.20160) (1.750,0.20514)
(1.760,0.21111) (1.770,0.21983) (1.780,0.23304) (1.790,0.23693) (1.800,0.23937) (1.810,0.23631) (1.820,0.22174) (1.830,0.20382)
(1.840,0.20043) (1.850,0.20404) (1.860,0.20031) (1.870,0.20424) (1.880,0.19653) (1.890,0.19399) (1.900,0.18860) (1.910,0.17120)
(1.920,0.16748) (1.930,0.17730) (1.940,0.16726) (1.950,0.16128) (1.960,0.16206) (1.970,0.14757) (1.980,0.14515) (1.990,0.15256)
(2.000,0.15234) (2.010,0.15328) (2.020,0.14683) (2.030,0.14549) (2.040,0.13419) (2.050,0.13586) (2.060,0.12882) (2.070,0.11729)
(2.080,0.11624) (2.090,0.10735) (2.100,0.10995) (2.110,0.10484) (2.120,0.10574) (2.130,0.09923) (2.140,0.09029) (2.150,0.08682)
(2.160,0.08953) (2.170,0.09332) (2.180,0.08530) (2.190,0.08404) (2.200,0.08152) (2.210,0.08693) (2.220,0.08949) (2.230,0.09233)
(2.240,0.08681) (2.250,0.08785) (2.260,0.08583) (2.270,0.08474) (2.280,0.08213) (2.290,0.07830) (2.300,0.07370) (2.310,0.07386)
(2.320,0.07308) (2.330,0.07121) (2.340,0.07176) (2.350,0.06953) (2.360,0.06833) (2.370,0.06412) (2.380,0.06498) (2.390,0.06544)
(2.400,0.06280) (2.410,0.05771) (2.420,0.05669) (2.430,0.05753) (2.440,0.05744) (2.450,0.05394) (2.460,0.05244) (2.470,0.05079)
(2.480,0.05038) (2.490,0.04861) (2.500,0.04692) (2.510,0.04734) (2.520,0.04635) (2.530,0.04572) (2.540,0.04263) (2.550,0.04362)
(2.560,0.04465) (2.570,0.04633) (2.580,0.04685) (2.590,0.04572) (2.600,0.04606) (2.610,0.04353) (2.620,0.04487) (2.630,0.04595)
(2.640,0.04472) (2.650,0.04600) (2.660,0.04636) (2.670,0.04725) (2.680,0.04738) (2.690,0.04812) (2.700,0.04651) (2.710,0.04343)
(2.720,0.04332) (2.730,0.04359) (2.740,0.04347) (2.750,0.04240) (2.760,0.04183) (2.770,0.04212) (2.780,0.04175) (2.790,0.04248)
(2.800,0.04349) (2.810,0.04312) (2.820,0.04329) (2.830,0.04301) (2.840,0.04023) (2.850,0.04122) (2.860,0.04071) (2.870,0.04172)
(2.880,0.04073) (2.890,0.04338) (2.900,0.04441) (2.910,0.04556) (2.920,0.04528) (2.930,0.04595) (2.940,0.04602) (2.950,0.04359)
(2.960,0.04298) (2.970,0.04297) (2.980,0.04087) (2.990,0.04202) (3.000,0.04198) (3.010,0.04322) (3.020,0.04199) (3.030,0.04391)
(3.040,0.04380) (3.050,0.04343) (3.060,0.04099) (3.070,0.04004) (3.080,0.03890) (3.090,0.03876) (3.100,0.03786) (3.110,0.03784)
(3.120,0.03814) (3.130,0.03908) (3.140,0.03806) (3.150,0.03797) (3.160,0.03625) (3.170,0.03608) (3.180,0.03459) (3.190,0.03392)
(3.200,0.03408) (3.210,0.03483) (3.220,0.03420) (3.230,0.03472) (3.240,0.03368) (3.250,0.03373) (3.260,0.03298) (3.270,0.03295)
(3.280,0.03161) (3.290,0.03155) (3.300,0.03185) (3.310,0.03079) (3.320,0.03011) (3.330,0.03085) (3.340,0.03083) (3.350,0.03050)
(3.360,0.03087) (3.370,0.03040) (3.380,0.02977) (3.390,0.02968) (3.400,0.02969) (3.410,0.02979) (3.420,0.02866) (3.430,0.02922)
(3.440,0.02975) (3.450,0.03014) (3.460,0.03005) (3.470,0.02956) (3.480,0.02900) (3.490,0.02892) (3.500,0.02893)
};
\draw[black,dashed,line width=0.9pt,domain=0:3.5,samples=70] plot (\x,{exp(-\x)});
\end{scope}
\end{tikzpicture}
\caption[Conditional excitation probabilities for three detection schemes.]{Three independent conditional excitation-probability trajectories for each ideal detection scheme, for an initially excited undriven qubit. Colors distinguish sample paths. The dashed curve in each panel shows the exact unconditional population $\e^{-\gamma_1t}$. Counting produces a single reset; quadrature monitoring gives continuous noisy paths. The diffusive samples were obtained from normalized It\^o state-vector integration with dimensionless step $\gamma_1\delta t=5\times10^{-4}$ and plotted at intervals $\Delta(\gamma_1 t)=10^{-2}$.}
\label{fig:qt-qubit-trajectories}
\end{figure}
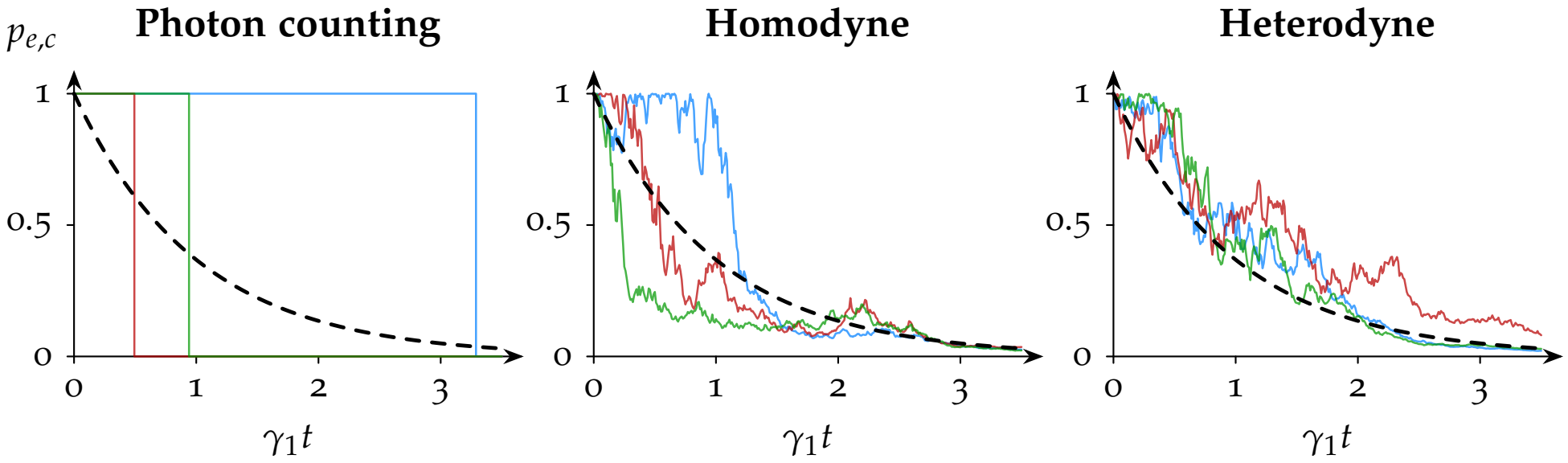

Figure~\ref{fig:qt-qubit-trajectories} compares the conditional excitation probabilities for these three schemes. The ensemble mean is the same in each case, $\mathbb E[p_{e,c}(t)]=\e^{-\gamma_1t}$, but individual records lead to different paths. A diffusive path can temporarily increase its inferred excitation probability even without driving the qubit: the state is being revised as new measurement results arrive.

\subsection{General homodyne phase and Bloch-sphere purity}
\index{Homodyne detection!phase dependence}\index{Purity!quantum trajectories}%
\label{sec:qt-bloch-details}

For completeness, define $q_\phi=r_x\cos\phi+r_y\sin\phi$. The diffusion vector for a general phase is
\begin{equation}
 \bm f_\phi=\sqrt{\gamma_1}
 \begin{pmatrix}
 (1-r_z)\cos\phi-r_xq_\phi\\
 (1-r_z)\sin\phi-r_yq_\phi\\
 (1-r_z)q_\phi
 \end{pmatrix}.
 \label{eq:qt-bloch-diffusion}
\end{equation}
It follows by the same matrix calculation, or by rotating the transverse axes in Eq.~\eqref{eq:qt-bloch-hom}. Heterodyne monitoring has noise
$(\bm f_0\diff W_x+\bm f_{\uppi/2}\diff W_y)/\sqrt2$ and the same deterministic drift. It therefore explores two transverse directions. In all three schemes,
$\mathbb E[p_{e,c}(t)]=\e^{-\gamma_1t}$ for an initially excited qubit.

\paragraph{Checking purity geometrically.}
Let $\bm a=(-\gamma_1r_x/2,-\gamma_1r_y/2,\gamma_1(1-r_z))$ denote the drift. On the unit sphere, substitution into Eq.~\eqref{eq:qt-bloch-diffusion} gives
\begin{equation}
 \bm r\cdot\bm f_\phi=0,\qquad
 \abs{\bm f_\phi}^2=\gamma_1(1-r_z)^2,
 \qquad 2\bm r\cdot\bm a=-\gamma_1(1-r_z)^2.
 \label{eq:qt-bloch-purity}
\end{equation}
The It\^o identity
$\diff\abs{\bm r}^2=2\bm r\cdot \diff\bm r+\diff\bm r\cdot \diff\bm r$ then gives zero. For heterodyne detection the two squared diffusion coefficients each carry a factor $1/2$, and give the same cancellation. Both diffusive schemes therefore preserve purity.

\section[Inefficient detection]{Inefficient detection}
\index{Detection efficiency}%
\label{sec:qt-efficiency}
An efficiency $0\le\eta\le1$ can be modeled by separating the emitted field into observed and lost channels,
\begin{equation}
 L_{\mathrm{obs}}=\sqrt\eta\,L,\qquad
 L_{\mathrm{lost}}=\sqrt{1-\eta}\,L,\qquad
 \Diss{L_{\mathrm{obs}}}+\Diss{L_{\mathrm{lost}}}=\Diss{L}.
 \label{eq:qt-eff-split}
\end{equation}
Only the first channel is conditioned on; the second is averaged over. For photon counting this gives
\begin{equation}
 \diff\rho_c=\Liouv(\rho_c)\diff t+
 \left(\frac{L\rho_cL^\dagger}{r_c}-\rho_c\right)
                  (\diff N-\eta r_c\diff t),
 \qquad \mathbb E[\diff N\mid\mathcal R_t]=\eta r_c\diff t.
 \label{eq:qt-eff-count}
\end{equation}
The normalized click update is unchanged because the factor $\eta$ cancels. A no-click record, however, no longer certifies that no emission occurred.

For homodyne monitoring, Eq.~\eqref{eq:qt-eff-split} similarly gives
\begin{equation}
 \diff\rho_c=\Liouv(\rho_c)\diff t+\sqrt\eta\,\mathcal H[A_\phi](\rho_c)\diff W,
 \qquad \diff Y_\phi=\sqrt\eta\,m_\phi \diff t+\diff W.
 \label{eq:qt-eff-hom}
\end{equation}
For heterodyne detection, replace each $1/\sqrt2$ in the signal and stochastic terms by $\sqrt{\eta/2}$. In every case the full dissipator remains in $\Liouv$: inefficiency loses information, not the physical damping. At $\eta=0$ the record carries no system information and the state obeys the unconditional master equation.

A simple calculation shows why conditional states can now be mixed. Start the undriven qubit in $\ket1$. By time $t$, either it has not emitted, with probability $\e^{-\gamma_1t}$, or it has emitted an undetected photon, with probability $(1-\eta)(1-\e^{-\gamma_1t})$. Both alternatives are compatible with no detected click. The state conditioned on the entire no-detected-click record up to time $t$ is therefore
\begin{equation}
 \rho_{c,\mathrm{nc}}(t)=
 \frac{\e^{-\gamma_1t}\proj1+(1-\eta)(1-\e^{-\gamma_1t})\proj0}
      {1-\eta+\eta \e^{-\gamma_1t}}.
 \label{eq:qt-missed-qubit}
\end{equation}
For $0<\eta<1$ and finite $t>0$ both weights are nonzero, so the state is mixed. There is no unique pure-state trajectory available from this incomplete record. One can still sample hypothetical lost events computationally, but those extra events are not information available to the observer.

\section{Numerical simulation: the gain and its cost}
\label{sec:qt-numerics}
\subsection{Sampling jump times}
\index{Quantum jump!sampling times}%
Equation~\eqref{eq:qt-survival} supplies a direct Monte Carlo wave-function algorithm, without the need to check for a click at every small fixed step:
\begin{enumerate}
 \item Begin with a normalized $\ket\psi$ and draw $u$ uniformly from $(0,1)$.
 \item Propagate the unnormalized state with $\Heff$ until its squared norm first reaches $u$, or until the final simulation time is reached.
 \item At a threshold crossing, choose channel $\mu$ with probability
 $r_{\mu,c}/\sum_\nu r_{\nu,c}$, evaluated in the normalized state immediately before the jump. Apply $L_\mu$ and normalize.
 \item Draw a new threshold and repeat. Between events, use the normalized no-click state to evaluate observables.
\end{enumerate}
To justify the threshold rule, let $T$ be the crossing time. Since $S(t)$ is nonincreasing,
$\Pr(T>t)=\Pr(u<S(t))=S(t)$, exactly the required survival law. A threshold below $S(\infty)$ never crosses, correctly representing a dark component. Numerical error comes from propagation and event location, not from a fixed-step approximation to the jump probability. The wave-function method is described in Ref.~\cite{dalibard1992}.

Diffusive trajectories instead require a stochastic integrator: over a step $\Delta t$ sample one Gaussian increment $\sqrt{\Delta t}\,\xi$ per independent innovation and integrate the SME or its pure-state stochastic Schr\"odinger equation (SSE) in the It\^o convention. The homodyne SSE is derived in Section~\ref{sec:qt-pure-details}. A naive Euler step for a density matrix need not remain positive at finite step size, even though the continuous equation does. Step-size convergence and preservation of physical states must therefore be checked separately from ensemble convergence. Renormalizing an Euler--It\^o state-vector step preserves unit norm but can introduce finite-step bias; the time step must be converged as well as the trajectory count.

\subsection{Memory, work, and statistical uncertainty}
\index{Quantum trajectory!computational cost}%
For Hilbert-space dimension $d$, a pure state requires $d$ amplitudes, while a general density matrix requires $d^2$ entries. A modest number of collapse operators gives the following indicative costs for dense matrices:
\begin{center}
\begin{tabularx}{\textwidth}{@{}>{\raggedright\arraybackslash}X>{\raggedright\arraybackslash}p{2.2cm}>{\raggedright\arraybackslash}p{3.6cm}@{}}
 \toprule
 Description & State storage & Work per generator evaluation\\
 \midrule
 One pure-state trajectory & $O(d)$ & $O(d^2)$\\
 Density matrix, matrix products & $O(d^2)$ & $O(d^3)$\\
 Explicit dense Liouvillian & $O(d^2)$ & $O(d^4)$\\
 \bottomrule
\end{tabularx}
\end{center}
The first line follows from matrix-vector products; the second from matrix-matrix products. The last line follows from representing $\Liouv$ as a $d^2\times d^2$ matrix; storing this generator additionally requires $O(d^4)$ entries. This construction is often avoidable. Operator storage, sparsity, tensor structure, solver choices, and time-step requirements modify these comparisons. In particular, $O(d^4)$ is not an unavoidable cost of solving the Lindblad equation.

For each independent trajectory, evaluate the observable as
\begin{equation*}
 o_k(t)=\bra{\psi_k(t)}O\ket{\psi_k(t)}.
\end{equation*}
The sample mean and its variance are
\begin{equation}
 \widehat o(t)=\frac1{N_{\mathrm{traj}}}\sum_{k=1}^{N_{\mathrm{traj}}}o_k(t),
 \qquad
 \operatorname{Var}[\widehat o(t)]
 =\frac{\operatorname{Var}[o_k(t)]}{N_{\mathrm{traj}}}.
 \label{eq:qt-mc-error}
\end{equation}
The variance formula follows by expanding the double sum: covariances vanish between independent runs. The standard error therefore decreases as $N_{\mathrm{traj}}^{-1/2}$; reducing it by a factor ten requires roughly one hundred times as many trajectories. Estimate it with the sample variance, using independent records rather than correlated time points as samples.

The trajectory work must be multiplied by $N_{\mathrm{traj}}$ in a serial calculation. For comparable step counts and dense operators, the indicative totals are $O(N_{\mathrm{traj}}d^2)$ versus $O(d^3)$ for direct density-matrix evolution. Trajectories can be processed sequentially, accumulating only observables, or in parallel. They are particularly useful when storing $\rho$ is prohibitive and a few observables converge with a manageable ensemble. There is no universal speed advantage: small systems, high precision, rare records, or a need for the entire density matrix can favor direct master-equation integration. A mixed initial state may be sampled from a pure-state decomposition to calculate unconditional averages. Such sampled initial labels need not be known in a real experiment. Similarly, an inefficiently monitored \emph{physical} trajectory generally requires a density matrix and does not retain the $O(d)$ state-storage advantage.

\paragraph{Which average answers the question?}
Linearity implies
$\mathbb E[\Tr(O\rho_c)]=\Tr(O\rho)$, but it does not imply this identity for nonlinear state functions. For example, ideal trajectories from pure inputs obey
$\mathbb E[\Tr(\rho_c^2)]=1$, whereas for the initially excited decaying qubit
\begin{equation}
 \Tr[\rho(t)^2]=p(t)^2+[1-p(t)]^2<1,
 \qquad p(t)=\e^{-\gamma_1t},\quad 0<t<\infty.
 \label{eq:qt-nonlinear}
\end{equation}
The formula follows from the two eigenvalues $p(t)$ and $1-p(t)$ in Eq.~\eqref{eq:qt-qubit-average}. To estimate unconditional purity, average the states first; to study conditional purity, evaluate it on each state first. The same distinction will matter for entanglement in monitored systems.

\section{Conclusions}
A quantum trajectory is the state assigned to a system using an available measurement record. The Lindblad equation is recovered when that record is discarded. Direct photodetection resolves emission events and gives jumps; homodyne detection extracts one field quadrature and gives one diffusive innovation; heterodyne detection extracts two quadratures with two innovations and reduced signal per quadrature. These are different measurements of an output field coupled to the same system, so they can share one unconditional generator while producing different conditional states.

For a decaying qubit, a click resets the state, a null result changes relative branch weights, and quadrature monitoring can create conditional coherence whose average vanishes. Missing information generally requires mixed conditional states. Numerically, pure-state unravelings trade density-matrix storage for Monte Carlo uncertainty, while also providing access to individual records.

The next chapters examine mixed-state entanglement and its loss under noisy dynamics; it will be essential to state whether a record is available before assigning a resource to the state. Later chapters on dissipative preparation and measurement-induced transitions will use the same separation between conditional states and their average.

\chapterguide{
\item An output-field detector produces a measurement record. Keeping the readings gives conditional states; forgetting them gives the Lindblad evolution.
\item The no-click squared norm is a survival probability. Innovations have zero conditional mean and recover the master equation upon averaging.
\item Homodyne detection extracts one field quadrature through interference; heterodyne detection accesses two quadratures with reduced signal per quadrature.
\item A pure initial state and complete ideal monitoring ensure pure trajectories. Lost records generally give mixed conditional states.
\item Numerical efficiency depends on the desired observables and error bars; nonlinear state quantities must be averaged in the appropriate order.
}{
\item What additional information must be specified to turn a Lindblad equation into a model of a monitored experiment?
\item Why does the absence of a photon change a superposition, but leave the normalized no-click state $\ket1$ unchanged?
\item Which quadrature is selected by the homodyne phase? Where does the factor $1/\sqrt2$ in heterodyne detection come from?
\item Why can ideal heterodyne detection preserve purity even though each quadrature has less signal than full-output homodyne detection?
\item How can two ensembles of pure trajectories have the same density matrix but different conditional coherences? Which purity is measured if the record is discarded?
}{
\item \textbf{No-click inference.} Set $\alpha=\beta=1/\sqrt2$ in Eq.~\eqref{eq:qt-qubit-model}. Find the no-click excited-state probability at $\gamma_1t=\ln3$, the probability of this record, and the probability that a click ever occurs. Distinguish the three quantities.
\item \textbf{Record likelihood.} Starting from $\ket1$, find $\Pr[N(t)=0]$ and $\Pr[N(t)=1]$. Compute the mean and variance of $N(t)$, and explain why they rule out a homogeneous Poisson process for the full record.
\item \par \textbf{A different homodyne phase.} For $\phi=\uppi/4$ and a qubit initially in $\ket1$, find the initial stochastic increments of $r_x$ and $r_y$ from Eq.~\eqref{eq:qt-bloch-diffusion}. Are the two transverse increments independent? Compare with ideal heterodyne detection.
\item \textbf{A missed photon.} For $\eta=1/2$ and $\gamma_1t=\ln2$, calculate the probability of no detected click and the purity of its conditional state using Eq.~\eqref{eq:qt-missed-qubit}. Compare with ideal detection at the same time.
\item \textbf{Sampling precision.} Under ideal photon counting from $\ket1$, show that the trajectory estimator of the excited population has variance $p(1-p)/N_{\mathrm{traj}}$, where $p=\e^{-\gamma_1t}$. At $p=1/2$, how many independent trajectories give a standard error of $0.01$? How many give $0.001$?
\item \textbf{Phase-insensitive counting.} For the pure-dephasing operator $L=\sqrt{\gamma_\phi/2}\,\sigma_z$ and $H=0$, show that the counting rate is state independent and a click applies $\sigma_z$. Compare this with the homodyne signal at $\phi=0$. Which record carries information about $\avg{\sigma_z}_c$, although both averages give the same dephasing equation?
}

\chapter[Mixed-State Entanglement]{Mixed-State Entanglement}
\label{chap:mixed-state-entanglement}

\section{Introduction}
For a bipartite pure state, the Schmidt decomposition organizes essentially everything one needs to know about entanglement. The Schmidt rank decides whether the state is entangled, the Schmidt probabilities determine the reduced states, and their von Neumann entropy gives a quantitative entanglement measure with a direct asymptotic interpretation in terms of Bell pairs.

Mixed states require a different viewpoint. A density operator may describe classical uncertainty in a preparation procedure, quantum uncertainty associated with entanglement, or both at once. Moreover, the same density operator can be written as a mixture of pure states in many inequivalent ways. A quantity that depends on one chosen decomposition of the state therefore cannot, by itself, be an intrinsic property of the density operator.

This chapter develops a coherent set of tools for this situation. We first explain why the reduced-state entropy no longer measures entanglement for a mixed bipartite state and how the ambiguity of ensemble decompositions leads naturally to \emph{convex-roof} constructions. This gives the entanglement of formation and, for two qubits, the concurrence. We then turn to a different strategy based on the partial transpose, which provides both a separability criterion and the computable quantities known as negativity and logarithmic negativity. Werner states will serve as a common example on which these ideas can be compared. Entanglement witnesses will be revisited as targeted tests for mixed states and connected directly to partial transposition. Finally, we distinguish entanglement that can be distilled into Bell pairs from entanglement that cannot, leading to the notion of bound entanglement.

\section{Why the pure-state entropy is no longer enough}
\index{Entanglement!mixed states}%
\label{sec:mixed-why-harder}

A bipartite state $\rho_{AB}$ is \emph{separable} when it can be written as
\begin{equation}
 \rho_{AB}=\sum_k p_k\,\rho_A^{(k)}\otimes\rho_B^{(k)},
 \qquad p_k\geq0,\qquad \sum_kp_k=1.
 \label{eq:mixed-separable}
\end{equation}
If no such decomposition exists, the state is entangled. Testing separability requires determining whether a decomposition into product states exists. A diagonalization of $\rho_{AB}$ does not answer this question in general.

The first important consequence is that the entropy of a reduced state cannot be used as an entanglement measure once the global state is mixed. Consider
\begin{equation}
 \rho_{\mathrm{cl}}
 =\frac12\proj{00}+\frac12\proj{11}.
 \label{eq:classically-correlated-state}
\end{equation}
This state is manifestly separable, because Eq.~\eqref{eq:classically-correlated-state} is already a convex mixture of product states. Nevertheless,
\begin{equation}
 \rho_A=\rho_B=\frac{\id}{2},
 \qquad
 S(\rho_A)=S(\rho_B)=1.
 \label{eq:classical-reduced-entropy}
\end{equation}
The same reduced entropy is obtained for a Bell state, for example
$\ket{\Phi^+}=(\ket{00}+\ket{11})/\sqrt2$, even though the Bell state is maximally entangled. The local entropy therefore cannot distinguish quantum entanglement from classical mixing in a mixed global state.

The example can be pushed one step further. The density operator in Eq.~\eqref{eq:classically-correlated-state} also admits the decomposition
\begin{equation}
 \rho_{\mathrm{cl}}
 =\frac12\proj{\Phi^+}+\frac12\proj{\Phi^-}.
 \label{eq:classical-bell-decomposition}
\end{equation}
The first decomposition uses two product states, each with zero pure-state entanglement, while the second uses two Bell states, each carrying one ebit. Both ensembles describe exactly the same density matrix.

This immediately rules out a naive prescription such as ``average the entanglement of the states appearing in the ensemble.'' The answer would depend on which preparation ensemble had been chosen. Any mixed-state entanglement measure must instead depend only on $\rho$ itself.

\section{Convex roofs and entanglement of formation}
\index{Convex roof}\index{Entanglement of formation}%
\label{sec:mixed-convex-roof}

The ambiguity illustrated above suggests a natural construction. Suppose $E(\psi)$ is an entanglement measure for pure bipartite states. A mixed state can be decomposed as
\begin{equation}
 \rho=\sum_i p_i\proj{\psi_i}
 \label{eq:pure-state-decomposition}
\end{equation}
in infinitely many ways. For each decomposition one may compute the average pure-state entanglement
\begin{equation}
 \sum_i p_i E(\psi_i).
\end{equation}
The \emph{convex-roof extension} selects the smallest average compatible with the density operator:
\begin{definition}[Convex-roof extension]
Given a pure-state quantity $E(\psi)$, its convex-roof extension is
\begin{equation}
 E^{\cup}(\rho)
 =\inf_{\{p_i,\psi_i\}}
 \sum_i p_iE(\psi_i),
 \qquad
 \rho=\sum_i p_i\proj{\psi_i}.
 \label{eq:mixed-convex-roof}
\end{equation}
The infimum runs over all pure-state decompositions of $\rho$.
\end{definition}

The minimization has a clear role. If a state admits a decomposition into weakly entangled pure states, one should not assign to it the larger value obtained from some other decomposition containing strongly entangled vectors. For the state in Eq.~\eqref{eq:classically-correlated-state}, the product-state decomposition gives zero, so any convex-roof extension of a pure-state entanglement measure also gives zero.

The convex roof is indeed convex. Let $\rho$ and $\sigma$ have decompositions that approach their respective infima, and let $0\leq q\leq1$. Combining the two ensembles gives a valid decomposition of $q\rho+(1-q)\sigma$, hence
\begin{equation}
 E^{\cup}[q\rho+(1-q)\sigma]
 \leq qE^{\cup}(\rho)+(1-q)E^{\cup}(\sigma).
 \label{eq:convex-roof-convexity}
\end{equation}
Randomly forgetting which preparation was used cannot increase the assigned entanglement.

The most important example is obtained by starting from the pure-state entanglement entropy,
\begin{equation}
 E(\psi)=S\!\left(\Tr_B\proj{\psi}\right).
\end{equation}
Its convex roof is the \emph{entanglement of formation}:
\begin{definition}[Entanglement of formation]
\begin{equation}
 E_F(\rho)
 =\inf_{\{p_i,\psi_i\}}
 \sum_i p_i
 S\!\left(\Tr_B\proj{\psi_i}\right).
 \label{eq:entanglement-formation}
\end{equation}
\end{definition}
For a pure state there is no nontrivial minimization and $E_F$ reduces to the entropy of entanglement. For a separable mixed state, a product-state decomposition makes every term vanish, so $E_F=0$. The pure-state entropy is nonincreasing on average under LOCC (Sec.~\ref{sec:entanglement-resource-ch4}); its convex roof inherits this property~\cite{bennett1996mixed,vidal2000monotones}.

Equation~\eqref{eq:entanglement-formation} is simple to state but difficult to evaluate because the optimization ranges over all pure-state ensembles. For two qubits, concurrence allows this optimization to be solved analytically.

\section{Concurrence for two qubits}
\index{Concurrence}%
\label{sec:mixed-concurrence}

\subsection{From the coefficient matrix to pure-state concurrence}
\index{Concurrence!pure states}%
Consider a normalized two-qubit pure state
\begin{equation}
 \ket\psi
 =a\ket{00}+b\ket{01}+c\ket{10}+d\ket{11},
 \label{eq:pure-twoqubit-general}
\end{equation}
with coefficient matrix
\begin{equation}
 C_\psi=
 \begin{pmatrix}
 a&b\\
 c&d
 \end{pmatrix}.
 \label{eq:pure-coefficient-matrix}
\end{equation}
The product-state criterion of Eq.~\eqref{eq:determinant-product-criterion} was
\begin{equation}
 \det C_\psi=ad-bc=0.
 \label{eq:det-product-recall}
\end{equation}
This same determinant provides a quantitative measure. Since
\begin{equation}
 \rho_A=C_\psi C_\psi^\dagger,
\end{equation}
we have
\begin{equation}
 \det\rho_A=\abs{\det C_\psi}^{2}.
 \label{eq:det-rho-det-C}
\end{equation}
For a normalized $2\times2$ density matrix with eigenvalues $\lambda_1,\lambda_2$,
\begin{equation}
 1-\Tr(\rho_A^2)=2\lambda_1\lambda_2=2\det\rho_A.
\end{equation}
The \emph{pure-state concurrence} may therefore be written in the equivalent forms
\begin{equation}
 \boxed{
 C(\psi)
 =2\abs{\det C_\psi}
 =2\sqrt{\det\rho_A}
 =\sqrt{2\left[1-\Tr(\rho_A^2)\right]}.
 }
 \label{eq:pure-concurrence}
\end{equation}
Thus $C(\psi)=0$ exactly for product states and $C(\psi)=1$ for Bell states. In Schmidt form,
\begin{equation}
 \ket\psi=\sqrt{\lambda_1}\ket{u_1v_1}
 +\sqrt{\lambda_2}\ket{u_2v_2},
\end{equation}
Eq.~\eqref{eq:pure-concurrence} becomes
\begin{equation}
 C(\psi)=2\sqrt{\lambda_1\lambda_2}.
 \label{eq:concurrence-schmidt}
\end{equation}
The determinant criterion for separability is therefore the zero-concurrence limit of a continuous entanglement measure.

There is another useful expression. Define the spin-flipped vector
\begin{equation}
 \ket{\widetilde\psi}
 =(Y\otimes Y)\ket{\psi^*},
 \label{eq:pure-spin-flip}
\end{equation}
where complex conjugation is taken in the computational basis. Direct substitution gives
\begin{equation}
 \abs{\braket{\psi|\widetilde\psi}}
 =2\abs{ad-bc}
 =C(\psi).
 \label{eq:pure-spinflip-concurrence}
\end{equation}
This form is the starting point for the mixed-state formula.

\subsection{The mixed-state definition}
\index{Concurrence!mixed states}%
The concurrence of a mixed two-qubit state is defined by the convex roof of the pure-state concurrence:
\begin{equation}
 C(\rho)
 =\inf_{\{p_i,\psi_i\}}
 \sum_i p_i C(\psi_i),
 \qquad
 \rho=\sum_i p_i\proj{\psi_i}.
 \label{eq:mixed-concurrence-convexroof}
\end{equation}
This definition appears before any closed formula because it states what the quantity means. The nontrivial result is that the minimization can be performed exactly.

Define the spin-flipped density operator
\begin{equation}
 \widetilde\rho
 =(Y\otimes Y)\rho^*(Y\otimes Y).
 \label{eq:mixed-spin-flip}
\end{equation}
Let $r_1\geq r_2\geq r_3\geq r_4\geq0$ be the eigenvalues of
\begin{equation}
 R=\sqrt{\sqrt\rho\,\widetilde\rho\,\sqrt\rho}.
 \label{eq:wootters-R}
\end{equation}
Equivalently, the $r_i$ are the nonnegative square roots of the eigenvalues of $\rho\widetilde\rho$.

\begin{theorem}[Wootters formula]
For every two-qubit state,
\begin{equation}
 \boxed{
 C(\rho)=\max\{0,r_1-r_2-r_3-r_4\}.
 }
 \label{eq:wootters-concurrence-new}
\end{equation}
\end{theorem}

The theorem is special to two qubits~\cite{wootters1998}. Its proof solves the convex-roof optimization by exploiting the antiunitary spin flip and the freedom to vary the pure-state decomposition of a fixed density matrix. We will use the closed formula without reproducing the full optimization.

For two qubits, the entanglement of formation is then an explicit function of the concurrence:
\begin{equation}
 \boxed{
 E_F(\rho)
 =h_2\!\left(
 \frac{1+\sqrt{1-C(\rho)^2}}{2}
 \right),
 }
 \label{eq:EF-concurrence}
\end{equation}
where
\begin{equation}
 h_2(x)=-x\log x-(1-x)\log(1-x).
\end{equation}
This is the binary entropy introduced in Eq.~\eqref{eq:binary-entropy-ch4}.
Hence the same quantity that extends the determinant criterion also solves the entanglement-of-formation problem for two qubits.

\subsection[Derivation of the two-qubit formulas]{Derivation of the two-qubit formulas}
\label{subsec:wootters-optional}
The closed form in Eq.~\eqref{eq:wootters-concurrence-new} is one of the rare cases in which a mixed-state convex roof can be solved analytically. The derivation uses the spin-flip operation and the unitary freedom in ensemble decompositions.

For an ensemble decomposition, it is convenient to absorb the probabilities into subnormalized vectors,
\begin{equation}
 \rho=\sum_i \ket{x_i}\!\bra{x_i},
 \qquad
 \ket{x_i}=\sqrt{p_i}\ket{\psi_i}.
 \label{eq:subnormalized-ensemble}
\end{equation}
Since the spin flip is antilinear and $p_i$ is real,
\begin{equation}
 p_i C(\psi_i)=\abs{\braket{x_i|\widetilde{x_i}}}.
 \label{eq:subnormalized-concurrence}
\end{equation}
Thus the average concurrence of the ensemble is
\begin{equation}
 \sum_i p_i C(\psi_i)
 =\sum_i\abs{\braket{x_i|\widetilde{x_i}}}.
 \label{eq:average-preconcurrence}
\end{equation}

Two standard linear-algebra facts are now used. First, different pure-state decompositions of the same density operator are related by an isometry acting on the ensemble index; after padding an ensemble with zero vectors, this may be taken to be unitary. This follows directly from the unitary freedom of purification. Second, a complex symmetric matrix admits a Takagi factorization, that is, it can be diagonalized by a unitary congruence with nonnegative diagonal entries.

Apply this to the symmetric matrix
\begin{equation}
 \tau_{ij}=\braket{v_i|\widetilde{v_j}}
 \end{equation}
constructed from any subnormalized decomposition $\rho=\sum_i\ket{v_i}\!\bra{v_i}$. The singular values of $\tau$ are precisely the numbers $r_i$ introduced in Eq.~\eqref{eq:wootters-R}. Indeed, the nonzero eigenvalues of $\tau\tau^\dagger$ coincide with those of $\rho\widetilde\rho$. Writing $W$ for the matrix of columns $\ket{v_i}$ and $F=Y\otimes Y$, one has $\tau=W^\dagger F W^*$ and $\tau\tau^\dagger=W^\dagger\widetilde\rho W$. The nonzero spectra of this product and $WW^\dagger\widetilde\rho=\rho\widetilde\rho$ coincide, since for rectangular matrices $A,B$ the products $AB$ and $BA$ have the same nonzero eigenvalues with multiplicities. Takagi factorization therefore allows one to choose a particular decomposition $\{\ket{x_i}\}$ such that
\begin{equation}
 \braket{x_i|\widetilde{x_j}}=r_i\delta_{ij}.
 \label{eq:wootters-diagonal-decomposition}
\end{equation}
If the rank of $\rho$ is smaller than four, the missing $r_i$ are simply set to zero.

Every other decomposition can then be written as
\begin{equation}
 \ket{y_a}=\sum_i V_{ai}^*\ket{x_i},
 \label{eq:ensemble-unitary-mixing}
\end{equation}
with $V$ unitary after zero-padding. To evaluate its average concurrence, note that the spin flip is antilinear: it complex-conjugates the coefficients in a superposition. Taking the adjoint and the spin flip of Eq.~\eqref{eq:ensemble-unitary-mixing} therefore gives
\[
 \bra{y_a}=\sum_i V_{ai}\bra{x_i},
 \qquad
 \ket{\widetilde{y_a}}=\sum_j V_{aj}\ket{\widetilde{x_j}}.
\]
Using the diagonal overlaps in Eq.~\eqref{eq:wootters-diagonal-decomposition}, we obtain
\[
 \begin{aligned}
 \braket{y_a|\widetilde{y_a}}
 &=\sum_{i,j}V_{ai}V_{aj}\braket{x_i|\widetilde{x_j}}\\
 &=\sum_{i,j}V_{ai}V_{aj}r_i\delta_{ij}
 =\sum_i V_{ai}^2r_i.
 \end{aligned}
\]
In particular, the coefficients enter as $V_{ai}^2$, not $|V_{ai}|^2$. For subnormalized vectors, the magnitude of this overlap equals the probability of the corresponding ensemble component times its pure-state concurrence, as in Eq.~\eqref{eq:subnormalized-concurrence}. Thus the average concurrence is
\begin{equation}
 \sum_a\abs{\braket{y_a|\widetilde{y_a}}}
 =\sum_a\left|\sum_i V_{ai}^2 r_i\right|.
 \label{eq:wootters-average-after-mixing}
\end{equation}
Using the triangle inequality and $\sum_a|V_{ai}|^2=1$,
\begin{align}
 \sum_a\left|\sum_i V_{ai}^2 r_i\right|
 &\geq\sum_a\left(r_1|V_{a1}|^2-\sum_{i=2}^4r_i|V_{ai}|^2\right)\nonumber\\
 &=r_1-r_2-r_3-r_4.
 \label{eq:wootters-lower-bound}
\end{align}
The left-hand side is nonnegative, so every decomposition obeys
\begin{equation}
 \sum_i p_i C(\psi_i)
 \geq\max\{0,r_1-r_2-r_3-r_4\}.
 \label{eq:wootters-lower-bound-final}
\end{equation}

The bound can also be attained. Let
\begin{equation}
 H_4=\frac12
 \begin{pmatrix}
 1&1&1&1\\
 1&1&-1&-1\\
 1&-1&1&-1\\
 1&-1&-1&1
 \end{pmatrix},
 \end{equation}
which is unitary. If $r_1\geq r_2+r_3+r_4$, choose
\begin{equation}
 V=H_4\,\diag(1,\ii,\ii,\ii).
\end{equation}
Every entry of $H_4$ is $\pm 1/2$. Since $\ii^2=-1$, for each row $a$ the elements of $V$ satisfy
\[
 V_{a1}^2=\frac14,
 \qquad V_{ai}^2=-\frac14\quad(i=2,3,4).
\]
Therefore
\begin{equation}
 \sum_iV_{ai}^2r_i
 =\frac14(r_1-r_2-r_3-r_4),
\end{equation}
and summing the absolute values over the four rows gives exactly $r_1-r_2-r_3-r_4$ in Eq.~\eqref{eq:wootters-average-after-mixing}.

If instead $r_1\leq r_2+r_3+r_4$, the four nonnegative numbers $r_i$ can be regarded as the lengths of the sides of a closed polygon in the complex plane. Thus one can choose phases $\theta_i$ such that
\begin{equation}
 \sum_i r_i \e^{2\ii\theta_i}=0.
\end{equation}
The factor of two in the phases is needed because Eq.~\eqref{eq:wootters-average-after-mixing} involves the squares of the matrix elements. Indeed, choosing the unitary matrix
\[
 V=H_4\,\diag\!\left(
 \e^{\ii\theta_1},\ldots,\e^{\ii\theta_4}\right)
\]
gives, for every row $a$,
\[
 \sum_i V_{ai}^2r_i
 =\frac14\sum_i r_i\e^{2\ii\theta_i}=0.
\]
Hence the average concurrence vanishes, saturating the lower bound also in this case. The two choices of phases establish Eq.~\eqref{eq:wootters-concurrence-new}.

Equation~\eqref{eq:EF-concurrence} follows from one further property of the same construction. For a pure two-qubit state, the Schmidt probabilities obey
\begin{equation}
 \lambda_1+\lambda_2=1,
 \qquad
 4\lambda_1\lambda_2=C(\psi)^2,
\end{equation}
so that
\begin{equation}
 \lambda_{1,2}
 =\frac{1\pm\sqrt{1-C(\psi)^2}}{2}.
 \label{eq:schmidt-from-concurrence}
\end{equation}
Therefore the pure-state entanglement entropy is a function only of the concurrence,
\begin{equation}
 E(\psi)=f[C(\psi)],
 \qquad
 f(C)=h_2\!\left(\frac{1+\sqrt{1-C^2}}{2}\right).
 \label{eq:pure-E-as-f-of-C}
\end{equation}
A direct differentiation shows that $f(C)$ is increasing and convex on $0\leq C\leq1$. Consequently, for every decomposition, Jensen's inequality gives
\begin{equation}
 \sum_i p_i E(\psi_i)
 =\sum_i p_i f(C_i)
 \geq f\!\left(\sum_i p_iC_i\right)
 \geq f[C(\rho)].
 \label{eq:EF-lower-bound-concurrence}
\end{equation}
The remaining part of Wootters' construction shows that a minimizing decomposition can be chosen so that every nonzero component has the same normalized concurrence $C(\rho)$. For that decomposition the two inequalities in Eq.~\eqref{eq:EF-lower-bound-concurrence} are saturated, which yields
\begin{equation}
 E_F(\rho)=f[C(\rho)],
\end{equation}
namely Eq.~\eqref{eq:EF-concurrence}. The equal-concurrence step is the genuinely special two-qubit ingredient; without it, a convex roof of a nonlinear function would not in general reduce to the same function of another convex roof. This step uses the equal-concurrence decomposition proved in Ref.~\cite{wootters1998}.

\subsection{A useful two-qubit family: $X$ states}
\index{X states}%
Many noisy two-qubit evolutions preserve the matrix structure
\begin{equation}
 \rho_X=
 \begin{pmatrix}
 \rho_{11}&0&0&\rho_{14}\\
 0&\rho_{22}&\rho_{23}&0\\
 0&\rho_{23}^*&\rho_{33}&0\\
 \rho_{14}^*&0&0&\rho_{44}
 \end{pmatrix}.
 \label{eq:X-state}
\end{equation}
For such states Wootters' formula reduces to
\begin{equation}
 C(\rho_X)=2\max\left\{0,
 \abs{\rho_{14}}-\sqrt{\rho_{22}\rho_{33}},
 \abs{\rho_{23}}-\sqrt{\rho_{11}\rho_{44}}
 \right\}.
 \label{eq:X-state-concurrence}
\end{equation}
This form will be useful when entanglement is followed under noisy two-qubit dynamics.

\subsection[Derivation of the concurrence for $X$ states]{Derivation of the concurrence for $X$ states}
\label{subsec:X-state-concurrence-optional}
We can obtain Eq.~\eqref{eq:X-state-concurrence} directly from Wootters' formula, without repeating the convex-roof optimization. In the computational basis, the spin-flip operator is
\[
 S=Y\otimes Y=
 \begin{pmatrix}
 0&0&0&-1\\
 0&0&1&0\\
 0&1&0&0\\
 -1&0&0&0
 \end{pmatrix}.
\]
Consequently, the spin-flipped density matrix defined in Eq.~\eqref{eq:mixed-spin-flip} is
\[
 \widetilde\rho_X=S\rho_X^*S=
 \begin{pmatrix}
 \rho_{44}&0&0&\rho_{14}\\
 0&\rho_{33}&\rho_{23}&0\\
 0&\rho_{23}^*&\rho_{22}&0\\
 \rho_{14}^*&0&0&\rho_{11}
 \end{pmatrix}.
\]
Introduce the nonnegative quantities
\[
 a=\sqrt{\rho_{11}\rho_{44}},\qquad
 b=\sqrt{\rho_{22}\rho_{33}},\qquad
 x=\abs{\rho_{14}},\qquad y=\abs{\rho_{23}}.
\]
The matrix \(\rho_X\widetilde\rho_X\) preserves the two-dimensional subspaces spanned by \(\{\ket{00},\ket{11}\}\) and \(\{\ket{01},\ket{10}\}\). Its restrictions to these subspaces are
\[
\begin{aligned}
 B_{14}&=
 \begin{pmatrix}
 a^2+x^2&2\rho_{11}\rho_{14}\\
 2\rho_{44}\rho_{14}^*&a^2+x^2
 \end{pmatrix},\\[6pt]
 B_{23}&=
 \begin{pmatrix}
 b^2+y^2&2\rho_{22}\rho_{23}\\
 2\rho_{33}\rho_{23}^*&b^2+y^2
 \end{pmatrix}.
\end{aligned}
\]
For the first block, the characteristic equation reads
\[
 \det(B_{14}-\lambda\mathbb I)
 =(a^2+x^2-\lambda)^2-4a^2x^2=0.
\]
Thus its eigenvalues are \((a+x)^2\) and \((a-x)^2\). The second block similarly gives \((b+y)^2\) and \((b-y)^2\).

Positivity of \(\rho_X\) implies \(x\leq a\) and \(y\leq b\), since its two principal \(2\times2\) blocks must have nonnegative determinants. The four nonnegative square roots entering Wootters' formula are therefore
\[
 \{a+x,\ a-x,\ b+y,\ b-y\}.
\]
They need not be listed in decreasing order; however, their sum is \(2(a+b)\), and the largest is \(r_1=\max\{a+x,b+y\}\). Hence
\[
\begin{aligned}
 C(\rho_X)
 &=\max\{0,\,2r_1-2(a+b)\}\\
 &=2\max\{0,\,x-b,\,y-a\},
\end{aligned}
\]
which is precisely Eq.~\eqref{eq:X-state-concurrence}. In particular, each coherence must overcome a threshold set by the populations of the \emph{other} two-dimensional subspace before it contributes to entanglement.

\section{Partial transpose and the PPT criterion}
\index{Partial transpose}\index{PPT criterion}%
\label{sec:mixed-ppt}

Concurrence gives a complete quantitative answer for two qubits, but it does not generalize to arbitrary dimensions through an equally simple formula. A different route starts from a linear operation on the density matrix.

Fix product bases $\{\ket{i}_A\}$ and $\{\ket{\mu}_B\}$. The partial transpose on subsystem $B$ is defined by
\begin{equation}
 \left(\ketbra{i}{j}\otimes\ketbra{\mu}{\nu}\right)^{T_B}
 =\ketbra{i}{j}\otimes\ketbra{\nu}{\mu}.
 \label{eq:partial-transpose-new}
\end{equation}
Equivalently, if
\begin{equation}
 \rho_{AB}=\sum_{i,j,\mu,\nu}
 \rho_{i\mu,j\nu}
 \ketbra{i}{j}\otimes\ketbra{\mu}{\nu},
\end{equation}
then
\begin{equation}
 \rho_{AB}^{T_B}=\sum_{i,j,\mu,\nu}
 \rho_{i\mu,j\nu}
 \ketbra{i}{j}\otimes\ketbra{\nu}{\mu}.
 \label{eq:partial-transpose-indices}
\end{equation}

Recall from Sec.~\ref{sec:transpose-positive-ch5} that ordinary transposition is a positive map: if $X\geq0$, then $X^{\mathsf T}\geq0$. It is not completely positive, and this is precisely why applying transposition to only one part of a bipartite state can reveal nonclassical correlations.

Suppose $\rho_{AB}$ is separable. Using Eq.~\eqref{eq:mixed-separable},
\begin{equation}
 \rho_{AB}^{T_B}
 =\sum_kp_k\,\rho_A^{(k)}\otimes
 \left[\rho_B^{(k)}\right]^{\mathsf T}.
 \label{eq:separable-partial-transpose}
\end{equation}
Every term on the right-hand side is positive and so is their convex sum. Therefore
\begin{equation}
 \rho_{AB}\ \text{separable}
 \quad\Longrightarrow\quad
 \rho_{AB}^{T_B}\geq0.
 \label{eq:ppt-necessary}
\end{equation}

\begin{definition}[PPT and NPT states]
A state is said to have \emph{positive partial transpose} (PPT) when
$\rho^{T_B}\geq0$. If $\rho^{T_B}$ has at least one negative eigenvalue, the state is called NPT.
\end{definition}

The implication in Eq.~\eqref{eq:ppt-necessary} shows immediately that every NPT state is entangled. The converse depends on the dimensions. Peres proved necessity~\cite{peres1996}; the Horodeckis established the low-dimensional equivalence~\cite{horodecki1996}.

\begin{theorem}[Peres--Horodecki criterion]
For bipartite systems of dimension $2\times2$ or $2\times3$,
\begin{equation}
 \rho\ \text{is separable}
 \quad\Longleftrightarrow\quad
 \rho^{T_B}\geq0.
 \label{eq:peres-horodecki}
\end{equation}
In higher dimensions, PPT entangled states exist.
\end{theorem}

The positivity test is independent of the local basis used to perform the matrix transposition. Under a local change of basis,
\begin{equation}
 \rho'=(U\otimes V)\rho(U^\dagger\otimes V^\dagger),
\end{equation}
we have
\begin{equation}
 (\rho')^{T_B}
 =(U\otimes V^*)\rho^{T_B}(U^\dagger\otimes V^{\mathsf T}),
 \label{eq:ppt-basis-change}
\end{equation}
which is a unitary similarity transformation and therefore preserves the spectrum.

\subsection[Why PPT is sufficient in $2\times2$ and $2\times3$]{Why PPT is sufficient in $2\times2$ and $2\times3$}
\index{PPT criterion!sufficiency in low dimensions}%
\label{sec:mixed-positive-maps-optional}

The difficult direction of the Peres--Horodecki theorem can be understood through positive maps. A linear map $\Lambda$ is positive if it sends every positive operator to a positive operator, but it need not be completely positive. Transposition is the standard example.

A fundamental separability criterion states that a bipartite state is separable if and only if
\begin{equation}
 (\idchan\otimes\Lambda)(\rho)\geq0
 \label{eq:positive-map-criterion}
\end{equation}
for every positive map $\Lambda$ acting on one subsystem. For a separable state,
\begin{equation}
 (\idchan\otimes\Lambda)(\rho)
 =\sum_kp_k\rho_A^{(k)}\otimes\Lambda(\rho_B^{(k)})\geq0.
\end{equation}
The converse is deeper and follows from the geometry of the cone of separable operators.

In the $2\times2$ and $2\times3$ cases, every positive map relevant to the criterion can be decomposed into completely positive pieces together with a completely positive map composed with transposition. Schematically,
\begin{equation}
 \Lambda=\Lambda_1+\Lambda_2\circ T,
 \label{eq:decomposable-positive-map}
\end{equation}
with $\Lambda_1$ and $\Lambda_2$ completely positive. If $\rho$ is PPT, then
\begin{equation}
 (\idchan\otimes\Lambda)(\rho)
 =(\idchan\otimes\Lambda_1)(\rho)
 +(\idchan\otimes\Lambda_2)(\rho^{T_B})\geq0.
\end{equation}
The positive-map criterion then implies that $\rho$ is separable. In higher dimensions indecomposable positive maps exist, and they can detect some entangled states whose partial transpose remains positive. This is why PPT ceases to be sufficient.

The decomposition theorem for positive maps is the non-elementary ingredient in this argument; we use it without proof.

\subsection{Geometry of the PPT set}
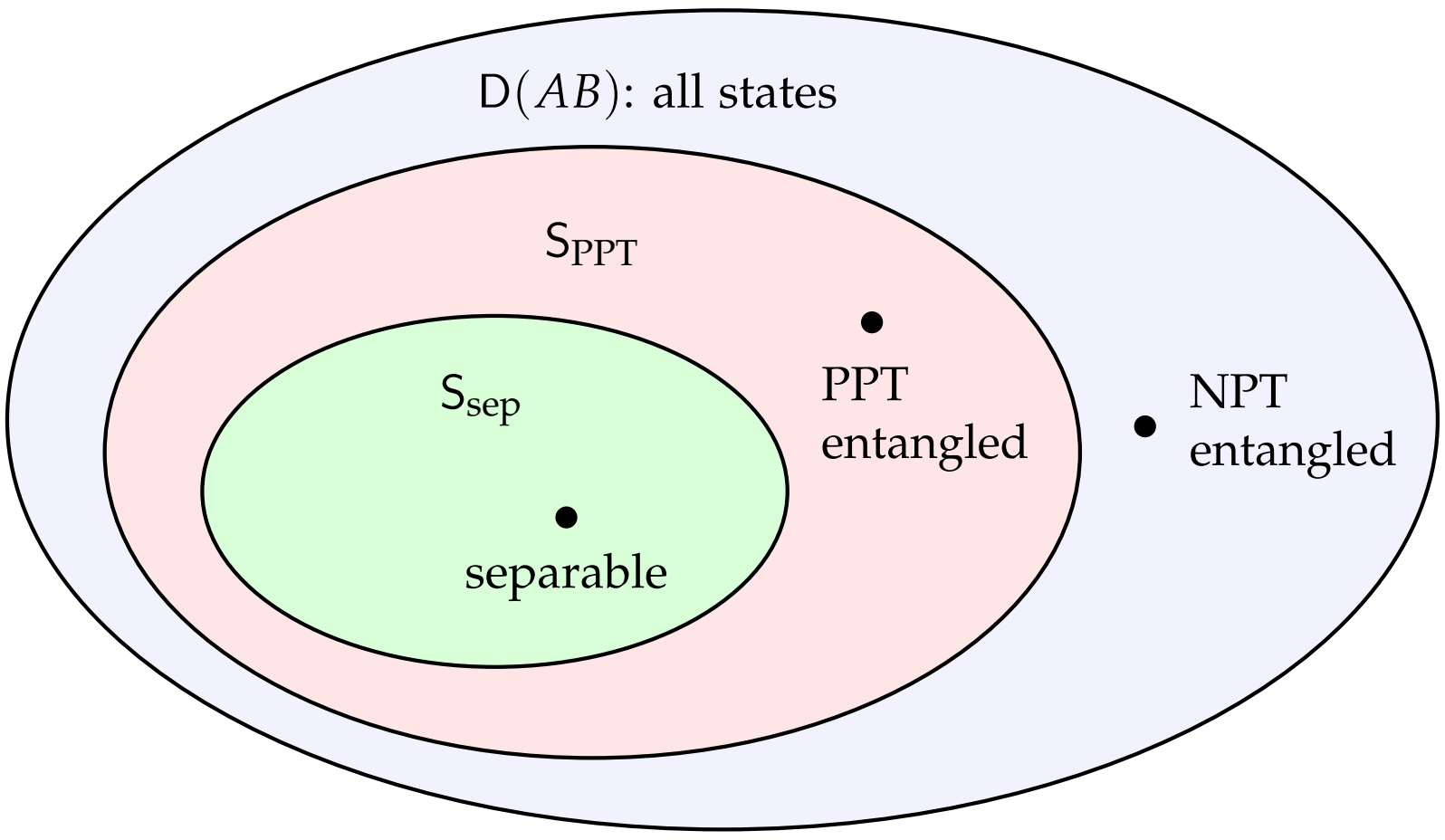
\begin{figure}[tb]
\centering
\begin{tikzpicture}[scale=0.95, every node/.style={font=\small}]
  \fill[blue!5, draw = black, thick] (0.5,0) ellipse (5.5 and 3.15);
  \node at (0,2.5) {$\mathsf D(AB)$: all states};

  \fill[red!10, draw = black, thick] (-0.5,-0.25) ellipse (3.75 and 2.35);
  \node at (-0.5,1.35) {$\mathsf S_{\mathrm{PPT}}$};

  \fill[Green!15, draw = black, thick] (-1.25,-0.55) ellipse (2.25 and 1.35);
  \node at (-1.35,0.15) {$\mathsf S_{\mathrm{sep}}$};

  \fill (3.75,-0.05) circle (2.4pt);
  \node[anchor=west,text width=1.5 cm] at (3.95,-0.05) {NPT\\entangled};

  \fill (1.65,0.75) circle (2.4pt);
  \node[anchor=north,text width=1.5 cm] at (2.05,0.55) {PPT\\entangled};

  \fill (-0.7,-0.75) circle (2.4pt);
  \node[anchor=north] at (-0.7,-0.88) {separable};
\end{tikzpicture}
\caption{Convex geometry of separability and partial transposition in dimensions that admit PPT entanglement. The PPT set contains both separable and PPT-entangled states. NPT states lie outside the PPT set and are necessarily entangled. In $2\times2$ and $2\times3$, the two inner sets coincide, so the intermediate PPT-entangled region is absent.}
\label{fig:ppt-geometry}
\end{figure}

Both the separable set and the PPT set are convex. For the latter, if $\rho$ and $\sigma$ are PPT, then
\begin{equation}
 [q\rho+(1-q)\sigma]^{T_B}
 =q\rho^{T_B}+(1-q)\sigma^{T_B}\geq0.
\end{equation}
In dimensions where PPT entangled states exist, the sets are nested as
\begin{equation}
 \mathsf S_{\mathrm{sep}}
 \subsetneq
 \mathsf S_{\mathrm{PPT}}
 \subsetneq
 \mathsf D(AB),
 \label{eq:ppt-nested-sets}
\end{equation}
where $\mathsf D(AB)$ denotes the full set of density operators. The states outside $\mathsf S_{\mathrm{PPT}}$ are NPT and hence certainly entangled. The region between the separable and PPT boundaries contains PPT entangled states (Fig.~\ref{fig:ppt-geometry}).

The PPT set is therefore an efficiently testable outer approximation to the separable set. In low dimensions the approximation is exact; in higher dimensions it is not.

\section{Negativity and logarithmic negativity}
\index{Negativity}\index{Logarithmic negativity}%
\label{sec:mixed-negativity}

The PPT test can be turned into a quantitative measure of how strongly the partial transpose fails to be positive. Recall the trace norm of Eq.~\eqref{eq:trace-norm-ch3}
\begin{equation}
 \norm{X}_1=\Tr\sqrt{X^\dagger X}.
\end{equation}
For a Hermitian operator it equals the sum of the absolute values of the eigenvalues.

\begin{definition}[Negativity and logarithmic negativity]
The \emph{negativity} is
\begin{equation}
 \boxed{
 \mathcal N(\rho)
 =\frac{\norm{\rho^{T_B}}_1-1}{2},
 }
 \label{eq:negativity-new}
\end{equation}
and the \emph{logarithmic negativity} is
\begin{equation}
 \boxed{
 E_{\mathcal N}(\rho)
 =\log\norm{\rho^{T_B}}_1
 =\log[1+2\mathcal N(\rho)].
 }
 \label{eq:log-negativity-new}
\end{equation}
\end{definition}

Because partial transposition preserves the trace,
\begin{equation}
 \Tr\rho^{T_B}=1.
\end{equation}
If the eigenvalues of $\rho^{T_B}$ are $\{\mu_j\}$, then
\begin{align}
 \norm{\rho^{T_B}}_1-1
 &=\sum_j\abs{\mu_j}-\sum_j\mu_j\\
 &=2\sum_{\mu_j<0}\abs{\mu_j}.
\end{align}
Therefore
\begin{equation}
 \boxed{
 \mathcal N(\rho)
 =\sum_{\mu_j<0}\abs{\mu_j}.
 }
 \label{eq:negativity-negative-eigs}
\end{equation}
The negativity is literally the total negative spectral weight generated by partial transposition.

Several properties follow immediately or with short arguments:
\begin{itemize}
 \item $\mathcal N(\rho)\geq0$, and $\mathcal N(\rho)=0$ exactly for PPT states. In $2\times2$ and $2\times3$ this is equivalent to separability; in higher dimensions it is not.
 \item $\mathcal N$ is invariant under local unitaries and is convex.
 \item Both $\mathcal N$ and $E_{\mathcal N}$ are nonincreasing on average under selective LOCC~\cite{vidalwerner2002,plenio2005}. The logarithmic negativity is not convex (see Sec.~\ref{sec:noisy-conditioned-entanglement}).
 \item The logarithmic negativity is additive on tensor products:
 \begin{equation}
 E_{\mathcal N}(\rho\otimes\sigma)
 =E_{\mathcal N}(\rho)+E_{\mathcal N}(\sigma),
 \label{eq:logneg-additive}
 \end{equation}
 because the trace norm is multiplicative on tensor products;
\end{itemize}

\space The negativity $\mathcal N$ contains the same spectral information, but is not additive in this way.

For a pure two-qubit state with Schmidt probabilities $\lambda_1,\lambda_2$, the partial transpose has eigenvalues
\begin{equation}
 \lambda_1,\qquad \lambda_2,\qquad
 +\sqrt{\lambda_1\lambda_2},\qquad
 -\sqrt{\lambda_1\lambda_2}.
 \label{eq:pure-pt-spectrum}
\end{equation}
Hence
\begin{equation}
 \mathcal N(\psi)=\sqrt{\lambda_1\lambda_2}
 =\frac{C(\psi)}{2}.
 \label{eq:pure-N-C-relation}
\end{equation}
This simple proportionality holds for every pure two-qubit state, but it does not extend to arbitrary mixed states.

\section{Worked example: two-qubit Werner states}
\index{Werner state}%
\label{sec:mixed-werner}

A useful one-parameter family is
\begin{equation}
 \rho_W(p)
 =p\proj{\Psi^-}+(1-p)\frac{\id}{4},
 \qquad 0\leq p\leq1,
 \label{eq:werner-new}
\end{equation}
where
\begin{equation}
 \ket{\Psi^-}=\frac{\ket{01}-\ket{10}}{\sqrt2}.
\end{equation}
At $p=0$ the state is maximally mixed; at $p=1$ it is a maximally entangled singlet. We use the singlet-mixture convention of the two-qubit Werner family~\cite{werner1989}, restricting attention to $0\leq p\leq1$ (positivity alone allows $-1/3\leq p\leq1$).

This family first gives a particularly sharp illustration of why local entropy fails for mixed states. Since both the singlet and the maximally mixed state have maximally mixed one-qubit marginals,
\begin{equation}
 \rho_{W,A}(p)=\rho_{W,B}(p)=\frac{\id}{2}
 \qquad\text{for every }p,
\end{equation}
so
\begin{equation}
 S[\rho_{W,A}(p)]=1
 \qquad\text{for every }p.
 \label{eq:werner-local-entropy}
\end{equation}
The reduced entropy is completely insensitive to the transition from separable to entangled states within the family.

In the computational basis,
\begin{equation}
 \rho_W(p)=\frac14
 \begin{pmatrix}
 1-p&0&0&0\\
 0&1+p&-2p&0\\
 0&-2p&1+p&0\\
 0&0&0&1-p
 \end{pmatrix}.
 \label{eq:werner-matrix}
\end{equation}
Partial transposition on $B$ gives
\begin{equation}
 \rho_W^{T_B}(p)=\frac14
 \begin{pmatrix}
 1-p&0&0&-2p\\
 0&1+p&0&0\\
 0&0&1+p&0\\
 -2p&0&0&1-p
 \end{pmatrix}.
 \label{eq:werner-PT-matrix}
\end{equation}
Its eigenvalues are
\begin{equation}
 \frac{1-3p}{4},
 \qquad
 \frac{1+p}{4}
 \quad\text{(three times)}.
 \label{eq:werner-PT-spectrum}
\end{equation}
Because this is a two-qubit state, the PPT criterion is both necessary and sufficient. Therefore
\begin{equation}
 \boxed{
 \rho_W(p)\ \text{is entangled}
 \quad\Longleftrightarrow\quad
 p>\frac13.
 }
 \label{eq:werner-threshold}
\end{equation}
The negativity follows immediately:
\begin{equation}
 \mathcal N[\rho_W(p)]
 =\max\left\{0,\frac{3p-1}{4}\right\},
 \label{eq:werner-negativity}
\end{equation}
and
\begin{equation}
 E_{\mathcal N}[\rho_W(p)]
 =\log\!\left[1+2\mathcal N(\rho_W)\right].
 \label{eq:werner-logneg}
\end{equation}

The same family is an $X$ state, so Eq.~\eqref{eq:X-state-concurrence} gives
\begin{equation}
 C[\rho_W(p)]
 =\max\left\{0,\frac{3p-1}{2}\right\}
 =2\mathcal N[\rho_W(p)].
 \label{eq:werner-concurrence}
\end{equation}
The equality $C=2\mathcal N$ is special to this family; it is not a general mixed-state identity. Substituting Eq.~\eqref{eq:werner-concurrence} into Eq.~\eqref{eq:EF-concurrence} gives the entanglement of formation.

Geometrically, increasing $p$ moves along a straight line in state space from the maximally mixed state to the singlet. The line exits the separable set at $p=1/3$. The reduced state of either qubit remains fixed throughout this motion, while the global entanglement measures change from zero to their maximal values.

\section{Entanglement witnesses for mixed states}
\index{Entanglement witness!mixed states}%
\label{sec:mixed-witnesses}
Recall from Sec.~\ref{sec:entanglement-witnesses-ch4} that an entanglement witness is a Hermitian operator that is nonnegative on every separable state and negative on at least one entangled state. In the mixed-state setting the defining inequalities
\begin{equation}
 \Tr(W\sigma)\geq0
 \quad\text{for every separable }\sigma,
 \qquad
 \Tr(W\rho)<0
 \label{eq:mixed-witness-reminder}
\end{equation}
already quantify over the full convex set of separable mixed states. The usefulness of witnesses in the mixed-state setting is that they can be tailored to a target family without requiring one to solve the separability problem for an arbitrary state.

A common construction starts from a pure reference state $\ket\psi$. Let $\lambda_{\max}$ be its largest Schmidt probability. The maximal squared overlap of $\ket\psi$ with a product state is $\lambda_{\max}$, so
\begin{equation}
 W_\psi=\lambda_{\max}\id-\proj{\psi}
 \label{eq:mixed-fidelity-witness}
\end{equation}
is nonnegative on every pure product state and therefore, by linearity, on every separable mixed state. For an arbitrary mixed state $\rho$,
\begin{equation}
 \Tr(W_\psi\rho)<0
 \quad\Longleftrightarrow\quad
 \bra\psi\rho\ket\psi>\lambda_{\max}.
 \label{eq:mixed-fidelity-witness-condition}
\end{equation}
Thus a sufficiently large overlap $\bra\psi\rho\ket\psi$ with the pure entangled target certifies that the measured mixed state is itself entangled. For a pure target we use the fidelity convention $F(\rho,\proj\psi)=\bra\psi\rho\ket\psi$, consistent with the squared overlap for two pure states in Sec.~\ref{sec:helstrom-pure-ch3}.

For the Werner family in Eq.~\eqref{eq:werner-new}, choose the singlet witness
\begin{equation}
 W_{\Psi^-}=\frac12\id-\proj{\Psi^-}.
 \label{eq:werner-witness}
\end{equation}
Since a Bell state has Schmidt probabilities $1/2,1/2$, Eq.~\eqref{eq:mixed-fidelity-witness} applies with $\lambda_{\max}=1/2$. Directly,
\begin{equation}
 \Tr[W_{\Psi^-}\rho_W(p)]
 =\frac{1-3p}{4}.
 \label{eq:werner-witness-value}
\end{equation}
The witness is negative exactly for $p>1/3$, so for this one-parameter two-qubit family it detects the entire entangled region found independently from PPT, negativity, and concurrence. This exact agreement is a property of the chosen family and witness, not of witnesses in general.

Partial transposition also gives a direct way of constructing a witness for any NPT state. Suppose
\begin{equation}
 \rho^{T_B}\ket v=\mu_-\ket v,
 \qquad \mu_-<0.
\end{equation}
Define
\begin{equation}
 W_v=(\proj{v})^{T_B}.
 \label{eq:ppt-generated-witness}
\end{equation}
The partial-transpose map is self-adjoint with respect to the Hilbert--Schmidt inner product. For arbitrary operators $A$ and $B$, this means
\[
 \Tr(A^\dagger B^{T_B})
 =\Tr\!\left[(A^{T_B})^\dagger B\right].
\]
This identity allows us to move the partial transpose from the witness to the state inside the trace.
For every separable state $\sigma$, the PPT condition gives $\sigma^{T_B}\geq0$, and therefore
\begin{equation}
 \Tr(W_v\sigma)
 =\Tr(\proj{v}\,\sigma^{T_B})
 =\bra v\sigma^{T_B}\ket v
 \geq0.
\end{equation}
On the target state, instead,
\begin{equation}
 \Tr(W_v\rho)
 =\bra v\rho^{T_B}\ket v
 =\mu_-<0.
\end{equation}
Hence an eigenvector of the partial transpose associated with a negative eigenvalue determines a witness automatically.

This construction detects NPT entanglement and therefore does not help for PPT entangled states, whose partial transpose has no negative eigenvalues. Nevertheless, the separable set is closed and convex, so every finite-dimensional entangled state, including every PPT entangled state, admits some separating witness. In higher dimensions this gives witnesses a role that is genuinely different from negativity: suitably chosen witnesses can certify entanglement inside the PPT set, where every partial-transpose-based negativity measure vanishes.

\section{Entanglement cost, distillation, and bound entanglement}
\index{Entanglement cost}\index{Distillable entanglement}\index{Bound entanglement}%
\label{sec:mixed-bound-entanglement}

The entanglement of formation answers a convex-roof question about pure-state decompositions of a single density operator. A different pair of quantities is obtained by considering asymptotic LOCC conversion rates.

The \emph{entanglement cost} $E_C(\rho)$ is the minimum asymptotic number of Bell pairs per copy required to prepare many copies of $\rho$ by LOCC. The preparation error is required to tend to zero in trace distance as the number of copies increases, as in the pure-state dilution of Sec.~\ref{subsec:concentration-dilution}. The \emph{distillable entanglement} $E_D(\rho)$ is the maximum asymptotic number of Bell pairs per copy that can be extracted from many copies of $\rho$ by LOCC. The distillation error is likewise required to vanish.

The additivity of logarithmic negativity and its monotonicity under LOCC give the upper bound $E_D(\rho)\leq E_{\mathcal N}(\rho)=\log\norm{\rho^{T_B}}_1$, with the asymptotic approximation accounted for in the proof of Vidal and Werner~\cite{vidalwerner2002}.

For bipartite pure states these two rates coincide with the entropy of entanglement. For mixed states they generally differ:
\begin{equation}
 E_D(\rho)\leq E_C(\rho).
 \label{eq:ED-EC}
\end{equation}
The entanglement cost is related to the entanglement of formation by the regularization
\begin{equation}
 E_C(\rho)
 =\lim_{n\to\infty}
 \frac1n E_F(\rho^{\otimes n}).
 \label{eq:EC-regularized-EF}
\end{equation}
Preparing $n$ copies does not require preparing each copy separately: collective preparation protocols may exploit decompositions of $\rho^{\otimes n}$ that are more economical than products of optimal single-copy decompositions. Indeed, the convex-roof definition implies
\[
 E_F(\rho^{\otimes n})\leq nE_F(\rho).
\]
The equality in Eq.~\eqref{eq:EC-regularized-EF} is a theorem due to Hayden, Horodecki, and Terhal~\cite{hayden2001}. Thus the entanglement of formation for a single copy need not equal the asymptotic cost per copy.

\begin{definition}[Bound entanglement]
An entangled state is called \emph{bound entangled} when
\begin{equation}
 E_D(\rho)=0.
\end{equation}
Such a state contains entanglement but no Bell pairs can be distilled from it at a nonzero asymptotic rate by standard bipartite LOCC.
\end{definition}

PPT entangled states provide the canonical examples. The reason is closely tied to the stability of the PPT property under LOCC. Consider one local Kraus branch,
\begin{equation}
 \rho\longmapsto
 (A\otimes B)\rho(A^\dagger\otimes B^\dagger).
\end{equation}
After partial transposition on $B$,
\begin{equation}
 \rho^{T_B}\longmapsto
 (A\otimes B^*)\rho^{T_B}(A^\dagger\otimes B^{\mathsf T}).
 \label{eq:PPT-preserved-local}
\end{equation}
If $\rho^{T_B}\geq0$, the transformed operator is also positive. Convex sums of such branches remain PPT, and tensor powers of a PPT state are PPT as well. Consequently LOCC cannot turn a PPT input into an NPT output.

A Bell pair is NPT. Therefore a PPT state cannot be distilled into Bell pairs by LOCC. In dimensions larger than $2\times3$, where PPT entangled states exist, one consequently finds entangled states with
\begin{equation}
 E_D=0.
\end{equation}
These states lie in the region between $\mathsf S_{\mathrm{sep}}$ and $\mathsf S_{\mathrm{PPT}}$ in Fig.~\ref{fig:ppt-geometry}.

The upper bound from logarithmic negativity gives the same conclusion quantitatively. Every PPT state has
\begin{equation}
 \mathcal N=E_{\mathcal N}=0,
\end{equation}
so $0\leq E_D(\rho)\leq E_{\mathcal N}(\rho)=0$. This also shows why negativity cannot detect PPT entangled states: it vanishes throughout the PPT set, whether or not the state is separable.

Being PPT is sufficient for an entangled state to be bound entangled. The existence of \emph{NPT bound entangled states} has been a longstanding open problem in quantum information theory~\cite{horodecki2022open}. A recent preprint by Faisal reports a construction of such states in every local dimension $d\geq3$~\cite{faisal2026npt}.

\section{Conclusions}
For pure bipartite states, entanglement is encoded directly in the Schmidt spectrum. For mixed states, no single construction plays the same universal role. The reduced-state entropy can remain large even for a separable state, and different pure-state ensembles of the same density operator can contain very different amounts of pure-state entanglement.

Convex-roof constructions resolve the ensemble ambiguity by minimizing over all decompositions. The entanglement of formation is obtained from the pure-state entanglement entropy, while two-qubit concurrence extends the determinant criterion for pure-state separability and permits an exact evaluation of this optimization. Partial transposition provides a complementary spectral test: it is complete for $2\times2$ and $2\times3$ systems, while in higher dimensions the PPT set strictly contains the separable set. Negativity and logarithmic negativity quantify the NPT part of entanglement but necessarily vanish on PPT entangled states. Entanglement witnesses remain valid for mixed states: an eigenvector of the partial transpose associated with a negative eigenvalue gives a witness for any NPT state, while more general witnesses can also detect entanglement inside the PPT set.

The distinction between entanglement cost and distillable entanglement shows that mixed-state entanglement is generally irreversible. The cost is determined by the regularized entanglement of formation, while logarithmic negativity provides a computable upper bound on the amount that can be distilled. In particular, PPT entangled states have zero distillable entanglement. In the next chapter these measures will be used dynamically, allowing us to distinguish the decay of local coherence from the decay, and possible finite-time disappearance, of two-qubit entanglement.

\chapterguide{
\item Explain why $S(\rho_A)$ is an entanglement measure for a bipartite pure state but not for a mixed global state.
\item Understand the convex-roof construction and the definitions of entanglement of formation and mixed-state concurrence.
\item Relate pure-state concurrence to the coefficient-matrix determinant and use Wootters' formula for two-qubit mixed states.
\item Apply the PPT criterion, negativity, and logarithmic negativity, keeping their dimensional limitations explicit.
\item Use entanglement witnesses as mixed-state certification tools and relate an NPT witness to an eigenvector of the partial transpose associated with a negative eigenvalue.
\item Distinguish entanglement of formation, entanglement cost, distillable entanglement, and bound entanglement.
}{
\item \par Construct two two-qubit density operators with the same marginal $\rho_A=\id/2$ and different entanglement. What does this show about the use of $S(\rho_A)$ as a mixed-state entanglement measure?
\item Why does $\rho^{T_B}\ngeq0$ prove entanglement, while $\rho^{T_B}\geq0$ does not prove separability in arbitrary dimensions?
\item Why must every PPT entangled state have zero negativity and zero distillable entanglement?
\item How does an eigenvector of $\rho^{T_B}$ associated with a negative eigenvalue generate an entanglement witness, and why does this construction fail for PPT entangled states?
}{
\item \textbf{Pure-state relations.} For $\ket\psi=\sqrt{q}\ket{00}+\sqrt{1-q}\ket{11}$, calculate $C(\psi)$, $\mathcal N(\psi)$, and $E_F(\psi)$, and verify $C=2\mathcal N$.
\item \par \textbf{Bell-diagonal noise.} Consider $\rho=p\proj{\Phi^+}+(1-p)\proj{\Phi^-}$. Compute the partial-transpose spectrum, concurrence, negativity and entanglement of formation as functions of $p$. At which $p$ is the state separable? Compare with the Werner family.
\item \par \textbf{PPT under local processing.} Starting from Eq.~\eqref{eq:PPT-preserved-local}, extend the argument to a sum of unnormalized product-Kraus branches, and then to a sequence of local operations with classical communication. Explain why postselection on a branch of nonzero probability does not change the conclusion.
}

\chapter[Noisy Dynamics of Entanglement]{Noisy Dynamics of Entanglement}
\label{chap:noisy-entanglement}

\section{Introduction}
Entanglement is a property of the joint state of a composite system, and it is therefore sensitive to any process that changes the correlations between its subsystems. In an open system these changes can arise from phase randomization, population relaxation, isotropic mixing, or from correlations induced by a common environment. The same formal descriptions developed for open-system dynamics---quantum channels, Lindblad generators, and stochastic unravelings---can all be used to follow the fate of entanglement~\cite{Aolita_2015}.

For two qubits, the problem is particularly transparent because several mixed-state entanglement measures are explicitly computable. Concurrence will be used most often below, with negativity as a complementary check in selected examples. The main question is not simply whether off-diagonal density-matrix elements decay. Entanglement depends on the whole density operator, and a state can become separable while some coherences are still nonzero.

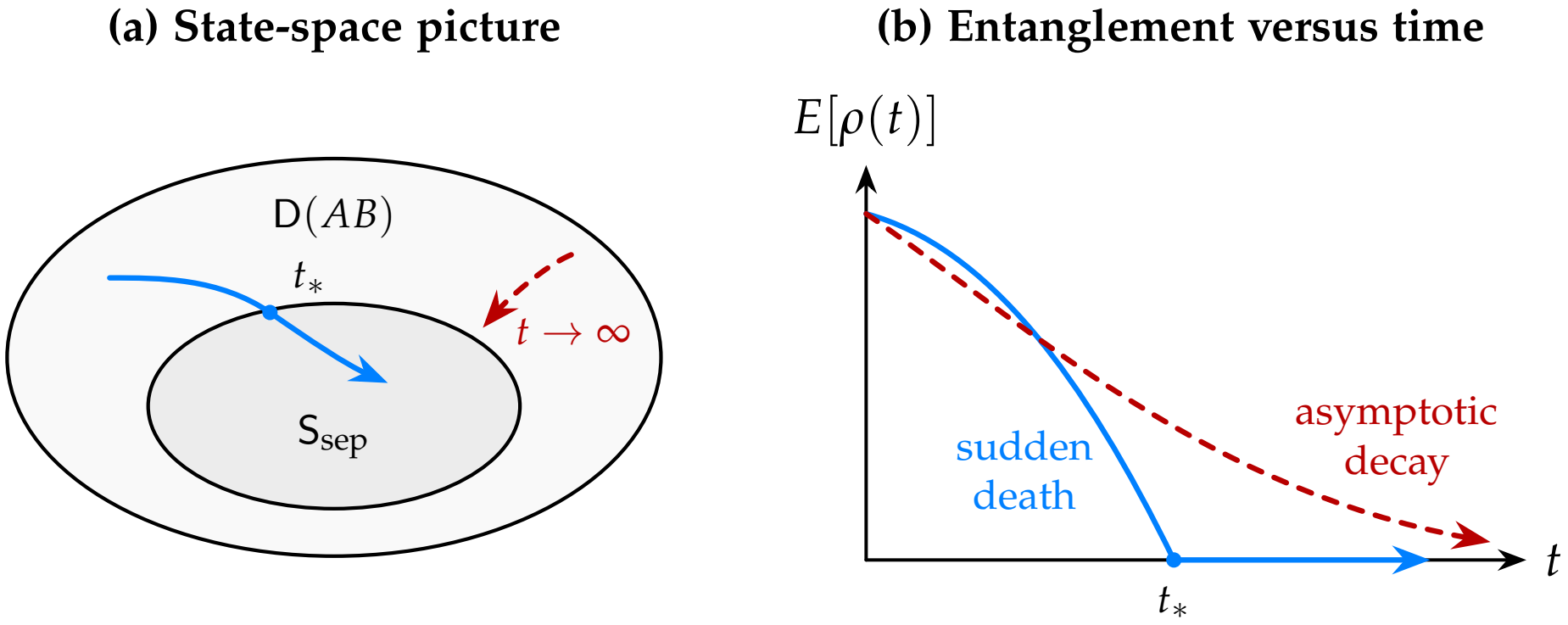
\begin{figure}[tb]
\centering
\begin{tikzpicture}[x=1cm,y=1cm]
\tikzset{
 deathtraj/.style={RoyalBlue,very thick,-Stealth},
 asymtraj/.style={BrickRed,very thick,dashed,-Stealth}
}
\node[qpaneltitle] at (3.0,4.75) {(a) State-space picture};
\draw[thick,fill=gray!5] (3.0,2.20) ellipse (2.55 and 1.55);
\node[qlabel] at (3.0,3.3) {$\mathsf D(AB)$};
\draw[thick,fill=gray!15] (3.0,1.82) ellipse (1.45 and 0.80);
\node[qlabel] at (3.0,1.58) {$\mathsf S_{\mathrm{sep}}$};
\draw[deathtraj] (1.25,2.82) .. controls (1.65,2.82) and (2.10,2.82) .. (2.50,2.55)
                  .. controls (2.80,2.34) and (3.10,2.14) .. (3.42,2.00);
\fill[RoyalBlue] (2.50,2.55) circle (1.7pt);
\node[qlabel,anchor=south west] at (2.54,2.56) {$t_*$};
\draw[asymtraj] (4.85,3.0) .. controls (4.65,2.92) and (4.35,2.65) .. (4.16,2.43);
\node[qlabel,BrickRed,anchor=west] at (4.28,2.4) {$t\to\infty$};

\node[qpaneltitle] at (9.60,4.75) {(b) Entanglement versus time};
\draw[qarr] (7.15,0.62) -- (12.30,0.62) node[right] {$t$};
\draw[qarr] (7.15,0.62) -- (7.15,3.70) node[above] {$E[\rho(t)]$};
\fill[RoyalBlue] (9.55,0.62) circle (1.7pt);
\node[qlabel,anchor=north] at (9.55,0.55) {$t_*$};
\draw[RoyalBlue,very thick] (7.15,3.32) .. controls (8.10,3.06) and (8.85,2.05) .. (9.55,0.62);
\draw[deathtraj] (9.55,0.62) -- (11.55,0.62);
\draw[asymtraj] (7.15,3.32) .. controls (8.35,2.50) and (9.75,1.18) .. (12.02,0.76);
\node[qlabel,RoyalBlue,anchor=west, text width=1.5 cm] at (7.5,1.32) {sudden death};
\node[qlabel,BrickRed,anchor=west,text width=2 cm] at (10.15,1.55) {asymptotic decay};
\end{tikzpicture}
\caption{Two ways in which an initially entangled state may approach the separable set. In the solid blue case, the state-space trajectory crosses the boundary of $\mathsf S_{\mathrm{sep}}$ at a finite time $t_*$, and the entanglement measure becomes exactly zero. In the dashed red case, the trajectory approaches the separable boundary only asymptotically, so the entanglement remains nonzero at every finite time. The line styles and colors match between the geometric picture and the corresponding time traces.}
\label{fig:noisy-sudden-death-geometry}
\end{figure}

A characteristic phenomenon is \emph{entanglement sudden death}: an initially entangled state reaches the separable set at a finite time even though the density matrix changes smoothly. For the irreversible local noise examples considered in the main part of this chapter, we use the term in the strong sense that, if $E$ is a faithful entanglement monotone for the state family under consideration, there exists a finite $t_*$ such that
\begin{equation}
 E[\rho(t)]>0\quad (0\leq t<t_*),
 \qquad
 E[\rho(t)]=0\quad (t\geq t_*).
 \label{eq:esd-definition}
\end{equation}
This is different from declaring entanglement experimentally undetectable below some finite sensitivity threshold. More general non-Markovian dynamics may reach the separable set at a finite time and later leave it; in that case we will distinguish finite-time loss followed by a revival from the irreversible sudden death defined in Eq.~\eqref{eq:esd-definition}. Figure~\ref{fig:noisy-sudden-death-geometry} shows the distinction between irreversible sudden death and asymptotic decay.

The examples below compare one-sided and two-sided noise, channel and master-equation descriptions, gradual decay and finite-time disentanglement, and independent versus correlated environments. They also separate the entanglement of an unconditional mixed state from averages over conditioned trajectories.

\section{Local noise: from Lindblad generators to channels}
\index{Local noise}\index{CP divisibility}%
\label{sec:noisy-ent-local}

Suppose that the two subsystems do not interact with each other and are coupled to independent environments. A Markovian generator then has the form
\begin{equation}
 \mathcal L
 =\mathcal L_A\otimes\idchan_B
 +\idchan_A\otimes\mathcal L_B.
 \label{eq:local-liouvillian-sum}
\end{equation}
The two terms act on different tensor factors and commute as superoperators. Therefore
\begin{align}
 \e^{t\mathcal L}
 &=\e^{t(\mathcal L_A\otimes\idchan_B)}
   \e^{t(\idchan_A\otimes\mathcal L_B)}
 \nonumber\\
 &=\Phi_t^{(A)}\otimes\Phi_t^{(B)},
 \label{eq:local-semigroup-factorization}
\end{align}
where $\Phi_t^{(A)}=\e^{t\mathcal L_A}$ and $\Phi_t^{(B)}=\e^{t\mathcal L_B}$ are the corresponding one-qubit channels. Thus the channel and master-equation pictures are two descriptions of the same local Markovian evolution.

For an initial state $\rho_{AB}(0)$,
\begin{equation}
 \rho_{AB}(t)
 =\bigl(\Phi_t^{(A)}\otimes\Phi_t^{(B)}\bigr)
 \rho_{AB}(0).
 \label{eq:local-product-channel}
\end{equation}
The fact that the channel is local already imposes a general constraint on entanglement, independently of the particular noise model. If the initial state is separable,
\[
 \rho_{\mathrm{sep}}=\sum_k p_k\rho_A^{(k)}\otimes\rho_B^{(k)},
\]
then independent local channels give
\[
 (\Phi_A\otimes\Phi_B)(\rho_{\mathrm{sep}})
 =\sum_k p_k\Phi_A(\rho_A^{(k)})\otimes
                    \Phi_B(\rho_B^{(k)}).
\]
The output is again a convex mixture of product states and therefore remains separable. More generally, a product of local channels is an LOCC operation, so for any entanglement monotone $E$,
\[
 E\!\left[(\Phi_A\otimes\Phi_B)(\rho_{AB})\right]
 \leq E(\rho_{AB}).
\]
In particular, local noise cannot increase entanglement relative to its initial value.

To compare entanglement at \emph{two arbitrary times}, we need to know whether the evolution between those times is also a local channel. A family $\{\Phi_t\}_{t\geq0}$ is called \emph{CP divisible} if, for all $t_2\geq t_1\geq0$, a completely positive trace-preserving map $\mathcal V_{t_2,t_1}$ exists such that
\begin{equation}
 \Phi_{t_2}=\mathcal V_{t_2,t_1}\circ\Phi_{t_1}.
 \label{eq:noisy-cp-divisibility}
\end{equation}
For independent local CP-divisible evolutions, the intermediate map factorizes as $\mathcal V^{(A)}_{t_2,t_1}\otimes\mathcal V^{(B)}_{t_2,t_1}$. Consequently,
\[
 \begin{aligned}
 \rho_{AB}(t_2)
 &=\bigl(\mathcal V^{(A)}_{t_2,t_1}\otimes
           \mathcal V^{(B)}_{t_2,t_1}\bigr)\rho_{AB}(t_1),\\
 E[\rho_{AB}(t_2)]&\leq E[\rho_{AB}(t_1)].
 \end{aligned}
\]
This is why entanglement is nonincreasing \emph{throughout} an independent local CP-divisible evolution. A time-independent Lindblad semigroup has this property, since $\mathcal V_{t_2,t_1}=\Phi_{t_2-t_1}$.

Even without CP divisibility, if the map from the initial time to every later time remains a product of local quantum channels, entanglement cannot exceed its initial value. However, the map connecting two intermediate times need not be CPTP, and the argument for monotonic decay no longer applies: a revival is possible, though not guaranteed.

Recall from Eq.~\eqref{eq:X-state} the family of two-qubit \emph{$X$ states}, whose only potentially nonzero entries in the computational basis lie on the main diagonal and anti-diagonal. Bell states have $X$ form, as do many mixtures of Bell states with computational-basis populations, and broad classes of local dephasing and amplitude-damping evolutions preserve the form. To keep the formulas below compact, set $a=\rho_{11}$, $b=\rho_{22}$, $c=\rho_{33}$, $d=\rho_{44}$, $w=\rho_{14}$, and $z=\rho_{23}$. We then write
\begin{equation}
 \rho_X=
 \begin{pmatrix}
 a&0&0&w\\
 0&b&z&0\\
 0&z^*&c&0\\
 w^*&0&0&d
 \end{pmatrix},
 \qquad a+b+c+d=1,
 \label{eq:noisy-X-state}
\end{equation}
for which the concurrence is
\begin{equation}
 C(\rho_X)
 =2\max\left\{
 0,
 |w|-\sqrt{bc},
 |z|-\sqrt{ad}
 \right\}.
 \label{eq:noisy-X-concurrence}
\end{equation}
The two positive candidates in Eq.~\eqref{eq:noisy-X-concurrence} display explicitly the competition between anti-diagonal coherences and populations generated by the noise.

\section{Pure dephasing of a Bell pair}
\index{Dephasing!entanglement decay}%
\label{sec:noisy-dephasing}

Consider
\begin{equation}
 \ket{\Phi^+}=\frac{\ket{00}+\ket{11}}{\sqrt2},
 \qquad
 \rho_{\Phi^+}(0)=\proj{\Phi^+}.
 \label{eq:noisy-phi-plus}
\end{equation}
For one qubit, Markovian pure dephasing with rate $\gamma_\phi$ is generated by
\begin{equation}
 \dot\rho
 =\frac{\gamma_\phi}{2}(Z\rho Z-\rho),
 \label{eq:noisy-single-dephasing-ME}
\end{equation}
and multiplies an off-diagonal element by
\begin{equation}
 \eta(t)=\e^{-\gamma_\phi t}.
 \label{eq:noisy-dephasing-factor}
\end{equation}
Equivalently, the finite-time channel can be written as
\begin{equation}
 \Phi_t^{(\phi)}(\rho)
 =\frac{1+\eta(t)}{2}\rho
 +\frac{1-\eta(t)}{2}Z\rho Z.
 \label{eq:noisy-dephasing-channel}
\end{equation}

\subsection{Dephasing on one qubit}
Let the environment act only on qubit $A$. Using either Eq.~\eqref{eq:noisy-dephasing-channel} or the master equation
\begin{equation}
 \dot\rho_{AB}
 =\frac{\gamma_{\phi,A}}{2}
 \left(Z_A\rho_{AB}Z_A-\rho_{AB}\right),
 \label{eq:noisy-one-side-dephasing-ME}
\end{equation}
with $Z_A=Z\otimes\id$, one obtains
\begin{equation}
 \rho_{AB}(t)
 =\frac12
 \begin{pmatrix}
 1&0&0&\eta_A(t)\\
 0&0&0&0\\
 0&0&0&0\\
 \eta_A(t)&0&0&1
 \end{pmatrix}.
 \label{eq:noisy-one-side-dephased-bell}
\end{equation}
Only the coherence between $\ket{00}$ and $\ket{11}$ changes. The matrix in Eq.~\eqref{eq:noisy-one-side-dephased-bell} is an $X$ state: its only nonzero off-diagonal entries lie on the anti-diagonal. Equation~\eqref{eq:noisy-X-concurrence} therefore gives
\begin{equation}
 C(t)=\eta_A(t)=\e^{-\gamma_{\phi,A}t},
 \qquad
 \mathcal N(t)=\frac12\eta_A(t).
 \label{eq:noisy-one-side-dephasing-ent}
\end{equation}
The state remains entangled at every finite time.

\subsection{Independent dephasing on both qubits}
With independent dephasing on $A$ and $B$,
\begin{equation}
 \dot\rho_{AB}
 =\sum_{j=A,B}\frac{\gamma_{\phi,j}}{2}
 \left(Z_j\rho_{AB}Z_j-\rho_{AB}\right),
 \label{eq:noisy-two-side-dephasing-ME}
\end{equation}
the matrix element $\ketbra{00}{11}$ is affected by both generators. Therefore
\begin{equation}
 \rho_{AB}(t)
 =\frac12
 \begin{pmatrix}
 1&0&0&\eta_A(t)\eta_B(t)\\
 0&0&0&0\\
 0&0&0&0\\
 \eta_A(t)\eta_B(t)&0&0&1
 \end{pmatrix},
 \label{eq:noisy-two-side-dephased-bell}
\end{equation}
and
\begin{equation}
 C(t)=\eta_A(t)\eta_B(t),
 \qquad
 \mathcal N(t)=\frac12\eta_A(t)\eta_B(t).
 \label{eq:noisy-two-side-dephasing-ent}
\end{equation}
For equal rates,
\begin{equation}
 C(t)=\e^{-2\gamma_\phi t}.
 \label{eq:noisy-two-side-dephasing-equal}
\end{equation}
Again there is no finite-time disentanglement. Dephasing suppresses the only relevant coherence but does not populate the $\ket{01}$ and $\ket{10}$ sectors, so the competing term $\sqrt{bc}$ in Eq.~\eqref{eq:noisy-X-concurrence} remains zero.

The conclusion is specific to this Bell-state trajectory. For a generic $X$ state, pure dephasing leaves the populations $a,b,c,d$ fixed while the anti-diagonal coherences decay. If, for example, only $w$ is relevant and two equal dephasing channels give $w(t)=w(0)\e^{-2\gamma_\phi t}$, then
\begin{equation}
 C(t)=2\max\left\{0,
 |w(0)|\e^{-2\gamma_\phi t}-\sqrt{bc}
 \right\}.
 \label{eq:noisy-generic-X-dephasing-C}
\end{equation}
Whenever $bc>0$ and the state is initially entangled through the $w$ branch, the threshold
\begin{equation}
 |w(0)|\e^{-2\gamma_\phi t_*}=\sqrt{bc}
 \label{eq:noisy-generic-X-dephasing-threshold}
\end{equation}
is reached at a finite time.

A concrete example is
\begin{equation}
 \rho_p(0)
 =p\proj{\Phi^+}
 +\frac{1-p}{2}
 \left(\proj{01}+\proj{10}\right),
 \qquad \frac12<p<1.
 \label{eq:noisy-mixed-dephasing-example}
\end{equation}
In the computational basis,
\begin{equation}
 \rho_p(0)
 =\frac12
 \begin{pmatrix}
 p&0&0&p\\
 0&1-p&0&0\\
 0&0&1-p&0\\
 p&0&0&p
 \end{pmatrix}.
\end{equation}
Its initial concurrence is $C(0)=2p-1>0$. Under equal independent dephasing on the two qubits, the populations stay fixed while the Bell coherence acquires the factor $\e^{-2\gamma_\phi t}$, so
\begin{equation}
 C_p(t)
 =\max\left\{0,
 p \e^{-2\gamma_\phi t}-(1-p)
 \right\}.
 \label{eq:noisy-mixed-dephasing-example-C}
\end{equation}
The state therefore becomes separable at
\begin{equation}
 t_*
 =\frac{1}{2\gamma_\phi}
 \ln\left(\frac{p}{1-p}\right),
 \label{eq:noisy-mixed-dephasing-example-tstar}
\end{equation}
while the coherence $|\rho_{14}(t_*)|=(1-p)/2$ is still nonzero. For instance, $p=3/4$ gives $t_*=(\ln3)/(2\gamma_\phi)$. Pure dephasing can therefore produce sudden death for a mixed initial state even though it does not do so for $\ket{\Phi^+}$. The difference is the position and direction of the state-space trajectory relative to the separable boundary, as illustrated in Fig.~\ref{fig:noisy-sudden-death-geometry}.

\section{Depolarizing noise: crossing the separable boundary}
\index{Depolarizing channel}\index{Werner state!local unitary equivalence}%
\label{sec:noisy-depolarizing}

A depolarizing channel contracts a qubit state toward the maximally mixed state,
\begin{equation}
 \Echan_q^{(\mathrm{dep})}(\rho)
 =q\rho+(1-q)\frac{\id}{2},
 \qquad 0\leq q\leq1.
 \label{eq:noisy-depolarizing-channel}
\end{equation}
For a bipartite operator, linearity gives a useful form of the corresponding one-sided map:
\begin{equation}
 (\Echan_q^{(\mathrm{dep})}\otimes\idchan)(\rho_{AB})
 =q\rho_{AB}
 +(1-q)\frac{\id_A}{2}\otimes\Tr_A\rho_{AB}.
 \label{eq:noisy-depolarizing-bipartite-action}
\end{equation}
Indeed, the second term replaces subsystem $A$ by the maximally mixed state while leaving the reduced state of $B$ unchanged.

For $\rho_{AB}=\proj{\Phi^+}$, the reduced state is $\Tr_A\proj{\Phi^+}=\id_B/2$. Equation~\eqref{eq:noisy-depolarizing-bipartite-action} therefore gives
\begin{equation}
 (\Echan_q^{(\mathrm{dep})}\otimes\idchan)
 (\proj{\Phi^+})
 =q\proj{\Phi^+}+(1-q)\frac{\id_{AB}}{4}.
 \label{eq:noisy-one-side-depolarized-bell}
\end{equation}
This is locally unitarily equivalent to the Werner state in Eq.~\eqref{eq:werner-new}, with $p=q$, since $\id\otimes Y$ maps $\ket{\Phi^+}$ to the singlet up to phase. In the computational basis this state is
\begin{equation}
 \rho_q
 =\frac14
 \begin{pmatrix}
 1+q&0&0&2q\\
 0&1-q&0&0\\
 0&0&1-q&0\\
 2q&0&0&1+q
 \end{pmatrix},
 \label{eq:noisy-one-side-depolarized-bell-matrix}
\end{equation}
so it remains in the $X$ family. Substituting
\begin{equation}
 w=\frac q2,
 \qquad
 b=c=\frac{1-q}{4}
\end{equation}
into Eq.~\eqref{eq:noisy-X-concurrence} gives
\begin{align}
 C(q)
 &=2\max\left\{0,
 \frac q2-\frac{1-q}{4}
 \right\}
 \nonumber\\
 &=\max\left\{0,\frac{3q-1}{2}\right\}.
 \label{eq:noisy-one-side-depolarizing-C}
\end{align}
The same threshold follows from the partial transpose. The four eigenvalues of $\rho_q^{T_B}$ are
\begin{equation}
 \frac{1+q}{4},\quad
 \frac{1+q}{4},\quad
 \frac{1+q}{4},\quad
 \frac{1-3q}{4},
 \label{eq:noisy-one-side-depolarizing-PT-eigs}
\end{equation}
so
\begin{equation}
 \mathcal N(q)
 =\max\left\{0,\frac{3q-1}{4}\right\}.
 \label{eq:noisy-one-side-depolarizing-N}
\end{equation}
Both concurrence and negativity therefore vanish at $q=1/3$. The channel has not erased all information about the input at this point; rather, the state trajectory has already entered the separable region.

The two-sided result follows by applying the channels successively. After the first channel,
\begin{equation}
 \rho_1=q_A\proj{\Phi^+}+(1-q_A)\frac{\id_{AB}}4.
\end{equation}
The maximally mixed term is fixed by the second depolarizing channel, while the Bell component transforms according to Eq.~\eqref{eq:noisy-one-side-depolarized-bell}. Hence
\begin{align}
 (\idchan\otimes\Echan_{q_B}^{(\mathrm{dep})})(\rho_1)
 &={q_A}\left[q_B\proj{\Phi^+}
 +(1-q_B)\frac{\id_{AB}}4\right]
 +(1-q_A)\frac{\id_{AB}}4
 \nonumber\\
 &=q_Aq_B\proj{\Phi^+}
 +\left(1-q_Aq_B\right)\frac{\id_{AB}}4.
 \label{eq:noisy-two-side-depolarized-bell}
\end{align}
Thus the one-sided formulas apply again after the replacement $q\mapsto q_Aq_B$:
\begin{equation}
 C(t)=\max\left\{0,
 \frac{3q_A(t)q_B(t)-1}{2}\right\},
 \qquad
 \mathcal N(t)=\max\left\{0,
 \frac{3q_A(t)q_B(t)-1}{4}\right\}.
 \label{eq:noisy-two-side-depolarizing-C}
\end{equation}
The one-qubit generator $\frac{\kappa}{4}\sum_{P=X,Y,Z}\mathcal D[P]$ gives $q(t)=\e^{-\kappa t}$. The full CPTP depolarizing family admits $-1/3\leq q\leq1$; the contraction semigroup considered here uses $q\geq0$. For identical Markovian contractions $q_A=q_B=\e^{-\kappa t}$,
\begin{equation}
 \e^{-2\kappa t_*}=\frac13,
 \qquad
 t_*=\frac{\ln3}{2\kappa}.
 \label{eq:noisy-depolarizing-death-time}
\end{equation}
The density matrix is analytic at $t_*$. The nonanalyticity in the entanglement measure comes from the $\max\{0,\ldots\}$ imposed by the boundary of the separable set, not from any singularity of the quantum channel.

\section{Amplitude damping from the master equation}
\index{Amplitude damping!entanglement decay}%
\label{sec:noisy-amplitude}

Amplitude damping provides a second comparison because the environment transfers population as well as suppressing coherence. For one qubit,
\begin{equation}
 \dot\rho
 =\gamma_1\left(
 \sigma_-\rho\sigma_+
 -\frac12\{\sigma_+\sigma_-,\rho\}
 \right),
 \qquad
 \sigma_-=\ketbra{0}{1},
 \label{eq:noisy-amplitude-single-ME}
\end{equation}
and the excited-state survival probability is
\begin{equation}
 \eta(t)=\e^{-\gamma_1t}.
 \label{eq:noisy-amplitude-eta}
\end{equation}
The resulting channel is the amplitude-damping channel of Eq.~\eqref{eq:amplitude-damping-kraus-revised}; its finite-time Kraus operators are
\begin{equation}
 K_0=\ketbra00+\sqrt\eta\,\ketbra11,
 \qquad
 K_1=\sqrt{1-\eta}\,\ketbra01.
 \label{eq:noisy-amplitude-kraus}
\end{equation}

\subsection{A Bell pair with damping on one qubit}
Take again $\ket{\Phi^+}$ and damp only qubit $A$. The two-qubit master equation is
\begin{equation}
 \dot\rho_{AB}
 =\gamma_{1,A}\left(
 \sigma_-^{(A)}\rho_{AB}\sigma_+^{(A)}
 -\frac12\{\sigma_+^{(A)}\sigma_-^{(A)},\rho_{AB}\}
 \right),
 \label{eq:noisy-one-side-amplitude-ME}
\end{equation}
where $\sigma_-^{(A)}=\sigma_-\otimes\id$. The initially occupied matrix elements obey
\begin{equation}
 \dot\rho_{44}=-\gamma_{1,A}\rho_{44},
 \qquad
 \dot\rho_{14}=-\frac{\gamma_{1,A}}{2}\rho_{14},
 \qquad
 \dot\rho_{22}=\gamma_{1,A}\rho_{44},
 \label{eq:noisy-one-side-amplitude-elements}
\end{equation}
for the ordering $\ket{00},\ket{01},\ket{10},\ket{11}$. Thus
\begin{equation}
 \rho_{AB}(t)=\frac12
 \begin{pmatrix}
 1&0&0&\sqrt{\eta_A}\\
 0&1-\eta_A&0&0\\
 0&0&0&0\\
 \sqrt{\eta_A}&0&0&\eta_A
 \end{pmatrix}.
 \label{eq:noisy-one-side-amplitude-bell}
\end{equation}
The concurrence is
\begin{equation}
 C(t)=\sqrt{\eta_A(t)}=\e^{-\gamma_{1,A}t/2}.
 \label{eq:noisy-one-side-amplitude-C}
\end{equation}
The negativity follows from the partial transpose and is
\begin{equation}
 \mathcal N(t)=\frac{\eta_A(t)}{2}.
 \label{eq:noisy-one-side-amplitude-N}
\end{equation}
Both measures vanish only asymptotically, but they need not have the same functional dependence on time.

\subsection{A Bell pair with damping on both qubits}
For two independent reservoirs,
\begin{equation}
 \dot\rho_{AB}
 =\sum_{j=A,B}\gamma_{1,j}
 \left(
 \sigma_-^{(j)}\rho_{AB}\sigma_+^{(j)}
 -\frac12\{\sigma_+^{(j)}\sigma_-^{(j)},\rho_{AB}\}
 \right).
 \label{eq:noisy-two-side-amplitude-ME}
\end{equation}
For equal rates and $\eta=\e^{-\gamma_1t}$, the solution is
\begin{equation}
 \rho_{AB}(t)=\frac12
 \begin{pmatrix}
 1+(1-\eta)^2&0&0&\eta\\
 0&\eta(1-\eta)&0&0\\
 0&0&\eta(1-\eta)&0\\
 \eta&0&0&\eta^2
 \end{pmatrix}.
 \label{eq:noisy-two-side-amplitude-bell}
\end{equation}
Equation~\eqref{eq:noisy-X-concurrence} gives
\begin{equation}
 C(t)=\eta^2=\e^{-2\gamma_1t}.
 \label{eq:noisy-two-side-amplitude-bell-C}
\end{equation}
A maximally entangled Bell pair therefore does not show sudden death under zero-temperature amplitude damping, although the decay is faster when both qubits relax.

\subsection{The same channel can produce sudden death}
\index{Entanglement sudden death}%
The absence of sudden death for $\ket{\Phi^+}$ is not a property of amplitude damping in general. Consider instead
\begin{equation}
 \ket{\psi(0)}
 =\alpha\ket{00}+\beta\ket{11},
 \qquad
 |\alpha|^2+|\beta|^2=1,
 \label{eq:noisy-bell-like-amplitude-input}
\end{equation}
with identical amplitude damping on both qubits. Applying the local channels gives
\begin{equation}
 \rho(t)=
 \begin{pmatrix}
 |\alpha|^2+|\beta|^2(1-\eta)^2&0&0&\alpha\beta^*\eta\\
 0&|\beta|^2\eta(1-\eta)&0&0\\
 0&0&|\beta|^2\eta(1-\eta)&0\\
 \alpha^*\beta\eta&0&0&|\beta|^2\eta^2
 \end{pmatrix}.
 \label{eq:noisy-general-amplitude-output}
\end{equation}
Its concurrence is
\begin{equation}
 C(t)
 =2\eta|\beta|
 \max\left\{0,
 |\alpha|-|\beta|(1-\eta)
 \right\}.
 \label{eq:noisy-general-amplitude-C}
\end{equation}
For initially entangled states ($\alpha\beta\neq0$), if $|\alpha|\geq|\beta|$, the quantity in braces remains positive for every $\eta>0$, and the entanglement disappears only asymptotically. If $|\beta|>|\alpha|$, the state becomes separable at
\begin{equation}
 \eta_*=1-\frac{|\alpha|}{|\beta|}>0,
 \label{eq:noisy-amplitude-eta-star}
\end{equation}
which for $\eta=\e^{-\gamma_1t}$ corresponds to
\begin{equation}
 t_*
 =-\frac1{\gamma_1}
 \ln\left(1-\frac{|\alpha|}{|\beta|}\right).
 \label{eq:noisy-amplitude-t-star}
\end{equation}
The coherence $|\rho_{14}|=|\alpha\beta|\eta$ is still nonzero at $t_*$. Entanglement vanishes because the one-decay sectors $\ket{01}$ and $\ket{10}$ have acquired enough population that
\begin{equation}
 |\rho_{14}|=\sqrt{\rho_{22}\rho_{33}}.
 \label{eq:noisy-amplitude-boundary-condition}
\end{equation}
The channel is the same in both regimes; the finite-time threshold depends on the initial state.

\subsection{A mixed-state sudden-death family}
\index{Entanglement sudden death!mixed states}%
The same state dependence is visible in a family that begins mixed. Consider
\begin{equation}
 \rho_r(0)=\frac13
 \begin{pmatrix}
 1-r&0&0&0\\
 0&1&1&0\\
 0&1&1&0\\
 0&0&0&r
 \end{pmatrix},
 \qquad 0\leq r\leq1.
 \label{eq:noisy-YE-family}
\end{equation}
The middle $2\times2$ block is proportional to the Bell projector $\proj{\Psi^+}$, so the state combines a one-excitation entangled component with populations in $\ket{00}$ and $\ket{11}$. Under identical independent amplitude damping with survival probability $\eta$, the nonzero entries become
\begin{align}
 \rho_{23}(t)&=\frac{\eta}{3},
 &
 \rho_{44}(t)&=\frac{r\eta^2}{3},
 \nonumber\\
 \rho_{22}(t)&=\rho_{33}(t)
 =\frac{\eta[1+r(1-\eta)]}{3},
 \label{eq:noisy-YE-elements-1}\\
 \rho_{11}(t)&=
 \frac{3-2(1+r)\eta+r\eta^2}{3}.
 \label{eq:noisy-YE-elements-2}
\end{align}
The trace is one, and the state remains in the $X$ family. Since $w=0$, Eq.~\eqref{eq:noisy-X-concurrence} gives
\begin{equation}
 C_r(t)
 =\frac{2\eta}{3}
 \max\left\{0,
 1-\sqrt{r\left[3-2(1+r)\eta+r\eta^2\right]}
 \right\}.
 \label{eq:noisy-YE-concurrence}
\end{equation}
At $t=0$, where $\eta=1$, the term under the square root is $r(1-r)<1$, so the state is entangled throughout the parameter interval, including its endpoints. This family illustrates the finite-time disentanglement studied in Ref.~\cite{yueberly2004}. At late times, $\eta\to0$, the expression in braces approaches
\begin{equation}
 1-\sqrt{3r}.
\end{equation}
This immediately separates two regimes. For $r<1/3$ the bracket remains positive and the prefactor $\eta$ drives the concurrence to zero only asymptotically. For $r>1/3$ the bracket is negative at sufficiently late times, so by continuity it must cross zero at a finite value $0<\eta_*<1$: the state undergoes sudden death. The borderline case $r=1/3$ approaches the separable boundary asymptotically.

The family is useful because no change of channel is involved. The same two local spontaneous-emission processes generate either asymptotic decay or finite-time disentanglement solely because the initial mixed state occupies a different direction in state space.

\section{Correlated noise and decoherence-free subspaces}
\index{Decoherence-free subspace}\index{Correlated noise}%
\label{sec:noisy-dfs}

Independent environments are only one possibility. If both qubits couple to the same fluctuating degree of freedom, the Lindblad operators may act collectively. The resulting channel on $AB$ is then generally not a product of local channels, so the LOCC monotonicity argument used in Sec.~\ref{sec:noisy-ent-local} no longer applies.

A \emph{decoherence-free subspace} is a subspace on which the dissipative part of the generator vanishes, while the Hamiltonian maps the subspace into itself. See Ref.~\cite{lidar1998} for the symmetry-based construction. For Hermitian noise operators, a simple sufficient condition is that each Lindblad operator act as the same scalar on every vector in the subspace. The environment then cannot distinguish states within that subspace.

Consider collective dephasing,
\begin{equation}
 \dot\rho
 =\frac{\gamma_c}{2}\,
 \mathcal D[Z_A+Z_B](\rho),
 \qquad
 \mathcal D[L](\rho)
 =L\rho L^\dagger-\frac12\{L^\dagger L,\rho\}.
 \label{eq:noisy-collective-dephasing}
\end{equation}
Both basis states $\ket{01}$ and $\ket{10}$ satisfy
\begin{equation}
 (Z_A+Z_B)\ket{01}=0,
 \qquad
 (Z_A+Z_B)\ket{10}=0.
 \label{eq:noisy-dfs-zero-eigenvalue}
\end{equation}
Therefore every density operator supported on
\begin{equation}
 \mathcal H_{\mathrm{DFS}}
 =\operatorname{span}\{\ket{01},\ket{10}\}
 \label{eq:noisy-dfs-subspace}
\end{equation}
is annihilated by the dissipator. If $H=0$, or more generally if $H$ preserves this subspace, the environment produces no decoherence inside it. In particular,
\begin{equation}
 \ket{\Psi^-}
 =\frac{\ket{01}-\ket{10}}{\sqrt2},
 \qquad
 \ket{\Psi^+}
 =\frac{\ket{01}+\ket{10}}{\sqrt2}
 \label{eq:noisy-dfs-bell-states}
\end{equation}
retain their entanglement under collective dephasing alone ($H=0$), or if the Hamiltonian leaves the corresponding Bell state invariant up to a phase. A general Hamiltonian acting within the protected subspace may still change the entanglement coherently.

The same states are not protected against independent dephasing. With separate operators $Z_A$ and $Z_B$, the environment can distinguish $\ket{01}$ from $\ket{10}$ through their different local phases, and their superposition loses coherence. Protection therefore follows from a symmetry of the system--environment coupling, not from a small noise rate.

Collective amplitude damping gives another useful example. For the jump operator
\begin{equation}
 L_c=\sqrt\gamma\,\left(\sigma_-^{(A)}+\sigma_-^{(B)}\right),
 \label{eq:noisy-collective-decay-jump}
\end{equation}
one has
\begin{equation}
 L_c\ket{\Psi^-}=0.
 \label{eq:noisy-singlet-dark}
\end{equation}
A state annihilated by a jump operator is commonly called \emph{dark} with respect to that jump; this notion will be formalized in Eq.~\eqref{eq:dsp-dark}. The singlet is not the only dark state: with the convention $\sigma_-=\ketbra{0}{1}$ used above, $L_c\ket{00}=0$, whereas $L_c\ket{11}=\sqrt{2\gamma}\,\ket{\Psi^+}\neq0$. In fact, the full kernel of $L_c$ is
\[
 \ker L_c=\operatorname{span}\{\ket{00},\ket{\Psi^-}\}.
\]
The dissipator vanishes on every state supported on this two-dimensional subspace, which is decoherence free provided the Hamiltonian also preserves it. By contrast, the symmetric state $\ket{\Psi^+}$ is bright. A common environment can therefore distinguish symmetry sectors very differently from two independent reservoirs.

\section{Conditioned trajectories and ensemble entanglement}
\index{Entanglement!conditioned trajectories}%
\label{sec:noisy-conditioned-entanglement}

A Lindblad master equation describes the unconditional state obtained after the measurement record carried by the environment has been ignored. If the environment is monitored, the same master equation can be unraveled into conditioned states $\rho_c(t)$ satisfying
\begin{equation}
 \rho(t)=\mathbb E\!\left[\rho_c(t)\right].
 \label{eq:noisy-trajectory-average-state}
\end{equation}
For a nonlinear quantity such as concurrence, negativity, or entropy, this identity does not imply
\begin{equation}
 E[\rho(t)]
 =\mathbb E\!\left[E(\rho_c(t))\right].
 \label{eq:noisy-nonlinear-average-not-equal}
\end{equation}
In fact, for a convex entanglement monotone,
\begin{equation}
 E\!\left(\mathbb E[\rho_c]\right)
 \leq
 \mathbb E\!\left[E(\rho_c)\right].
 \label{eq:noisy-convex-trajectory-inequality}
\end{equation}
The left-hand side is an entanglement measure of the unconditional mixed state. The right-hand side is the average entanglement of the conditioned ensemble and depends on how the environment is monitored.

Concurrence, entanglement of formation, and negativity are convex, so they obey Eq.~\eqref{eq:noisy-convex-trajectory-inequality}. Entanglement cost is also convex: its operational definition permits preparation of a mixture by shared classical randomness and asymptotically typical numbers of each component (see Sec.~\ref{sec:mixed-bound-entanglement}). \emph{Logarithmic negativity is not convex}, even though it is nonincreasing on average under selective LOCC~\cite{plenio2005}. Thus its trajectory average cannot be bounded by Eq.~\eqref{eq:noisy-convex-trajectory-inequality} in general. For example, let $\rho_c$ be either $\proj{00}$ or $\proj{\Phi^+}$ with equal probabilities. Then
\[
 E_{\mathcal N}\!\left(\frac{\proj{00}+\proj{\Phi^+}}{2}\right)
 =\log\!\frac32
 >\frac12
 =\frac{E_{\mathcal N}(\proj{00})+E_{\mathcal N}(\proj{\Phi^+})}{2}.
\]
Convexity, rather than LOCC monotonicity alone, is the hypothesis needed for Eq.~\eqref{eq:noisy-convex-trajectory-inequality}. In particular, LOCC monotonicity alone does not establish the required convexity for distillable entanglement $E_D$, so Eq.~\eqref{eq:noisy-convex-trajectory-inequality} should not be applied to $E_D$ on that basis.

Pure dephasing gives an explicit example with no stochastic-calculus machinery. For one-sided dephasing, choose the jump operator
\begin{equation}
 L=\sqrt{\frac{\gamma_\phi}{2}}\,Z_A.
 \label{eq:noisy-phase-jump-operator}
\end{equation}
The normalized no-jump evolution leaves $\ket{\Phi^+}$ unchanged, while every jump applies $Z_A$ and switches
\begin{equation}
 \ket{\Phi^+}\longleftrightarrow\ket{\Phi^-}.
 \label{eq:noisy-phase-jump-toggle}
\end{equation}
Every conditioned trajectory is therefore a Bell state at every time and has
\begin{equation}
 C[\rho_c(t)]=1.
 \label{eq:noisy-conditioned-C-one}
\end{equation}
The jumps form a Poisson process of rate $\gamma_\phi/2$. If $P_{\mathrm{even}}$ and $P_{\mathrm{odd}}$ are the probabilities of an even or odd number of jumps, then
\begin{equation}
 P_{\mathrm{even}}-P_{\mathrm{odd}}=\e^{-\gamma_\phi t}.
 \label{eq:noisy-parity-poisson}
\end{equation}
Averaging over the unobserved record gives
\begin{equation}
 \rho(t)
 =P_{\mathrm{even}}\proj{\Phi^+}
 +P_{\mathrm{odd}}\proj{\Phi^-},
 \label{eq:noisy-dephasing-ensemble-bell}
\end{equation}
whose concurrence is
\begin{equation}
 C[\rho(t)]=\e^{-\gamma_\phi t}.
 \label{eq:noisy-unconditional-C-dephasing}
\end{equation}
Thus
\begin{equation}
 \mathbb E[C(\rho_c)]=1,
 \qquad
 C(\mathbb E[\rho_c])=\e^{-\gamma_\phi t}.
 \label{eq:noisy-conditioned-vs-unconditional}
\end{equation}
The difference is entirely due to the classical uncertainty over the measurement record. If the record is known, the random phase flip is known and the conditioned state remains maximally entangled; if the record is discarded, the mixture loses entanglement.

This distinction becomes essential whenever entanglement is studied in monitored many-body dynamics. We return to it in Sec.~\ref{sec:monitored-manybody}. The entanglement of a conditioned trajectory and the entanglement of the unconditional density matrix answer different physical questions.

\section{Conclusions}
Noisy entanglement dynamics combines the open-system description of the evolution with the geometry and measures of mixed-state entanglement. Local channels preserve separability and cannot increase entanglement relative to the initial state. For independent Markovian environments, local Lindblad generators exponentiate to product channels; CP divisibility further guarantees that every entanglement monotone is nonincreasing between any two times.

The examples show that the detailed decay law is not fixed by a single local decoherence time. Pure dephasing of a Bell state gives asymptotic loss of entanglement; local depolarization reaches the separable set at a finite channel strength; and amplitude damping can show either asymptotic decay or sudden death depending on the initial state. One-sided and two-sided noise can also produce different entanglement time scales even when the underlying one-qubit process is the same.

Correlated environments add another possibility: symmetry can protect an entire decoherence-free subspace, and collective decay can possess entangled dark states. Finally, conditioned trajectories and the unconditional density matrix must be kept distinct because entanglement measures are nonlinear. Averaging the states first and evaluating entanglement afterwards is generally different from averaging the entanglement of the conditioned states.

\chapterguide{
\item Relate independent local Lindblad generators to product quantum channels and use both descriptions for two-qubit dynamics.
\item Derive the entanglement decay of a Bell pair under one-sided and two-sided dephasing and amplitude damping.
\item Explain finite-time sudden death as a crossing of the separable boundary, and identify why depolarization or amplitude damping can produce it.
\item Understand how correlated noise can generate decoherence-free subspaces and entangled dark states.
\item Distinguish entanglement of the unconditional state from the average entanglement of conditioned trajectories.
}{
\item Why does independent pure dephasing of $\ket{\Phi^+}$ give asymptotic decay rather than sudden death?
\item Why can the same two-sided amplitude-damping channel produce sudden death for one Bell-like state but not for another?
\item Why do local channels preserve separability, and what additional conclusion follows when their dynamics is CP divisible?
\item Why is $\operatorname{span}\{\ket{01},\ket{10}\}$ decoherence free under collective dephasing but not under independent dephasing?
\item Why does $E(\mathbb E[\rho_c])$ generally differ from $\mathbb E[E(\rho_c)]$?
}{
\item \par For the initial state $\sqrt{a}\ket{00}+\sqrt{1-a}\ket{11}$, with $0<a<1$, let only qubit $B$ undergo amplitude damping with survival probability $q(t)$. Find the evolved density matrix and concurrence. Does finite-time entanglement death occur when $q(t)=\e^{-\gamma_1 t}$?
\item \par For two local depolarizing contractions $q_A(t)=\e^{-\kappa_A t}$ and $q_B(t)=\e^{-\kappa_B t}$, with $\kappa_A+\kappa_B>0$, find the death time for an initial Bell pair. Compare with one-sided noise at the same total rate.
\item \par Replace the collective-dephasing jump by $L=\sqrt{\gamma/2}(Z_A+\eta Z_B)$, with real $\eta$. Determine the decay rate of the coherence $\bra{01}\rho\ket{10}$. For which $\eta$ does the subspace remain decoherence free?
}

\part{Quantum-State Preparation}\label{part:prep}
\chapter*{Module III Overview}\addcontentsline{toc}{chapter}{Module III Overview}
The third module turns from description to control. Adiabatic preparation exploits slow deformation of a Hamiltonian and is limited by finite gaps and diabatic transitions. Counterdiabatic driving asks how these transitions can be actively canceled or suppressed at finite speed. Dissipative preparation uses a complementary idea: rather than fighting the environment, one engineers it so that the desired state is selected and stabilized by the open-system dynamics. Together the three chapters expose different physical costs and control resources for preparing target quantum states.

\chapter[Adiabatic State Preparation]{Adiabatic State Preparation}
\label{chap:adiabatic}

\section{Introduction}
Preparing a prescribed quantum state is one of the basic tasks of quantum control.  In many applications the desired state is specified as the ground state of a Hamiltonian whose spectrum may be difficult to determine explicitly.  Adiabatic state preparation turns this spectral specification into a dynamical protocol.  One begins from the ground state of a simple Hamiltonian, changes the Hamiltonian continuously, and attempts to remain in the instantaneous ground state throughout the evolution.

This idea underlies several approaches to quantum computation and optimization.  In adiabatic quantum optimization, the minimum of a classical cost function is encoded in the ground state of a final Hamiltonian.  Quantum annealing uses a closely related interpolation between a simple driver Hamiltonian and a problem Hamiltonian; in practical devices the evolution need not be perfectly adiabatic, but the closed-system adiabatic limit provides the reference point against which diabatic errors are understood.  Quadratic unconstrained binary optimization (QUBO) problems are especially natural in this setting because they map directly to Ising Hamiltonians.  Variational quantum algorithms provide a different route to ground-state preparation, based on a parametrized circuit and a classical optimization loop.  QAOA belongs to that family and alternates unitaries generated by a problem Hamiltonian and a mixer Hamiltonian.  The relation is conceptual rather than literal: adiabatic evolution follows a continuous Hamiltonian path, while QAOA optimizes a finite sequence of unitary pulses.

The central difficulty is already visible in the simplest closed system.  A time-dependent Hamiltonian changes both its eigenvalues and its eigenvectors.  The state therefore has to follow a moving basis, and a finite driving speed couples different instantaneous eigenstates.  Spectral gaps control how strongly these transitions are suppressed.  In a many-body system, the gap may become very small or close in the thermodynamic limit, particularly near a quantum phase transition.  Landau--Zener theory and the Kibble--Zurek mechanism provide two complementary descriptions of such nonadiabatic dynamics in different regimes.

\section{Time-dependent Hamiltonians}
\index{Time-dependent Hamiltonian}%
\label{sec:adiabatic-time-dependent}
For a time-independent Hamiltonian, the solution of the Schr\"odinger equation is
\begin{equation}
    \ket{\psi(t)}=\e^{-\ii Ht}\ket{\psi(0)}.
\end{equation}
When $H$ depends on time,
\begin{equation}
    \ii\frac{\dd}{\dd t}\ket{\psi(t)}=H(t)\ket{\psi(t)},
    \label{eq:tdse-adiabatic}
\end{equation}
the same expression with $Ht$ replaced by $\int_0^tH(t')\dd t'$ is valid only if
\begin{equation}
    [H(t),H(t')]=0
    \qquad\text{for all }t,t'.
    \label{eq:commuting-time-hamiltonians}
\end{equation}
Otherwise, Hamiltonians evaluated at different times cannot be freely reordered.  The propagator is written as the time-ordered exponential
\begin{equation}
    U(t,0)=\mathcal T\exp\!\left[-\ii\int_0^t H(t')\,\dd t'\right],
    \label{eq:time-ordered-propagator}
\end{equation}
where $\mathcal T$ places later operators to the left.  Expanding Eq.~\eqref{eq:time-ordered-propagator} gives the Dyson series,
\begin{align}
    U(t,0)={}&\id
    -\ii\int_0^t\dd t_1\,H(t_1)
    \nonumber\\
    &-\int_0^t\dd t_1\int_0^{t_1}\dd t_2\,
    H(t_1)H(t_2)+\cdots .
    \label{eq:dyson-first-terms}
\end{align}
The ordering of $t_1$ and $t_2$ is what distinguishes this expression from an ordinary exponential.

For state-preparation protocols it is convenient to separate the \emph{path} in Hamiltonian space from the speed with which that path is traversed.  Introduce a dimensionless parameter
\begin{equation}
    s\in[0,1],
\end{equation}
and a family $H(s)$ satisfying
\begin{equation}
    H(0)=H_i,
    \qquad
    H(1)=H_f.
    \label{eq:adiabatic-endpoints}
\end{equation}
A schedule $s=s(t)$ specifies how the path is traversed.  For the linear schedule
\begin{equation}
    s=\frac{t}{T},
\end{equation}
where $T$ is the total runtime, Eq.~\eqref{eq:tdse-adiabatic} becomes
\begin{equation}
    \ii\frac{\dd}{\dd s}\ket{\psi(s)}
    =T H(s)\ket{\psi(s)}.
    \label{eq:rescaled-schrodinger}
\end{equation}
Increasing $T$ leaves the path $H(s)$ unchanged and only reduces the physical speed $\dot s=1/T$.

\section{From optimization problems to Hamiltonians}
\index{Quantum annealing}\index{Ising Hamiltonian}%
\label{sec:adiabatic-qubo}
A QUBO problem asks for the binary string $\bm x=(x_1,\ldots,x_N)$, with $x_i\in\{0,1\}$, that minimizes a quadratic cost function
\begin{equation}
    f(\bm x)=\sum_i Q_{ii}x_i+
    \sum_{i<j}Q_{ij}x_ix_j.
    \label{eq:qubo-cost}
\end{equation}
Using
\begin{equation}
    x_i=\frac{1-z_i}{2},
    \qquad z_i\in\{-1,+1\},
\end{equation}
one obtains an Ising cost function.  Promoting $z_i$ to the Pauli operator $Z_i$ gives a diagonal problem Hamiltonian
\begin{equation}
    H_P=C+\sum_i h_i Z_i+\sum_{i<j}J_{ij}Z_iZ_j,
    \label{eq:ising-problem-hamiltonian}
\end{equation}
whose computational-basis ground state encodes a minimum of the QUBO cost.  The constant $C$ shifts all energies equally and has no effect on the dynamics.

\begin{figure}[tb]
\centering
\begin{tikzpicture}[x=1cm,y=1cm]
\node[qsmallbox, minimum width=1.75cm] (qubo) at (0.85,1.00) {QUBO\\$f(\bm x)$};
\node[qsmallbox, minimum width=1.95cm] (hp) at (3.45,1.00) {problem\\$H_P$};
\node[qsmallbox, minimum width=2.05cm] (path) at (6.20,1.00) {interpolation\\$H(s)$};
\node[qsmallbox, minimum width=2.20cm] (gs) at (9.20,1.00) {target ground state\\$\ket{0(1)}$};
\node[qsmallbox, minimum width=1.85cm] (hd) at (6.20,2.25) {driver $H_D$};
\draw[qarr] (qubo) -- (hp);
\draw[qarr] (hp) -- (path);
\draw[qarr] (path) -- (gs);
\draw[qarr] (hd) -- (path);
\end{tikzpicture}
\caption{A binary optimization problem can be encoded in the ground state of a diagonal Ising Hamiltonian.  Adiabatic optimization connects an easy driver ground state to the problem ground state through a time-dependent Hamiltonian.  The spectral gap along the interpolation controls the susceptibility to diabatic excitations.}
\label{fig:adiabatic-optimization-workflow}
\end{figure}
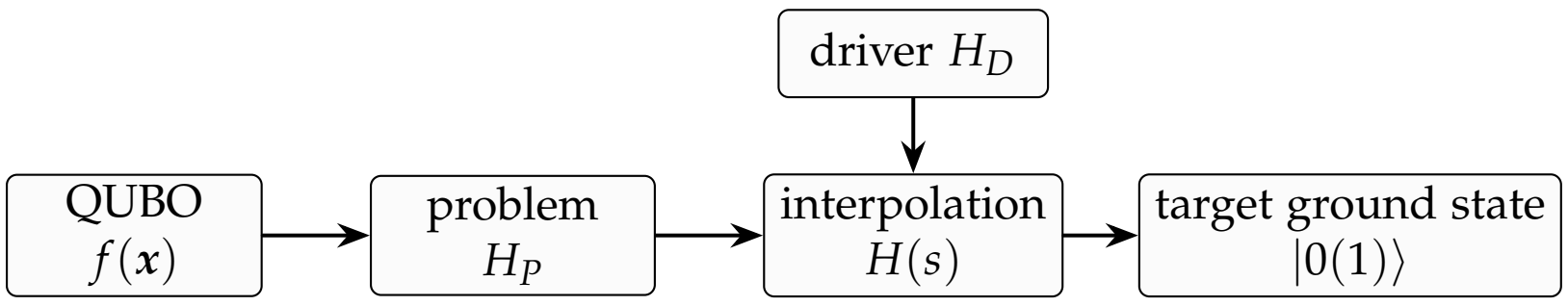

A standard driver is
\begin{equation}
    H_D=-\sum_{i=1}^N X_i,
    \label{eq:transverse-field-driver}
\end{equation}
whose unique ground state is
\begin{equation}
    \ket{\psi_D}=\ket{+}^{\otimes N}.
\end{equation}
The simplest interpolation is
\begin{equation}
    H(s)=A(s)H_D+B(s)H_P,
    \label{eq:annealing-hamiltonian-general}
\end{equation}
with $A(0)>0$, $B(0)=0$, $A(1)=0$, and $B(1)>0$.  A linear interpolation corresponds to $A(s)=1-s$ and $B(s)=s$, up to overall energy scales (Fig.~\ref{fig:adiabatic-optimization-workflow}).

The construction in Eqs.~\eqref{eq:ising-problem-hamiltonian}--\eqref{eq:annealing-hamiltonian-general} motivates quantum annealing, but adiabatic state preparation is more general.  The final Hamiltonian may represent a molecular, spin, or many-body target whose ground state is of physical interest even when no classical cost function is being optimized.

\begin{example}[A two-variable QUBO]
Consider
\begin{equation}
    f(x_1,x_2)=x_1+x_2-3x_1x_2.
\end{equation}
The four costs are $f(0,0)=0$, $f(1,0)=f(0,1)=1$, and $f(1,1)=-1$, so the minimum occurs at $x_1=x_2=1$.  Using $x_i=(1-Z_i)/2$ gives
\begin{equation}
    H_P=\frac14\id+\frac14(Z_1+Z_2)-\frac34 Z_1Z_2.
\end{equation}
The computational state $\ket{11}$ has the lowest eigenvalue, exactly reproducing the classical optimum.  The constant $\id/4$ may be dropped without changing the ground state.  With the driver $H_D=-(X_1+X_2)$, the adiabatic protocol starts from $\ket{++}$ and gradually replaces transverse-field fluctuations with the Ising cost landscape.
\end{example}

The terminology used in the literature is related but not identical.  \emph{Adiabatic quantum computation} treats slow Hamiltonian evolution as a computational model and can be formulated so as to be universal. See Ref.~\cite{aharonov2007}.  \emph{Adiabatic quantum optimization} specializes the idea to optimization problems whose solutions are encoded in low-energy states.  \emph{Quantum annealing} is often used more broadly for physical optimization protocols based on a time-dependent competition between a driver and a problem Hamiltonian; finite-rate, thermal, and open-system effects may all be present in an actual annealer.  In this chapter we isolate the closed, unitary adiabatic mechanism common to these settings.

\section{Instantaneous eigenstates and moving bases}
\index{Instantaneous eigenbasis}%
\label{sec:adiabatic-instantaneous-basis}
Assume that $H(s)$ has a discrete, nondegenerate spectrum,
\begin{equation}
    H(s)\ket{n(s)}=E_n(s)\ket{n(s)},
    \qquad
    \braket{m(s)|n(s)}=\delta_{mn}.
    \label{eq:adiabatic-spectrum}
\end{equation}
The eigenstates themselves depend on $s$.  Differentiating the eigenvalue equation gives
\begin{equation}
    H'\ket n+H\ket{n'}=E_n'\ket n+E_n\ket{n'},
    \label{eq:differentiate-eigenproblem}
\end{equation}
where a prime denotes $\partial_s$.  Multiplication by $\bra m$ yields, for $m\neq n$,
\begin{equation}
    \braket{m|n'}
    =\frac{\bra m H'\ket n}{E_n-E_m}.
    \label{eq:derivative-coupling}
\end{equation}
The same calculation with $m=n$ gives the Hellmann--Feynman relation
\begin{equation}
    E_n'(s)=\bra{n(s)}H'(s)\ket{n(s)}.
    \label{eq:hellmann-feynman}
\end{equation}

Equation~\eqref{eq:derivative-coupling} already contains the two ingredients that govern adiabatic transport.  The numerator measures how strongly the changing Hamiltonian mixes the two instantaneous eigenstates, while the denominator suppresses this mixing when their energies are well separated.

Expand the state in the instantaneous basis while removing the dynamical phases,
\begin{equation}
    \ket{\psi(s)}=
    \sum_n c_n(s)
    \e^{-\ii T\phi_n(s)}\ket{n(s)},
    \qquad
    \phi_n(s)=\int_0^s E_n(u)\,\dd u.
    \label{eq:instantaneous-expansion}
\end{equation}
Substituting into Eq.~\eqref{eq:rescaled-schrodinger} and projecting onto $\bra m$ gives
\begin{align}
    c_m'(s)={}&-c_m(s)\braket{m|m'}
    \nonumber\\
    &-\sum_{n\neq m}c_n(s)
    \e^{-\ii T\Omega_{nm}(s)}
    \braket{m|n'},
    \label{eq:exact-amplitude-eq}
\end{align}
where
\begin{equation}
    \Omega_{nm}(s)=\phi_n(s)-\phi_m(s)
    =\int_0^s [E_n(u)-E_m(u)]\,\dd u.
\end{equation}
Using Eq.~\eqref{eq:derivative-coupling},
\begin{equation}
    c_m'(s)=
    -c_m\braket{m|m'}
    -\sum_{n\neq m}c_n
    \e^{-\ii T\Omega_{nm}}
    \frac{\bra mH'\ket n}{E_n-E_m}.
    \label{eq:exact-amplitude-hprime}
\end{equation}
This equation is exact.

The diagonal quantity $\braket{n|n'}$ is purely imaginary because $\braket{n|n}=1$.  A phase redefinition
\begin{equation}
    \ket{n(s)}\longrightarrow \e^{\ii\theta_n(s)}\ket{n(s)}
\end{equation}
can be chosen locally so that
\begin{equation}
    \braket{n(s)|n'(s)}=0.
    \label{eq:parallel-transport-gauge}
\end{equation}
This is the parallel-transport gauge.  With this choice, only the off-diagonal terms in Eq.~\eqref{eq:exact-amplitude-hprime} change the instantaneous populations.

\subsection{Dynamical and geometric phases}
\index{Dynamical phase}\index{Geometric phase}%
Even when no transitions occur, adiabatic evolution does not leave an instantaneous eigenvector unchanged.  A state following $\ket{n(s)}$ accumulates the dynamical phase
\begin{equation}
    \vartheta_n^{\mathrm{dyn}}(s)
    =-T\int_0^sE_n(u)\,\dd u
\end{equation}
and, in a general gauge, the geometric phase
\begin{equation}
    \gamma_n(s)
    =\ii\int_0^s\braket{n(u)|n'(u)}\,\dd u.
    \label{eq:berry-phase-adiabatic}
\end{equation}
For an open path the numerical value of $\gamma_n$ depends on the phase convention for $\ket{n(s)}$; the parallel-transport gauge sets the local connection to zero.  Around a closed loop, however, the accumulated geometric phase contains gauge-invariant information about the path in parameter space.  Ground-state preparation usually cares only about the final ray and is therefore insensitive to an overall phase, but the distinction becomes important when different adiabatic branches interfere.

\section{The adiabatic theorem}
\index{Adiabatic theorem}%
\label{sec:adiabatic-theorem}
The adiabatic theorem formalizes the statement that transitions between isolated instantaneous eigenspaces disappear when the Hamiltonian changes sufficiently slowly.

\begin{theorem}[Adiabatic theorem, nondegenerate finite-dimensional form]
Let $H(s)$ be a twice continuously differentiable family of finite-dimensional Hermitian operators for $s\in[0,1]$.  Suppose that an eigenvalue $E_0(s)$ remains nondegenerate and separated from the rest of the spectrum by a strictly positive gap
\begin{equation}
    g(s)=\min_{m\neq0}|E_m(s)-E_0(s)|,
    \qquad
    g_{\min}=\min_{s\in[0,1]}g(s)>0.
    \label{eq:min-gap-definition}
\end{equation}
If the initial state is $\ket{\psi(0)}=\ket{0(0)}$, then the solution of Eq.~\eqref{eq:rescaled-schrodinger} satisfies
\begin{equation}
    \ket{\psi(s)}=
    \e^{\ii\vartheta_0(s)}\ket{0(s)}+O(T^{-1})
    \label{eq:adiabatic-theorem-state}
\end{equation}
for large $T$, uniformly on the interval, with a phase $\vartheta_0$ containing dynamical and geometric contributions.  In particular, the total probability outside the selected instantaneous eigenstate is $O(T^{-2})$.
\end{theorem}

The hypotheses matter.  Smoothness controls how rapidly the eigenbasis changes, while the finite gap prevents the denominator in Eq.~\eqref{eq:derivative-coupling} from diverging.  The theorem concerns the limit of large runtime; it does not assert that one particular finite-time criterion is both necessary and sufficient. Quantitative bounds under these hypotheses are given in Ref.~\cite{jansen2007}.

\subsection{Pedagogical derivation in the instantaneous basis}
\index{Adiabatic theorem!derivation}%
We now derive the usual adiabatic scaling following Eq.~\eqref{eq:exact-amplitude-hprime}.  For this derivation, we retain the nondegenerate-spectrum assumption of Sec.~\ref{sec:adiabatic-instantaneous-basis}. Work in the parallel-transport gauge and assume that the system starts in the ground state,
\begin{equation}
    c_n(0)=\delta_{n0}.
\end{equation}
Formally integrating Eq.~\eqref{eq:exact-amplitude-hprime} gives
\begin{equation}
    c_m(s)=c_m(0)-\sum_{n\neq m}
    \int_0^s\dd u\,
    c_n(u)\e^{-\ii T\Omega_{nm}(u)}
    A_{nm}(u),
    \label{eq:formal-cm-integral}
\end{equation}
where
\begin{equation}
    A_{nm}(s)=
    \frac{\bra{m(s)}H'(s)\ket{n(s)}}{E_n(s)-E_m(s)}.
    \label{eq:anm-definition}
\end{equation}
In a first-order adiabatic approximation, $c_0=1+O(T^{-1})$ and $c_{n\neq0}=O(T^{-1})$.  For $m\neq0$, retaining the leading contribution therefore gives
\begin{equation}
    c_m(s)\simeq
    -\int_0^s\dd u\,
    \e^{-\ii T\Omega_{0m}(u)}A_{0m}(u).
    \label{eq:first-order-cm}
\end{equation}
Since
\begin{equation}
    \frac{\dd}{\dd u}
    \e^{-\ii T\Omega_{0m}(u)}
    =-\ii T\Delta_{0m}(u)
    \e^{-\ii T\Omega_{0m}(u)},
    \qquad
    \Delta_{0m}=E_0-E_m,
    \label{eq:phase-derivative-adiabatic}
\end{equation}
we may rewrite Eq.~\eqref{eq:first-order-cm} as
\begin{equation}
    c_m(s)\simeq
    -\frac{\ii}{T}
    \int_0^s\dd u\,
    \frac{A_{0m}(u)}{\Delta_{0m}(u)}
    \frac{\dd}{\dd u}
    \e^{-\ii T\Omega_{0m}(u)}.
    \label{eq:cm-pre-integration-parts}
\end{equation}
Integration by parts gives
\begin{align}
    c_m(s)\simeq{}&
    -\frac{\ii}{T}
    \left[
    \frac{A_{0m}(u)}{\Delta_{0m}(u)}
    \e^{-\ii T\Omega_{0m}(u)}
    \right]_{0}^{s}
    \nonumber\\
    &+\frac{\ii}{T}
    \int_0^s\dd u\,
    \frac{\dd}{\dd u}
    \left[
    \frac{A_{0m}(u)}{\Delta_{0m}(u)}
    \right]
    \e^{-\ii T\Omega_{0m}(u)}.
    \label{eq:cm-integration-by-parts}
\end{align}
The explicit prefactor $1/T$ exhibits the suppression of the first-order transition amplitude for slow driving.  Substituting Eq.~\eqref{eq:anm-definition}, the boundary term contains
\begin{equation}
    \frac{1}{T}
    \frac{\bra mH'\ket0}{[E_m-E_0]^2}.
    \label{eq:inverse-gap-square-origin}
\end{equation}
The integral in Eq.~\eqref{eq:cm-integration-by-parts} contains derivatives of both the matrix element and the gap and is also suppressed by $1/T$ under the smoothness and gap assumptions of the theorem.

A commonly used engineering criterion suggested by the boundary term is therefore
\begin{equation}
    T\gg
    \max_{s\in[0,1],\,m\neq0}
    \frac{
    \abs{\bra{m(s)}H'(s)\ket{0(s)}}
    }{
    [E_m(s)-E_0(s)]^2
    }.
    \label{eq:adiabatic-condition}
\end{equation}
This estimate displays the dependence on the energy gap.  Endpoint terms, derivatives of the gap, interference among transition amplitudes, and the chosen schedule can all modify the finite-time error.

The derivation also explains why two different statements are sometimes encountered.  The exact moving-basis coupling in Eq.~\eqref{eq:derivative-coupling} contains one inverse gap.  A second inverse gap appears after integration by parts, when the rapid dynamical phase is used to bound the accumulated transition amplitude.

\subsection[Boundary cancellation and the adiabatic error]{Boundary cancellation and the adiabatic error}
\index{Boundary cancellation}%
\label{sec:adiabatic-optional-error}

The simple condition in Eq.~\eqref{eq:adiabatic-condition} highlights the minimum gap but suppresses information about the endpoints and about how the interpolation is switched on and off.  Equation~\eqref{eq:cm-integration-by-parts} shows where this information enters.

Suppose the interpolation is designed so that
\begin{equation}
    H'(0)=H'(1)=0.
    \label{eq:boundary-cancellation-first}
\end{equation}
Then the leading boundary term in Eq.~\eqref{eq:cm-integration-by-parts} vanishes.  At the final time, repeated integration by parts in the first-order expression produces an additional power of $1/T$ when the gap remains open and the required derivatives are bounded. Rigorous boundary-cancellation estimates for the full evolution also require appropriate smoothness assumptions~\cite{lidar2009}.  More generally, making several derivatives vanish at the endpoints can suppress successively higher boundary contributions.

This observation has two consequences.  First, two schedules with the same $g_{\min}$ can have very different finite-time errors.  Second, a large runtime is not the only control variable available within ordinary adiabatic evolution: the shape of $s(t)$ and the smoothness of the endpoints matter even before any additional control Hamiltonian is introduced.

A fully rigorous adiabatic bound keeps track of these derivatives, of the norm of the reduced resolvent, and of the complete spectral projector rather than one transition amplitude at a time.  The instantaneous-basis derivation above gives the same physical mechanism while remaining transparent enough for explicit calculations.

\section{Spectral gaps and preparation fidelity}
\index{Spectral gap!adiabatic preparation}\index{Fidelity!state preparation}%
\label{sec:adiabatic-gap}
For ground-state preparation define
\begin{equation}
    g(s)=E_1(s)-E_0(s),
\end{equation}
assuming the ground state is nondegenerate.  Near a small gap, two effects work against adiabatic following.  First, Eq.~\eqref{eq:derivative-coupling} shows that the instantaneous eigenvectors change rapidly in response to a given perturbation $H'$.  Second, the phase difference accumulated between the ground and excited states varies slowly, so destructive interference between transition amplitudes is less effective.

The final preparation fidelity is
\begin{equation}
    F_{\mathrm{prep}}(T)=
    \abs{\braket{0(1)|\psi(1)}}^2,
    \qquad
    \epsilon_{\mathrm{prep}}=1-F_{\mathrm{prep}}.
    \label{eq:prep-fidelity}
\end{equation}
For an isolated nondegenerate eigenstate the adiabatic theorem implies $F_{\mathrm{prep}}\to1$ as $T\to\infty$.  A small $g_{\min}$ can make the required runtime very large even when the initial and final Hamiltonians are individually simple.

The gap relevant to the dynamics is the gap to states that are actually coupled by $H'$.  A symmetry can force
\begin{equation}
    \bra mH'\ket0=0
\end{equation}
for states in another invariant sector.  Such states do not cause transitions even if their energies cross.  Conversely, an avoided crossing inside the dynamically accessible sector can dominate the entire protocol.

\subsection{Local schedules}
\index{Adiabatic schedule}%
For a forward schedule $s(t)$ with $\dot s\geq0$,
\begin{equation}
    \dot H(t)=\dot s(t)H'(s).
\end{equation}
The instantaneous version of Eq.~\eqref{eq:adiabatic-condition} suggests slowing down where the gap is small or the coupling matrix element is large.  One may impose
\begin{equation}
    \dot s(t)
    \max_{m\neq0}
    \frac{\abs{\bra mH'\ket0}}
         {[E_m-E_0]^2}
    \leq \varepsilon,
    \label{eq:local-adiabatic-condition}
\end{equation}
with a chosen small $\varepsilon$.  Saturating the inequality gives a local adiabatic schedule. See, for example, Ref.~\cite{roland2002} for its use in quantum search.  This does not change the Hamiltonian path; it redistributes the available runtime along it.

\section{A single-qubit example}
\index{Adiabatic state preparation!qubit}%
\label{sec:adiabatic-single-qubit}
Consider
\begin{equation}
    H(s)=-(1-s)X-sZ.
    \label{eq:single-qubit-adiabatic-H}
\end{equation}
At $s=0$ the ground state is $\ket{+}$, while at $s=1$ it is $\ket0$.  Writing
\begin{equation}
    H(s)=-\bm h(s)\cdot\bm\sigma,
    \qquad
    \bm h(s)=(1-s,0,s),
\end{equation}
the eigenenergies are
\begin{equation}
    E_{\pm}(s)=\pm R(s),
    \qquad
    R(s)=\sqrt{(1-s)^2+s^2}.
\end{equation}
The gap is therefore
\begin{equation}
    g(s)=2R(s),
    \qquad
    g_{\min}=\sqrt2
    \quad\text{at }s=\frac12.
    \label{eq:single-qubit-gap}
\end{equation}
The effective field rotates smoothly from the $x$ direction to the $z$ direction.  In the adiabatic limit the Bloch vector of the state follows the instantaneous ground-state direction.

For this model
\begin{equation}
    H'(s)=X-Z.
\end{equation}
A direct two-level calculation gives
\begin{equation}
    \abs{\bra{e(s)}H'(s)\ket{g(s)}}
    =\frac{1}{R(s)}.
\end{equation}
Hence the local adiabatic parameter appearing in Eq.~\eqref{eq:adiabatic-condition} is
\begin{equation}
    \frac{\abs{\bra eH'\ket g}}{g^2}
    =\frac{1}{4R(s)^3},
    \label{eq:single-qubit-adiabatic-parameter}
\end{equation}
which is largest where the gap is smallest.  The example shows explicitly how the moving eigenbasis and the spectral gap encode the same difficult region of the protocol.

\section{Adiabatic preparation of a Bell state}
\index{Adiabatic state preparation!Bell state}%
\label{sec:adiabatic-bell}
Adiabatic evolution can also create entanglement when the interpolating Hamiltonian contains interactions.  Consider two qubits with
\begin{equation}
    H_i=-(X_A+X_B),
    \qquad
    H_f=-(X_AX_B+Z_AZ_B),
    \label{eq:bell-prep-endpoints}
\end{equation}
and the linear interpolation
\begin{equation}
    H(s)=(1-s)H_i+sH_f.
    \label{eq:bell-prep-interpolation}
\end{equation}
The ground state of $H_i$ is the product state
\begin{equation}
    \ket{\psi(0)}=\ket{++}.
\end{equation}
The operators $X_AX_B$ and $Z_AZ_B$ commute and have the Bell states as simultaneous eigenstates.  Since $\ket{\Phi^+}$ has eigenvalue $+1$ for both, it is the unique ground state of $H_f$ with energy $-2$.

The four spectral branches of Eq.~\eqref{eq:bell-prep-interpolation} are
\begin{align}
    E_0(s)&=-s-\sqrt{s^2+4(1-s)^2},\\
    E_1(s)&=0,\\
    E_2(s)&=-s+\sqrt{s^2+4(1-s)^2},\\
    E_3(s)&=2s.
    \label{eq:bell-prep-spectrum}
\end{align}
The ground-state gap is
\begin{equation}
    g(s)=s+\sqrt{s^2+4(1-s)^2},
\end{equation}
and remains finite over the whole interpolation. Here $E_0$ is the ground-state branch and $E_1=0$ is the lowest excited energy; the labels $E_2$ and $E_3$ identify branches whose order can change.  Its minimum is
\begin{equation}
    g_{\min}=\frac85
    \qquad\text{at}\qquad
    s=\frac35.
    \label{eq:bell-prep-gap}
\end{equation}
The Hamiltonian commutes with $X_AX_B$ for every $s$. The initial state $\ket{++}$ has eigenvalue $+1$ under $X_AX_B$, so the evolution stays in the corresponding eigenspace. Within this sector the gap is $E_2-E_0=2\sqrt{s^2+4(1-s)^2}$. For sufficiently slow driving the initial product state is therefore transported into $\ket{\Phi^+}$.  The entanglement is created continuously by the interaction terms while the state remains close to the instantaneous ground state.

This example also separates two different ideas.  The adiabatic theorem does not create entanglement by itself.  Entanglement appears because the target eigenstate of the interacting Hamiltonian is entangled and the path connects it continuously to the initial state without closing the relevant gap.

\section{Landau--Zener transitions}
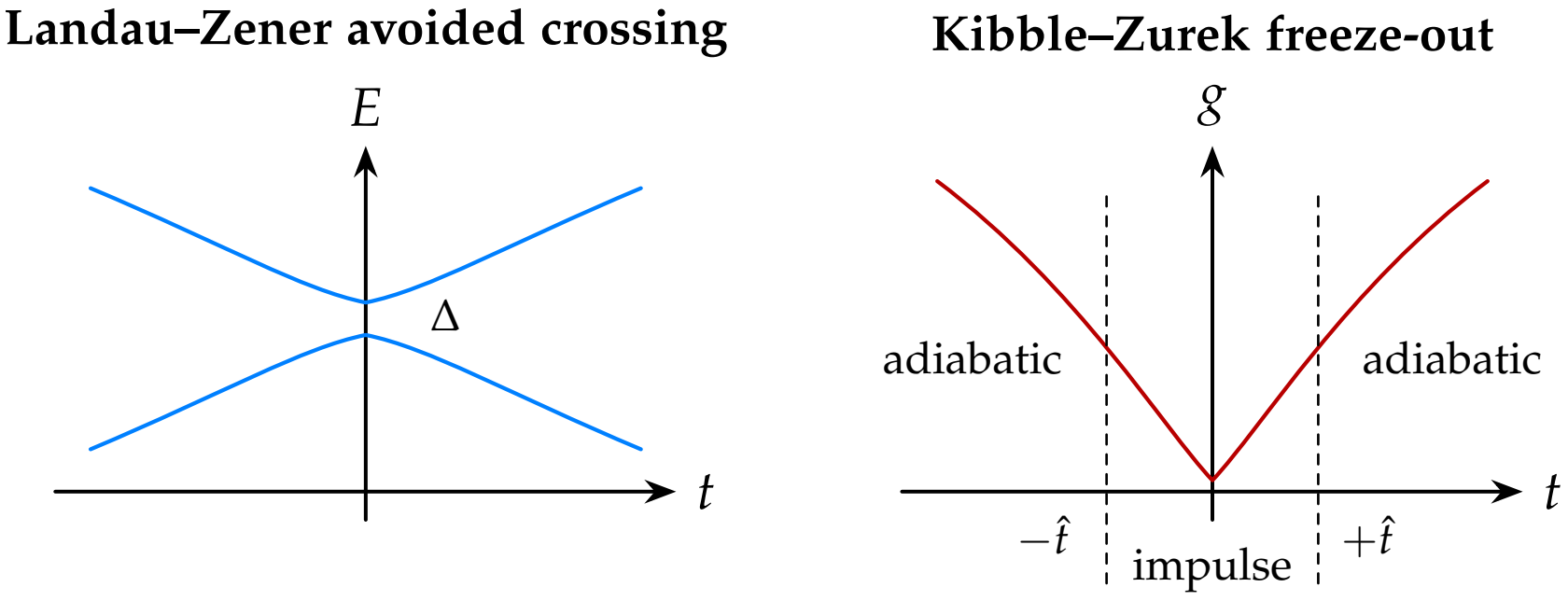
\begin{figure}[tb]
\centering
\begin{tikzpicture}[x=1cm,y=1cm]
\begin{scope}[xshift=0cm]
\node[qpaneltitle] at (2.2,3.25) {Landau--Zener avoided crossing};
\draw[qarr] (0,0) -- (4.4,0) node[right] {$t$};
\draw[qarr] (2.2,-0.2) -- (2.2,2.45) node[above] {$E$};
\draw[RoyalBlue,thick] (0.25,2.15) .. controls (1.20,1.75) and (1.75,1.43) .. (2.2,1.34) .. controls (2.65,1.43) and (3.20,1.75) .. (4.15,2.15);
\draw[RoyalBlue,thick] (0.25,0.30) .. controls (1.20,0.70) and (1.75,1.02) .. (2.2,1.11) .. controls (2.65,1.02) and (3.20,0.70) .. (4.15,0.30);
\node[right=2pt,qlabel] at (2.45,1.25) {$\Delta$};
\end{scope}
\begin{scope}[xshift=6.0cm]
\node[qpaneltitle] at (2.2,3.25) {Kibble--Zurek freeze-out};
\draw[qarr] (0,0) -- (4.4,0) node[right] {$t$};
\draw[qarr] (2.2,-0.2) -- (2.2,2.45) node[above] {$g$};
\draw[BrickRed,thick] (0.25,2.2) .. controls (1.25,1.45) and (1.85,0.45) .. (2.2,0.08) .. controls (2.55,0.45) and (3.15,1.45) .. (4.15,2.2);
\draw[qguide] (1.45,-0.65) -- (1.45,2.10);
\draw[qguide] (2.95,-0.65) -- (2.95,2.10);
\node[qlabel] at (1.,-0.32) {$-\hat t$};
\node[qlabel] at (3.3,-0.32) {$+\hat t$};
\node[qlabel] at (2.2,-0.55) {impulse};
\node[qlabel] at (0.5,0.95) {adiabatic};
\node[qlabel] at (3.9,0.95) {adiabatic};
\end{scope}
\end{tikzpicture}
\caption{Two complementary descriptions of diabatic dynamics.  Landau--Zener theory resolves an isolated two-level avoided crossing with a finite minimum gap.  The Kibble--Zurek picture applies near a continuous many-body critical point, where the characteristic gap closes and the system develops a freeze-out region whose width depends on the quench rate.}
\label{fig:lz-kz-comparison}
\end{figure}

\index{Landau--Zener transition}%
\label{sec:adiabatic-landau-zener}
The simplest model of an avoided crossing is the Landau--Zener Hamiltonian
\begin{equation}
    H_{\mathrm{LZ}}(t)
    =\frac12\left(vt\,Z+\Delta X\right),
    \label{eq:lz-hamiltonian}
\end{equation}
where $v>0$ is the sweep rate and $\Delta>0$ is the minimum gap.  The instantaneous energies are
\begin{equation}
    E_{\pm}(t)=\pm\frac12\sqrt{v^2t^2+\Delta^2},
\end{equation}
so
\begin{equation}
    g(t)=\sqrt{v^2t^2+\Delta^2}.
\end{equation}
For a system prepared in the instantaneous ground state at $t\to-\infty$ and evolved to $t\to+\infty$, the probability of ending in the excited adiabatic state is
\begin{equation}
    P_{\mathrm{LZ}}
    =\exp\!\left(-\frac{\uppi\Delta^2}{2v}\right).
    \label{eq:lz-probability}
\end{equation}
A slower sweep suppresses the excitation probability exponentially, while a smaller avoided-crossing gap makes the same sweep much less adiabatic~\cite{zener1932}. Figure~\ref{fig:lz-kz-comparison} contrasts the isolated avoided crossing with the gap closing of a many-body critical point.

Landau--Zener theory is useful for quantum annealing when the dynamics near a bottleneck is dominated by two well-isolated levels, the diabatic level separation is approximately linear in time, and the coupling opening the avoided crossing is approximately constant over the relevant interval.  In a complicated many-body spectrum, several avoided crossings may overlap or many low-energy states may participate, and a single two-level Landau--Zener description then becomes inadequate.

\subsection{Why an isolated avoided crossing reduces to two levels}
Suppose two instantaneous eigenvalues approach one another much more closely than either approaches the rest of the spectrum.  Over a sufficiently narrow interval around the bottleneck, the dynamics can be projected onto the two-dimensional subspace spanned by those levels, provided the couplings to the remaining levels are negligible on the sweep timescale.  After subtracting an irrelevant multiple of the identity and choosing a convenient basis in that subspace, the effective Hamiltonian (including the coupling from the time derivatives of the basis vectors, as in Eq.~\eqref{eq:derivative-coupling}, if the chosen basis varies with time) has the general form
\begin{equation}
    H_{\mathrm{eff}}(t)
    =\frac12\bigl[\varepsilon(t)Z+\Delta_x(t)X+\Delta_y(t)Y\bigr].
    \label{eq:generic-two-level-crossing}
\end{equation}
A phase rotation around $Z$ makes the transverse coupling real at the crossing, and a Taylor expansion of the detuning gives
\begin{equation}
    \varepsilon(t)\simeq v(t-t_c),
    \qquad
    \Delta_x(t)\simeq\Delta,
\end{equation}
when the coupling varies slowly on the crossing time scale.  Shifting the origin to $t_c$ then produces Eq.~\eqref{eq:lz-hamiltonian}.  The Landau--Zener formula thus provides a local approximation for generic isolated avoided crossings.

The approximation can fail for three distinct reasons: nearby levels invalidate the two-state projection, strongly nonlinear sweeps invalidate the linear-detuning approximation, and a rapidly varying transverse coupling invalidates the assumption of constant $\Delta$.  Finite initial and final times introduce additional corrections when the evolution does not begin and end sufficiently far from the avoided crossing.

\section{Many-body gaps and quantum phase transitions}
\index{Quantum phase transition}\index{Spectral gap!many-body systems}%
\label{sec:adiabatic-manybody}
The main challenge of many-body adiabatic preparation is that the spectral gap may shrink with system size.  Suppose the Hamiltonian depends on a control parameter $g$ and crosses a quantum critical point at $g=g_c$.  In the thermodynamic limit, a continuous quantum phase transition is accompanied by a diverging correlation length
\begin{equation}
    \xi\sim |\epsilon|^{-\nu},
    \qquad
    \epsilon=\frac{g-g_c}{g_*},
    \label{eq:critical-xi}
\end{equation}
and a vanishing characteristic excitation gap
\begin{equation}
    \Delta\sim \xi^{-z}
    \sim |\epsilon|^{z\nu}.
    \label{eq:critical-gap}
\end{equation}
Here $\nu$ is the correlation-length exponent and $z$ is the dynamical critical exponent. The constant $g_*>0$ is a fixed control-parameter scale (one may choose $|g_c|$ when $g_c\neq0$).

At finite size $L$, an exact closing is usually replaced by a size-dependent minimum gap.  Near a continuous critical point one commonly finds
\begin{equation}
    g_{\min}(L)\sim L^{-z},
    \label{eq:finite-size-gap-scaling}
\end{equation}
up to model-dependent corrections.  The inverse-gap dependence of the adiabatic condition can imply a runtime that grows with system size.  At first-order transitions or tunneling bottlenecks, avoided-crossing gaps can become exponentially small in the system size, although this behavior is not a universal theorem for every first-order transition.

For optimization, this gap scaling directly affects the time required to obtain the target ground state with a fixed success probability.  If a single run of duration $T$ succeeds with probability $p_s(T)$ and repeated independent runs are allowed, the minimum integer number of repetitions required to reach a target confidence $0<p_{\mathrm{tar}}<1$ is, for $0<p_s(T)<1$,
\begin{equation}
    R(T)=
    \left\lceil
    \frac{\ln(1-p_{\mathrm{tar}})}{\ln[1-p_s(T)]}
    \right\rceil.
\end{equation}
If $p_s(T)=1$, one run suffices; if $p_s(T)=0$, no finite number of repetitions reaches a nonzero target confidence. The corresponding time-to-solution is
\begin{equation}
    \operatorname{TTS}(T)=T\,R(T).
    \label{eq:tts-definition}
\end{equation}
When the closing gap is associated with dynamically coupled excitations, the runtime required to maintain a fixed ground-state success probability can diverge in the thermodynamic limit. The corresponding TTS depends on the finite-time success probability and on the chosen schedule.

\section{The Kibble--Zurek mechanism}
\index{Kibble--Zurek mechanism}%
\label{sec:adiabatic-kzm}
The Kibble--Zurek mechanism describes slow driving through a continuous critical point when the low-energy many-body spectrum cannot be reduced to one isolated avoided crossing.  The starting point is the critical slowing down associated with Eq.~\eqref{eq:critical-gap}.  The intrinsic reaction time scales as
\begin{equation}
    \tau_{\mathrm{rel}}
    \sim \Delta^{-1}
    \sim |\epsilon|^{-z\nu}.
    \label{eq:kz-relaxation-time}
\end{equation}
Even in a closed quantum system this time scale measures how rapidly low-energy amplitudes can adjust to a changing Hamiltonian~\cite{dziarmaga2010}.

Consider a linear passage through the critical point,
\begin{equation}
    \epsilon(t)=\frac{t}{\tau_Q},
    \label{eq:kz-linear-quench}
\end{equation}
where $\tau_Q$ sets the quench time.  The time scale on which the control parameter itself changes is
\begin{equation}
    \tau_{\mathrm{drive}}
    =\left|\frac{\epsilon}{\dot\epsilon}\right|
    =|t|.
\end{equation}
Far from criticality, $\tau_{\mathrm{rel}}\ll\tau_{\mathrm{drive}}$ and the state can approximately follow the instantaneous ground state.  Close to the critical point, $\tau_{\mathrm{rel}}$ becomes too large.  The crossover is estimated from
\begin{equation}
    \tau_{\mathrm{rel}}(\hat t)
    \sim |\hat t|.
    \label{eq:kz-freeze-condition}
\end{equation}
Using Eqs.~\eqref{eq:kz-relaxation-time} and \eqref{eq:kz-linear-quench} gives
\begin{equation}
    \hat t\sim
    \tau_Q^{\frac{z\nu}{1+z\nu}},
    \qquad
    \hat\epsilon\sim
    \tau_Q^{-\frac{1}{1+z\nu}}.
    \label{eq:kz-freeze-scales}
\end{equation}
The correlation length at freeze-out is therefore
\begin{equation}
    \hat\xi
    \sim \hat\epsilon^{-\nu}
    \sim \tau_Q^{\frac{\nu}{1+z\nu}}.
    \label{eq:kz-correlation-length}
\end{equation}
If independently chosen domains of size $\hat\xi$ generate defects or quasiparticles, their density scales as
\begin{equation}
    n_{\mathrm{ex}}
    \sim \hat\xi^{-d}
    \sim \tau_Q^{-\frac{d\nu}{1+z\nu}},
    \label{eq:kz-defect-scaling}
\end{equation}
where $d$ is the spatial dimension. In a finite system the scaling window requires the freeze-out length $\hat\xi$ to be smaller than the system size. At still slower rates the finite-size gap cuts off this critical scaling.

The Kibble--Zurek result is a scaling law rather than an exact excitation probability.  It applies most naturally to continuous quantum phase transitions with universal low-energy scaling and a ramp slow enough that the dynamics is controlled by the critical region.  It is not the appropriate description of an isolated finite-gap avoided crossing.  Conversely, a single Landau--Zener model is generally insufficient when an extensive set of low-energy modes becomes critical.

The two viewpoints can nevertheless meet.  In some integrable many-body models, such as the one-dimensional transverse-field Ising chain, a momentum-space transformation decomposes the dynamics into independent two-level modes.  Each mode undergoes a Landau--Zener-like passage, while the sum over modes produces the Kibble--Zurek scaling of the total excitation density.  This provides a useful bridge between the microscopic avoided-crossing picture and the collective critical picture. The Ising-chain results are derived in Refs.~\cite{zurek2005,dziarmaga2005}.

\section{When Landau--Zener and Kibble--Zurek are useful in quantum annealing}
\label{sec:lz-vs-kz}
The two models answer different questions.

\paragraph{Landau--Zener regime.}
A Landau--Zener approximation is appropriate when one bottleneck is controlled by two levels that are well separated from the rest of the spectrum.  The local spectrum should resemble an avoided crossing, and the parameter sweep should be approximately linear over the interval in which the two states mix strongly.  The model then estimates the probability of making a transition at that bottleneck.

\paragraph{Kibble--Zurek regime.}
The Kibble--Zurek mechanism is appropriate when the annealing path crosses or approaches a continuous many-body quantum critical point and an entire low-energy sector becomes slow.  The relevant observable is often a density of excitations, defects, or residual energy, and the prediction is a power-law dependence on the annealing time.

\paragraph{Outside both limits.}
Disordered optimization Hamiltonians may contain many small avoided crossings, first-order transitions, glassy bottlenecks, or strongly interacting excited states.  In these cases neither one universal Landau--Zener probability nor the standard Kibble--Zurek scaling is guaranteed.  The full finite-size spectrum and the relevant matrix elements must then be examined directly or numerically.

\section{Perspective}
The discussion so far assumes perfectly isolated unitary dynamics.  Two natural extensions arise when finite runtime becomes a limiting resource.  One can modify the coherent driving protocol so that diabatic transitions are canceled or strongly suppressed, or one can study how coupling to an environment changes adiabatic preparation.  The first direction leads to counterdiabatic driving and shortcuts to adiabaticity; the second requires a separate open-system adiabatic framework.  

\section{Conclusions}
Adiabatic state preparation transports an easily prepared eigenstate along a continuous path of Hamiltonians.  The time dependence of the instantaneous eigenbasis generates off-diagonal couplings, and Eq.~\eqref{eq:derivative-coupling} relates those couplings directly to $H'(s)$ and to spectral energy differences.  After the dynamical phases are taken into account, the accumulated excitation amplitude is suppressed by the runtime, leading to the familiar inverse-gap-squared dependence in practical adiabatic criteria.

The mechanism can be illustrated with few-level systems.  A single qubit follows a rotating effective field, while an interacting two-qubit interpolation can transform a product ground state into a Bell state without closing the gap.  Landau--Zener theory describes an isolated avoided crossing.  In a many-body system, quantum criticality can produce size-dependent gap closing and critical slowing down; the Kibble--Zurek mechanism then predicts how the density of excitations scales with the sweep time.  The practical cost of adiabatic preparation is consequently determined by the complete path, its schedule, the relevant spectral gaps, and the matrix elements that couple instantaneous eigenstates.

\chapterguide{
\item Understand how time-dependent Hamiltonians differ from time-independent evolution and why time ordering is required in general.
\item Be able to derive the instantaneous-basis coupling $\braket{m|n'}=\bra mH'\ket n/(E_n-E_m)$ and the leading adiabatic condition.
\item Know how QUBO problems map to Ising problem Hamiltonians and how a transverse-field driver provides an easy initial ground state.
\item Distinguish the roles of an isolated Landau--Zener avoided crossing and a many-body Kibble--Zurek critical region.
\item Understand why closing spectral gaps obstruct scalable adiabatic ground-state preparation.
}{
\item \par Give a piecewise-constant qubit Hamiltonian for which reversing the order of two time intervals changes the propagator. Under what commutation condition is an ordinary exponential of the integrated Hamiltonian sufficient?
\item Where do the first and second inverse powers of the energy gap enter the adiabatic derivation?
\item Why can a symmetry-protected level crossing be dynamically harmless while a small avoided crossing in the same symmetry sector is dangerous?
\item Under what spectral conditions is a Landau--Zener description appropriate?  When is Kibble--Zurek scaling more natural?
}{
\item \par For $H(s)=-a(1-s)X-bsZ$ with $a,b>0$, find the instantaneous gap, its minimum, and the value of $s$ at that minimum. How does an imbalance of the endpoint fields move the minimum?
\item \par Compare the ramps $s(u)=u$ and $s(u)=3u^2-2u^3$, with $u=t/T$, along the same smooth gapped Hamiltonian path. Use the boundary term in Eq.~\eqref{eq:cm-integration-by-parts} to explain what changes in the leading final-time transition amplitude.
\item \par For the Bell-preparation Hamiltonian of Eq.~\eqref{eq:bell-prep-interpolation}, check whether an added term $h Z_A$ preserves the symmetry $X_AX_B$. Explain why the symmetry-sector gap alone is no longer sufficient to analyze the dynamics when $h\ne0$.
\item \par Generalize the freeze-out argument in Sec.~\ref{sec:adiabatic-kzm} to the ramp $\epsilon(t)=\operatorname{sgn}(t)|t/\tau_Q|^r$ with $r>0$. Determine the scaling of the freeze-out length and defect density with $\tau_Q$ and recover the linear-ramp result.
}

\chapter[Counterdiabatic Driving]{Counterdiabatic Driving and Shortcuts to Adiabaticity}
\label{chap:shortcuts}

\section{Introduction}
\index{AGP|see{Adiabatic gauge potential (AGP)}}%
Adiabatic state preparation provides a conceptually simple route to a target eigenstate: prepare an eigenstate of an initial Hamiltonian and deform the Hamiltonian slowly enough that transitions to other instantaneous eigenspaces remain suppressed. The difficulty is contained in the words ``slowly enough''. The required runtime becomes large when the spectrum develops a small gap, and in many-body problems the minimum gap may shrink rapidly with system size. Even when the asymptotic theorem guarantees convergence, a runtime that is formally sufficient may be impractical.

Counterdiabatic driving addresses the same preparation problem from a different direction. Instead of reducing the speed until the nonadiabatic couplings become ineffective, one adds an auxiliary Hamiltonian that cancels those couplings. In the ideal construction the state follows the instantaneous eigenstates of a chosen reference Hamiltonian exactly, even at finite driving speed. The resulting evolution is often called \emph{transitionless driving}.

Throughout the chapter we distinguish three operators:
\begin{equation}
 H_0(t) \quad \text{reference Hamiltonian},
 \qquad
 H_{\mathrm{CD}}(t) \quad \text{counterdiabatic term},
\end{equation}
and
\begin{equation}
 H_{\mathrm{tot}}(t)=H_0(t)+H_{\mathrm{CD}}(t),
 \label{eq:cd-total-hamiltonian}
\end{equation}
which generates the evolution actually implemented. The target path is defined by the instantaneous eigenstates of $H_0(t)$; the role of $H_{\mathrm{CD}}(t)$ is to keep the dynamics on that path.

Counterdiabatic driving is one member of the broader family of \emph{shortcuts to adiabaticity}: finite-time protocols designed to reproduce the result of an adiabatic process without requiring the adiabatic runtime~\cite{guery-odelyn:sta}. Here we concentrate on the counterdiabatic construction because it exposes the origin of diabatic transitions directly and leads naturally to systematic approximations for many-body systems.

\section{The Hamiltonian in a moving eigenbasis}
\index{Moving eigenbasis}%
\label{sec:cd-moving-frame}
Let the nondegenerate instantaneous spectrum of the reference Hamiltonian be
\begin{equation}
 H_0(t)\ket{n(t)}=E_n(t)\ket{n(t)},
 \qquad
 \braket{m(t)|n(t)}=\delta_{mn}.
 \label{eq:cd-instantaneous-eigenproblem}
\end{equation}
Choose the basis at $t=0$ as a fixed reference and define the unitary
\begin{equation}
 U(t)=\sum_n \ket{n(t)}\bra{n(0)}.
 \label{eq:cd-frame-unitary}
\end{equation}
It maps the fixed reference basis onto the instantaneous eigenbasis. Introduce the moving-frame state
\begin{equation}
 \ket{\phi(t)}=U^\dagger(t)\ket{\psi(t)}.
 \label{eq:cd-moving-state}
\end{equation}
Starting from
\begin{equation}
 \ii\partial_t\ket{\psi(t)}=H_0(t)\ket{\psi(t)},
\end{equation}
and differentiating Eq.~\eqref{eq:cd-moving-state},
\begin{align}
 \ii\partial_t\ket\phi
 &=\ii\dot U^\dagger\ket\psi+\ii U^\dagger\ket{\dot\psi}
 \nonumber\\
 &=\ii\dot U^\dagger U\ket\phi+U^\dagger H_0U\ket\phi.
\end{align}
Differentiating $U^\dagger U=\id$ gives $\dot U^\dagger U=-U^\dagger\dot U$, so
\begin{equation}
 \ii\partial_t\ket\phi
 =\left[H_d(t)-\ii U^\dagger(t)\dot U(t)\right]\ket\phi,
 \label{eq:cd-moving-frame-hamiltonian}
\end{equation}
where
\begin{equation}
 H_d(t)=U^\dagger H_0U
 =\sum_n E_n(t)\proj{n(0)}
 \label{eq:cd-diagonal-hamiltonian}
\end{equation}
is diagonal in the fixed reference basis.

The second term in Eq.~\eqref{eq:cd-moving-frame-hamiltonian} appears solely because the basis itself changes with time. Its matrix elements are
\begin{equation}
 \bra{m(0)}\left[-\ii U^\dagger\dot U\right]\ket{n(0)}
 =-\ii\braket{m(t)|\dot n(t)}.
 \label{eq:cd-frame-couplings}
\end{equation}
For $m\neq n$ these are exactly the nonadiabatic couplings encountered in the adiabatic theorem. If the Hamiltonian changes slowly, they are small compared with the dynamical phase accumulation and transitions are suppressed. At finite speed they mix different instantaneous eigenstates.

The diagonal elements have a different role. Since normalization implies
\begin{equation}
 \braket{n|\dot n}+\braket{\dot n|n}=0,
\end{equation}
$\braket{n|\dot n}$ is purely imaginary. Its integral gives the geometric phase. Thus the moving-frame correction contains both a diagonal geometric connection and off-diagonal terms responsible for transitions. Counterdiabatic driving is constructed to cancel the latter.

\section{Exact transitionless driving}
\index{Counterdiabatic driving}\index{Transitionless driving}%
\label{sec:exact-transitionless}
Suppose that an auxiliary Hamiltonian is added to $H_0$. In the moving frame,
\begin{equation}
 H_{\mathrm{tot}}^{(d)}
 =H_d-\ii U^\dagger\dot U+U^\dagger H_{\mathrm{CD}}U.
 \label{eq:cd-total-moving-frame}
\end{equation}
To eliminate transitions, it is sufficient to choose $H_{\mathrm{CD}}$ so that its off-diagonal matrix elements cancel those of $-\ii U^\dagger\dot U$. A convenient gauge-invariant choice is
\begin{equation}
 H_{\mathrm{CD}}(t)
 =\ii\sum_n\left[
 \ket{\dot n(t)}\bra{n(t)}
 -\braket{n(t)|\dot n(t)}\proj{n(t)}
 \right].
 \label{eq:exact-cd-hamiltonian-revised}
\end{equation}
The subtraction removes the diagonal part. This is the phase-invariant transitionless Hamiltonian introduced in Ref.~\cite{berry:cd}. Therefore
\begin{equation}
 \bra m H_{\mathrm{CD}}\ket n
 =\ii\braket{m|\dot n},
 \qquad m\neq n,
 \label{eq:cd-offdiag-cancellation}
\end{equation}
and the off-diagonal matrix elements of Eq.~\eqref{eq:cd-total-moving-frame} vanish exactly.

In the parallel-transport gauge,
\begin{equation}
 \braket{n(t)|\dot n(t)}=0,
\end{equation}
Eq.~\eqref{eq:exact-cd-hamiltonian-revised} simplifies to
\begin{equation}
 H_{\mathrm{CD}}(t)=\ii\sum_n\ket{\dot n(t)}\bra{n(t)}.
 \label{eq:cd-parallel-transport}
\end{equation}
The operator is Hermitian. Indeed, differentiating completeness,
\begin{equation}
 \sum_n\proj{n(t)}=\id,
\end{equation}
gives
\begin{equation}
 \sum_n\left(\ket{\dot n}\bra n+\ket n\bra{\dot n}\right)=0,
\end{equation}
which implies that $\sum_n\ket{\dot n}\bra n$ is anti-Hermitian.

\begin{theorem}[Transitionless driving]
Let $H_0(t)$ have a differentiable nondegenerate instantaneous basis $\{\ket{n(t)}\}$. Under the total Hamiltonian in Eq.~\eqref{eq:cd-total-hamiltonian}, with $H_{\mathrm{CD}}$ given by Eq.~\eqref{eq:exact-cd-hamiltonian-revised}, an initial instantaneous eigenstate $\ket{n(0)}$ evolves as
\begin{equation}
 \ket{\psi_n(t)}
 =\exp\!\left[-\ii\int_0^t E_n(t')\dd t'\right]
 \exp\!\left[-\int_0^t\braket{n(t')|\dot n(t')}\dd t'\right]
 \ket{n(t)}.
 \label{eq:transitionless-solution-revised}
\end{equation}
Hence its population in the instantaneous eigenbasis of $H_0(t)$ is constant for any differentiable schedule.
\end{theorem}

\begin{proof}
Differentiate Eq.~\eqref{eq:transitionless-solution-revised}. Omitting the common phase factor for one line,
\begin{equation}
 \ii\partial_t\ket{\psi_n}
 =E_n\ket n
 +\ii\left(\ket{\dot n}-\braket{n|\dot n}\ket n\right).
\end{equation}
The first term is $H_0\ket n$. From Eq.~\eqref{eq:exact-cd-hamiltonian-revised},
\begin{equation}
 H_{\mathrm{CD}}\ket n
 =\ii\left(\ket{\dot n}-\braket{n|\dot n}\ket n\right).
\end{equation}
Thus
\begin{equation}
 \ii\partial_t\ket{\psi_n}
 =(H_0+H_{\mathrm{CD}})\ket{\psi_n},
\end{equation}
which proves the result. The argument extends by linearity to arbitrary superpositions of the instantaneous eigenstates.
\end{proof}

The construction is exact, but ``arbitrarily fast'' requires a qualification: shortening the protocol generally increases the amplitude and bandwidth required from $H_{\mathrm{CD}}$. If the available control Hamiltonians or their norms are bounded, a nonzero minimum time remains.

\section{Spectral formula and the adiabatic gauge potential}
\index{Adiabatic gauge potential (AGP)}%
\index{Adiabatic gauge potential (AGP)!spectral formula}%
\label{sec:agp}
The form in Eq.~\eqref{eq:exact-cd-hamiltonian-revised} is written in terms of derivatives of eigenvectors. We retain the differentiable, nondegenerate spectrum assumed above. It can be converted into a formula involving derivatives of the Hamiltonian. Differentiating
\begin{equation}
 H_0(\lambda)\ket{n(\lambda)}=E_n(\lambda)\ket{n(\lambda)}
\end{equation}
and projecting onto $\bra m$ gives, for $m\neq n$,
\begin{equation}
 \braket{m|\partial_\lambda n}
 =\frac{\bra m\partial_\lambda H_0\ket n}{E_n-E_m}.
 \label{eq:agp-derivative-identity}
\end{equation}
If the time dependence enters through a control parameter $\lambda(t)$,
\begin{equation}
 H_0(t)=H_0[\lambda(t)],
\end{equation}
then
\begin{equation}
 H_{\mathrm{CD}}(t)=\dot\lambda(t)A_\lambda,
 \label{eq:cd-agp-definition}
\end{equation}
where the \emph{adiabatic gauge potential} is chosen with vanishing diagonal matrix elements and has
\begin{equation}
 \boxed{
 \bra m A_\lambda\ket n
 =\ii\frac{\bra m\partial_\lambda H_0\ket n}{E_n-E_m},
 \qquad m\neq n.}
 \label{eq:agp-spectral-revised}
\end{equation}
Equivalently,
\begin{equation}
 A_\lambda
 =\ii\sum_{m\neq n}
 \ket m
 \frac{\bra m\partial_\lambda H_0\ket n}{E_n-E_m}
 \bra n.
 \label{eq:agp-operator-spectral}
\end{equation}

The name ``gauge potential'' reflects its role as the generator of changes of the instantaneous basis. For an infinitesimal parameter displacement,
\begin{equation}
 \ket{n(\lambda+\dd\lambda)}
 =\ket{n(\lambda)}-\ii\dd\lambda\,A_\lambda\ket{n(\lambda)}
 +\text{phase component}+O(\dd\lambda^2).
 \label{eq:agp-generator-meaning}
\end{equation}
The off-diagonal part of $A_\lambda$ therefore tells us how the eigenspaces rotate in Hilbert space as the control parameter changes. The counterdiabatic Hamiltonian applies precisely this infinitesimal rotation at the physical rate $\dot\lambda$.

Only the off-diagonal part of $A_\lambda$ is fixed by transitionless driving. One may add any Hermitian operator diagonal in the instantaneous eigenbasis,
\begin{equation}
 A_\lambda\longrightarrow A_\lambda+D_\lambda,
 \qquad [D_\lambda,H_0]=0,
 \label{eq:agp-gauge-freedom}
\end{equation}
without reintroducing transitions.\index{Adiabatic gauge potential (AGP)!gauge freedom} This changes phases but not instantaneous populations. The convention in Eq.~\eqref{eq:agp-operator-spectral} sets this diagonal freedom to zero.

A basis-independent equation follows directly from Eq.~\eqref{eq:agp-spectral-revised}. Define
\begin{equation}
 G_\lambda(A)
 =\partial_\lambda H_0+\ii[A,H_0].
 \label{eq:agp-residual-revised}
\end{equation}
For $m\neq n$,
\begin{align}
 \bra mG_\lambda(A_\lambda)\ket n
 &=\bra m\partial_\lambda H_0\ket n
 +\ii(E_n-E_m)\bra mA_\lambda\ket n
 \nonumber\\
 &=0.
\end{align}
Hence
\begin{equation}
 \boxed{[H_0,G_\lambda(A_\lambda)]=0.}
 \label{eq:agp-commutator-condition}
\end{equation}
For a nondegenerate spectrum this means that $G_\lambda(A_\lambda)$ is diagonal in the instantaneous energy basis. Equation~\eqref{eq:agp-commutator-condition} will be the starting point for the variational construction.

\section{Two-level example: the Landau--Zener Hamiltonian}
\index{Counterdiabatic driving!two-level system}%
\label{sec:cd-landau-zener}
Consider the reference Hamiltonian
\begin{equation}
 H_0(\lambda)=\frac12\left(\Delta X+\lambda Z\right),
 \qquad \Delta>0,
 \label{eq:cd-lz-reference}
\end{equation}
with a time-dependent detuning $\lambda(t)$. For $\lambda(t)=vt$ this is the Landau--Zener model discussed in Sec.~\ref{sec:adiabatic-landau-zener}. Introduce
\begin{equation}
 \Omega(\lambda)=\sqrt{\Delta^2+\lambda^2},
 \qquad
 \sin\theta=\frac{\Delta}{\Omega},
 \qquad
 \cos\theta=\frac{\lambda}{\Omega}.
\end{equation}
These relations fix a continuous angle $\theta\in(0,\uppi)$ for $\Delta>0$. We write $\theta=\operatorname{atan2}(\Delta,\lambda)$, where $\operatorname{atan2}(y,x)$ is the polar angle of the vector $(x,y)$ measured from the positive $x$ axis, with the quadrant determined by the signs of both arguments. In particular, $\theta=\uppi/2$ at $\lambda=0$.
Then
\begin{equation}
 H_0=\frac{\Omega}{2}
 \left(\sin\theta\,X+\cos\theta\,Z\right)
 =\frac{\Omega}{2}R_y(\theta)ZR_y^\dagger(\theta),
 \label{eq:lz-rotated-hamiltonian}
\end{equation}
where
\begin{equation}
 R_y(\theta)=\exp\!\left(-\frac{\ii\theta Y}{2}\right).
\end{equation}
The moving basis therefore rotates about the $y$ axis. Since
\begin{equation}
 R_y^\dagger\dot R_y=-\ii\frac{\dot\theta}{2}Y,
\end{equation}
the moving-frame Hamiltonian without counterdiabatic control is
\begin{equation}
 H_d-\ii R_y^\dagger\dot R_y
 =\frac{\Omega}{2}Z-\frac{\dot\theta}{2}Y.
 \label{eq:lz-moving-frame}
\end{equation}
The second term mixes the two instantaneous eigenstates. Its magnitude is proportional to the instantaneous angular speed.

Counterdiabatic driving cancels it by adding
\begin{equation}
 H_{\mathrm{CD}}(t)=\frac{\dot\theta(t)}{2}Y.
 \label{eq:lz-cd-theta}
\end{equation}
Because
\begin{equation}
 \theta(\lambda)=\operatorname{atan2}(\Delta,\lambda),
 \qquad
 \partial_\lambda\theta
 =-\frac{\Delta}{\lambda^2+\Delta^2},
\end{equation}
we obtain
\begin{equation}
 \boxed{
 A_\lambda
 =-\frac{\Delta}{2(\lambda^2+\Delta^2)}Y,}
 \label{eq:lz-exact-agp}
\end{equation}
and
\begin{equation}
 \boxed{
 H_{\mathrm{CD}}(t)
 =-\frac{\Delta\dot\lambda(t)}{2[\lambda(t)^2+\Delta^2]}Y.}
 \label{eq:lz-exact-cd}
\end{equation}
The auxiliary field is perpendicular to the $XZ$ plane containing the reference field. For a linear sweep its norm is largest at the avoided crossing, where the gap is smallest:
\begin{equation}
 \norm{H_{\mathrm{CD}}}_{\lambda=0}
 =\frac{|\dot\lambda|}{2\Delta}.
 \label{eq:lz-cd-peak}
\end{equation}
For a linear sweep, ordinary Landau--Zener dynamics produces a finite excitation probability. With Eq.~\eqref{eq:lz-exact-cd} included, the instantaneous populations of $H_0$ remain constant and that Landau--Zener transition is canceled exactly.

\subsection{Direct check on the instantaneous eigenstates}
For the convention in Eq.~\eqref{eq:lz-rotated-hamiltonian}, choose
\begin{align}
 \ket{e(\theta)}
 &=\cos\frac{\theta}{2}\ket0+\sin\frac{\theta}{2}\ket1,\\
 \ket{g(\theta)}
 &=-\sin\frac{\theta}{2}\ket0+\cos\frac{\theta}{2}\ket1,
\end{align}
with energies $+\Omega/2$ and $-\Omega/2$, respectively. These states satisfy the parallel-transport condition,
\begin{equation}
 \braket{g|\dot g}=\braket{e|\dot e}=0.
\end{equation}
Their derivatives are
\begin{equation}
 \ket{\dot g}=-\frac{\dot\theta}{2}\ket e,
 \qquad
 \ket{\dot e}=\frac{\dot\theta}{2}\ket g.
 \label{eq:lz-eigenstate-derivatives}
\end{equation}
Since
\begin{equation}
 Y\ket g=-\ii\ket e,
 \qquad
 Y\ket e=\ii\ket g,
\end{equation}
Eq.~\eqref{eq:lz-cd-theta} gives
\begin{equation}
 H_{\mathrm{CD}}\ket g=\ii\ket{\dot g},
 \qquad
 H_{\mathrm{CD}}\ket e=\ii\ket{\dot e}.
 \label{eq:lz-direct-cd-check}
\end{equation}
Thus the auxiliary $Y$ field supplies exactly the component of the Schr\"odinger equation required for the eigenvectors themselves to rotate with the reference Hamiltonian. The remaining action of $H_0$ supplies only the dynamical phase. This is the two-level realization of the general proof in Sec.~\ref{sec:exact-transitionless}.

The dependence on protocol duration is also explicit. If the same path is traversed with $\lambda(t)=\lambda(s)$ and $s=t/T$, then
\begin{equation}
 \dot\lambda(t)=\frac{1}{T}\lambda'(s),
 \qquad
 H_{\mathrm{CD}}(t)=\frac{1}{T}\lambda'(s)A_\lambda.
 \label{eq:cd-runtime-scaling}
\end{equation}
For large $T$ the auxiliary term vanishes as $1/T$ and the reference Hamiltonian becomes adiabatic by itself. Counterdiabatic driving therefore connects continuously to the ordinary adiabatic limit; its role is largest precisely when the protocol is accelerated.

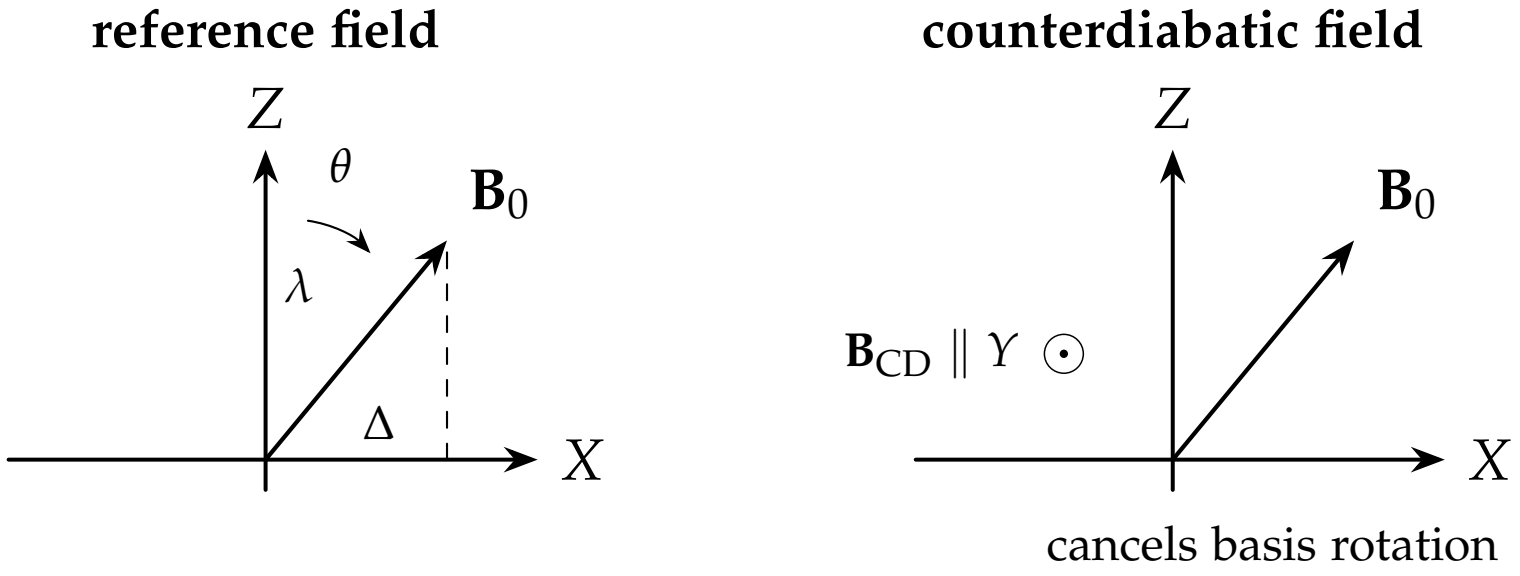
\begin{figure}[tb]
\centering
\begin{tikzpicture}[x=1cm,y=1cm]
\begin{scope}[xshift=-3.0cm]
\node[qpaneltitle] at (0,2.85) {reference field};
\draw[qarr] (-1.7,0) -- (1.8,0) node[right] {$X$};
\draw[qarr] (0,-0.2) -- (0,2.05) node[above] {$Z$};
\draw[thick,->] (0,0) -- (1.20,1.45) node[above right] {$\mathbf B_0$};
\draw[dashed] (1.20,0) -- (1.20,1.45);
\node[qlabel] at (0.75,0.25) {$\Delta$};
\node[qlabel] at (0.22,1.15) {$\lambda$};
\draw[->] (0.28,1.58) arc[start angle=82,end angle=43,radius=0.70];
\node[qlabel] at (0.50,1.95) {$\theta$};
\end{scope}
\begin{scope}[xshift=3.0cm]
\node[qpaneltitle] at (0,2.85) {counterdiabatic field};
\draw[qarr] (-1.7,0) -- (1.8,0) node[right] {$X$};
\draw[qarr] (0,-0.2) -- (0,2.05) node[above] {$Z$};
\draw[thick,->] (0,0) -- (1.20,1.45) node[above right] {$\mathbf B_0$};
\node at (-0.72,0.70) {$\odot$};
\node[qlabel,left] at (-0.88,0.70) {$\mathbf B_{\mathrm{CD}}\parallel Y$};
\node[qlabel] at (0.66,-0.55) {cancels basis rotation};
\end{scope}
\end{tikzpicture}
\caption{Two-level counterdiabatic driving. The reference field $\mathbf B_0=(\Delta,0,\lambda)$ rotates in the $XZ$ plane as $\lambda$ changes. The moving eigenbasis generates a transition term proportional to $Y$. The counterdiabatic field points along the perpendicular direction and cancels this term. The operator directions are shown schematically.}
\label{fig:cd-lz-field}
\end{figure}

A compact vector form is useful for a general two-level Hamiltonian
\begin{equation}
 H_0=\frac12\mathbf B(\lambda)\cdot\bm\sigma.
\end{equation}
The zero-diagonal AGP is
\begin{equation}
 A_\lambda
 =\frac{\mathbf B\times\partial_\lambda\mathbf B}
 {2|\mathbf B|^2}\cdot\bm\sigma.
 \label{eq:qubit-agp-vector}
\end{equation}
For $\mathbf B=(\Delta,0,\lambda)$, Eq.~\eqref{eq:qubit-agp-vector} reduces immediately to Eq.~\eqref{eq:lz-exact-agp} (Fig.~\ref{fig:cd-lz-field}).

\section{Why the exact construction becomes difficult}
\label{sec:cd-exact-limitations}
The spectral expression in Eq.~\eqref{eq:agp-operator-spectral} solves the transition problem formally, but several features make it unsuitable as a direct many-body prescription.

\paragraph{Spectral information.}
The exact formula contains all instantaneous eigenstates and all energy differences. Computing this information is already exponentially difficult for a generic interacting many-body Hamiltonian.

\paragraph{Small gaps.}
The matrix elements of the AGP contain denominators $E_n-E_m$. Near an avoided crossing or a many-body critical region, the required operator can become large. This reproduces in a different form the same spectral bottleneck that makes ordinary adiabatic evolution slow.

\paragraph{Nonlocality.}
Even when $H_0$ contains only local interactions, the exact AGP generally develops operators with increasing spatial support. An experimentally available control set may therefore fail to contain the exact $A_\lambda$.

\paragraph{Boundary conditions and control strength.}
For a protocol intended to begin and end with the bare reference Hamiltonian, one usually chooses a schedule with
\begin{equation}
 \dot\lambda(0)=\dot\lambda(T)=0,
 \label{eq:cd-boundary-condition}
\end{equation}
so that $H_{\mathrm{CD}}$ vanishes at the endpoints. Very short schedules can still require large intermediate amplitudes. Exact transitionless driving removes diabatic transitions, but it does not remove constraints on available energy, bandwidth, or control operators.

These limitations motivate an approximate problem: within a restricted set of implementable operators, find the auxiliary term that cancels as much of the diabatic coupling as possible.

\section{Variational adiabatic gauge potentials}
\index{Adiabatic gauge potential (AGP)!variational principle}%
\label{sec:variational-agp}
The operator equation in Eq.~\eqref{eq:agp-commutator-condition} can be turned into a variational principle that does not require diagonalizing $H_0$. Let $A_\lambda^*$ be a trial Hermitian operator and define
\begin{equation}
 G_\lambda(A_\lambda^*)
 =\partial_\lambda H_0+\ii[A_\lambda^*,H_0].
 \label{eq:variational-G}
\end{equation}
In the exact solution, $G_\lambda$ has no off-diagonal matrix elements in the instantaneous energy basis. Consider the Hilbert--Schmidt action
\begin{equation}
 \mathcal S[A_\lambda^*]
 =\Tr\!\left[G_\lambda(A_\lambda^*)^2\right].
 \label{eq:variational-action}
\end{equation}
Because $G_\lambda$ is Hermitian, this is its squared Hilbert--Schmidt norm. This variational formulation is due to Sels and Polkovnikov~\cite{polkovnikov:pnas}.

To see why minimizing Eq.~\eqref{eq:variational-action} finds the AGP, write it in the eigenbasis of $H_0$:
\begin{equation}
 \mathcal S
 =\sum_n |\partial_\lambda E_n|^2
 +\sum_{m\neq n}
 \left|
 \bra m\partial_\lambda H_0\ket n
 +\ii(E_n-E_m)\bra mA_\lambda^*\ket n
 \right|^2.
 \label{eq:variational-action-spectral}
\end{equation}
The first sum is independent of the trial operator. The second is nonnegative and vanishes when the off-diagonal matrix elements satisfy Eq.~\eqref{eq:agp-spectral-revised}. Thus the unrestricted minimum is attained by an exact AGP, up to the diagonal gauge freedom.

The same result follows directly by variation. Under $A_\lambda^*\to A_\lambda^*+\delta A$,
\begin{equation}
 \delta G_\lambda=\ii[\delta A,H_0].
\end{equation}
Hence
\begin{align}
 \delta\mathcal S
 &=2\Tr\!\left(G_\lambda\,\delta G_\lambda\right)
 =2\ii\Tr\!\left(G_\lambda[\delta A,H_0]\right)
 \nonumber\\
 &=2\ii\Tr\!\left([H_0,G_\lambda]\,\delta A\right).
 \label{eq:variational-action-variation}
\end{align}
Stationarity for arbitrary Hermitian $\delta A$ therefore gives
\begin{equation}
 [H_0,G_\lambda]=0,
\end{equation}
which is exactly Eq.~\eqref{eq:agp-commutator-condition}.

\subsection{Restricted operator ansatz}
\index{Adiabatic gauge potential (AGP)!operator ansatz}%
The practical advantage appears when the trial operator is restricted to an accessible basis,
\begin{equation}
 A_\lambda^*=\sum_{j=1}^{K}\alpha_j(\lambda)O_j,
 \label{eq:local-agp-ansatz}
\end{equation}
where the $O_j$ are chosen Hermitian operators, often local or few-body Pauli strings. Define
\begin{equation}
 B_j=\ii[O_j,H_0].
\end{equation}
Then
\begin{equation}
 G_\lambda=\partial_\lambda H_0+\sum_j\alpha_jB_j,
\end{equation}
and the action is a quadratic function of the coefficients. Differentiating with respect to $\alpha_i$ gives
\begin{equation}
 \sum_j M_{ij}\alpha_j=b_i,
 \label{eq:variational-linear-system}
\end{equation}
with
\begin{equation}
 M_{ij}=\Tr(B_iB_j),
 \qquad
 b_i=-\Tr(B_i\,\partial_\lambda H_0).
 \label{eq:variational-matrix-elements}
\end{equation}
The coefficients are therefore obtained from a linear system at each value of $\lambda$. The matrix $M$ is positive semidefinite. If some linear combinations of the $O_j$ commute with $H_0$, the corresponding null directions can be removed before solving the linear system. No instantaneous eigenstates are needed.

If the chosen operator subspace contains an exact AGP, the variational solution reproduces its off-diagonal matrix elements. Otherwise the minimum action within the restricted ansatz remains above the unrestricted minimum. This excess action, rather than the full value of $\mathcal S$, measures the off-diagonal diabatic coupling that cannot be canceled within the ansatz. Enlarging the operator basis can reduce the excess at the cost of more complicated controls. The action weights all transitions; optimizing it need not maximize the final fidelity for a particular initial state or schedule.

\section{Variational solution for the Landau--Zener model}
\index{Adiabatic gauge potential (AGP)!Landau--Zener example}%
\label{sec:variational-lz}
The two-level problem shows the variational method explicitly. For
\begin{equation}
 H_0(\lambda)=\frac12(\Delta X+\lambda Z),
 \qquad
 \partial_\lambda H_0=\frac12 Z,
\end{equation}
choose the one-operator ansatz
\begin{equation}
 A_\lambda^*=\alpha(\lambda)Y.
 \label{eq:lz-var-ansatz}
\end{equation}
Using
\begin{equation}
 [Y,X]=-2\ii Z,
 \qquad
 [Y,Z]=2\ii X,
\end{equation}
we obtain
\begin{align}
 G_\lambda(\alpha)
 &=\frac12 Z+\ii\left[\alpha Y,\frac12(\Delta X+\lambda Z)\right]
 \nonumber\\
 &=\left(\frac12+\alpha\Delta\right)Z-\alpha\lambda X.
 \label{eq:lz-var-G}
\end{align}
Since $\Tr(X^2)=\Tr(Z^2)=2$ and $\Tr(XZ)=0$,
\begin{equation}
 \mathcal S(\alpha)
 =2\left(\frac12+\alpha\Delta\right)^2
 +2\alpha^2\lambda^2.
 \label{eq:lz-var-action}
\end{equation}
Setting $\partial_\alpha\mathcal S=0$ gives
\begin{equation}
 \alpha(\lambda)
 =-\frac{\Delta}{2(\lambda^2+\Delta^2)}.
 \label{eq:lz-var-alpha}
\end{equation}
Therefore
\begin{equation}
 A_\lambda^*=\alpha Y
 =-\frac{\Delta}{2(\lambda^2+\Delta^2)}Y,
\end{equation}
which is exactly Eq.~\eqref{eq:lz-exact-agp}. The simplest local ansatz succeeds because the exact AGP of this two-level Hamiltonian lies entirely along $Y$.

This example also shows how the approximation can fail. If experimental controls were restricted to the span of $X$ and $Z$, then every trial $A_\lambda^*$ would commute with part of the reference field in such a way that the required $Y$ rotation could not be generated. The variational principle would still return the best operator within that restricted space, but the minimum action would remain above the exact value and transitionless evolution would not be possible.

\section{Nested-commutator expansion}
\index{Nested commutator}\index{Adiabatic gauge potential (AGP)!nested commutators}%
\label{sec:nested-commutators}
Choosing a useful local operator basis by inspection becomes difficult in many-body systems. A systematic alternative is generated directly from $H_0$ and $\partial_\lambda H_0$ through nested commutators. We follow the construction in Ref.~\cite{claeys2019}. Define
\begin{equation}
 \operatorname{ad}_{H_0}(O)=[H_0,O].
\end{equation}
A Hermitian ansatz is
\begin{equation}
 A_\lambda^{(\ell)}
 =\ii\sum_{k=1}^{\ell}\alpha_k(\lambda)
 \operatorname{ad}_{H_0}^{\,2k-1}
 \!\left(\partial_\lambda H_0\right).
 \label{eq:nested-commutator-ansatz}
\end{equation}
Only odd numbers of commutators appear because $\operatorname{ad}_{H_0}^{2k-1}(\partial_\lambda H_0)$ is anti-Hermitian for Hermitian $H_0$ and $\partial_\lambda H_0$; multiplication by $\ii$ makes each term Hermitian.

The spectral meaning is simple. In the instantaneous eigenbasis,
\begin{equation}
 \bra m\operatorname{ad}_{H_0}^{p}(O)\ket n
 =(E_m-E_n)^p\bra mO\ket n.
 \label{eq:nested-commutator-spectrum}
\end{equation}
Consequently,
\begin{equation}
 \bra mA_\lambda^{(\ell)}\ket n
 =\ii\bra m\partial_\lambda H_0\ket n
 \sum_{k=1}^{\ell}\alpha_k(E_m-E_n)^{2k-1}.
 \label{eq:nested-polynomial}
\end{equation}
The exact AGP requires an inverse energy difference. The nested-commutator series replaces that inverse function by an odd polynomial over the part of the spectrum relevant to the dynamics. The coefficients are again fixed by minimizing Eq.~\eqref{eq:variational-action}.

The hierarchy has a direct locality interpretation. For finite-range $H_0$ and local terms in $\partial_\lambda H_0$, a commutator can extend the support of a term only through overlapping Hamiltonian terms. Repeated commutators can therefore increase its range and complexity. The nested ansatz spaces give a nonincreasing minimum action as $\ell$ grows.

\subsection[Derivation of the nested-commutator hierarchy]{Derivation of the nested-commutator hierarchy}
\label{sec:optional-nested-derivation}

The nested-commutator ansatz can be motivated without using the spectrum explicitly. In the gauge where the diagonal part of $A_\lambda$ vanishes, the exact matrix elements are proportional to the inverse of the commutator map $\operatorname{ad}_{H_0}$ introduced above, restricted to the off-diagonal operator subspace. Formally, the AGP solves
\begin{equation}
 \ii\operatorname{ad}_{H_0}(A_\lambda)=\left(\partial_\lambda H_0\right)_{\mathrm{off}}.
 \label{eq:formal-commutator-inverse}
\end{equation}
Inverting $\operatorname{ad}_{H_0}$ exactly is as difficult as resolving the full spectrum. A polynomial approximation to its inverse can instead be built from powers of $\operatorname{ad}_{H_0}$. Hermiticity forces the polynomial contributing to $A_\lambda$ to contain odd powers, leading to Eq.~\eqref{eq:nested-commutator-ansatz}.

One can also see why increasing the order improves spectral resolution. For an off-diagonal matrix element with energy difference $\omega_{mn}=E_m-E_n$, the exact kernel is proportional to $-1/\omega_{mn}$, whereas the truncated ansatz uses
\begin{equation}
 f_\ell(\omega)
 =\sum_{k=1}^{\ell}\alpha_k\omega^{2k-1}.
\end{equation}
The variational action minimizes the residual $|1+\omega f_\ell(\omega)|^2$, weighted by the squared matrix elements of $\partial_\lambda H_0$. A low-order approximation can therefore be accurate even without reproducing the inverse function uniformly across the entire spectrum: transitions that carry negligible matrix element weight contribute little to the action.

The same hierarchy can therefore increase the spatial complexity of the control. This gives a useful interpretation of truncation order: it is simultaneously an approximation order in energy space and a locality cutoff in operator space.

\subsection[Landau--Zener example]{Landau--Zener example}

For the Landau--Zener Hamiltonian,
\begin{equation}
 [H_0,\partial_\lambda H_0]
 =\left[\frac12(\Delta X+\lambda Z),\frac12Z\right]
 =-\ii\frac{\Delta}{2}Y.
\end{equation}
Already the first nested-commutator term spans the exact $Y$ direction. Thus $\ell=1$ is sufficient, and variational minimization recovers Eq.~\eqref{eq:lz-exact-agp}.

\section{Approximate counterdiabatic driving in many-body systems}
\index{Counterdiabatic driving!many-body systems}%
\label{sec:local-cd-manybody}
For an interacting system, one usually combines the variational principle with physical restrictions on the available controls. A typical procedure is:
\begin{enumerate}
 \item choose the reference annealing or state-preparation Hamiltonian $H_0(\lambda)$;
 \item construct an ansatz for $A_\lambda^*$ using local operators, symmetry-allowed Pauli strings, or a truncated nested-commutator basis;
 \item determine the variational coefficients from Eq.~\eqref{eq:variational-linear-system};
 \item implement
 \begin{equation}
 H_{\mathrm{tot}}(t)=H_0[\lambda(t)]+\dot\lambda(t)A_\lambda^*;
 \end{equation}
 \item compare the final target fidelity or excitation energy with the protocol using $H_0$ alone.
\end{enumerate}

The exact construction freezes all instantaneous populations. A local approximation does not. Instead, it suppresses the component of the diabatic coupling that overlaps with the chosen operator space. Close to a many-body bottleneck, the variational term can substantially suppress transitions even when the exact counterdiabatic generator is inaccessible.

Symmetry provides useful guidance. If $H_0(\lambda)$ preserves a symmetry and the protocol is intended to remain within a fixed symmetry sector, the ansatz can be restricted to operators with the transformation properties required to couple the relevant instantaneous states. Conversely, omitting an operator direction required by symmetry or control geometry can prevent exact cancellation even when the variational optimization is solved perfectly.

Approximate CD terms also inherit a speed--cost tradeoff. Since
\begin{equation}
 H_{\mathrm{CD}}(t)=\dot\lambda A_\lambda^*,
\end{equation}
compressing the same parameter path into a shorter time increases the auxiliary amplitude. Faster evolution is therefore paid for with stronger or more complex control fields.

\section{Shortcuts, control resources, and state preparation}
\index{Shortcuts to adiabaticity}%
Counterdiabatic driving preserves the instantaneous eigenstate path of a reference Hamiltonian, but it does so by changing the Hamiltonian actually applied. The performance of a protocol must therefore be discussed together with its control resources.

For a fixed schedule, we use the preparation fidelity of Eq.~\eqref{eq:prep-fidelity} with the desired final reference eigenstate as target,
\begin{equation}
 F_{\mathrm{prep}}(T)=\abs{\braket{\psi_{\mathrm{tar}}|\psi(T)}}^2.
\end{equation}
One may also compare the residual energy with respect to the final reference Hamiltonian,
\begin{equation}
 \epsilon_{\mathrm{res}}
 =\bra{\psi(T)}H_0(1)\ket{\psi(T)}-E_0(1).
\end{equation}
Exact CD gives unit fidelity for the intended instantaneous eigenstate under the assumptions of the construction. A successful approximate CD protocol reduces diabatic error at fixed runtime and can allow a shorter runtime at fixed accuracy.

These improvements do not come without cost. Depending on the platform, relevant constraints may include peak operator norm, integrated control power, bandwidth, the number of independently tunable couplings, or the spatial range of the required interactions. Two protocols with the same final fidelity can therefore have very different experimental complexity.

The broader family of shortcuts to adiabaticity contains other strategies, including inverse engineering and fast-forward constructions. Their common purpose is to reach the outcome of a slow reference process in a shorter time. Counterdiabatic driving is distinguished by the fact that it starts from the instantaneous eigenstates of a specified reference Hamiltonian and cancels their diabatic couplings explicitly.

\section{Conclusions}
Adiabatic transport fails at finite speed because the instantaneous eigenbasis itself moves. In that basis, the connection term $-\ii U^\dagger\dot U$ contains off-diagonal matrix elements that transfer amplitude between instantaneous eigenstates. Counterdiabatic driving adds the opposite off-diagonal term and makes the chosen reference evolution transitionless.

The adiabatic gauge potential packages this construction into the generator of parameter-dependent basis rotations. Its exact spectral form contains inverse energy gaps and usually becomes nonlocal in many-body systems. The variational formulation replaces the spectral problem by the minimization of a Hilbert--Schmidt action over an accessible operator space. Local ansatzes and nested-commutator expansions provide systematic approximations whose accuracy can be improved by enlarging the control space, at the price of more complicated operators.

At a two-level avoided crossing, the reference field rotates in the $XZ$ plane and the counterdiabatic field points along $Y$. The same geometric idea survives in many-body systems, but the exact generator is generally inaccessible. This is where the variational formulation becomes useful for quantum annealing and finite-time state preparation.

The next chapter considers a different preparation mechanism in which a target state is selected by engineered dissipation rather than by coherent cancellation of diabatic transitions.

\chapterguide{
\item Derive the moving-frame Hamiltonian and identify the connection term that produces nonadiabatic transitions.
\item Know the exact transitionless Hamiltonian and the definition and gauge freedom of the adiabatic gauge potential.
\item Derive the Landau--Zener counterdiabatic term and explain why it is perpendicular to the reference control plane.
\item Understand how the Sels--Polkovnikov variational action turns AGP construction into a linear problem for a restricted operator ansatz.
\item Know why nested commutators provide a systematic hierarchy of increasingly nonlocal approximate gauge potentials.
}{
\item Which part of $-\ii U^\dagger\dot U$ changes instantaneous populations, and which part contributes only phases?
\item Why does a small energy gap make exact counterdiabatic control difficult even though the protocol remains formally transitionless?
\item What is minimized by the variational AGP construction, and why does the unrestricted minimum reproduce the exact AGP?
\item Why can a low-order nested-commutator ansatz work well even when it does not approximate $1/\omega$ uniformly over the entire spectrum?
}{
\item \par For $H_0(\lambda)=(\Delta(\lambda)X+\lambda Z)/2$, with smooth positive $\Delta(\lambda)$, obtain the exact AGP in the gauge used in Eq.~\eqref{eq:lz-exact-agp}. Recover Eq.~\eqref{eq:lz-exact-agp} in the limit of a constant transverse field.
\item \par Take $H_0=J Z_1 Z_2+\lambda(X_1+X_2)$. Compute $[H_0,\partial_\lambda H_0]$ and $[H_0,[H_0,\partial_\lambda H_0]]$ in the Pauli basis. Identify the two-site terms generated from the one-site derivative.
\item \par For a nondegenerate reference Hamiltonian, show explicitly that adding $D_\lambda$ with $[D_\lambda,H_0]=0$ to the exact AGP changes only the diagonal moving-frame Hamiltonian. Can this gauge choice change the final state of an initial superposition of eigenstates?
\item For a fixed path $\lambda(s)$ with $s=t/T$, verify the $1/T$ scaling in Eq.~\eqref{eq:cd-runtime-scaling} and explain why imposing $\lambda'(0)=\lambda'(1)=0$ removes the auxiliary field at the protocol boundaries.
}

\chapter[Dissipative State Preparation]{Dissipative State Preparation}
\label{chap:dissipative-state-preparation}

\section{Introduction}
The preceding state-preparation strategies were based on coherent control. In adiabatic preparation the Hamiltonian is varied slowly enough that the state remains close to a chosen instantaneous eigenspace. Counterdiabatic driving accelerates the same transport by adding a coherent control term that suppresses diabatic transitions. Both approaches remain unitary: if the control fields are switched off, nothing in the dynamics continues to pull an imperfect state back toward the target.

Dissipative state preparation starts from a different idea. Coupling to an environment is usually associated with decoherence, heating, relaxation, and loss of quantum information. Yet irreversible dynamics can also be designed so that unwanted components of the state are removed while a desired state is left invariant. The target then becomes an \emph{attractor} of the dynamics. Preparation does not rely on reaching one special point at one precisely chosen final time; the engineered dynamics may remain active and continuously drive the system back toward the target after small perturbations.

This change of viewpoint is powerful, but it is not free. The useful dissipative channels must themselves be engineered. In practice one needs auxiliary levels or modes, coherent drives, lossy resonators, optical pumping, feedback networks, or other controlled couplings to an environment. Parasitic decay channels remain present and can compete with the engineered ones. The task is therefore not to ``use whatever dissipation is available'', but to design a Lindblad generator whose stationary structure has the desired state as a robust endpoint.

A simple distinction already captures why this is possible. Under a unitary $U$ the trace distance between two states is preserved,
\begin{equation}
 D(U\rho U^\dagger,U\sigma U^\dagger)
 =D(\rho,\sigma),
 \qquad
 D(\rho,\sigma)=\frac12\norm{\rho-\sigma}_1.
 \label{eq:dsp-unitary-distance}
\end{equation}
Two distinct initial states therefore cannot both be contracted toward the same pure target by a fixed unitary evolution. Quantum channels contract trace distance, as shown in Sec.~\ref{sec:dual-channels-ch5}; a dissipative channel can make the distance strictly smaller. A semigroup may erase information about the initial state altogether and drive an entire set of initial conditions to one fixed point. This contraction is the basic mechanism behind dissipative preparation and autonomous stabilization. For general constructions and physical implementations, see Refs.~\cite{verstraete,harrington}.

The goal of this chapter is to turn that idea into a concrete design language. We first recall the notions of stationary and dark states, then solve an engineered single-qubit reset exactly, examine why darkness alone is not enough, and construct an entangled Bell state by stabilizer pumping. We finally discuss how effective jump operators can arise from lossy auxiliaries, how the Liouvillian spectrum sets the convergence time, and what changes in many-body systems.

\section{From noise to reservoir engineering}
\index{Reservoir engineering}\index{Dissipative state preparation}%
Consider a time-independent Lindblad equation
\begin{equation}
 \dot\rho=\Liouv(\rho)
 =-\ii[H,\rho]
 +\sum_\mu \Diss{L_\mu}(\rho),
 \qquad
 \Diss{L}(\rho)
 =L\rho L^\dagger-\frac12\{L^\dagger L,\rho\}.
 \label{eq:dsp-lindblad}
\end{equation}
In earlier applications the operators $L_\mu$ represented unwanted couplings to an uncontrolled environment. Reservoir engineering treats at least part of this list as a design choice. The problem becomes: choose $H$ and $\{L_\mu\}$ so that the desired state has the required stationary and stability properties.

This perspective also clarifies why useful dissipative preparation is necessarily different from simple dephasing. A channel that is unital satisfies
\begin{equation}
 \Phi_t(\id)=\id,
\end{equation}
and therefore leaves the maximally mixed state invariant. By Eq.~\eqref{eq:unital-purity-contract}, a unital quantum channel on the system cannot increase purity. A process that is required to prepare a pure target starting, for example, from $\id/d$ must therefore be nonunital. Amplitude damping irreversibly transfers population toward one preferred state. More sophisticated dissipative preparation schemes generalize this same directional flow to nontrivial, possibly entangled targets.

There are two logically separate design questions:
\begin{enumerate}
 \item \emph{Stationarity:} is the target left invariant by the generator?
 \item \emph{Attractivity:} do all unwanted components decay so that generic initial states actually approach the target?
\end{enumerate}
The first question is algebraic. The second depends on the full Liouvillian dynamics.

\section{Stationary states, dark states, and attractors}
\index{Dark state}\index{Stationary state!attractors}%
Equation~\eqref{eq:ss-right-zero-ch6} introduced stationary states as right zero modes of the Liouvillian. We recall that definition here because stationarity must be distinguished carefully from darkness, uniqueness, and attractivity in a state-preparation problem.
\begin{definition}[Stationary state]
A density operator $\rho_{\mathrm{ss}}$ is stationary if
\begin{equation}
 \Liouv(\rho_{\mathrm{ss}})=0.
 \label{eq:dsp-stationary}
\end{equation}
Equivalently, it is a right zero mode of the Liouvillian.
\end{definition}

A stationary state need not be unique. Pure dephasing already provided an example: every density matrix diagonal in the dephasing basis is stationary, so the long-time state retains information about the initial populations.

\begin{definition}[Dark state]
A pure state $\ket\psi$ is dark for a set of jump operators $\{L_\mu\}$ if
\begin{equation}
 L_\mu\ket\psi=0
 \qquad\text{for every }\mu.
 \label{eq:dsp-dark}
\end{equation}
\end{definition}

Darkness concerns the dissipative part only. The Hamiltonian must also preserve the state.

\begin{proposition}[A sufficient condition for a pure stationary state]
If
\begin{equation}
 L_\mu\ket\psi=0\quad\forall\mu,
 \qquad
 H\ket\psi=E\ket\psi,
 \label{eq:dsp-dark-stationary-condition}
\end{equation}
then $\rho_\psi=\proj\psi$ is stationary.
\end{proposition}

\begin{proof}
The Hamiltonian contribution vanishes because
$[H,\proj\psi]=0$. For every jump,
\begin{equation}
 L_\mu\proj\psi L_\mu^\dagger=0,
 \qquad
 L_\mu^\dagger L_\mu\ket\psi=0,
\end{equation}
so each dissipator vanishes separately. Hence $\Liouv(\proj\psi)=0$.
\end{proof}

The converse need not hold in this form. A pure stationary state must be a simultaneous eigenstate of the jumps, possibly with nonzero eigenvalues. To see why, consider the time derivative of the purity $\Tr(\rho^2)$ at an instant when $\rho=\proj\psi$. Using the Lindblad equation, one obtains
\[
 \frac{\dd}{\dd t}\Tr(\rho^2)
 =-2\sum_\mu\left(\langle L_\mu^\dagger L_\mu\rangle_\psi
 -|\langle L_\mu\rangle_\psi|^2\right).
\]
The Hamiltonian term gives no contribution to this derivative. Each term in parentheses is the squared norm of $(L_\mu-\langle L_\mu\rangle_\psi I)\ket\psi$. For a stationary state the purity is constant, so every such norm must vanish. It follows that $L_\mu\ket\psi=\langle L_\mu\rangle_\psi\ket\psi$ for every $\mu$. The shift freedom of Eqs.~\eqref{eq:lindblad-shift-ch6} and~\eqref{eq:lindblad-H-gauge-ch6} allows those eigenvalues to be subtracted from the jumps, with the compensating Hamiltonian shift; in the equivalent representation the target is dark and is an eigenstate of the shifted Hamiltonian. For state-engineering problems it is therefore convenient to design directly in a gauge where the desired pure state is annihilated by the jumps.

For state preparation, uniqueness and global attractivity are also relevant.

\begin{definition}[Uniqueness and global attractivity]
A stationary density operator is \emph{unique} if no other trace-one positive operator solves Eq.~\eqref{eq:dsp-stationary}. It is \emph{globally attractive} if
\begin{equation}
 \lim_{t\to\infty}\e^{t\Liouv}(\rho_0)=\rho_{\mathrm{ss}}
 \label{eq:dsp-global-attractor}
\end{equation}
for every allowed initial state $\rho_0$.
\end{definition}

\begin{figure}[tb]
\centering
\begin{tikzpicture}[x=1cm,y=1cm]
\begin{scope}[xshift=-3.3cm]
\node[qpaneltitle] at (0,2.75) {coherent evolution};
\draw[thick] (0,0) circle (1.65);
\fill (0.55,0.65) circle (2.2pt) node[above right] {$\rho_1$};
\fill (-0.75,-0.25) circle (2.2pt) node[below left] {$\rho_2$};
\draw[qarr] (0.55,0.65) arc[start angle=45,end angle=-35,radius=0.8];
\draw[qarr] (-0.75,-0.25) arc[start angle=200,end angle=120,radius=0.8];
\draw[<->,line width=0.7pt] (-0.65,-0.17) -- (0.45,0.57);
\node[qlabel] at (0,-2.05) {distances are preserved};
\end{scope}
\begin{scope}[xshift=3.3cm]
\node[qpaneltitle] at (0,2.75) {engineered dissipation};
\draw[thick] (0,0) circle (1.65);
\fill (0,0) circle (2.8pt) node[below left = 2 pt] {$\rho_{\mathrm{tar}}$};
\fill (1.1,0.8) circle (2.2pt);
\fill (-1.15,0.35) circle (2.2pt);
\fill (0.8,-1.0) circle (2.2pt);
\draw[qarr] (1.05,0.75) .. controls (0.75,0.55) and (0.40,0.28) .. (0.10,0.08);
\draw[qarr] (-1.08,0.34) .. controls (-0.75,0.28) and (-0.35,0.16) .. (-0.10,0.05);
\draw[qarr] (0.75,-0.95) .. controls (0.58,-0.65) and (0.32,-0.30) .. (0.08,-0.08);
\node[qlabel] at (0,-2.05) {flow toward an attractor};
\end{scope}
\end{tikzpicture}
\caption{Coherent and dissipative state preparation implement different kinds of flow in state space. Unitary dynamics is reversible and preserves trace distance. Engineered dissipation may contract many initial states toward one stationary target.}
\label{fig:dsp-attractor}
\end{figure}
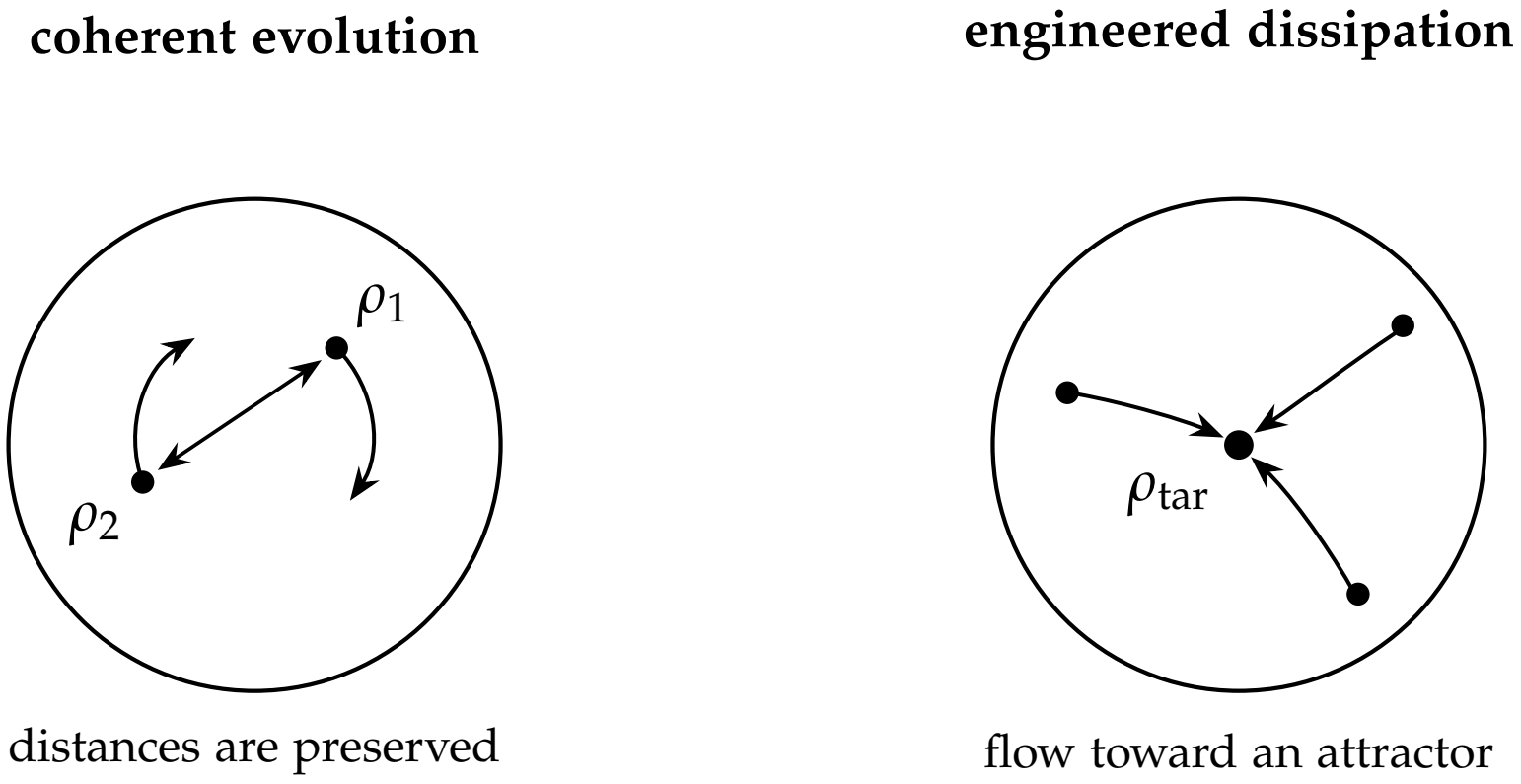

Figure~\ref{fig:dsp-attractor} contrasts reversible evolution with relaxation toward a common target. A useful sufficient spectral condition in finite dimension is that the zero eigenvalue be simple and every other Liouvillian eigenvalue have strictly negative real part. A dark state by itself does not guarantee this. The common kernel of the jumps may contain a whole subspace, or the dynamics may contain additional conserved sectors that never reach the target.

\subsection{The common dark space as a kernel problem}
\index{Dark space}%
The common dark space can be identified without solving the master equation. Define the positive operator
\begin{equation}
 Q=\sum_\mu L_\mu^\dagger L_\mu.
 \label{eq:dsp-dark-parent}
\end{equation}
For any vector $\ket\varphi$,
\begin{equation}
 \bra\varphi Q\ket\varphi
 =\sum_\mu \norm{L_\mu\ket\varphi}^2\ge0.
 \label{eq:dsp-dark-parent-expectation}
\end{equation}
Consequently,
\begin{equation}
 Q\ket\varphi=0
 \quad\Longleftrightarrow\quad
 L_\mu\ket\varphi=0\ \text{for every }\mu.
 \label{eq:dsp-dark-kernel-equivalence}
\end{equation}
Thus the zero-energy subspace of $Q$ is exactly the common dark subspace of the jumps. This converts the first part of a dissipative design problem into an ordinary kernel problem.

The operator $Q$ therefore identifies the common dark space directly. This is often useful when several jump operators are present, because the condition $Q\ket\varphi=0$ replaces a list of separate equations by a single positive-operator kernel problem. It is important, however, not to confuse this with the full relaxation dynamics. Knowing the common kernel tells us which pure states are dark, but it does not tell us whether the dark state is unique, whether every initial state reaches it, or how fast the convergence occurs. Those questions depend on the full Liouvillian, not only on $Q$.

\section{A single-qubit engineered reset}\label{sec:single-qubit-engineered-reset}
\index{Reset channel!engineered dissipation}%
The simplest nontrivial design problem can be solved completely. Let $\ket\psi$ be an arbitrary target qubit state and let $\ket{\psi_\perp}$ be its orthogonal state. Choose $H=0$ and one jump operator
\begin{equation}
 L=\sqrt\kappa\,\ket\psi\bra{\psi_\perp}.
 \label{eq:dsp-qubit-jump}
\end{equation}
The jump removes population from the orthogonal state and deposits it in the target. In the ordered basis $\{\ket\psi,\ket{\psi_\perp}\}$ write
\begin{equation}
 \rho=
 \begin{pmatrix}
  \rho_{\psi\psi} & \rho_{\psi\perp}\\
  \rho_{\perp\psi} & \rho_{\perp\perp}
 \end{pmatrix}.
\end{equation}
Since
\begin{equation}
 L^\dagger L=\kappa\proj{\psi_\perp},
 \qquad
 LL^\dagger=\kappa\proj\psi,
\end{equation}
the master equation gives
\begin{align}
 \dot\rho_{\perp\perp}&=-\kappa\rho_{\perp\perp},
 \label{eq:dsp-qubit-pop}\notag\\
 \dot\rho_{\psi\psi}&=+\kappa\rho_{\perp\perp},\\
 \dot\rho_{\psi\perp}&=-\frac\kappa2\rho_{\psi\perp}.
 \label{eq:dsp-qubit-coh}
\end{align}
Therefore
\begin{equation}
 \rho_{\perp\perp}(t)=\e^{-\kappa t}\rho_{\perp\perp}(0),
 \qquad
 \rho_{\psi\perp}(t)=\e^{-\kappa t/2}\rho_{\psi\perp}(0),
 \label{eq:dsp-qubit-solutions}
\end{equation}
and trace preservation gives
\begin{equation}
 \rho_{\psi\psi}(t)=1-\e^{-\kappa t}\rho_{\perp\perp}(0).
\end{equation}
Thus
\begin{equation}
 \boxed{
 \lim_{t\to\infty}\rho(t)=\proj\psi
 }
 \label{eq:dsp-qubit-limit}
\end{equation}
for every initial qubit state. The target is dark, unique, and globally attractive.

For $\ket\psi=\ket0$ one has $L=\sqrt\kappa\,\sigma_-$, so ordinary zero-temperature amplitude damping is already a dissipative preparation protocol. Equation~\eqref{eq:dsp-qubit-jump} simply rotates the preferred damping basis so that the absorbing state can be chosen arbitrarily.

The four Liouvillian eigenvalues of this model are
\begin{equation}
 0,\qquad -\kappa,\qquad -\frac\kappa2,\qquad -\frac\kappa2.
 \label{eq:dsp-qubit-liouvillian-spectrum}
\end{equation}
The population error decays with rate $\kappa$, while coherences with the target decay with rate $\kappa/2$. This already illustrates why preparation time is controlled by the slowest decaying Liouvillian mode rather than by the jump rate alone.

\subsection[Extension to higher dimensions]{Extension to higher dimensions}

The construction above relies on the orthogonal complement of $\ket\psi$
being one-dimensional. If the Hilbert space has dimension $D>2$, a single
jump of the form in Eq.~\eqref{eq:dsp-qubit-jump} removes population from
only one orthogonal direction: the remaining $D-2$ directions are also
dark, so the target is not uniquely prepared when $H=0$.

To reset a $D$-dimensional system, complete the target to an orthonormal
basis $\{\ket\psi,\ket{\phi_1},\ldots,\ket{\phi_{D-1}}\}$ and choose
\[
 L_j=\sqrt{\kappa_j}\,\ket\psi\bra{\phi_j},
 \qquad j=1,\ldots,D-1, \quad \kappa_j>0,
\]
with $H=0$. In this basis, the populations obey
\[
 \dot\rho_{jj}=-\kappa_j\rho_{jj},
 \qquad
 \dot\rho_{\psi\psi}=\sum_{j=1}^{D-1}\kappa_j\rho_{jj}.
\]
The coherences decay as well:
$\dot\rho_{\psi j}=-(\kappa_j/2)\rho_{\psi j}$ and
$\dot\rho_{jk}=-(\kappa_j+\kappa_k)\rho_{jk}/2$ for $j\neq k$.
Thus every initial state converges to $\proj\psi$.
The construction uses $D-1$ jumps. Appropriately structured jump operators can drain several unwanted directions at once, reducing the number of jumps required.

\section{A physical picture: optical pumping}
\index{Optical pumping}%
The abstract jump in Eq.~\eqref{eq:dsp-qubit-jump} is easy to write down; implementing it requires a physical mechanism that makes the transfer irreversible. Optical pumping provides the canonical picture.

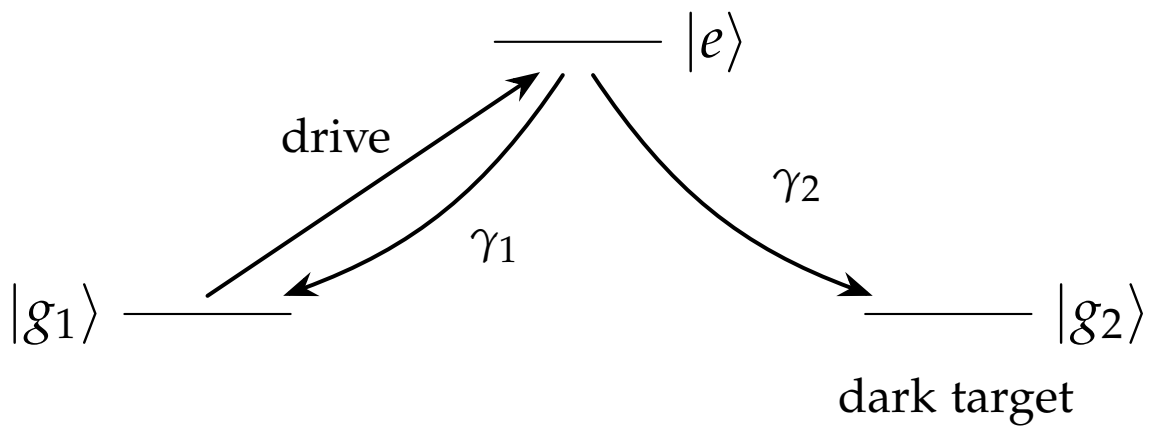
\begin{figure}[!tb]
\centering
\begin{tikzpicture}[x=1cm,y=1cm]
\draw (-3.0,0) -- (-1.9,0);
\draw (-0.55,1.8) -- (0.55,1.8);
\draw (1.9,0) -- (3.0,0);
\node[left] at (-3.0,0) {$\ket{g_1}$};
\node[right] at (0.55,1.8) {$\ket e$};
\node[right] at (3.0,0) {$\ket{g_2}$};
\draw[qarr] (-2.45,0.12) -- (-0.25,1.60);
\node[qlabel] at (-1.60,1.18) {drive};
\draw[qarr] (-0.10,1.58) to[bend left=18] (-1.95,0.12);
\draw[qarr] (0.10,1.58) to[bend right=18] (1.95,0.12);
\node[qlabel] at (-0.55,0.45) {$\gamma_1$};
\node[qlabel] at (1.45,0.85) {$\gamma_2$};
\node[qlabel] at (2.5,-0.58) {dark target};
\end{tikzpicture}
\caption{Optical-pumping mechanism. Coherent driving repeatedly moves population out of $\ket{g_1}$, while spontaneous decay irreversibly transfers part of it into the undriven state $\ket{g_2}$. The lower-level energies are drawn schematically.}
\label{fig:dsp-optical-pumping}
\end{figure}

Consider three levels: two long-lived states $\ket{g_1}$ and $\ket{g_2}$ and an excited state $\ket e$. Drive only the transition $\ket{g_1}\leftrightarrow\ket e$,
\begin{equation}
 H=\frac\Omega2\left(\ketbra e{g_1}+\ketbra{g_1}e\right),
 \label{eq:dsp-optical-H}
\end{equation}
and let spontaneous emission occur through
\begin{equation}
 L_1=\sqrt{\gamma_1}\ketbra{g_1}e,
 \qquad
 L_2=\sqrt{\gamma_2}\ketbra{g_2}e,
 \qquad \gamma_2>0.
 \label{eq:dsp-optical-jumps}
\end{equation}
Population in $\ket{g_1}$ is repeatedly excited. Each decay event has a finite probability of placing the system in $\ket{g_2}$, which is not driven and is therefore absorbing (Fig.~\ref{fig:dsp-optical-pumping}).

The labels $g_1$ and $g_2$ do not imply an ordering of their energies. For
ordinary spontaneous emission into the electromagnetic vacuum, both states must
lie below $\ket e$, but the target may lie \emph{above} $\ket{g_1}$. In that
case the resonant drive supplies the net energy increase: the photon emitted on
$\ket e\to\ket{g_2}$ has energy $E_e-E_{g_2}$, smaller than the laser-photon
energy $E_e-E_{g_1}$. The target is absorbing only if other processes that
remove population from $\ket{g_2}$, such as a direct decay to $\ket{g_1}$,
are absent or negligible on the preparation timescale.

A useful monotonic quantity is the target population:
\begin{equation}
 \frac{\dd}{\dd t}\rho_{g_2g_2}=\gamma_2\rho_{ee}\ge0.
 \label{eq:dsp-optical-monotone}
\end{equation}
Any stationary state must therefore have $\rho_{ee}=0$. If $\Omega\neq0$, stationarity of the driven $g_1$--$e$ block then forces the remaining $g_1$ population and its coherences to vanish, leaving $\rho_{\mathrm{ss}}=\proj{g_2}$. The irreversible branching decay is what turns an ordinary coherent drive into a preparation mechanism.

\FloatBarrier

\section{Dark does not mean uniquely prepared}
\index{Dark state!uniqueness}%
A two-qubit example shows why identifying a dark state is only the first step. Consider collective spontaneous emission,
\begin{equation}
 L_c=\sqrt\gamma\left(\sigma_-^{(1)}+\sigma_-^{(2)}\right),
 \qquad H=0.
 \label{eq:dsp-collective-decay}
\end{equation}
The singlet
\begin{equation}
 \ket{\Psi^-}=\frac{\ket{01}-\ket{10}}{\sqrt2}
\end{equation}
is dark because
\begin{equation}
 \left(\sigma_-^{(1)}+\sigma_-^{(2)}\right)\ket{\Psi^-}=0.
 \label{eq:dsp-singlet-dark}
\end{equation}
The two decay amplitudes cancel. However,
\begin{equation}
 L_c\ket{00}=0
\end{equation}
as well. In fact, every state in
\begin{equation}
 \Span\{\ket{00},\ket{\Psi^-}\}
 \label{eq:dsp-collective-darkspace}
\end{equation}
is annihilated by $L_c$. The singlet is therefore not a unique attractor. Collective decay can protect it, but this single jump cannot prepare it from an arbitrary initial state.

This example is useful when designing dissipative protocols: in a representation where the target is dark, no invariant subspace orthogonal to it may remain.

\subsection[Selecting a state within the dark subspace]{Selecting a state within the dark subspace}

The degeneracy can be lifted dynamically. Retain the collective jump $L_c$
and add a difference between the two qubit frequencies,
\[
 H_\Delta=\frac{\Delta}{2}\bigl(\sigma_z^{(1)}-\sigma_z^{(2)}\bigr),
 \qquad \Delta\ne 0.
\]
This term leaves $\ket{00}$ invariant, but couples the singlet to the
symmetric one-excitation state:
\[
 H_\Delta\ket{\Psi^-}=\Delta\ket{\Psi^+},
 \qquad
 L_c\ket{\Psi^+}=\sqrt{2\gamma}\,\ket{00}.
\]
Consequently, the singlet is no longer protected: its population can pass
through the bright state $\ket{\Psi^+}$ and decay into $\ket{00}$.
Since $L_c\ket{11}=\sqrt{2\gamma}\ket{\Psi^+}$ as well, $\ket{00}$ is the
unique globally attractive stationary state of this model for $\Delta\ne0$.
The frequency difference breaks the symmetry that made the singlet dark.

Selecting $\ket{\Psi^-}$ instead is more demanding. Collective decay never
transfers population from the symmetric sector into the singlet. A Hamiltonian
that leaves the singlet stationary cannot solve this problem by itself: the
singlet population is then conserved under the original collective jump.
Preparing it from arbitrary initial states requires an additional mechanism
that irreversibly pumps population into the singlet, rather than merely
removing the degeneracy between the two dark states. The stabilizer-pumping
protocol of Sec.~\ref{sec:dsp-stabilizer-pumping} illustrates this general strategy for a
different Bell-state target.

\section{Bell-state preparation by stabilizer pumping}
\index{Stabilizer pumping}\index{Bell states!dissipative preparation}%
\label{sec:dsp-stabilizer-pumping}
We now construct a genuinely entangling dissipative protocol. The target is
\begin{equation}
 \ket{\Phi^+}=\frac{\ket{00}+\ket{11}}{\sqrt2}.
 \label{eq:dsp-phiplus}
\end{equation}
It is the unique simultaneous $+1$ eigenstate of the two commuting Pauli operators
\begin{equation}
 S_Z=Z_1Z_2\equiv Z\otimes Z,
 \qquad
 S_X=X_1X_2\equiv X\otimes X.
 \label{eq:dsp-bell-stabilizers}
\end{equation}
Since $S_Z^2=S_X^2=\id$, each has eigenvalues $\pm1$. For the present purpose, a \emph{stabilizer constraint} is simply an equation
\begin{equation}
 S\ket\psi=+1\,\ket\psi.
\end{equation}
The more systematic stabilizer formalism will be developed in the following module.

The four Bell states form a simultaneous eigenbasis of $S_Z$ and $S_X$:
\begin{center}
\begin{tabular}{c|cc}
\toprule
state & $S_Z$ & $S_X$\\
\midrule
$\ket{\Phi^+}$ & $+1$ & $+1$\\
$\ket{\Phi^-}$ & $+1$ & $-1$\\
$\ket{\Psi^+}$ & $-1$ & $+1$\\
$\ket{\Psi^-}$ & $-1$ & $-1$\\
\bottomrule
\end{tabular}
\end{center}
The pair of signs is often called a \emph{syndrome}. Preparing $\ket{\Phi^+}$ is equivalent to pumping both syndrome values toward $+1$.

Define the projector onto the wrong eigenspace of each constraint,
\begin{equation}
 P_Z^- =\frac{\id-S_Z}{2},
 \qquad
 P_X^- =\frac{\id-S_X}{2}.
 \label{eq:dsp-syndrome-projectors}
\end{equation}
We also need corrections that flip one syndrome without changing the other. The choices
\begin{equation}
 U_Z=X_1,
 \qquad
 U_X=Z_1
 \label{eq:dsp-corrections}
\end{equation}
work because $X_1$ anticommutes with $S_Z$ and commutes with $S_X$, whereas $Z_1$ commutes with $S_Z$ and anticommutes with $S_X$.

The engineered jump operators are
\begin{equation}
 L_Z=\sqrt{\kappa_Z}\,U_ZP_Z^-,
 \qquad
 L_X=\sqrt{\kappa_X}\,U_XP_X^-.
 \label{eq:dsp-stabilizer-jumps}
\end{equation}
Their order matters. Acting on a state, the projector on the right first asks whether the corresponding syndrome is wrong. Only if the answer is yes does the correction act.

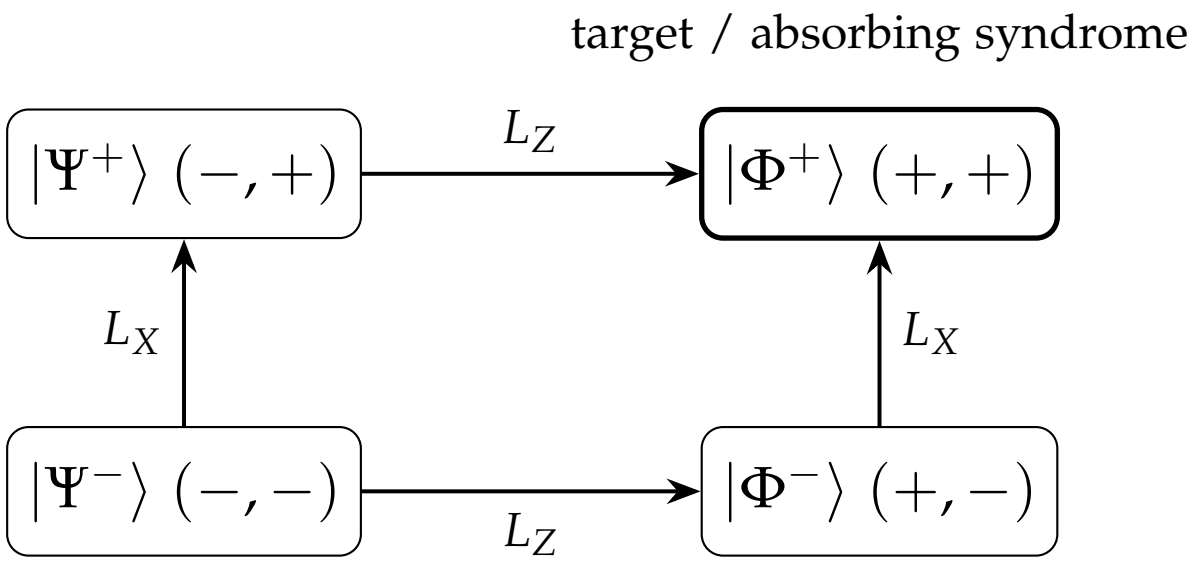
\begin{figure}[tb]
\centering
\begin{tikzpicture}[x=1cm,y=1cm]
\node[draw,rounded corners,minimum width=2.25cm,minimum height=0.85cm] (mm) at (-2.3,0) {$\ket{\Psi^-}$ $(-,-)$};
\node[draw,rounded corners,minimum width=2.25cm,minimum height=0.85cm] (pm) at (2.3,0) {$\ket{\Phi^-}$ $(+,-)$};
\node[draw,rounded corners,minimum width=2.25cm,minimum height=0.85cm] (mp) at (-2.3,2.1) {$\ket{\Psi^+}$ $(-,+)$};
\node[draw,rounded corners,minimum width=2.25cm,minimum height=0.85cm,line width=1pt] (pp) at (2.3,2.1) {$\ket{\Phi^+}$ $(+,+)$};
\draw[qarr] (mm) -- node[below,qlabel] {$L_Z$} (pm);
\draw[qarr] (mm) -- node[left,qlabel] {$L_X$} (mp);
\draw[qarr] (pm) -- node[right,qlabel] {$L_X$} (pp);
\draw[qarr] (mp) -- node[above,qlabel] {$L_Z$} (pp);
\node[qlabel] at (2.3,3.0) {target / absorbing syndrome};
\end{tikzpicture}
\caption{Syndrome flow for Bell-state stabilizer pumping. Each jump corrects one violated stabilizer constraint while preserving the other. Every Bell state has a directed path to the unique $(+,+)$ target $\ket{\Phi^+}$.}
\label{fig:dsp-syndrome-flow}
\end{figure}

For example,
\begin{align}
 L_Z\ket{\Psi^+}&=\sqrt{\kappa_Z}\ket{\Phi^+},
 &L_Z\ket{\Psi^-}&=-\sqrt{\kappa_Z}\ket{\Phi^-},\\
 L_X\ket{\Phi^-}&=\sqrt{\kappa_X}\ket{\Phi^+},
 &L_X\ket{\Psi^-}&=\sqrt{\kappa_X}\ket{\Psi^+},
 \label{eq:dsp-stabilizer-actions}
\end{align}
with the signs fixed by the Bell-state definitions. States that already have the correct syndrome are annihilated by the corresponding jump (Fig.~\ref{fig:dsp-syndrome-flow}).

Let $p_{s_Zs_X}$ denote populations in this Bell basis. The master equation with $H=0$ gives
\begin{align}
 \dot p_{--}&=-(\kappa_Z+\kappa_X)p_{--},
 \label{eq:dsp-rate-mm}\\
 \dot p_{+-}&=\kappa_Zp_{--}-\kappa_Xp_{+-},\\
 \dot p_{-+}&=\kappa_Xp_{--}-\kappa_Zp_{-+},\\
 \dot p_{++}&=\kappa_Xp_{+-}+\kappa_Zp_{-+}.
 \label{eq:dsp-rate-pp}
\end{align}
The signs in the labels refer to $(S_Z,S_X)$. All non-target populations vanish asymptotically, while $p_{++}$ increases until it reaches one. The anticommutator parts of the dissipators also damp coherences between different syndrome sectors. Thus
\begin{equation}
 \rho_{\mathrm{ss}}=\proj{\Phi^+}
 \label{eq:dsp-bell-steady}
\end{equation}
is the unique stationary state for $\kappa_Z,\kappa_X>0$.

There is another useful way to read the same construction. The two syndrome signs behave like two effective classical bits. The population dynamics described by Eqs.~\eqref{eq:dsp-rate-mm}--\eqref{eq:dsp-rate-pp} is that of two independent resets toward $(+,+)$. The physical state is entangled because the syndrome basis itself is the Bell basis.

For equal pumping rates, $\kappa_Z=\kappa_X=\kappa$, the population flow can be solved in closed form. Writing
\begin{equation}
 a=p_{--}(0),\qquad b=p_{+-}(0),\qquad c=p_{-+}(0),
\end{equation}
one finds
\begin{align}
 p_{--}(t)&=a\e^{-2\kappa t},\\
 p_{+-}(t)&=\e^{-\kappa t}\left[b+a\left(1-\e^{-\kappa t}\right)\right],\\
 p_{-+}(t)&=\e^{-\kappa t}\left[c+a\left(1-\e^{-\kappa t}\right)\right],\\
 p_{++}(t)&=1-(b+c+2a)\e^{-\kappa t}+a\e^{-2\kappa t}.
 \label{eq:dsp-bell-population-solution}
\end{align}
For the worst-syndrome initial state $\ket{\Psi^-}$, where $a=1$ and $b=c=0$,
\begin{equation}
 p_{++}(t)=\left(1-\e^{-\kappa t}\right)^2.
 \label{eq:dsp-bell-worst-syndrome}
\end{equation}
The approach to the target is exponential rather than tied to a special stopping time. Requiring $p_{++}\ge1-\varepsilon$ gives
\begin{equation}
 t\ge -\frac1\kappa
 \ln\!\left(1-\sqrt{1-\varepsilon}\right)
 \simeq \frac1\kappa\ln\frac{2}{\varepsilon}
 \qquad(\varepsilon\ll1).
 \label{eq:dsp-bell-preparation-time}
\end{equation}

\subsection{General stabilizer pumping}
\index{Stabilizer pumping!general construction}%
    \label{sec:general-stabilizer-pumping-ch12}
The construction extends to a set of mutually commuting Hermitian Pauli operators $\{S_j\}$ with $S_j^2=\id$ and a nonempty common $+1$ eigenspace. We assume they are independent, meaning that no nonempty product of them equals $\id$. Let
\begin{equation}
 P_j^- =\frac{\id-S_j}{2}
\end{equation}
project onto the wrong syndrome and choose a unitary $U_j$ that anticommutes with $S_j$ while commuting with the other constraints. A Pauli correction with these properties always exists for independent constraints; its construction is explained in Sec.~\ref{sec:stabilizer-constraints-ch13}. Then
\begin{equation}
 L_j=\sqrt{\kappa_j}\,U_jP_j^-
 \label{eq:dsp-general-stabilizer-jump}
\end{equation}
pumps the $j$th syndrome toward $+1$. For the generator consisting of these jumps alone with every $\kappa_j>0$, the expectation of $P_j^-$ obeys $\partial_t\langle P_j^-\rangle=-\kappa_j\langle P_j^-\rangle$, since all other jumps preserve that syndrome. The probability outside the target subspace is bounded above by $\sum_j\langle P_j^-\rangle$ and vanishes at long times.

If $N$ independent, mutually commuting, and compatible Pauli stabilizer constraints act on $N$ qubits, their common $+1$ eigenspace is one-dimensional and defines a unique stabilizer state. For $r<N$ independent constraints the common eigenspace has dimension $2^{N-r}$; the same construction drives the state into that subspace, with the final state generally depending on the initial one. This distinction will become central when stabilizer codes are introduced.

\section{How engineered jumps can arise physically}
Equations such as \eqref{eq:dsp-stabilizer-jumps} specify the desired reduced dynamics, but a laboratory Hamiltonian does not usually contain a term called ``$U_jP_j^-$ dissipation''. One standard route is to couple the system coherently to an auxiliary degree of freedom that decays rapidly. Excitation of the auxiliary records that an unwanted system component was present; rapid decay then removes the auxiliary excitation and leaves behind an irreversible operation on the system.

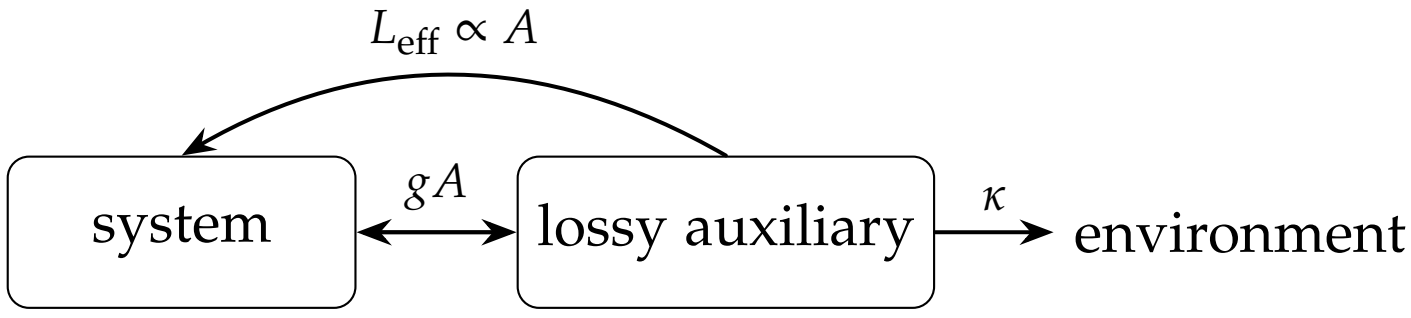
\begin{figure}[tb]
\centering
\begin{tikzpicture}[x=1cm,y=1cm]
\node[draw,rounded corners,minimum width=2.3cm,minimum height=1.0cm] (sys) at (-2.5,0) {system};
\node[draw,rounded corners,minimum width=2.3cm,minimum height=1.0cm] (aux) at (1.1,0) {lossy auxiliary};
\node (bath) at (4.5,0) {environment};
\draw[<->,line width=0.8pt] (sys) -- node[above,qlabel] {$gA$} (aux);
\draw[qarr] (aux) -- node[above,qlabel] {$\kappa$} (bath);
\draw[qarr,bend right=30] (aux.north) to node[above,qlabel] {$L_{\mathrm{eff}}\propto A$} (sys.north);
\end{tikzpicture}
\caption{Reservoir-engineering logic with a lossy auxiliary. Coherent coupling transfers an unwanted system component to a rapidly decaying auxiliary. Eliminating the auxiliary produces an effective system jump proportional to $A$.}
\label{fig:dsp-lossy-ancilla}
\end{figure}

Consider a system operator $A$ and a two-level auxiliary with states $\ket g_a,\ket e_a$. Take
\begin{equation}
 H_{\mathrm{int}}
 =g\left(A\otimes\sigma_+^{(a)}+A^\dagger\otimes\sigma_-^{(a)}\right),
 \label{eq:dsp-ancilla-H}
\end{equation}
and let the auxiliary decay through
\begin{equation}
 J_a=\sqrt\kappa\,\id\otimes\sigma_-^{(a)}.
 \label{eq:dsp-ancilla-jump}
\end{equation}
Assume an auxiliary initially in $\ket g_a$, with $\kappa\gg |g|\norm{A}$ and no other system or auxiliary dynamics in this resonant frame. The auxiliary then spends very little time in $\ket e_a$. Figure~\ref{fig:dsp-lossy-ancilla} shows how coherent coupling and auxiliary decay implement the transfer. On timescales long compared with $1/\kappa$, it can be eliminated and the system approximately obeys an effective master equation containing
\begin{equation}
 L_{\mathrm{eff}}=\sqrt{\Gamma}\,A,
 \qquad
 \Gamma\simeq\frac{4g^2}{\kappa}
 \label{eq:dsp-effective-jump}
\end{equation}
on resonance. Detunings and additional couplings generally also produce effective Hamiltonian shifts. The effective-operator formalism of Ref.~\cite{reiter2012} gives a systematic treatment of these terms.

In the Bell-state construction one would set $A=U_jP_j^-$, with a separate
auxiliary or channel for each syndrome. The resulting effective jump has the
required form, provided this conditional system--auxiliary coupling can be
implemented. That assumption is separate from the adiabatic-elimination
calculation.

The separation of timescales is essential. If the auxiliary does not decay sufficiently rapidly, it retains memory and the reduced system need not follow a simple Markovian Lindblad equation. If it decays too rapidly at fixed $g$, Eq.~\eqref{eq:dsp-effective-jump} also shows that the effective rate becomes small. Reservoir engineering therefore involves a genuine optimization of couplings, detunings, linewidths, and unwanted channels.

\subsection[Elimination of a rapidly decaying auxiliary]{Elimination of a rapidly decaying auxiliary}
\index{Adiabatic elimination}%

Consider the no-jump state
\begin{equation}
 \ket\Psi=\ket{\psi_g}\ket g_a+\ket{\psi_e}\ket e_a.
\end{equation}
Here $\ket{\psi_g}$ and $\ket{\psi_e}$ are generally unnormalized
\emph{system} vectors: the subscripts refer to the state of the auxiliary,
not to energy levels of the system. For example, if the system is also a
qubit and $A=\sigma_-^{(S)}$, one may have
$\ket{\psi_g}=\alpha\ket e_S$ and
$\ket{\psi_e}=\beta\ket g_S$, giving
$\alpha\ket{e,g}+\beta\ket{g,e}$, as expected for a flip-flop coupling.
Between auxiliary decay events it evolves under
\begin{equation}
 H_{\mathrm{nh}}=H_{\mathrm{int}}-\frac{\ii\kappa}{2}\id\otimes\proj{e_a}.
\end{equation}
The system amplitudes satisfy
\begin{align}
 \frac{\dd}{\dd t}\ket{\psi_g}
 &=-\ii g A^\dagger\ket{\psi_e},\\
 \frac{\dd}{\dd t}\ket{\psi_e}
 &=-\ii g A\ket{\psi_g}-\frac\kappa2\ket{\psi_e}.
\end{align}
For $\kappa\gg |g|\norm{A}$, the excited amplitude relaxes on the short timescale $2/\kappa$. Setting its derivative to zero to leading order gives
\begin{equation}
 \ket{\psi_e}\simeq-\frac{2\ii g}{\kappa}A\ket{\psi_g}.
 \label{eq:dsp-elim-excited}
\end{equation}
An auxiliary quantum jump then acts as
\begin{align}
 J_a\ket\Psi
 &\simeq
 \sqrt\kappa\ket{\psi_e}\ket g_a\\
 &=-\frac{2\ii g}{\sqrt\kappa}
 A\ket{\psi_g}\ket g_a.
\end{align}
Apart from an irrelevant phase, the effective system jump is therefore
\begin{equation}
 L_{\mathrm{eff}}=\frac{2g}{\sqrt\kappa}A,
\end{equation}
which gives Eq.~\eqref{eq:dsp-effective-jump}. Substituting Eq.~\eqref{eq:dsp-elim-excited} into the first no-jump equation yields
\begin{equation}
 \frac{\dd}{\dd t}\ket{\psi_g}
 \simeq-\frac{2g^2}{\kappa}A^\dagger A\ket{\psi_g}
 =-\frac12L_{\mathrm{eff}}^\dagger L_{\mathrm{eff}}\ket{\psi_g},
\end{equation}
so the no-jump and jump parts combine into the expected effective Lindblad dynamics. This elementary derivation captures the resonant leading-order result; systematic elimination is needed when detunings, several excited states, or comparable timescales are present.

\subsection{Implementing two-qubit stabilizer pumping with an auxiliary qubit}
\index{Stabilizer pumping!auxiliary qubit}%
The elimination argument above produces a jump proportional to $A$, but setting
$A=U_jP_j^-$ assumes that the corresponding conditional system--auxiliary
Hamiltonian is available. In general it is not a simple flip-flop coupling.
For example, $U_ZP_Z^-=(X_1+\ii Y_1Z_2)/2$, so the interaction in
Eq.~\eqref{eq:dsp-ancilla-H} contains a term acting jointly on the two system
qubits and the auxiliary. We can nevertheless implement the \emph{same
pumping channel} for two qubits using elementary gates and a resettable
auxiliary. The construction also explains how the projectors in
Eq.~\eqref{eq:dsp-stabilizer-jumps} arise from an actual operation on the
syndrome.

Let $S_j$ be either $Z_1Z_2$ or $X_1X_2$, and write
$P_j^\pm=(\id\pm S_j)/2$. The auxiliary is initialized in $\ket0_a$.
We first want it to respond only to the wrong syndrome $S_j=-1$.
For a chosen angle $0\leq\theta\leq\uppi/2$, consider the controlled rotation
\[
 W_j=P_j^+\otimes\id_a+P_j^-\otimes R_y^{(a)}(2\theta),
 \qquad
 R_y^{(a)}(\alpha)=\e^{-\ii\alpha Y_a/2}.
\]
The projectors ensure that the auxiliary is unchanged in the correct-syndrome
subspace, whereas
$R_y^{(a)}(2\theta)\ket0_a=\cos\theta\ket0_a+\sin\theta\ket1_a$
in the wrong-syndrome subspace. Consequently, for an arbitrary system vector,
\[
 \begin{aligned}
 W_j(\ket\psi\ket0_a)
 &=P_j^+\ket\psi\ket0_a
   +P_j^-\ket\psi\bigl(\cos\theta\ket0_a
                       +\sin\theta\ket1_a\bigr)\\
 &=\bigl(P_j^++\cos\theta P_j^-\bigr)\ket\psi\ket0_a
   +\sin\theta P_j^-\ket\psi\ket1_a.
 \end{aligned}
\]
We next apply the correction $U_j$ \emph{only if} the auxiliary is in
$\ket1_a$. This is the controlled unitary
\[
 C_j=\id\otimes\proj{0_a}+U_j\otimes\proj{1_a}.
\]
Its action on the previous state is
\[
 \begin{aligned}
 C_jW_j(\ket\psi\ket0_a)
 ={}&\bigl(P_j^++\cos\theta P_j^-\bigr)\ket\psi\ket0_a\\
 &+\sin\theta\,U_jP_j^-\ket\psi\ket1_a.
 \end{aligned}
\]
Thus, without postselecting either auxiliary outcome, tracing out and
resetting the auxiliary gives
\[
 \begin{gathered}
 \mathcal E_j(\rho)=K_0\rho K_0^\dagger+K_1\rho K_1^\dagger,\\
 K_0=P_j^++\sqrt{1-p}\,P_j^-,\qquad
 K_1=\sqrt p\,U_jP_j^-,\qquad p=\sin^2\theta.
 \end{gathered}
\]
The two Kraus operators can be read directly from the amplitudes
multiplying $\ket0_a$ and $\ket1_a$. They satisfy
$K_0^\dagger K_0+K_1^\dagger K_1=\id$. In particular, the correct-syndrome
component is untouched, while the wrong-syndrome component is corrected
with probability $p$. For example, the $Z$-syndrome step maps
$\proj{\Psi^+}$ to
$(1-p)\proj{\Psi^+}+p\proj{\Phi^+}$.

To connect the gate sequence to the continuous dissipator, take a weak
step $p=\kappa_j\,\dd t\ll1$. Since $U_j$ is unitary,
$(U_jP_j^-)^\dagger(U_jP_j^-)=P_j^-$, and
\[
 K_0=\id-\frac{\kappa_j\,\dd t}{2}P_j^-+O(\dd t^2),
 \qquad
 K_1=\sqrt{\kappa_j\,\dd t}\,U_jP_j^-.
\]
Substitution into the operator-sum expression yields
\[
 \begin{aligned}
 \mathcal E_j(\rho)
 &=\rho+\kappa_j\,\dd t\left[
 U_jP_j^-\rho P_j^-U_j^\dagger
 -\frac12\{P_j^-,\rho\}\right]+O(\dd t^2)\\
 &=\rho+\kappa_j\,\dd t\,\Diss{U_jP_j^-}(\rho)
   +O(\dd t^2).
 \end{aligned}
\]
Hence repeated weak steps realize precisely the Lindblad jump
$L_j=\sqrt{\kappa_j}\,U_jP_j^-$ of
Eq.~\eqref{eq:dsp-stabilizer-jumps}.

\begin{figure}[bt]
	\centering
	\begin{tikzpicture}[x=1cm,y=1cm,font=\footnotesize]
		\coordinate (top) at (0,1.65);
		\coordinate (middle) at (0,0.65);
		\coordinate (bottom) at (0,-0.35);
		\node[anchor=east] at (0.25,1.65) {$q_1$};
		\node[anchor=east] at (0.25,0.65) {$q_2$};
		\node[anchor=east] at (0.25,-0.35) {$\ket{0}_a$};
		\foreach \y in {1.65,0.65,-0.35} {
			\draw[qwire] (0.5,\y)--(12.2,\y);
		}
		\foreach \x/\yc in {1.45/1.65,2.40/0.65,4.80/1.65,5.75/0.65} {
			\draw[qwire] (\x,\yc)--(\x,-0.35);
			\fill (\x,\yc) circle (2.3pt);
			\draw[fill=white,line width=0.7pt] (\x,-0.35) circle (0.16);
			\draw[line width=0.7pt] (\x-0.12,-0.35)--(\x+0.12,-0.35);
			\draw[line width=0.7pt] (\x,-0.47)--(\x,-0.23);
		}
		\node[qbox,fill=white,minimum width=1.05cm,minimum height=0.56cm]
		at (3.60,-0.35) {$R_y(-\theta)$};
		\node[qbox,fill=white,minimum width=1.05cm,minimum height=0.56cm]
		at (6.95,-0.35) {$R_y(\theta)$};
		\draw[qwire] (8.30,-0.35)--(8.30,1.65);
		\fill (8.30,-0.35) circle (2.3pt);
		\draw[fill=white,line width=0.7pt] (8.30,1.65) circle (0.16);
		\draw[line width=0.7pt] (8.18,1.65)--(8.42,1.65);
		\draw[line width=0.7pt] (8.30,1.53)--(8.30,1.77);
		\node[draw,fill=white,rounded corners=1pt,minimum width=0.72cm,
		minimum height=0.57cm,inner sep=1pt] at (9.63,-0.35) {$\mathsf M$};
		\node[draw,fill=white,rounded corners=1pt,minimum width=1.52cm,
		minimum height=0.57cm,inner sep=1pt] at (11.22,-0.35) {$\mathrm{reset}\;\ket0$};
		\draw[decorate,decoration={brace,amplitude=4pt,mirror},line width=0.55pt]
		(7.50,2.10)--(1.12,2.10)
		node[midway,above=6pt] {$W_Z$};
		\node[font=\scriptsize] at (1.93,-0.88) {$Q_Z$};
		\node[font=\scriptsize] at (5.28,-0.88) {$Q_Z$};
		\node[font=\scriptsize] at (8.30,2.25) {$C_Z$};
		\node[font=\scriptsize,align=center] at (9.63,-1.01) {outcome\\discarded};
		\node[font=\scriptsize] at (11.22,-1.01) {reinitialize};
	\end{tikzpicture}
	\caption{Gate-and-reset implementation of the $Z_1Z_2$ stabilizer-pumping step. Each $Q_Z$ consists of two CNOTs controlled by $q_1$ and $q_2$ and targeting the auxiliary. Reading from left to right, the two parity operations and the rotations implement $W_Z$; the auxiliary-controlled CNOT implements $C_Z$. Measuring the auxiliary without selecting the outcome, then resetting it, produces the channel $\mathcal E_Z$ with Kraus operators $K_0$ and $K_1$ derived above.}
	\label{fig:dsp-stabilizer-z-circuit}
\end{figure}
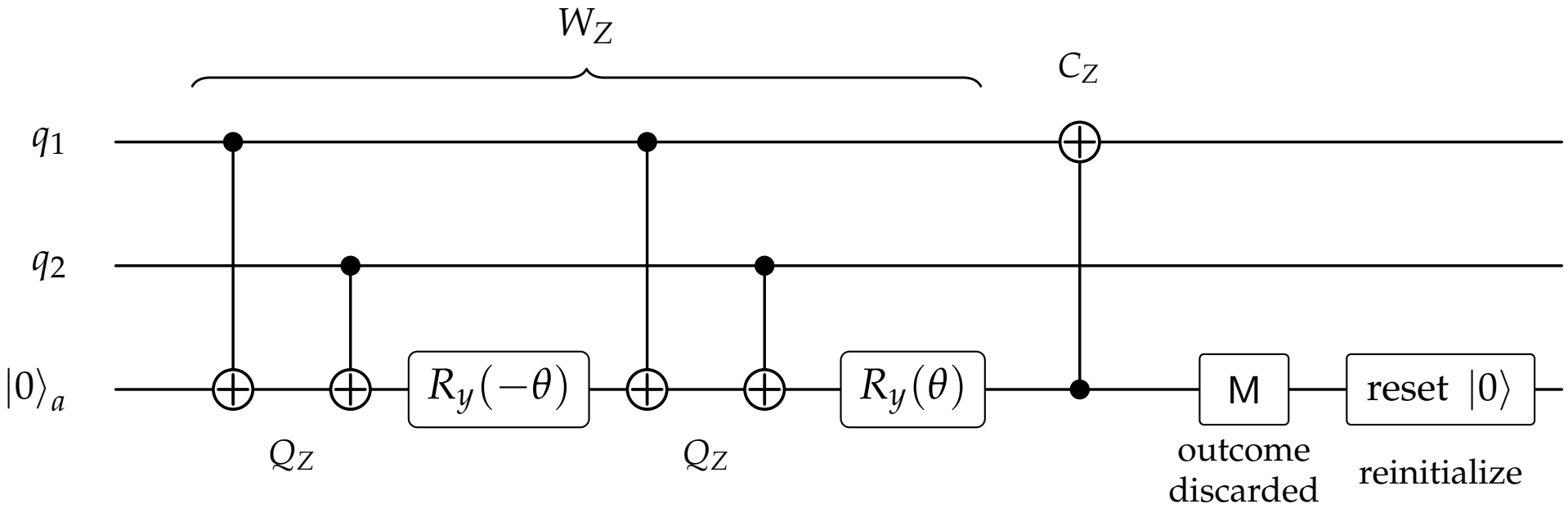

It remains to show that $W_j$ itself does not require a native three-qubit
gate. For $S_Z=Z_1Z_2$, apply two CNOTs with system qubits as controls and
the auxiliary as target:
\[
 \begin{gathered}
 Q_Z=\mathrm{CNOT}_{1\to a}\,\mathrm{CNOT}_{2\to a},\\
 Q_Z\ket{b_1b_2}\ket0_a
    =\ket{b_1b_2}\ket{b_1\oplus b_2}_a,\qquad
 Q_Z=P_Z^+\otimes\id_a+P_Z^-\otimes X_a.
 \end{gathered}
\]
Thus $Q_Z$ flips the auxiliary only for odd parity. The identity
$X_aR_y^{(a)}(-\theta)X_a=R_y^{(a)}(\theta)$ gives the decomposition
\[
 \boxed{\displaystyle
 W_Z=R_y^{(a)}(\theta)\,Q_Z\,
             R_y^{(a)}(-\theta)\,Q_Z.}
\]
Indeed, for $S_Z=+1$ the two rotations cancel, while for $S_Z=-1$
they combine into $R_y^{(a)}(2\theta)$. The subsequent controlled
correction $C_Z$ is simply $\mathrm{CNOT}_{a\to1}$. The corresponding gate circuit is shown in Fig.~\ref{fig:dsp-stabilizer-z-circuit}.

For $S_X=X_1X_2$, Hadamard gates on both system qubits transform
$X_1X_2$ into $Z_1Z_2$; applying them before and after the same parity
construction gives $W_X$. The corresponding correction $C_X$ is a
controlled-$Z_1$ gate, with the auxiliary as control. Thus both syndrome
steps use only one- and two-qubit gates and auxiliary resets.

A cycle consisting of one $Z$-syndrome step and one $X$-syndrome step,
with $p_j=\kappa_j\,\dd t$, has the first-order expansion
\[
 \begin{aligned}
 (\mathcal E_X\circ\mathcal E_Z)(\rho)
 =\rho+\dd t\bigl[&\kappa_Z\Diss{U_ZP_Z^-}(\rho)\\
                  &+\kappa_X\Diss{U_XP_X^-}(\rho)\bigr]
   +O(\dd t^2),
 \end{aligned}
\]
which recovers both dissipators of Eq.~\eqref{eq:dsp-stabilizer-jumps}. One full two-syndrome cycle advances the simulated time by $\dd t$; its physical duration is the sum of gate and reset times.
In the ideal $p=1$ case, one step for each syndrome prepares
$\ket{\Phi^+}$ from any initial two-qubit state: each step resets one
syndrome without disturbing the other. Such gate-and-reset pumping has been demonstrated with trapped
ions~\cite{barreiro2011,muller2011}. These experiments realize the pumping channel through gate-and-reset operations. A direct analog implementation of the Hamiltonian in Eq.~\eqref{eq:dsp-ancilla-H} would require a separate physical construction.

\section{Liouvillian gap and preparation time}
\index{Liouvillian gap!preparation time}%
    \label{sec:dsp-gap-ch12}
Recall from Eq.~\eqref{eq:liouvillian-gap-ch6} that the Liouvillian gap controls the generic asymptotic exponential relaxation scale under the stated spectral hypotheses. For state preparation, convergence is useful only if it occurs on an acceptable timescale. Let the Liouvillian eigenvalues be $\lambda_k$, with $\lambda_0=0$ corresponding to the target steady state. When the target is unique and every other eigenvalue has negative real part, the \emph{Liouvillian gap} is
\begin{equation}
 \Delta_{\Liouv}
 =-\max_{k\neq0}\operatorname{Re}\lambda_k>0.
 \label{eq:dsp-liouvillian-gap}
\end{equation}
For a diagonalizable generator,
\begin{equation}
 \rho(t)-\rho_{\mathrm{ss}}
 =\sum_{k\neq0}c_k\e^{\lambda_k t}R_k,
 \label{eq:dsp-spectral-relaxation}
\end{equation}
so the slowest asymptotic decay is set by $\Delta_{\Liouv}$. If a relevant Jordan block is present, polynomial factors multiply the exponentials, as discussed in Eq.~\eqref{eq:jordan-exponential-ch6}.

For the single-qubit reset of Eq.~\eqref{eq:dsp-qubit-jump}, Eq.~\eqref{eq:dsp-qubit-liouvillian-spectrum} gives
\begin{equation}
 \Delta_{\Liouv}=\frac\kappa2.
\end{equation}
The relaxation rate of the target population is larger, $\kappa$, but an arbitrary initial coherence decays only with rate $\kappa/2$. The slowest mode therefore controls worst-case convergence.

An accuracy-dependent preparation time can be defined using trace distance,
\begin{equation}
 t_{\mathrm{mix}}(\varepsilon)
 =\inf\left\{t:\sup_{\rho_0}
 D\!\left(\e^{t\Liouv}\rho_0,\rho_{\mathrm{ss}}\right)
 \le\varepsilon\right\}.
 \label{eq:dsp-mixing-time}
\end{equation}
When a single isolated decay mode dominates, one expects parametrically
\begin{equation}
 t_{\mathrm{mix}}(\varepsilon)
 \sim\frac{1}{\Delta_{\Liouv}}
 \ln\frac{C}{\varepsilon},
 \label{eq:dsp-gap-mixing-estimate}
\end{equation}
with a prefactor $C$ determined by eigenvectors and the chosen norm. Non-normality and Jordan structure can make finite-time convergence less simple than Eq.~\eqref{eq:dsp-gap-mixing-estimate}, and a closing Liouvillian gap signals a slow asymptotic mode in the worst-case relaxation.

The analogy with adiabatic preparation is useful but should not be pushed too far. The Hamiltonian gap measures spectral separation between energy levels and suppresses coherent transitions during a driven path. The Liouvillian gap is a decay rate in operator space and measures how quickly perturbations away from a stationary state are removed.

\section{Robustness and its price}
\index{Dissipative state preparation!robustness}%
A \emph{transient} disturbance changes the state without changing the generator. If the target is attractive, the original dynamics restores it. A \emph{persistent} imperfection instead changes the generator, for example by adding an unwanted Hamiltonian or dissipative channel. We ask how much this alters the stationary state.

Let $\Liouv_0$ have a unique attractive stationary state $\rho_0$, and suppose the actual generator is
\begin{equation}
	\Liouv=\Liouv_0+\epsilon\mathcal V,
\end{equation}
where $\epsilon$ is small and $\mathcal V$ represents the unwanted contribution. We take $\epsilon$ dimensionless, $\mathcal V$ with units of inverse time, and assume the perturbed generator remains physical, so $\Tr\mathcal V(X)=0$ for every operator $X$. If $\rho_0$ were to remain \emph{exactly} stationary, we would need $\mathcal V(\rho_0)=0$. A generic perturbation does not satisfy this condition. Robustness instead means that the new stationary state remains close to $\rho_0$ when the perturbation is weak.

Assuming that the stationary state varies smoothly with $\epsilon$, write
\begin{equation}
	\rho_{\mathrm{ss}}=\rho_0+\epsilon\,\delta\rho+O(\epsilon^2).
\end{equation}
The operator $\delta\rho$ is the \emph{first-order response}; the actual change in the state is $\epsilon\,\delta\rho$. Substituting into $\Liouv(\rho_{\mathrm{ss}})=0$ and using $\Liouv_0(\rho_0)=0$ gives
\[
\Liouv_0(\rho_0)+\epsilon\bigl[\Liouv_0(\delta\rho)
+\mathcal V(\rho_0)\bigr]+O(\epsilon^2)=0,
\]
hence
\begin{equation}
	\Liouv_0(\delta\rho)=-\mathcal V(\rho_0),
	\qquad
	\Tr\delta\rho=0.
	\label{eq:dsp-steady-perturbation}
\end{equation}
The right-hand side describes the perturbation's tendency to move the target, while $\Liouv_0(\delta\rho)$ describes the restoring response of the engineered dynamics. The corrected stationary state is reached when these two contributions balance. Because the zero eigenvalue is simple, $\Liouv_0$ can be inverted on the space of traceless operators, yielding
\[
\delta\rho=-\Liouv_0^{-1}\mathcal V(\rho_0),
\]
where the inverse is understood only on that subspace. The magnitude of this response, rather than its mere existence, measures sensitivity to imperfections.

For an elementary example, take the qubit reset of Sec.~\ref{sec:single-qubit-engineered-reset}, with an additional weak unwanted excitation process:
\[
\Liouv(\rho)=\kappa\Diss{\sigma_-}(\rho)
+\eta\Diss{\sigma_+}(\rho),
\qquad \eta\ll\kappa.
\]
The excited-state population $p_1=\bra1\rho\ket1$ satisfies
\[
\dot p_1=-\kappa p_1+\eta(1-p_1),
\qquad p_1^{\mathrm{ss}}=\frac{\eta}{\kappa+\eta}.
\]
All stationary coherences vanish, so
\[
\rho_{\mathrm{ss}}=
\frac{\kappa}{\kappa+\eta}\proj0
+\frac{\eta}{\kappa+\eta}\proj1,
\qquad
D(\rho_{\mathrm{ss}},\proj0)
=\frac{\eta}{\kappa+\eta}\simeq\frac{\eta}{\kappa}.
\]
Thus the target is no longer exactly stationary, but the stationary error is small when the engineered decay dominates the unwanted excitation. In the perturbative regime the deviation is proportional to $\eta/\kappa$.

Equation~\eqref{eq:dsp-steady-perturbation} also explains the relevance of the Liouvillian gap. When the decaying eigenmodes are well conditioned, the inverse of $\Liouv_0$ has a typical scale set by $1/\Delta_{\Liouv}$: slow restoring dynamics can amplify even a weak persistent error. This is not a universal bound in terms of the gap alone. For non-normal Liouvillians, the size of the inverse also depends on the eigenvectors and can be large even when the spectral gap is appreciable.

Reservoir engineering therefore trades one control problem for another. Instead of implementing only a coherent Hamiltonian accurately, one must realize the desired jumps strongly enough that they dominate uncontrolled decay and coherent errors, while keeping the approximations used to derive the effective master equation valid.

\section{From few qubits to many-body targets}
The one- and two-qubit examples show the basic design principle: identify a property that characterizes the desired state, and construct dissipative processes that remove components violating that property. Extending this idea to many qubits does not require a new dynamical formalism; the difficulty is that the number of degrees of freedom grows and the desired correlations may involve several sites at once.

A favorable situation occurs when the target is specified by a collection of \emph{local constraints}. Suppose, for example, that a state is characterized by commuting operators $S_j$ with
\begin{equation}
 S_j\ket\psi=\ket\psi
 \qquad\text{for every }j.
 \label{eq:dsp-manybody-constraints}
\end{equation}
The Bell-state pumping protocol of Sec.~\ref{sec:dsp-stabilizer-pumping} is the two-qubit version of this construction. For a larger system one may associate a dissipative correction channel with each violated constraint. If the constraints are independent and their common $+1$ eigenspace is one-dimensional, the desired state is singled out uniquely. If the common eigenspace has dimension larger than one, the same mechanism can at best prepare a protected subspace unless additional dynamics resolves the remaining degeneracy.

This construction is particularly natural for stabilizer states, introduced in the next module. Local constraints can characterize a complicated entangled state, and engineered dissipation can enforce them one by one.

The main many-body difficulty is \emph{scaling}. Three questions must be asked for any proposed protocol. First, are the required jump operators local, or do they act simultaneously on a large fraction of the system? Second, is the target the unique attractive stationary state, or are there conserved sectors and additional dark states? Third, how does the convergence time grow with system size? The low-lying Liouvillian spectrum constrains the last question: a gap that becomes small with increasing size implies a slow asymptotic mode, whose influence on a particular preparation depends on its overlap with the initial state.

These considerations explain why dissipative state preparation is more than the formal task of writing down jumps that annihilate a chosen state. A useful protocol must combine a simple physical implementation, a well-defined attractive target, and a preparation time that does not become prohibitive as the system grows.

\section{Conclusions}
Dissipation need not be treated only as a source of error. A Lindblad generator can be engineered so that irreversible dynamics removes unwanted state components and makes a chosen state or subspace attractive. In a qubit reset, population and coherence outside the target decay at calculable rates. Collective decay illustrates why darkness alone does not imply unique preparation. Stabilizer pumping then provides an entangled example in which dissipative jumps detect violated constraints and pump their syndromes toward the Bell state $\ket{\Phi^+}$.

The physical implementation of an engineered jump generally requires additional degrees of freedom. A rapidly decaying auxiliary can convert coherent system--ancilla coupling into an effective Lindblad operator, revealing the physical couplings and decay rates needed to realize the reduced master equation. Once a target is stationary and unique, its preparation time is controlled by the decaying Liouvillian modes and, asymptotically, by the Liouvillian gap. In many-body systems the central questions become locality, uniqueness, and the scaling of this gap with system size.

The comparison with the two coherent preparation strategies studied previously is useful. Adiabatic preparation relies on slow transport along an instantaneous eigenspace, while counterdiabatic driving adds coherent controls that suppress the corresponding diabatic transitions. Dissipative preparation instead makes the target an attractor of an irreversible evolution. It is therefore less sensitive to the precise stopping time and, if the engineered dissipation remains active, can continue to remove small deviations after the target has been reached. This strategy requires engineering and controlling an environment whose relaxation processes determine the preparation time. Hybrid protocols combining coherent transport with dissipative stabilization are also possible.

The stabilizer-pumping construction provides a natural transition to the next module. There we will study stabilizer states and Clifford operations systematically, no longer only as convenient labels for dissipative syndrome sectors but as the foundation of an efficiently simulable sector of quantum dynamics.

\chapterguide{
\item Distinguish a stationary state, a dark state, a unique stationary state, and a globally attractive state.
\item Explain why irreversible nonunital dynamics can prepare a pure state from a broad set of initial states whereas a fixed unitary cannot create a global attractor.
\item Derive the single-qubit reset dynamics generated by $L=\sqrt\kappa\ket\psi\bra{\psi_\perp}$.
\item Understand Bell-state stabilizer pumping as dissipative correction of two independent syndrome signs.
\item Relate the Liouvillian gap to the asymptotic preparation time and recognize the role of reservoir-engineering timescale separation.
}{
\item Why is a dark state not necessarily the state reached at long times?
\item Why does collective decay leave $\ket{\Psi^-}$ dark without uniquely preparing it?
\item \par Why must a syndrome corrector $U_j$ anticommute with $S_j$ and commute with the other stabilizers? What can go wrong if the second condition is not satisfied?
\item Why does engineering a stronger auxiliary decay rate $\kappa$ not indefinitely increase the effective rate $4g^2/\kappa$ at fixed $g$?
}{
\item \par For the reset jump $L=\sqrt\kappa\ket0\bra1$, add an unwanted coherent drive $H=\Omega X/2$. Find the stationary Bloch vector and the fidelity with $\ket0$. What is the leading dependence of the stationary infidelity on $\Omega/\kappa$ for a weak drive?
\item \par Construct two syndrome-pumping jumps that uniquely prepare $\ket{\Psi^-}$ instead of $\ket{\Phi^+}$. Choose commuting stabilizers and Pauli correctors, and verify that each jump corrects only its intended syndrome.
\item \par For the initial Bell state having both wrong syndrome signs, assume the two pumping rates are $\kappa_1$ and $\kappa_2$. Generalize the independent-syndrome solution of Eq.~\eqref{eq:dsp-bell-population-solution} to find the fidelity with the target at time $t$. What rate controls the late-time infidelity?
}

\part{Resources, Simulability, and Many-Body Entanglement}\label{part:resources}
\chapter*{Module IV Overview}\addcontentsline{toc}{chapter}{Module IV Overview}
The fourth module studies which kinds of quantum structure obstruct efficient classical simulation. Stabilizer states and Clifford dynamics show that large entanglement can coexist with efficient simulation. Magic states identify an additional resource needed to leave the stabilizer sector. The many-body chapter then returns to entanglement itself, now through its scaling with subsystem size and time: the Schmidt spectra of many low-entanglement states permit compression, volume laws obstruct Schmidt-based compression, and monitored dynamics reveal a competition in which measurements can drive a transition between these regimes without making the underlying dynamics nonquantum.

\chapter[Stabilizer Formalism and Classical Simulability]{Stabilizer Formalism and Classical Simulability}
\label{chap:stabilizer}

\section{Introduction}

The previous discussion of dissipative state preparation already encountered a simple but powerful idea: the Bell state $\ket{\Phi^+}$ can be singled out by the two commuting conditions
\begin{equation}
  Z_1Z_2\ket{\Phi^+}=\ket{\Phi^+},
  \qquad
  X_1X_2\ket{\Phi^+}=\ket{\Phi^+}.
  \label{eq:stab-intro-bell-constraints}
\end{equation}
Instead of specifying the amplitudes of the state directly, one specifies a set of observables for which the state has a definite eigenvalue. The stabilizer formalism develops this idea into a complete algebraic description of a large and important class of quantum states and quantum circuits. The same constraints specify the target subspace of the pumping construction in Sec.~\ref{sec:general-stabilizer-pumping-ch12}.

The construction has two complementary uses. First, it gives a compact language for states such as computational-basis states, Bell states, and GHZ states. Second, it reveals a broad class of quantum circuits that can be simulated efficiently on a classical computer. This class contains superposition, multipartite entanglement, measurement back-action, and classical feed-forward. The existence of such an efficiently simulable quantum sector shows that entanglement alone is not enough to characterize the computational power of a quantum process.

The basic structure is built from three ingredients. Pauli operators provide the algebraic constraints. Stabilizer groups collect mutually compatible constraints that define a state or a subspace. Clifford unitaries preserve the Pauli algebra under conjugation, so they transform stabilizer descriptions into new stabilizer descriptions without requiring the full state vector. Pauli measurements close the same description under measurement. These facts culminate in the Gottesman--Knill theorem. Standard accounts of this formalism and its simulation algorithms are Refs.~\cite{gottesman1997stabilizercodesquantumerror,PhysRevA.70.052328}.

\section{Pauli operators and the Pauli group}
\index{Pauli group}%

\subsection{Single-qubit Pauli algebra}

We use the single-qubit Pauli operators of Eq.~\eqref{eq:paulis-ch1},
\begin{equation}
  X=
  \begin{pmatrix}
    0&1\\1&0
  \end{pmatrix},
  \qquad
  Y=
  \begin{pmatrix}
    0&-\ii\\ \ii&0
  \end{pmatrix},
  \qquad
  Z=
  \begin{pmatrix}
    1&0\\0&-1
  \end{pmatrix}.
  \label{eq:single-pauli-matrices}
\end{equation}
They are Hermitian and unitary,
\begin{equation}
  X^2=Y^2=Z^2=\id,
\end{equation}
and distinct Pauli matrices anticommute,
\begin{equation}
  XY=-YX,
  \qquad
  YZ=-ZY,
  \qquad
  ZX=-XZ.
  \label{eq:pauli-anticommutation}
\end{equation}
More explicitly,
\begin{equation}
  XY=\ii Z,
  \qquad
  YZ=\ii X,
  \qquad
  ZX=\ii Y.
  \label{eq:pauli-products}
\end{equation}
The factors $\pm1$ and $\pm\ii$ are essential if Pauli operators are to form a group under multiplication: the set $\{\id,X,Y,Z\}$ alone is not closed because, for example, $XY=\ii Z$.

Recall that a \emph{group} is a set equipped with an associative product, containing an identity element and an inverse for every element, and closed under the product. The single-qubit Pauli group is therefore
\begin{equation}
  \Pauli_1
  =\{\ii^k P:\;k\in\{0,1,2,3\},\;P\in\{\id,X,Y,Z\}\}.
  \label{eq:single-pauli-group}
\end{equation}
Every Pauli is its own inverse up to phase. The phases will often be physically irrelevant for a unitary gate, but they cannot be discarded algebraically because they determine signs of stabilizer constraints and measurement outcomes.

\subsection{Pauli strings on many qubits}
\index{Pauli string}%

For $n$ qubits, a \emph{Pauli string} is a tensor product of single-qubit Pauli operators. The $n$-qubit Pauli group is
\begin{equation}
  \Pauli_n=
  \left\{
  \ii^k P_1\otimes\cdots\otimes P_n:
  k\in\{0,1,2,3\},\quad
  P_j\in\{\id,X,Y,Z\}
  \right\}.
  \label{eq:pauli-group-revised}
\end{equation}
We use the shorthand
\begin{equation}
  X_j
  =\id^{\otimes(j-1)}\otimes X\otimes\id^{\otimes(n-j)},
\end{equation}
and similarly for $Y_j$ and $Z_j$. Thus, for example,
\begin{equation}
  X_1Z_3=X\otimes\id\otimes Z
\end{equation}
for a three-qubit system.

Two Pauli strings either commute or anticommute. This follows because each pair of single-qubit factors either commutes or anticommutes, and every local anticommutation contributes one minus sign. Consequently, the total strings anticommute exactly when the number of sites carrying anticommuting nonidentity factors is odd.

\begin{example}[Commutation by counting local anticommutations]
Consider
\begin{equation}
  P=X_1Z_2Y_3,
  \qquad
  Q=Z_1Z_2X_3.
\end{equation}
On qubit 1, $X$ and $Z$ anticommute; on qubit 2, the two $Z$ operators commute; on qubit 3, $Y$ and $X$ anticommute. There are two local anticommutations, hence the two minus signs cancel and $PQ=QP$.
\end{example}

\subsection{Binary representation and the symplectic product}
\index{Binary Pauli representation}\index{Symplectic product}\index{Stabilizer pumping!syndrome correctors}%

The commutation structure becomes particularly simple over the binary field
\begin{equation}
  \Ftwo=\{0,1\},
\end{equation}
where addition and multiplication are performed modulo two. Associate to every unsigned Hermitian Pauli string two binary vectors
\begin{equation}
  \mathbf x=(x_1,\ldots,x_n),
  \qquad
  \mathbf z=(z_1,\ldots,z_n),
  \qquad
  \mathbf x,\mathbf z\in\Ftwo^n,
\end{equation}
and define
\begin{equation}
  \begin{gathered}
  {P(\mathbf x,\mathbf z)=\ii^{\sum_j x_jz_j}
  X_1^{x_1}\cdots X_n^{x_n}Z_1^{z_1}\cdots Z_n^{z_n}.}
  \end{gathered}
  \label{eq:binary-pauli-convention}
\end{equation}
The four possibilities on each qubit are
\begin{equation}
  (x_j,z_j)=(0,0),(1,0),(0,1),(1,1)
  \quad\longleftrightarrow\quad
  \id,X,Z,Y.
  \label{eq:binary-single-site-map}
\end{equation}
The phase in Eq.~\eqref{eq:binary-pauli-convention} has been chosen precisely so that the representative is Hermitian. The exponent is an ordinary integer sum, evaluated modulo four when computing the phase. For example, when $x_j=z_j=1$,
\begin{equation}
  \ii XZ=Y.
\end{equation}
A separate bit $r\in\Ftwo$ then records an overall sign $(-1)^r$ when we restrict attention to Hermitian Pauli operators.

For two binary Pauli labels define the \emph{symplectic product}
\begin{equation}
  [ (\mathbf x,\mathbf z),(\mathbf x',\mathbf z')]
  =\mathbf x\cdot\mathbf z'
  +\mathbf z\cdot\mathbf x'
  \pmod 2.
  \label{eq:symplectic-product-revised}
\end{equation}
The dot products in this definition are evaluated in $\Ftwo$. The first term counts, modulo two, the sites on which an $X$ component of the first operator meets a $Z$ component of the second; the second term counts the converse. Since each such encounter contributes one anticommutation,
\begin{equation}
  P(\mathbf x,\mathbf z)P(\mathbf x',\mathbf z')
  =(-1)^{[(\mathbf x,\mathbf z),(\mathbf x',\mathbf z')]}
  P(\mathbf x',\mathbf z')P(\mathbf x,\mathbf z).
  \label{eq:binary-pauli-commutation-revised}
\end{equation}
Thus two Pauli strings commute if and only if their symplectic product is zero.

\begin{proof}
It is enough to move all $X$ factors of one string past all $Z$ factors of the other. On site $j$, moving $X_j^{x_j}$ through $Z_j^{z'_j}$ contributes $(-1)^{x_jz'_j}$, while moving $Z_j^{z_j}$ through $X_j^{x'_j}$ contributes $(-1)^{z_jx'_j}$. Multiplying all local signs gives
\begin{equation}
  (-1)^{\sum_j(x_jz'_j+z_jx'_j)},
\end{equation}
which is Eq.~\eqref{eq:binary-pauli-commutation-revised}.
\end{proof}

The binary description will be useful for two distinct reasons. It converts commutation tests into arithmetic over $\Ftwo$, and it allows an $n$-qubit Pauli operator to be stored using only $2n$ binary entries plus phase information.

\section{Stabilizer groups and stabilizer states}
\index{Stabilizer group}\index{Stabilizer state}%

\subsection{From eigenvalue constraints to a group}
    \label{sec:stabilizer-constraints-ch13}

Suppose a Hermitian Pauli operator $g$ satisfies
\begin{equation}
  g\ket\psi=\ket\psi.
  \label{eq:single-stabilizer-condition}
\end{equation}
We say that $g$ \emph{stabilizes} $\ket\psi$. If both $g$ and $h$ stabilize the same state, then their product also does:
\begin{equation}
  gh\ket\psi=g\ket\psi=\ket\psi.
\end{equation}
It is therefore natural to collect all compatible stabilizing operators into a subgroup of the Pauli group.

\begin{definition}[Stabilizer group]
A stabilizer group $\mathcal S\subset\Pauli_n$ is an Abelian subgroup of Hermitian Pauli operators that does not contain $-\id$. A vector $\ket\psi$ is stabilized by $\mathcal S$ when
\begin{equation}
  g\ket\psi=\ket\psi
  \qquad\text{for every }g\in\mathcal S.
  \label{eq:stabilizer-condition-revised}
\end{equation}
\end{definition}

Both conditions in the definition are necessary. If $-\id\in\mathcal S$, then Eq.~\eqref{eq:stabilizer-condition-revised} would imply
\begin{equation}
  -\ket\psi=\ket\psi,
\end{equation}
so the only common $+1$ eigenvector would be the zero vector. Commutativity is also necessary. If $g$ and $h$ anticommute and both had eigenvalue $+1$ on a nonzero state, then
\begin{equation}
  gh\ket\psi=\ket\psi,
  \qquad
  hg\ket\psi=\ket\psi,
\end{equation}
while $gh=-hg$, a contradiction.

A stabilizer group can be specified by a smaller set of generators,
\begin{equation}
  \mathcal S=\langle g_1,\ldots,g_r\rangle.
\end{equation}
The generators are \emph{independent} if no nonempty product of them equals $\id$. Since each Hermitian Pauli generator satisfies $g_j^2=\id$, an arbitrary element of the generated group has the form
\begin{equation}
  g_1^{a_1}g_2^{a_2}\cdots g_r^{a_r},
  \qquad a_j\in\Ftwo.
  \label{eq:stabilizer-generator-products}
\end{equation}
Independence means that the $2^r$ binary choices of $(a_1,\ldots,a_r)$ give $2^r$ distinct operators, hence
\begin{equation}
  |\mathcal S|=2^r.
  \label{eq:stabilizer-group-size}
\end{equation}
In the binary representation, independence is ordinary linear independence of the Pauli labels over $\Ftwo$ for a valid stabilizer group. If a nontrivial binary combination produced the zero Pauli label, the corresponding operator would be $\pm\id$; the minus sign is forbidden and the plus sign would violate independence.

This also establishes the existence of the individual syndrome corrections used in Sec.~\ref{sec:general-stabilizer-pumping-ch12}. Let $v_k$ be the independent binary labels of the generators. To find a Pauli operator that anticommutes with $g_j$ and commutes with every other generator, solve $[v_k,u_j]=\delta_{kj}$ for its binary label $u_j$. The symplectic product in Eq.~\eqref{eq:symplectic-product-revised} is nondegenerate: if a label has zero product with every label, all its components vanish. The $r$ linear constraints are therefore independent, so a solution exists for each $j$.

\subsection{The stabilized subspace}
\index{Stabilizer subspace}\index{Stabilizer generator!independence}%

The basic dimension-counting result follows from a group average.

\begin{proposition}[Projector onto a stabilizer subspace]
Let $\mathcal S$ be generated by $r$ independent commuting Hermitian Pauli operators and suppose $-\id\notin\mathcal S$. Then
\begin{equation}
  \Pi_{\mathcal S}
  =\frac1{|\mathcal S|}\sum_{g\in\mathcal S}g
  \label{eq:stabilizer-projector-revised}
\end{equation}
is the orthogonal projector onto the common $+1$ eigenspace of $\mathcal S$. Its rank is
\begin{equation}
  \rank\Pi_{\mathcal S}=2^{n-r}.
  \label{eq:stabilizer-subspace-dimension}
\end{equation}
\end{proposition}

\begin{proof}
Because every element of a stabilizer group is Hermitian, $\Pi_{\mathcal S}$ is Hermitian. Moreover,
\begin{align}
  \Pi_{\mathcal S}^2
  &=\frac1{|\mathcal S|^2}
    \sum_{g,h\in\mathcal S}gh.
\end{align}
For each fixed $k\in\mathcal S$, there are exactly $|\mathcal S|$ pairs $(g,h)$ satisfying $gh=k$: after choosing $g$, the unique choice is $h=g^{-1}k$. Hence
\begin{equation}
  \Pi_{\mathcal S}^2
  =\frac1{|\mathcal S|}\sum_{k\in\mathcal S}k
  =\Pi_{\mathcal S}.
\end{equation}
Thus $\Pi_{\mathcal S}$ is an orthogonal projector.

For any $s\in\mathcal S$,
\begin{equation}
  s\Pi_{\mathcal S}
  =\frac1{|\mathcal S|}\sum_{g\in\mathcal S}sg
  =\Pi_{\mathcal S},
\end{equation}
because left multiplication by $s$ merely permutes the elements of the group. Every vector in the range of $\Pi_{\mathcal S}$ is therefore a common $+1$ eigenvector. Conversely, if $g\ket\psi=\ket\psi$ for all $g\in\mathcal S$, then
\begin{equation}
  \Pi_{\mathcal S}\ket\psi
  =\frac1{|\mathcal S|}\sum_{g\in\mathcal S}\ket\psi
  =\ket\psi.
\end{equation}
The range of the projector is exactly the stabilized subspace.

Finally, every nonidentity Pauli string is traceless. Since $\id\in\mathcal S$ and $-\id\notin\mathcal S$,
\begin{equation}
  \Tr\Pi_{\mathcal S}
  =\frac{\Tr\id}{|\mathcal S|}
  =\frac{2^n}{2^r}
  =2^{n-r}.
\end{equation}
The trace of an orthogonal projector equals its rank, proving Eq.~\eqref{eq:stabilizer-subspace-dimension}.
\end{proof}

Each independent stabilizer constraint therefore halves the dimension of the allowed subspace. This is worth emphasizing. A linear constraint on amplitudes need not reduce the Hilbert-space dimension by one; a Pauli eigenvalue condition splits the space into two equally large eigenspaces and selects one of them.

\begin{definition}[Stabilizer state]
An $n$-qubit stabilizer state is the unique common $+1$ eigenstate of a stabilizer group generated by $n$ independent commuting Pauli operators.
\end{definition}

For a stabilizer state the projector has rank one, so Eq.~\eqref{eq:stabilizer-projector-revised} immediately gives its density operator:
\begin{equation}
  \rho_{\mathcal S}
  =\proj\psi
  =\frac1{2^n}\sum_{g\in\mathcal S}g.
  \label{eq:stabilizer-density-operator}
\end{equation}
This formula will repeatedly convert algebraic stabilizer data into an ordinary density matrix.

\subsection{Elementary examples}

For one qubit, one independent Pauli constraint is enough to specify a unique state. The six pure single-qubit stabilizer states are the $\pm1$ eigenstates of $X$, $Y$, and $Z$:
\begin{equation}
  \ket0,\quad \ket1,\quad
  \ket+=\frac{\ket0+\ket1}{\sqrt2},\quad
  \ket-=\frac{\ket0-\ket1}{\sqrt2},
\end{equation}
\begin{equation}
  \ket{+\ii}=\frac{\ket0+\ii\ket1}{\sqrt2},
  \qquad
  \ket{-\ii}=\frac{\ket0-\ii\ket1}{\sqrt2}.
\end{equation}
For example, $\ket0$ is stabilized by $Z$, while $\ket1$ is stabilized by $-Z$.

Product states such as $\ket0^{\otimes n}$ are also stabilizer states:
\begin{equation}
  \ket0^{\otimes n}
  \quad\longleftrightarrow\quad
  \langle Z_1,Z_2,\ldots,Z_n\rangle.
  \label{eq:zero-product-stabilizers}
\end{equation}
The state $\ket+^{\otimes n}$ is similarly stabilized by $X_1,\ldots,X_n$.

Entangled stabilizer states are equally natural. The Bell state
\begin{equation}
  \ket{\Phi^+}
  =\frac{\ket{00}+\ket{11}}{\sqrt2}
  \label{eq:bell-state-stabilizer-section}
\end{equation}
is stabilized by
\begin{equation}
  X_1X_2,
  \qquad
  Z_1Z_2.
  \label{eq:bell-stabilizers-revised}
\end{equation}
The corresponding full stabilizer group is
\begin{equation}
  \mathcal S_{\Phi^+}
  =\{\id,\;X_1X_2,\;Z_1Z_2,\;-Y_1Y_2\},
  \label{eq:bell-full-stabilizer-group}
\end{equation}
because
\begin{equation}
  (X_1X_2)(Z_1Z_2)=-Y_1Y_2.
\end{equation}
Equation~\eqref{eq:stabilizer-density-operator} then gives
\begin{equation}
  \proj{\Phi^+}
  =\frac14\left(
  \id+X_1X_2+Z_1Z_2-Y_1Y_2
  \right).
  \label{eq:bell-density-stabilizer-expansion}
\end{equation}
Thus a two-qubit entangled density matrix is encoded by two independent generators.

A multipartite example is the GHZ state
\begin{equation}
  \ket{\mathrm{GHZ}_n}
  =\frac{\ket0^{\otimes n}+\ket1^{\otimes n}}{\sqrt2}.
  \label{eq:ghz-stabilizer-state}
\end{equation}
One generating set is
\begin{equation}
  X_1X_2\cdots X_n,
  \qquad
  Z_1Z_2,
  \qquad
  Z_2Z_3,
  \ldots,
  Z_{n-1}Z_n.
  \label{eq:ghz-generators}
\end{equation}
The $Z_jZ_{j+1}$ constraints force all computational-basis bits to agree, leaving the span of $\ket0^{\otimes n}$ and $\ket1^{\otimes n}$. The remaining $X_1\cdots X_n$ constraint selects their equal superposition. This example shows explicitly that stabilizer states can possess genuine multipartite entanglement.

\subsection{Reading a state from its stabilizers}
\index{Stabilizer state!density operator}%

It is useful to see explicitly how operator constraints replace amplitude data. Start from a generic two-qubit state
\begin{equation}
  \ket\psi
  =a\ket{00}+b\ket{01}+c\ket{10}+d\ket{11}.
  \label{eq:generic-two-qubit-stabilizer-example}
\end{equation}
Impose first the condition
\begin{equation}
  Z_1Z_2\ket\psi=\ket\psi.
\end{equation}
The basis states $\ket{00}$ and $\ket{11}$ have eigenvalue $+1$ under $Z_1Z_2$, while $\ket{01}$ and $\ket{10}$ have eigenvalue $-1$. Hence
\begin{equation}
  b=c=0,
\end{equation}
and the allowed state is reduced to
\begin{equation}
  \ket\psi=a\ket{00}+d\ket{11}.
\end{equation}
Now impose the second stabilizer condition
\begin{equation}
  X_1X_2\ket\psi=\ket\psi.
\end{equation}
Since $X_1X_2$ exchanges $\ket{00}$ and $\ket{11}$, this requires $a=d$. Normalization then gives
\begin{equation}
  \ket\psi=\frac{\ket{00}+\ket{11}}{\sqrt2}=\ket{\Phi^+}
\end{equation}
up to an irrelevant global phase. The two commuting stabilizers have replaced four complex coefficients by two algebraic constraints.

The generating set itself is not unique. For the Bell state, multiplying the two generators gives $-Y_1Y_2$, so
\begin{equation}
  \langle X_1X_2,Z_1Z_2\rangle
  =\langle X_1X_2,-Y_1Y_2\rangle.
\end{equation}
Both pairs generate the same full group and therefore specify the same state. What is physically meaningful is the stabilizer group, not a particular choice of generators.

\section{The Clifford group}
\index{Clifford group}%

\subsection{Why the normalizer of the Pauli group appears}

Unitary gates that transform Pauli constraints into Pauli constraints preserve the family of stabilizer states. This requirement leads directly to the Clifford group.

Given a subgroup $H$ of a larger group $G$, the \emph{normalizer} of $H$ in $G$ is the set of elements of $G$ whose conjugation leaves $H$ invariant. In the present setting the larger group is the unitary group on $n$ qubits and the subgroup of interest is $\Pauli_n$.

\begin{definition}[Clifford group]
The $n$-qubit Clifford group is
\begin{equation}
  \Cliff_n
  =\left\{
  U\in U(2^n):
  U\Pauli_nU^\dagger=\Pauli_n
  \right\}.
  \label{eq:clifford-definition-revised}
\end{equation}
Equivalently, $U$ is Clifford when conjugation by $U$ maps every Pauli string to another Pauli string, including its phase.
\end{definition}

Global phases multiplying $U$ do not affect the conjugation action, so they have no physical significance here.

\begin{proposition}[Clifford gates preserve stabilizer states]
Let $\ket\psi$ be stabilized by $\mathcal S$ and let $U\in\Cliff_n$. Then $U\ket\psi$ is stabilized by
\begin{equation}
  U\mathcal S U^\dagger
  =\{UgU^\dagger:g\in\mathcal S\}.
  \label{eq:conjugated-stabilizer-group}
\end{equation}
In particular, a Clifford unitary maps stabilizer states to stabilizer states.
\end{proposition}

\begin{proof}
For every $g\in\mathcal S$,
\begin{equation}
  (UgU^\dagger)U\ket\psi
  =Ug\ket\psi
  =U\ket\psi.
\end{equation}
Since $U$ is Clifford, $UgU^\dagger$ is again a Pauli operator. Conjugation preserves products and commutators, so the transformed generators remain independent and mutually commuting. They therefore form a stabilizer group for $U\ket\psi$.
\end{proof}

Under Clifford evolution there is no need to update $2^n$ state amplitudes. It is enough to conjugate the generators.

\subsection{Generating Clifford gates}
\index{Clifford gate}%
    \label{sec:clifford-generators-ch13}

Up to an overall phase, the Clifford group is generated by the Hadamard gate,
\begin{equation}
  H=\frac1{\sqrt2}
  \begin{pmatrix}
    1&1\\1&-1
  \end{pmatrix},
\end{equation}
the phase gate,
\begin{equation}
  S=\begin{pmatrix}
    1&0\\0&\ii
  \end{pmatrix},
\end{equation}
and CNOT,
\begin{equation}
  \mathrm{CNOT}_{c\to t}\ket{a,b}
  =\ket{a,a\oplus b},
  \qquad a,b\in\Ftwo.
\end{equation}
The single-qubit conjugation rules are
\begin{align}
  HXH&=Z,
  & HZH&=X,
  & HYH&=-Y,
  \label{eq:hadamard-pauli-rules}\\
  SXS^\dagger&=Y,
  & SYS^\dagger&=-X,
  & SZS^\dagger&=Z.
  \label{eq:phase-pauli-rules}
\end{align}
For a CNOT with control $c$ and target $t$,
\begin{align}
  X_c&\longmapsto X_cX_t,
  & Z_c&\longmapsto Z_c,
  \label{eq:cnot-control-rules}\\
  X_t&\longmapsto X_t,
  & Z_t&\longmapsto Z_cZ_t.
  \label{eq:cnot-target-rules}
\end{align}
Since $Y=\ii XZ$, these rules also determine the action on any Pauli string containing $Y$ factors.

As an illustration, consider the conjugation of $X_c$. Its action can be checked directly on a computational-basis state:
\begin{align}
  \mathrm{CNOT}(X_c\otimes\id)\mathrm{CNOT}\ket{a,b}
  &=\mathrm{CNOT}(X_c\otimes\id)\ket{a,a\oplus b}\\
  &=\mathrm{CNOT}\ket{a\oplus1,a\oplus b}\\
  &=\ket{a\oplus1,b\oplus1}\\
  &=(X_c\otimes X_t)\ket{a,b}.
\end{align}
The other CNOT rules follow similarly.

\begin{example}[Bell-state preparation by generator updates]
The state $\ket{00}$ is stabilized by
\begin{equation}
  \mathcal S_0=\langle Z_1,Z_2\rangle.
\end{equation}
Apply $H$ on qubit 1. Equation~\eqref{eq:hadamard-pauli-rules} gives
\begin{equation}
  Z_1\longmapsto X_1,
  \qquad
  Z_2\longmapsto Z_2.
\end{equation}
Then apply $\mathrm{CNOT}_{1\to2}$. Equations~\eqref{eq:cnot-control-rules}--\eqref{eq:cnot-target-rules} give
\begin{equation}
  X_1\longmapsto X_1X_2,
  \qquad
  Z_2\longmapsto Z_1Z_2.
\end{equation}
These are precisely the stabilizers of $\ket{\Phi^+}$. The circuit therefore prepares the Bell state without ever requiring an amplitude-level calculation.
\end{example}

\begin{example}[Preparing a GHZ state]
The same logic extends immediately to many qubits. Begin with $\ket0^{\otimes n}$, stabilized by $Z_1,\ldots,Z_n$. Apply $H_1$, followed by the CNOT chain
\begin{equation}
  \mathrm{CNOT}_{1\to2},
  \mathrm{CNOT}_{2\to3},
  \ldots,
  \mathrm{CNOT}_{n-1\to n}.
\end{equation}
The first generator becomes
\begin{equation}
  Z_1\xrightarrow{H_1}X_1
  \longrightarrow X_1X_2
  \longrightarrow X_1X_2X_3
  \longrightarrow\cdots\longrightarrow X_1X_2\cdots X_n.
\end{equation}
Meanwhile the remaining $Z$ generators are converted into nearest-neighbor parity constraints. After a harmless change of generating set, one obtains
\begin{equation}
  X_1X_2\cdots X_n,
  \quad
  Z_1Z_2,
  \quad
  Z_2Z_3,
  \ldots,
  Z_{n-1}Z_n,
\end{equation}
which are the generators in Eq.~\eqref{eq:ghz-generators}. Thus the familiar GHZ circuit is tracked by updating only $n$ Pauli strings.
\end{example}

\section{Binary tableaux}
\index{Stabilizer tableau}%

The previous sections already provide a compact state description. A tableau organizes that description into a form suitable for systematic algebraic updates.

For a stabilizer state, choose $n$ independent generators. A tableau has one row per generator,
\begin{equation}
  (\mathbf x\mid\mathbf z\mid r),
  \label{eq:tableau-row-revised}
\end{equation}
where $(\mathbf x,\mathbf z)$ is the binary Pauli label and $r\in\Ftwo$ records the sign $(-1)^r$. With $n$ generators, each row contains $2n+1$ bits, so the full state description requires only
\begin{equation}
  n(2n+1)=O(n^2)
\end{equation}
binary data.

The generating set is not unique. If $g_j$ and $g_k$ are generators, replacing
\begin{equation}
  g_k\longmapsto g_kg_j
  \label{eq:stabilizer-row-operation}
\end{equation}
changes the generating list but not the group it generates. In binary language this is an elementary row addition over $\Ftwo$, together with the appropriate update of the phase bit. Such row operations are analogous to Gaussian elimination and will be useful when measurements are performed. The two binary labels are added modulo two; the sign is obtained by multiplying the local Pauli factors using Eq.~\eqref{eq:pauli-products} and collecting their phases together with the original signs. For commuting Hermitian strings the final phase relative to the unsigned representative is $+1$ or $-1$.

The phase bit cannot be ignored. For instance, a row representing $Y$ has $(x,z)=(1,1)$. Under Hadamard conjugation,
\begin{equation}
  HYH=-Y,
\end{equation}
so the binary Pauli label remains that of $Y$ while the sign changes. A simulator that stored only $\mathbf x$ and $\mathbf z$ would lose this information and would eventually predict wrong measurement eigenvalues.

For the Bell-state preparation above, the unsigned binary part of the tableau evolves as
\begin{equation}
  \begin{array}{c|c|c}
  \text{stage}&\mathbf x&\mathbf z\\ \hline
  \ket{00}:Z_1&00&10\\
  \ket{00}:Z_2&00&01\\ \hline
  H_1:X_1&10&00\\
  H_1:Z_2&00&01\\ \hline
  \mathrm{CNOT}:X_1X_2&11&00\\
  \mathrm{CNOT}:Z_1Z_2&00&11
  \end{array}
  \label{eq:bell-tableau-example}
\end{equation}
All phase bits are zero in this particular example.

The binary representation has a geometric interpretation. Clifford conjugation preserves Pauli commutation, so its action on the $2n$ binary coordinates preserves the symplectic product in Eq.~\eqref{eq:symplectic-product-revised}. Ignoring phases, Clifford gates therefore act by invertible binary symplectic transformations. This is the algebraic reason tableau updates remain inside the same finite binary structure. The phase vector must then be updated separately to recover the exact Pauli operators.

\section{Pauli measurements in the stabilizer representation}

A nontrivial Hermitian Pauli observable $P$ (excluding $\pm\id$) has eigenvalues $m=\pm1$ and projectors
\begin{equation}
  Q_m=\frac{\id+mP}{2}.
  \label{eq:pauli-measurement-projectors}
\end{equation}
For a pure stabilizer state, a Pauli measurement has a particularly simple algebraic description. Measurements of $P=\pm\id$ simply return the corresponding fixed sign.

\subsection{Deterministic and random outcomes}
\index{Pauli measurement!outcome probabilities}%

Let $\ket\psi$ be a stabilizer state with stabilizer group $\mathcal S$.

If $P$ commutes with every element of $\mathcal S$, then $P\ket\psi$ is also stabilized by $\mathcal S$:
\begin{equation}
  gP\ket\psi=Pg\ket\psi=P\ket\psi
  \qquad\forall g\in\mathcal S.
\end{equation}
The common $+1$ eigenspace of $\mathcal S$ is one-dimensional, so $P\ket\psi$ must be proportional to $\ket\psi$. Since $P^2=\id$ and $P$ is Hermitian,
\begin{equation}
  P\ket\psi=\pm\ket\psi.
\end{equation}
The measurement outcome is therefore deterministic. Equivalently, for a maximal stabilizer group either $P\in\mathcal S$ or $-P\in\mathcal S$. To determine the sign using generator rows alone, solve the binary linear system expressing the label of $P$ as a sum of generator labels, then multiply the corresponding signed generators.

If instead $P$ anticommutes with at least one stabilizer $g\in\mathcal S$, then
\begin{align}
  \bra\psi P\ket\psi
  &=\bra\psi gPg\ket\psi\\
  &=-\bra\psi P\ket\psi,
\end{align}
so
\begin{equation}
  \bra\psi P\ket\psi=0.
\end{equation}
The Born probabilities are
\begin{equation}
  p_m
  =\bra\psi Q_m\ket\psi
  =\frac{1+m\bra\psi P\ket\psi}{2}
  =\frac12.
  \label{eq:random-pauli-measurement-probabilities}
\end{equation}
The outcome is exactly unbiased.

These two cases exhaust all Pauli measurements on a pure stabilizer state: either the measured Pauli commutes with all generators or at least one generator anticommutes with it.

\subsection{Updating the generators after a random measurement}
\index{Pauli measurement!generator updates}%

Suppose $P$ anticommutes with at least one generator. Choose one such generator and call it $g_j$. For every other generator $g_k$ that anticommutes with $P$, replace
\begin{equation}
  g_k\longmapsto g_kg_j.
  \label{eq:measurement-row-cleaning}
\end{equation}
Since both $g_k$ and $g_j$ anticommute with $P$, their product commutes with $P$. Generators that already commute with $P$ are left unchanged. Finally replace $g_j$ by
\begin{equation}
  mP,
  \label{eq:measurement-generator-replacement}
\end{equation}
where $m=\pm1$ is the observed outcome.

\begin{proposition}[Correctness of the Pauli-measurement update]
The generators obtained from Eqs.~\eqref{eq:measurement-row-cleaning}--\eqref{eq:measurement-generator-replacement} are independent, mutually commuting, and stabilize the normalized post-measurement state
\begin{equation}
  \ket{\psi_m}
  =\frac{Q_m\ket\psi}{\sqrt{p_m}}
  =\sqrt2\,Q_m\ket\psi.
  \label{eq:post-measurement-stabilizer-state}
\end{equation}
\end{proposition}

\begin{proof}
Every unchanged generator commutes with $P$ by construction. If both $g_k$ and $g_j$ anticommute with $P$, then
\begin{equation}
  P(g_kg_j)
  =(-g_kP)g_j
  =g_kg_jP,
\end{equation}
so the modified generator also commutes with $P$. Products of original stabilizers commute with one another because $\mathcal S$ is Abelian.

For an unchanged generator $g_k$,
\begin{equation}
  g_kQ_m\ket\psi
  =Q_mg_k\ket\psi
  =Q_m\ket\psi.
\end{equation}
For a modified generator $g_kg_j$, the same argument applies because it commutes with $Q_m$ and
\begin{equation}
  g_kg_j\ket\psi=\ket\psi.
\end{equation}
Finally,
\begin{equation}
  (mP)Q_m
  =Q_m,
\end{equation}
so the measured constraint also stabilizes the post-measurement state.

The replacements $g_k\mapsto g_kg_j$ are invertible row operations and therefore preserve independence. The generator $g_j$, which anticommutes with $P$, is replaced by the new independent constraint $mP$. Hence the updated set again contains $n$ independent commuting generators.
\end{proof}

\begin{example}[Measuring $Z_1$ on a Bell state]
The state $\ket{\Phi^+}$ is stabilized by $X_1X_2$ and $Z_1Z_2$. Measuring $Z_1$ gives a random result because
\begin{equation}
  \{Z_1,X_1X_2\}=0.
\end{equation}
For outcome $m=+1$, replace $X_1X_2$ by $Z_1$ and retain $Z_1Z_2$. Their product is $Z_2$, so the post-measurement state is stabilized by $Z_1$ and $Z_2$ and is therefore $\ket{00}$.

For outcome $m=-1$, the new generator is $-Z_1$. Together with $Z_1Z_2$ it implies $-Z_2$ as a stabilizer, selecting $\ket{11}$. Thus the familiar collapse
\begin{equation}
  \ket{\Phi^+}
  \longrightarrow
  \begin{cases}
    \ket{00},&p=1/2,\\
    \ket{11},&p=1/2,
  \end{cases}
\end{equation}
is reproduced entirely at the level of Pauli constraints.
\end{example}

\section{The Gottesman--Knill theorem}
\index{Gottesman--Knill theorem}\index{Classical simulability!stabilizer circuits}%
    \label{sec:gottesman-knill-ch13}

\begin{figure}[tb]
\centering
\begin{tikzpicture}[x=1cm,y=1cm]
\node[qbox, text width=1.8cm] (P) at (0,0) {Pauli\\constraints};
\node[qbox, text width=2.2cm] (S) at (3.0,0) {stabilizer\\description};
\node[qbox, text width=2.1cm] (C) at (6.3,0) {Clifford\\updates};
\node[qbox, text width=2.2cm] (M) at (9.5,0) {Pauli\\measurement};
\node[qbox, text width=2.5cm] (GK) at (6.3,-2.0) {polynomial classical\\simulation};
\draw[qarr] (P) -- (S);
\draw[qarr] (S) -- (C);
\draw[qarr] (C) -- (M);
\draw[qarr] (M) -- (GK);
\draw[qarr] (C.south) -- (GK.north);
\end{tikzpicture}
\caption{Closure of the stabilizer description. A polynomial-size set of Pauli constraints is preserved under Clifford conjugation and admits a closed update under Pauli measurements. This closure is the mechanism behind Gottesman--Knill.}
\label{fig:stabilizer-hierarchy}
\end{figure}
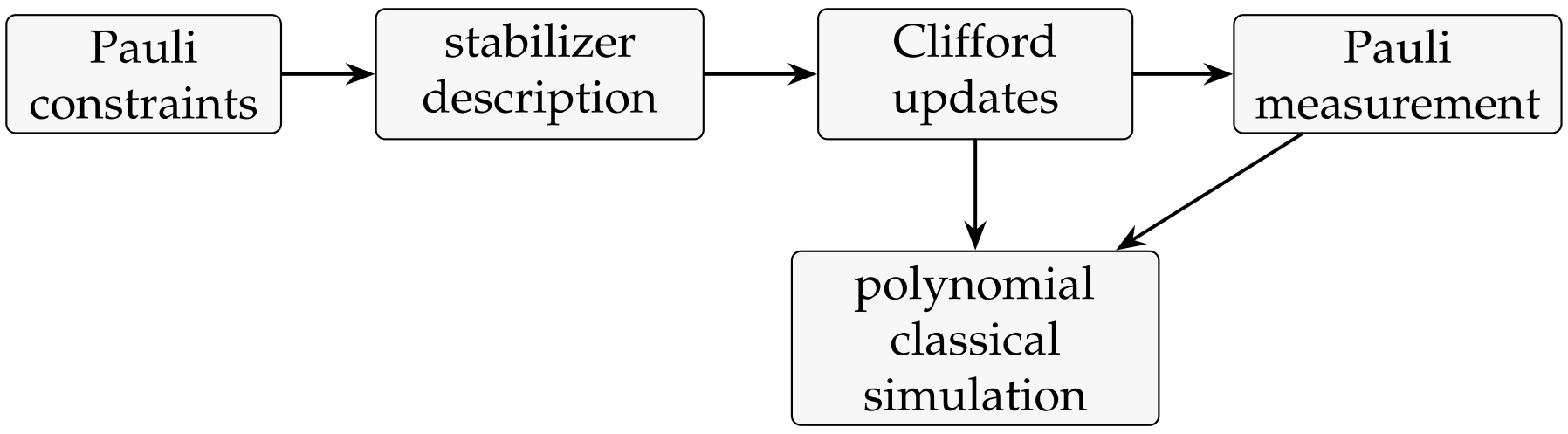

The previous sections establish a closed algebraic structure:
\begin{enumerate}
  \item stabilizer states have polynomial-size generator descriptions;
  \item Clifford gates update those generators within the Pauli group;
  \item Pauli measurements have an efficient deterministic-or-random update rule;
  \item classical feed-forward only chooses which later Clifford update to apply.
\end{enumerate}
No operation in this list requires the explicit construction of a $2^n$-component state vector (Fig.~\ref{fig:stabilizer-hierarchy}).

\begin{theorem}[Gottesman--Knill]
The measurement outcomes of a quantum circuit built from computational-basis or efficiently specified stabilizer-state preparations, elementary Clifford gates, Pauli measurements, and efficiently computed classical feed-forward can be sampled exactly on a classical computer with resources polynomial in the number of qubits and circuit operations.
\end{theorem}

\begin{guidedproof}
Represent an $n$-qubit stabilizer state by $n$ independent generator rows. The tableau requires $O(n^2)$ bits. A one- or two-qubit Clifford gate acts on every row by the conjugation rules derived in Sec.~\ref{sec:clifford-generators-ch13}, together with a deterministic phase-bit update. A Pauli measurement requires commutation tests, row multiplications with signed Pauli phases, and, in the random case, the sampling of one unbiased classical bit. All these tasks require only polynomially many binary operations.

\index{Destabilizer}%
With the generator-only representation, local Clifford gates require $O(n)$ bit operations, a random Pauli measurement can be updated in $O(n^2)$ operations, and a deterministic measurement can be resolved by Gaussian elimination in $O(n^3)$ operations. The augmented tableau of Aaronson and Gottesman~\cite{PhysRevA.70.052328} stores $n$ additional Pauli operators $d_j$, called \emph{destabilizers}, alongside the stabilizer generators $g_j$. The destabilizers commute with one another; each $d_j$ anticommutes with $g_j$ and commutes with every $g_k$ for $k\ne j$. In the deterministic case, the commutation of $P$ with each $d_j$ determines whether $g_j$ occurs in the product representing $P$ up to sign. This avoids Gaussian elimination and permits $O(n^2)$ bit operations per Pauli measurement. For a circuit of $M$ elementary gates and measurements, the resulting simulation cost is polynomial in $n$ and $M$, assuming efficient classical feed-forward. At no point is the exponentially long state vector constructed. The sampled measurement statistics are exactly those of the stabilizer circuit. This is an exact sampling statement; the explicit list of probabilities of all possible records may itself have exponential size.
\end{guidedproof}

The theorem has an important conceptual consequence. Stabilizer circuits can create Bell states and GHZ states and can include adaptive measurements, yet they remain efficiently classically simulable. The source of simulability is therefore not an absence of quantum features. It is the closure of the dynamics inside a compact algebraic representation.

This also clarifies why the theorem does not say that a stabilizer experiment can be replaced by a classical physical system, nor that every observable property of an arbitrary quantum state is easy to compute. It concerns a specific family of states, gates, and measurements for which the full evolution and output statistics can be tracked efficiently.

\section[Stabilizer codes]{Stabilizer codes}
\index{Stabilizer code}\index{Syndrome}%
The same formalism describes a subspace rather than a unique state when the stabilizer group has fewer than $n$ independent generators. If $\mathcal S$ has
\begin{equation}
  r=n-k
\end{equation}
independent generators, Eq.~\eqref{eq:stabilizer-subspace-dimension} gives
\begin{equation}
  \dim\operatorname{Ran}\Pi_{\mathcal S}
  =2^{n-r}
  =2^k.
\end{equation}
The stabilized subspace can therefore encode $k$ logical qubits into $n$ physical qubits.

A Pauli operator $P$ that commutes with every element of $\mathcal S$ maps the code space to itself. If $P$ itself belongs to $\mathcal S$, it acts trivially on every code state. Logical Pauli operations are represented by commuting Pauli operators modulo stabilizers, with global phases also identified when considering their physical action. In group language, their Pauli classes lie in
\begin{equation}
  C_{\Pauli_n}(\mathcal S)/\mathcal S,
\end{equation}
where $C_{\Pauli_n}(\mathcal S)$ denotes the centralizer of $\mathcal S$ inside the Pauli group. This is the algebraic starting point of stabilizer quantum error correction. A full treatment of encoding, syndromes, and error correction is beyond the scope of these notes.
\section{Conclusions}

The stabilizer formalism replaces amplitude-level descriptions by commuting Pauli constraints. The Pauli group supplies the constraints, the binary symplectic representation encodes their commutation relations, and $n$ independent commuting stabilizers select a unique $n$-qubit stabilizer state. The corresponding density matrix is the uniform group average in Eq.~\eqref{eq:stabilizer-density-operator}.

Clifford unitaries preserve the Pauli group under conjugation and therefore map stabilizer states to stabilizer states. Pauli measurements also admit a closed update rule: their outcomes are either predetermined by the existing constraints or exactly unbiased, after which a new stabilizer generator replaces one incompatible constraint. These operations can be stored and updated with polynomial classical resources, which gives the constructive content of the Gottesman--Knill theorem.

The next step is to understand what is missing from this efficiently simulable sector. The following chapter introduces states and operations that cannot be described as stabilizer resources alone and asks how this additional nonstabilizer structure can be quantified.

\chapterguide{
\item Explain why phases $\pm1$ and $\pm\ii$ are required for closure of the Pauli group and use the binary symplectic product to test commutation.
\item Distinguish a stabilizer group from one particular generating set, and know why $r$ independent stabilizers define a subspace of dimension $2^{n-r}$.
\item Use the projector formula $\Pi_{\mathcal S}=|\mathcal S|^{-1}\sum_{g\in\mathcal S}g$ and specialize it to pure stabilizer states.
\item Update stabilizer generators under $H$, $S$, CNOT, and Pauli measurements.
\item State the Gottesman--Knill theorem and identify the algebraic closure responsible for efficient classical simulation.
}{
\item Why can two anticommuting Pauli operators not both stabilize the same nonzero state with eigenvalue $+1$?
\item Why does each independent stabilizer halve the dimension of the stabilized subspace?
\item Why is the phase bit necessary in a binary tableau even though global phases of state vectors are physically irrelevant?
\item Why is a Pauli measurement exactly unbiased when the measured Pauli anticommutes with one stabilizer generator?
\item How can a circuit create highly entangled states and nevertheless satisfy Gottesman--Knill?
}{
\item Compute the symplectic products among $X_1Z_2$, $Y_1X_2$, and $Z_1Z_2$, and verify the results directly from Pauli multiplication.
\item \par Let a three-qubit stabilizer subspace be defined by $g_1=Z_1Z_2$ and $g_2=Z_2Z_3$. Construct the group projector, determine its rank and give an orthonormal basis of the subspace. How do the additional constraints $\pm X_1X_2X_3$ select different pure states?
\item Starting from the GHZ generators $X_1X_2X_3$, $Z_1Z_2$, and $Z_2Z_3$, determine the new stabilizers after measuring $X_2$ and obtaining outcome $-1$.
}

\chapter[Magic States]{Magic States}
\label{chap:magic}

\section{Introduction}
\index{SRE|see{Stabilizer R\'enyi entropy}}%

The stabilizer formalism identifies a remarkably rich part of quantum mechanics that remains efficiently tractable on a classical computer. Stabilizer states include highly entangled Bell and GHZ states; Clifford circuits contain genuinely entangling gates; and Pauli measurements produce quantum back-action and random outcomes. Nevertheless, the entire stabilizer--Clifford sector is closed under an efficient classical description. Entanglement and superposition are therefore not, by themselves, sufficient to identify the resource that takes quantum computation beyond this sector.

The missing ingredient is usually called \emph{magic} or \emph{nonstabilizerness}. A magic state is a state that cannot be written as a convex mixture of stabilizer states. Suitable magic ancillas allow an otherwise stabilizer computation to implement non-Clifford transformations, and thereby to escape the closed algebraic structure underlying the Gottesman--Knill theorem~\cite{bravyikitaev2005}.

The discussion is naturally organized as a resource theory. Stabilizer states form the free set, Clifford unitaries are the reversible free transformations, and more general stabilizer protocols provide the free processing used in preparation, measurement, and distillation. Quantitative monotones then measure different aspects of the departure from the stabilizer set. We shall use two complementary examples: the robustness of magic, which has a direct convex-geometric interpretation, and stabilizer R\'enyi entropies, which are built directly from Pauli expectation values.

\section{Why the Clifford sector is not universal}
\index{Clifford group!nonuniversality}%

For a fixed number of qubits, Clifford unitaries preserve the Pauli group under conjugation,
\begin{equation}
  U P U^\dagger\in\Pauli_n
  \qquad
  \text{for every }P\in\Pauli_n.
\end{equation}
Modulo global phases, this gives only finitely many transformations of the finite Pauli group. The Clifford group is therefore not dense in the full unitary group and cannot approximate arbitrary quantum gates.

A standard way to leave this sector is to add the single-qubit gate
\begin{equation}
  T=
  \begin{pmatrix}
    1&0\\
    0&\e^{\ii\uppi/4}
  \end{pmatrix}.
  \label{eq:magic-T-gate}
\end{equation}
It is not a Clifford gate. Indeed,
\begin{equation}
  TXT^\dagger=\frac{X+Y}{\sqrt2},
  \label{eq:T-not-clifford}
\end{equation}
which is not a Pauli operator. Clifford gates supplemented by $T$ give a standard approximately universal gate set. Thus one may regard the $T$ gate as a controlled way of breaking the Pauli-preserving structure.

The Gottesman--Knill theorem in Sec.~\ref{sec:gottesman-knill-ch13} also gives a computational interpretation of the same distinction. Stabilizer preparations, Clifford gates, Pauli measurements, and classical feed-forward can be tracked in polynomial time using stabilizer generators. Adding a generic non-Clifford resource destroys that closed update rule. Classical simulation then requires methods beyond the closed stabilizer update rules; its cost depends on the circuit.

\section{Magic as a resource theory}
\index{Magic}\index{Nonstabilizerness}\index{Resource theory!magic}%

The resource-theory language introduced for entanglement in Sec.~\ref{sec:resource-theories-ch4} can be used almost unchanged, but with a different free set. We follow the stabilizer resource theory of Ref.~\cite{Veitch_2014}.

\begin{definition}[Free stabilizer states]
Let $\mathrm{Stab}_n$ denote the finite set of pure $n$-qubit stabilizer states. The set of free mixed states is their convex hull,
\begin{equation}
  \STAB_n=
  \operatorname{conv}
  \left\{
    \proj\phi:
    \ket\phi\in\mathrm{Stab}_n
  \right\}.
  \label{eq:magic-stab-polytope}
\end{equation}
A state outside $\STAB_n$ is called a \emph{magic state} or a \emph{nonstabilizer state}.
\end{definition}

For deterministic unitary dynamics, the free transformations are the Clifford unitaries. They permute pure stabilizer states and therefore preserve the whole convex set $\STAB_n$. When measurements and state conversion are included, it is useful to enlarge the free operations to \emph{stabilizer protocols}: Clifford unitaries, preparation of stabilizer ancillas, Pauli measurements, classical randomness and feed-forward, and discarding subsystems. These operations still cannot create magic from a free input. This holds for each nonzero-probability measurement branch as well as for the averaged output.

This distinction is useful later when discussing distillation. Clifford unitaries describe the reversible free dynamics, whereas stabilizer protocols provide the additional operations needed to postselect, discard qubits, and process many noisy resource states.

A magic monotone $M$ should not increase under free processing. With a convention in which the monotone vanishes on free states,
\begin{equation}
  M[\Phi(\rho)]\le M(\rho)
\end{equation}
for every deterministic free operation $\Phi$. A monotone is \emph{faithful} when
\begin{equation}
  M(\rho)=0
  \quad\Longleftrightarrow\quad
  \rho\in\STAB_n;
\end{equation}
that is, it vanishes exactly on the free set and is strictly positive on every resource state. Different monotones quantify different aspects of the resource, so there is no reason to expect a single scalar to answer every question about classical simulation or state conversion.

The analogy with entanglement is summarized in Table~\ref{tab:entanglement-magic-resource}.

\begin{table}[tb]
\centering
\caption{Parallel resource-theory language for bipartite entanglement and magic. The two resource theories have different free operations and tasks.}
\label{tab:entanglement-magic-resource}
\begin{tabular}{lll}
\toprule
 & Entanglement & Magic \\
\midrule
Free states & separable states & stabilizer mixtures \\
Free processing & LOCC & stabilizer protocols \\
Reversible free unitaries & local unitaries & Clifford unitaries \\
Typical resource state & Bell pair & $T$-type magic state \\
Purification task & entanglement distillation & magic-state distillation \\
\bottomrule
\end{tabular}
\end{table}

\section{The stabilizer polytope}
\index{Stabilizer polytope}%

\subsection{One qubit: an octahedron inside the Bloch ball}
\index{Stabilizer polytope!single qubit}%

A one-qubit density operator can be written as
\begin{equation}
  \rho=\frac12\left(\id+r_xX+r_yY+r_zZ\right),
  \qquad
  \norm{\mathbf r}_2\le1.
  \label{eq:magic-bloch-state}
\end{equation}
The six pure one-qubit stabilizer states are the $\pm1$ eigenstates of $X$, $Y$, and $Z$. Their Bloch vectors are
\begin{equation}
  \pm\hat x,
  \qquad
  \pm\hat y,
  \qquad
  \pm\hat z.
\end{equation}
Their convex hull is an octahedron contained in the Bloch ball.

\begin{proposition}[One-qubit stabilizer octahedron]
A one-qubit state belongs to $\STAB_1$ if and only if
\begin{equation}
  |r_x|+|r_y|+|r_z|\le1.
  \label{eq:magic-octahedron-condition}
\end{equation}
\end{proposition}

\begin{proof}
Every convex combination of the six Pauli eigenstates has a Bloch vector in the convex hull of the six coordinate-axis vertices, and therefore obeys Eq.~\eqref{eq:magic-octahedron-condition}.

Conversely, suppose
\begin{equation}
  s=|r_x|+|r_y|+|r_z|\le1.
\end{equation}
Let $\rho_{x,\operatorname{sgn}r_x}$ denote the $X$ eigenstate whose Bloch vector points along the sign of $r_x$, and similarly for $Y$ and $Z$. Then
\begin{align}
  \rho={}&(1-s)\frac{\id}{2}
  +|r_x|\rho_{x,\operatorname{sgn}r_x}
  +|r_y|\rho_{y,\operatorname{sgn}r_y}
  +|r_z|\rho_{z,\operatorname{sgn}r_z}.
  \label{eq:magic-octahedron-decomposition}
\end{align}
The maximally mixed state is itself the equal mixture of any pair of opposite Pauli eigenstates. When a component $r_j$ is zero, the corresponding term vanishes and either sign may be chosen. Equation~\eqref{eq:magic-octahedron-decomposition} is therefore a convex decomposition into stabilizer states.
\end{proof}

There is an immediate consequence for pure states. A pure qubit has $\norm{\mathbf r}_2=1$, while $\norm{\mathbf r}_1\ge\norm{\mathbf r}_2$. Equality $\norm{\mathbf r}_1=1$ occurs on the Bloch sphere only when one Cartesian component has magnitude one and the other two vanish. Hence the only pure free one-qubit states are precisely the six Pauli eigenstates; every other pure qubit state is magic.

\subsection{Why the geometric construction rapidly becomes difficult}
\index{Stabilizer state!counting}%

The one-qubit octahedron is unusually simple. For $n$ qubits the density matrices live in an affine space of real dimension $4^n-1$, and the stabilizer polytope is the convex hull of a rapidly growing number of pure stabilizer states. A standard counting result gives
\begin{equation}
  N_{\mathrm{stab}}(n)
  =2^n\prod_{j=1}^{n}(2^j+1).
  \label{eq:number-stabilizer-states}
\end{equation}
The origin of Eq.~\eqref{eq:number-stabilizer-states} can be understood from the binary symplectic description introduced previously. Ignoring the signs of the generators, a pure stabilizer state is specified by $n$ independent commuting Pauli directions. In $\mathbb F_2^{2n}$ these directions span an $n$-dimensional subspace on which the symplectic product vanishes. The number of such maximal commuting subspaces is
\[
  \prod_{j=1}^{n}(2^j+1).
\]
Once one such subspace has been chosen, the $n$ independent generators admit $2^n$ consistent assignments of their $\pm1$ eigenvalues, producing the prefactor $2^n$. Their product gives Eq.~\eqref{eq:number-stabilizer-states}. The counting of the maximal commuting subspaces is a standard result of finite symplectic geometry and will not be derived here. See also Ref.~\cite{gottesman1997stabilizercodesquantumerror,PhysRevA.70.052328}.

Because a pure density matrix cannot be written as a nontrivial convex combination of distinct density matrices, every pure stabilizer state is a vertex of the polytope.

\begin{table}[tb]
\centering
\caption{Growth of the stabilizer polytope. The second column is the affine dimension of the full $n$-qubit state space; the third is the number of pure stabilizer vertices.}
\label{tab:stabilizer-state-count}
\begin{tabular}{c@{\qquad}r@{\qquad}r}
\toprule
$n$ & state-space dimension & $N_{\mathrm{stab}}(n)$ \\
\midrule
1 & 3 & 6 \\
2 & 15 & 60 \\
3 & 63 & 1\,080 \\
4 & 255 & 36\,720 \\
5 & 1\,023 & 2\,423\,520 \\
6 & 4\,095 & 315\,057\,600 \\
7 & 16\,383 & 81\,284\,860\,800 \\
\bottomrule
\end{tabular}
\end{table}

A useful recurrence follows immediately from Eq.~\eqref{eq:number-stabilizer-states}:
\begin{equation}
  N_{\mathrm{stab}}(n)
  =2(2^n+1)N_{\mathrm{stab}}(n-1),
  \qquad
  N_{\mathrm{stab}}(1)=6.
\end{equation}
Each additional qubit therefore multiplies the number of vertices by a factor that itself grows exponentially with $n$. The set of free pure states itself grows combinatorially with the number of qubits.

Asymptotically,
\begin{equation}
  \log N_{\mathrm{stab}}(n)
  =\frac{n^2+3n}{2}+O(1).
\end{equation}
Thus the set of vertices grows as $2^{\Theta(n^2)}$. Already for two qubits the analog of the octahedron is a polytope in a $15$-dimensional affine space with $60$ vertices. This combinatorial growth is one reason why useful magic monotones should not require an explicit construction of all facets of the stabilizer polytope.

\section{\texorpdfstring{$T$}{T}-type magic and gate injection}
\index{Magic state!T type}\index{Gate injection}%

The state naturally associated with the $T$ gate is
\begin{equation}
  \ket A=T\ket+
  =\frac{\ket0+\e^{\ii\uppi/4}\ket1}{\sqrt2}.
  \label{eq:A-magic-state}
\end{equation}
Its Bloch vector is
\begin{equation}
  \mathbf r_A=\frac1{\sqrt2}(1,1,0).
  \label{eq:A-bloch-vector}
\end{equation}
Therefore
\begin{equation}
  |r_x|+|r_y|+|r_z|=\sqrt2>1,
\end{equation}
so $\ket A$ lies outside the stabilizer octahedron.

The importance of $\ket A$ is not only geometric. It can be consumed to implement a non-Clifford gate using otherwise free stabilizer processing. Let
\begin{equation}
  \ket\psi=\alpha\ket0+\beta\ket1
\end{equation}
be a data qubit and prepare an ancilla in $\ket A$. Apply a CNOT with the data qubit as control and the ancilla as target. The resulting state is
\begin{align}
  \ket\Psi
  =\frac1{\sqrt2}\Bigl[
  &\alpha\ket0\left(\ket0+\e^{\ii\uppi/4}\ket1\right)
  \nonumber\\
  &+\beta\ket1\left(\ket1+\e^{\ii\uppi/4}\ket0\right)
  \Bigr].
  \label{eq:magic-injection-joint}
\end{align}
Now measure the ancilla in the computational basis.

\begin{figure}[tb]
\centering
\begin{tikzpicture}[x=1cm,y=1cm]
\begin{scope}[xshift=-3.25cm]
\node[qpaneltitle] at (0,2.55) {single-qubit geometry};
\fill[blue!10] (0,0) circle (1.35);
\draw (0,0) circle (1.35);
\draw[qarr] (-1.65,0) -- (1.72,0) node[right] {$x$};
\draw[qarr] (0,-1.65) -- (0,1.72) node[above] {$y$};
\fill[red!15] (0,1.35) -- (1.35,0) -- (0,-1.35) -- (-1.35,0) -- cycle;
\draw[thick] (0,1.35) -- (1.35,0) -- (0,-1.35) -- (-1.35,0) -- cycle;
\draw[thick,->] (0,0) -- (0.955,0.955);
\fill (0.955,0.955) circle (1.7pt);
\node[qlabel, anchor=west] at (1.00,1.02) {$\ket A$};
\fill[white] (0.675,0.675) circle (2.2pt);
\draw (0.675,0.675) circle (2.2pt);
\node[qlabel, anchor=east,rotate=45] at (0.50,0.84) {$q=1/\sqrt2$};
\node[qlabel] at (0,-1.98) {$z=0$ Bloch slice};
\end{scope}
\begin{scope}[xshift=1.45cm]
\node[qpaneltitle] at (2.85,2.55) {gate injection};
\node[qbox, minimum width=1.8cm] (m) at (0.0,0.0) {magic ancilla\\$\ket A$};
\node[qbox, text width=2.6cm] (cl) at (3.0,0.0) {Clifford coupling\\+ Pauli \mbox{measurement}\\+ feed-forward};
\node[qbox, text width=1.9cm] (gate) at (6.05,0.0) {effective\\$T$ gate};
\draw[qarr] (m) -- (cl);
\draw[qarr] (cl) -- (gate);
\end{scope}
\end{tikzpicture}
\caption{Geometry and gate injection with one-qubit magic. Left: in the $z=0$ Bloch-sphere slice, stabilizer mixtures form the red diamond. The $T$-type state $\ket A$ lies on the Bloch sphere outside the free region; depolarizing noise moves it radially toward the origin and reaches the stabilizer boundary at $q=1/\sqrt2$. Right: a magic ancilla is consumed by Clifford processing, measurement, and feed-forward to implement a non-Clifford $T$ gate.}
\label{fig:magic-polytope-injection}
\end{figure}
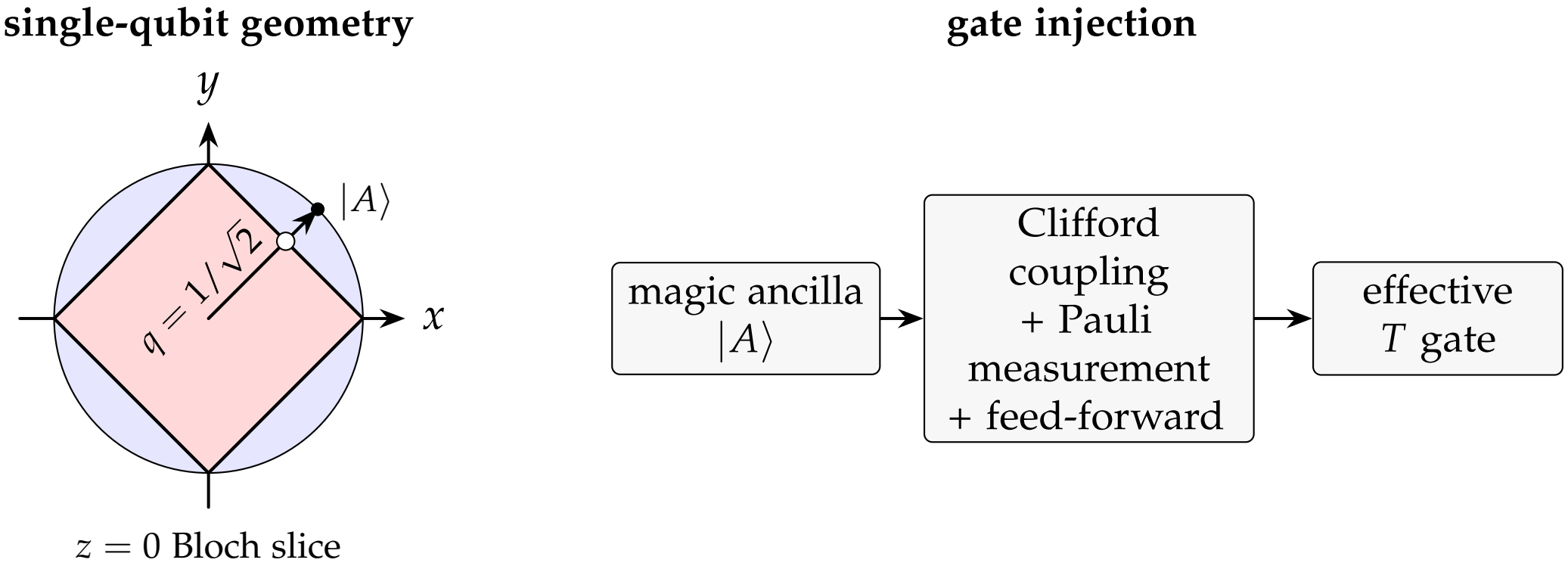

For outcome $0$, the unnormalized data state is
\begin{equation}
  \frac1{\sqrt2}
  \left(
  \alpha\ket0+\e^{\ii\uppi/4}\beta\ket1
  \right)
  =\frac1{\sqrt2}T\ket\psi.
\end{equation}
For outcome $1$, it is
\begin{equation}
  \frac1{\sqrt2}
  \left(
  \e^{\ii\uppi/4}\alpha\ket0+\beta\ket1
  \right)
  =\frac{\e^{\ii\uppi/4}}{\sqrt2}T^\dagger\ket\psi.
\end{equation}
Both outcomes occur with probability $1/2$. In the second branch one applies the Clifford phase gate
\begin{equation}
  S=\diag(1,\ii),
\end{equation}
for which
\begin{equation}
  ST^\dagger=T.
\end{equation}
The two branches therefore yield the same final state $T\ket\psi$, up to an irrelevant global phase (Fig.~\ref{fig:magic-polytope-injection}).

The injection protocol implements the $T$ gate on an arbitrary data state, including a qubit entangled with a reference, because the two corrected branch operators are proportional to $T$~\cite{bravyikitaev2005}. No non-Clifford unitary was applied directly to the data. The non-Clifford resource entered through the ancilla state and was consumed by the measurement.

\section{Quantifying magic}

The stabilizer polytope gives a complete geometric picture for one qubit, but Table~\ref{tab:stabilizer-state-count} shows why direct polytope geometry becomes cumbersome as $n$ grows. Many inequivalent monotones have therefore been introduced to quantify nonstabilizerness. We shall use two complementary examples. The robustness of magic quantifies how far a state lies from admitting a genuine convex stabilizer decomposition, while stabilizer R\'enyi entropies characterize how its Pauli expectation values are distributed.

\subsection{Robustness of magic}
\index{Robustness of magic}%

A general density matrix can be expanded as an affine, and therefore possibly signed, combination of stabilizer states, since projectors onto tensor products of one-qubit Pauli eigenstates span the Hermitian operator space. We use the signed-weight convention of Ref.~\cite{howardcampbell2017}. Negative coefficients are unnecessary exactly when the state lies inside the stabilizer polytope.

\begin{definition}[Robustness of magic]
The robustness of magic is
\begin{equation}
  \mathcal R(\rho)
  =
  \min_{\{x_j,\sigma_j\}}
  \left\{
  \sum_j|x_j|:
  \rho=\sum_jx_j\sigma_j,
  \quad
  \sigma_j\in\STAB_n
  \right\}.
  \label{eq:robustness-magic}
\end{equation}
Because every $\sigma_j$ has unit trace, every feasible decomposition automatically satisfies $\sum_jx_j=1$.
\end{definition}

For a free state, a convex decomposition exists and gives $\mathcal R=1$. Conversely, $\mathcal R=1$ is possible only when an optimal signed decomposition can be chosen with no negative weight. Therefore
\begin{equation}
  \mathcal R(\rho)=1
  \quad\Longleftrightarrow\quad
  \rho\in\STAB_n.
  \label{eq:robustness-faithful}
\end{equation}
Thus $\mathcal R$ measures how much cancellation between positive and negative stabilizer weights is required to represent $\rho$. Equivalently, $\mathcal R-1$ or $\log\mathcal R$ may be used when one prefers a deterministic magic monotone that vanishes on free states. The minimum total negative weight is $(\mathcal R-1)/2$.

This gives the robustness a simple geometric meaning. Inside the stabilizer polytope all coefficients can be chosen as ordinary probabilities and $\mathcal R=1$. Outside the polytope, negative coefficients become unavoidable and $\mathcal R>1$. The same signed decompositions also appear in classical simulation methods based on sampling stabilizer states, where large positive and negative contributions must cancel. For bounded observables, sampling a signed stabilizer decomposition gives an estimator whose range is proportional to the total absolute weight; the usual sampling-cost bound at fixed additive precision scales with its square. The robustness minimizes this weight over such decompositions~\cite{howardcampbell2017}.

\paragraph[Monotonicity and a one-qubit example.]{Monotonicity and a one-qubit example.}
The basic monotonicity and a one-qubit evaluation can be checked directly. If $\Phi$ is a deterministic stabilizer protocol and
\begin{equation}
  \rho=\sum_jx_j\sigma_j,
\end{equation}
then
\begin{equation}
  \Phi(\rho)=\sum_jx_j\Phi(\sigma_j),
\end{equation}
with every $\Phi(\sigma_j)$ again free. The same signed coefficients therefore give a feasible output decomposition, and
\begin{equation}
  \mathcal R[\Phi(\rho)]\le\mathcal R(\rho).
\end{equation}

For the one-qubit state $\rho_A=\proj A$, the Bloch vector satisfies $\norm{\mathbf r_A}_1=\sqrt2$. In any signed decomposition into stabilizer vertices $\mathbf v_j$,
\begin{equation}
  \mathbf r_A=\sum_jx_j\mathbf v_j,
\end{equation}
with $\norm{\mathbf v_j}_1=1$, so the triangle inequality gives $\sum_j|x_j|\ge\sqrt2$. The bound is saturated, for example, by
\begin{equation}
  \rho_A
  =\frac1{\sqrt2}\rho_{+x}
  +\frac12\rho_{+y}
  -\frac{\sqrt2-1}{2}\rho_{-y},
\end{equation}
so that
\begin{equation}
  \mathcal R(\rho_A)=\sqrt2.
\end{equation}

The optimization becomes rapidly difficult as the number of stabilizer vertices grows, which is another reason to complement polytope-based quantities with measures built directly from expectation values.

\subsection{Stabilizer R\'enyi entropies}
\index{Stabilizer Renyi entropy@Stabilizer R\'enyi entropy}%

Stabilizer R\'enyi entropies provide a family of pure-state magic measures constructed directly from Pauli expectation values. They were introduced in Ref.~\cite{leone2022}. Their form resembles the R\'enyi entropies encountered for entanglement, but the probability distribution is now associated with the Pauli expansion of the whole state rather than with Schmidt coefficients.

Let
\begin{equation}
  \overline{\Pauli}_n=\{\id,X,Y,Z\}^{\otimes n}
\end{equation}
be the set of $4^n$ phase-free Hermitian Pauli strings, and let $d=2^n$. For a pure state $\rho=\proj\psi$, define
\begin{equation}
  \Xi_P(\psi)
  =\frac1d\left[\Tr(\rho P)\right]^2,
  \qquad P\in\overline{\Pauli}_n.
  \label{eq:pauli-probability}
\end{equation}
The factors $\Xi_P$ sum to one. Indeed, the Pauli strings form an orthogonal operator basis, so
\begin{equation}
  \rho=\frac1d\sum_P\Tr(\rho P)P,
  \qquad
  \Tr(PQ)=d\,\delta_{PQ},
\end{equation}
and therefore
\begin{equation}
  \sum_P\Xi_P(\psi)
  =\frac1d\sum_P\left[\Tr(\rho P)\right]^2
  =\Tr(\rho^2)=1
\end{equation}
for a pure state. Thus $\Xi_P$ is an ordinary probability distribution over Pauli strings. Direct enumeration requires $4^n$ terms.

For $\alpha>0$, $\alpha\ne1$, define
\begin{equation}
  M_\alpha(\psi)
  =
  \frac{1}{1-\alpha}
  \log\left[
  \sum_{P\in\overline{\Pauli}_n}
  \Xi_P(\psi)^\alpha
  \right]
  -\log d.
  \label{eq:stabilizer-renyi}
\end{equation}
For a pure stabilizer state, exactly $d$ phase-free Pauli strings have expectation value $\pm1$ and the others have expectation value zero. Hence $\Xi_P=1/d$ on a support of size $d$, and the subtraction of $\log d$ makes
\begin{equation}
  M_\alpha(\psi_{\mathrm{stab}})=0.
\end{equation}

For $\alpha=2$,
\begin{equation}
  M_2(\psi)
  =-
  \log\left[
  \frac1d
  \sum_{P\in\overline{\Pauli}_n}
  \langle P\rangle_\psi^4
  \right].
  \label{eq:M2-stabilizer-entropy}
\end{equation}

\begin{example}[The $T$ state]
For $\ket A$,
\begin{equation}
  \langle\id\rangle=1,
  \qquad
  \langle X\rangle=\langle Y\rangle=\frac1{\sqrt2},
  \qquad
  \langle Z\rangle=0.
\end{equation}
Equation~\eqref{eq:M2-stabilizer-entropy} gives
\begin{align}
  M_2(A)
  &=-\log\left[
  \frac12\left(1+\frac14+\frac14\right)
  \right]
  \nonumber\\
  &=\log\frac43.
  \label{eq:M2-A-state}
\end{align}
Thus the $T$ state has a strictly positive stabilizer entropy, consistently with its position outside the stabilizer polytope.
\end{example}

\paragraph{Pauli-spectrum interpretation.}
Equation~\eqref{eq:M2-stabilizer-entropy} can be read in terms of the \emph{Pauli spectrum}, the collection of expectation values
\begin{equation}
  \left\{\langle P\rangle_\psi:
  P\in\overline{\Pauli}_n\right\}.
\end{equation}
For a pure stabilizer state this spectrum is sparse: precisely $d=2^n$ phase-free Pauli strings have expectation value $\pm1$, while the remaining $d^2-d$ strings have expectation value zero. The corresponding probability distribution $\Xi_P$ is therefore uniform on exactly $d$ Pauli strings. A nonstabilizer state generally distributes its Pauli weight differently, and the stabilizer R\'enyi entropy measures this departure from the characteristic stabilizer pattern.

The formal similarity with entanglement R\'enyi entropies should not obscure the difference between the two constructions. Entanglement entropies are R\'enyi entropies of Schmidt probabilities, or equivalently of a reduced density-matrix spectrum. Stabilizer entropies are built from global Pauli expectation values. They therefore quantify a different resource.

\subsection[Invariance, additivity, and mixed-state extensions]{Invariance, additivity, and mixed-state extensions}
\index{Stabilizer Renyi entropy@Stabilizer R\'enyi entropy!monotonicity and extensions}%

Two useful structural properties follow directly. If $C$ is Clifford,
\begin{equation}
  C^\dagger P C=\pm P'
\end{equation}
for another Pauli string $P'$, so Clifford conjugation only permutes the probabilities $\Xi_P$ and leaves $M_\alpha$ unchanged. For product states,
\begin{align}
  \Xi_{P_A\otimes P_B}(\psi\otimes\phi)
  &=\frac{1}{d_Ad_B}
  \left[
    \langle P_A\rangle_\psi
    \langle P_B\rangle_\phi
  \right]^2
  \nonumber\\
  &=\Xi_{P_A}(\psi)\,\Xi_{P_B}(\phi),
\end{align}
so ordinary R\'enyi additivity gives
\begin{equation}
  M_\alpha(\psi\otimes\phi)
  =M_\alpha(\psi)+M_\alpha(\phi).
  \label{eq:SRE-additivity}
\end{equation}
For pure states, these entropies are nonnegative and vanish exactly on stabilizer states: $\Xi_P\leq 1/d$, and the minimum entropy $\log d$ is attained only by a uniform distribution on $d$ strings with unit-magnitude expectation values. Such strings, with signs fixed by their expectation values, stabilize the state and form a group of size $d$. Leone and Bittel proved that for integer $\alpha\geq2$, $M_\alpha$ cannot increase under stabilizer protocols that take a pure input deterministically to a pure output~\cite{leonebittel2024}. Strong monotonicity, the inequality $\sum_i p_i M_\alpha(\psi_i)\leq M_\alpha(\psi)$ for conditioned pure outputs, can fail; counterexamples also exist to deterministic monotonicity for orders below two~\cite{haugpiroli2023}. For integer $\alpha\geq2$ the linearized quantity $M_\alpha^{\mathrm{lin}}=1-2^{(1-\alpha)M_\alpha}$ does obey the average monotonicity inequality~\cite{leonebittel2024}.

For mixed states, Eq.~\eqref{eq:pauli-probability} no longer defines a normalized probability distribution because
\begin{equation}
  \frac1d\sum_P\left[\Tr(\rho P)\right]^2
  =\Tr(\rho^2)<1
\end{equation}
for a genuinely mixed state. A possible extension is the convex roof
\begin{equation}
  M_\alpha^{\cup}(\rho)
  =
  \inf_{\rho=\sum_jp_j\proj{\psi_j}}
  \sum_jp_jM_\alpha(\psi_j),
  \label{eq:mixed-sre-convex-roof}
\end{equation}
which parallels the construction used earlier for mixed-state entanglement measures. This is a convex-roof extension of the entropy itself. For integer $\alpha\geq2$, a monotone extension established in Ref.~\cite{leonebittel2024} is $-\log(1-M_\alpha^{\mathrm{lin},\cup})/(\alpha-1)$, where $M_\alpha^{\mathrm{lin},\cup}$ is the convex roof of the linearized quantity. We shall not need this extension in the present discussion.

\section{Magic and entanglement are different resources}
\index{Magic!relation to entanglement}%

The stabilizer entropy allows us to compare magic with entanglement for states introduced in earlier chapters.

First consider the Bell state $\ket{\Phi^+}$. It is maximally entangled, but it is also a stabilizer state (see Eq.~\eqref{eq:bell-stabilizers-revised}). Its only nonzero phase-free Pauli expectation values are
\begin{equation}
  \langle\id\otimes\id\rangle=1,
  \quad
  \langle X\otimes X\rangle=1,
  \quad
  \langle Y\otimes Y\rangle=-1,
  \quad
  \langle Z\otimes Z\rangle=1.
\end{equation}
With $d=4$,
\begin{equation}
  M_2(\Phi^+)
  =-\log\left(\frac14\times4\right)=0.
\end{equation}
Maximal bipartite entanglement therefore does not imply magic.

Conversely, $\ket A\otimes\ket0$ is a product state and has zero bipartite entanglement, but by additivity
\begin{equation}
  M_2(A\otimes0)=M_2(A)=\log\frac43>0.
\end{equation}
It is magic without being entangled.

Finally apply a CNOT, with the first qubit as control, to this product state:
\begin{equation}
  \mathrm{CNOT}\,
  \ket A\ket0
  =
  \frac{\ket{00}+\e^{\ii\uppi/4}\ket{11}}{\sqrt2}.
  \label{eq:entangled-magic-example}
\end{equation}
The output has equal Schmidt coefficients and is therefore maximally entangled. Since CNOT is Clifford,
\begin{equation}
  M_2\!\left(
  \mathrm{CNOT}\ket A\ket0
  \right)
  =M_2(A\otimes0).
\end{equation}
A free operation in the magic resource theory can therefore create entanglement while leaving magic unchanged. The two resources quantify different restrictions on quantum states and operations.

\section{Noise, the stabilizer boundary, and magic distillation}
\index{Magic-state distillation}\index{Magic!noise threshold}%

Apply the depolarizing channel of Eq.~\eqref{eq:noisy-depolarizing-channel} to the $T$-type state,
\begin{equation}
  \rho_A(q)
  =q\proj A+(1-q)\frac{\id}{2},
  \qquad 0\le q\le1.
  \label{eq:noisy-A-state}
\end{equation}
Depolarization contracts the Bloch vector to
\begin{equation}
  \mathbf r(q)=\frac{q}{\sqrt2}(1,1,0).
\end{equation}
The octahedron criterion gives
\begin{equation}
  \rho_A(q)\notin\STAB_1
  \quad\Longleftrightarrow\quad
  q\sqrt2>1,
\end{equation}
so the exact geometric boundary is
\begin{equation}
  q_{\mathrm{stab}}=\frac1{\sqrt2}.
  \label{eq:T-geometric-threshold}
\end{equation}
For $q\le1/\sqrt2$, the state has already entered the stabilizer polytope. No stabilizer protocol can then produce a magic output from any number of such free inputs.

The same threshold can be written as a fidelity threshold with respect to the pure target $\ket A$. Since
\begin{equation}
  F_A(q)=\bra A\rho_A(q)\ket A=\frac{1+q}{2},
\end{equation}
the stabilizer boundary corresponds to
\begin{equation}
  F_A=\frac12\left(1+\frac1{\sqrt2}\right)\simeq0.8536.
\end{equation}
This threshold describes the intersection with the one-qubit stabilizer polytope along the radial noise trajectory. Fault-tolerance thresholds depend on the encoding, operations, and noise model.

For $q>1/\sqrt2$, the state contains a nonstabilizer resource, but this statement alone does not specify how efficiently that resource can be used. A \emph{magic-state distillation} protocol starts from many noisy copies,
\begin{equation}
  \rho_A(q)^{\otimes N},
\end{equation}
uses only stabilizer processing, and conditionally produces a smaller number of states with larger fidelity to a target magic state. A typical construction encodes several noisy ancillas into a stabilizer code, measures commuting Pauli checks, rejects runs with an unwanted syndrome, and decodes the accepted block. The procedure sacrifices yield in order to increase the quality of the retained resource states. The original distillation constructions are described in Ref.~\cite{bravyikitaev2005}.

This is closely analogous to entanglement distillation: many imperfect resource states are processed by free operations to obtain fewer, cleaner resource units. There is, however, no analog here of the simple reversible pure-state relation between entanglement concentration and dilution. Magic distillation thresholds and output rates depend on the chosen code, noise model, and acceptance rule.

It is therefore important to distinguish three statements:
\begin{enumerate}
  \item $\rho$ lies outside the stabilizer polytope and is therefore a resource state;
  \item a specified distillation protocol succeeds for $\rho$;
  \item the distilled states are accurate enough for a chosen fault-tolerant architecture.
\end{enumerate}
\index{Contextuality}%
The boundary in Eq.~\eqref{eq:T-geometric-threshold} answers only the first question. Protocol-specific distillation thresholds can be stricter. In the odd-prime-dimensional qudit setting, contextuality (the obstruction to assigning measurement outcomes independently of the compatible measurements performed alongside them) is a necessary resource for universal quantum computation by magic-state distillation~\cite{howard2014}.

At the level needed here, the main point is the analogy with entanglement distillation: free processing is used to sacrifice yield and obtain fewer resource states of higher quality. The detailed thresholds and update rules depend on the chosen protocol and are not needed for the present discussion.

\section{Conclusions}

The stabilizer--Clifford sector contains entangled states, entangling gates, measurements, and feed-forward, yet it is not universal and remains efficiently classically simulable. Magic identifies the resource required to leave this sector. The free mixed states form the stabilizer polytope $\STAB_n$, while Clifford unitaries preserve its pure vertices and general stabilizer protocols preserve the full free set.

For one qubit the polytope is the octahedron $|r_x|+|r_y|+|r_z|\le1$. The $T$-type state $\ket A=T\ket+$ lies outside this region and can be consumed through gate injection to realize a non-Clifford $T$ gate using otherwise stabilizer processing. For many qubits the number of stabilizer vertices grows as $2^{\Theta(n^2)}$, so direct polytope geometry quickly becomes impractical.

Magic can be quantified by several inequivalent monotones. The robustness of magic gives a convex-geometric measure of the signed stabilizer weight needed to represent a state, while stabilizer R\'enyi entropies characterize the distribution of its Pauli expectation values. Simple two-qubit examples show that magic and entanglement are distinct resources: one can be present without the other, and Clifford operations can change entanglement while preserving magic. Magic-state distillation provides the corresponding resource-purification idea for noisy nonstabilizer states.

The next chapter turns from computational resources to entanglement structure in many-body systems, where the scaling of correlations and entanglement controls a different aspect of classical simulability.

\chapterguide{
\item Distinguish the nonuniversality of Clifford operations from the presence of nontrivial entanglement and measurement dynamics inside the stabilizer sector.
\item Define the stabilizer polytope and explain the role of Clifford unitaries and stabilizer protocols as free processing.
\item Derive the one-qubit octahedron condition and locate the $T$-type state $\ket A$ relative to it.
\item Reproduce the two branches of the $T$-gate injection protocol and the Clifford feed-forward correction.
\item Explain why magic requires quantitative monotones beyond a direct construction of the stabilizer polytope, and use $M_2$ for simple pure-state examples.
\item Distinguish geometric magic thresholds from protocol-dependent magic-distillation thresholds.
}{
\item Why does the existence of entangled stabilizer states show that entanglement alone is not the resource responsible for escaping Gottesman--Knill simulability?
\item Why is $\ket A$ consumed in gate injection, and where does the non-Clifford resource enter the protocol?
\item Why does $q>1/\sqrt2$ for the noisy $T$ state not by itself guarantee success of every distillation protocol?
}{
\item \par For $R_z(\theta)=\e^{-\ii\theta Z/2}$, compute the conjugates of $X,Y,Z$ and determine all $\theta$ for which $R_z(\theta)$ is Clifford.
\item For a qubit with Bloch vector $(0.4,0.4,0.1)$, determine whether it lies in $\STAB_1$ and, if it does, construct an explicit stabilizer decomposition using Eq.~\eqref{eq:magic-octahedron-decomposition}.
\item \par Compute $M_2$ for $\ket+\otimes\ket A$. Apply a CNOT with the first qubit as control and determine the output entanglement from the reduced density matrix. What is the output $M_2$, and how does this example illustrate the distinction between magic and entanglement?
\item \par Compare the depolarized $T$-type state $\rho_A(q)$ with the mixture $q\proj A+(1-q)\proj0$, for $0\leq q\leq1$. Use Eq.~\eqref{eq:magic-octahedron-condition} to find the stabilizer region of each family. Why does the direction of the noise matter?
}

\chapter[Entanglement in Many-Body Quantum Systems]{Entanglement in Many-Body Quantum Systems}
\label{chap:manybody-monitored}

\section{Introduction}

Entanglement acquires a different role when one moves from a few qubits to an extended quantum system.  For two qubits, it is natural to ask whether a state is separable, how much entanglement it contains, or whether that entanglement can be used as a resource.  In a chain of tens or hundreds of local degrees of freedom, a different set of questions becomes more useful~\cite{RevModPhys.80.517}.  One asks how the entanglement of a spatial region scales with its size, how rapidly it is produced by a local Hamiltonian, how measurements compete with that production, and what this structure implies for a classical description of the state.

These questions connect several themes developed previously.  The Schmidt decomposition and the entanglement entropy provide the basic language.  Local Hamiltonian dynamics provides the mechanism by which correlations spread.  Quantum trajectories describe the entanglement of monitored states conditioned on the measurement record.  Finally, the stabilizer formalism provides an important counterexample to the idea that large entanglement automatically implies computational intractability.

Three themes organize the discussion: the spatial scaling of entanglement, its growth under local dynamics, and its modification by repeated measurements.  Together they connect many-body physics with the possibility of compressing a quantum state into a classical representation whose size grows much more slowly than the full Hilbert space.

\section{From a bipartite entropy to a scaling law}
\index{Entanglement entropy!spatial scaling}\index{Entanglement spectrum}%

Consider a pure state $\ket\psi$ of a lattice system and divide the system into a spatial region $A$ and its complement $\bar A$.  The reduced state is
\begin{equation}
    \rho_A=\Tr_{\bar A}\proj\psi,
\end{equation}
and its von Neumann entropy
\begin{equation}
    S_A=-\Tr\!\left(\rho_A\log\rho_A\right)
    \label{eq:manybody-vn-entropy}
\end{equation}
is the entanglement entropy across the cut $A|\bar A$.  For a pure global state the same entropy is obtained from $\rho_{\bar A}$.

\paragraph[The entanglement spectrum.]{The entanglement spectrum.}

The entropy $S_A$ compresses the entire reduced density matrix into one number.  Sometimes one wants to retain more information.  If
\begin{equation}
    \rho_A
    =
    \sum_\alpha \lambda_\alpha\proj{\alpha},
\end{equation}
then the nonzero eigenvalues $\{\lambda_\alpha\}$ form the Schmidt probability spectrum for a pure joint state. The associated \emph{entanglement energies}, introduced in Eq.~\eqref{eq:entanglement-energies-ch2}, are
\begin{equation}
    \xi_\alpha=-\log\lambda_\alpha.
\end{equation}
The eigenvalues and the entanglement energies carry the same information. Only positive Schmidt weights give finite entanglement energies; zero weights correspond to $+\infty$.

This spectrum can reveal degeneracies and symmetry structures that are invisible in $S_A$.  It also retains information that a single entropy compresses into one number: two reduced states can have comparable entropies while possessing quite different distributions of Schmidt weights.

The entropy definition coincides with Eq.~\eqref{eq:pure-entanglement-entropy}. What changes in a many-body problem is the question asked of it.  Instead of evaluating $S_A$ for one fixed bipartition, we vary the size and geometry of $A$.  For a one-dimensional chain, for example, one may take $A$ to be a contiguous block of $\ell$ sites and study
\begin{equation}
    S_A=S(\ell).
\end{equation}
The dependence on $\ell$ contains information that a single number cannot reveal.  A constant entropy, a logarithmically growing entropy, and an entropy proportional to $\ell$ correspond to physically very different families of states.

\begin{figure}[tb]
\centering
\begin{tikzpicture}[x=1cm,y=1cm]
\begin{scope}[xshift=-4.7cm]
  \node[qpaneltitle] at (2.05,3.7) {spatial bipartition};

  \draw[qwire] (0,0.55)--(4.5,0.55);
  \foreach \x in {0,0.5,...,4.5}{\filldraw[fill=white] (\x,0.55) circle (3.5pt);}
  \draw[dashed] (2.25,0.1)--(2.25,1.);
  \draw[decorate,decoration={brace,mirror,amplitude=4pt}] (-0.1,-0.25)--(2.2,-0.25)
    node[midway,below=5pt] {$A$};
  \draw[decorate,decoration={brace,mirror,amplitude=4pt}] (2.3,-0.25)--(4.5,-0.25)
    node[midway,below=5pt] {$\bar A$};
  \node[qlabel,align=center] at (2.25,1.65) {entanglement crosses\\the boundary};
\end{scope}
\begin{scope}[xshift=2.2cm]
  \node[qpaneltitle] at (2.4,3.7) {three characteristic scalings};
  \draw[qarr] (0,0)--(4.9,0) node[right] {$\ell$};
  \draw[qarr] (0,0)--(0,2.35) node[above] {$S_A(\ell)$};
  \draw[thick] (0.25,0.52)--(4.45,0.52);
  \draw[thick,dashed] plot[smooth] coordinates {(0.25,0.18) (0.65,0.52) (1.3,0.82) (2.3,1.10) (3.4,1.30) (4.45,1.45)};
  \draw[thick,dotted] (0.25,0.14)--(4.45,2.08);
  \node[qlabel,anchor=west] at (3.05,0.75) {area law in 1D};
  \node[qlabel,anchor=west] at (4.5,1.5) {$\log \ell$};
  \node[qlabel,anchor=west,rotate=25] at (3.25,1.75) {volume law};
\end{scope}
\end{tikzpicture}
\caption{Entanglement scaling in extended systems.  A spatial cut defines the reduced state of a region $A$.  In one dimension, gapped ground states typically have bounded entropy, conformally invariant critical ground states show a logarithmic violation of the area law, and generic highly excited states can display volume-law entanglement.}
\label{fig:area-volume-scaling}
\end{figure}
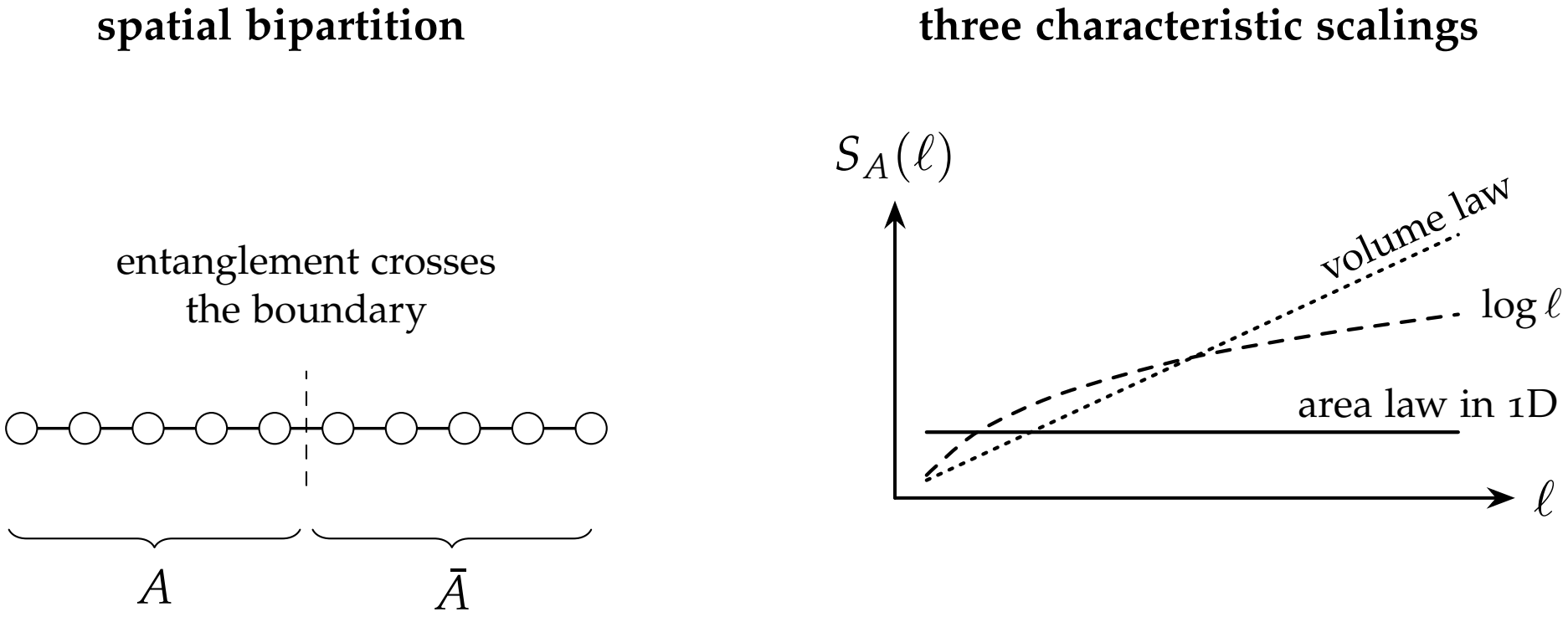

Figure~\ref{fig:area-volume-scaling} summarizes the three cases that will recur throughout this chapter.  These scaling laws distinguish how the entanglement across the boundary changes with the size of the region.

\section{Area laws and low-energy structure}
\index{Area law}%
    \label{sec:area-laws-ch15}

For a region $A$ in $d$ spatial dimensions, an \emph{area law} has the schematic form
\begin{equation}
    S_A \propto |\partial A|,
    \label{eq:area-law}
\end{equation}
where $|\partial A|$ measures the size of the boundary between $A$ and its complement.  The terminology can be slightly misleading in one dimension: the boundary of a connected interval consists only of its endpoints, so an area law there means simply
\begin{equation}
    S_A(\ell)=O(1)
    \qquad (\ell\rightarrow\infty).
    \label{eq:area-law-1d}
\end{equation}

The physical origin is locality.  A local Hamiltonian couples nearby degrees of freedom.  In a gapped ground state, correlations typically decay on a finite length scale, so the dominant quantum correlations between a large region and its complement are concentrated near their common boundary.  Increasing the bulk of $A$ does not continually expose new degrees of freedom to the exterior, and the entropy need not grow with the volume of $A$.

In one dimension, a chain with bounded finite-range interactions, fixed finite local dimension, a unique ground state, and a spectral gap bounded below independently of chain length satisfies a ground-state area law~\cite{hastings2007}. For a review of area laws and their physical implications, see Ref.~\cite{RevModPhys.82.277}.  The proof requires substantially more machinery than is needed here.  Such gapped ground states occupy a highly structured part of the exponentially large Hilbert space.

An area law is fully compatible with strong quantum correlations.  A GHZ state, for example, has entanglement entropy equal to one ebit across every nontrivial bipartition.  Symmetry breaking, topological order, and other forms of collective organization can likewise occur in states with modest bipartite entropy.  The area law therefore characterizes the spatial scaling of entanglement across a boundary.

\begin{example}[A chain of Bell-pair dimers]
Consider an even chain prepared as a product of nearest-neighbor Bell pairs,
\begin{equation}
    \ket\Psi
    =
    \ket{\Phi^+}_{1,2}
    \otimes\ket{\Phi^+}_{3,4}
    \otimes\cdots\otimes
    \ket{\Phi^+}_{N-1,N}.
    \label{eq:dimerized-bell-state}
\end{equation}
The state is extensively entangled in the sense that Bell pairs occur throughout the chain, but a spatial cut intersects at most one pair.  If the cut falls between two dimers, $S_A=0$; if it cuts one Bell pair, $S_A=1$ ebit.  The entropy is therefore bounded independently of the size of $A$. For an interior interval there are two boundary cuts, so at most two dimers contribute and the entanglement entropy is at most two ebits.

The dimerized state obeys an area law because only Bell pairs crossing the boundary contribute to the entropy.  Entanglement is present throughout the chain, while only a bounded amount crosses a given boundary.  Generic local ground states are more complicated than independent dimers, yet locality leads to the same basic spatial organization: correlations between a region and its exterior are concentrated near their interface.
\end{example}

\subsection{Critical systems: a controlled violation}
\index{Area law!critical systems}\index{Central charge}%

At a quantum critical point the correlation length diverges, and the finite-correlation-length picture no longer applies.  Many one-dimensional critical systems admit a long-wavelength description by a \emph{conformal field theory} (CFT): a continuum theory whose scale invariance is enlarged to conformal symmetry.  In one spatial dimension this symmetry strongly constrains correlation functions and entanglement.  For an infinite critical chain described by a CFT, the ground-state entropy of an interval grows logarithmically,
\begin{equation}
    S_A(\ell)
    =
    \frac{c}{3}\log\!\left(\frac{\ell}{a}\right)
    +\mathrm{const.},
    \label{eq:cft-log-scaling}
\end{equation}
where $a$ is a microscopic length scale and $c$, the \emph{central charge}, characterizes the low-energy critical theory.  Geometry and boundary conditions can modify the prefactor, while the logarithmic dependence on $\ell$ is the characteristic feature. See Ref.~\cite{calabresecardy2004} for the CFT result.  One-dimensional conformally invariant critical ground states therefore violate the strict area law only logarithmically.

\section{Volume laws and typical highly excited states}
\index{Volume law}\index{Typical state}%

A \emph{volume law} means that the entanglement entropy is proportional to the number of degrees of freedom in $A$,
\begin{equation}
    S_A\propto |A|.
    \label{eq:volume-law}
\end{equation}
For a block of $\ell$ qubits, the maximum possible entanglement entropy is $\ell$ ebits, so a generic volume law takes the form
\begin{equation}
    S_A(\ell)\simeq s_E\,\ell,
    \qquad 0<s_E\le1,
    \label{eq:volume-law-density}
\end{equation}
with an entanglement-entropy density $s_E$.

Such scaling is natural for generic highly excited states, thermalizing states at finite energy density, and Haar-random pure states.  A \emph{Haar-random state} is a pure state sampled uniformly from the unit sphere of Hilbert space, where ``uniformly'' means that the probability distribution is unchanged by any unitary change of basis.  Equivalently, one may apply a Haar-random unitary to any fixed reference state.  These states represent typical vectors of Hilbert space with no preferred basis or spatial structure.  A small subsystem of such a state is therefore very close to maximally mixed and carries an entropy close to the largest value allowed by its dimension.

For an equal bipartition of an even number $N$ of qubits, Page's result~\cite{page1993} gives a particularly memorable estimate for the mean entropy,
\begin{equation}
    S_{N/2}
    \simeq
    \frac{N}{2}-\frac{1}{2\ln2},
    \label{eq:page-halfchain}
\end{equation}
when $N$ is large; typical states concentrate near this mean.  The correction is only of order one: the half-chain entropy is close to its maximal value in relative terms.

The contrast between Eqs.~\eqref{eq:area-law-1d} and \eqref{eq:volume-law-density} is one of the central organizing principles of many-body quantum information.  Gapped ground states are very special states selected by locality and low energy; typical Haar-random states are obtained by sampling Hilbert space without such constraints.

\begin{example}[The same Bell pairs arranged differently]
The geometry of entanglement matters as much as its local strength.  Compare the dimerized state in Eq.~\eqref{eq:dimerized-bell-state} with a chain of $2\ell$ qubits in which every qubit in the left half is Bell-paired with one qubit in the right half,
\begin{equation}
    \ket\Omega
    =
    \bigotimes_{j=1}^{\ell}
    \ket{\Phi^+}_{j,j+\ell}.
    \label{eq:long-range-bell-volume}
\end{equation}
For the central bipartition, tracing out the right half leaves
\begin{equation}
    \rho_A=\frac{\id}{2^\ell},
\end{equation}
so
\begin{equation}
    S_A=\ell.
\end{equation}
The local building blocks are still Bell pairs, but now every pair crosses the same cut and the entropy is extensive.  In this construction the Bell pairs connect distant sites across the central bipartition, so the spatial arrangement of the correlations is what changes the scaling from an area law to a volume law.
\end{example}

\section{Entanglement and Schmidt rank}
\index{Classical compression}\index{Schmidt rank!approximate}%
\label{sec:manybody-compression-bridge}

The Schmidt decomposition relates the spatial scaling of entanglement to the number of product terms required to represent a state.  Across any bipartition,
\begin{equation}
    \ket\psi
    =
    \sum_{\alpha=1}^{\chi}
    \sqrt{\lambda_\alpha}
    \ket{\alpha_A}\ket{\alpha_{\bar A}},
    \qquad
    \sum_\alpha\lambda_\alpha=1,
    \label{eq:manybody-schmidt}
\end{equation}
where $\chi$ is the Schmidt rank.  Since an entropy is maximized by a flat spectrum,
\begin{equation}
    S_A\le \log\chi.
    \label{eq:entropy-schmidt-rank-bound}
\end{equation}
Therefore a state with entropy $S_A$ requires at least
\begin{equation}
    \chi\ge 2^{S_A}
    \label{eq:schmidt-rank-lower-bound}
\end{equation}
nonzero Schmidt coefficients in an exact representation.

This already explains the difficulty of an exact low-rank description of a volume-law state.  If $S_A\sim s_E\ell$, then $\chi$ must grow exponentially with $\ell$.  By contrast, an area-law state can have bounded entropy across cuts even as the chain grows.

For numerical work, however, the exact rank is not the whole story. For a pure-state approximation at trace distance at most $\varepsilon$ from the target, the reduced states are at trace distance at most $\varepsilon$ by trace-distance contraction under the partial trace (Sec.~\ref{sec:dual-channels-ch5}). The entropy continuity bound~\cite{audenaert2007} then implies that the difference between the two reduced entropies is at most $\varepsilon\log(d_A-1)+h_2(\varepsilon)$ for $\varepsilon\leq1-1/d_A$. Here $d_A$ is the dimension of subsystem $A$ and $h_2$ is the binary entropy. For a block of $\ell$ qubits with $S_A=s_E\ell+o(\ell)$ and $s_E>0$, the approximating state must have Schmidt rank at least $2^{(s_E-\varepsilon)\ell-h_2(\varepsilon)+o(\ell)}$. Thus for any fixed $\varepsilon<s_E$ (and $\varepsilon<1$), the required rank still grows exponentially.  What matters is how rapidly the Schmidt coefficients decay.  If most of the weight is concentrated in the first $D$ coefficients,
\begin{equation}
    \sum_{\alpha>D}\lambda_\alpha\ll1,
    \label{eq:schmidt-tail}
\end{equation}
then the state can be approximated accurately after discarding the small tail.  

Entanglement entropy constrains Schmidt-based compression, but it does not determine the complexity of every possible classical representation.  Stabilizer states provide the clearest counterexample: Clifford circuits can generate strongly entangled, even volume-law, states while their evolution remains efficiently trackable by a stabilizer tableau.  Large bipartite entropy is therefore a direct obstruction to low-rank Schmidt descriptions, while other algebraic structures may still permit efficient simulation.

\section{Entanglement generated by a quantum quench}
\index{Quantum quench}\index{Entanglement growth}%

Static ground-state scaling is only half of the story.  A state that is initially simple can become highly entangled under time evolution.

A \emph{global quantum quench} consists of a sudden change of the Hamiltonian at $t=0$.  One first prepares a state that is simple with respect to an initial Hamiltonian and then evolves it unitarily under the new local Hamiltonian,
\begin{equation}
    \ket{\psi(t)}=\e^{-\ii Ht}\ket{\psi(0)}.
    \label{eq:quench-unitary}
\end{equation}
A product state is an especially transparent initial condition: $S_A(0)=0$ across every cut, so all later entanglement has been dynamically generated.

\subsection{Locality and an effective light cone}
\index{Lieb--Robinson bound}\index{Light cone}%

Although nonrelativistic quantum mechanics does not impose a fundamental speed of light, locality strongly constrains how fast a local perturbation can influence distant degrees of freedom.  Let $O_x$ be an operator initially supported near site $x$ and let
\begin{equation}
    O_x(t)=\e^{\ii Ht}O_x\e^{-\ii Ht}
\end{equation}
be its Heisenberg evolution.  A second local operator $V_y$, centered near a distant site $y$, probes whether the support of $O_x(t)$ has reached that region.  If the two operators still act on effectively disjoint regions, their commutator is very small.  For lattice Hamiltonians with bounded finite-range interactions, a Lieb--Robinson bound has the schematic form~\cite{liebrobinson1972}
\begin{equation}
    \bigl\|[O_x(t),V_y]\bigr\|
    \lesssim
    C\exp\!\left[-\frac{d(x,y)-v_{\mathrm{LR}}t}{\xi}\right],
    \label{eq:lieb-robinson-schematic}
\end{equation}
where $d(x,y)$ is the distance between the two supports, while $C$ and $\xi$ are model- and operator-dependent constants.  When $d(x,y)>v_{\mathrm{LR}}t$, the right-hand side is exponentially small.  Significant influence is therefore confined, up to exponentially small tails, inside an effective cone.

The Lieb--Robinson velocity $v_{\mathrm{LR}}$ bounds the speed of propagation.  Correlations, operator support, and entanglement can spread more slowly, with velocities set by the microscopic model.

\begin{figure}[tb]
\centering
\begin{tikzpicture}[x=1cm,y=1cm]
\begin{scope}[xshift=-4.6cm]
  \node[qpaneltitle] at (2.2,3.25) {effective light cone};

  \filldraw (2.25,0.) circle (1.7pt);
  \fill[gray!15] (2.25,0.0)--(0.55,2.65)--(3.95,2.65)--cycle;
  \draw[thick] (2.25,0.0)--(0.55,2.65);
  \draw[thick] (2.25,0.0)--(3.95,2.65);
  \node[qlabel] at (0.9,1.35) {$-v_{\mathrm{LR}}$};
  \node[qlabel] at (3.6,1.35) {$+v_{\mathrm{LR}}$};
  \node[qlabel,align=center,text width=3 cm] at (2.25,2.05) {region that can be\\significantly influenced};
  \draw[qarr] (0,0)--(4.5,0) node[right] {$x$};
  \draw[qarr] (2.25,-0.2)--(2.25,0.85) node[above] {$t$};
\end{scope}
\begin{scope}[xshift=2.4cm]
  \node[qpaneltitle] at (2.1,3.25) {quasiparticle picture};
  \draw[qwire] (0,0.)--(4.2,0.);
  \draw[dashed,thick] (2.1,-0.1)--(2.1,1.75);
  \node[below=3pt] at (2.1,0.0) {cut};
  \filldraw (1.55,0.) circle (1.4pt);
  \draw[qarr] (1.55,0.)--(0.65,1.75);
  \draw[qarr] (1.55,0.)--(2.45,1.75);
  \draw[decorate,decoration={brace,amplitude=4pt}] (0.7,2.05)--(2.4,2.05)
    node[midway,above=4pt,qlabel] {entangled pair};
  \node[qlabel,align=center] at (3.85,1.05) {one member on\\each side $\Rightarrow$\\contribution to $S_A$};
\end{scope}
\end{tikzpicture}
\caption{Locality constrains many-body dynamics.  Left: a local perturbation spreads within an effective light cone.  Right: in the quasiparticle picture of a global quench, entangled pairs separate ballistically; a pair contributes to the bipartite entropy when its two members lie on opposite sides of the cut.}
\label{fig:lightcone-quasiparticles}
\end{figure}
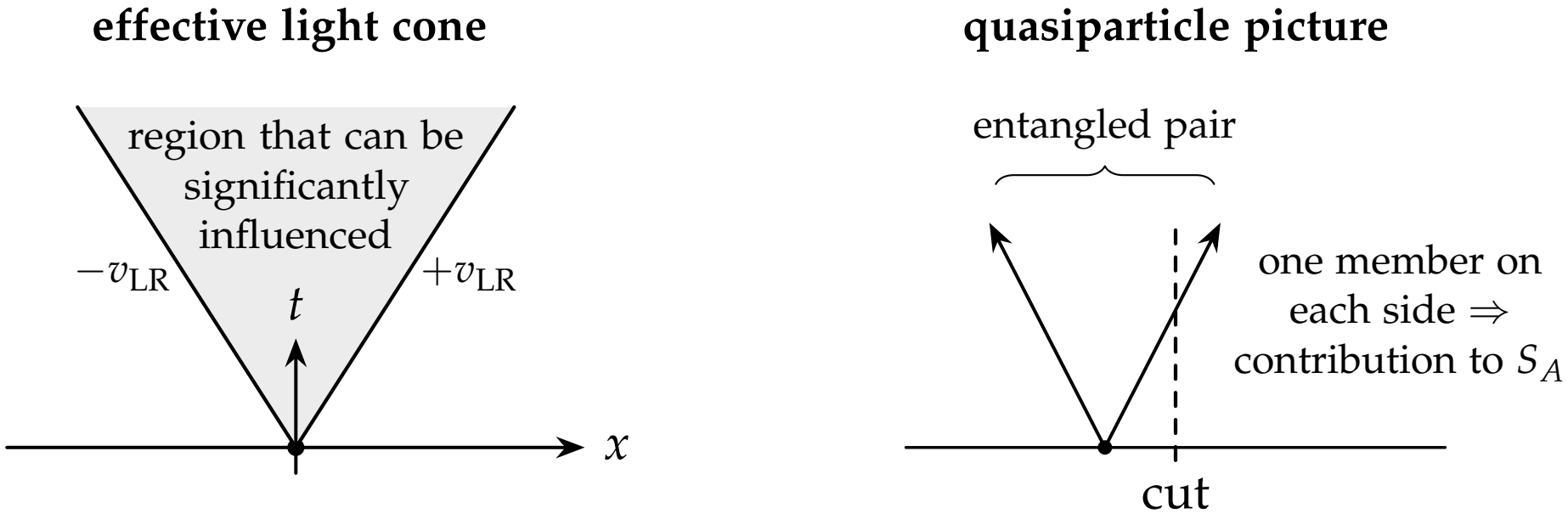

\subsection{The Calabrese--Cardy quasiparticle picture}
\index{Quasiparticle picture}%

The light-cone idea gives a simple interpretation of entanglement growth after a global quench. The following quasiparticle picture is developed in Ref.~\cite{calabresecardy2005}.  In the quasiparticle picture, the initial state acts as a source of pairs of entangled quasiparticles.  Members of a pair move in opposite directions.  A pair contributes to $S_A$ only when one member lies in $A$ and the other in $\bar A$, as sketched in Fig.~\ref{fig:lightcone-quasiparticles}.

For a large interval of length $\ell$, the number of such pairs initially grows linearly with time.  One therefore expects a regime
\begin{equation}
    S_A(t)\propto t,
    \qquad
    t\ll \frac{\ell}{2v},
    \label{eq:linear-entanglement-growth}
\end{equation}
followed by saturation when quasiparticles have had enough time to traverse the interval.  Solvable one-dimensional models and conformal field theory provide quantitative predictions for this picture.  The details depend on the distribution of quasiparticle velocities and on the initial state, but the sequence
\begin{equation}
    \text{low entanglement}
    \longrightarrow
    \text{approximately linear growth}
    \longrightarrow
    \text{volume-law saturation}
    \label{eq:quench-sequence}
\end{equation}
is widespread.

This has a direct numerical consequence.  If a one-dimensional state develops
\begin{equation}
    S_A(t)\simeq v_E t,
\end{equation}
then an exact Schmidt rank must satisfy
\begin{equation}
    \chi(t)\gtrsim 2^{v_E t}.
    \label{eq:bond-growth-time}
\end{equation}
An exact Schmidt-based description can therefore require exponentially many terms in time even for a local Hamiltonian and a product initial state.

\section{Entanglement growth and scrambling}
\index{Scrambling}%

Entanglement growth describes correlations across a chosen bipartition.  \emph{Scrambling} addresses a different question: how rapidly does information that was initially localized become distributed over many degrees of freedom?

A convenient way to express this distinction is to follow a local operator in the Heisenberg picture,
\begin{equation}
    W_x(t)=\e^{\ii Ht}W_x\e^{-\ii Ht}.
\end{equation}
Initially $W_x$ acts only near site $x$.  Under an interacting Hamiltonian it generally develops support on an increasingly large region.  If $V_y$ is another local operator far away, then
\begin{equation}
    C(x,y;t)
    =
    \bigl\langle
    [W_x(t),V_y]^\dagger[W_x(t),V_y]
    \bigr\rangle
    \label{eq:squared-commutator}
\end{equation}
is small while the evolved operator has negligible support near $y$ and grows when the operator front reaches that region.  Closely related quantities are often written as out-of-time-order correlators.

The squared commutator probes the arrival of an initially local operator at a distant region. Operator spreading provides evidence of scrambling; establishing delocalization requires information about the spread beyond a single commutator.  Scrambling therefore concerns the delocalization of information over many degrees of freedom, whereas $S_A$ measures correlations across one chosen bipartition.  A state can acquire substantial bipartite entanglement before local information has spread throughout the whole system.

Locality again constrains the process.  Scrambling can be rapid inside an effective light cone, but local Hamiltonians cannot scramble arbitrarily distant regions instantaneously.  In chaotic many-body systems, strong scrambling and volume-law entanglement often occur together, but they remain distinct properties.

\begin{example}[Operator spreading in a Clifford circuit]
Operator growth is visible even in a circuit that remains inside the stabilizer sector.  Start from the local Pauli operator $X_1$ on three qubits and conjugate it first by $\mathrm{CNOT}_{1\to2}$ and then by $\mathrm{CNOT}_{2\to3}$.  Using the Clifford conjugation rules,
\begin{equation}
    X_1
    \longrightarrow
    X_1X_2
    \longrightarrow
    X_1X_2X_3.
    \label{eq:clifford-operator-spreading}
\end{equation}
An operator that was initially supported on one qubit has spread over the entire three-qubit register.  Nothing in this calculation requires a non-Clifford gate.  Operator spreading and even strong entanglement can therefore occur inside a classically simulable Clifford dynamics.  The stabilizer tableau remains efficient even when the operators acquire extended spatial support.
\end{example}

\section{Adding measurements: monitored many-body dynamics}
\index{Monitored dynamics}%
\label{sec:monitored-manybody}

Unitary dynamics tends to spread correlations and, in generic interacting systems, to increase entanglement.  Local measurements on either side of a bipartition reduce its pure-state entanglement on average (Sec.~\ref{sec:entanglement-resource-ch4}).  A projective measurement reveals information about a local degree of freedom and conditions the wave function on a definite outcome.  Repeated monitoring therefore creates a competition between entanglement production and information extraction. In many monitored systems, varying the measurement rate changes the long-time spatial scaling of the entanglement of individual conditioned trajectories, from a volume law at weak monitoring to an area law at strong monitoring. In the thermodynamic limit this change defines a \emph{measurement-induced entanglement transition} (see Sec.~\ref{sec:mipt-ch15}).

The trajectory viewpoint is essential. We use the conditioned-state description of Sec.~\ref{sec:qt-conditioning}.  Let $\mathbf m$ denote the complete measurement record up to time $t$.  For an initially pure system, unitary gates and fully recorded projective measurements give a conditioned pure state
\begin{equation}
    \ket{\psi_{\mathbf m}(t)}.
    \label{eq:conditioned-manybody-state}
\end{equation}
One can therefore compute an ordinary bipartite entanglement entropy for each realization,
\begin{equation}
    S_A[\psi_{\mathbf m}(t)].
    \label{eq:trajectory-entropy}
\end{equation}
If the record is ignored, the state becomes
\begin{equation}
    \overline\rho(t)
    =
    \mathbb E_{\mathbf m}
    \proj{\psi_{\mathbf m}(t)}.
    \label{eq:unconditioned-monitored-state}
\end{equation}
Let
\begin{equation*}
    \rho_{A,\mathbf m}=\Tr_{\bar A}\rho_{\mathbf m},\qquad\rho_{\mathbf m}=\proj{\psi_{\mathbf m}(t)},\qquad
    \overline\rho_A=\mathbb E_{\mathbf m}(\rho_{A,\mathbf m}).
\end{equation*}
The concavity of the von Neumann entropy then gives
\begin{equation}
    S(\overline\rho_A)
    \ge
    \mathbb E_{\mathbf m}\!\left[S(\rho_{A,\mathbf m})\right].
    \label{eq:trajectory-nonlinearity-manybody}
\end{equation}
For every conditioned pure state, $S(\rho_{A,\mathbf m})$ is its bipartite entanglement entropy.  The quantity $S(\overline\rho_A)$ has a different interpretation because the unconditioned global state $\overline\rho$ is mixed: it contains both quantum and classical uncertainty and is not, by itself, a mixed-state entanglement measure.  Measurement-induced entanglement transitions are therefore characterized by the entanglement of the conditioned trajectories and its statistics over measurement records.

This distinction has an important consequence.  The unconditioned density matrix does not, in general, determine the trajectory entanglement transition.  It retains the average state but discards how that state is decomposed into measurement-conditioned realizations.  Since entanglement entropy is nonlinear, two monitoring protocols can generate different ensembles $\{p_{\mathbf m},\rho_{\mathbf m}\}$ with the same average $\overline\rho$ and nevertheless have different values and scaling of $\mathbb E_{\mathbf m}[S_A]$.  In this sense, a measurement-induced transition is a property of the monitored ensemble, and therefore of the measurement protocol or unraveling, rather than of the averaged channel alone.

A useful limiting example occurs when the discarded-record dynamics approaches the infinite-temperature state,
\begin{equation}
    \overline\rho(t\to\infty)\simeq \frac{\id}{2^N},
    \label{eq:mipt-infinite-temperature-average}
\end{equation}
for a range of measurement rates.  The averaged state can then be essentially the same on both sides of a measurement-induced transition, while the conditioned trajectories change from volume-law to area-law entanglement.  The transition is therefore invisible if one keeps only $\overline\rho$ and ignores the measurement record.

\subsection{Hybrid circuits}
\index{Hybrid circuit}%

\begin{figure}[tb]
\centering
\begin{quantikz}[row sep={0.65cm,between origins}, column sep=0.5cm]
\lstick{$1$} & \gate[2,style={fill=gray!18,draw=black}]{U} & \qw & \meter{} & \gate[2,style={fill=gray!18,draw=black}]{U} & \qw \\
\lstick{$2$} & \ghost{U} & \gate[2,style={fill=gray!18,draw=black}]{U} & \qw & \ghost{U} & \meter{} \\
\lstick{$3$} & \gate[2,style={fill=gray!18,draw=black}]{U} & \ghost{U} & \meter{} & \gate[2,style={fill=gray!18,draw=black}]{U} & \qw \\
\lstick{$4$} & \ghost{U} & \qw & \qw & \ghost{U} & \qw
\end{quantikz}
\caption{Hybrid monitored circuit.  Brick-wall layers of two-site unitary gates create and spread entanglement, while local measurements condition the state on a random record.  Repeating these two ingredients provides a minimal setting for measurement-induced entanglement transitions.}
\label{fig:hybrid-monitored-circuit}
\end{figure}
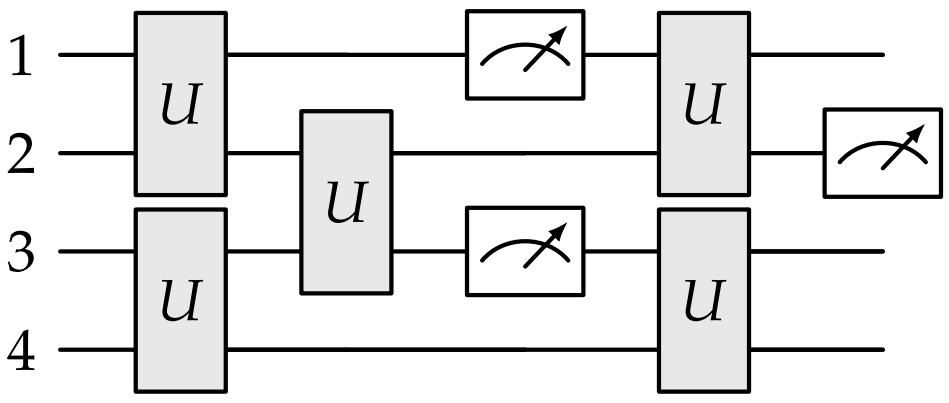

A particularly transparent model alternates layers of two-site unitary gates with local measurements.  The circuit in Fig.~\ref{fig:hybrid-monitored-circuit} is the standard cartoon.  The unitaries can entangle neighboring sites and spread previously local information.  Each measurement locally constrains the state and can remove some of the entanglement that has been built up.

The CNOT sequence in Eq.~\eqref{eq:clifford-operator-spreading} illustrates how the unitary blocks in Fig.~\ref{fig:hybrid-monitored-circuit} spread operators.  Consecutive nearest-neighbor gates can enlarge the support of a local operator as $X_1\to X_1X_2\to X_1X_2X_3$, while measurements inserted between the layers project local degrees of freedom and modify the correlations carried by the trajectory.

Suppose that after each unitary layer every site is measured independently with probability $p$.  At $p=0$ the dynamics is purely unitary and generic circuits produce strongly entangled states.  At large $p$, frequent local projections repeatedly suppress the buildup of long-range entanglement.  The competition between these two processes produces the intermediate behavior discussed below.

A two-qubit example contains the elementary mechanism.  If the two qubits are in $\ket{\Phi^+}$, a projective measurement of $Z$ on either qubit gives the conditional state $\ket{00}$ or $\ket{11}$ and removes the Bell-pair entanglement.  A subsequent entangling unitary can create entanglement again.  In a many-body hybrid circuit the same local competition is repeated across many bonds and many time steps: measurements continually cut correlations, while later unitaries can rebuild them.  A phase transition becomes possible because the balance is collective rather than determined by a single measurement event.

\section{Measurement-induced entanglement transitions}
\label{sec:mipt-ch15}
\index{Measurement-induced entanglement transition}%

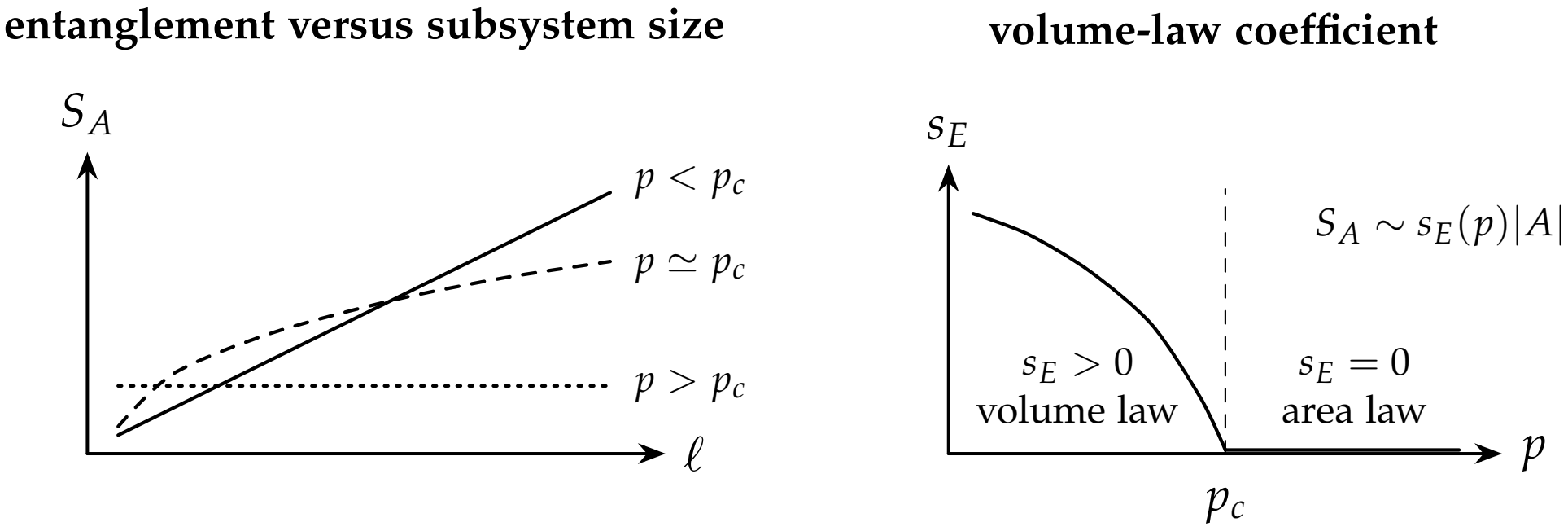
\begin{figure}[tb]
\centering
\begin{tikzpicture}[x=1cm,y=1cm]
\begin{scope}[xshift=-4.55cm]
  \node[qpaneltitle] at (2.25,3.45) {entanglement versus subsystem size};
  \draw[qarr] (0,0)--(4.7,0) node[right] {$\ell$};
  \draw[qarr] (0,0)--(0,2.45) node[above] {$S_A$};
  \draw[thick] (0.25,0.15)--(4.25,2.12);
  \draw[thick,dashed] plot[smooth] coordinates {(0.25,0.22) (0.7,0.65) (1.5,0.98) (2.5,1.25) (3.4,1.43) (4.25,1.56)};
  \draw[thick,dotted] (0.25,0.55)--(4.25,0.55);
  \node[qlabel,anchor=west] at (4.3,2.2) {$p<p_c$};
  \node[qlabel,anchor=west] at (4.3,1.5) {$p\simeq p_c$};
  \node[qlabel,anchor=west] at (4.3,0.55) {$p>p_c$};
\end{scope}
\begin{scope}[xshift=2.45cm]
  \node[qpaneltitle] at (2.15,3.45) {volume-law coefficient};
  \draw[qarr] (0,0)--(4.5,0) node[right] {$p$};
  \draw[qarr] (0,0)--(0,2.35) node[above] {$s_E$};
  \draw[dashed] (2.25,0)--(2.25,2.15);
  \node[below=4pt] at (2.25,0) {$p_c$};
  \draw[thick] plot[smooth] coordinates {(0.20,1.95) (0.65,1.78) (1.15,1.48) (1.65,1.05) (2.05,0.45) (2.25,0.03)};
  \draw[thick] (2.25,0.03)--(4.15,0.03);
  \node[qlabel,align=center] at (4.,1.85) {$S_A\sim s_E(p)|A|$};
  \node[qlabel,align=center] at (1.05,0.55) {$s_E>0$\\volume law};
  \node[qlabel,align=center] at (3.3,0.55) {$s_E=0$\\area law};
\end{scope}
\end{tikzpicture}
\caption{Schematic measurement-induced entanglement transition.  Left: the subsystem-size dependence changes from volume-law scaling to area-law scaling as the measurement rate is increased.  Right: in the thermodynamic limit, the coefficient $s_E$ of the extensive contribution $S_A\sim s_E|A|$ is nonzero in the volume-law phase and vanishes on entering the area-law phase.  The detailed shape near $p_c$ is model dependent.}
\label{fig:mipt-schematic}
\end{figure}

In many hybrid-circuit models, varying the measurement rate produces two distinct long-time entanglement regimes in the thermodynamic limit~\cite{li2018mipt,PhysRevX.9.031009}:
\begin{align}
    p<p_c &: \qquad S_A\propto |A|,
    &&\text{volume-law phase},
    \label{eq:mipt-volume}\\
    p>p_c &: \qquad S_A\propto |\partial A|,
    &&\text{area-law phase}.
    \label{eq:mipt-area}
\end{align}
In one dimension, Eq.~\eqref{eq:mipt-area} means that the long-time entropy of a large interval remains of order one.  At the critical rate $p_c$, the entanglement has scale-dependent behavior distinct from both phases (Fig.~\ref{fig:mipt-schematic}).

The control parameter is the measurement rate $p$, which changes the nonequilibrium stochastic evolution generated jointly by the unitary gates and the measurements.  The two phases are distinguished by the scaling of entanglement in individual trajectories.

  Unitary evolution creates new entangling connections and spreads information away from where it was initially stored.  Measurements repeatedly cut some of those connections by extracting local information.  Below $p_c$, the unitary dynamics repairs and extends the entanglement network faster than measurements can destroy it.  Above $p_c$, the measurements prevent long-range entanglement from accumulating.

The value of $p_c$ and the associated critical scaling depend on the circuit ensemble and on the measurement protocol.  Different entropies can also exhibit different analytical or finite-size behavior near criticality.  Across these variations, the common structure is a volume-law trajectory phase at weak monitoring, an area-law trajectory phase at strong monitoring, and a transition between them.

Hybrid circuits of Clifford gates and Pauli measurements, initialized in a stabilizer state, remain in the stabilizer sector along each conditioned trajectory. They can exhibit volume-law entanglement with zero nonstabilizerness and undergo measurement-induced entanglement transitions~\cite{li2019mipt}. The tableau representation permits simulations of much larger systems than a generic state-vector description.\index{Clifford circuit!monitored}

\subsection{How the phases appear in finite-size data}
\index{Measurement-induced entanglement transition!finite-size behavior}%
The scaling of the half-chain entropy with chain length $L$ distinguishes the two phases.  For each trajectory one computes
\begin{equation}
    S_{1/2}(L,p;\mathbf m)
    =
    S_{A}[\psi_{\mathbf m}],
    \qquad |A|=L/2,
\end{equation}
and only afterwards averages over measurement records (with Born weights), measurement locations and, for random circuits, gate realizations,
\begin{equation}
    \overline S_{1/2}(L,p)
    =
    \mathbb E_{\mathbf m}
    \left[S_{1/2}(L,p;\mathbf m)\right].
    \label{eq:trajectory-entropy-average}
\end{equation}
The order of these operations matters because the entropy is nonlinear.

The scaling with $L$ then separates the two regimes.  In the entangling phase,
\begin{equation}
    \overline S_{1/2}(L,p)\propto L,
\end{equation}
whereas in the strongly monitored phase it approaches an $L$-independent value.  Near the transition the growth is slower and scale dependent.  Finite chains display a rounded crossover rather than an infinitely sharp transition, so the scaling must be compared across several system sizes. The circuit depth must also be sufficient for the entropy to reach its long-time regime at each size and rate. For random circuits the expectation in Eq.~\eqref{eq:trajectory-entropy-average} includes the circuit randomness.

\subsection{A brief experimental remark}

Trajectory entanglement is more difficult to access experimentally than an ordinary expectation value.  The state depends on the entire measurement record, so a direct reconstruction generally requires keeping track of outcomes and repeating the experiment many times.  Postselection can become exponentially costly if one insists on reproducing one rare record.  Modern experiments therefore use more efficient strategies, including ancilla probes, randomized measurements, or protocol-specific observables designed to reveal the transition without full state tomography. For trapped-ion and superconducting-qubit realizations, see Refs.~\cite{noel,koh}.

Finite system size is another important limitation.  Area-law and volume-law phases are asymptotic concepts, while experiments and exact numerics access modest sizes and depths.  The observed crossover approaches the thermodynamic scaling only as the accessible size grows.

\section{Conclusions}

In an extended quantum system, the scaling of bipartite entropy distinguishes qualitatively different structures.  Gapped one-dimensional ground states typically obey an area law, one-dimensional conformally invariant critical ground states show logarithmic growth, and generic highly excited states can approach a volume law.  The Schmidt-rank bound $S_A\leq\log\chi$ translates these scalings directly into constraints on Schmidt-based compression.

Local dynamics adds a time dimension to this structure.  Lieb--Robinson bounds confine the rapid spread of local influence to an effective light cone, while the quasiparticle picture explains the approximately linear growth of entanglement found after many global quenches.  Scrambling describes the delocalization of initially local information and can be diagnosed by the growth of noncommutativity between initially distant operators.

Repeated measurements compete with this unitary spreading.  Weak monitoring can sustain volume-law entanglement in conditioned trajectories, whereas sufficiently strong monitoring can produce an area-law phase.  Monitored Clifford circuits realize the same competition inside a classically tractable stabilizer dynamics and therefore separate the amount of entanglement from the presence of magic.

  The next chapter develops representations based on the Schmidt spectrum. Volume-law entanglement requires an exponentially large rank across spatial cuts.

\section*{Key points and self-check}
\subsection*{Key points}
\begin{itemize}
    \item In many-body systems, the scaling of bipartite entropy with subsystem size distinguishes area-law, logarithmic, and volume-law regimes.
    \item One-dimensional critical systems described by a conformal field theory display logarithmic entanglement growth, with a coefficient fixed by the central charge.
    \item Haar-random states are typical vectors of Hilbert space and have nearly maximal entanglement across a balanced bipartition.
    \item Lieb--Robinson bounds define an effective light cone for the spread of local influence, while quasiparticle propagation provides an intuitive picture of entanglement growth after a global quench.
    \item Scrambling describes the delocalization of initially local information and is distinct from the entropy across one fixed bipartition.
    \item In monitored dynamics, the entanglement transition is a property of the measurement-conditioned ensemble and need not be visible in the unconditioned density matrix.
    \item Weak monitoring can support volume-law trajectory entanglement, while strong monitoring can produce an area-law phase.
    \item Entanglement constrains Schmidt-based compression, but algebraic structures such as the stabilizer formalism can provide different routes to efficient classical simulation.
\end{itemize}

\subsection*{Questions for self-check}
\begin{enumerate}
\item What is meant by a Haar-random pure state, and why is a small subsystem of such a state nearly maximally mixed?
\item How does the commutator in the Lieb--Robinson bound diagnose whether a local operator has significantly influenced a distant region?
\item In the quasiparticle picture of a global quench, when does an entangled pair contribute to the entropy across a spatial cut?
\item Why can entanglement grow substantially before initially local information is fully scrambled?
\item \par Use the concavity of the entropy to relate the average trajectory entropy to the entropy of the unconditioned reduced state. Construct an ensemble of product states for which the inequality is strict.
\item \par Two measurement schemes give the same unconditioned density matrix. What additional data are needed to distinguish their trajectory entanglement?
\item What physical competition produces the area-law and volume-law phases of a monitored circuit?
\item How can a monitored Clifford circuit display volume-law entanglement and nevertheless remain efficiently classically simulable?
\end{enumerate}

\subsection*{Mini-exercises}
\begin{enumerate}
\item Eight qubits are paired in Bell states on $(1,4)$, $(2,6)$, $(3,8)$ and $(5,7)$. Find the entropy and Schmidt rank for each of the regions $A=\{1,2,3,4\}$, $A=\{3,4,5,6\}$ and $A=\{1,4,5,7\}$. Explain the differences despite the equal sizes of the regions.
\item For an infinite critical chain with central charge $c=1$, compare the entropy increase between interval lengths $\ell$ and $2\ell$ with that between $2\ell$ and $4\ell$, using Eq.~\eqref{eq:cft-log-scaling}. Repeat for an ideal volume law with density $s_E=1/2$. How could these differences be used to distinguish the scaling laws?
\end{enumerate}

\part{Efficient Classical Descriptions and Tensor Networks}\label{part:tn}
\chapter*{Module V Overview}\addcontentsline{toc}{chapter}{Module V Overview}
The final module develops efficient representations based on physical structure. Matrix product states encode a many-body wave function through local tensors whose virtual bond dimensions bound the Schmidt ranks; canonical forms and truncations turn this exact rewriting into a controllable approximation when the Schmidt spectrum is sufficiently concentrated. The last chapter develops the algorithms that work directly inside this compressed manifold: DMRG for variational ground states, TEBD for local-gate time evolution, and TDVP for projected variational dynamics. Entanglement growth can force the bond dimensions required by these algorithms beyond practical reach.

\chapter[Matrix Product States and Operators]{Matrix Product States and Operators}
\label{chap:mps-mpo}

\section{Introduction}
\index{MPS|see{Matrix product state (MPS)}}\index{MPO|see{Matrix product operator (MPO)}}\index{SVD|see{Singular-value decomposition (SVD)}}%
A chain of $N$ quantum systems with local Hilbert-space dimension $d$ has a total Hilbert-space dimension $d^N$. A completely general pure state,
\begin{equation}
  \ket\psi
  =\sum_{\sigma_1,\ldots,\sigma_N}
  C_{\sigma_1\cdots\sigma_N}
  \ket{\sigma_1\cdots\sigma_N},
  \label{eq:mps-full-state}
\end{equation}
therefore requires $d^N$ complex amplitudes before normalization and the irrelevant global phase are taken into account. For qubits this number is $2^N$. The growth is so rapid that storing the full state vector soon becomes impossible, even before one asks how to manipulate it.

The exponential size of Hilbert space does not imply that every state occurring in a physical problem requires an exponential description. Local Hamiltonians, low-energy states, and weakly entangled states occupy a highly structured part of Hilbert space. The discussion in Sec.~\ref{sec:manybody-compression-bridge} already identified the relevant structural information: across a bipartition, the Schmidt spectrum tells us how many independent correlations must be retained and how much error is introduced when small Schmidt coefficients are discarded.

Matrix product states (MPS) turn this observation into a representation. Instead of storing the rank-$N$ coefficient tensor $C_{\sigma_1\cdots\sigma_N}$ directly, one factorizes it into a chain of much smaller tensors joined by auxiliary, or \emph{virtual}, indices. The dimensions of these virtual indices are the \emph{bond dimensions}. They determine both the cost of the representation and the amount of bipartite entanglement that it can support. A tensor network is a factorization of a coefficient tensor into smaller tensors whose shared indices are contracted. In an MPS, the tensors form a chain, allowing the Schmidt truncation discussed in Sec.~\ref{sec:manybody-compression-bridge} to be applied successively along the chain.

This chapter develops that representation from repeated singular-value decompositions. The same language is then extended from states to operators, producing matrix product operators (MPOs). The emphasis is on the structure of the representation: why it is exact when sufficiently large bond dimensions are allowed, why it becomes efficient when the relevant Schmidt spectra decay rapidly, and why local observables can be evaluated without reconstructing the full wave function.

\section{The physically relevant corner of Hilbert space}
\begin{figure}[tb]
\centering
\begin{tikzpicture}[x=1cm,y=1cm]
\node[qpaneltitle] at (1.65,2.55) {full description};
\draw[rounded corners,fill=gray!10,draw=black] (0,0) rectangle (3.3,1.6);
\node[align=center] at (1.65,1.02) {$d^N$ amplitudes};
\node[qlabel,align=center] at (1.65,0.48) {generic state vector};
\draw[qarr] (3.65,0.8)--(5.15,0.8);
\node[qlabel,align=center] at (4.25,1.22) {physical\\structure};
\node[qpaneltitle] at (7.3,2.55) {compressed description};
\draw[rounded corners,fill=gray!10,draw=black] (5.5,0) rectangle (9.1,1.6);
\node[align=center] at (7.3,1.02) {$O(NdD^2)$ entries};
\node[qlabel,align=center] at (7.3,0.48) {MPS with moderate $D$};
\node[qlabel,align=center] at (4.05,-0.65) {compression is useful only if the required bond dimension\\does not itself grow exponentially};
\end{tikzpicture}
\caption{The compression problem. Tensor networks provide a polynomial description of states that can be represented accurately with moderate bond dimension. Generic states may require exponentially many parameters.}
\label{fig:mps-hilbert-corner}
\end{figure}
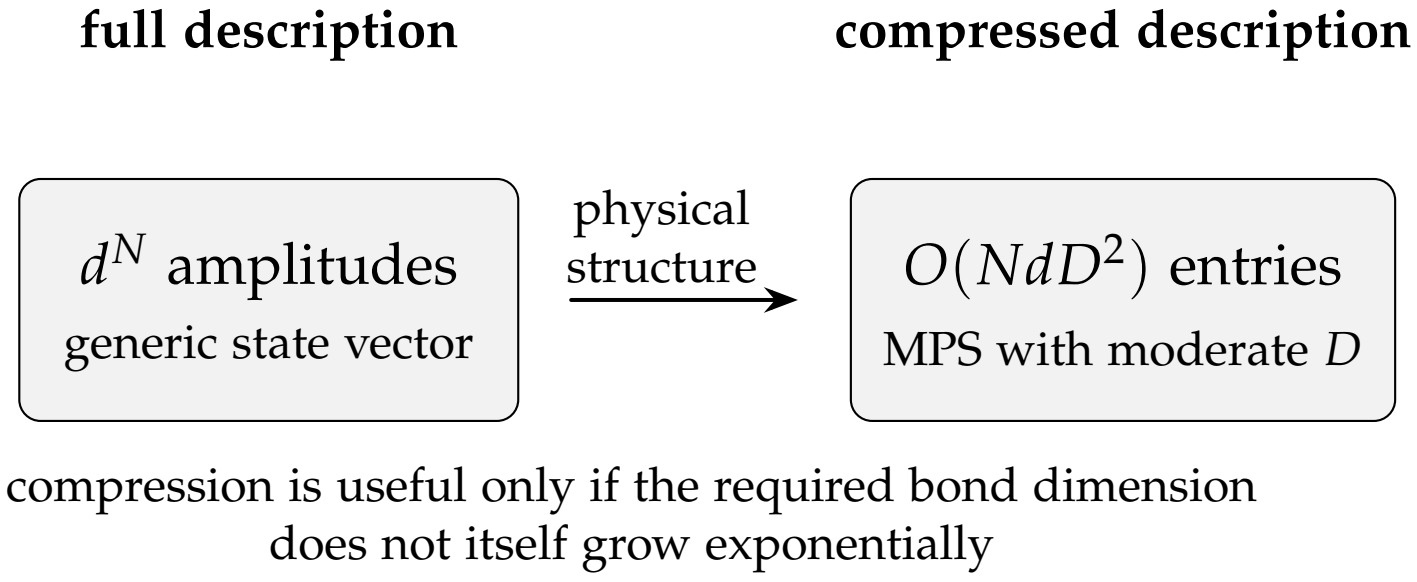

\index{Matrix product state (MPS)!storage cost}\index{Hilbert space!compression}%
For a chain of qubits, the distinction between the full Hilbert space and a compressed description becomes dramatic already at moderate system size. At $N=50$, the state vector contains
\begin{equation}
  2^{50}\simeq 1.13\times10^{15}
\end{equation}
complex amplitudes. By contrast, an MPS with local dimension $d=2$ and a uniform bond dimension $D=64$ contains on the order of
\begin{equation}
  NdD^2\simeq 4.1\times10^5
\end{equation}
stored tensor entries. Figure~\ref{fig:mps-hilbert-corner} illustrates the reduction in storage cost, which is useful when a moderate bond dimension gives an accurate approximation.

The question is therefore not simply how to factorize a state, but which states admit a useful factorization with moderate bond dimensions. The entanglement properties of many-body states discussed in the previous chapter will help us answer this question.

The ``corner of Hilbert space'' accessible to MPS with moderate bond dimensions consists of states whose correlations can be represented efficiently along a one-dimensional ordering. For an introduction to the tensor-network framework, see Ref.~\cite{ORUS2014117}.

\section{From an exponential coefficient tensor to a tensor network}
\index{Tensor network}\index{Matrix product state (MPS)}%
For a uniform chain, each physical index $\sigma_j$ in Eq.~\eqref{eq:mps-full-state} takes $d$ values. The coefficient tensor therefore contains $d^N$ entries. An open-boundary MPS writes the same coefficients as
\begin{equation}
  C_{\sigma_1\cdots\sigma_N}
  =A^{[1]\sigma_1}
   A^{[2]\sigma_2}\cdots
   A^{[N]\sigma_N},
  \label{eq:mps-ansatz}
\end{equation}
where, for each value of the physical index $\sigma_j$, the object $A^{[j]\sigma_j}$ is a $D_{j-1}\times D_j$ matrix. The boundary dimensions are
\begin{equation}
  D_0=D_N=1.
\end{equation}
Consequently the matrix product on the right-hand side of Eq.~\eqref{eq:mps-ansatz} is a scalar for every configuration $(\sigma_1,\ldots,\sigma_N)$.

\begin{figure}[tb]
\centering
\begin{tikzpicture}[x=1cm,y=1cm]
\node[qpaneltitle] at (1.0,2.4) {vector};
\node[qtensor] (v) at (1.0,0.5) {$v$};
\draw[qwire] (v)--++(0,0.9) node[above] {$i$};
\node[qpaneltitle] at (3.2,2.4) {matrix};
\node[qtensor] (M) at (3.2,0.5) {$M$};
\draw[qwire] (M)--++(-0.9,0) node[left] {$i$};
\draw[qwire] (M)--++(0.9,0) node[right] {$j$};
\node[qpaneltitle] at (5.7,2.4) {rank-3 tensor};
\node[qtensor] (T) at (5.7,0.5) {$T$};
\draw[qwire] (T)--++(-0.8,0) node[left] {$i$};
\draw[qwire] (T)--++(0.8,0) node[right] {$j$};
\draw[qwire] (T)--++(0,0.9) node[above] {$k$};
\node[qpaneltitle] at (8.8,2.4) {contraction};
\node[qtensor] (A) at (8.25,0.5) {$A$};
\node[qtensor] (B) at (9.25,0.5) {$B$};
\draw[qwire] (A)--(B) node[midway,above=2pt] {$j$};
\draw[qwire] (A)--++(-0.8,0) node[left] {$i$};
\draw[qwire] (B)--++(0.8,0) node[right] {$k$};
\end{tikzpicture}
\caption{Basic tensor-diagram notation. Open lines denote free indices. Joining two lines means summing over the corresponding shared index. The topology of the diagram therefore records the pattern of contractions without writing every summation explicitly.}
\label{fig:mps-tensor-notation}
\end{figure}
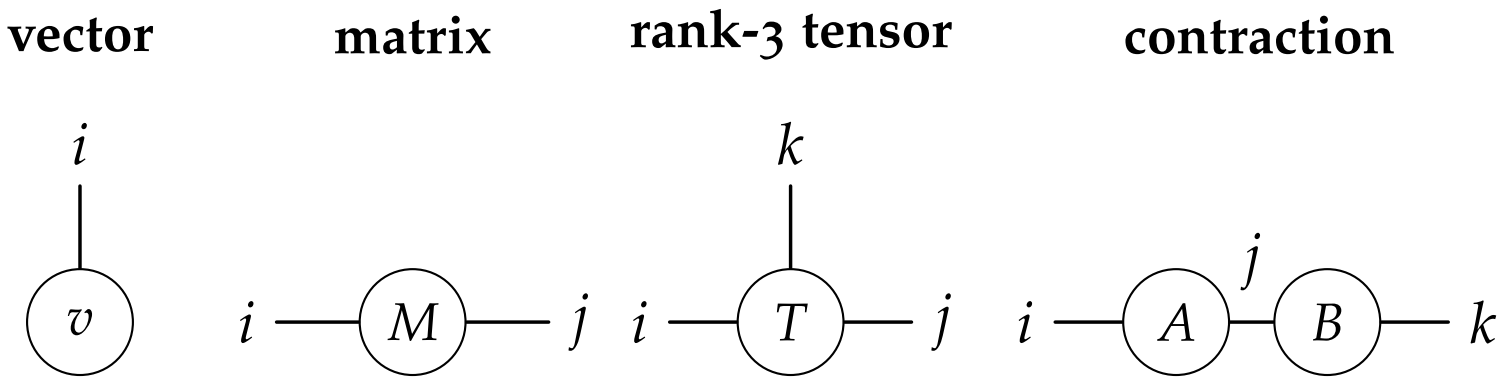

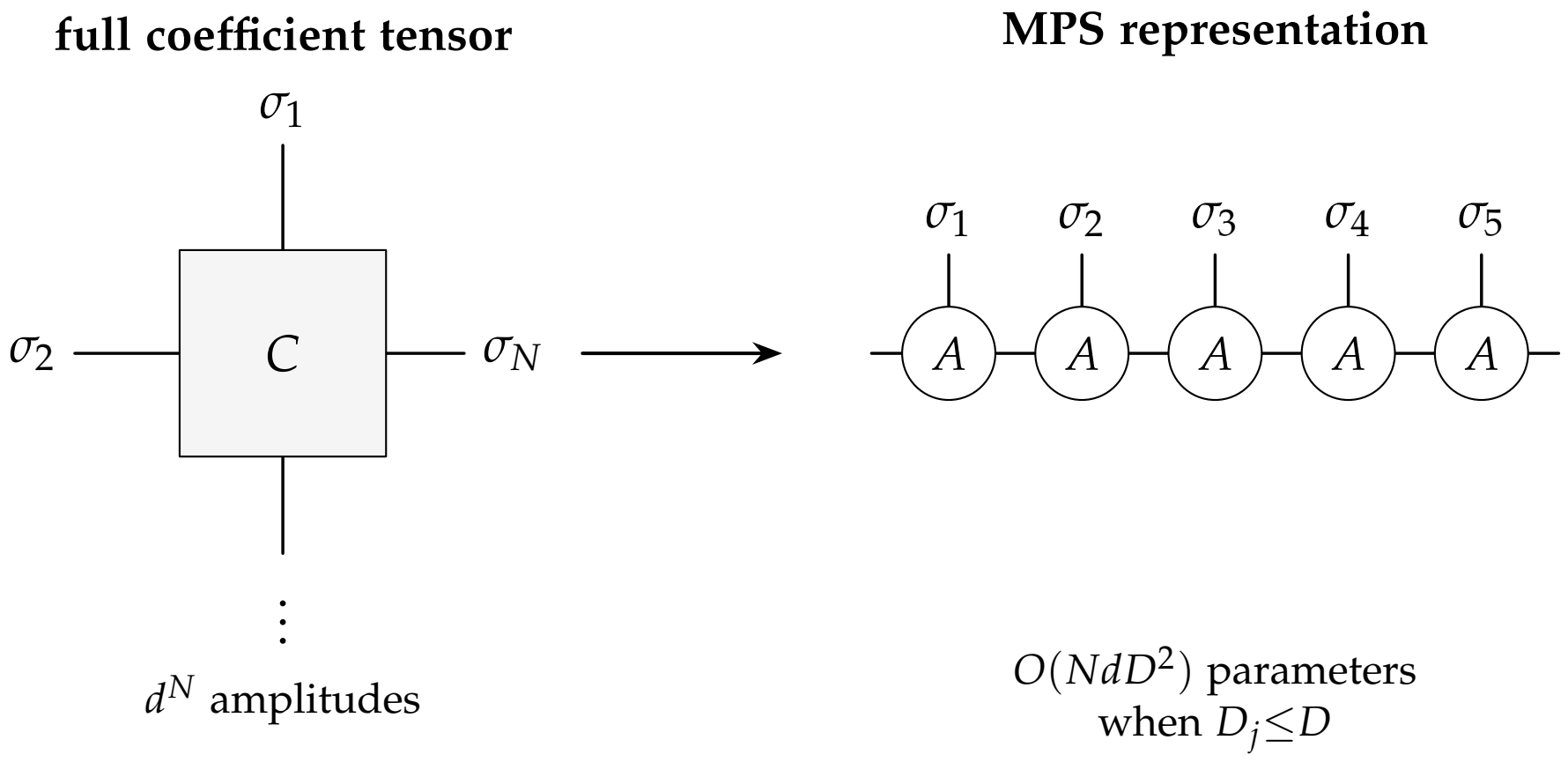
\begin{figure}[tb]
\centering
\begin{tikzpicture}[x=1cm,y=1cm]
\begin{scope}[xshift=-3.0cm]
\node[qpaneltitle] at (0.2,2.75) {full coefficient tensor};
\node[draw, minimum width=1.55cm, minimum height=1.55cm, fill=gray!8] (C) at (0.2,0.35) {$C$};
\draw[qwire] (C.north) -- ++(0,0.78) node[above] {$\sigma_1$};
\draw[qwire] (C.west) -- ++(-0.78,0) node[left] {$\sigma_2$};
\draw[qwire] (C.south) -- ++(0,-0.72) node[below] {$\vdots$};
\draw[qwire] (C.east) -- ++(0.58,0) node[right] {$\sigma_N$};
\node[qlabel,align=center] at (0.2,-2.25) {$d^N$ amplitudes};
\end{scope}
\draw[qarr] (-0.55,0.35) -- (0.95,0.35);
\begin{scope}[xshift=2.2cm]
\node[qpaneltitle] at (2.0,2.75) {MPS representation};
\foreach \j/\x in {1/0.0,2/1.0,3/2.0,4/3.0,5/4.0}{
  \node[qtensor] (A\j) at (\x,0.35) {$A$};
  \draw[qwire] (A\j) -- ++(0,0.74) node[above] {$\sigma_{\j}$};}
\draw[qwire] (A1) -- ++(-0.58,0);
\draw[qwire] (A1) -- (A2);
\draw[qwire] (A2) -- (A3);
\draw[qwire] (A3) -- (A4);
\draw[qwire] (A4) -- (A5);
\draw[qwire] (A5) -- ++(0.58,0);
\node[qlabel,align=center] at (2.0,-2.25) {$O(NdD^2)$ parameters\\when $D_j{\leq}D$};
\end{scope}
\end{tikzpicture}
\caption{From the many-body coefficient tensor to an open-boundary matrix product state. The MPS factorizes the joint coefficient tensor of the physical indices through virtual bonds of dimensions $D_j$. If all bond dimensions are bounded by $D$, the number of stored tensor entries scales as $O(NdD^2)$ rather than $d^N$.}
\label{fig:mps-coefficient-to-chain}
\end{figure}

Figure~\ref{fig:mps-tensor-notation} introduces the graphical notation used to represent tensors and their contractions. A tensor is represented by a node, each line represents one index, and a line connecting two tensors represents a sum over the shared index. In the MPS diagram of Fig.~\ref{fig:mps-coefficient-to-chain}, the upward lines remain open because they label the physical basis states. The horizontal lines are contracted virtual indices.

If all local dimensions equal $d$ and all bond dimensions are bounded by $D$, the total number of tensor entries scales as
\begin{equation}
  N_{\mathrm{par}}\sim O(NdD^2).
  \label{eq:mps-parameter-count}
\end{equation}
For $N\geq2$, if every internal bond has dimension $D$, the exact storage count is $(N-2)dD^2+2dD$, since the two boundary tensors have only $dD$ entries each. For fixed $D$ this is polynomial in $N$. This statement alone does not prove that a useful approximation exists: the required $D$ can itself grow exponentially with system size. The role of entanglement is to determine when a moderate bond dimension is sufficient.

\section{Successive singular-value decompositions}
\index{Singular-value decomposition (SVD)!successive}\index{Matrix product state (MPS)!construction}%
\label{sec:mps-successive-svd}
The MPS form can be obtained from any finite state by repeated singular-value decompositions. See Refs.~\cite{SCHOLLWOCK201196,oseledets2011} for the MPS and tensor-train formulations. We first construct the tensors explicitly, retaining all nonzero singular values.

Consider four sites for definiteness,
\begin{equation}
  \ket\psi
  =\sum_{\sigma_1,\sigma_2,\sigma_3,\sigma_4}
  C_{\sigma_1\sigma_2\sigma_3\sigma_4}
  \ket{\sigma_1\sigma_2\sigma_3\sigma_4}.
\end{equation}
The original coefficient tensor contains $d^4$ complex amplitudes ($16$ for four qubits). For the parameter count below, consider a generic state for which each matrix in the successive decompositions has maximal rank. We count the complex entries stored in the tensors, including any redundancy.

First regard $C$ as a $d\times d^3$ matrix whose row index is $\sigma_1$ and whose column index is the compound index $(\sigma_2\sigma_3\sigma_4)$. Its SVD is
\begin{equation}
  C_{\sigma_1,(\sigma_2\sigma_3\sigma_4)}
  =\sum_{\alpha_1}
  U^{[1]}_{\sigma_1\alpha_1}
  s^{[1]}_{\alpha_1}
  V^{[1]\dagger}_{\alpha_1,(\sigma_2\sigma_3\sigma_4)}.
  \label{eq:mps-first-svd}
\end{equation}
Define
\begin{equation}
  A^{[1]\sigma_1}_{1,\alpha_1}
  =U^{[1]}_{\sigma_1\alpha_1}
\end{equation}
and absorb the remaining factors into a new tensor,
\begin{equation}
  B_{\alpha_1\sigma_2\sigma_3\sigma_4}
  =s^{[1]}_{\alpha_1}
  V^{[1]\dagger}_{\alpha_1,(\sigma_2\sigma_3\sigma_4)}.
\end{equation}
The first bond has dimension $D_1=d$. Thus $A^{[1]}$ contains $dD_1=d^2$ entries, while $B$ contains $D_1d^3=d^4$ entries. After this first SVD the total number of stored entries is
\[
  \underbrace{d^2}_{A^{[1]}}+\underbrace{d^4}_{B}
  =d^2+d^4
  \qquad (4+16=20\text{ for }d=2).
\]
The singular values have already been absorbed into $B$ and are not stored separately.

Now reshape $B$ as a $d^2\times d^2$ matrix with row index $(\alpha_1\sigma_2)$ and column index $(\sigma_3\sigma_4)$ and decompose it again,
\begin{equation}
  B_{(\alpha_1\sigma_2),(\sigma_3\sigma_4)}
  =\sum_{\alpha_2}
  U^{[2]}_{(\alpha_1\sigma_2),\alpha_2}
  s^{[2]}_{\alpha_2}
  V^{[2]\dagger}_{\alpha_2,(\sigma_3\sigma_4)}.
\end{equation}
The matrix $U^{[2]}$ is reshaped into the second MPS tensor,
\begin{equation}
  A^{[2]\sigma_2}_{\alpha_1,\alpha_2}
  =U^{[2]}_{(\alpha_1\sigma_2),\alpha_2}.
\end{equation}
Absorb the remaining factors into
\[
  B'_{\alpha_2\sigma_3\sigma_4}
  =s^{[2]}_{\alpha_2}
   V^{[2]\dagger}_{\alpha_2,(\sigma_3\sigma_4)}.
\]
The second bond has dimension $D_2=d^2$. Both $A^{[2]}$ and $B'$ contain $d^4$ entries: the former has dimensions $D_1\times d\times D_2$, the latter $D_2\times d\times d$. Including the first tensor, the count is now
\[
  \underbrace{d^2}_{A^{[1]}}+\underbrace{d^4}_{A^{[2]}}
  +\underbrace{d^4}_{B'}
  =d^2+2d^4
  \qquad (4+16+16=36\text{ for }d=2).
\]

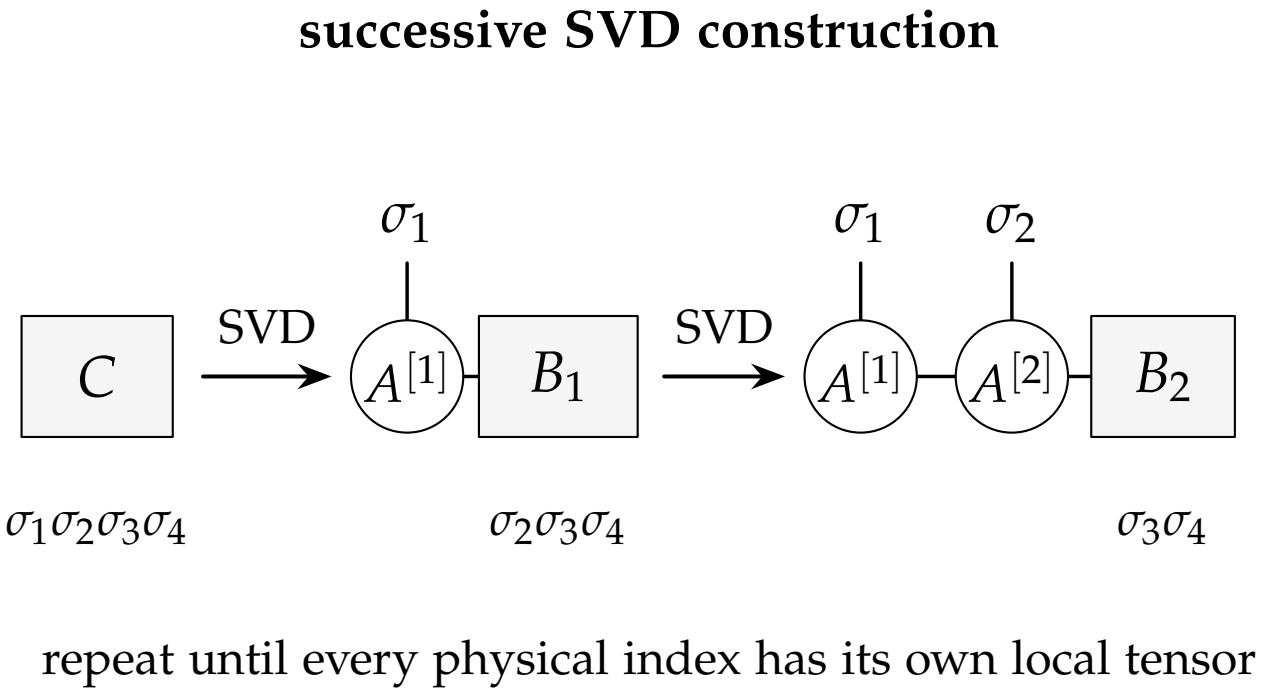
\begin{figure}[tb]
\centering
\begin{tikzpicture}[x=1cm,y=1cm]
\node[qpaneltitle] at (3.65,2.75) {successive SVD construction};
\node[draw,fill=gray!8,minimum width=1.0cm,minimum height=0.8cm] (C0) at (0,0.45) {$C$};
\node[qlabel] at (0,-0.55) {$\sigma_1\sigma_2\sigma_3\sigma_4$};
\draw[qarr] (0.7,0.45) -- (1.55,0.45) node[midway,above=2pt,qlabel] {SVD};
\node[qtensor] (A1) at (2.05,0.45) {$A^{[1]}$};
\node[draw,fill=gray!8,minimum width=1.05cm,minimum height=0.8cm] (B1) at (3.05,0.45) {$B_1$};
\draw[qwire] (A1)--(B1);
\draw[qwire] (A1)--++(0,0.75) node[above] {$\sigma_1$};
\node[qlabel] at (3.05,-0.55) {$\sigma_2\sigma_3\sigma_4$};
\draw[qarr] (3.75,0.45) -- (4.55,0.45) node[midway,above=2pt,qlabel] {SVD};
\node[qtensor] (A1b) at (5.05,0.45) {$A^{[1]}$};
\node[qtensor] (A2) at (6.05,0.45) {$A^{[2]}$};
\node[draw,fill=gray!8,minimum width=0.95cm,minimum height=0.8cm] (B2) at (7.05,0.45) {$B_2$};
\draw[qwire] (A1b)--(A2); \draw[qwire] (A2)--(B2);
\draw[qwire] (A1b)--++(0,0.75) node[above] {$\sigma_1$};
\draw[qwire] (A2)--++(0,0.75) node[above] {$\sigma_2$};
\node[qlabel] at (7.05,-0.55) {$\sigma_3\sigma_4$};
\node[qlabel,align=center] at (3.65,-1.45) {repeat until every physical index has its own local tensor};
\end{tikzpicture}
\caption{Repeated SVDs peel physical indices from the coefficient tensor one at a time. At each step the remaining tensor is reshaped into a matrix, decomposed, and passed to the next site. The intermediate index created by an SVD becomes an MPS bond index.}
\label{fig:mps-successive-svd}
\end{figure}

A third SVD reshapes $B'$ into a $d^3\times d$ matrix and separates site $3$ from site $4$. Its left singular vectors form $A^{[3]}$, while the singular values multiplied by the right factor form $A^{[4]}$:
\begin{align*}
  A^{[3]\sigma_3}_{\alpha_2,\alpha_3}
   &=U^{[3]}_{(\alpha_2\sigma_3),\alpha_3},\\
  A^{[4]\sigma_4}_{\alpha_3,1}
   &=s^{[3]}_{\alpha_3}V^{[3]\dagger}_{\alpha_3,\sigma_4}.
\end{align*}
The third bond has dimension $D_3=d$. The two new tensors have $D_2dD_3=d^4$ and $D_3d=d^2$ entries, respectively. The final count is
\[
  \underbrace{d^2}_{A^{[1]}}+\underbrace{d^4}_{A^{[2]}}
  +\underbrace{d^4}_{A^{[3]}}+\underbrace{d^2}_{A^{[4]}}
  =2d^2+2d^4.
\]
For four qubits this is $4+16+16+4=40$ complex entries. The final result is
\begin{equation}
  C_{\sigma_1\sigma_2\sigma_3\sigma_4}
  =\sum_{\alpha_1,\alpha_2,\alpha_3}
  A^{[1]\sigma_1}_{1,\alpha_1}
  A^{[2]\sigma_2}_{\alpha_1,\alpha_2}
  A^{[3]\sigma_3}_{\alpha_2,\alpha_3}
  A^{[4]\sigma_4}_{\alpha_3,1}.
  \label{eq:mps-four-site-explicit}
\end{equation}
The exact four-site MPS thus stores more complex entries than the original coefficient tensor, although the product reconstructs precisely the same $d^4$ amplitudes. The tensor entries are not independent: for instance, the columns of the matrices $U^{[j]}$ are orthonormal. The factorization alone does not achieve compression: to reduce the storage cost, we must restrict the bond dimensions. The successive factorization is illustrated in Fig.~\ref{fig:mps-successive-svd} and extends directly to $N$ sites.

\FloatBarrier

\section{Virtual bonds, Schmidt rank, and entanglement}
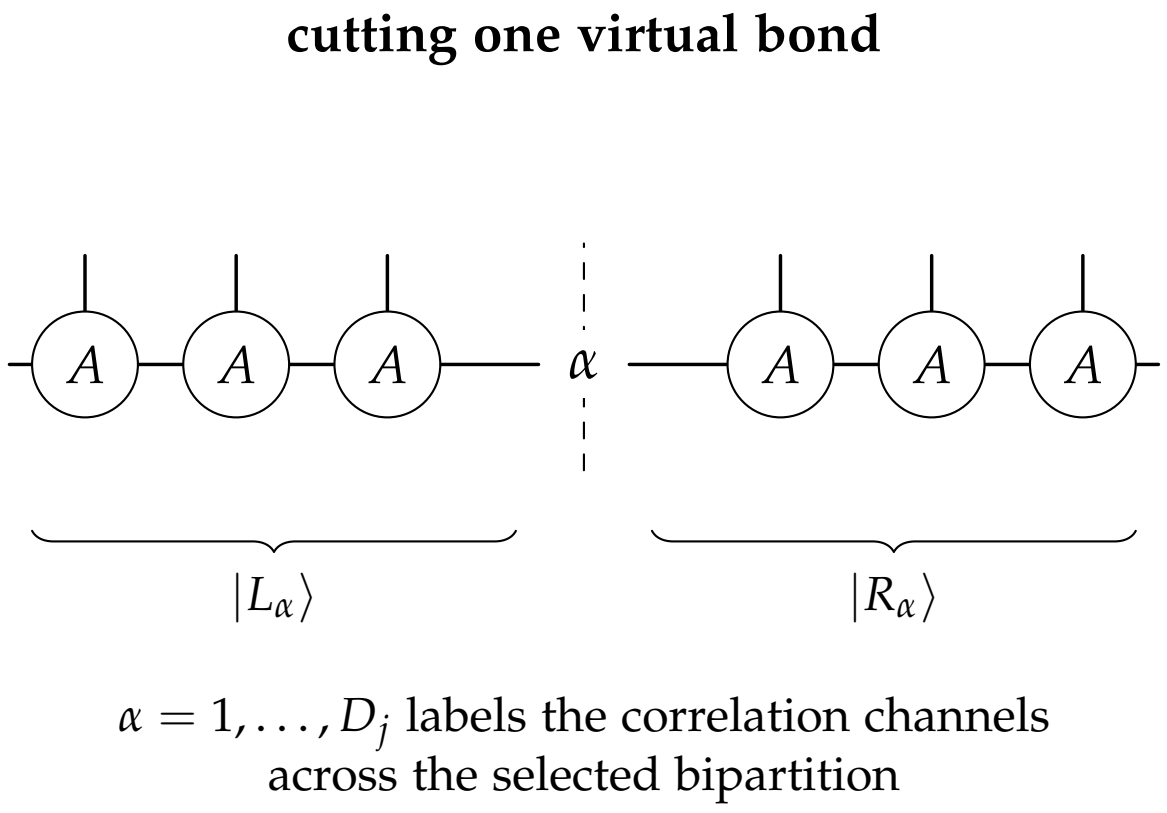
\begin{figure}[tb]
\centering
\begin{tikzpicture}[x=1cm,y=1cm]
\node[qpaneltitle] at (3.3,2.7) {cutting one virtual bond};
\foreach \j/\x in {1/0.0,2/1.0,3/2.0,4/4.6,5/5.6,6/6.6}{
  \node[qtensor] (A\j) at (\x,0.55) {$A$};
  \draw[qwire] (A\j)--++(0,0.72);}
\draw[qwire] (A1)--++(-0.5,0); \draw[qwire] (A1)--(A2); \draw[qwire] (A2)--(A3);
\draw[qwire] (A4)--(A5); \draw[qwire] (A5)--(A6); \draw[qwire] (A6)--++(0.5,0);
\draw[qwire] (A3)--(3.0,0.55); \draw[qwire] (3.6,0.55)--(A4);
\draw[dashed] (3.3,-0.15)--(3.3,1.35);
\node [fill=white] at (3.3,0.55) {$\alpha$};

\draw[decorate, decoration={brace, mirror,amplitude=4pt}] (-0.35,-0.55)--(2.85,-0.55) node[midway,below=4pt,qlabel] {$\ket{L_\alpha}$};
\draw[decorate, decoration={brace, mirror,amplitude=4pt}] (3.75,-0.55)--(6.95,-0.55) node[midway,below=4pt,qlabel] {$\ket{R_\alpha}$};
\node[qlabel,align=center] at (3.3,-2) {$\alpha=1,\ldots,D_j$ labels the correlation channels\\across the selected bipartition};
\end{tikzpicture}
\caption{Meaning of an MPS bond. Cutting one virtual link decomposes the state into a sum of left and right block states labeled by the bond index. The number of terms in this decomposition bounds the Schmidt rank across the cut, even when the block states are not orthonormal.}
\label{fig:mps-virtual-bond}
\end{figure}

\index{Bond dimension}\index{Schmidt rank!minimum bond dimension}%
The virtual indices introduced by the SVD are not additional physical degrees of freedom. To understand their role, cut the MPS between sites $j$ and $j+1$, separating the chain into two blocks. Contract all tensors to the left of the cut while leaving the bond index open, and do the same on the right. For each value of that index we obtain two (generally unnormalized) block states, $\ket{L_\alpha}$ and $\ket{R_\alpha}$. Explicitly,
\begin{align*}
 \ket{L_\alpha}&=\sum_{\sigma_1,\ldots,\sigma_j}
 (A^{[1]\sigma_1}\cdots A^{[j]\sigma_j})_{1,\alpha}
 \ket{\sigma_1\cdots\sigma_j},\\
 \ket{R_\alpha}&=\sum_{\sigma_{j+1},\ldots,\sigma_N}
 (A^{[j+1]\sigma_{j+1}}\cdots A^{[N]\sigma_N})_{\alpha,1}
 \ket{\sigma_{j+1}\cdots\sigma_N}.
\end{align*}
Contracting the open bond reconstructs the state (Fig.~\ref{fig:mps-virtual-bond}):
\begin{equation}
  \ket\psi=\sum_{\alpha=1}^{D_j}\ket{L_\alpha}\ket{R_\alpha}.
  \label{eq:mps-virtual-bond-decomposition}
\end{equation}
The block states need not be orthonormal, so this is not in general a Schmidt decomposition. Nevertheless, the support of the reduced density matrix of the left block is contained in the span of the $D_j$ vectors $\ket{L_\alpha}$. Its rank, which is the Schmidt rank $r_j$, therefore satisfies
\begin{equation}
  r_j=\operatorname{rank}\rho_{1\cdots j}\leq D_j.
  \label{eq:mps-schmidt-bond}
\end{equation}

Can this lower bound on $D_j$ be attained? The successive SVD construction of Sec.~\ref{sec:mps-successive-svd} does exactly this. At the first cut, the SVD of $C_{\sigma_1,(\sigma_2\cdots\sigma_N)}$ is simply the Schmidt decomposition across $1\,|\,2\cdots N$. Its left singular vectors form an orthonormal basis for the occupied subspace of site $1$.

At the next cut the row index of the matrix to be decomposed is $(\alpha_1\sigma_2)$. The states $\ket{\alpha_1^L}\ket{\sigma_2}$ form an orthonormal basis of the relevant left-block subspace. The second SVD thus produces orthonormal left-block states
\[
 \ket{\alpha_2^L}=\sum_{\alpha_1,\sigma_2}
 U^{[2]}_{(\alpha_1\sigma_2),\alpha_2}
 \ket{\alpha_1^L}\ket{\sigma_2}.
\]
Their orthonormality follows from $U^{[2]\dagger}U^{[2]}=\id$. The right singular vectors are orthonormal as well; the right block states obtained by absorbing the singular values into the remaining tensors carry the corresponding Schmidt weights. The same argument applies inductively at every successive cut: the SVD acts in an orthonormal basis of the occupied left-block subspace tensored with the next site's local basis. Its nonzero singular values are therefore precisely the Schmidt coefficients of the original state across that cut.

For a normalized state, the Schmidt decomposition across $1\cdots j\,|\,j+1\cdots N$ is consequently
\begin{equation}
  \ket\psi=\sum_{\alpha=1}^{r_j}s_\alpha
  \ket{\alpha_L}\ket{\alpha_R},
  \qquad \sum_\alpha s_\alpha^2=1.
  \label{eq:mps-virtual-bond-schmidt}
\end{equation}
The construction retains exactly $r_j$ singular directions on bond $j$, attaining the lower bound:
\begin{equation}
  D_j^{\min}=r_j=\operatorname{rank}\rho_{1\cdots j}.
  \label{eq:mps-minimal-bond}
\end{equation}
Since the coefficient matrix at that cut has dimensions $d^j\times d^{N-j}$, the largest possible Schmidt rank is
\begin{equation}
  D_j^{\max}=d^{\min(j,N-j)}.
  \label{eq:mps-max-bond}
\end{equation}
For a generic state, this maximum is reached; near the middle of the chain it grows exponentially with $N$. An exact MPS exists for every state, but a small bond dimension is not sufficient for every state. For an interior interval of sites $a,\ldots,b$ with $1<a\leq b<N$, two bonds are cut instead of one. Grouping their two virtual indices into a single label gives a sum of at most $D_{a-1}D_b$ product terms across the interval and its complement. The Schmidt rank is therefore bounded by $D_{a-1}D_b$. This connects the rank bound to the block entropies of Eq.~\eqref{eq:manybody-vn-entropy}.

The relation to entanglement follows from the Schmidt decomposition. For the cut at bond $j$, the entropy of $A=\{1,\ldots,j\}$ is
\begin{equation}
  S_A=-\sum_{\alpha=1}^{r_j}s_\alpha^2\log s_\alpha^2
  \leq\log r_j\leq\log D_j.
  \label{eq:mps-entanglement-bound}
\end{equation}
The upper bound $\log D_j$ is reached when there are exactly $D_j$ nonzero, equally weighted Schmidt terms. Thus a bond of size $D_j$ limits the amount of bipartite entanglement that the MPS can represent across that cut. In particular, a volume-law entropy proportional to $N$ requires an exponentially large bond dimension across a central cut. Gapped one-dimensional ground states under the hypotheses of Hastings' theorem admit efficient MPS approximations~\cite{hastings2007}. A bound on the von Neumann entropy alone, for arbitrary families of states, is insufficient to guarantee efficient global MPS approximation~\cite{schuch2008}. Section~\ref{sec:mps-global-truncation-ch16} discusses truncation across multiple cuts.

This interpretation also explains why the bond dimension depends on the chosen ordering of the physical sites. A one-dimensional ordering determines which bipartitions are represented by single virtual cuts. If strongly correlated degrees of freedom are placed far apart in that ordering, the intervening bonds may need to carry a larger correlation space. For genuinely one-dimensional local systems the physical geometry supplies a natural ordering, which is one reason MPS are especially effective there.

\subsection{Explicit MPS constructions for structured states}
Successive SVDs provide a general construction of MPS tensors. For structured states, we can often read the tensors directly from the rule that determines the amplitudes.

To see how, regard $A^{[j]\sigma_j}_{\alpha,\beta}$ as the weight of a transition from the incoming virtual state $\alpha$ to the outgoing virtual state $\beta$ when the local physical index is $\sigma_j$. For a fixed string $\sigma_1\cdots\sigma_N$, Eq.~\eqref{eq:mps-ansatz} sums the products of weights along all compatible paths from the left to the right boundary. An absent transition has weight zero. This is the matrix representation of a weighted finite-state automaton: the virtual index stores the information from the preceding sites that is needed to continue the string. The weights are amplitudes, not probabilities, and different paths may interfere~\cite{crosswhite2008}.

To construct an MPS in this way, identify the information that must be retained, assign one virtual label to each possible memory state, and fill each matrix with the weights of the allowed transitions. The boundary tensors initialize the memory and select the allowed final states. The following examples illustrate this procedure.

\begin{description}
\item[Product state.] Consider
\begin{equation}
  \ket\psi=\ket{\phi_1}\otimes\cdots\otimes\ket{\phi_N},
  \qquad \ket{\phi_j}=\sum_{\sigma_j}c^{[j]}_{\sigma_j}\ket{\sigma_j}.
\end{equation}
Every cut has Schmidt rank one. No information about the previous physical indices is needed to determine the local amplitude. Setting $D_j=1$ on every bond, we can choose the $1\times1$ matrices
\[
  A^{[j]\sigma_j}=c^{[j]}_{\sigma_j}.
\]
For example, for qubits with $\ket{\phi_j}=a_j\ket{0}+b_j\ket{1}$, the two matrices are simply $A^{[j]0}=(a_j)$ and $A^{[j]1}=(b_j)$. Their product gives the coefficient $C_{\sigma_1\cdots\sigma_N}=\prod_j c^{[j]}_{\sigma_j}$ of the product state. No virtual correlations are required, and the entanglement entropy is zero across every cut.

\item[Bell pair.] Consider the two-qubit state
\[
  \ket{\Phi^+}=\frac{\ket{00}+\ket{11}}{\sqrt{2}}.
\]
The only allowed strings are $00$ and $11$. The first site must therefore store its symbol in the virtual index, and the second site must accept only a matching symbol. Use two memory labels $0,1$, in that order. The first tensor is a row vector with weight $1/\sqrt2$ in the position selected by $\sigma_1$; the second is a column vector with unit weight in the position selected by $\sigma_2$. This gives
\[
\begin{aligned}
  A^{[1]0}&=\frac{1}{\sqrt{2}}(1\ \ 0),
  & A^{[1]1}&=\frac{1}{\sqrt{2}}(0\ \ 1),\\
  A^{[2]0}&=\begin{pmatrix}1\\0\end{pmatrix},
  & A^{[2]1}&=\begin{pmatrix}0\\1\end{pmatrix}.
\end{aligned}
\]
Multiplying the row vector at the first site by the column vector at the second gives
\[
  C_{\sigma_1\sigma_2}
  =A^{[1]\sigma_1}A^{[2]\sigma_2}
  =\frac{\delta_{\sigma_1\sigma_2}}{\sqrt{2}}.
\]
Thus only $00$ and $11$ have nonzero amplitudes. The virtual index correlates the two physical indices. The Schmidt rank is two, so $D_1=2$ is minimal; the two equal Schmidt probabilities give $S_A=1$.

\item[GHZ state.] Consider
\begin{equation}
  \ket{\mathrm{GHZ}_N}
  =\frac{\ket{0\cdots0}+\ket{1\cdots1}}{\sqrt2},
  \label{eq:mps-ghz}
\end{equation}
for $N\geq2$. The Bell pair is the case $N=2$. For a longer chain the memory must preserve the symbol selected at the first site. At each intermediate site, reading $0$ permits only the transition $0\to0$, while reading $1$ permits only $1\to1$. Both transitions have unit weight. In the matrix for each symbol the corresponding diagonal entry is one and all other entries vanish. Keeping the same boundary vectors as for the Bell pair, we obtain the tensors
\begin{align}
  A^{[1]0}&=\frac{1}{\sqrt2}(1\ \ 0),
  &A^{[1]1}&=\frac{1}{\sqrt2}(0\ \ 1),\\
  A^{[j]0}&=
  \begin{pmatrix}1&0\\0&0\end{pmatrix},
  &A^{[j]1}&=
  \begin{pmatrix}0&0\\0&1\end{pmatrix},
  \qquad 1<j<N,\\
  A^{[N]0}&=\begin{pmatrix}1\\0\end{pmatrix},
  &A^{[N]1}&=\begin{pmatrix}0\\1\end{pmatrix}.
  \label{eq:mps-ghz-tensors}
\end{align}
The bulk matrices act as projectors onto the two virtual basis vectors. A physical index $\sigma_j=0$ selects the first virtual direction, while $\sigma_j=1$ selects the second. If the physical indices are not all equal, their matrix product vanishes. The two constant strings instead give
\[
  C_{0\cdots0}=C_{1\cdots1}=\frac{1}{\sqrt{2}}.
\]
Thus the representation reproduces the GHZ state exactly. The Schmidt rank is two and $S_A=1$ across every internal cut, so these bonds are minimal. Figure~\ref{fig:mps-ghz-automaton} summarizes the transition rules.

\begin{figure}[tb]
\centering
\begin{tikzpicture}[x=1cm,y=1cm,
 memory/.style={circle,draw,minimum size=7.5mm,inner sep=0pt,fill=white},
 boundary/.style={draw,rounded corners=2pt,inner sep=3pt,font=\footnotesize}]
\node[boundary] (s) at (0,0) {start};
\node[memory] (z) at (3.3,0.85) {$0$};
\node[memory] (o) at (3.3,-0.85) {$1$};
\node[boundary] (f) at (6.6,0) {end};
\draw[qarr] (s)--(z) node[midway,above left,qlabel] {$0:\,1/\sqrt2$};
\draw[qarr] (s)--(o) node[midway,below left,qlabel] {$1:\,1/\sqrt2$};
\draw[qarr] (z)--(f) node[midway,above right,qlabel] {$0:\,1$};
\draw[qarr] (o)--(f) node[midway,below right,qlabel] {$1:\,1$};
\draw[qarr] (z) to[loop above,looseness=5] node[above,qlabel] {$0:\,1$} (z);
\draw[qarr] (o) to[loop below,looseness=5] node[below,qlabel] {$1:\,1$} (o);
\end{tikzpicture}
\caption{Virtual transitions for the GHZ state. Each arrow is labeled by the physical symbol and its amplitude weight. The first site selects a branch; each intermediate site must preserve it, and the last site must match it. Missing transitions have zero weight. For a Bell pair there are no intermediate sites.}
\label{fig:mps-ghz-automaton}
\end{figure}
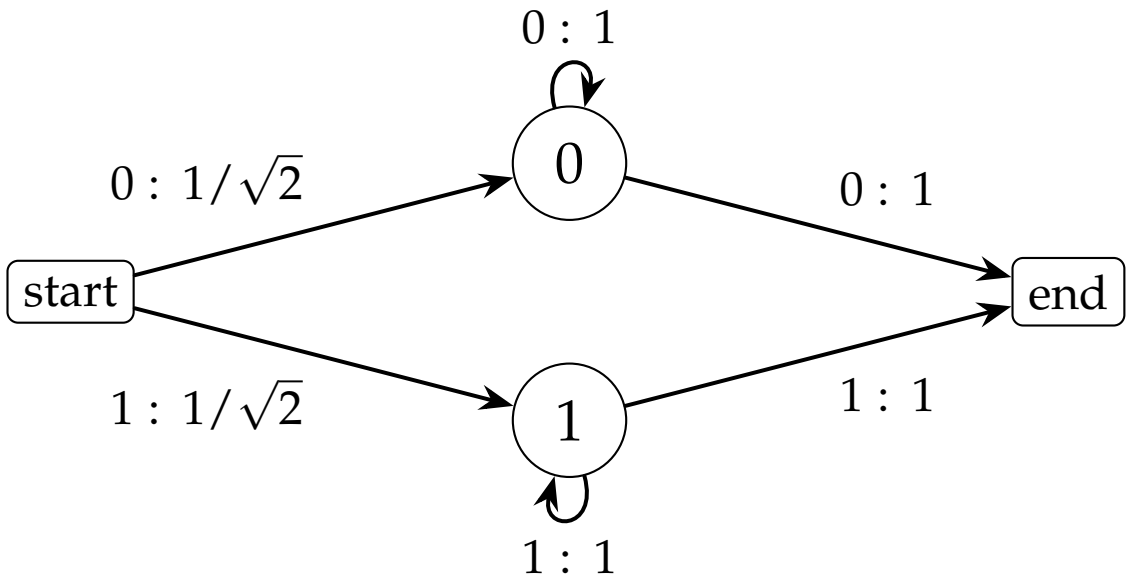

\begin{figure}[!t]
\centering
\begin{tikzpicture}[x=1cm,y=1cm,
 memory/.style={circle,draw,minimum size=9mm,inner sep=0pt,fill=white}]
\node[memory] (q0) at (1.55,0) {$q_0$};
\node[memory,double,double distance=1.5pt] (q1) at (5.0,0) {$q_1$};
\draw[qarr] (-0.05,0)--(q0) node[midway,above,qlabel] {start};
\draw[qarr] (q0)--(q1) node[midway,above,qlabel] {$1$};
\draw[qarr] (q0) to[loop above,looseness=5] node[above,qlabel] {$0$} (q0);
\draw[qarr] (q1) to[loop above,looseness=5] node[above,qlabel] {$0$} (q1);
\node[qlabel] at (1.55,-0.95) {no excitation yet};
\node[qlabel] at (5,-1.1) {one excitation\\(accepting state)};
\end{tikzpicture}
\caption{Virtual memory for the $W$ state. Arrows are labeled by physical symbols; all shown transitions have unit weight. The initial boundary selects $q_0$ and supplies the normalization $1/\sqrt N$; the final boundary selects $q_1$. A second symbol $1$ has no allowed transition and therefore produces zero amplitude.}
\label{fig:mps-w-automaton}
\end{figure}
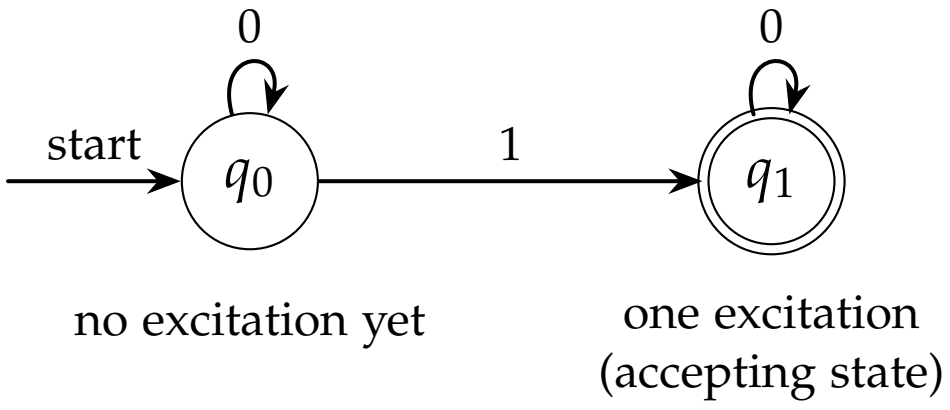

\needspace{7\baselineskip}
\item[$W$ state.] A virtual memory need not store a fixed branch. Consider
\[
 \ket{W_N}=\frac{1}{\sqrt N}\sum_{j=1}^N
 \ket{0\cdots 0\,1_j\,0\cdots 0},\qquad N\geq2.
\]
Although there are $N$ nonzero computational-basis amplitudes, it is enough to remember whether a symbol $1$ has already occurred. Label the two virtual states $q_0$ (no excitation yet) and $q_1$ (one excitation already encountered). Reading $0$ leaves either memory state unchanged. Reading $1$ permits only $q_0\to q_1$, since a second excitation must be rejected (Fig.~\ref{fig:mps-w-automaton}). With rows labeling the incoming state and columns the outgoing state in the order $(q_0,q_1)$, the matrices are therefore
\[
 B^0=\begin{pmatrix}1&0\\0&1\end{pmatrix},\qquad
 B^1=\begin{pmatrix}0&1\\0&0\end{pmatrix}.
\]
Initialize the memory in $q_0$ and accept only $q_1$ at the end:
\[
 v_L=\frac{1}{\sqrt N}(1\ \ 0),\qquad
 v_R=\begin{pmatrix}0\\1\end{pmatrix}.
\]
The coefficient is then $C_{\sigma_1\cdots\sigma_N}=v_L B^{\sigma_1}\cdots B^{\sigma_N}v_R$. This is precisely the open-boundary MPS with $A^{[1]\sigma_1}=v_L B^{\sigma_1}$, $A^{[j]\sigma_j}=B^{\sigma_j}$ for $1<j<N$, and $A^{[N]\sigma_N}=B^{\sigma_N}v_R$.

Since $B^0=\id$ and $(B^1)^2=0$, a string containing $m$ excitations gives
\[
 C_{\sigma_1\cdots\sigma_N}=v_L(B^1)^m v_R
 =\begin{cases}
 1/\sqrt N, & m=1,\\
 0, & m=0\text{ or }m\geq2.
 \end{cases}
\]
Thus the memory produces the $W$ state with bond dimension two, independently of $N$. At any internal cut the excitation lies either in the left or in the right block, giving two nonzero Schmidt terms and establishing minimality.
\end{description}

\FloatBarrier

The GHZ and $W$ states illustrate two uses of virtual memory: retaining a branch and updating a count. Both can be constructed without forming the full coefficient tensor. A general state need not have such a compact rule; successive SVDs remain the general method.

The GHZ state has long-range correlations, yet its bond dimension remains two as $N$ increases. The $W$ state shows that the number of nonzero amplitudes is not a direct measure of the bond dimension either. For exact representation what matters is the Schmidt rank across each cut; for approximate representation the distribution of Schmidt coefficients is equally important.

\textbf{Superpositions of product states.} The Bell and GHZ constructions work because the virtual index labels a product-state branch. More generally, suppose that a state is given directly as a sum of $K$ product states,
\[
 \ket\psi=\sum_{k=1}^K c_k\bigotimes_{j=1}^N\ket{\phi_j^{(k)}},
 \qquad \ket{\phi_j^{(k)}}=\sum_{\sigma_j}b^{[j]}_{k,\sigma_j}\ket{\sigma_j}.
\]
Its coefficient for a fixed physical string is $\sum_k c_k\prod_j b^{[j]}_{k,\sigma_j}$. Keep the branch label $k$ unchanged along the chain by choosing
\begin{align*}
 A^{[1]\sigma_1}_{1,k}&=c_k b^{[1]}_{k,\sigma_1},\\
 A^{[j]\sigma_j}_{k,k'}&=\delta_{kk'}b^{[j]}_{k,\sigma_j},\qquad 1<j<N,\\
 A^{[N]\sigma_N}_{k,1}&=b^{[N]}_{k,\sigma_N}.
\end{align*}
The Kronecker deltas force every bond to carry the same branch label, so contracting the tensors reproduces the desired sum. This construction needs bond dimension at most $K$ (not necessarily the minimum). For example, $a\ket{0000}+b\ket{1010}$ is obtained by assigning a branch to each of the two strings, with weights $a$ and $b$ at the first site. The same rule works for superpositions of product states in any local basis.

\textbf{Dicke states.} Counting from zero to $k$ excitations and accepting only the final count $k$ constructs a Dicke state with $k$ excitations using at most $k+1$ virtual states, with overall weight $\binom Nk^{-1/2}$.

\section{Compression by truncating the Schmidt spectrum}
\index{Schmidt truncation}\index{Discarded weight}\index{Fidelity!MPS truncation}%
    \label{sec:mps-compression-ch16}
Exact bond dimensions can be much larger than what is needed for an accurate approximation. Consider a normalized state and write $s_\alpha=\sqrt{\lambda_\alpha}$ for its Schmidt coefficients, in terms of the probabilities used in Eq.~\eqref{eq:schmidt-decomposition}. Suppose the coefficients across one cut are ordered as
\begin{equation}
  s_1\geq s_2\geq\cdots\geq0.
\end{equation}
Keeping only the largest $D$ terms gives the unnormalized truncated state
\begin{equation}
  \ket{\widetilde\psi_D}
  =\sum_{\alpha=1}^{D}s_\alpha
  \ket{\alpha_L}\ket{\alpha_R}.
  \label{eq:mps-truncated-state}
\end{equation}
The discarded weight is
\begin{equation}
  \epsilon_D
  =\sum_{\alpha>D}s_\alpha^2.
  \label{eq:mps-discarded-weight}
\end{equation}
Since the Schmidt vectors are orthonormal,
\begin{equation}
  \norm{\ket\psi-\ket{\widetilde\psi_D}}^2
  =\epsilon_D.
  \label{eq:mps-truncation-norm}
\end{equation}
After normalization,
\begin{equation}
  \ket{\psi_D}
  =\frac{\ket{\widetilde\psi_D}}{\sqrt{1-\epsilon_D}},
\end{equation}
and its fidelity with the exact state (in the squared-overlap convention) is
\begin{equation}
  \abs{\braket{\psi|\psi_D}}^2
  =1-\epsilon_D.
  \label{eq:mps-truncation-fidelity}
\end{equation}
The trace distance between the corresponding pure-state density operators is therefore $\sqrt{\epsilon_D}$, by the pure-state relation derived from the Helstrom bound in Sec.~\ref{sec:helstrom-pure-ch3}.

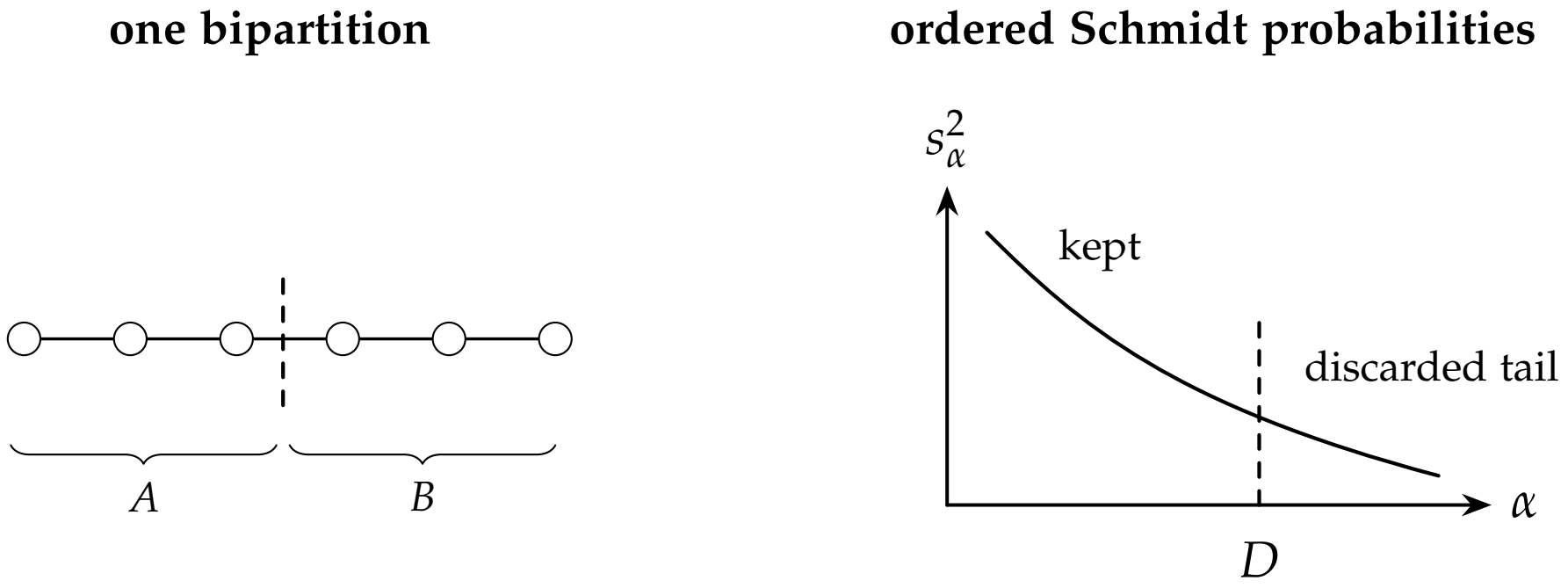
\begin{figure}[!b]
\centering
\begin{tikzpicture}[x=1cm,y=1cm]
\begin{scope}[xshift=-3.6cm]
\node[qpaneltitle] at (1.85,2.55) {one bipartition};
\draw[qwire] (0.0,0.25) -- (4.0,0.25);
\foreach \j/\x in {1/0.0,2/0.8,3/1.6,4/2.4,5/3.2,6/4.0}{\filldraw[fill=white] (\x,0.25) circle (3.5pt);}

\draw[dashed, thick] (1.95,-0.25) -- (1.95,0.75);
\draw[decorate, decoration={brace, mirror,amplitude=4pt}] (-0.1,-0.55) -- (1.9,-0.55) node[midway, below=4pt, qlabel] {$A$};
\draw[decorate, decoration={brace, mirror, amplitude=4pt}] (2.0,-0.55) -- (4.0,-0.55) node[midway, below=4pt, qlabel] {$B$};
\end{scope}
\begin{scope}[xshift=3.35cm]
\node[qpaneltitle] at (2.0,2.55) {ordered Schmidt probabilities};
\draw[qarr] (0,-1) -- (4.1,-1) node[right] {$\alpha$};
\draw[qarr] (0,-1) -- (0,1.4) node[above] {$s_\alpha^2$};
\draw[thick] (0.3,1.05) .. controls (1.0,0.35) and (1.7,-0.25) .. (3.7,-0.78);
\draw[dashed, thick] (2.35,-1) -- (2.35,0.38);
\node[below=4pt] at (2.35,-1) {$D$};
\node[qlabel] at (3.65,0.05) {discarded tail};
\node[qlabel] at (1.15,0.92) {kept};
\end{scope}
\end{tikzpicture}
\caption[Schmidt truncation across one cut.]{Schmidt truncation across one cut. The ordered probabilities are shown schematically. Retaining the $D$ largest Schmidt coefficients discards total probability weight $\epsilon_D$. The accuracy attainable with moderate bond dimension depends on the decay of the Schmidt spectrum.}
\label{fig:mps-schmidt-truncation}
\end{figure}

The discarded tail of the Schmidt spectrum is illustrated in Fig.~\ref{fig:mps-schmidt-truncation}. The special importance of the SVD is that this truncation is optimal at the chosen cut.

\begin{theorem}[Optimal rank-$D$ approximation at one cut]
Among all bipartite vectors of Schmidt rank at most $D$, the truncated Schmidt decomposition in Eq.~\eqref{eq:mps-truncated-state} minimizes the unnormalized Hilbert-space distance from $\ket\psi$. Equivalently, after normalization it maximizes the overlap with $\ket\psi$.
\end{theorem}

\begin{proof}
The statement is the Eckart--Young theorem~\cite{eckartyoung1936} applied to the coefficient matrix of the bipartite state. In Schmidt bases this matrix is diagonal with entries $s_1,s_2,\ldots$. Any rank-$D$ matrix can retain at most $D$ independent singular directions. The squared Frobenius error is minimized by keeping the $D$ largest singular values, leaving the residual $\sum_{\alpha>D}s_\alpha^2$. The Frobenius norm of the coefficient matrix equals the Hilbert norm of the corresponding state vector.
\end{proof}

A simple spectrum illustrates how the approximation error depends on its tail. Suppose the Schmidt probabilities are geometric,
\begin{equation}
  p_\alpha=s_\alpha^2=(1-q)q^{\alpha-1},
  \qquad 0<q<1.
  \label{eq:mps-geometric-spectrum}
\end{equation}
This is an idealized infinite spectrum, normalized by the geometric series. In a finite Hilbert space with Schmidt rank $r$, the corresponding probabilities are divided by $1-q^r$ and the discarded weight for $D\leq r$ is $(q^D-q^r)/(1-q^r)$. The infinite-tail expression below is recovered when $r\to\infty$. Retaining $D$ terms gives
\begin{equation}
  \epsilon_D
  =\sum_{\alpha>D}(1-q)q^{\alpha-1}
  =q^D.
  \label{eq:mps-geometric-error}
\end{equation}
Thus the bond dimension required for a prescribed discarded weight is determined by the rate at which the Schmidt spectrum decays. For instance, a spectrum with $q=1/4$ loses a factor four in the discarded weight every time $D$ is increased by one, while a spectrum with $q$ close to one is much less compressible. Two states can have the same exact Schmidt rank and very different practical compression costs.

The optimality established above concerns a \emph{single} bipartition. A sequence of locally optimal SVD truncations is not guaranteed to be the globally optimal MPS of a prescribed bond dimension. The direct construction by repeated SVDs starts from the full tensor $C_{\sigma_1\cdots\sigma_N}$. For a large system, constructing this tensor already costs exponentially many resources. Repeated SVD therefore explains the structure of MPS and provides a useful compression procedure for states that are already available, but it is not by itself an efficient method for finding many-body ground states.

\section{Gauge freedom and canonical forms}
\index{Gauge freedom!MPS}\index{Canonical form!MPS}%
The same physical MPS can be represented by many different sets of local tensors. Consider two neighboring tensors. On their shared bond, insert any invertible matrix $G$ and its inverse:
\begin{equation}
  A^{[j]\sigma_j}
  \longrightarrow
  A^{[j]\sigma_j}G,
  \qquad
  A^{[j+1]\sigma_{j+1}}
  \longrightarrow
  G^{-1}A^{[j+1]\sigma_{j+1}}.
  \label{eq:mps-gauge}
\end{equation}
The factors $G$ and $G^{-1}$ cancel when the bond is contracted, so the physical coefficients are unchanged. This \emph{gauge freedom} can be used to choose numerically and conceptually convenient forms of the tensors.

This explains the apparent surplus of entries in the four-site construction of Sec.~\ref{sec:mps-successive-svd}. For generic tensors with the minimal bond dimensions, each invertible $D_j\times D_j$ matrix on an internal bond accounts for $D_j^2$ redundant complex parameters. The independent count at the three stages of the construction is therefore
\begin{align*}
 \text{first SVD:}\quad &(d^2+d^4)-d^2=d^4,\\
 \text{second SVD:}\quad &(d^2+2d^4)-(d^2+d^4)=d^4,\\
 \text{third SVD:}\quad &(2d^2+2d^4)-(d^2+d^4+d^2)=d^4.
\end{align*}
For four qubits these are $20-4=16$, $36-(4+16)=16$, and $40-(4+16+4)=16$, respectively. The number of independent complex amplitudes is always the original $d^4$, before normalization and removal of the global phase. The SVD selects a constrained representative of this redundant parametrization.

A tensor is left-normalized if
\begin{equation}
  \sum_{\sigma_j}
  A^{[j]\sigma_j\dagger}A^{[j]\sigma_j}
  =\id_{D_j},
  \label{eq:mps-left-canonical}
\end{equation}
and right-normalized if
\begin{equation}
  \sum_{\sigma_j}
  A^{[j]\sigma_j}A^{[j]\sigma_j\dagger}
  =\id_{D_{j-1}}.
  \label{eq:mps-right-canonical}
\end{equation}
\paragraph{Left-canonical form.}
The construction in Sec.~\ref{sec:mps-successive-svd} already provides a way of enforcing the first condition. Recall that, at each step from left to right, the remaining coefficient tensor is reshaped into a matrix with row index $(\alpha_{j-1}\sigma_j)$ and column index $(\sigma_{j+1}\cdots\sigma_N)$. The SVD gives $U^{[j]}S^{[j]}V^{[j]\dagger}$. We retain $U^{[j]}$ as $A^{[j]}$ and pass $S^{[j]}V^{[j]\dagger}$ to the next site. Since the retained columns of $U^{[j]}$ are orthonormal,
\[
 \begin{aligned}
 \sum_{\sigma_j,\alpha_{j-1}}
 (A^{[j]\sigma_j}_{\alpha_{j-1},\alpha})^*
 A^{[j]\sigma_j}_{\alpha_{j-1},\beta}
 &= (U^{[j]\dagger}U^{[j]})_{\alpha\beta}\\
 &=\delta_{\alpha\beta}.
 \end{aligned}
\]
This is precisely Eq.~\eqref{eq:mps-left-canonical}. The procedure leaves the last tensor as the residual factor, which contains the normalization of the state. If $\ket\psi$ is normalized, the last tensor also satisfies Eq.~\eqref{eq:mps-left-canonical} (its right bond has dimension one). The resulting MPS is in left-canonical form.

\paragraph{Right-canonical form.}
We can perform the same construction starting at site $N$ and proceeding toward site $1$. For the four-site example, the first matrix now has row index $(\sigma_1\sigma_2\sigma_3)$ and column index $\sigma_4$. Its SVD reads
\[
 C_{(\sigma_1\sigma_2\sigma_3),\sigma_4}
 =\sum_{\alpha_3}U_{(\sigma_1\sigma_2\sigma_3),\alpha_3}
 s_{\alpha_3}V^\dagger_{\alpha_3,\sigma_4}.
\]
This time we retain the right singular vectors and pass the other factors to the left:
\[
 \begin{aligned}
 A^{[4]\sigma_4}_{\alpha_3,1}&=V^\dagger_{\alpha_3,\sigma_4},\\
 T_{\sigma_1\sigma_2\sigma_3\alpha_3}&=U_{(\sigma_1\sigma_2\sigma_3),\alpha_3}s_{\alpha_3}.
 \end{aligned}
\]
The next SVD groups $(\sigma_1\sigma_2)$ into the row index and $(\sigma_3\alpha_3)$ into the column index. More generally, at site $j$ the tensor is obtained from the right factor as
\[
 A^{[j]\sigma_j}_{\alpha_{j-1},\alpha_j}
 =V^{[j]\dagger}_{\alpha_{j-1},(\sigma_j\alpha_j)}.
\]
Because $V^{[j]\dagger}V^{[j]}=\id_{D_{j-1}}$, summing over $\sigma_j$ and $\alpha_j$ gives
\[
 \sum_{\sigma_j}A^{[j]\sigma_j}A^{[j]\sigma_j\dagger}
 =\id_{D_{j-1}}.
\]
We have recovered Eq.~\eqref{eq:mps-right-canonical}. The factors $U^{[j]}S^{[j]}$ are passed to the next site on the left. For a normalized state, the remaining first tensor is right-normalized as well, so the resulting MPS is in right-canonical form.

\paragraph{Mixed canonical form.}
To place the orthogonality center on a site $j$, perform the left-to-right construction only up to site $j-1$. Then apply the right-to-left construction to the remaining tensor, stopping after site $j+1$. The unsplit residual tensor, denoted by $M^{[j]}$, has one physical and two virtual indices. Thus the coefficient of a configuration is
\[
 C_{\sigma_1\cdots\sigma_N}
 =A^{[1]\sigma_1}\cdots A^{[j-1]\sigma_{j-1}}
 M^{[j]\sigma_j}
 A^{[j+1]\sigma_{j+1}}\cdots A^{[N]\sigma_N},
\]
where the tensors to its left satisfy Eq.~\eqref{eq:mps-left-canonical} and those to its right satisfy Eq.~\eqref{eq:mps-right-canonical}. The center itself need not satisfy either condition. For instance, for four sites with the center at site $2$, first extract $A^{[1]}$ from the left, then $A^{[4]}$ and $A^{[3]}$ from the right of the residual tensor. The remaining object $M^{[2]}$ is the center. All singular values not absorbed into the isometric tensors are incorporated into it. No truncation is needed for this change of representation.

A center can also be moved without reconstructing the coefficient tensor. To move it one site to the right, reshape $M^{[j]}$ with row index $(\alpha_{j-1}\sigma_j)$ and column index $\alpha_j$, keep $U$ on site $j$, and absorb $SV^\dagger$ into the next tensor. To move it to the left, group $(\sigma_j\alpha_j)$ into the column index, keep $V^\dagger$ on site $j$, and absorb $US$ into the previous tensor. This is how the center is moved in practical MPS algorithms.

Eqs.~\eqref{eq:mps-left-canonical} and \eqref{eq:mps-right-canonical} imply orthonormality of the corresponding block states. Suppose the first $j-1$ sites already define orthonormal states $\ket{\alpha_{j-1}^{L}}$. The next tensor constructs
\begin{equation}
  \ket{\alpha_j^{L}}
  =\sum_{\alpha_{j-1},\sigma_j}
  A^{[j]\sigma_j}_{\alpha_{j-1},\alpha_j}
  \ket{\alpha_{j-1}^{L}}\ket{\sigma_j}.
  \label{eq:mps-left-block-states}
\end{equation}
Using the orthonormality of the previous block and the local basis gives
\begin{equation}
  \braket{\alpha_j^{L}|\beta_j^{L}}
  =\left[
  \sum_{\sigma_j}
  A^{[j]\sigma_j\dagger}A^{[j]\sigma_j}
  \right]_{\alpha_j\beta_j}.
\end{equation}
Hence the left-canonical condition makes the enlarged left-block states orthonormal. Similarly, a right-normalized tensor constructs
\[
 \ket{\alpha_{j-1}^R}=\sum_{\sigma_j,\alpha_j}
 A^{[j]\sigma_j}_{\alpha_{j-1},\alpha_j}
 \ket{\sigma_j}\ket{\alpha_j^R}.
\]
Taking the overlap of two such states gives the right-normalization condition. Starting from the trivial one-dimensional boundary on each side, all block states obtained by contracting the corresponding normalized tensors are therefore orthonormal.

\begin{figure}[!tb]
\centering
\begin{tikzpicture}[x=1cm,y=1cm]
\foreach \j/\x in {1/0.0,2/1.3,4/3.9,5/5.2}{
  \node[qtensor] (A\j) at (\x,0.35) {$A^{[\j]}$};
  \draw[qwire] (A\j) -- ++(0,0.8) node[above] {$\sigma_{\j}$};}
\node[qtensor,fill=gray!25] (A3) at (2.6,0.35) {$M^{[3]}$};
\draw[qwire] (A3) -- ++(0,0.8) node[above] {$\sigma_3$};
\draw[qwire] (A1) -- ++(-0.7,0);
\draw[qwire] (A1) -- (A2);
\draw[qwire] (A2) -- (A3);
\draw[qwire] (A3) -- (A4);
\draw[qwire] (A4) -- (A5);
\draw[qwire] (A5) -- ++(0.7,0);
\draw[decorate, decoration={brace, amplitude=4pt}] (-0.5,-0.55) -- (2.1,-0.55) node[midway, below=4pt, qlabel] {left-canonical block};
\draw[decorate, decoration={brace, amplitude=4pt}] (3.1,-0.55) -- (5.8,-0.55) node[midway, below=4pt, qlabel] {right-canonical block};
\node[qlabel] (A) at (2.6,-1.52) {orthogonality center};
\draw[qarr] (A.north) -- ([yshift=-5pt]A3.south);
\end{tikzpicture}
\caption{Mixed canonical form. Left- and right-normalized tensors generate orthonormal effective bases on the two sides of the orthogonality center. Moving the center changes the tensor gauge but leaves the physical state unchanged.}
\label{fig:mps-canonical-form}
\end{figure}
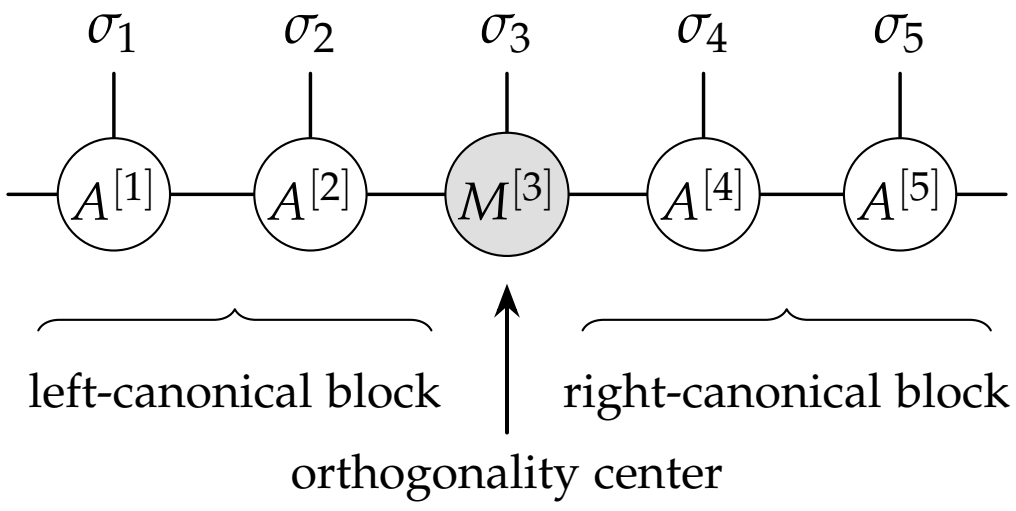

In particular, for a mixed canonical form centered on site $j$ we have
\[
 \ket\psi=\sum_{\alpha,\beta,\sigma_j}
 M^{[j]\sigma_j}_{\alpha,\beta}
 \ket{\alpha_{j-1}^L}\ket{\sigma_j}\ket{\beta_j^R},
\]
with $\alpha=1,\ldots,D_{j-1}$ and $\beta=1,\ldots,D_j$. These product vectors are orthonormal (Fig.~\ref{fig:mps-canonical-form}). Consequently the normalization of the entire state is simply
\[
 \braket{\psi|\psi}=\sum_{\sigma_j,\alpha,\beta}
 \abs{M^{[j]\sigma_j}_{\alpha,\beta}}^2.
\]
The same observation will simplify the evaluation of local observables.

The center can also be placed on a bond. Starting with a site center at $j$, reshape it as a matrix with row index $(\alpha\sigma_j)$ and column index $\beta$ and perform its SVD. Retain the left factor on site $j$, absorb the right factor into the right-normalized tensor at site $j+1$, and leave the diagonal matrix of singular values on the bond. The left and right blocks then define orthonormal states, so that
\[
 \ket\psi=\sum_{\alpha}s_\alpha\ket{\alpha_j^L}\ket{\alpha_j^R}.
\]
This is exactly the Schmidt decomposition across that bond. Canonical form therefore gives direct access to normalization, Schmidt spectra, entanglement entropies, and truncation errors without constructing a reduced density matrix explicitly.

\FloatBarrier
\section{Contractions and expectation values}
\index{Tensor contraction}\index{Environment tensor}\index{Expectation value!MPS}%
A useful representation must permit observables to be evaluated without recovering all $d^N$ amplitudes. Tensor networks do this by contracting indices in an order that keeps the intermediate objects small.

For a one-site observable $O_j$, the expectation value
\begin{equation}
  \langle O_j\rangle
  =\bra\psi O_j\ket\psi
\end{equation}
contains one copy of the MPS, one conjugate copy, and the operator insertion at site $j$. Contracting from the left and right produces two \emph{environments}; once they have been formed, only the local tensor at the measured site remains.

\begin{figure}[!tb]
\centering
\begin{tikzpicture}[x=1cm,y=1cm]
\node[qpaneltitle] at (3.25,2.65) {local expectation value as a tensor contraction};
\foreach \j/\x in {1/0.0,2/1.3,3/2.6,4/3.9,5/5.2}{
  \node[qtensor] (A\j) at (\x,0.9) {$A$};
  \node[qtensor] (B\j) at (\x,-0.9) {$A^*$};}
\foreach \j/\k in {1/2,2/3,3/4,4/5}{
  \draw[qwire] (A\j)--(A\k);
  \draw[qwire] (B\j)--(B\k);}
\draw[qwire] (A1)--++(-0.55,0); \draw[qwire] (B1)--++(-0.55,0);
\draw[qwire] (A5)--++(0.55,0); \draw[qwire] (B5)--++(0.55,0);
\foreach \j in {1,2,4,5}{\draw[qwire] (A\j)--(B\j);}
\node[draw,fill=gray!12,minimum width=0.62cm,minimum height=0.62cm] (O) at (2.6,0) {$O_j$};
\draw[qwire] (A3)--(O); \draw[qwire] (O)--(B3);
\draw[decorate, decoration={brace, mirror,amplitude=4pt}] (-0.45,-1.65)--(2.0,-1.65) node[midway,below=4pt,qlabel]{left environment};
\draw[decorate, decoration={brace, mirror,amplitude=4pt}] (3.2,-1.65)--(5.65,-1.65) node[midway,below=4pt,qlabel]{right environment};
\end{tikzpicture}
\caption{Expectation value of a local observable. The bra and ket MPS are contracted site by site. For bounded bond dimension, the intermediate left and right environments remain matrices of polynomial size, so the full $d^N$ state vector is never formed.}
\label{fig:mps-local-contraction}
\end{figure}
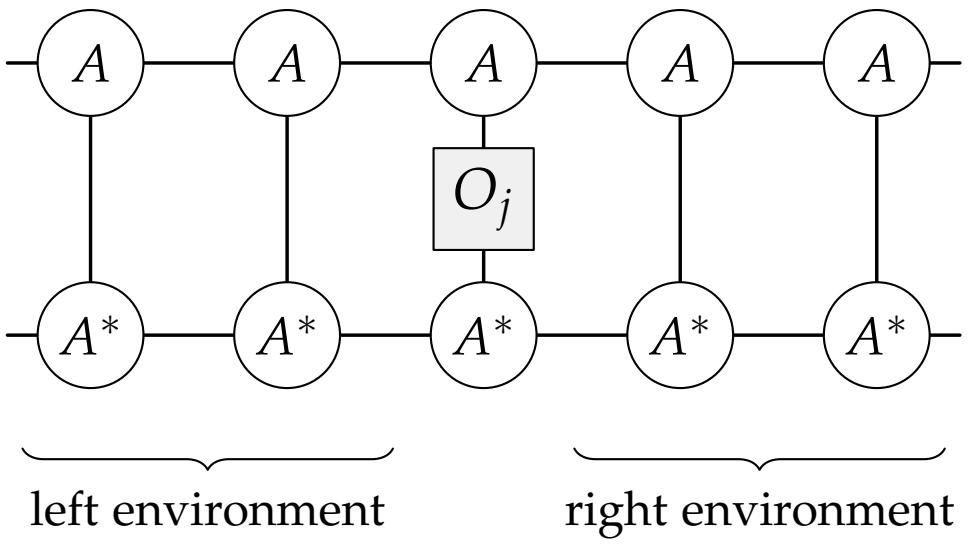

For a uniform MPS with local dimension $d$ and bond dimensions bounded by $D$, an identity or product-operator contraction costs $O(dD^3+d^2D^2)$ per site: each physical-index slice is a $D\times D$ matrix, and a dense local operator mixes $d$ such slices. For a fixed local dimension, the total cost is therefore $O(ND^3)$.

\paragraph{A local observable at the orthogonality center.}
Suppose the MPS is in mixed canonical form with its center $M^{[j]}$ at the site where $O_j$ acts. In the block basis just introduced, the matrix element of the full operator is
\[
 \begin{aligned}
 &\bra{\alpha_{j-1}^{\prime L}}\bra{\tau_j}\bra{\beta_j^{\prime R}}
 O_j
 \ket{\alpha_{j-1}^L}\ket{\sigma_j}\ket{\beta_j^R}\\
 &\qquad=\delta_{\alpha'\alpha}\delta_{\beta'\beta}
 (O_j)_{\tau_j\sigma_j},
 \end{aligned}
\]
where $(O_j)_{\tau_j\sigma_j}=\bra{\tau_j}O_j\ket{\sigma_j}$ is the local matrix element. Substituting the mixed canonical expansion of $\ket\psi$ and contracting the two Kronecker deltas yields, for a normalized state,
\[
 \boxed{\displaystyle
 \langle O_j\rangle=\sum_{\alpha,\beta,\sigma_j,\tau_j}
 (M^{[j]\tau_j}_{\alpha,\beta})^*
 (O_j)_{\tau_j\sigma_j}M^{[j]\sigma_j}_{\alpha,\beta}.}
\]
Equivalently, the single-site reduced density matrix is
\[
 (\rho_j)_{\sigma_j\tau_j}=\sum_{\alpha,\beta}
 M^{[j]\sigma_j}_{\alpha,\beta}(M^{[j]\tau_j}_{\alpha,\beta})^*,
 \qquad \langle O_j\rangle=\Tr(O_j\rho_j).
\]
The calculation therefore requires only the center tensor. In Fig.~\ref{fig:mps-local-contraction}, the left environment is the identity on the bond of dimension $D_{j-1}$ and the right environment is the identity on the bond of dimension $D_j$: starting at the boundaries, every identity contraction collapses by Eq.~\eqref{eq:mps-left-canonical} or Eq.~\eqref{eq:mps-right-canonical}. The cost of the local sum is $O(d^2D_{j-1}D_j)$ once the center has been placed on site $j$; moving the center has its own cost.

For example, with $O_j=Z_j$ on a qubit, the answer reduces to the difference between the two physical-index weights,
\[
 \langle Z_j\rangle=\sum_{\alpha,\beta}
 \left(\abs{M^{[j]0}_{\alpha,\beta}}^2-
       \abs{M^{[j]1}_{\alpha,\beta}}^2\right).
\]
In mixed canonical form, the center tensor contains all the information needed for an observable acting on that site, since the effective block bases are orthonormal.

For a product of local operators, or for an MPO, the same idea is used with a larger environment that carries both MPS and operator bond indices. The contraction remains local: one absorbs one site at a time into the environment. This is fundamentally different from constructing the $d^N\times d^N$ matrix of the operator or the $d^N$-component state vector.

A useful consequence is that normalization, local observables, correlation functions, and expectation values of local Hamiltonians can all be computed directly from the tensors. The representation therefore compresses not only storage but also the algebra needed for physical observables.

\FloatBarrier
\section{Several cuts and a global approximation}
\index{Matrix product state (MPS)!global truncation}%
    \label{sec:mps-global-truncation-ch16}
An MPS approximation usually truncates more than one bond. The discarded weights quantify the local truncation errors at individual cuts. Their sum need not equal the squared global error. A truncation changes the state on which later decompositions are performed, and errors produced at different steps need not occupy orthogonal directions in Hilbert space. For the specific left-to-right SVD construction of Sec.~\ref{sec:mps-successive-svd}, if each residual tensor is left unnormalized, the discarded components at different steps are orthogonal: later errors lie within the subspace retained by the earlier step. The squared global norm error is then the sum of the actual squared singular-value tails of the successive residuals~\cite{oseledets2011}.

For this reason, a bond dimension $D$ is normally accompanied by a truncation threshold or by convergence checks. If increasing $D$ leaves observables, energies, and Schmidt spectra unchanged within the required precision, the calculation is insensitive to the discarded tail at that accuracy. Conversely, a small local discarded weight at one bond does not guarantee that every observable is globally converged.

The distinction between \emph{local optimality} and \emph{global variational optimality} is important for ground-state algorithms. Truncated SVD is optimal for the matrix presented to it. A variational MPS method instead adjusts all tensors, typically through repeated local optimizations, so that the final many-body state is optimized within the chosen MPS family.

\FloatBarrier
\section{Matrix product operators}
\begin{figure}[!tb]
\centering
\begin{tikzpicture}[x=1cm,y=1cm]
\foreach \j/\x in {1/0.0,2/1.5,3/3.0,4/4.5}{
  \node[qtensor] (W\j) at (\x,0.0) {$W^{[\j]}$};
  \draw[qwire] (W\j) -- ++(0,0.9) node[above] {$\sigma_{\j}$};
  \draw[qwire] (W\j) -- ++(0,-0.9) node[below] {$\sigma'_{\j}$};}
\draw[qwire] (W1) -- ++(-0.7,0);
\draw[qwire] (W1) -- (W2);
\draw[qwire] (W2) -- (W3);
\draw[qwire] (W3) -- (W4);
\draw[qwire] (W4) -- ++(0.7,0);
\end{tikzpicture}
\caption{Matrix product operator. Each local tensor has two physical indices, corresponding to the output and input indices of an operator, together with the two virtual indices that connect neighboring sites.}
\label{fig:mps-mpo}
\end{figure}
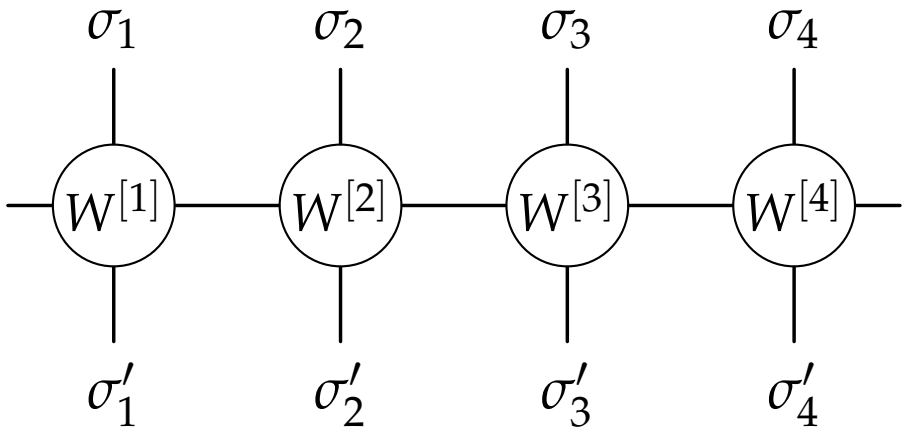

\index{Matrix product operator (MPO)}\index{Operator Schmidt decomposition}\index{Hilbert--Schmidt inner product!operators}%
    \label{sec:mpo-ch16}
The same factorization idea applies to operators. A general operator on the chain has matrix elements
\begin{equation}
  O_{\sigma_1\cdots\sigma_N,\,\sigma'_1\cdots\sigma'_N},
\end{equation}
with two physical indices per site. A matrix product operator writes
\begin{equation}
  O
  =\sum_{\boldsymbol\sigma,\boldsymbol\sigma'}
  W^{[1]\sigma_1\sigma'_1}
  W^{[2]\sigma_2\sigma'_2}\cdots
  W^{[N]\sigma_N\sigma'_N}
  \ket{\boldsymbol\sigma}\bra{\boldsymbol\sigma'}.
  \label{eq:mpo-definition}
\end{equation}
Each $W^{[j]\sigma_j\sigma'_j}$ is a matrix of dimension $\chi_{j-1}\times\chi_j$, with $\chi_0=\chi_N=1$. The local tensor has four indices rather than three (Fig.~\ref{fig:mps-mpo}). It is useful to collect the physical matrix elements into operator-valued blocks:
\[
 W^{[j]}_{a,b}=\sum_{\sigma_j,\sigma'_j}
 W^{[j]\sigma_j\sigma'_j}_{a,b}\ket{\sigma_j}\bra{\sigma'_j}.
\]
In this notation the MPO is
\[
 O=\sum_{a_1,\ldots,a_{N-1}}
 W^{[1]}_{1,a_1}\otimes W^{[2]}_{a_1,a_2}
 \otimes\cdots\otimes W^{[N]}_{a_{N-1},1}.
\]
Thus a path along the virtual indices generates a tensor product of local operators, and summing over paths produces their sum. For a single product operator $O=O_1\otimes\cdots\otimes O_N$, one simply sets $W^{[j]}_{1,1}=O_j$, with bond dimension one. In general an MPO with bounded bond dimension $\chi$ stores $O(Nd^2\chi^2)$ complex entries, rather than the $d^{2N}$ entries of a full operator. As for an MPS, efficiency requires that the operator actually admits a small bond dimension.

An exact MPO can be constructed by grouping the two physical indices at each site into a single index $\mu_j=(\sigma_j,\sigma'_j)$ of dimension $d^2$ and applying the successive SVDs of Sec.~\ref{sec:mps-successive-svd} to the resulting coefficient tensor. To interpret its singular values, regard the space of operators on a block as a vector space with the Hilbert--Schmidt inner product $(A,B)_{\mathrm{HS}}=\Tr(A^\dagger B)$ of Eq.~\eqref{eq:hs-inner-ch6}. The matrix units $\ket{\sigma}\bra{\sigma'}$ form an orthonormal basis of this space. Across a cut the SVD therefore gives the \emph{operator Schmidt decomposition}
\[
 O=\sum_{a=1}^{r_O} t_a\,B_a^{L}\otimes B_a^{R},
 \qquad \Tr\big[(B_a^{L,R})^\dagger B_b^{L,R}\big]=\delta_{ab},
\]
where $t_a>0$ are the singular values and $r_O$ is the operator Schmidt rank at that cut. The same rank argument used for states shows that $r_O$ is the minimum exact MPO bond dimension there. The coefficients satisfy
\[
 \sum_a t_a^2=\Tr(O^\dagger O)=\|O\|_{\mathrm{HS}}^2.
\]
For $O\ne0$, the normalized weights $t_a^2/\|O\|_{\mathrm{HS}}^2$ are the Schmidt probabilities of the normalized coefficient vector in operator space. A product operator has only one nonzero weight; the decay of these weights determines how many product operators must be retained for an accurate approximation in that space. For a density matrix they describe its operator representation, and are distinct from the mixed-state entanglement measures developed earlier.

At one cut, retaining the largest $\chi$ singular values minimizes the Hilbert--Schmidt (Frobenius) error, with $\|O-O_\chi\|_{\mathrm{HS}}^2=\sum_{a>\chi}t_a^2$. The physical requirements on the operator must be checked separately: a generic truncation does not enforce Hermiticity, positivity or unit trace, and the optimal approximation in this norm need not minimize the operator norm. This is especially relevant if $O$ is a density matrix. For a large local Hamiltonian it is usually more convenient to construct the MPO directly, as in the example below, since the successive SVDs of a dense operator first require its exponentially large coefficient tensor.

Local Hamiltonians often admit compact MPO representations. For example, the open transverse-field Ising Hamiltonian
\begin{equation}
  H
  =-J\sum_{j=1}^{N-1}Z_jZ_{j+1}
   -h\sum_{j=1}^{N}X_j
  \label{eq:mps-ising-hamiltonian}
\end{equation}
can be represented with a bond dimension independent of $N$. One convenient bulk tensor is the operator-valued matrix
\begin{equation}
  W^{[j]}
  =
  \begin{pmatrix}
    \id & Z & -hX\\
    0   & 0 & -JZ\\
    0   & 0 & \id
  \end{pmatrix},
  \label{eq:mps-ising-mpo}
\end{equation}
with left boundary $v_L=(1,0,0)$ and right boundary $v_R=(0,0,1)^{\mathsf T}$. The boundary vectors select the first row at site $1$ and the third column at site $N$. To see how to design this matrix, recall the virtual-memory construction for MPS illustrated in Eq.~\eqref{eq:mps-ghz-tensors}. We need each allowed path to insert exactly one term of the Hamiltonian. Three virtual states suffice: state $1$ means that no term has been started, state $2$ means that the first $Z$ of a nearest-neighbor term has been inserted, and state $3$ means that the term is complete.

Before and after inserting a term, the transitions $1\to1$ and $3\to3$ carry $\id$. To insert a field term at site $j$, use the transition $1\to3$ with weight $-hX$. To insert an interaction term, use $1\to2$ with weight $Z$ and then $2\to3$ with weight $-JZ$ at the next site. No transition $2\to2$ is allowed, so the two factors must be adjacent; no transition from state $3$ to state $1$ or $2$ is allowed, so a second Hamiltonian term cannot be inserted on the same path. These rules give the entries of Eq.~\eqref{eq:mps-ising-mpo}.

For three sites, the allowed paths can be listed explicitly. The paths $1\to3\to3\to3$, $1\to1\to3\to3$, and $1\to1\to1\to3$ insert the field at sites $1$, $2$, and $3$. The paths $1\to2\to3\to3$ and $1\to1\to2\to3$ insert the two interactions. Their sum is
\[
 \begin{aligned}
 H={}&-h(X\otimes\id\otimes\id+\id\otimes X\otimes\id
            +\id\otimes\id\otimes X)\\
 &-J(Z\otimes Z\otimes\id+\id\otimes Z\otimes Z).
 \end{aligned}
\]
For any chain length the same rules generate exactly one path for each term of Eq.~\eqref{eq:mps-ising-hamiltonian}, without generating an identity term or products of distinct Hamiltonian terms. The bond dimension stays at three, independently of $N$.

The MPO representation is important because it allows states and operators to be manipulated in the same local tensor language. For example, to evaluate $\bra\psi O\ket\psi$, the left environment on bond $j$ carries three virtual indices, two from the bra and ket and one from the MPO. Denote this environment by $E_j(\bar\beta,b,\beta)$. Starting with $E_0(1,1,1)=1$, absorb one site at a time:
\[
 \begin{aligned}
 E_j(\bar\beta,b,\beta)={}&
 \sum_{\bar\alpha,a,\alpha,\tau,\sigma}
 E_{j-1}(\bar\alpha,a,\alpha)\,
 (A^{[j]\tau}_{\bar\alpha,\bar\beta})^*\\[-1pt]
 &\hspace{1.8em}\times W^{[j]\tau\sigma}_{a,b}
 A^{[j]\sigma}_{\alpha,\beta}.
 \end{aligned}
\]
The final scalar $E_N(1,1,1)$ is the expectation value. Each intermediate environment has $D_j^2\chi_j$ entries. As in the local-observable calculation, the physical indices are contracted locally; neither the full state vector nor the full operator matrix is needed. With uniform bounds $D$ and $\chi$ on the state and operator bonds, respectively, contracting the ket tensor first, then the MPO and finally the bra costs $O(d\chi D^3+d^2\chi^2D^2)$ per site. This order keeps the largest temporary tensors of size $O(d\chi D^2)$, apart from the input tensors themselves.

\FloatBarrier
\section{What compression does and does not provide}
\index{Classical compression!limitations}%
The preceding construction separates three logically different statements.

First, \emph{every finite state has an exact MPS representation}. The maximum exact bond dimension may scale as $d^{N/2}$, so this is a representation theorem rather than an efficiency theorem.

Second, \emph{a fixed bond dimension gives a polynomial description}. If $D$ is fixed or grows at most polynomially with $N$, the number of stored parameters and the cost of standard contractions remain polynomial. The price is a restriction on the Schmidt ranks and on the entanglement that can be represented across each cut.

Third, \emph{rapidly decaying Schmidt spectra permit controlled approximation}. Truncating small Schmidt coefficients gives the optimal low-rank approximation at an individual cut, with the discarded weight giving the squared local norm error for an unnormalized truncation. This is why area-law states with favorable Schmidt spectra are natural candidates for efficient MPS descriptions.

These statements explain why simply performing all SVDs on the full wave function is not the strategy used for large interacting systems. One would first have to construct the exponentially large object that the tensor network is meant to avoid. Practical algorithms instead search directly within the space of low-bond-dimension MPS or evolve an existing MPS while controlling the growth of its bonds. Ground-state optimization and real-time evolution therefore become problems in the tensor variables themselves.

\section{Conclusions}
Matrix product states replace the exponentially large coefficient tensor of a one-dimensional many-body wave function by a chain of local tensors. Successive SVDs identify the minimal exact bond dimensions with the Schmidt ranks across the corresponding cuts. Allowing exponentially large bond dimensions recovers the full Hilbert space exactly; restricting the bond dimension produces a polynomial representation whose entanglement across a cut is bounded by $\log D$.

The Schmidt spectrum also supplies the natural compression rule. Discarding its smallest coefficients gives the best rank-$D$ approximation at a fixed cut, and the discarded weight quantifies the local loss. Canonical forms use the gauge freedom of an MPS to expose these Schmidt data and simplify tensor contractions. Matrix product operators extend the same representation to observables and local Hamiltonians.

\needspace{17\baselineskip}
\section*{Key points and self-check}
\subsection*{Key points}
\begin{itemize}
  \item A generic $N$-site state has $d^N$ amplitudes, while an MPS with bounded bond dimension $D$ stores $O(NdD^2)$ tensor entries.
  \item Successive SVDs produce an exact MPS and identify each virtual bond with the Schmidt decomposition across the corresponding spatial cut.
  \item The exact bond dimension may be exponential. Efficient compression requires that the relevant Schmidt spectra can be truncated at moderate $D$.
  \item Across a bond of dimension $D$, the bipartite entropy satisfies $S\leq\log D$.
  \item Truncated SVD is the optimal rank-$D$ approximation at one cut; a succession of local truncations need not be the globally optimal fixed-$D$ MPS.
  \item Canonical forms exploit MPS gauge freedom to create orthonormal effective bases and expose Schmidt coefficients.
  \item MPOs provide the corresponding local tensor representation of operators and Hamiltonians.
\end{itemize}

\subsection*{Questions for self-check}
\begin{enumerate}
\item How does a singular-value decomposition at a bond become a Schmidt decomposition of the many-body state?
\item \par Can an MPS have bond dimension larger than the Schmidt rank of the state at that bond? How does the exact SVD construction differ from a generic MPS representation in this respect?
\item Why is repeated SVD of a known full wave function not an efficient strategy for finding the ground state of a large many-body Hamiltonian?
\item What changes, and what does not change, under an MPS gauge transformation?
\item Why can local Hamiltonians have compact MPO representations even though their full matrices act on a space of dimension $d^N$?
\end{enumerate}

\subsection*{Mini-exercises}
\begin{enumerate}
\item A normalized state has Schmidt probabilities $(0.50,0.30,0.15,0.05)$ across a cut. Find the smallest retained bond dimension for fidelity at least $0.95$. Compute the corresponding discarded weight and trace distance after normalization. Does this certify the same accuracy for an MPS obtained by successive truncations at several bonds?
\item In an open qubit chain, an internal interval has boundary bond dimensions $3$ and $4$. What upper bounds on its Schmidt rank and entropy follow if the interval contains two sites? How do they change for four sites with the same boundary dimensions? Assume the complement contains sufficiently many qubits.
\item Across a bipartition of two qubits, find the operator Schmidt coefficients of $O=Z\otimes\id+\id\otimes Z$ in the Hilbert--Schmidt convention. What is the minimal exact MPO bond dimension? What is the Frobenius error of a rank-one approximation?
\end{enumerate}

\chapter[Tensor-Network Algorithms]{Tensor-Network Algorithms}
\label{chap:tn-algorithms}

\section{Introduction}
\index{DMRG|see{Density-matrix renormalization group (DMRG)}}\index{TEBD|see{Time-evolving block decimation (TEBD)}}\index{TDVP|see{Time-dependent variational principle (TDVP)}}%
Matrix product states provide a compressed description of one-dimensional many-body wave functions, but a representation alone does not solve a physical problem. If the ground state of a Hamiltonian is not already known, constructing the full wave function and compressing it afterwards would defeat the purpose of the method. The same difficulty appears in dynamics: applying the exact propagator in the full Hilbert space is exponentially expensive before any compression can be attempted.

Tensor-network algorithms therefore work directly with the local MPS tensors. Their common strategy is to replace one exponentially large problem by a sequence of local problems whose size is controlled by the bond dimensions. This chapter introduces three standard examples:
\begin{itemize}
  \item the \emph{density-matrix renormalization group} (DMRG), which searches variationally for low-energy states;
  \item \emph{time-evolving block decimation} (TEBD), which approximates time evolution by layers of local gates followed by controlled compression;
  \item the \emph{time-dependent variational principle} (TDVP), which projects the Schr\"odinger equation onto the manifold of MPS with restricted bond dimension.
\end{itemize}

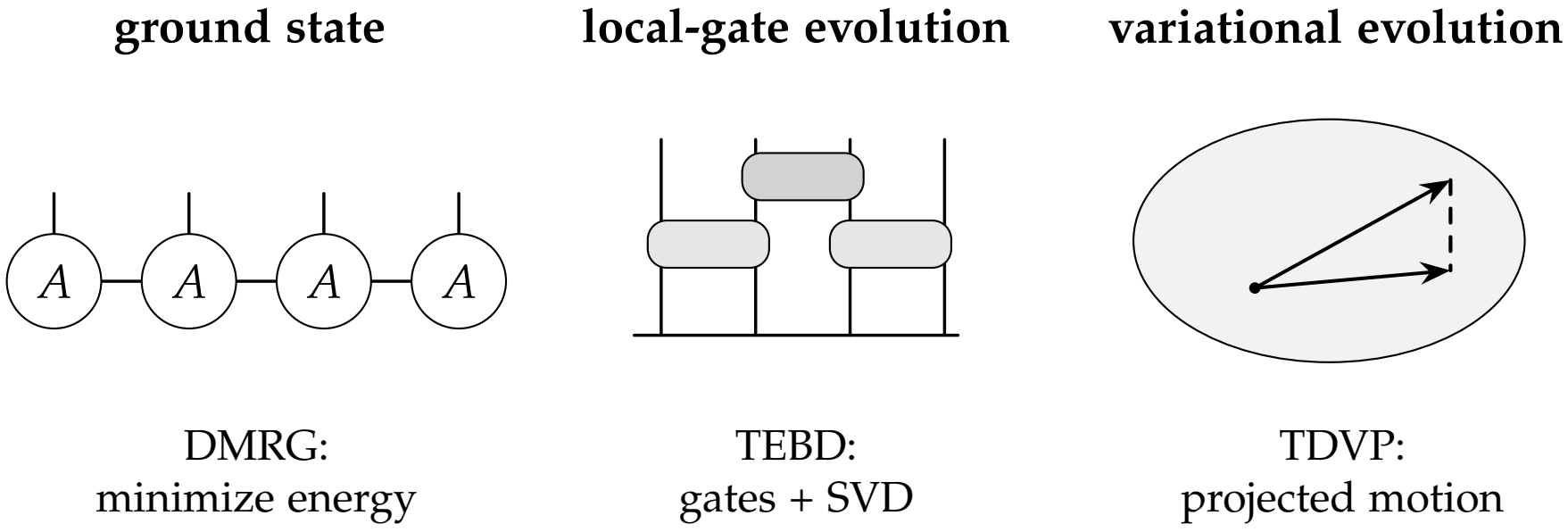
\begin{figure}[tb]
\centering
\begin{tikzpicture}[x=1cm,y=1cm]
\node[qpaneltitle] at (1.45,2.55) {ground state};
\node[qtensor] (d1) at (0.0,0.7) {$A$};
\node[qtensor] (d2) at (1.0,0.7) {$A$};
\node[qtensor] (d3) at (2.0,0.7) {$A$};
\node[qtensor] (d4) at (3.0,0.7) {$A$};
\draw[qwire] (d1)--(d2); \draw[qwire] (d2)--(d3); \draw[qwire] (d3)--(d4);
\foreach \n in {d1,d2,d3,d4}{\draw[qwire] (\n)--++(0,0.65);}
\node[qlabel,align=center] at (1.5,-0.75) {DMRG:\\minimize energy};

\node[qpaneltitle] at (5.5,2.55) {local-gate evolution};
\draw[qwire] (4.3,0.3)--(6.7,0.3);
\foreach \x in {4.5,5.2,5.9,6.6}{\draw[qwire] (\x,0.3)--(\x,1.75);}
\draw[rounded corners,fill=gray!20,draw=black] (4.4,0.8) rectangle (5.3,1.15);
\draw[rounded corners,fill=gray!20,draw=black] (5.75,0.8) rectangle (6.65,1.15);
\draw[rounded corners,fill=gray!35,draw=black] (5.1,1.3) rectangle (6.0,1.65);
\node[qlabel,align=center] at (5.5,-0.75) {TEBD:\\gates + SVD};

\node[qpaneltitle] at (9.5,2.59) {variational evolution};
\draw[fill=gray!10,draw=black] (9.45,1) ellipse (1.45 and 0.9);
\fill (8.9,0.65) circle (1.2pt);
\draw[qarr] (8.9,0.65)--(10.35,1.45);
\draw[qarr] (8.9,0.65)--(10.35,0.78);
\draw[dashed, thick] (10.35,1.45) -- (10.35,0.78);
\node[qlabel,align=center] at (9.55,-0.75) {TDVP:\\projected motion};
\end{tikzpicture}
\caption{Three uses of the same MPS representation. DMRG optimizes tensors to lower the energy, TEBD applies local time-evolution gates and compresses, while TDVP evolves within an MPS variational manifold.}
\label{fig:tn-three-methods}
\end{figure}

The three methods use the same compressed state representation but approximate different objects. DMRG approximates a low-energy eigenstate, TEBD approximates the propagator, and TDVP approximates the direction of motion generated by the Schr\"odinger equation (Fig.~\ref{fig:tn-three-methods}). Their usefulness and their limitations are both governed by the entanglement structure encoded in the MPS bonds. A detailed account of MPS algorithms can be found in Ref.~\cite{SCHOLLWOCK201196}.

\section{Ground states as a variational problem}
\index{Density-matrix renormalization group (DMRG)}\index{Rayleigh--Ritz principle}\index{Effective Hamiltonian!DMRG}%
For a Hermitian Hamiltonian $H$, the Rayleigh--Ritz principle states that
\begin{equation}
  E_0
  =\min_{\ket\psi\neq0}
  \frac{\bra\psi H\ket\psi}{\braket{\psi|\psi}}.
  \label{eq:tn-rayleigh}
\end{equation}
The exact minimization ranges over the full Hilbert space. DMRG replaces that exponentially large search by a variational search over MPS with manageable bond dimensions.

Suppose that the MPS is written in mixed canonical form with its orthogonality center at site $j$. The many-body state can then be written as
\begin{equation}
  \ket\psi=\sum_{\alpha,\sigma_j,\beta}M^{[j]\sigma_j}_{\alpha\beta}\ket{L_\alpha}\ket{\sigma_j}\ket{R_\beta},
  \label{eq:dmrg-center-expansion}
\end{equation}
where the left and right block states are orthonormal. All variational freedom associated with the current update is contained in the center tensor $M^{[j]}$.

Write the center expansion in Eq.~\eqref{eq:dmrg-center-expansion} as
\begin{equation}
  \ket\psi=\sum_\mu v_\mu\ket{\mu_{\mathrm{eff}}},
\end{equation}
where $\mu=(\alpha,\sigma_j,\beta)$. In mixed canonical form the effective basis is orthonormal,
\begin{equation}
  \braket{\mu_{\mathrm{eff}}|\nu_{\mathrm{eff}}}=\delta_{\mu\nu}.
\end{equation}
The energy in this effective basis is the Rayleigh quotient
\begin{equation}
  E(v)=\frac{v^\dagger H_{\mathrm{eff}}v}{v^\dagger v},
  \qquad
  (H_{\mathrm{eff}})_{\mu\nu}=\bra{\mu_{\mathrm{eff}}}H\ket{\nu_{\mathrm{eff}}}.
  \label{eq:dmrg-local-rayleigh}
\end{equation}
The effective Hamiltonian is obtained by contracting the Hamiltonian MPO with the fixed bra and ket tensors away from the center.
Stationarity under $v^\dagger\rightarrow v^\dagger+\delta v^\dagger$ gives
\begin{equation}
  \delta E
  =\frac{\delta v^\dagger(H_{\mathrm{eff}}-E\id)v}{v^\dagger v}=0.
\end{equation}
Since $\delta v^\dagger$ is arbitrary,
\begin{equation}
  H_{\mathrm{eff}}v=Ev.
  \label{eq:dmrg-effective}
\end{equation}
If the effective basis were not orthonormal, the denominator would contain the Gram matrix $N_{\mathrm{eff}}$ of the effective basis and the local equation would be generalized to $H_{\mathrm{eff}}v=EN_{\mathrm{eff}}v$. If some basis vectors are linearly dependent, the problem must be restricted to the support of $N_{\mathrm{eff}}$. Canonical form removes this extra matrix from the local problem.

The original many-body Hamiltonian is never assembled as a $d^N\times d^N$ matrix. Its influence on the active tensor is summarized by the left and right environments.

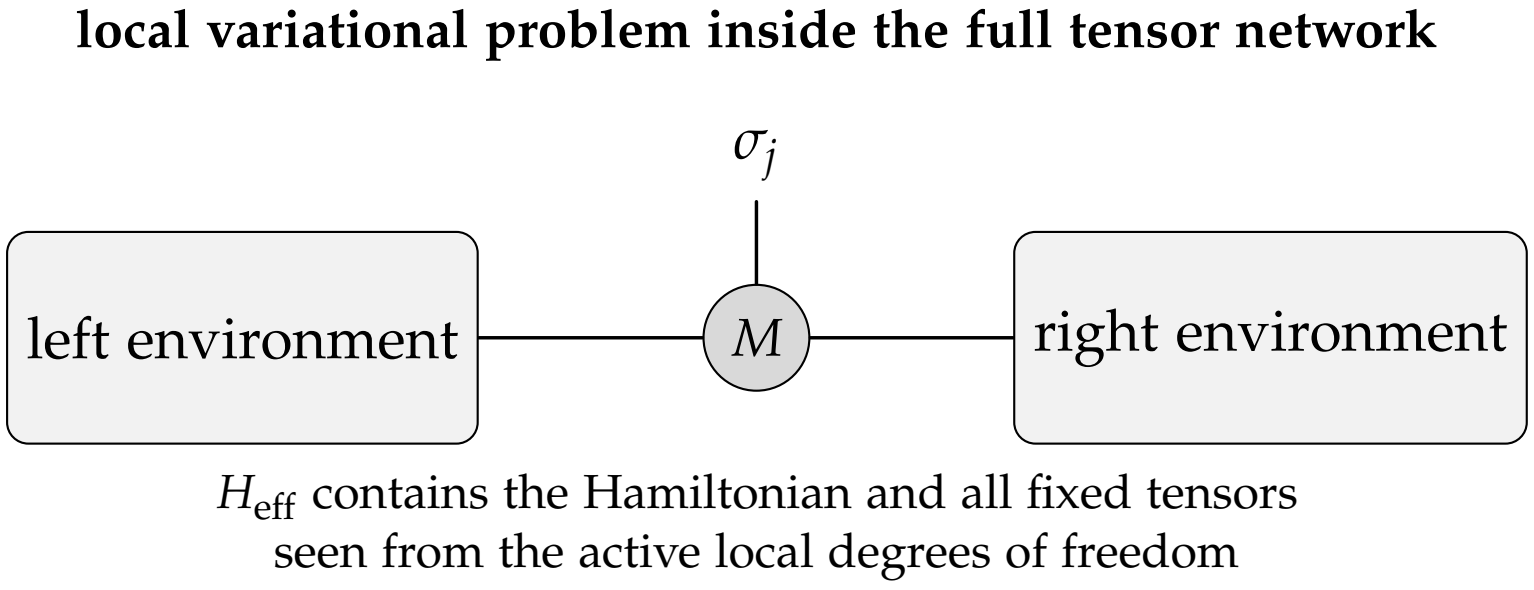
\begin{figure}[tb]
\centering
\begin{tikzpicture}[x=1cm,y=1cm]
\node[qpaneltitle] at (4.2,3.0) {local variational problem inside the full tensor network};
\node[draw,rounded corners,fill=gray!10,minimum width=2.2cm,minimum height=1.4cm] (L) at (0.8,1.0) {left environment};
\node[draw,rounded corners,fill=gray!10,minimum width=2.2cm,minimum height=1.4cm] (R) at (7.6,1.0) {right environment};
\node[qtensor,fill=gray!30] (A) at (4.2,1.0) {$M$};
\draw[qwire] (L.east)--(A.west);
\draw[qwire] (A.east)--(R.west);
\draw[qwire] (A)--++(0,0.9) node[above] {$\sigma_j$};
\node[qlabel,align=center] at (4.2,-0.25) {$H_{\mathrm{eff}}$ contains the Hamiltonian and all fixed tensors\\seen from the active local degrees of freedom};
\end{tikzpicture}
\caption{The local DMRG problem. Once all tensors except the active center have been contracted into left and right environments, the optimization involves only the entries of the center tensor. Canonical form makes the corresponding effective basis orthonormal.}
\label{fig:dmrg-effective-network}
\end{figure}

Let $E_L(\bar\alpha,a,\alpha)$ and $E_R(\bar\beta,b,\beta)$ denote the three-index environments obtained by contracting all sites to the left and right of site $j$, respectively, as in the MPO expectation-value calculation in Sec.~\ref{sec:mpo-ch16}. The entries of the effective Hamiltonian are
\[
 (H_{\mathrm{eff}})_{\bar\alpha\tau\bar\beta,\alpha\sigma\beta}
 =\sum_{a,b} E_L(\bar\alpha,a,\alpha)\,
 W^{[j]\tau\sigma}_{a,b}\,E_R(\bar\beta,b,\beta).
\]
The barred indices and $\tau$ label the bra and the unbarred indices and $\sigma$ label the ket. The environments are precisely the partial contractions that allow this matrix to be built or applied locally (Fig.~\ref{fig:dmrg-effective-network}).

\subsection{Why the optimization is performed in sweeps}
\begin{figure}[tb]
\centering
\begin{tikzpicture}[x=1cm,y=1cm]
\foreach \j/\x in {1/0.0,2/1.25,3/2.5,4/3.75,5/5.0,6/6.25}{
  \node[qtensor] (A\j) at (\x,0.6) {$A$};
  \draw[qwire] (A\j)--++(0,0.72);}
\draw[qwire] (A1)--(A2); \draw[qwire] (A2)--(A3); \draw[qwire] (A3)--(A4); \draw[qwire] (A4)--(A5); \draw[qwire] (A5)--(A6);
\fill[gray!30] (A3) circle (0.29);
\draw[very thick,-Stealth] (-0.2,-0.6)--(6.45,-0.6);
\node[qlabel] at (3.1,-0.95) {optimize and move the center to the right};
\draw[very thick,Stealth-] (-0.2,-1.35)--(6.45,-1.35);
\node[qlabel] at (3.1,-1.7) {then sweep back to the left};
\end{tikzpicture}
\caption{DMRG sweep. Local optimization is repeated while the orthogonality center moves through the chain. Reversing the sweep direction revisits each tensor in the effective basis generated by the tensors optimized during the previous pass.}
\label{fig:dmrg-sweep-revised}
\end{figure}
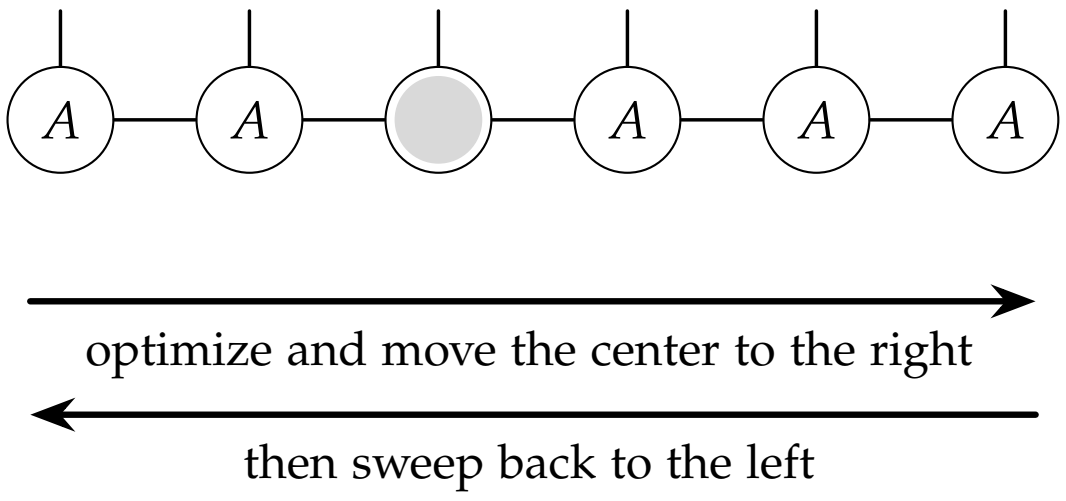

\index{Density-matrix renormalization group (DMRG)!sweeps}%
After solving Eq.~\eqref{eq:dmrg-effective}, the optimized tensor is factorized so that the orthogonality center moves to the neighboring site. The same local minimization is then repeated. A pass from left to right followed by a pass from right to left is called a \emph{sweep} (Fig.~\ref{fig:dmrg-sweep-revised}).

The environments do not have to be recomputed from the beginning after every move. They are updated recursively as the center advances. This reuse of partial contractions is one of the reasons the algorithm remains efficient when the MPS bond dimension is moderate.

An exact solution of each one-site problem can only lower or leave unchanged the energy, since the previous center tensor is an admissible trial vector. The resulting alternating optimization may converge to a state stationary under local updates before reaching the global variational minimum. Several sweeps are generally required. Changes in energy and observables, together with the energy variance of the normalized state, help assess convergence
\begin{equation}
  \operatorname{Var}_\psi(H)
  =\bra\psi H^2\ket\psi-\bra\psi H\ket\psi^2.
  \label{eq:dmrg-variance}
\end{equation}
For a normalized state, this variance is $\|(H-\langle H\rangle_\psi)\ket\psi\|^2$. It vanishes for any exact eigenstate, so an energy comparison is needed to identify the ground state.

\subsection{Why the local problem remains manageable}
\index{Environment tensor}%
The dimension of the local eigenvalue problem equals the number of components of the active tensor. For a one-site update with local dimension $d$ and neighboring bond dimensions $D_{j-1}$ and $D_j$, the center tensor has
\begin{equation}
  dD_{j-1}D_j
\end{equation}
components. Combining sites $j$ and $j+1$ into one active block gives a two-site center with $d^2D_{j-1}D_{j+1}$ components before the internal bond is restored by SVD. These numbers can still become large, but they scale polynomially with the MPS bond dimensions rather than exponentially with $N$.

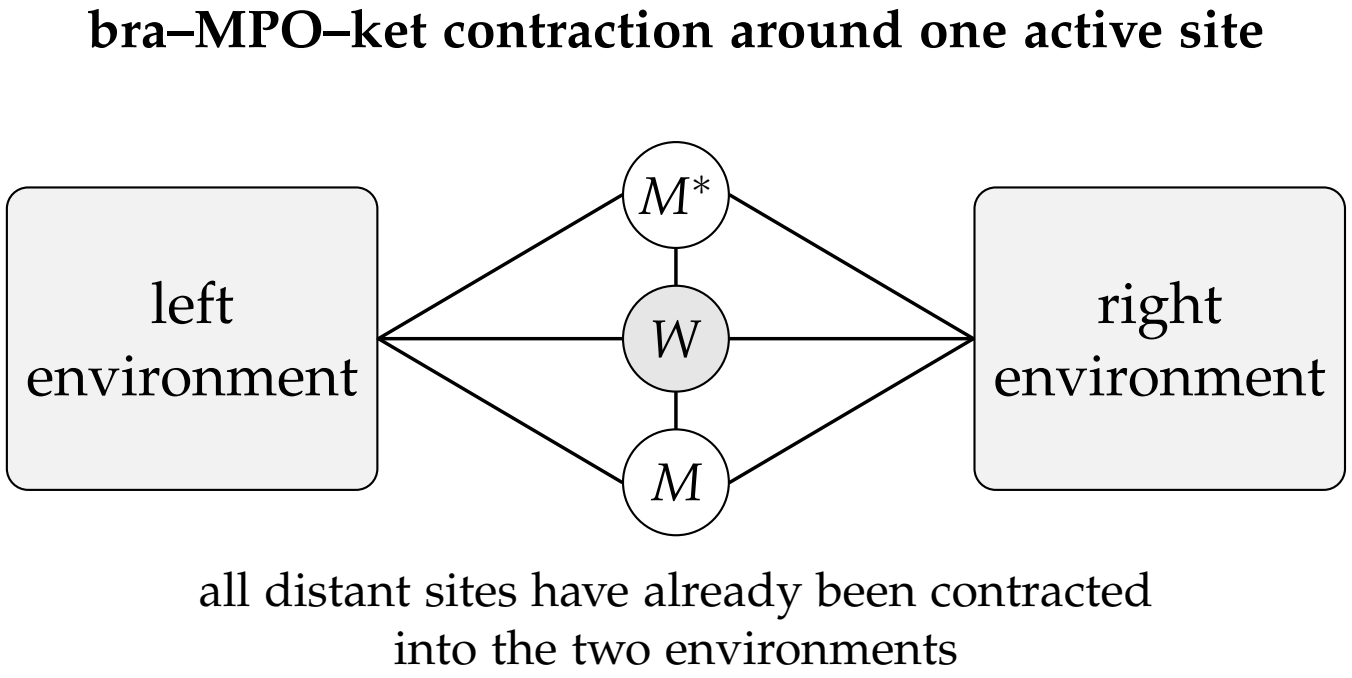
\begin{figure}[tb]
\centering
\begin{tikzpicture}[x=1cm,y=1cm]
\node[qpaneltitle] at (4.0,3.25) {bra--MPO--ket contraction around one active site};
\node[draw,rounded corners,fill=gray!10,minimum width=2.0cm,minimum height=2.0cm,align=center] (Lenv) at (0.8,1.2) {left\\environment};
\node[draw,rounded corners,fill=gray!10,minimum width=2.0cm,minimum height=2.0cm,align=center] (Renv) at (7.2,1.2) {right\\environment};
\node[qtensor] (bra) at (4.0,2.15) {$M^*$};
\node[qtensor,fill=gray!20] (W) at (4.0,1.2) {$W$};
\node[qtensor] (ket) at (4.0,0.25) {$M$};
\draw[qwire] (Lenv.east) -- (bra.west);
\draw[qwire] (Lenv.east) -- (W.west);
\draw[qwire] (Lenv.east) -- (ket.west);
\draw[qwire] (bra.east) -- (Renv.west);
\draw[qwire] (W.east) -- (Renv.west);
\draw[qwire] (ket.east) -- (Renv.west);
\draw[qwire] (bra)--(W);
\draw[qwire] (W)--(ket);
\node[qlabel,align=center] at (4.0,-0.65) {all distant sites have already been contracted\\into the two environments};
\end{tikzpicture}
\caption{Local contraction underlying DMRG. The MPO tensor $W$ carries the Hamiltonian, while the MPS bra and ket carry the state. Once the surrounding network is contracted into environments, applying the effective Hamiltonian requires only local tensor operations.}
\label{fig:dmrg-three-layer}
\end{figure}

The action of $H_{\mathrm{eff}}$ can be evaluated by contracting a trial center tensor with the left environment, the MPO tensor and the right environment in the expression above. Iterative eigensolvers then require only this matrix--vector product, avoiding storage of the entire effective matrix. The left and right parts of this three-layer network are the environments reused during a sweep (Fig.~\ref{fig:dmrg-three-layer}).

For example, the transverse-field Ising Hamiltonian introduced with the MPO formalism,
\begin{equation}
  H=-J\sum_{j=1}^{N-1}Z_jZ_{j+1}-h\sum_{j=1}^{N}X_j,
  \label{eq:dmrg-ising-example}
\end{equation}
is represented by an MPO whose bond dimension does not grow with $N$. DMRG combines this compact operator with an MPS trial state and improves the state by sweeps. Neither the $2^N$-component state vector nor the $2^N\times2^N$ Hamiltonian matrix is constructed.

\subsection{One-site and two-site updates}
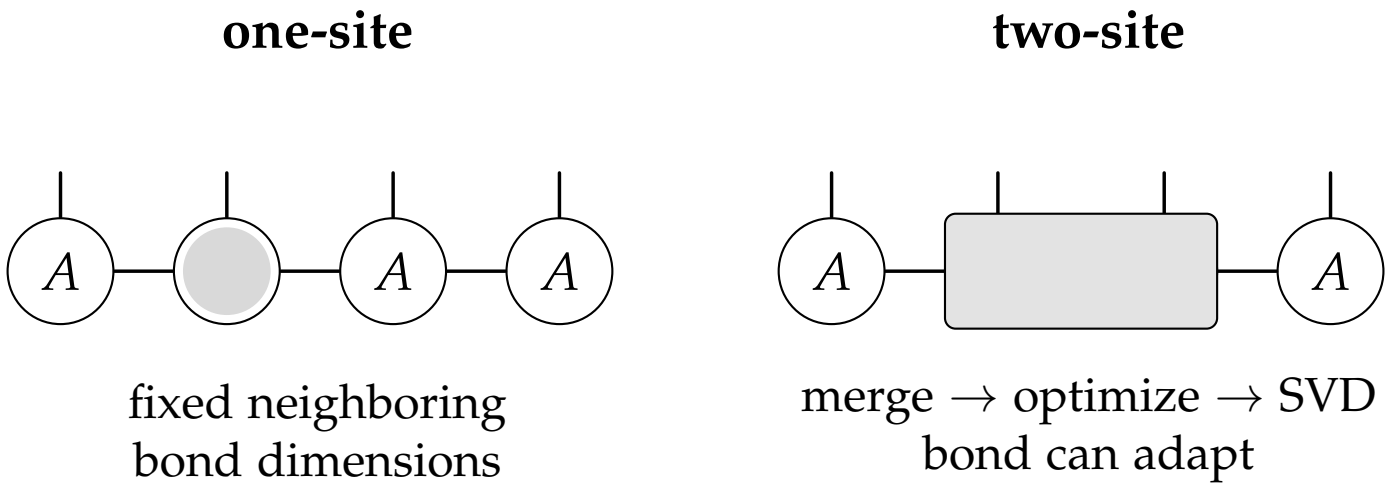
\begin{figure}[tb]
\centering
\begin{tikzpicture}[x=1cm,y=1cm]
\begin{scope}[xshift=0cm]
\node[qpaneltitle] at (1.9,2.0) {one-site};
\foreach \j/\x in {1/0.2,2/1.3,3/2.4,4/3.5}{
  \node[qtensor] (a\j) at (\x,0.4) {$A$}; \draw[qwire] (a\j)--++(0,0.65);}
\draw[qwire] (a1)--(a2); \draw[qwire] (a2)--(a3); \draw[qwire] (a3)--(a4);
\fill[gray!30] (a2) circle (0.29);
\node[qlabel,align=center] at (1.9,-0.65) {fixed neighboring\\bond dimensions};
\end{scope}
\begin{scope}[xshift=5.1cm]
\node[qpaneltitle] at (1.9,2.0) {two-site};
\foreach \j/\x in {1/0.2,2/1.3,3/2.4,4/3.5}{
  \node[qtensor] (b\j) at (\x,0.4) {$A$}; \draw[qwire] (b\j)--++(0,0.65);}
\draw[qwire] (b1)--(b2); \draw[qwire] (b2)--(b3); \draw[qwire] (b3)--(b4);
\draw[rounded corners=2pt,fill=gray!22,draw=black] (0.95,0.02) rectangle (2.75,0.78);
\node[qlabel,align=center] at (1.9,-0.65) {merge $\to$ optimize $\to$ SVD\\bond can adapt};
\end{scope}
\end{tikzpicture}
\caption{One-site and two-site DMRG updates. The two-site version has more local variational freedom and can adapt the bond dimension when the optimized block is split again.}
\label{fig:dmrg-one-two}
\end{figure}

\index{Density-matrix renormalization group (DMRG)!one- and two-site updates}%
A one-site update varies a single MPS tensor and therefore keeps the neighboring bond dimensions fixed. A two-site update first combines two adjacent tensors into a larger object, optimizes that object, and then separates it again by SVD. The split permits the bond dimension to change according to the retained singular values (Fig.~\ref{fig:dmrg-one-two}).

Two-site DMRG is often easier to initialize because the Schmidt basis can adapt during the sweeps. For example, a one-site sweep starting from an MPS with all $D_j=1$ remains in the family of product states. A two-site update can introduce entanglement on the bond between the two optimized sites. Its SVD split introduces a truncation whenever the retained dimension is smaller than the new Schmidt rank. The energy can increase during this split relative to the energy of the optimized two-site tensor, since the SVD minimizes the state-vector error. A one-site update at fixed rank requires no such truncation.

\section{Why it is called density-matrix renormalization}
\begin{figure}[tb]
\centering
\begin{tikzpicture}[x=1cm,y=1cm]
\node[qpaneltitle] at (1.2,2.75) {enlarge block};
\draw[rounded corners,fill=gray!10,draw=black] (0,0.4) rectangle (1.6,1.45);
\node at (0.8,0.93) {block};
\node[qtensor] (site) at (2.25,0.93) {$A$};
\draw[qwire] (1.6,0.93)--(site.west);
\draw[qarr] (2.8,0.93)--(3.65,0.93);
\node[qpaneltitle] at (4.65,2.75) {reduced state};
\draw[rounded corners,fill=gray!10,draw=black] (3.8,0.4) rectangle (5.5,1.45);
\node at (4.65,0.93) {$\rho_L$};
\draw[qarr] (5.8,0.93)--(6.65,0.93);
\node[qpaneltitle] at (8.1,2.75) {retain dominant basis};
\foreach \y/\w in {1.55/1.0,1.25/0.82,0.95/0.62,0.65/0.38,0.35/0.18}{
  \draw[line width=3pt] (7.2,\y)--(7.2+\w,\y);}
\draw[dashed] (8.45,0.15)--(8.45,1.8);
\node[qlabel,align=center] at (8.25,-0.35) {largest $s_\alpha^2$ retained\\small weights discarded};
\end{tikzpicture}
\caption{Density-matrix truncation. The eigenvalues of the reduced density matrix are the squared Schmidt coefficients, so retaining its dominant eigenvectors is the same optimal local compression obtained from an SVD.}
\label{fig:dmrg-density-matrix-name}
\end{figure}
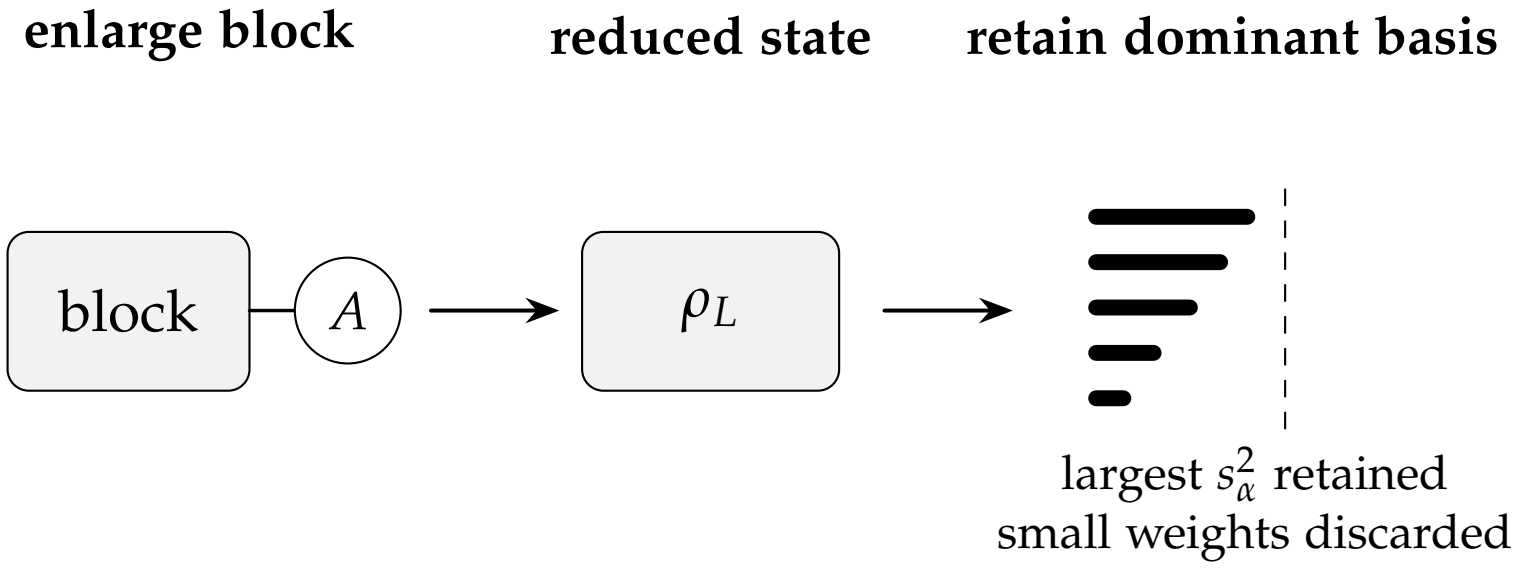

\index{Reduced density matrix!DMRG truncation}%
White introduced DMRG as a real-space renormalization method~\cite{white1992,white1993}. Its relation to MPS became explicit in the subsequent work of {\"O}stlund and Rommer~\cite{ostlundrommer1995}. The central truncation idea is the Schmidt-spectrum compression developed in Sec.~\ref{sec:mps-compression-ch16}. Consider a bipartition of a pure state,
\begin{equation}
  \ket\psi
  =\sum_{\alpha=1}^{r}s_\alpha
  \ket{\alpha_L}\ket{\alpha_R},
  \qquad
  s_1\ge s_2\ge\cdots\ge0.
\end{equation}
The reduced density matrix of the left block is
\begin{equation}
  \rho_L
  =\sum_{\alpha=1}^{r}s_\alpha^2
  \ket{\alpha_L}\bra{\alpha_L}.
  \label{eq:dmrg-rho-block}
\end{equation}
Keeping the $D$ eigenvectors of $\rho_L$ with largest eigenvalues is therefore identical to keeping the $D$ largest Schmidt coefficients (Fig.~\ref{fig:dmrg-density-matrix-name}). The discarded weight is
\begin{equation}
  \epsilon_D=\sum_{\alpha>D}s_\alpha^2.
\end{equation}
The ``density-matrix'' in DMRG refers to this use of reduced density matrices to identify the most important block states.

In the MPS language this truncation appears naturally when a two-site tensor is split by SVD. The historical block-state picture and the modern tensor-network picture therefore describe the same compression principle in different language.

\section{Why DMRG is effective for one-dimensional ground states}
\index{Density-matrix renormalization group (DMRG)!ground states}%
The success of DMRG is closely tied to the entanglement structure discussed earlier. Ground states of one-dimensional short-range Hamiltonians with a uniform spectral gap obey an area law under the conditions discussed in Sec.~\ref{sec:area-laws-ch15}~\cite{hastings2007}. In many such systems, the Schmidt spectra decay rapidly enough that accurate approximations are possible with moderate bond dimension.

An exact ground state may have a very large Schmidt rank even when only a modest number of Schmidt coefficients carry appreciable weight. DMRG searches for the ground state directly within the family of MPS of restricted bond dimension.

The same reasoning also identifies difficult cases. Near criticality the entanglement grows with subsystem size, nearly degenerate states can complicate convergence, and an insufficient bond dimension can produce an apparently stable but inaccurate variational state. The quality of the result must therefore be checked by increasing the allowed bond dimension and monitoring physical observables.

\subsection{Energy accuracy and state accuracy}
\index{Fidelity!energy error}%
A low variational energy is most informative when the ground state is spectrally isolated. Let $\ket0$ be the nondegenerate ground state, let $E_1-E_0=\Delta>0$, and expand a normalized variational state as
\begin{equation}
  \ket\psi=c_0\ket0+\sum_{n>0}c_n\ket n.
\end{equation}
Then
\begin{align}
  \bra\psi H\ket\psi-E_0
  &=\sum_{n>0}|c_n|^2(E_n-E_0)\\
  &\geq \Delta\sum_{n>0}|c_n|^2
   =\Delta\bigl(1-|c_0|^2\bigr).
\end{align}
Consequently,
\begin{equation}
  1-|\braket{0|\psi}|^2
  \leq
  \frac{\bra\psi H\ket\psi-E_0}{\Delta}.
  \label{eq:dmrg-gap-fidelity-bound}
\end{equation}
If the gap is appreciable, a small energy error constrains the weight outside the ground state. The pure-state fidelity convention of Sec.~\ref{sec:helstrom-pure-ch3} then gives $D(\proj\psi,\proj0)\leq\sqrt{(\bra\psi H\ket\psi-E_0)/\Delta}$. When the gap is very small, states with noticeably different wave functions can have almost indistinguishable energies. This is another reason to inspect observables and convergence in bond dimension rather than relying only on the final energy.

\section{Real-time evolution and the entanglement barrier}
\index{Entanglement barrier}%
For a time-independent Hamiltonian, exact unitary evolution is
\begin{equation}
  \ket{\psi(t+\delta t)}
  =\e^{-\ii H\delta t}\ket{\psi(t)}.
  \label{eq:tn-exact-propagator}
\end{equation}
Even if the initial state is represented by a small MPS, the bond dimension required for an accurate representation may increase with time because unitary dynamics generates entanglement.

\begin{figure}[tb]
\centering
\begin{tikzpicture}[x=1cm,y=1cm]
\begin{scope}
\node[qpaneltitle] at (2.0,3.5) {entanglement growth};
\draw[->] (0,0)--(4.1,0) node[right] {$t$};
\draw[->] (0,0)--(0,2.5) node[above] {$S(t)$};
\draw[very thick] (0.15,0.15)--(3.6,2.15);
\node[qlabel] at (3.8,1.05) {$S(t)\sim v_E t$};
\end{scope}
\begin{scope}[xshift=7.0cm]
\node[qpaneltitle] at (2.0,3.5) {required bond dimension};
\draw[->] (0,0)--(4.1,0) node[right] {$t$};
\draw[->] (0,0)--(0,2.5) node[above] {$D$};
\draw[very thick] plot[smooth] coordinates {(0.15,0.15) (0.8,0.25) (1.5,0.45) (2.2,0.8) (2.9,1.35) (3.55,2.25)};
\node[qlabel,align=center] at (3.8,1.05) {$D\gtrsim2^{S}$};
\end{scope}
\end{tikzpicture}
\caption[Entanglement barrier in real-time evolution.]{Entanglement barrier in real-time evolution. The two curves are schematic. Approximately linear entropy growth translates into an exponentially increasing bond dimension for an exact representation. Practical calculations can remain accurate with smaller $D$ when the Schmidt tail decays rapidly, but generic long-time dynamics eventually becomes expensive.}
\label{fig:tn-entanglement-barrier}
\end{figure}
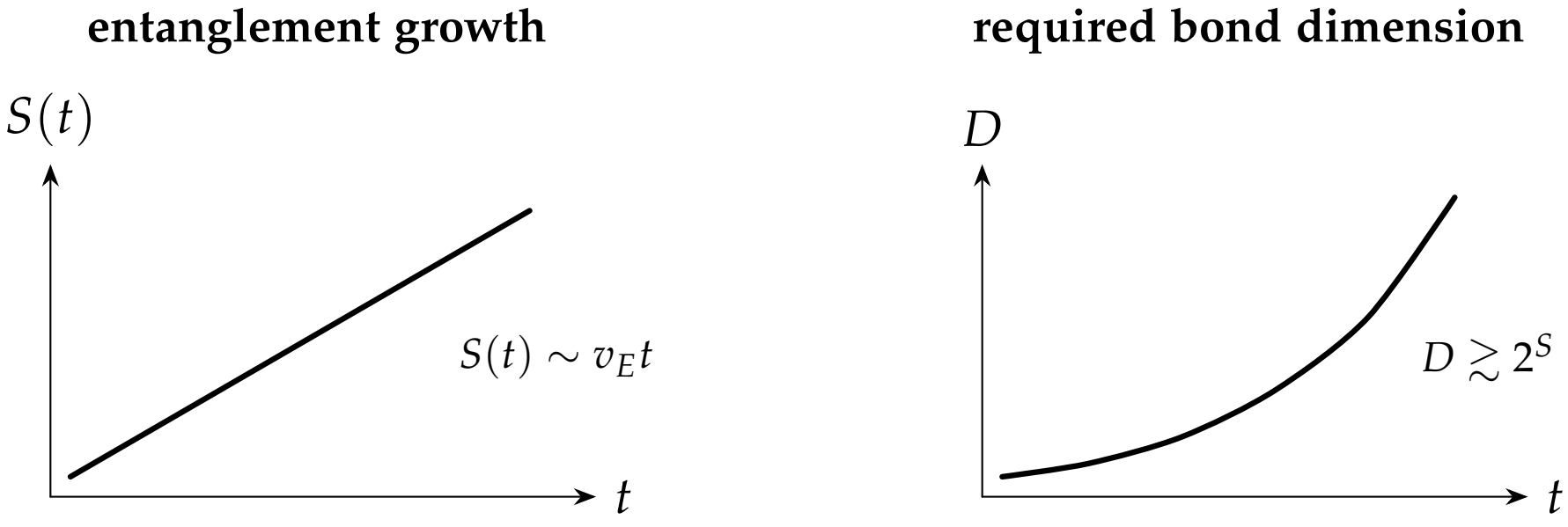

Across any cut of an MPS with bond dimension $D$,
\begin{equation}
  S(t)\leq\log D(t),
  \label{eq:tn-entropy-bond}
\end{equation}
so an exact representation must satisfy
\begin{equation}
  D(t)\geq2^{S(t)}.
  \label{eq:tn-bond-lower}
\end{equation}
After a global quench, the entanglement entropy often grows approximately linearly over an extended time interval. The bond dimension needed to maintain a fixed high accuracy can then grow exponentially in time (Fig.~\ref{fig:tn-entanglement-barrier}). This is the principal physical limitation of long-time MPS dynamics.

\section{TEBD: evolution as a circuit of local gates}
\index{Time-evolving block decimation (TEBD)}\index{Suzuki--Trotter decomposition}%
TEBD, introduced by Vidal~\cite{vidal2004}, is particularly natural for Hamiltonians that are sums of short-range terms. Consider a nearest-neighbor chain,
\begin{equation}
  H=\sum_{j=1}^{N-1}h_{j,j+1}.
\end{equation}
Separate the bonds into even and odd sets,
\begin{equation}
  H=H_{\mathrm e}+H_{\mathrm o},
\end{equation}
where the terms within $H_{\mathrm e}$ commute with one another, and similarly for $H_{\mathrm o}$. The two sums do not generally commute with each other. Labeling a bond by its right endpoint, $H_{\mathrm e}$ contains the bonds $(1,2),(3,4),\ldots$ and $H_{\mathrm o}$ the bonds $(2,3),(4,5),\ldots$. One-site terms, if present, can be distributed among adjacent bonds, with the boundary weights chosen so that each original term is included exactly once.

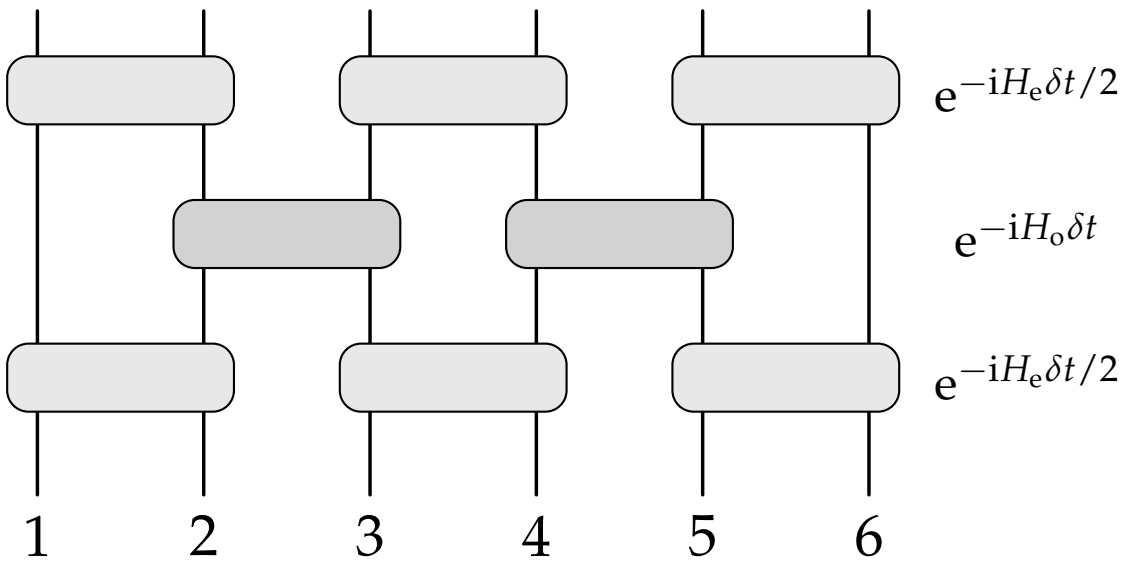
\begin{figure}[tb]
\centering
\begin{tikzpicture}[x=1cm,y=1cm]
\foreach \x/\lab in {0.0/1,1.1/2,2.2/3,3.3/4,4.4/5,5.5/6}{
  \draw[qwire] (\x,0)--(\x,3.2); \node[below] at (\x,0){$\lab$};}
\foreach \y in {0.55,2.45}{
  \draw[rounded corners,fill=gray!18,draw=black] (-0.2,\y) rectangle (1.3,\y+0.45);
  \draw[rounded corners,fill=gray!18,draw=black] (2.0,\y) rectangle (3.5,\y+0.45);
  \draw[rounded corners,fill=gray!18,draw=black] (4.2,\y) rectangle (5.7,\y+0.45);}
\draw[rounded corners,fill=gray!35,draw=black] (0.9,1.5) rectangle (2.4,1.95);
\draw[rounded corners,fill=gray!35,draw=black] (3.1,1.5) rectangle (4.6,1.95);
\node[qlabel] at (6.55,0.78) {$\e^{-\ii H_{\mathrm e}\delta t/2}$};
\node[qlabel] at (6.55,1.72) {$\e^{-\ii H_{\mathrm o}\delta t}$};
\node[qlabel] at (6.55,2.68) {$\e^{-\ii H_{\mathrm e}\delta t/2}$};
\end{tikzpicture}
\caption{Second-order TEBD step. Even-bond half steps surround a full odd-bond step. Each rectangle is a two-site gate, and gates within one layer can be applied independently.}
\label{fig:tebd-brickwall}
\end{figure}

For a short time step, a second-order Suzuki--Trotter formula gives
\begin{equation}
  \e^{-\ii(H_{\mathrm e}+H_{\mathrm o})\delta t}
  =\e^{-\ii H_{\mathrm e}\delta t/2}
   \e^{-\ii H_{\mathrm o}\delta t}
   \e^{-\ii H_{\mathrm e}\delta t/2}
   +O(\delta t^3).
  \label{eq:tebd-second-order}
\end{equation}
Because each layer contains mutually commuting two-site terms, every exponential in a layer factorizes into independent two-site gates (Fig.~\ref{fig:tebd-brickwall}).

\subsection[Why symmetric Suzuki--Trotter is second order]{Why symmetric Suzuki--Trotter is second order}
\index{Suzuki--Trotter decomposition!second-order accuracy}%

For two noncommuting operators $A$ and $B$, the symmetric product
\begin{equation}
  \e^{A\delta t/2}\e^{B\delta t}\e^{A\delta t/2}
\end{equation}
has the same expansion as $\e^{(A+B)\delta t}$ through order $\delta t^2$. The first mismatch is built from nested commutators such as $[A,[A,B]]$ and $[B,[A,B]]$, and therefore enters at order $\delta t^3$ in a single step. Over a fixed total time $t=n\delta t$, the accumulated global splitting error scales as $O(\delta t^2)$ for bounded, time-independent generators (for example, on a finite chain), with the constant depending on $t$ and the operator norms. This estimate concerns the splitting alone, without any truncations.

For TEBD, take $A=-\ii H_{\mathrm e}$ and $B=-\ii H_{\mathrm o}$. If $[H_{\mathrm e},H_{\mathrm o}]=0$, the factorization would be exact. The splitting error arises from the noncommutativity of the two layers; SVD truncation introduces a separate error.

\subsection{Apply a gate, split, and compress}
\index{Time-evolving block decimation (TEBD)!gate and truncation}%
A two-site gate acting on sites $j$ and $j+1$ first merges the two local MPS tensors into a single object $\Theta$. The gate modifies its physical indices. An SVD then separates the updated object back into two MPS tensors. If the resulting bond is too large, the smallest singular values are discarded according to the chosen accuracy criterion.

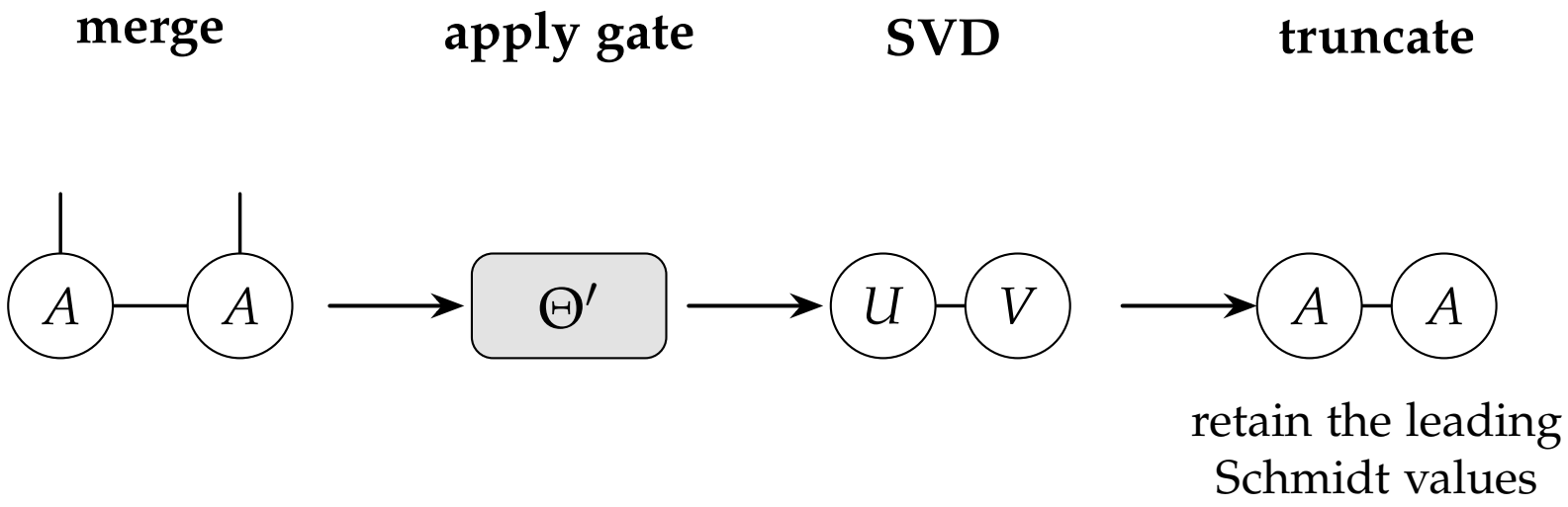
\begin{figure}[tb]
\centering
\begin{tikzpicture}[x=1cm,y=1cm]
\node[qpaneltitle] at (0.9,2.6) {merge};
\node[qtensor] (a) at (0.3,0.8) {$A$};
\node[qtensor] (b) at (1.5,0.8) {$A$};
\draw[qwire] (a)--(b); \draw[qwire] (a)--++(0,0.75); \draw[qwire] (b)--++(0,0.75);
\draw[qarr] (2.1,0.8)--(3.0,0.8);
\node[qpaneltitle] at (3.7,2.6) {apply gate};
\node[draw,rounded corners,fill=gray!22,minimum width=1.3cm,minimum height=0.7cm] (th) at (3.7,0.8) {$\Theta'$};
\draw[qarr] (4.5,0.8)--(5.4,0.8);
\node[qpaneltitle] at (6.2,2.6) {SVD};
\node[qtensor] (u) at (5.8,0.8) {$U$};
\node[qtensor] (v) at (6.7,0.8) {$V$};
\draw[qwire] (u)--(v);
\draw[qarr] (7.4,0.8)--(8.3,0.8);
\node[qpaneltitle] at (9.1,2.6) {truncate};
\node[qtensor] (c) at (8.65,0.8) {$A$};
\node[qtensor] (d) at (9.55,0.8) {$A$};
\draw[qwire] (c)--(d);
\node[qlabel,align=center] at (9.1,-0.15) {retain the leading\\Schmidt values};
\end{tikzpicture}
\caption{Local TEBD update. A two-site gate may increase the Schmidt rank across the active bond. SVD restores the MPS form and provides the singular values needed for controlled truncation.}
\label{fig:tebd-update}
\end{figure}

TEBD therefore has two conceptually distinct approximations. The Suzuki--Trotter decomposition introduces a \emph{time-step error}, controlled by decreasing $\delta t$ or using a higher-order formula. Bond compression introduces a \emph{truncation error}, controlled by the retained Schmidt spectrum and the maximum bond dimension. Reducing $\delta t$ does not compensate for an insufficient bond dimension, and increasing the bond dimension does not remove Trotter error.

\subsection{The two-site update in components}
\index{Time-evolving block decimation (TEBD)!two-site update}%
The tensor contraction in Fig.~\ref{fig:tebd-update} involves only the two neighboring site tensors. Before the gate, merge the two neighboring MPS tensors,
\begin{equation}
  \Theta^{\sigma_j\sigma_{j+1}}_{\alpha\gamma}
  =\sum_\beta
  A^{[j]\sigma_j}_{\alpha\beta}
  A^{[j+1]\sigma_{j+1}}_{\beta\gamma}.
  \label{eq:tebd-theta}
\end{equation}
For a two-site gate $U$, the updated tensor is
\begin{equation}
  \Theta'^{\tau_j\tau_{j+1}}_{\alpha\gamma}
  =\sum_{\sigma_j,\sigma_{j+1}}
  U^{\tau_j\tau_{j+1}}_{\sigma_j\sigma_{j+1}}
  \Theta^{\sigma_j\sigma_{j+1}}_{\alpha\gamma}.
  \label{eq:tebd-gate-action}
\end{equation}
To restore the MPS form, regard $\Theta'$ as a matrix with composite row index $(\alpha,\tau_j)$ and column index $(\tau_{j+1},\gamma)$ and perform an SVD. The singular values are precisely the Schmidt coefficients across the updated bond if the tensors to the left of site $j$ are left-normalized and those to the right of site $j+1$ are right-normalized. The truncation rule is therefore the same Schmidt truncation introduced for MPS compression. For a normalized state and a unitary gate, the retained squared norm is $1-\epsilon_D$, where $\epsilon_D$ is the discarded weight; dividing by $\sqrt{1-\epsilon_D}$ restores normalization.

Starting from the product state $\ket{00}$, apply
\begin{equation}
  U=\exp\!\left(-\ii\frac{\uppi}{4}X\otimes X\right).
\end{equation}
Since $(X\otimes X)^2=\id$,
\begin{equation}
  U\ket{00}
  =\frac{\ket{00}-\ii\ket{11}}{\sqrt2}.
  \label{eq:tebd-bell-example}
\end{equation}
The initial bond dimension is $D=1$, whereas the final state has Schmidt rank $2$ across the two-qubit cut. A local entangling gate can therefore force the MPS bond to grow even in the smallest possible example.

The method is especially transparent for nearest-neighbor Hamiltonians because their propagator naturally becomes a brick-wall circuit. Its cost nevertheless grows as the MPS bonds grow, so the entanglement barrier of Fig.~\ref{fig:tn-entanglement-barrier} remains present.

\section{TDVP: variational time evolution}
\index{Time-dependent variational principle (TDVP)}\index{Tangent space}%
TEBD approximates the propagator and then compresses the updated state. TDVP starts from a different question: if the exact Schr\"odinger derivative points partly outside the chosen MPS manifold, what is the closest direction that remains inside it?

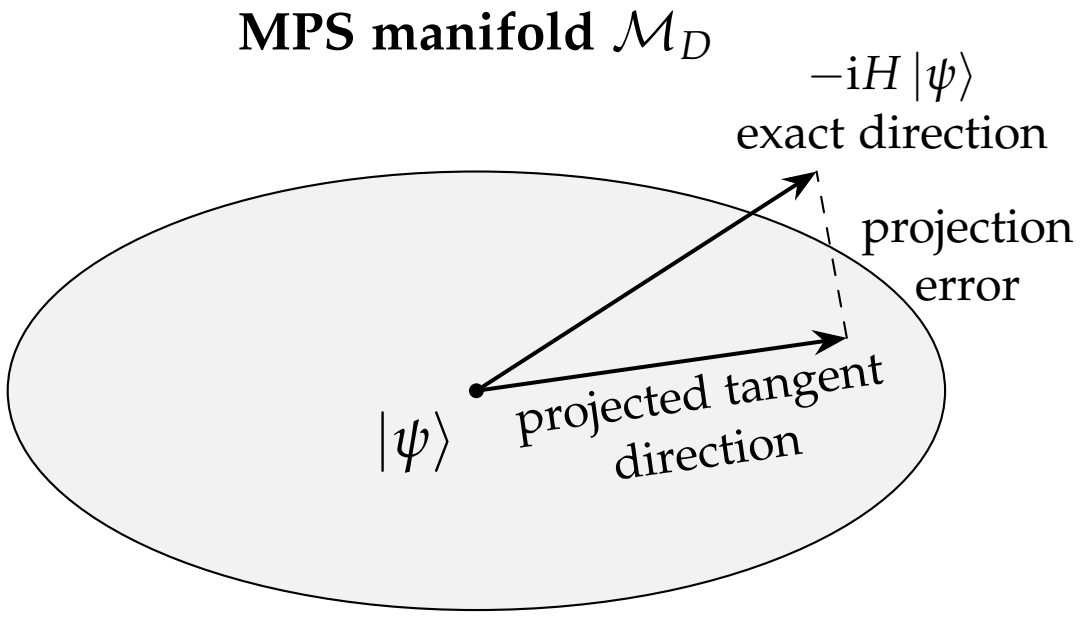
\begin{figure}[tb]
\centering
\begin{tikzpicture}[x=1cm,y=1cm]
\draw[fill=gray!10,draw=black] (0,0) ellipse (3.1 and 1.45);
\node[qpaneltitle] at (0,2.35) {MPS manifold $\mathcal M_D$};
\fill (0,0) circle (1.4pt);
\node[below left] at (0,0) {$\ket\psi$};
\draw[qarr] (0,0)--(2.25,1.45);
\node[qlabel,align=center] at (2.75,1.92) {$-\ii H\ket\psi$\\exact direction};
\draw[qarr] (0,0)--(2.45,0.35);
\node[qlabel,align=center,rotate=8] at (1.5,-0.2) {projected tangent\\direction};
\draw[dashed] (2.45,0.35)--(2.25,1.45);
\node[qlabel,align=center] at (3.25,0.9) {projection\\error};
\end{tikzpicture}
\caption{Geometric interpretation of TDVP. The exact Schrödinger vector generally points outside the restricted MPS manifold. TDVP follows its projection onto the tangent space available at the current state.}
\label{fig:tdvp-manifold-revised}
\end{figure}

Let $\mathcal M_D$ denote the family of nonzero, possibly unnormalized MPS with fixed Schmidt ranks at every cut. At a state with these ranks, infinitesimal variations of the tensors generate a complex linear space of physical state variations, the tangent space $T_\psi\mathcal M_D$. The fixed-rank family is smooth there; a state with smaller Schmidt rank on a bond lies outside this smooth family. At $\ket{\psi(A)}\in\mathcal M_D$, the exact equation
\begin{equation}
  \partial_t\ket\psi=-\ii H\ket\psi
\end{equation}
can be projected onto the tangent space of the manifold,
\begin{equation}
  \partial_t\ket{\psi(A)}
  =-\ii P_{T_\psi\mathcal M_D}H\ket{\psi(A)}.
  \label{eq:tdvp-projected}
\end{equation}
The orthogonal projector $P_{T_\psi\mathcal M_D}$ selects the infinitesimal change that can be produced by varying the MPS tensors while remaining within the chosen variational family~\cite{haegeman2011,haegeman2016} (Fig.~\ref{fig:tdvp-manifold-revised}).

The norm $\|(I-P_{T_\psi\mathcal M_D})H\ket\psi\|$ measures the instantaneous projection error. It vanishes when the exact derivative belongs to the tangent space. Enlarging the available bond dimensions allows additional variations of the state, although the accuracy of the entire time trajectory must be assessed separately.

\subsection[The variational condition behind TDVP]{The variational condition behind TDVP}
\index{Time-dependent variational principle (TDVP)!projection}%

The projected equation in Eq.~\eqref{eq:tdvp-projected} can be expressed without writing the projector explicitly. Let $\ket{\delta\psi}$ be any infinitesimal variation of the MPS inside the tangent space at $\ket\psi$. The Dirac--Frenkel variational condition requires the residual of the Schr\"odinger equation to be orthogonal to every such variation,
\begin{equation}
  \bra{\delta\psi}
  \left(\ii\partial_t-H\right)
  \ket\psi=0
  \qquad
  \text{for all }\ket{\delta\psi}\in T_\psi\mathcal M_D.
  \label{eq:tdvp-dirac-frenkel}
\end{equation}
This condition says that no allowed infinitesimal change of the MPS can reduce the instantaneous error further. Geometrically it is equivalent to projecting $-\ii H\ket\psi$ orthogonally onto the tangent space, which gives Eq.~\eqref{eq:tdvp-projected}.

The statement is local in time. It selects the best instantaneous direction available inside the manifold, but the accumulated trajectory can still deviate substantially from exact evolution when the manifold is too restrictive. The continuous conservation laws follow from the same projection. Since rescaling an unnormalized MPS is an admissible variation, $P_{T_\psi\mathcal M_D}\ket\psi=\ket\psi$. Writing $P=P_{T_\psi\mathcal M_D}$, we obtain
\[
 \begin{aligned}
 \frac{\diff}{\diff t}\braket{\psi|\psi}&=2\Re\bra\psi(-\ii PH)\ket\psi=0,\\
 \frac{\diff}{\diff t}\bra\psi H\ket\psi&=2\Re\bra\psi H(-\ii P H)\ket\psi=0.
 \end{aligned}
\]
Here $H$ is time independent and Hermitian and $P=P^\dagger=P^2$. The two expectation values inside the real parts, before multiplication by $-\ii$, are real. Hence the exact projected evolution conserves both the norm and the normalized energy.

\subsection{Relation to the DMRG sweep}
\index{Time-dependent variational principle (TDVP)!projector splitting}%
TDVP and DMRG use much of the same tensor-network structure. Both place the MPS in canonical form, construct left and right environments, and move an active center along the chain. What changes is the local problem. DMRG solves a local eigenvalue equation such as Eq.~\eqref{eq:dmrg-effective}; TDVP uses the effective Hamiltonian to generate a local time evolution of the center tensor.

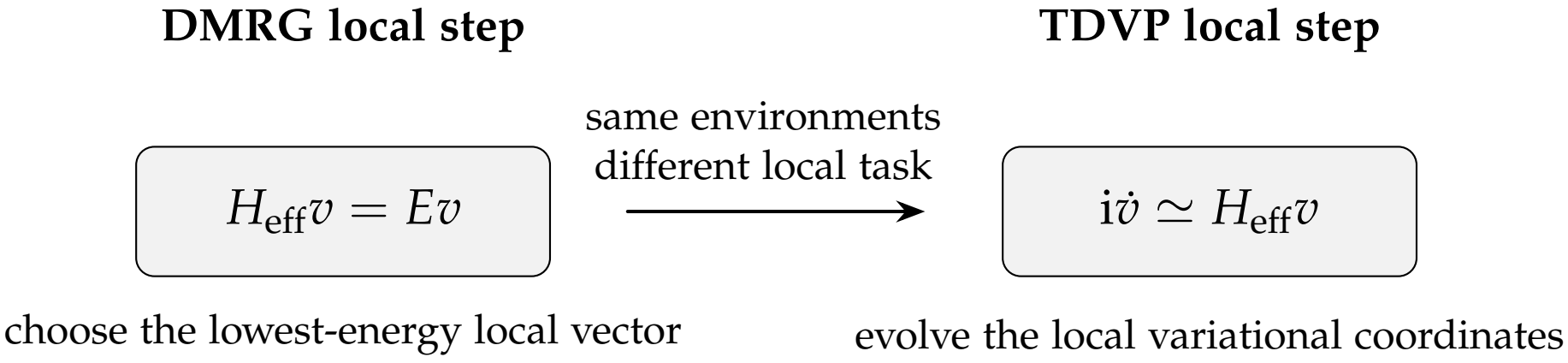
\begin{figure}[tb]
\centering
\begin{tikzpicture}[x=1cm,y=1cm]
\node[qpaneltitle] at (2.0,2.6) {DMRG local step};
\node[draw,rounded corners,fill=gray!10,minimum width=3.2cm,minimum height=1.0cm] at (2.0,1.2) {$H_{\mathrm{eff}}v=Ev$};
\node[qlabel] at (2.0,0.25) {choose the lowest-energy local vector};
\begin{scope}[xshift=2 cm]
\node[qpaneltitle] at (6.7,2.6) {TDVP local step};
\node[draw,rounded corners,fill=gray!10,minimum width=3.2cm,minimum height=1.0cm] at (6.7,1.2) {$\ii\dot v\simeq H_{\mathrm{eff}}v$};
\node[qlabel] at (6.7,0.25) {evolve the local variational coordinates};
\end{scope}
\draw[qarr] (4.2,1.2)--(6.5,1.2);
\node[qlabel,align=center] at (5.25,1.75) {same environments\\different local task};
\end{tikzpicture}
\caption{DMRG and TDVP share the use of effective local environments but solve different problems. DMRG performs variational minimization; TDVP uses the effective generator to move the MPS in time.}
\label{fig:dmrg-tdvp-relation}
\end{figure}

This relation is one reason DMRG and TDVP can be implemented within closely related sweep infrastructures (Fig.~\ref{fig:dmrg-tdvp-relation}). In the projector-splitting integrator of Ref.~\cite{haegeman2016}, the one-site center evolves forward in time under its effective Hamiltonian. After factorization, the residual bond matrix evolves backward in time under a bond effective Hamiltonian before being absorbed into the next site. The latter step compensates for variations counted in both neighboring local problems. A sweep of forward site updates alone would therefore yield a different evolution. The same idea extends to two-site centers, with a backward evolution of the intervening one-site center.

A one-site TDVP scheme keeps the bond dimensions fixed. A two-site version temporarily enlarges the local variational space and then splits the updated block by SVD, so the bond dimension can adapt. As in two-site DMRG or TEBD, that adaptation may require truncation.

For a time-independent Hamiltonian, one-site TDVP has an additional useful property: norm and energy are conserved by the continuous projected equation on the fixed-rank manifold. A numerical integrator and any subsequent truncation can introduce further errors. This does not imply that the projected trajectory is exact. A state can remain on the correct energy shell while its detailed many-body correlations deviate from the exact evolution because the chosen manifold is too small.

The contrast between one-site and two-site TDVP mirrors the tradeoff already encountered in DMRG. Fixed bond dimensions make the variational manifold sharply defined and avoid SVD truncation during the update. Two-site evolution permits the state to enlarge its bonds as entanglement grows, but the subsequent split introduces a truncation criterion and an additional source of error.

\index{Time-dependent variational principle (TDVP)!errors}\index{Time-evolving block decimation (TEBD)!errors}%

TEBD approximates the propagator $\e^{-\ii H\delta t}$ by local gates, with errors from Suzuki--Trotter splitting and SVD truncation. TDVP approximates the Schr\"odinger vector $-\ii H\ket\psi$ by its tangent-space projection. At finite $D$, the projection error depends on the variational manifold, while numerical integration introduces a further time-step error.

Rapid entanglement growth can compromise the accuracy of both methods. If the Schmidt spectrum develops substantial weight beyond the retained rank, TEBD incurs truncation error. For fixed-$D$ TDVP the norm of the component of the Schr\"odinger vector outside the tangent space quantifies the instantaneous projection error.

\begin{table}[tb]
\caption{Comparison of the tasks, approximations, and principal sources of error in DMRG, TEBD, and TDVP.}
\centering
\small
\begin{tabularx}{\textwidth}{>{\raggedright\arraybackslash}p{0.12\textwidth}*{3}{>{\raggedright\arraybackslash}X}}
\toprule
Method & Main task & Central idea & Main controlled limitation\\
\midrule
DMRG & ground states and low-energy states & minimize the energy by local tensor updates and sweeps & finite bond dimension and incomplete variational convergence\\
TEBD & real- or imaginary-time evolution for local Hamiltonians & Suzuki--Trotter decomposition into two-site gates followed by SVD & Trotter error and Schmidt truncation\\
TDVP & variational time evolution & project the Schr\"odinger vector field onto an MPS tangent space & tangent-space projection and numerical integration errors; truncation for adaptive two-site TDVP\\
\bottomrule
\end{tabularx}
\label{tab:tn-methods-summary}
\end{table}

Table~\ref{tab:tn-methods-summary} summarizes the three algorithms. DMRG is widely used for one-dimensional ground-state calculations, while TEBD and TDVP address time evolution. TEBD is particularly convenient when the Hamiltonian splits into layers of local gates.

\FloatBarrier
\section{Convergence tests}
\index{Convergence!tensor-network algorithms}%
Convergence tests depend on the errors introduced by each algorithm.

For DMRG, the energy should stabilize as the number of sweeps and the bond dimension increase. Observables and the variance in Eq.~\eqref{eq:dmrg-variance} provide independent information about the quality of the approximate eigenstate.

For TEBD, the time step and the bond truncation control distinct errors. Convergence should therefore be checked separately by reducing $\delta t$ at fixed compression settings and by increasing the retained bond dimension at fixed $\delta t$.

For TDVP, increasing the bond dimension tests whether the variational manifold was too restrictive, while decreasing the integration step probes the numerical solution of the projected equations. For two-site TDVP the discarded weights also quantify the local loss during compression. Conserved quantities help test the numerical integration. Accuracy of the trajectory itself must also be assessed by varying the bond dimension and comparing physical observables.

Repeated truncations with substantial discarded weight signal that the bond-dimension cap is too restrictive. For fixed-rank calculations, the residual of the eigenvalue or evolution equation, when available, complements the convergence test with increasing bond dimension.

\section{Conclusions}
Tensor-network algorithms exploit the same fact that motivates the MPS representation: physically relevant states can often be described accurately with restricted Schmidt spectra. DMRG turns ground-state search into a sequence of local variational eigenproblems. TEBD turns short-time evolution into a circuit of local gates followed by SVD compression. TDVP instead projects the Schr\"odinger equation onto the variational manifold defined by the MPS ansatz.

The algorithms differ in what they approximate, but the bond dimension remains the common resource controlling both cost and accessible entanglement. Increasing it enlarges the variational family and reduces compression errors, while entanglement growth can eventually force the required bond dimension beyond practical limits. This is why tensor-network methods are exceptionally powerful for one-dimensional low-entanglement physics and at the same time have a clear, physically interpretable regime of breakdown.

\needspace{17\baselineskip}
\section*{Key points and self-check}
\subsection*{Key points}
\begin{itemize}
  \item DMRG minimizes the Rayleigh quotient directly within an MPS variational family and reduces the global problem to local effective eigenvalue problems.
  \item Canonical form makes the effective left and right block bases orthonormal and simplifies the DMRG local problem.
  \item TEBD uses a Suzuki--Trotter decomposition to express short-time evolution as layers of local gates; SVD then restores and compresses the MPS.
  \item TEBD has distinct Trotter and truncation errors, which must be converged independently.
  \item TDVP projects the Schr\"odinger vector field onto the tangent space of the chosen MPS manifold rather than approximating the propagator by local gates.
  \item DMRG and TDVP can use closely related sweep and environment constructions even though one performs energy minimization and the other time evolution.
  \item Entanglement growth ultimately limits all fixed-bond-dimension time-evolution strategies because $S\leq\log D$.
\end{itemize}

\subsection*{Questions for self-check}
\begin{enumerate}
\item Why does DMRG optimize one or two tensors at a time instead of varying all MPS parameters simultaneously?
\item What role does mixed canonical form play in the local DMRG eigenproblem?
\item Why can two-site DMRG change the bond dimension whereas one-site DMRG cannot do so directly?
\item What approximation is introduced by the Suzuki--Trotter decomposition, and why is it different from SVD truncation?
\item In what sense does TDVP approximate a direction of motion rather than an evolution operator?
\item Which independent convergence tests would you use for DMRG, TEBD, and TDVP?
\end{enumerate}

\subsection*{Mini-exercises}
\begin{enumerate}
\item A DMRG state has energy $E_0+10^{-4}$ in units of the coupling. Using Eq.~\eqref{eq:dmrg-gap-fidelity-bound}, bound its ground-state infidelity for a nondegenerate ground state with gap $0.1$, then with gap $10^{-5}$. What can energy accuracy certify in the two cases?
\item In a second-order TEBD calculation, an observable differs from its reference value by $4\times10^{-3}$, $10^{-3}$ and $2.5\times10^{-4}$ at three successive halvings of the time step. Which error mechanism is consistent with this trend? If a further reduction leaves the error unchanged, what independent test would you perform before attributing the plateau to truncation?
\item Consider the product-state MPS manifold of two qubits, the state $\ket{++}$, and $H=J Z_1Z_2$. Determine $H\ket{++}$ and project it onto the tangent directions obtained by varying either single-qubit factor (including the direction of the state). What does Eq.~\eqref{eq:tdvp-projected} predict at this point, and how does the exact evolution differ?
\end{enumerate}

\chapter*{Conclusions}\addcontentsline{toc}{chapter}{Conclusions}
The preparation and measurement of quantum states are central problems in quantum information. In practice, both depend on the Hamiltonian, the interaction with the environment, and the measurements available. Quantum channels and trajectories describe the effects of noise and monitoring, while adiabatic driving, counterdiabatic control, and engineered dissipation offer different ways to prepare target states. The choice of protocol depends on the physical constraints of the system, including the available interactions and the relevant time scales.

The structure of quantum states also determines the cost of simulating their dynamics. Clifford circuits can generate highly entangled states while retaining a compact stabilizer description; nonstabilizerness quantifies a different resource, associated with departures from this description. Matrix product states exploit the decay of the Schmidt spectrum, a property found in many one-dimensional ground states. In real-time evolution, the growth of entanglement can eventually make this representation impractical. The examples of monitored circuits show how measurements can qualitatively change entanglement scaling. These considerations explain why the choice of a numerical method depends on the physical properties of the system under study.

\section*{Acknowledgments}
The author used OpenAI's ChatGPT to assist with drafting and editing the lecture notes, checking derivations, and preparing the accompanying computational tutorials. The author reviewed the material and takes responsibility for its scientific content.

\backmatter

\cleardoublepage
\phantomsection
\addcontentsline{toc}{chapter}{\bibname}
\markboth{\bibname}{}
\printbibliography

@book{nielsen:quantum-computation,
	title={Quantum Computation and Quantum Information},
	author={Nielsen, Michael A. and Chuang, Isaac L.},
	isbn={978-1-10700-217-3},
	year={2010},
	edition={10th anniversary},
	doi={10.1017/CBO9780511976667},
	publisher={Cambridge University Press}
}

@book{breuer:open-quantum,
	title	=	{The Theory of Open Quantum Systems},
	author	=	{Breuer, H. P. and Petruccione, F.},
	isbn	=	{9780199213900},
	year	=	{2007},
	publisher	=	{Oxford University Press},
	doi={10.1093/acprof:oso/9780199213900.001.0001}
}

@article{RevModPhys.81.865,
	title = {Quantum entanglement},
	author = {Horodecki, R. and Horodecki, P. and Horodecki, M. and Horodecki, K.},
	journal = {Rev. Mod. Phys.},
	volume = {81},
	issue = {2},
	pages = {865--942},
	year = {2009},
	month = {6},
	doi = {10.1103/RevModPhys.81.865},
	url = {https://link.aps.org/doi/10.1103/RevModPhys.81.865}
}

@article{Aolita_2015,
	doi = {10.1088/0034-4885/78/4/042001},
	url = {https://doi.org/10.1088/0034-4885/78/4/042001},
	year = {2015},
	month = {3},
	volume = {78},
	number = {4},
	pages = {042001},
	author = {Aolita, Leandro and de Melo, Fernando and Davidovich, Luiz},
	title = {Open-system dynamics of entanglement: a key issues review},
	journal = {Reports on Progress in Physics}
}

@article{guery-odelyn:sta,
	Author = {Gu\'ery-Odelin, D. and Ruschhaupt, A. and Kiely, A. and Torrontegui, E. and Mart{\'i}nez-Garaot, S. and Muga, J. G.},
	Doi = {10.1103/RevModPhys.91.045001},
	Issue = {4},
	Journal = {Rev. Mod. Phys.},
	%Month = {10},
	Pages = {045001},
	Title = {Shortcuts to adiabaticity: Concepts, methods, and applications},
	Url = {https://link.aps.org/doi/10.1103/RevModPhys.91.045001},
	Volume = {91},
	Year = {2019},
}

@article{berry:cd,
	Abstract = {For a general quantum system driven by a slowly time-dependent Hamiltonian, transitions between instantaneous eigenstates are exponentially weak. But a nearby Hamiltonian exists for which the transition amplitudes between any eigenstates of the original Hamiltonian are exactly zero for all values of slowness. The general theory is illustrated by spins driven by changing magnetic fields, and implies that any spin expectation history, including those where the spin never precesses, can be generated by infinitely many driving fields, here displayed explicitly. Asymptotically, the absence of transitions is explained by continuation to complex time, where the complex degeneracies in the transitionless driving fields have a nongeneric structure for which there is no Stokes phenomenon; this is analogous to the explanation of reflectionless potentials.},
	Author = {Berry, M. V.},
	Doi = {10.1088/1751-8113/42/36/365303},
	Journal = {Journal of Physics A: Mathematical and Theoretical},
	%Month = {aug},
	Number = {36},
	Pages = {365303},
	Title = {Transitionless quantum driving},
	Url = {https://doi.org/10.1088%2F1751-8113%2F42%2F36%2F365303},
	Volume = {42},
	Year = 2009,
}

@article{polkovnikov:pnas,
	Author = {Sels, Dries and Polkovnikov, Anatoli},
	Doi = {10.1073/pnas.1619826114},
	%Eprint = {https://www.pnas.org/content/114/20/E3909.full.pdf},
	Issn = {0027-8424},
	Journal = {Proceedings of the National Academy of Sciences},
	Number = {20},
	Pages = {E3909--E3916},
	Title = {Minimizing irreversible losses in quantum systems by local counterdiabatic driving},
	Url = {https://www.pnas.org/content/114/20/E3909},
	Volume = {114},
	Year = {2017},
}

@article{harrington,
	author = {Harrington, Patrick M. and Mueller, Erich J. and Murch, Kater W.},
	doi = {10.1038/s42254-022-00494-8},
	issn = {2522-5820},
	journal = {Nature Reviews Physics},
	number = {10},
	pages = {660--671},
	title = {Engineered dissipation for quantum information science},
	url = {https://doi.org/10.1038/s42254-022-00494-8},
	volume = {4},
	year = {2022},
}

@article{verstraete,
	author = {Verstraete, Frank and Wolf, Michael M. and Cirac, J. Ignacio},
	doi = {10.1038/nphys1342},
	issn = {1745-2481},
	journal = {Nature Physics},
	number = {9},
	pages = {633--636},
	title = {Quantum computation and quantum-state engineering driven by dissipation},
	url = {https://doi.org/10.1038/nphys1342},
	volume = {5},
	year = {2009}
}

@phdthesis{gottesman1997stabilizercodesquantumerror,
	title={Stabilizer Codes and Quantum Error Correction}, 
	author={Daniel Gottesman},
	year={1997},
	school={California Institute of Technology},
	doi={10.7907/rzr7-dt72},
	eprint={quant-ph/9705052},
	archivePrefix={arXiv},
	primaryClass={quant-ph},
	url={https://arxiv.org/abs/quant-ph/9705052}
}

@article{PhysRevA.70.052328,
	title = {Improved simulation of stabilizer circuits},
	author = {Aaronson, Scott and Gottesman, Daniel},
	journal = {Phys. Rev. A},
	volume = {70},
	issue = {5},
	pages = {052328},
	year = {2004},
	month = {11},
	doi = {10.1103/PhysRevA.70.052328},
	url = {https://link.aps.org/doi/10.1103/PhysRevA.70.052328}
}

@article{Veitch_2014,
	doi = {10.1088/1367-2630/16/1/013009},
	url = {https://doi.org/10.1088/1367-2630/16/1/013009},
	year = {2014},
	month = {1},
	volume = {16},
	number = {1},
	pages = {013009},
	author = {Veitch, Victor and Hamed Mousavian, S A and Gottesman, Daniel and Emerson, Joseph},
	title = {The resource theory of stabilizer quantum computation},
	journal = {New Journal of Physics}
}

@article{ORUS2014117,
	title = {A practical introduction to tensor networks: Matrix product states and projected entangled pair states},
	journal = {Annals of Physics},
	volume = {349},
	pages = {117--158},
	year = {2014},
	issn = {0003-4916},
	doi = {10.1016/j.aop.2014.06.013},
	url = {https://www.sciencedirect.com/science/article/pii/S0003491614001596},
	author = {Román Orús}
}

@article{RevModPhys.82.277,
	title = {Colloquium: Area laws for the entanglement entropy},
	author = {Eisert, J. and Cramer, M. and Plenio, M. B.},
	journal = {Rev. Mod. Phys.},
	volume = {82},
	issue = {1},
	pages = {277--306},
	year = {2010},
	month = {2},
	doi = {10.1103/RevModPhys.82.277},
	url = {https://link.aps.org/doi/10.1103/RevModPhys.82.277}
}

@article{RevModPhys.80.517,
	title = {Entanglement in many-body systems},
	author = {Amico, Luigi and Fazio, Rosario and Osterloh, Andreas and Vedral, Vlatko},
	journal = {Rev. Mod. Phys.},
	volume = {80},
	issue = {2},
	pages = {517--576},
	year = {2008},
	month = {5},
	doi = {10.1103/RevModPhys.80.517},
	url = {https://link.aps.org/doi/10.1103/RevModPhys.80.517}
}

@article{PhysRevX.9.031009,
	title = {Measurement-Induced Phase Transitions in the Dynamics of Entanglement},
	author = {Skinner, Brian and Ruhman, Jonathan and Nahum, Adam},
	journal = {Phys. Rev. X},
	volume = {9},
	issue = {3},
	pages = {031009},
	year = {2019},
	month = {7},
	doi = {10.1103/PhysRevX.9.031009},
	url = {https://link.aps.org/doi/10.1103/PhysRevX.9.031009}
}

@article{noel,
	author = {Noel, Crystal and Niroula, Pradeep and Zhu, Daiwei and Risinger, Andrew and Egan, Laird and Biswas, Debopriyo and Cetina, Marko and Gorshkov, Alexey V. and Gullans, Michael J. and Huse, David A. and Monroe, Christopher},
	doi = {10.1038/s41567-022-01619-7},
	issn = {1745-2481},
	journal = {Nature Physics},
	number = {7},
	pages = {760--764},
	title = {Measurement-induced quantum phases realized in a trapped-ion quantum computer},
	url = {https://doi.org/10.1038/s41567-022-01619-7},
	volume = {18},
	year = {2022},
}

@article{koh,
	author = {Koh, J. M. and Sun, S.-N. and Motta, M. and Minnich, A. J.},
	doi = {10.1038/s41567-023-02076-6},
	issn = {1745-2481},
	journal = {Nature Physics},
	number = {9},
	pages = {1314--1319},
	title = {Measurement-induced entanglement phase transition on a superconducting quantum processor with mid-circuit readout},
	url = {https://doi.org/10.1038/s41567-023-02076-6},
	volume = {19},
	year = {2023},
}

@article{SCHOLLWOCK201196,
	title = {The density-matrix renormalization group in the age of matrix product states},
	journal = {Annals of Physics},
	volume = {326},
	number = {1},
	pages = {96--192},
	year = {2011},
	note = {January 2011 Special Issue},
	issn = {0003-4916},
	doi = {10.1016/j.aop.2010.09.012},
	url = {https://www.sciencedirect.com/science/article/pii/S0003491610001752},
	author = {Ulrich Schollwöck}
}

@book{schumacher-westmoreland,
  author    = {Benjamin Schumacher and Michael Westmoreland},
  title     = {Quantum Processes, Systems, and Information},
  publisher = {Cambridge University Press},
  year      = {2010},
  isbn      = {9780521875349},
  doi       = {10.1017/CBO9780511814006}
}

@book{wiseman-milburn,
  author    = {Howard M. Wiseman and Gerard J. Milburn},
  title     = {Quantum Measurement and Control},
  publisher = {Cambridge University Press},
  year      = {2010},
  isbn      = {9780521804424},
  doi       = {10.1017/CBO9780511813948}
}

@article{howard2014,
  author  = {Mark Howard and Joel Wallman and Victor Veitch and Joseph Emerson},
  title   = {Contextuality supplies the magic for quantum computation},
  journal = {Nature},
  volume  = {510},
  pages   = {351--355},
  year    = {2014},
  doi     = {10.1038/nature13460}
}

@book{helstrom1976, author={Helstrom, Carl W.}, title={Quantum Detection and Estimation Theory}, publisher={Academic Press}, year={1976}, isbn={9780123400505}}

@article{ivanovic1987, author={Ivanovic, I. D.}, title={How to differentiate between non-orthogonal states}, journal={Physics Letters A}, volume={123}, pages={257--259}, year={1987}, doi={10.1016/0375-9601(87)90222-2}}

@article{dieks1988, author={Dieks, D.}, title={Overlap and distinguishability of quantum states}, journal={Physics Letters A}, volume={126}, pages={303--306}, year={1988}, doi={10.1016/0375-9601(88)90840-7}}

@article{peres1988, author={Peres, Asher}, title={How to differentiate between non-orthogonal states}, journal={Physics Letters A}, volume={128}, pages={19}, year={1988}, doi={10.1016/0375-9601(88)91034-1}}

@article{holevo1973, author={Holevo, A. S.}, title={Bounds for the quantity of information transmitted by a quantum communication channel}, journal={Problems of Information Transmission}, volume={9}, number={3}, pages={177--183}, year={1973}, url={https://www.mathnet.ru/eng/ppi903}}

@article{lindblad1975, author={Lindblad, G.}, title={Completely positive maps and entropy inequalities}, journal={Communications in Mathematical Physics}, volume={40}, pages={147--151}, year={1975}, doi={10.1007/BF01609396}}

@article{nielsen1999, author={Nielsen, M. A.}, title={Conditions for a class of entanglement transformations}, journal={Physical Review Letters}, volume={83}, pages={436--439}, year={1999}, doi={10.1103/PhysRevLett.83.436}}

@article{bennett1996concentration, author={Bennett, Charles H. and Bernstein, Herbert J. and Popescu, Sandu and Schumacher, Benjamin}, title={Concentrating partial entanglement by local operations}, journal={Physical Review A}, volume={53}, pages={2046--2052}, year={1996}, doi={10.1103/PhysRevA.53.2046}}

@article{nielsen2000continuity, author={Nielsen, M. A.}, title={Continuity bounds for entanglement}, journal={Physical Review A}, volume={61}, pages={064301}, year={2000}, doi={10.1103/PhysRevA.61.064301}}

@article{bennett1993teleport, author={Bennett, Charles H. and Brassard, Gilles and Cr{\'e}peau, Claude and Jozsa, Richard and Peres, Asher and Wootters, William K.}, title={Teleporting an unknown quantum state via dual classical and {Einstein-Podolsky-Rosen} channels}, journal={Physical Review Letters}, volume={70}, pages={1895--1899}, year={1993}, doi={10.1103/PhysRevLett.70.1895}}

@article{bennett1992dense, author={Bennett, Charles H. and Wiesner, Stephen J.}, title={Communication via one- and two-particle operators on {Einstein-Podolsky-Rosen} states}, journal={Physical Review Letters}, volume={69}, pages={2881--2884}, year={1992}, doi={10.1103/PhysRevLett.69.2881}}

@article{chsh1969, author={Clauser, John F. and Horne, Michael A. and Shimony, Abner and Holt, Richard A.}, title={Proposed experiment to test local hidden-variable theories}, journal={Physical Review Letters}, volume={23}, pages={880--884}, year={1969}, doi={10.1103/PhysRevLett.23.880}}

@article{tsirelson1980, author={Cirel'son, B. S.}, title={Quantum generalizations of {Bell's} inequality}, journal={Letters in Mathematical Physics}, volume={4}, pages={93--100}, year={1980}, doi={10.1007/BF00417500}}

@article{hjw1993, author={Hughston, Lane P. and Jozsa, Richard and Wootters, William K.}, title={A complete classification of quantum ensembles having a given density matrix}, journal={Physics Letters A}, volume={183}, pages={14--18}, year={1993}, doi={10.1016/0375-9601(93)90880-9}}

@article{neumark1943, author={Neumark, M. A.}, title={On a representation of additive operator set functions}, journal={C. R. (Doklady) Acad. Sci. URSS (N.S.)}, volume={41}, pages={359--361}, year={1943}}

@article{luders2006, author={L{\"u}ders, Gerhart}, title={Concerning the state-change due to the measurement process}, journal={Annalen der Physik}, volume={15}, pages={663--670}, year={2006}, doi={10.1002/andp.20065180904}, note={English translation of the 1951 paper}}

@article{wootters1982, author={Wootters, W. K. and Zurek, W. H.}, title={A single quantum cannot be cloned}, journal={Nature}, volume={299}, pages={802--803}, year={1982}, doi={10.1038/299802a0}}

@book{kraus1983, author={Kraus, Karl}, title={States, Effects, and Operations: Fundamental Notions of Quantum Theory}, publisher={Springer}, year={1983}, series={Lecture Notes in Physics}, volume={190}, doi={10.1007/3-540-12732-1}}

@article{stinespring1955, author={Stinespring, W. F.}, title={Positive functions on {C*-algebras}}, journal={Proceedings of the American Mathematical Society}, volume={6}, pages={211--216}, year={1955}, doi={10.1090/S0002-9939-1955-0069403-4}}

@article{choi1975, author={Choi, Man-Duen}, title={Completely positive linear maps on complex matrices}, journal={Linear Algebra and its Applications}, volume={10}, pages={285--290}, year={1975}, doi={10.1016/0024-3795(75)90075-0}}

@article{gks1976, author={Gorini, Vittorio and Kossakowski, Andrzej and Sudarshan, E. C. G.}, title={Completely positive dynamical semigroups of {N}-level systems}, journal={Journal of Mathematical Physics}, volume={17}, pages={821--825}, year={1976}, doi={10.1063/1.522979}}

@article{lindblad1976, author={Lindblad, G.}, title={On the generators of quantum dynamical semigroups}, journal={Communications in Mathematical Physics}, volume={48}, pages={119--130}, year={1976}, doi={10.1007/BF01608499}}

@book{carmichael1993, author={Carmichael, Howard J.}, title={An Open Systems Approach to Quantum Optics}, publisher={Springer}, year={1993}, doi={10.1007/978-3-540-47620-7}}

@article{dalibard1992, author={Dalibard, Jean and Castin, Yvan and M{\o}lmer, Klaus}, title={Wave-function approach to dissipative processes in quantum optics}, journal={Physical Review Letters}, volume={68}, pages={580--583}, year={1992}, doi={10.1103/PhysRevLett.68.580}}

@article{wootters1998, author={Wootters, William K.}, title={Entanglement of formation of an arbitrary state of two qubits}, journal={Physical Review Letters}, volume={80}, pages={2245--2248}, year={1998}, doi={10.1103/PhysRevLett.80.2245}}

@article{peres1996, author={Peres, Asher}, title={Separability criterion for density matrices}, journal={Physical Review Letters}, volume={77}, pages={1413--1415}, year={1996}, doi={10.1103/PhysRevLett.77.1413}}

@article{horodecki1996, author={Horodecki, Micha{\l} and Horodecki, Pawe{\l} and Horodecki, Ryszard}, title={Separability of mixed states: Necessary and sufficient conditions}, journal={Physics Letters A}, volume={223}, pages={1--8}, year={1996}, doi={10.1016/S0375-9601(96)00706-2}}

@article{vidalwerner2002, author={Vidal, Guifr{\'e} and Werner, Reinhard F.}, title={Computable measure of entanglement}, journal={Physical Review A}, volume={65}, pages={032314}, year={2002}, doi={10.1103/PhysRevA.65.032314}}

@article{plenio2005, author={Plenio, M. B.}, title={Logarithmic negativity: A full entanglement monotone that is not convex}, journal={Physical Review Letters}, volume={95}, pages={090503}, year={2005}, doi={10.1103/PhysRevLett.95.090503}}

@article{werner1989, author={Werner, Reinhard F.}, title={Quantum states with {Einstein-Podolsky-Rosen} correlations admitting a hidden-variable model}, journal={Physical Review A}, volume={40}, pages={4277--4281}, year={1989}, doi={10.1103/PhysRevA.40.4277}}

@article{yueberly2004, author={Yu, Ting and Eberly, J. H.}, title={Finite-time disentanglement via spontaneous emission}, journal={Physical Review Letters}, volume={93}, pages={140404}, year={2004}, doi={10.1103/PhysRevLett.93.140404}}

@article{lidar1998, author={Lidar, D. A. and Chuang, I. L. and Whaley, K. B.}, title={Decoherence-free subspaces for quantum computation}, journal={Physical Review Letters}, volume={81}, pages={2594--2597}, year={1998}, doi={10.1103/PhysRevLett.81.2594}}

@article{bennett1996mixed, author={Bennett, Charles H. and DiVincenzo, David P. and Smolin, John A. and Wootters, William K.}, title={Mixed-state entanglement and quantum error correction}, journal={Physical Review A}, volume={54}, pages={3824--3851}, year={1996}, doi={10.1103/PhysRevA.54.3824}}

@article{vidal2000monotones, author={Vidal, Guifr{\'e}}, title={Entanglement monotones}, journal={Journal of Modern Optics}, volume={47}, pages={355--376}, year={2000}, doi={10.1080/09500340008244048}}

@article{manzano2020, author={Manzano, Daniel}, title={A short introduction to the {Lindblad} master equation}, journal={AIP Advances}, volume={10}, pages={025106}, year={2020}, doi={10.1063/1.5115323}}

@article{hayden2001, author={Hayden, Patrick M. and Horodecki, Micha{\l} and Terhal, Barbara M.}, title={The asymptotic entanglement cost of preparing a quantum state}, journal={Journal of Physics A: Mathematical and General}, volume={34}, pages={6891--6898}, year={2001}, doi={10.1088/0305-4470/34/35/314}}

@article{horodecki2022open, author={Horodecki, Pawe{\l} and Rudnicki, {\L}ukasz and {\.{Z}yczkowski}, Karol}, title={Five open problems in quantum information theory}, journal={PRX Quantum}, volume={3}, pages={010101}, year={2022}, doi={10.1103/PRXQuantum.3.010101}}

@article{jansen2007,author={Jansen, Sabine and Ruskai, Mary-Beth and Seiler, Ruedi},title={Bounds for the adiabatic approximation with applications to quantum computation},journal={Journal of Mathematical Physics},volume={48},pages={102111},year={2007},doi={10.1063/1.2798382}}

@article{roland2002,author={Roland, J{\'e}r{\'e}mie and Cerf, Nicolas J.},title={Quantum search by local adiabatic evolution},journal={Physical Review A},volume={65},pages={042308},year={2002},doi={10.1103/PhysRevA.65.042308}}

@article{zener1932,author={Zener, Clarence},title={Non-adiabatic crossing of energy levels},journal={Proceedings of the Royal Society of London A},volume={137},pages={696--702},year={1932},doi={10.1098/rspa.1932.0165}}

@article{dziarmaga2010,author={Dziarmaga, Jacek},title={Dynamics of a quantum phase transition and relaxation to a steady state},journal={Advances in Physics},volume={59},pages={1063--1189},year={2010},doi={10.1080/00018732.2010.514702}}

@article{dziarmaga2005,author={Dziarmaga, Jacek},title={Dynamics of a quantum phase transition: Exact solution of the quantum Ising model},journal={Physical Review Letters},volume={95},pages={245701},year={2005},doi={10.1103/PhysRevLett.95.245701}}

@article{zurek2005,author={Zurek, Wojciech H. and Dorner, Uwe and Zoller, Peter},title={Dynamics of a quantum phase transition},journal={Physical Review Letters},volume={95},pages={105701},year={2005},doi={10.1103/PhysRevLett.95.105701}}

@article{lidar2009,author={Lidar, Daniel A. and Rezakhani, Ali T. and Hamma, Alioscia},title={Adiabatic approximation with exponential accuracy for many-body systems and quantum computation},journal={Journal of Mathematical Physics},volume={50},pages={102106},year={2009},doi={10.1063/1.3236685}}

@article{claeys2019,author={Claeys, Pieter W. and Pandey, Mohit and Sels, Dries and Polkovnikov, Anatoli},title={Floquet-engineering counterdiabatic protocols in quantum many-body systems},journal={Physical Review Letters},volume={123},pages={090602},year={2019},doi={10.1103/PhysRevLett.123.090602}}

@article{reiter2012,author={Reiter, Florentin and S{\o}rensen, Anders S.},title={Effective operator formalism for open quantum systems},journal={Physical Review A},volume={85},pages={032111},year={2012},doi={10.1103/PhysRevA.85.032111}}

@article{barreiro2011,author={Barreiro, Julio T. and M{\"u}ller, Markus and Schindler, Philipp and Nigg, Daniel and Monz, Thomas and Chwalla, Michael and Hennrich, Markus and Roos, Christian F. and Zoller, Peter and Blatt, Rainer},title={An open-system quantum simulator with trapped ions},journal={Nature},volume={470},pages={486--491},year={2011},doi={10.1038/nature09801}}

@article{muller2011,author={M{\"u}ller, Markus and Hammerer, Klemens and Zhou, Y. L. and Roos, C. F. and Zoller, Peter},title={Simulating open quantum systems: From many-body interactions to stabilizer pumping},journal={New Journal of Physics},volume={13},pages={085007},year={2011},doi={10.1088/1367-2630/13/8/085007}}

@article{aharonov2007,author={Aharonov, Dorit and van Dam, Wim and Kempe, Julia and Landau, Zeph and Lloyd, Seth and Regev, Oded},title={Adiabatic quantum computation is equivalent to standard quantum computation},journal={SIAM Journal on Computing},volume={37},pages={166--194},year={2007},doi={10.1137/S0097539705447323}}

@article{bravyikitaev2005,author={Bravyi, Sergey and Kitaev, Alexei},title={Universal quantum computation with ideal Clifford gates and noisy ancillas},journal={Physical Review A},volume={71},pages={022316},year={2005},doi={10.1103/PhysRevA.71.022316}}

@article{howardcampbell2017,author={Howard, Mark and Campbell, Earl},title={Application of a resource theory for magic states to fault-tolerant quantum computing},journal={Physical Review Letters},volume={118},pages={090501},year={2017},doi={10.1103/PhysRevLett.118.090501}}

@article{leone2022,author={Leone, Lorenzo and Oliviero, Salvatore F. E. and Hamma, Alioscia},title={Stabilizer {R\'enyi} entropy},journal={Physical Review Letters},volume={128},pages={050402},year={2022},doi={10.1103/PhysRevLett.128.050402}}

@article{leonebittel2024,author={Leone, Lorenzo and Bittel, Lennart},title={Stabilizer entropies are monotones for magic-state resource theory},journal={Physical Review A},volume={110},pages={L040403},year={2024},doi={10.1103/PhysRevA.110.L040403}}

@article{haugpiroli2023,author={Haug, Tobias and Piroli, Lorenzo},title={Stabilizer entropies and nonstabilizerness monotones},journal={Quantum},volume={7},pages={1092},year={2023},doi={10.22331/q-2023-08-28-1092}}

@article{hastings2007,author={Hastings, Matthew B.},title={An area law for one-dimensional quantum systems},journal={Journal of Statistical Mechanics: Theory and Experiment},pages={P08024},year={2007},doi={10.1088/1742-5468/2007/08/P08024}}

@article{schuch2008,author={Schuch, Norbert and Wolf, Michael M. and Verstraete, Frank and Cirac, J. Ignacio},title={Entropy scaling and simulability by matrix product states},journal={Physical Review Letters},volume={100},pages={030504},year={2008},doi={10.1103/PhysRevLett.100.030504}}

@article{calabresecardy2004,author={Calabrese, Pasquale and Cardy, John},title={Entanglement entropy and quantum field theory},journal={Journal of Statistical Mechanics: Theory and Experiment},pages={P06002},year={2004},doi={10.1088/1742-5468/2004/06/P06002}}

@article{calabresecardy2005,author={Calabrese, Pasquale and Cardy, John},title={Evolution of entanglement entropy in one-dimensional systems},journal={Journal of Statistical Mechanics: Theory and Experiment},pages={P04010},year={2005},doi={10.1088/1742-5468/2005/04/P04010}}

@article{page1993,author={Page, Don N.},title={Average entropy of a subsystem},journal={Physical Review Letters},volume={71},pages={1291--1294},year={1993},doi={10.1103/PhysRevLett.71.1291}}

@article{liebrobinson1972,author={Lieb, Elliott H. and Robinson, Derek W.},title={The finite group velocity of quantum spin systems},journal={Communications in Mathematical Physics},volume={28},pages={251--257},year={1972},doi={10.1007/BF01645779}}

@article{li2018mipt,author={Li, Yaodong and Chen, Xiao and Fisher, Matthew P. A.},title={Quantum {Zeno} effect and the many-body entanglement transition},journal={Physical Review B},volume={98},pages={205136},year={2018},doi={10.1103/PhysRevB.98.205136}}

@article{li2019mipt,author={Li, Yaodong and Chen, Xiao and Fisher, Matthew P. A.},title={Measurement-driven entanglement transition in hybrid quantum circuits},journal={Physical Review B},volume={100},pages={134306},year={2019},doi={10.1103/PhysRevB.100.134306}}

@article{audenaert2007,author={Audenaert, Koenraad M. R.},title={A sharp continuity estimate for the von Neumann entropy},journal={Journal of Physics A: Mathematical and Theoretical},volume={40},pages={8127--8136},year={2007},doi={10.1088/1751-8113/40/28/S18}}

@article{eckartyoung1936,author={Eckart, Carl and Young, Gale},title={The approximation of one matrix by another of lower rank},journal={Psychometrika},volume={1},pages={211--218},year={1936},doi={10.1007/BF02288367}}

@article{oseledets2011,author={Oseledets, Ivan V.},title={Tensor-train decomposition},journal={SIAM Journal on Scientific Computing},volume={33},pages={2295--2317},year={2011},doi={10.1137/090752286}}

@article{white1992,author={White, Steven R.},title={Density matrix formulation for quantum renormalization groups},journal={Physical Review Letters},volume={69},pages={2863--2866},year={1992},doi={10.1103/PhysRevLett.69.2863}}

@article{white1993,author={White, Steven R.},title={Density-matrix algorithms for quantum renormalization groups},journal={Physical Review B},volume={48},pages={10345--10356},year={1993},doi={10.1103/PhysRevB.48.10345}}

@article{ostlundrommer1995,author={{\"O}stlund, Stellan and Rommer, Stefan},title={Thermodynamic limit of density matrix renormalization},journal={Physical Review Letters},volume={75},pages={3537--3540},year={1995},doi={10.1103/PhysRevLett.75.3537}}

@article{vidal2004,author={Vidal, Guifr{\'e}},title={Efficient simulation of one-dimensional quantum many-body systems},journal={Physical Review Letters},volume={93},pages={040502},year={2004},doi={10.1103/PhysRevLett.93.040502}}

@article{haegeman2011,author={Haegeman, Jutho and Cirac, J. Ignacio and Osborne, Tobias J. and Pi{\v z}orn, Iztok and Verschelde, Henri and Verstraete, Frank},title={Time-dependent variational principle for quantum lattices},journal={Physical Review Letters},volume={107},pages={070601},year={2011},doi={10.1103/PhysRevLett.107.070601}}

@article{haegeman2016,author={Haegeman, Jutho and Lubich, Christian and Oseledets, Ivan and Vandereycken, Bart and Verstraete, Frank},title={Unifying time evolution and optimization with matrix product states},journal={Physical Review B},volume={94},pages={165116},year={2016},doi={10.1103/PhysRevB.94.165116}}

@article{crosswhite2008,author={Crosswhite, Gregory M. and Bacon, Dave},title={Finite automata for caching in matrix product algorithms},journal={Physical Review A},volume={78},pages={012356},year={2008},doi={10.1103/PhysRevA.78.012356}}

@online{ppqi-companion,
  author = {Passarelli, Gianluca},
  title = {Physical Principles of Quantum Information: Computational Companion},
  year = {2026},
  version = {1.0.0},
  organization = {Zenodo},
  doi = {10.5281/zenodo.25277620},
  url = {https://doi.org/10.5281/zenodo.25277620}
}

@online{faisal2026npt,
  author = {Faisal, Islam},
  title = {Bound Entanglement with Negative Partial Transpose Exists in Every Local Dimension at Least Three},
  year = {2026},
  eprint = {2611.34921v2},
  eprinttype = {arxiv},
  eprintclass = {quant-ph}
}

\cleardoublepage
\begingroup
\small
\setlength{\indexcolsep}{27pt}
\printindex
\endgroup
\end{document}